\documentclass[prx,aps,superscriptaddress,footinbib,onecolumn]{revtex4-2}

\usepackage{amsthm,amsmath,amssymb}

\numberwithin{equation}{section}

\usepackage{mathrsfs}
\newcommand{\T}{\mathrm{T}}
\newcommand{\Tr}{\operatorname{Tr}}

\newcommand{\ket}[1]{\vert{ #1 }\rangle}

\newcommand{\ketbra}[2]{\vert #1 \rangle \langle #2 \vert}

\usepackage[most]{tcolorbox}

\newtheoremstyle{boxedthm}
  {8pt}
  {8pt}
  {\itshape}
  {}
  {\bfseries}
  {.}
  {0.5em}
  {}

\newtheoremstyle{boxeddef}
  {8pt}
  {8pt}
  {\normalfont}
  {}
  {\bfseries}
  {.}
  {0.5em}
  {}

\theoremstyle{boxedthm}
\newtheorem{theorem}{Theorem}
\newtheorem{proposition}{Proposition}
\newtheorem{lemma}{Lemma}

\newtheorem{corollary}{Corollary}

\theoremstyle{boxeddef}
\newtheorem{definition}{Definition}

\theoremstyle{remark}
\newtheorem*{remark}{Remark}
\newtheorem{example}{Example}

\tcbset{
  centeredstatementbox/.style={
    enhanced,
    breakable,
    width=0.92\linewidth,
    center,
    colback=gray!8,
    colframe=gray!8,
    boxrule=0pt,
    arc=0.6pt,
    outer arc=0.6pt,
    boxsep=0pt,
    left=1.0em,
    right=1.0em,
    top=0.55em,
    bottom=0.55em,
    before skip=0.8\baselineskip,
    after skip=0.8\baselineskip,
    before upper={
      \setlength{\parindent}{1.5em}
      \setlength{\parskip}{0pt}
    }
  }
}

\tcolorboxenvironment{definition}{centeredstatementbox}
\tcolorboxenvironment{theorem}{centeredstatementbox}
\tcolorboxenvironment{proposition}{centeredstatementbox}
\tcolorboxenvironment{lemma}{centeredstatementbox}
\tcolorboxenvironment{assumption}{centeredstatementbox}
\tcolorboxenvironment{corollary}{centeredstatementbox}
\tcolorboxenvironment{conjecture}{centeredstatementbox}
\tcolorboxenvironment{axiom}{centeredstatementbox}

\usepackage{graphicx}

\usepackage{algorithm}
\usepackage[noend]{algpseudocode}

\usepackage{natbib}

\usepackage{xcolor}
\definecolor{LinkBlue}{RGB}{47,78,100}
\usepackage[bookmarks=false,pdfpagemode=UseNone,colorlinks=true,
            citecolor=LinkBlue,linkcolor=LinkBlue,urlcolor=LinkBlue]{hyperref}
\hypersetup{
  pdftitle={Many-Worlds Quantum Fault Tolerance: Noise Model and Finite-Threshold Theorem},
  pdfauthor={Guo Zhang, Ying Li}
}

\begin{document}

\title{Many-Worlds Quantum Fault Tolerance: Noise Model and Finite-Threshold Theorem}

\author{Guo Zhang}
\affiliation{Graduate School of China Academy of Engineering Physics, Beijing 100193, China}

\author{Ying Li}
\email{yli@gscaep.ac.cn}
\affiliation{Graduate School of China Academy of Engineering Physics, Beijing 100193, China}

\begin{abstract}
Fault tolerance is essential for reliable large-scale quantum computation.
To reduce qubit and time overheads, circuit compilers can introduce
feedback that optimizes resource use during execution.
Inspired by the many-worlds formulation of quantum mechanics, we represent
such adaptive circuits as branching trees of measurement histories.
This representation preserves the locality and timing of elementary
operations even when feedback changes which qubits interact in the gate pattern.
On these trees, we formulate an adversarial local stochastic noise model
in which the fault support encountered during execution can depend
on earlier measurement outcomes. We define gadget failures using faults
on the realized branch. Our bounds on logical error probabilities account
for how faults alter the probabilities of the measurement outcomes that
select the branch.
We then apply the analysis to quantum low-density parity-check codes,
covering homological measurements and magic-state injection into surface
codes. We establish positive physical fault thresholds for a range of
fault-tolerant gadgets.
These results allow us to assess fault tolerance even when feedback reconfigures
the pattern of qubit interactions across the processor.
\end{abstract}

\maketitle

\tableofcontents
\clearpage

\section{Introduction}
\label{sec:introduction}

{Fault tolerance is essential to carrying out reliable large-scale quantum
computations with noisy physical operations.
Two fundamental ingredients of a fault-tolerant protocol are quantum
error-correcting codes and physical subcircuits that implement logical operations.
Quantum error correction protects information by encoding it across multiple
physical qubits~\cite{ShorCode95,CS96,Ste96,KnillLaflammeQEC97}.
Physical subcircuits called \emph{gadgets} perform operations on the encoded
information while preserving the protection~\cite{Shor1996,GottesmanFT98}.
An important approach to analyzing a fault-tolerant protocol is to use a
physical noise model, such as \textit{local stochastic noise},
to bound the probability of a logical error in each gadget and then combine
these bounds to control the error of the full computation~\cite{AGP06,HNP25}.
Such an analysis can establish a threshold on the physical error rate below
which logical errors can be made arbitrarily rare~\cite{AharonovBenOr2008,KnillLaflammeZurek1998,KitaevThreshold97,AGP06},
and estimate the qubit
and time overhead needed in carrying out a given computation to a specified
accuracy~\mbox{\cite{FawziOverhead,TamiyaOverhead,Got14,Nguyen,Zhang2026Accelerating}}.

Alongside the development of theoretical protocols, experiments have
progressed from protecting quantum memories through error
correction~\mbox{\cite{Acharya2025Threshold,He2025SurfaceCode,Bluvstein2026Architecture}}
to performing fault-tolerant logical operations on encoded
information~\mbox{\cite{Bluvstein2026Architecture,Bluvstein2024Processor,Besedin2026Split,Wang2026Surgery,Lin2026Operations,Perlin2026Execution}}.
For the foreseeable future, physical error rates and limited qubit counts
are likely to constrain the scale of fault-tolerant computations. Early
applications can therefore benefit from compiling circuits that use feedback
to optimize resource use across the processor during execution. This
optimization may require changes to the interaction pattern, that is, to
which qubits interact through gates at a given time step. Analyzing the fault tolerance of circuits
compiled in this way requires a general and flexible framework that can
handle schedules in which measurement outcomes select among many possible
interaction patterns across large sets of qubits. Here, we develop
such a framework.

In the many-worlds formulation of quantum mechanics, distinct measurement
records are associated with distinct branches of the quantum state~\cite{Everett1957,DeWittGraham1973}.
Following this picture, we use branching trees of measurement histories to
describe quantum circuits in which earlier measurement outcomes can determine
later operations. The branching-tree representation preserves physical locality even
when feedback changes the pattern of interactions between qubits.
In contrast, a fixed classical--quantum circuit~\cite{HNP25}
may have to represent the same choices by grouping several elementary gates
into one operation on many qubits or by placing the alternatives in separate
time steps.
We formulate a variant of \textit{adversarial} local stochastic noise on these trees,
explicitly modeling the measurement apparatus as a quantum system,
as in the many-worlds treatment of measurement.
The model allows the distribution of faults encountered during
execution to depend on earlier measurement outcomes.
Under this model we show how to bound the failure probabilities of individual gadgets
and magic-state distillation factories as well as
deviations from the ideal logical outcome distributions.
We combine these estimates to control the eventual output error of adaptive
circuits built from the gadgets and factories. Finally, we apply these tools to
quantum low-density parity-check (qLDPC) codes, analyzing primitive gadgets
such as homological measurements and magic-state injection into surface codes.

\paragraph*{\textbf{\textup{Quantum circuits on branching trees.}}}
Locality is central to quantum error correction. A code of distance \(d\)
can correct any error acting on fewer than \(d/2\) physical qubits.
Under local noise, errors affecting larger qubit sets are less likely.
Therefore, for suitable code families and
sufficiently weak noise, the logical error probability can
decrease with code distance.
At the circuit level, faults are associated with elementary operations,
called \emph{locations}, each acting on a bounded number of qubits.
Fault-tolerant gadgets are designed to implement the intended logical
operation despite faults, with the number of tolerable faults
growing with code distance. The local stochastic noise model expresses
locality by requiring the probability that a set of locations is entirely faulty
to have an upper bound decreasing exponentially with the set cardinality.

A fixed-circuit representation can fail to preserve the locality of physical
operations. In a conventional quantum circuit,
each edge carries a qubit, and each vertex represents an operation that
maps the state of its input qubits to a state of its output qubits. To
represent feedback, one can add edges that carry classical bits and vertices
that process them. These bits can carry measurement outcomes that control
later operations, allowing a classical--quantum circuit to describe general
adaptive computations on a fixed network. The difficulty arises when
feedback changes which qubits interact in a given time step. To represent
all the possible choices within that step, the network may have to group
many elementary operations into a single vertex.

We now give two examples of this difficulty. The first is a toy circuit in which a measurement
outcome determines which pairs of qubits receive CNOT gates
(Fig.~\ref{fig:intro-ring-routing}). Consider
\(2N\) qubits on a ring, labeled \(0,\ldots,2N-1\), with \(N\geq 2\).
We measure a separate qubit in the computational basis and denote the
outcome by \(\mu=\pm1\). In the next time step, we apply a CNOT from each
even-labeled qubit \(2j\) to its neighbor \((2j+\mu)\bmod 2N\).
The feedback thus changes the interaction pattern across all \(2N\) data
qubits. The two possible CNOT matchings together form the entire ring,
so a fixed circuit that represents both patterns in one time step must
group the \(N\) CNOTs into a single operation on all \(2N\) qubits.

\begin{figure}[!htbp]
  \centering
  \includegraphics[width=\linewidth]{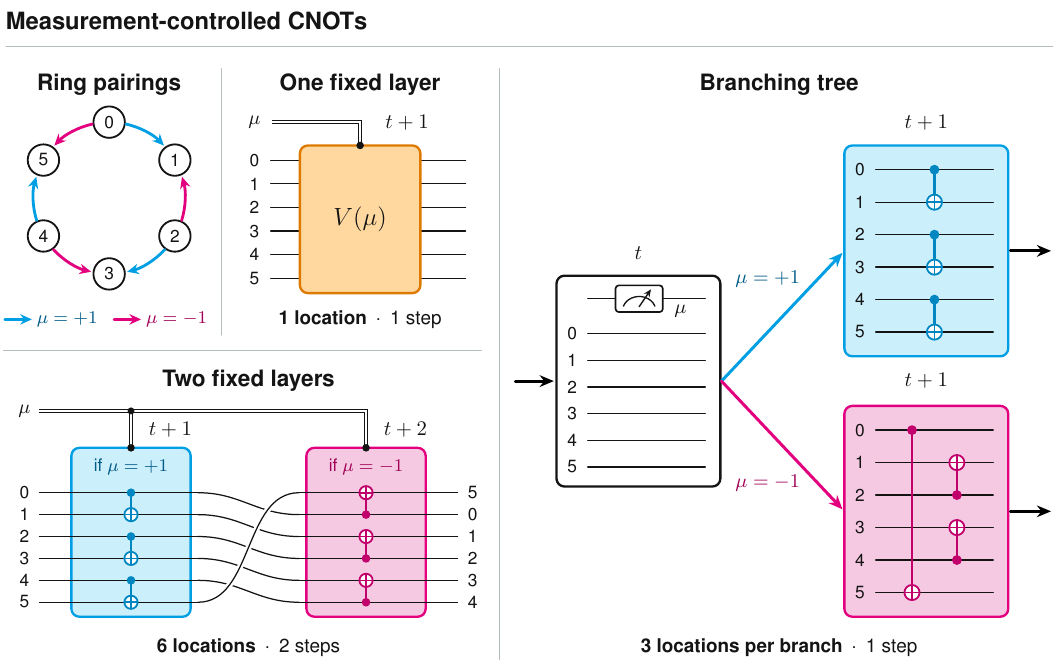}
  \caption{\label{fig:intro-ring-routing}Measurement-controlled CNOTs on a six-qubit ring.
The arrows on the ring point from control to target. The outcome \(\mu\) at time \(t\)
selects one of two matchings. Since their union connects all six qubits, a single
fixed layer represents the three selected CNOTs as one six-qubit operation \(V(\mu)\).
Two fixed layers preserve two-qubit locality at the cost of an extra step, with the
inactive layer implementing the identity. In the branching tree, each branch executes
three CNOTs in parallel at \(t+1\). The location counts refer to the six data
qubits after the measurement.}
\end{figure}

The second example is multilevel magic-state distillation, in which outputs
from successful lower-level circuits serve as inputs to higher-level
circuits~\cite{BK05,Litinski2019}. The controller uses the acceptance
flags to decide which lower-level outputs to send to each higher-level
circuit (Fig.~\ref{fig:intro-routing}). This can change the pattern of
qubit interaction during delivery and again require a vertex spanning
multiple qubits in a fixed circuit.

A fixed circuit can preserve the locality of the elementary operations
by adding gate layers, which, however, change the timing of the operations.
In the toy example,
we can assign the two CNOT patterns to separate layers and use the
measurement outcome to determine which layer applies its gates \mbox{(Fig.~\ref{fig:intro-ring-routing})}. The CNOTs
retain their two-qubit supports, while the fixed circuit allocates two
time steps to an operation that takes one in the adaptive circuit.
The toy circuit has just two possible interaction patterns. When many
patterns are possible, assigning each pattern its own layer can substantially
increase the depth of the fixed circuit.

To preserve both locality and timing, we represent an
adaptive quantum circuit on a branching tree. Each
vertex on the tree carries a time label and represents a possible history of
measurement outcomes up to that time, as in the many-worlds picture.
At each internal vertex, we specify the layer of quantum operations
performed given that history. The outgoing edges correspond to the
possible outcomes of that layer. The tree thus preserves the timing
and qubit supports of the elementary operations even when feedback
changes the qubit interaction pattern.
We call a circuit represented in this way a
\emph{dynamic circuit}.

In Fig.~\ref{fig:intro-ring-routing}, the branching tree keeps the three
CNOTs at distinct two-qubit locations in the same time step, while a single
vertex \(V(\mu)\) acts on all six data qubits in the single-layer fixed circuit.
For the routing example in Fig.~\ref{fig:intro-routing}, each branch needs only
to represent the transfers selected by its acceptance record.

\begin{figure}[!htbp]
  \centering
  \includegraphics[width=\linewidth]{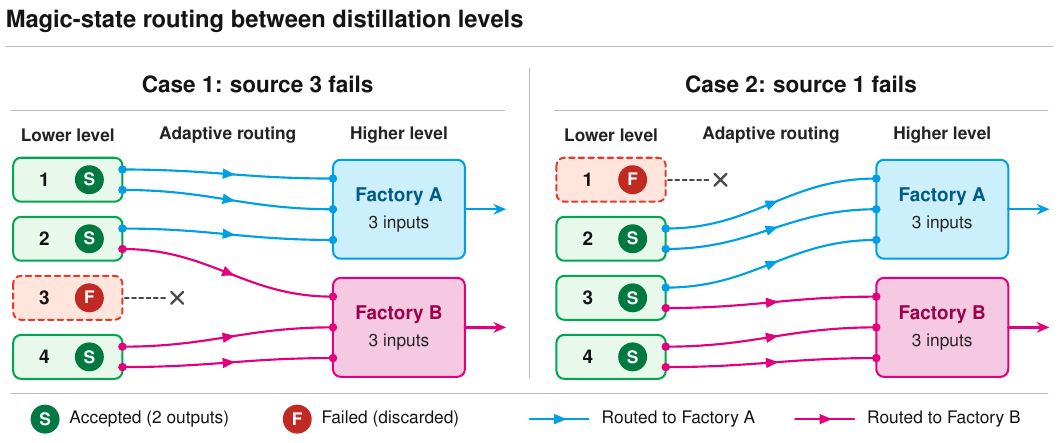}
  \caption{\label{fig:intro-routing}Magic-state routing between distillation levels.
For this schematic example, we assume that each distillation attempt
takes three input copies and, if successful, yields two distilled copies.
Successful sources are marked S, and the outputs of failed sources (F) are discarded.
On the left,
source~3 fails and source~2 sends one state to each factory. On the right,
source~1 fails and source~2 sends both states to Factory~A.}
\end{figure}

In the branching-tree representation, we assign faults to
\emph{branch locations}. A branch location is an
elementary operation at a particular vertex of the tree.
This choice allows us to formulate a local stochastic noise model directly
at the level of elementary operations.
In the classical--quantum circuit formalism of Ref.~\cite[Sec.~3.2]{HNP25},
a location is a network vertex that can span many qubits when it
represents a group of elementary gates, as in the toy example.

\paragraph*{\textbf{\textup{Adversarial model with measurement-dependent
fault distribution.}}}
A gate applied at the same time and on the same qubits can experience
different errors depending on earlier measurement outcomes.
An adversarial local stochastic noise model typically treats the distribution of faulty
locations and the operations applied there separately.
The model samples a set of faulty locations, called the
fault path or \emph{fault support},
from the distribution. The adversary can replace the intended operations at faulty locations
with arbitrary operations. These replacements
can depend on the measurement record.
In our branching-tree model, the fault support encountered during execution
can also depend on earlier measurement outcomes. The global fault support is sampled for the
whole tree before execution. The measurement record then determines which branch
locations the circuit visits and hence which part of the fault support it
encounters.

To compare our model with the conventional local stochastic noise model on
a fixed circuit, let \(B\) be the set of possible histories after \(m\) binary
measurements, with \(|B| = 2^m\). Suppose the circuit applies a gate \(G\) to
the same qubits in the next time step whenever the history belongs to
\(B_G\subseteq B\). The tree then contains \(|B_G|\) branch locations for
\(G\), one for each history in \(B_G\). In our model, for a given fault
assignment, some of these branch locations may be faulty while others are
fault-free. In comparison, a fixed circuit represents the \(|B_G|\) copies of \(G\) by a
single location. In the conventional local stochastic noise model, that
location is either faulty or fault-free in a given fault
assignment~\cite[Sec.~5.2]{HNP25}. In the branching-tree picture, this means
that the \(|B_G|\) copies of \(G\) are either all faulty or all fault-free.
Fig.~\ref{fig:intro-noise} compares the two models for a gate
schedule that is the same across all histories.

\begin{figure}[!htbp]
  \centering
  \includegraphics[width=\linewidth]{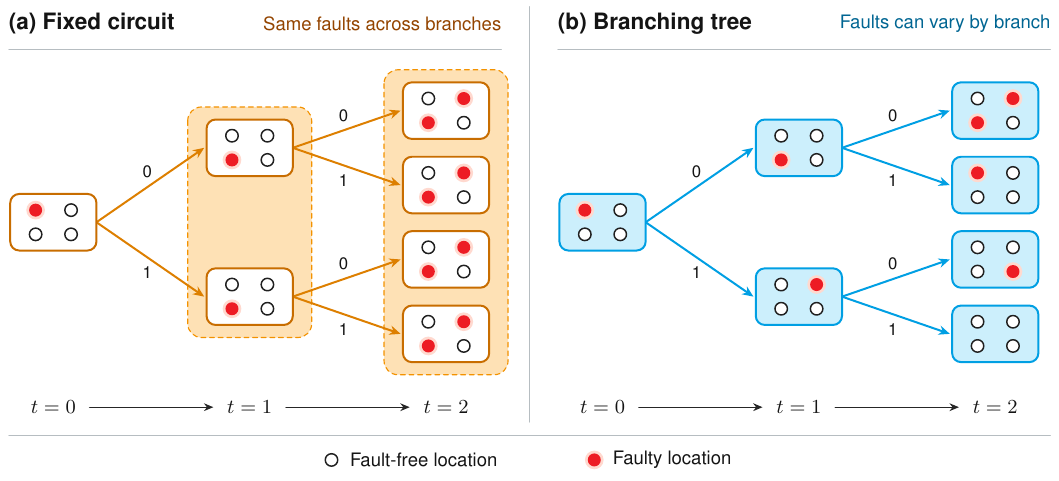}
  \caption{\label{fig:intro-noise}Fault assignments across measurement histories.
Each column represents one time step. In both examples, the same four gates
act on the same qubits across histories at that step. Red dots mark faults. (a) In a fixed circuit, all copies of a given
location share its fault status across histories. (b) In the branching
tree, these copies are distinct branch locations and may differ in fault status.}
\end{figure}

The adversary can replace the intended operations
and thereby influence the outcomes of faulty measurements. Because these
outcomes determine which branch locations the circuit encounters next,
the adversary can try to steer the computation towards a branch where
faults are more likely to cause a logical error. Advance knowledge of
the full fault assignment would let the adversary look for branches on
which damaging faults are present. Correlations offer another way to identify
such branches. The faults revealed so far may indicate where damaging faults
are more likely to occur later.

We impose two constraints to limit this effect. First, we require \emph{causal access}. The adversary learns
which locations are faulty only when the computation reaches the corresponding
time step on the realized branch.
The physical motivation is that the microscopic initial state of the
entire system, including the qubits and all other physical degrees of freedom,
determines the distribution of later faults. The adversary has only partial
access to that state.
Second, we require \emph{conditioning stability}. Conditional on any previously revealed fault pattern,
future faults must still obey the same local stochastic bound. The conditional probability
that a specified set of future locations is entirely faulty has an upper bound that decreases
exponentially with the size of the set.
Note that correlations allowed by an ordinary local stochastic distribution can make future faults certain
once earlier faults are revealed.
Thus, causal access restricts what the adversary can observe directly, while conditioning stability
limits what those observations can imply about future faults.
Together, these constraints let us bound logical error probabilities during adaptive execution
and, combined with the gadget and compilation conditions, establish a positive physical fault threshold.

\paragraph*{\textbf{\textup{Fault-tolerant simulation of dynamic circuits.}}}
Based on the branching-tree representation, we formulate gadgets as
dynamic circuits and compose them to simulate dynamic logical circuits. We
develop tools to bound logical error probabilities for individual gadgets
and failure probabilities for magic-state distillation factories, and to
control the total variation distance between the simulated and ideal
classical output distributions. Our treatment of gadgets accommodates gauge
qubits and provides separate guarantees for non-fault-tolerant state
preparation, one for correct encoding and one for correctness of the logical state.

Faults can affect both the correctness of a branch and the probability that
the computation reaches it. In a fixed-circuit noise model, the same assignment
of faulty locations applies to every measurement history. One way to certify
correctness is to show that those faults are correctable on every branch.
In the noise model defined on a branching tree, however, a given assignment
can yield a correctable
fault pattern on one branch and an uncorrectable pattern on another. Note
that the number of branches can grow exponentially with the number of measurements.
The probability that any branch has an uncorrectable pattern can therefore
substantially exceed the probability of encountering one during circuit
execution, and we bound the latter. Therefore, our analysis must account
for both the faults on the realized branch
and the way faults change the probabilities of the measurement outcomes that
select it. We find that we can bound deviations from the ideal logical
outcome distribution when the ideal logical instrument's effect operators are
linearly independent. A constant determined by the trace norms of their dual operators
relates the probability of gadget failure to the error in the outcome
distribution.

Finally, we apply these tools to qLDPC codes.
We give a common analysis of
gadgets based on repeated syndrome extraction, covering error correction,
transversal state preparation, code surgery for homological
measurements~\mbox{\cite{IdeHomological,Zhang2025Injection,ZhangLiParallel,XuParallel,CowtanParallel,CohenSurgery22,XuArrays24,CowtanBurton24,CrossSurgery24,WilliamsonGauging,Horsman12}},
and magic-state injection into surface
codes through stabilizer measurements~\cite{Li_2015,Zhang2026Accelerating}.
Under the stated code and circuit assumptions, we establish positive
physical fault thresholds for the fault-tolerant gadget families in our noise
model with measurement-dependent fault distributions. Below these thresholds,
the bound on each gadget's conditional failure probability decreases
exponentially with code distance. For magic-state injection, the
encoding-failure bound also decreases exponentially with distance, and
the bound on logical state error is linear in the physical error rate.
These guarantees for individual gadgets can then be used in our
composition analysis to bound deviations in the full simulation of a dynamic circuit.

{Together, the circuit representation, noise model, and composition
guarantees provide a framework for analyzing the accuracy of complete
adaptive computations.}}

\begingroup
\subsection[Relation to prior work]{Relation to prior work}
\label{subsec:relation-to-prior-work}

Our analysis builds on decoder-based level reduction~\cite{AGP06} and the
weight-enumerator approach~\cite{Nguyen,NP25full}. Related decoder-based rules for
quantum inputs and outputs are developed in Ref.~\cite{CFG24}. In the composable framework of He,
Nguyen, and Pattison~\cite{HNP25}, code types describe the encoded interfaces of gadgets, and
bad-support families specify the fault patterns excluded from their guarantees. Decoupling
identities isolate the logical action from residual errors. These tools separate
deterministic gadget verification from probabilistic fault counting. The framework already
accommodates classical control and adversarial faults with retained quantum memory. We extend
the code types to include gauge registers~\cite{KribsLaflammePoulin05,Poulin05} and represent adaptive physical circuits as
branching trees. As feedback changes which qubits interact, the tree retains the elementary
gate locations for each measurement history. Under the measurement-dependent noise model
introduced above, we bound gadget failure probabilities along the realized branch.

For qLDPC codes, our analysis of error supports draws on connected-error and minimum-weight
decoding arguments~\cite{Got14,KP13}. Our gadget library incorporates existing homological
code-surgery constructions~\cite{IdeHomological,Zhang2025Injection,ZhangLiParallel,XuParallel,CowtanParallel,CohenSurgery22,XuArrays24,CowtanBurton24,CrossSurgery24,WilliamsonGauging,Horsman12}
and surface-code injection patterns~\cite{Li_2015,Zhang2026Accelerating}. We specify their
interfaces, decoders, and bad-support families so that these gadgets can be composed in
adaptive simulations.

Our distillation analysis uses the 15-to-1 protocol~\cite{BK05} and the input-error support
criteria and multilevel CCZ construction~\cite{NP25full}. We
distinguish protection of the encoding from the logical accuracy of the prepared states. For
finite factories, we account for both incorrect accepted outputs and resource shortages.
Theorem~\ref{thm:magic-classical-simulation-correctness} combines the factory and gadget
bounds to control the total variation distance between the actual and ideal classical output
distributions without conditioning on factory acceptance.

\subsection[Reader's guide]{Reader's guide}
\label{subsec:readers-guide}

Sections~\ref{sec:noisy-quantum-computer}--\ref{sec:generalised-quantum-gates-and-circuits}
set up the circuit and noise models. On a first reading, focus on how adaptive circuits are
represented as trees of measurement histories (Secs.~\ref{subsec:dynamic-circuits} and
\ref{subsec:edge-and-path-maps}) and on the noise assumptions
(Sec.~\ref{subsec:local-stochastic-adversarial-noise}). You can skim the physical model of
gates and measurement apparatuses (Sec.~\ref{sec:noisy-quantum-computer}), the noisy
evolution maps (Secs.~\ref{subsec:noisy-path-maps-fixed-global-fault-support} and
\ref{subsec:pauli-fault-expansion}), and the treatment of circuits that add or remove qubits
(Sec.~\ref{sec:generalised-quantum-gates-and-circuits}).

Sections~\ref{sec:fault-tolerance-of-dynamic-circuits}--\ref{sec:simulation-of-dynamic-circuits}
define fault-tolerant gadgets and show how to assemble them into an adaptive simulation.
Start with the encoded interfaces and gadget guarantees in Secs.~\ref{subsec:code-types} and
\ref{subsec:fault-tolerant-gadgets}. The proofs separating logical actions from residual
errors (Sec.~\ref{subsec:decoupling-of-gadget-errors}) and the detailed assembly rules
(Secs.~\ref{sec:composition-of-gadgets} and \ref{sec:simulation-of-dynamic-circuits}) can
wait until a second reading.

Sections~\ref{sec:logical-error-model} and
\ref{sec:magic-distillation-and-classical-simulation} derive logical error bounds and analyze
finite magic-state factories. For the final output guarantee, start with
Theorem~\ref{thm:magic-classical-simulation-correctness} in
Sec.~\ref{subsec:magic-correctness-of-simulation}.
Sections~\ref{subsec:logical-error-probabilities} and
\ref{subsec:correctness-of-logical-outcome-distributions} show how bounds on gadget failures
translate into bounds on logical outcome distributions.

Section~\ref{sec:qldpc-codes-primitive-gadgets} applies the framework to qLDPC codes.
For transversal gates and transversal measurements, see Secs.~\ref{subsec:transversal-gates}
and~\ref{subsec:transversal-measurements}, respectively.
Section~\ref{subsec:repeated-syndrome-extraction} analyzes the repeated syndrome extraction used in
error correction (Sec.~\ref{subsec:error-correction-gadgets}), transversal state preparation
(Sec.~\ref{subsec:transversal-state-preparation}), code surgery (Sec.~\ref{subsec:code-surgery}),
and surface-code magic-state injection (Sec.~\ref{subsec:surface-code-magic-state-injection}).
The counting proofs in Sec.~\ref{subsec:repeated-syndrome-extraction} can be skipped on a first reading
and revisited as worked examples when analyzing new gadgets.

\subsection[Using the framework]{Using the framework}
\label{subsec:using-the-framework}

To analyze a new adaptive fault-tolerant protocol, proceed in four steps.

\begin{enumerate}

\item \textbf{Verify deterministic gadget guarantees
(Secs.~\ref{sec:fault-tolerance-of-dynamic-circuits} and
\ref{sec:qldpc-codes-primitive-gadgets}).} Specify each gadget's target logical operation,
adaptive schedule, encoded interfaces, and admissible input errors. Reuse the gadgets of
Sec.~\ref{sec:qldpc-codes-primitive-gadgets} when their hypotheses and interfaces match. For
a new gadget, list its bad supports---the sets of locations whose simultaneous failure falls
outside the guarantee. On every complete path whose faults avoid these sets, verify the
guarantee in Sec.~\ref{subsec:fault-tolerant-gadgets} for the logical instrument component
selected by the physical record. For noisy state preparation, check the primary condition
protecting the encoding and the supplementary conditions for logical accuracy separately.

\item \textbf{Assemble the adaptive simulation (Secs.~\ref{sec:composition-of-gadgets},
\ref{sec:simulation-of-dynamic-circuits}, and \ref{subsec:intermediate-compiled-circuits}).}
Match encoded interfaces across layers and synchronize parallel gadgets. Specify how physical
measurement records determine logical outcomes and how terminal records determine the
classical output. Replace ideal magic-state supplies with finite distillation factories where
needed. Check the library compatibility conditions of
Sec.~\ref{sec:simulation-of-dynamic-circuits} to ensure that the simulation tree is well
defined.

\item \textbf{Establish conditional error bounds
(Secs.~\ref{subsec:local-stochastic-adversarial-noise} and \ref{sec:logical-error-model}).}
Verify the statistical and causal assumptions in
Sec.~\ref{subsec:local-stochastic-adversarial-noise}. Check that the path correspondences
allow bad supports to be counted on a single reference path. Use the weighted sums in
Sec.~\ref{subsec:logical-error-probabilities} to bound conditional gadget failure
probabilities. For distinct noisy state-preparation gadgets in the same layer, also bound the
conditional probability of simultaneous failure. For each gadget, count violations of either
the primary condition or the relevant supplementary condition for logical accuracy. For each
computation layer, check the input and instrument conditions of
Sec.~\ref{subsec:correctness-of-logical-outcome-distributions}, including linear independence
of the ideal effect operators. Bound the total variation distance between the noisy logical
outcome distribution and the ideal one evaluated on the layer's actual decoded logical input.

\item \textbf{Combine the error budgets
(Sec.~\ref{sec:magic-distillation-and-classical-simulation}).} Assign each computation layer
an error budget using the joint bound on outcome deviations and layer failure in
Sec.~\ref{subsec:magic-correctness-of-simulation}. Assign each finite factory a budget
accounting for both incorrect accepted outputs and resource shortages
(Sec.~\ref{subsec:magic-state-distillation}). Once the hypotheses of
Theorem~\ref{thm:magic-classical-simulation-correctness} hold, sum the computation-layer and
factory budgets along each complete path of the compiled logical circuit with ideal magic
states. The largest sum bounds the total variation distance between the actual and ideal
classical output distributions without conditioning on factory acceptance.

\end{enumerate}

\par\endgroup

\section{Noisy quantum computer}
\label{sec:noisy-quantum-computer}

{This section introduces the physical systems and operations used to
describe noisy quantum circuits.
We begin with the intended action of each gate, represented by a
finite-outcome quantum instrument, and its realization through a unitary
interaction with an auxiliary apparatus followed by a pointer
measurement~\cite{Ozawa2001,BuschEtAl2016}.
We then model deviations from these ideal realizations through
interactions with a quantum environment, as in system--bath approaches
to fault tolerance~\cite{TerhalBurkard2005,AGP06,AKP06}.
For a parallel layer, we specify the noisy realization conditional on
a prescribed set of faulty locations: a joint unitary acts on their
qubit and apparatus supports together with the environment, while the
remaining locations implement their ideal realizations.}

We use \(\mathcal L(\mathcal H)\), \(\operatorname{Pos}(\mathcal H)\),
and \(\mathsf D(\mathcal H)\) for the operator space, positive cone,
and set of density operators on the finite-dimensional
\(\mathcal H\), respectively. A state is normalized unless
explicitly described as unnormalized.

\subsection{The physical system}
\label{subsec:physical-system}

\begin{figure}[tbp]
  \centering
  \includegraphics[width=\linewidth,height=0.67\textheight,keepaspectratio]{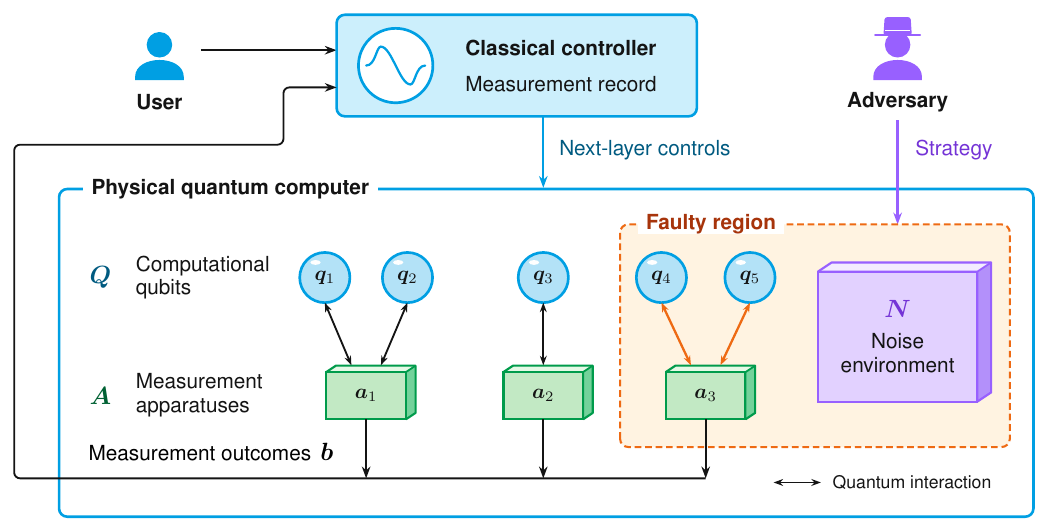}
  \caption{Physical systems and classical control.
The physical quantum computer comprises computational qubits $Q$, measurement
apparatuses $A$, and a retained noise environment $N$. The classical controller
records the outcomes $\boldsymbol b$ and uses them to select the next layer.
The shaded region shows the systems on which the adversary may act jointly
under Definition~\ref{def:noise-adversarial-local-stochastic}.}\label{fig:revised-physical-computer}
\end{figure}

We separate the physical qubits, the apparatuses used to implement
physical gates, and the environment that carries noise
(Fig.~\ref{fig:revised-physical-computer}). This partition determines
which systems a physical gate can act on and which systems remain available to
correlate later operations. We also specify where classical records are
stored and fix notation for extending local operators and maps to larger
systems.

\begin{definition}[Noisy quantum computer]
\label{def:noisy-quantum-computer}
A \emph{noisy quantum computer} is a tuple
\begin{equation}
    \mathtt{NQC}
    =
    \left(
        \{\mathcal{H}_{q}\}_{q\in Q},
        \{\mathcal{H}_{a}\}_{a\in A},
        \mathcal{H}_{N}
    \right),
    \label{eq:noisy-quantum-computer-tuple}
\end{equation}
where:
\begin{enumerate}
    \item \(Q\) is a finite set of physical-qubit labels, and \(\mathcal{H}_{q} \cong \mathbb{C}^{2}\) is the Hilbert space of qubit
    \(q\in Q\);

    \item \(A\) labels the apparatus systems used in the computation,
    and \(\mathcal{H}_{a}\) is the finite-dimensional Hilbert space of apparatus
    \(a\in A\);

    \item \(\mathcal{H}_{N}\) is the finite-dimensional Hilbert space of the noise
    environment.
\end{enumerate}
The qubit, apparatus, and environment labels are disjoint. Only finitely
many apparatus systems participate in any finite circuit; in the tensor
products below, \(A\) denotes this finite collection.
The Hilbert space of the physical qubits is
\begin{equation}
    \mathcal{H}_{Q}
    =
    \bigotimes_{q\in Q}
    \mathcal{H}_{q}.
    \label{eq:data-qubit-hilbert-space}
\end{equation}
The Hilbert space of the apparatuses is
\begin{equation}
    \mathcal{H}_{A}
    =
    \bigotimes_{a\in A}
    \mathcal{H}_{a}.
    \label{eq:apparatus-hilbert-space}
\end{equation}
The Hilbert space of the noisy quantum computer is
\begin{equation}
    \mathcal{H}_{\mathrm{comp}}
    =
    \mathcal{H}_{Q}
    \otimes
    \mathcal{H}_{A}
    \otimes
    \mathcal{H}_{N}.
    \label{eq:computer-hilbert-space}
\end{equation}
Fix an ordering of the subsystem labels. All tensor products follow
this ordering, with the corresponding permutation maps understood when
the factors are displayed in a different order.
\end{definition}

For any finite set \(S\) of subsystem labels, write
\(\mathcal H_S=\bigotimes_{s\in S}\mathcal H_s\), with
\(\mathcal H_{\varnothing}=\mathbb C\). We denote the identity
operator on \(\mathcal H_S\) by \(\mathbb I_S\) and the identity
map on its operator space by \(\operatorname{id}_S\).

The factor \(\mathcal{H}_{A}\) contains the quantum degrees of freedom used to implement gates that are not, in their physical realization, unitary gates on the qubits alone. In particular, qubit initialization and measurement will be represented by unitary interactions between the qubits and suitable apparatus systems. Each apparatus is understood to be only the quantum subsystem directly coupled to the qubits. For example, in a superconducting-qubit architecture, an apparatus may include the relevant electromagnetic modes of a readout resonator coupled to the qubits. It does not include the external classical devices that generate control pulses, analyze signals, or store measurement outcomes.

The factor \(\mathcal{H}_{N}\) contains the degrees of freedom responsible for unwanted deviations from the intended time evolution. The environment may retain quantum information and mediate spatial and temporal correlations between different gates.

Let \(\mathcal{H}_{\mathrm{out}}\) denote the Hilbert space of the subsystem outside the noisy quantum computer.  This subsystem contains the user, the classical processor and its memory of measurement outcomes, the adversary, the classical devices used to control the computer, and all other degrees of freedom not included in \(\mathcal{H}_{\mathrm{comp}}\). The Hilbert space of the complete universe is
\begin{equation}
    \mathcal{H}_{\mathrm{univ}}
    =
    \mathcal{H}_{\mathrm{out}}
    \otimes
    \mathcal{H}_{\mathrm{comp}}.
    \label{eq:universal-hilbert-space}
\end{equation}

A microscopic description may treat the universe as a closed system
with a time-independent Hamiltonian. In that description, interactions
with external controls produce the effective time dependence of a gate.
For example, a laser pulse can drive an atomic qubit even when the
underlying matter--field Hamiltonian is time independent. Such control
systems belong to \(\mathcal H_{\mathrm{out}}\), whereas
\(\mathcal H_A\) contains the quantum apparatus systems retained
explicitly in a gate realization.

Our circuit model uses effective time-dependent unitary interactions
on the noisy quantum computer, with the controls chosen from the
available classical record. A Hamiltonian generating these interactions
may depend on that record and on the adversarial choices permitted by
the noise model. This effective description is a modeling assumption;
it does not follow solely from the tensor-product partition of the
universe. The following subsections specify the ideal and noisy gate
realizations directly, without requiring a particular Hamiltonian.

\begin{remark}[External classical records]
\label{rem:external-classical-records}
Measurement outcomes are stored in the outside subsystem
\(\mathcal{H}_{\mathrm{out}}\). Equivalently, one may include
classical-record registers in \(\mathcal{H}_{\mathrm{comp}}\).
Moving the record inside the computer preserves the operational
description if its storage and access obey the same assumptions.
We keep the classical record outside the computer.
\end{remark}

\begin{definition}[Extension notation]
\label{def:operator-superoperator-extension}
Let \(S\) be a finite set of subsystem labels and \(S'\subseteq S\). For an
operator \(M\in\mathcal{L}(\mathcal{H}_{S'})\), we denote by
\((M)_S\) its extension to \(\mathcal{H}_S\), defined by
\begin{equation}
    (M)_S
    :=
    M\otimes \mathbb{I}_{S\setminus S'}.
\end{equation}
Similarly, for a superoperator
\(\mathcal{M}:\mathcal{L}(\mathcal{H}_{S'})
\to\mathcal{L}(\mathcal{H}_{S'})\), we denote by
\((\mathcal{M})_S\) its extension to
\(\mathcal{L}(\mathcal{H}_S)\), defined by
\begin{equation}
    (\mathcal{M})_S
    :=
    \mathcal{M}
    \otimes
    \operatorname{id}_{S\setminus S'},
\end{equation}
where \(\operatorname{id}_{S\setminus S'}\) is the identity
superoperator on
\(\mathcal{L}(\mathcal{H}_{S\setminus S'})\).
Whenever necessary, swap maps are implicitly applied so that the
tensor-product factors are restored to the fixed ordering associated
with \(S\).
\end{definition}

\subsection{Physical gates}
\label{subsec:gates}

A physical gate specifies both the probabilities of its classical outcomes and
the corresponding quantum outputs. We describe these together by a
quantum instrument, so that unitary operations, initialization, and
measurement fit the same circuit formalism. The qubit support identifies
where a physical gate acts; apparatuses enter only when we choose its
realization.

\begin{definition}[Physical gates (instrument data: \cite{Ozawa2001})]
\label{def:gate}
A \emph{physical gate} is a quantum instrument on a specified qubit support with finitely many outcomes, recorded as the tuple
\begin{equation}
    \mathtt{M}
    =
    \left(
        Q_{\mathtt{M}},
        B_{\mathtt{M}},
        \left\{
            \mathcal{M}_{\mathtt{M},b}
            \mathrel{:}
            b\in B_{\mathtt{M}}
        \right\}
    \right),
    \label{eq:gate-tuple}
\end{equation}
where:
\begin{enumerate}
    \item \(Q_{\mathtt M}\subseteq Q\) is the \emph{qubit support}
    of the gate, with Hilbert space \(\mathcal H_{Q_{\mathtt M}}\);

    \item \(B_{\mathtt{M}}\) is a finite, nonempty outcome set;

    \item for every \(b\in B_{\mathtt{M}}\),
    \begin{equation}
        \mathcal{M}_{\mathtt{M},b}
        :
        \mathcal{L}
        \left(
            \mathcal H_{Q_{\mathtt M}}
        \right)
        \longrightarrow
        \mathcal{L}
        \left(
            \mathcal H_{Q_{\mathtt M}}
        \right)
    \end{equation}
    is a completely positive, trace-nonincreasing linear map, and
    \begin{equation}
        \sum_{b\in B_{\mathtt{M}}}
        \mathcal{M}_{\mathtt{M},b}
        \label{eq:gate-instrument-normalization}
    \end{equation}
    is trace preserving.
\end{enumerate}

For a gate with a single outcome, we use the \emph{trivial} outcome set
\begin{equation}
    B_{\mathtt{M}}
    =
    \{*\}.
\end{equation}

\end{definition}

For an input state \(\rho\in\mathsf D(\mathcal H_{Q_{\mathtt M}})\),
the probability of outcome
\(b\in B_{\mathtt{M}}\) is
\begin{equation}
    p_{\mathtt{M}}(b\mid\rho)
    =
    \operatorname{Tr}
    \left[
        \mathcal{M}_{\mathtt{M},b}(\rho)
    \right].
    \label{eq:gate-outcome-probability}
\end{equation}
If \(p_{\mathtt{M}}(b\mid\rho)>0\), the normalized conditional output
state is
\begin{equation}
    \frac{
        \mathcal{M}_{\mathtt{M},b}(\rho)
    }{
        p_{\mathtt{M}}(b\mid\rho)
    }.
    \label{eq:gate-normalized-output}
\end{equation}
If \(p_{\mathtt{M}}(b\mid\rho)=0\), the unnormalized branch output
\(\mathcal M_{\mathtt M,b}(\rho)\) is the zero operator, but no
normalized conditional output state is assigned.

The unnormalized maps remain linear in the input, which allows us to
compose physical gates along a circuit branch before normalizing its output.
The next subsection realizes these maps through interactions with
apparatus systems.

\subsection{Ideal realizations of physical gates}
\label{subsec:ideal-realizations-of-physical-gates}

To specify where faults can occur, we resolve a physical gate into an
apparatus ready state, a joint unitary, and a pointer measurement.
The qubit support \(Q_{\mathtt M}\) is already part of the
physical-gate tuple. An ideal realization adds apparatus data and must
reproduce every branch of that gate's instrument for every input. The examples below show how this requirement
covers unitary gates, qubit initialization, and computational-basis
measurement.

\begin{definition}[Ideal realization of a physical gate \cite{Ozawa2001}]
\label{def:ideal-realization}
Let \(\mathtt{M}\) be a physical gate,
as defined in Definition~\ref{def:gate}.
An \emph{ideal realization} of \(\mathtt M\) consists of data
\(\overline{\mathtt M}\) of the form
\begin{equation}
    \overline{\mathtt{M}}
    =
    \left(
        Q_{\mathtt{M}},
        A_{\mathtt{M}},
        \rho_{\mathtt{M}},
        U_{\mathtt{M}},
        \Pi_{\mathtt{M}}
    \right),
    \label{eq:ideal-realization-tuple}
\end{equation}
where:
\begin{enumerate}
    \item \(Q_{\mathtt{M}}\) is the qubit support of the physical gate
    \(\mathtt{M}\);

    \item \(A_{\mathtt{M}}\subseteq A\) is the apparatus support;

    \item \(\rho_{\mathtt{M}}\in\mathsf D(\mathcal{H}_{A_{\mathtt{M}}})\) is the apparatus ready state;

    \item \(U_{\mathtt{M}}\) is a unitary operator on \(\mathcal{H}_{Q_{\mathtt{M}}}\otimes\mathcal{H}_{A_{\mathtt{M}}}\);

    \item
    \begin{equation}
        \Pi_{\mathtt{M}}
        =
        \left\{
            \Pi_{\mathtt{M},b}
            \mathrel{:}
            b\in B_{\mathtt{M}}
        \right\}
    \end{equation}
    is a projective measurement of the apparatus support, satisfying
    \begin{equation}
        \Pi_{\mathtt{M},b}
        \Pi_{\mathtt{M},b'}
        =
        \delta_{b,b'}
        \Pi_{\mathtt{M},b},
        \qquad
        \sum_{b\in B_{\mathtt{M}}}
        \Pi_{\mathtt{M},b}
        =
        \mathbb{I}_{A_{\mathtt{M}}}.
        \label{eq:ideal-pointer-projectors}
    \end{equation}
\end{enumerate}

If
\begin{equation}
    A_{\mathtt{M}}
    =
    \varnothing,
\end{equation}
we use the convention
\begin{equation}
    \mathcal{H}_{A_{\mathtt{M}}}
    =
    \mathbb{C},
    \qquad
    \rho_{\mathtt{M}}
    =
    1,
    \qquad
    \mathbb{I}_{A_{\mathtt{M}}}
    =
    1.
\end{equation}

These data must reproduce the target instrument: for every input
\(\rho\in\mathsf D(\mathcal H_{Q_{\mathtt M}})\) and every
\(b\in B_{\mathtt M}\),
\begin{equation}
    \mathcal{M}_{\mathtt{M},b}(\rho)
    =
    \Tr_{A_{\mathtt{M}}}
    \Bigl[
        \left(
            \mathbb{I}_{Q_{\mathtt{M}}}
            \otimes
            \Pi_{\mathtt{M},b}
        \right)
        U_{\mathtt{M}}
        \left(
            \rho
            \otimes
            \rho_{\mathtt{M}}
        \right)
        U_{\mathtt{M}}^{\dagger}
        \left(
            \mathbb{I}_{Q_{\mathtt{M}}}
            \otimes
            \Pi_{\mathtt{M},b}
        \right)
    \Bigr]
    .
    \label{eq:ideal-realization-instrument}
\end{equation}
Operationally, the ideal realization prepares the apparatus independently
of the input in the ready state \(\rho_{\mathtt{M}}\), applies
\(U_{\mathtt{M}}\), measures the apparatus pointer according
to \(\Pi_{\mathtt{M}}\), and then discards the apparatus
support.
\end{definition}

\begin{example}[Unitary gate]
\label{ex:ideal-unitary-gate}
Let \(R\subseteq Q\) and let \(G\) be a unitary operator on \(\mathcal H_R\).  It is
realized by the following data:
\begin{equation}
    Q_{\mathtt{M}}=R,
    \qquad
    U_{\mathtt{M}}
    =
    G\otimes G_{A},
    \qquad
    \Pi_{\mathtt{M}}
    =
    \left\{
        \mathbb{I}_{A_{\mathtt{M}}}
    \right\},
\end{equation}
where \(A_{\mathtt{M}}\) may be empty, \(\rho_{\mathtt{M}}\) is arbitrary,
and \(G_{A}\) is an arbitrary unitary on
\(\mathcal{H}_{A_{\mathtt{M}}}\).  The realized gate is
\begin{equation}
    \mathcal{M}_{\mathtt{M},*}(\rho)
    =
    G\rho G^{\dagger}.
    \label{eq:ideal-unitary-gate}
\end{equation}
\end{example}

\begin{example}[Qubit initialization]
\label{ex:ideal-qubit-initialization}
Consider initialization of a qubit \(q\in Q\) in the state
\(\ketbra{0}{0}\).  A unitary realization requires a nonempty apparatus
support.  Let \(a\in A\) be an apparatus qubit, and set
\begin{equation}
    Q_{\mathtt{M}}=\{q\},
    \qquad
    A_{\mathtt{M}}=\{a\},
    \qquad
    \rho_{\mathtt{M}}
    =
    \ketbra{0}{0}_{a}.
\end{equation}
Take
\begin{equation}
    U_{\mathtt{M}}
    =
    \operatorname{SWAP}_{q,a},
    \qquad
    \Pi_{\mathtt{M}}
    =
    \left\{
        \mathbb{I}_{a}
    \right\}.
\end{equation}
Then
\begin{align}
    \mathcal{M}_{\mathtt{M},*}(\rho)
    &=
    \Tr_{a}
    \left[
        \operatorname{SWAP}_{q,a}
        \left(
            \rho\otimes \ketbra{0}{0}_{a}
        \right)
        \operatorname{SWAP}_{q,a}^{\dagger}
    \right]
    =
    \Tr(\rho)\ketbra{0}{0}_{q}.
    \label{eq:ideal-initialization}
\end{align}
The trace factor makes this a linear map on operators. For a normalized
input state, it is the reset map
\(\rho\mapsto\ketbra{0}{0}\).  Initialization in another state, or
initialization of several qubits, is obtained by replacing
\(\ketbra{0}{0}_{a}\) with the desired ready state on an apparatus system
of the appropriate dimension.
\end{example}

\begin{example}[Qubit measurement]
\label{ex:ideal-qubit-measurement}
Consider measurement of a single qubit \(q\in Q\) in the computational
basis.  The target instrument has outcome set
\begin{equation}
    B_{\mathtt M}=\{0,1\},
\end{equation}
and projectors
\begin{equation}
    P_{b}
    =
    \ketbra{b}{b}_{q},
    \qquad
    b\in\{0,1\}.
\end{equation}
Thus
\begin{equation}
    P_{b}P_{b'}
    =
    \delta_{b,b'}P_{b},
    \qquad
    P_{0}+P_{1}
    =
    \mathbb{I}_{q}.
\end{equation}

We represent this measurement as an ideal realization with
\begin{equation}
    Q_{\mathtt{M}}=\{q\}.
\end{equation}
Let \(a\in A\) be an apparatus qubit with pointer states
\(\ket{0}_{a}\) and \(\ket{1}_{a}\), initialized in the ready state
\begin{equation}
    \rho_{\mathtt{M}}
    =
    \ketbra{0}{0}_{a}.
\end{equation}
Set
\begin{equation}
    A_{\mathtt{M}}=\{a\}.
\end{equation}
Choose the premeasurement unitary \(U_{\mathtt{M}}\) by
\begin{equation}
    U_{\mathtt{M}}
    \left(
        \ket{x}_{q}\otimes \ket{0}_{a}
    \right)
    =
    \ket{x}_{q}\otimes \ket{x}_{a},
    \qquad
    x\in\{0,1\},
    \label{eq:computational-basis-premeasurement}
\end{equation}
extended arbitrarily to a unitary on
\(\mathcal{H}_{q}\otimes\mathcal{H}_{a}\).  Equivalently, one may take
\(U_{\mathtt{M}}\) to be a controlled-NOT gate from the measured qubit
\(q\) to the apparatus qubit \(a\).  The apparatus pointer measurement is
\begin{equation}
    \Pi_{\mathtt{M},b}
    =
    \ketbra{b}{b}_{a},
    \qquad
    b\in\{0,1\}.
\end{equation}

Substituting these data into Eq.~\eqref{eq:ideal-realization-instrument},
we obtain the outcome-resolved map
\begin{equation}
    \mathcal{M}_{\mathtt{M},b}(\rho)
    =
    \ketbra{b}{b}_{q}
    \rho
    \ketbra{b}{b}_{q},
    \qquad
    b\in\{0,1\}.
    \label{eq:ideal-qubit-computational-basis-measurement}
\end{equation}
Hence the tuple realizes the computational-basis measurement instrument
on the qubit \(q\).
\end{example}

\begin{remark}
\label{rem:initialization-measurement-implementation}
Examples~\ref{ex:ideal-qubit-initialization}
and~\ref{ex:ideal-qubit-measurement} give explicit ideal realizations of
qubit initialization and measurement. They are not intended to
specify the actual microscopic hardware implementation of initialization
or measurement.
\end{remark}
\subsection{Noisy realizations of physical gates}
\label{subsec:noisy-realizations-of-physical-gates}

We now specify the noisy realization of one parallel layer for a fixed
set of faulty locations. Ideal locations retain their prescribed
realizations, while a joint unitary may couple the faulty qubits and
apparatuses to the noise environment. After the apparatuses are measured
and discarded, the branch maps retain the environment so that its
correlations can affect later layers. This construction specifies the
allowed evolution conditional on the fault set; it does not yet assign
probabilities to fault sets.

Let \(L\) be a finite set of gate locations and consider the physical gates
\begin{equation}
    \left\{
        \mathtt{M}_{\ell}
        \mathrel{:}
        \ell\in L
    \right\}
\end{equation}
that are applied in parallel. Their qubit supports
\(Q_{\mathtt M_\ell}\subseteq Q\) are specified by their gate tuples.
For each location \(\ell\in L\), fix an ideal realization
\begin{equation}
    \overline{\mathtt{M}}_{\ell}
    =
    \left(
        Q_{\mathtt{M}_{\ell}},
        A_{\mathtt{M}_{\ell}},
        \rho_{\mathtt{M}_{\ell}},
        U_{\mathtt{M}_{\ell}},
        \Pi_{\mathtt{M}_{\ell}}
    \right).
\end{equation}
We assume that distinct gates have disjoint qubit supports and disjoint
apparatus supports:
\begin{equation}
    Q_{\mathtt{M}_{\ell}}
    \cap
    Q_{\mathtt{M}_{\ell'}}
    =
    \varnothing,
    \qquad
    A_{\mathtt{M}_{\ell}}
    \cap
    A_{\mathtt{M}_{\ell'}}
    =
    \varnothing
    \qquad
    \text{whenever }
    \ell\neq\ell'.
    \label{eq:noisy-parallel-realization-disjoint-supports}
\end{equation}

Let
\begin{equation}
    F
    \subseteq
    L
    \label{eq:faulty-location-set}
\end{equation}
be the set of faulty locations.  The locations in \(L\setminus F\)
are assumed to be ideal.  Define
\begin{align}
    Q_F
    &:=
    \bigsqcup_{\ell\in F}
    Q_{\mathtt{M}_{\ell}},
    &
    A_F
    &:=
    \bigsqcup_{\ell\in F}
    A_{\mathtt{M}_{\ell}},
    \label{eq:faulty-joint-supports}
    \\
    Q_{L\setminus F}
    &:=
    \bigsqcup_{\ell\in L\setminus F}
    Q_{\mathtt{M}_{\ell}},
    &
    A_{L\setminus F}
    &:=
    \bigsqcup_{\ell\in L\setminus F}
    A_{\mathtt{M}_{\ell}}.
    \label{eq:ideal-joint-supports}
\end{align}
The joint qubit and apparatus supports of the complete parallel layer
are
\begin{equation}
    Q_L
    :=
    Q_F
    \sqcup
    Q_{L\setminus F},
    \qquad
    A_L
    :=
    A_F
    \sqcup
    A_{L\setminus F}.
    \label{eq:noisy-parallel-realization-joint-supports}
\end{equation}
The apparatuses are prepared independently of one another and of the
joint qubit--environment input, in the ready state
\begin{equation}
    \rho_L
    :=
    \bigotimes_{\ell\in L}
    \rho_{\mathtt{M}_{\ell}}
    \in
    \mathsf D
    \left(
        \mathcal{H}_{A_L}
    \right).
    \label{eq:noisy-parallel-realization-ready-state}
\end{equation}

At the ideal locations, the evolution is
\begin{equation}
    U_{L\setminus F}
    :=
    \bigotimes_{\ell\in L\setminus F}
    U_{\mathtt{M}_{\ell}},
    \label{eq:ideal-location-product-unitary}
\end{equation}
acting on
\begin{equation}
    \mathcal{H}_{Q_{L\setminus F}}
    \otimes
    \mathcal{H}_{A_{L\setminus F}}.
\end{equation}
At the faulty locations, the product of the corresponding ideal
unitaries is replaced by a single joint unitary
\begin{equation}
    V_F
    :
    \mathcal{H}_{Q_F}
    \otimes
    \mathcal{H}_{A_F}
    \otimes
    \mathcal{H}_{N}
    \longrightarrow
    \mathcal{H}_{Q_F}
    \otimes
    \mathcal{H}_{A_F}
    \otimes
    \mathcal{H}_{N},
    \label{eq:faulty-location-joint-unitary}
\end{equation}
where \(\mathcal{H}_{N}\) is the Hilbert space of the noise
environment.  The unitary \(V_F\) is not required to factor across the
locations in \(F\).  It may therefore describe correlated faults among
the faulty gates and correlations between those gates and the noise
environment.

The evolution of the complete parallel layer is
\begin{equation}
    V_L
    :=
    U_{L\setminus F}
    \otimes
    V_F,
    \label{eq:noisy-parallel-layer-unitary}
\end{equation}
which acts on
\begin{equation}
    \mathcal{H}_{Q_L}
    \otimes
    \mathcal{H}_{A_L}
    \otimes
    \mathcal{H}_{N}.
\end{equation}

Empty supports carry the scalar Hilbert space \(\mathbb C\), and
empty products of operators are identities. In particular, when
\(F=\varnothing\), \(V_F\) acts only on the environment and every
qubit gate is ideal.

The outcome set of the parallel layer is
\begin{equation}
    B_L
    :=
    \prod_{\ell\in L}
    B_{\mathtt{M}_{\ell}}.
    \label{eq:noisy-parallel-realization-outcome-set}
\end{equation}
For an outcome tuple
\begin{equation}
    \boldsymbol{b}
    =
    \left(
        b_{\ell}
    \right)_{\ell\in L}
    \in
    B_L,
\end{equation}
the joint apparatus projector is
\begin{equation}
    \Pi_{L,\boldsymbol{b}}
    :=
    \bigotimes_{\ell\in L}
    \Pi_{\mathtt{M}_{\ell},b_{\ell}}.
    \label{eq:noisy-parallel-realization-pointer-projector}
\end{equation}
The noisy branch map associated with the fault set \(F\) is
\begin{equation}
    \widetilde{\mathcal{M}}_{L,\boldsymbol{b}\mid F}
    :
    \mathcal{L}
    \left(
        \mathcal{H}_{Q_L}
        \otimes
        \mathcal{H}_{N}
    \right)
    \longrightarrow
    \mathcal{L}
    \left(
        \mathcal{H}_{Q_L}
        \otimes
        \mathcal{H}_{N}
    \right),
\end{equation}
defined, for an arbitrary joint input state
\(\Omega_{\mathrm{in}}\in\mathsf D(\mathcal H_{Q_L}\otimes\mathcal H_N)\)
and extended linearly, by
\begin{align}
    \widetilde{\mathcal{M}}_{L,\boldsymbol{b}\mid F}(\Omega_{\mathrm{in}})
    =
    \operatorname{Tr}_{A_L}
    \Bigl[
        &
        \left(
            \mathbb{I}_{Q_LN}
            \otimes
            \Pi_{L,\boldsymbol{b}}
        \right)
        V_L
        \left(
            \Omega_{\mathrm{in}}
            \otimes
            \rho_L
        \right)
        V_L^{\dagger}
        \left(
            \mathbb{I}_{Q_LN}
            \otimes
            \Pi_{L,\boldsymbol{b}}
        \right)
    \Bigr],
    \label{eq:noisy-parallel-realization-instrument}
\end{align}
where \(\mathbb{I}_{Q_LN}\) denotes the identity operator on
\(\mathcal{H}_{Q_L}\otimes\mathcal{H}_{N}\).  The input \(\Omega_{\mathrm{in}}\) may contain correlations between the qubits
and the environment. For fixed \(F\) and \(V_F\), each branch map
is completely positive, and the branch maps sum to a trace-preserving
map: the pointer projectors sum to the identity, \(V_L\) is unitary,
and the ready state has trace one. Thus they form a quantum instrument
on the joint qubit--environment system. The trace of its branch output
is the probability of \(\boldsymbol b\); division by that trace gives
the conditional state whenever the probability is positive.

The environment is retained between layers, whereas each layer uses
fresh apparatus ready states. Consequently, disjoint qubit supports do
not imply independent faults or independent outcomes.
The shaded fault region in
Fig.~\ref{fig:revised-physical-computer} illustrates the joint
qubit--apparatus--environment interactions described above.

\section{Quantum circuits}
\label{sec:quantum-circuits}

{Building on the gate tuples and apparatus realizations of
Section~\ref{sec:noisy-quantum-computer}, this section formalizes
multi-layer physical circuits for the noise analysis in
Section~\ref{sec:noise-model}.
Static circuits organize gates into fixed time-labeled layers~\cite{HNP25}.
In dynamic circuits, however, measurement outcomes can change which physical
gates are executed later.
To retain gate-level fault locations, we represent an adaptive physical circuit
as a finite rooted tree.
Its vertices specify history-dependent gate layers, and its edges record
measurement outcomes.
Composing the outcome-selected layer maps along each branch defines the
path maps, which determine branch probabilities and conditional
output states~\cite{Ozawa2001}.}

\subsection{Static circuits}
\label{subsec:static-circuits}

A static circuit fixes the physical gate at each location before any outcomes
are observed. We first assign locations to time slots and require gates
in the same slot to have disjoint qubit supports. Every layer covers the same qubit support, and the gate outcomes
determine the circuit's outcome tuples. We then specify an
ideal realization by choosing an apparatus implementation for each gate.
Measurement outcomes are recorded as instrument labels and do not select
later gates within a static circuit.

For simplicity, we assume that the primitive physical gates of the quantum
computation are synchronized with respect to a fixed time step
\(\Delta \tau>0\).  Thus, each primitive gate is assigned to a
discrete time slot of duration \(\Delta \tau\).  This assumption is made
only to simplify the notation and is not essential to the formalism.  More
generally, one may allow gates to be implemented during arbitrary
time intervals, provided that gates whose execution intervals overlap for a nonzero duration
act on disjoint sets of qubits.

Consider a quantum circuit implemented during the time interval
\begin{equation}
    \left[
        t_{\mathrm{i}}\Delta\tau,
        t_{\mathrm{f}}\Delta\tau
    \right],
\end{equation}
where
\begin{equation}
    t_{\mathrm{i}},t_{\mathrm{f}}
    \in
    \mathbb{Z}_{\geq 0},
    \qquad
    t_{\mathrm{i}}<t_{\mathrm{f}}.
\end{equation}
For
\begin{equation}
    t
    \in
    \left\{
        t_{\mathrm{i}}+1,\ldots,t_{\mathrm{f}}
    \right\},
\end{equation}
the \(t\)-th time slot is defined as
\begin{equation}
    I_t
    =
    \left[
        (t-1)\Delta\tau,
        t\Delta\tau
    \right].
    \label{eq:time-slot}
\end{equation}

\begin{definition}[Foliated location set]
\label{def:foliated-location-set}
Let
\begin{equation}
    t_{\mathrm{i}},t_{\mathrm{f}}
    \in
    \mathbb{Z}_{\geq 0},
    \qquad
    t_{\mathrm{i}}<t_{\mathrm{f}}.
\end{equation}
A \emph{foliated location set between time steps
\(t_{\mathrm{i}}\) and \(t_{\mathrm{f}}\)} is a finite set \(L\)
equipped with a time-label map
\begin{equation}
    T:L\longrightarrow
    \{t_{\mathrm{i}}+1,\ldots,t_{\mathrm{f}}\}.
    \label{eq:foliated-location-time-map}
\end{equation}
A location \(\ell\in L\) with \(T(\ell)=t\) represents a gate
implemented during the time slot \(I_t\).  The set
\begin{equation}
    L(t)
    =
    T^{-1}(t)
\end{equation}
is called the \(t\)-th layer.
\end{definition}

The time labels specify when physical gates act; the qubit supports
in their tuples specify where they act. We write
\(\operatorname{Gates}\) for the physical gates of
Definition~\ref{def:gate}. Throughout this section, circuits act on
subsets of the physical qubit set \(Q\).

\begin{definition}[Static circuit]
\label{def:static-circuit}
A \emph{static circuit} implemented between time steps \(t_{\mathrm{i}}\)
and \(t_{\mathrm{f}}\) is a tuple
\begin{equation}
    C
    =
    (L,T,\mathtt{M}_{\bullet}),
    \label{eq:static-circuit-tuple}
\end{equation}
where \((L,T)\) is a
foliated location set between the specified time steps
\(t_{\mathrm i}\) and \(t_{\mathrm f}\). The gate assignment
\begin{equation}
    \mathtt{M}_{\bullet}:L\longrightarrow \operatorname{Gates}
\end{equation}
assigns a physical gate \(\mathtt{M}_{\ell}\) to each location
\(\ell\in L\). The support \(Q_{\mathtt M_\ell}\) is the first entry of its gate
tuple, and its instrument acts on
\(\mathcal H_{Q_{\mathtt M_\ell}}\).

The data are required to satisfy the following two conditions.

\begin{enumerate}
    \item There exists a set \(Q_C\subseteq Q\) such that every
    layer has this joint gate support:
    \begin{equation}
        \bigcup_{\ell\in L(t)}Q_{\mathtt M_\ell}=Q_C,
        \qquad t\in\{t_{\mathrm i}+1,\ldots,t_{\mathrm f}\}.
        \label{eq:static-circuit-joint-support}
    \end{equation}
    This set is determined by the assigned gates and is called
    the \emph{support} of \(C\).

    \item Any two distinct gates assigned to the same time slot have
    disjoint qubit supports:
    \begin{equation}
        Q_{\mathtt{M}_{\ell}}
        \cap
        Q_{\mathtt{M}_{\ell'}}
        =
        \varnothing
        \qquad
        \text{whenever }
        \ell\neq\ell'
        \text{ and }
        T(\ell)=T(\ell').
        \label{eq:static-circuit-parallel-compatibility}
    \end{equation}
    Hence all gates assigned to the same time slot can be applied in
    parallel.
\end{enumerate}
Every qubit in \(Q_C\) therefore belongs to exactly one gate
support in each layer. A qubit that waits during a layer is assigned
an explicit identity gate.

\end{definition}

\begin{remark}[Same input and output qubits]
\label{rem:same-input-output-qubits}
Physical gates in Definition~\ref{def:gate} have the same input
and output qubit support. Initialization resets an existing qubit,
and measurement retains the measured qubits as a quantum output.
Consequently, a physical circuit acts on its support \(Q_C\)
throughout its execution. Section~\ref{sec:generalised-quantum-gates-and-circuits}
allows separate input and output supports, including preparation
that creates qubits and destructive measurement that removes them.
\end{remark}

\begin{definition}[Outcome set of a static circuit]
\label{def:static-circuit-outcome-set}
Let
\begin{equation}
    C=(L,T,\mathtt{M}_{\bullet})
\end{equation}
be a static circuit.  For each location \(\ell\in L\), let
\(B_{\mathtt{M}_{\ell}}\) be the outcome set of the gate
\(\mathtt{M}_{\ell}\).  The outcome set of \(C\) is
\begin{equation}
    B_C
    =
    \prod_{\ell\in L}
    B_{\mathtt{M}_{\ell}} .
    \label{eq:static-circuit-outcome-set}
\end{equation}
An element
\begin{equation}
    \boldsymbol b=(b_{\ell})_{\ell\in L}
    \in B_C
\end{equation}
is an outcome tuple, also called an outcome string, of the static circuit.  If
\(\mathtt{M}_{\ell}\) has trivial outcome set, then
\(b_{\ell}=*\).
\end{definition}

The product \(B_C\) includes every tuple of gate outcomes, even when
some tuples have probability zero. If \(L=\varnothing\), it contains
the single empty tuple.

\begin{definition}[Ideal realization of a static circuit]
\label{def:ideal-realization-of-static-circuit}
Let
\begin{equation}
    C=(L,T,\mathtt{M}_{\bullet})
\end{equation}
be a static circuit of physical gates.
An \emph{ideal realization} of \(C\), denoted by
\(\overline{C}\), is a tuple
\begin{equation}
    \overline{C}
    =
    \left(
        L,
        T,
        \overline{\mathtt{M}}_{\bullet}
    \right),
    \label{eq:ideal-realization-static-circuit-tuple}
\end{equation}
where \(\operatorname{IdealReal}\) denotes the ideal physical-gate
realizations of Definition~\ref{def:ideal-realization}, and
\begin{equation}
    \overline{\mathtt{M}}_{\bullet}
    :
    L
    \longrightarrow
    \operatorname{IdealReal}
\end{equation}
assigns to every location \(\ell\in L\) an ideal realization
\begin{equation}
    \overline{\mathtt{M}}_{\ell}
    =
    \left(
        Q_{\mathtt{M}_{\ell}},
        A_{\mathtt{M}_{\ell}},
        \rho_{\mathtt{M}_{\ell}},
        U_{\mathtt{M}_{\ell}},
        \Pi_{\mathtt{M}_{\ell}}
    \right)
\end{equation}
of the physical gate \(\mathtt{M}_{\ell}\).

The apparatus supports of gates applied in parallel are required to be
disjoint:
\begin{equation}
    A_{\mathtt{M}_{\ell}}
    \cap
    A_{\mathtt{M}_{\ell'}}
    =
    \varnothing
    \qquad
    \text{whenever }
    \ell\neq\ell'
    \text{ and }
    T(\ell)=T(\ell').
    \label{eq:ideal-realization-static-circuit-disjoint-apparatus-supports}
\end{equation}
\end{definition}

An apparatus may be reused in a later time slot, provided that it is
prepared again in the prescribed ready state, independently of the
qubits and any retained environment. The gate assignment fixes the static
schedule; adaptive selection of schedules is introduced next.

\subsection{Dynamic circuits}
\label{subsec:dynamic-circuits}

\begin{figure}[tbp]
  \centering
  \includegraphics[width=\linewidth,height=0.67\textheight,keepaspectratio]{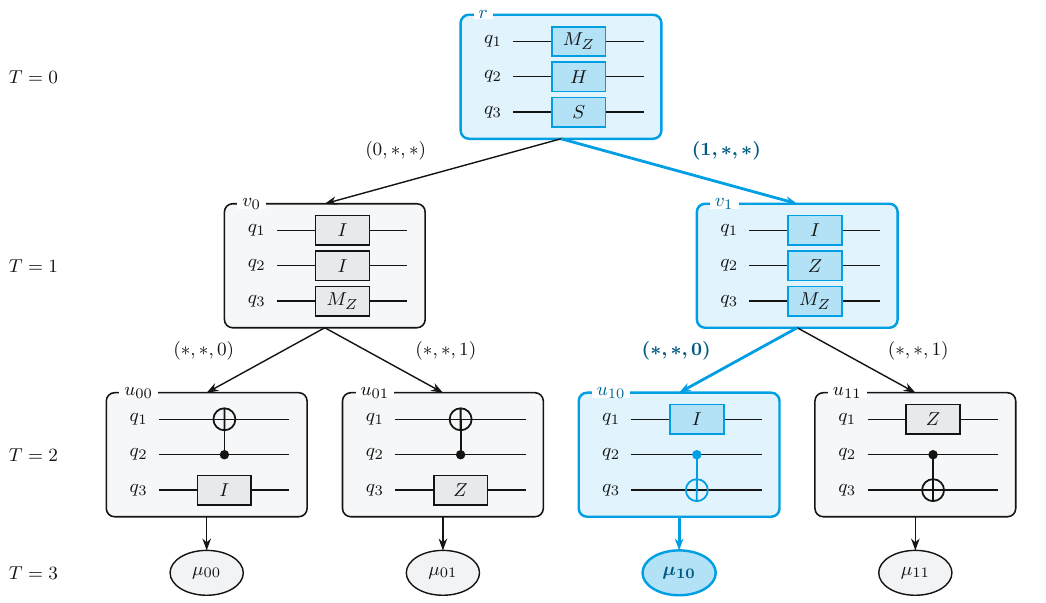}
  \caption{A dynamic circuit on three qubits.
Each internal vertex specifies a gate layer, and each outgoing edge corresponds
to an outcome tuple of that layer. A star denotes a trivial gate outcome.
On the highlighted path, the outcomes $(1,*,*)$ and $(*,*,0)$ select the
layers at $v_1$ and $u_{10}$, respectively. The path ends at the leaf
$\mu_{10}$.}\label{fig:revised-layers-circuits}
\end{figure}

A dynamic circuit chooses each layer of physical gates from the outcomes observed so far.
We represent this dependence by a finite rooted directed tree: an
internal vertex specifies the next static layer, and its outgoing edges
specify the layer's possible outcome tuples
(Fig.~\ref{fig:revised-layers-circuits}). We define this tree and
its physical-gate assignments, then label each gate occurrence by both its
location and its current vertex. These branch locations allow the noise
model to distinguish gates reached through different histories.

\begin{definition}[Adaptive branch tree]
\label{def:adaptive-branch-tree}
Let
\begin{equation}
    t_{\mathrm{i}},t_{\mathrm{f}}
    \in
    \mathbb{Z}_{\geq 0},
    \qquad
    t_{\mathrm{i}}<t_{\mathrm{f}}.
\end{equation}
An \emph{adaptive branch tree between time steps \(t_{\mathrm{i}}\) and
\(t_{\mathrm{f}}\)} is a finite rooted directed tree
\begin{equation}
    \mathscr{T}
    =
    (V,E)
    \label{eq:adaptive-branch-tree}
\end{equation}
equipped with the following data.

\begin{enumerate}
    \item The vertices are assigned time labels by a time-label map
    \begin{equation}
        T
        :
        V
        \longrightarrow
        \{t_{\mathrm{i}},t_{\mathrm{i}}+1,\ldots,t_{\mathrm{f}}\}.
    \end{equation}
    The root \(r\) satisfies
    \begin{equation}
        T(r)
        =
        t_{\mathrm{i}}.
    \end{equation}
    Let \(V_{\mathrm{leaf}}\subseteq V\) be the set of leaves, and let
    \(V_{\mathrm{int}} = V\setminus V_{\mathrm{leaf}}\)
    be the set of internal vertices.  For \(u\in V_{\mathrm{int}}\), let
    \(\operatorname{Ch}(u)\) denote the set of children of \(u\).  If
    \(u\in V_{\mathrm{int}}\) and \(v\in \operatorname{Ch}(u)\), then
    \begin{equation}
        T(v)
        =
        T(u)+1.
        \label{eq:dynamic-tree-one-step}
    \end{equation}
    Thus each internal vertex represents one time step of the adaptive
    computation.  The maximum leaf time label is \(t_{\mathrm{f}}\):
    \begin{equation}
        \max_{v\in V_{\mathrm{leaf}}} T(v)
        =
        t_{\mathrm{f}}.
        \label{eq:dynamic-tree-maximum-leaf-time}
    \end{equation}

    \item Each internal vertex \(u\in V_{\mathrm{int}}\) is assigned a
    finite, nonempty outcome set
    \begin{equation}
        B_u .
    \end{equation}
    The children of \(u\) are in one-to-one correspondence with the
    possible outcomes in \(B_u\).  Equivalently, each outgoing edge
    \(e=(u,v)\) is assigned an edge label
    \begin{equation}
        \beta(e)
        \in
        B_u,
    \end{equation}
    and the map
    \begin{equation}
        v
        \longmapsto
        \beta(u,v)
    \end{equation}
    is a bijection from \(\operatorname{Ch}(u)\) to \(B_u\).
    Collectively, the edge labels define the edge-label map
    \begin{equation}
        \beta
        :
        E
        \longrightarrow
        \bigcup_{u\in V_{\mathrm{int}}} B_u,
        \qquad
        \beta(u,v)\in B_u.
    \end{equation}
\end{enumerate}

The edge-label map determines the classical history at every vertex.
The history at the root is the empty sequence
\begin{equation}
    h(r)
    =
    ().
\end{equation}
Recursively, if \(e=(u,v)\), then
\begin{equation}
    h(v)
    =
    h(u)
    \mathbin{\|}{}
    \beta(e),
    \label{eq:history-update}
\end{equation}
where \(\mathbin{\|}{}\) appends the edge label as one entry to
the sequence of layer outcomes.  Thus the histories
are derived from \(\beta\) and are not additional data of the adaptive
branch tree.
\end{definition}

The tree records all potential classical outcomes of the intended
adaptive computation.  In particular, an outcome branch is retained in
the tree even if its Born weight is zero for some input state or for the
ideal evolution.

Leaves may occur at different times: \(t_{\mathrm f}\) is the latest
termination time, not a required time for every leaf.

\begin{definition}[Dynamic circuit]
\label{def:dynamic-circuit}
A \emph{dynamic circuit implemented between time steps
\(t_{\mathrm{i}}\) and \(t_{\mathrm{f}}\)} is a tuple
\begin{equation}
    \mathfrak{C}
    =
    \left(
        \mathscr{T},
        T,
        \beta,
        C_{\bullet}
    \right),
    \label{eq:dynamic-circuit}
\end{equation}
where \(\mathscr{T}=(V,E)\), together with the time-label map \(T\) and the
edge-label map \(\beta\), is an adaptive branch tree between time steps
\(t_{\mathrm{i}}\) and \(t_{\mathrm{f}}\), and each internal vertex
\(u\in V_{\mathrm{int}}\) is assigned a static circuit
\begin{equation}
    C_u
    =
    (L_u,T_u,\mathtt{M}_{u,\bullet}).
\end{equation}
These data satisfy the following conditions.

\begin{enumerate}
    \item There exists a set \(Q_{\mathfrak C}\subseteq Q\) such that
    \begin{equation}
        Q_{C_u}=Q_{\mathfrak C},
        \qquad u\in V_{\mathrm{int}}.
        \label{eq:dynamic-circuit-common-support}
    \end{equation}
    This common support is determined by the vertex circuits and
    is called the \emph{support} of \(\mathfrak C\).

    \item If \(T(u)=t\), then \(C_u\) is a static circuit implemented
    during the time slot \(I_{t+1}\).  In particular,
    \begin{equation}
        T_u(\ell)
        =
        t+1
        =
        T(u)+1,
        \qquad
        \ell\in L_u .
        \label{eq:vertex-circuit-single-layer}
    \end{equation}

    \item The outcome set assigned to \(u\) agrees with the outcome set
    of the vertex circuit:
    \begin{equation}
        B_u
        =
        B_{C_u},
        \qquad
        u\in V_{\mathrm{int}}.
        \label{eq:vertex-outcome-set}
    \end{equation}
    Therefore an outgoing edge \(e=(u,v)\) is selected precisely by an
    outcome string
    \begin{equation}
        \beta(e)
        \in
        B_{C_u}.
    \end{equation}
\end{enumerate}

The static circuit \(C_u\) is called the \emph{vertex circuit} at
\(u\).  It is executed after the classical history \(h(u)\) has become
available, and its outcome string determines the child vertex at which
the next history is stored.
\end{definition}

The definitions do not require local labels in different vertex circuits to be distinct.
The pair \((u,\ell)\) identifies which occurrence is executed after a given
history, so we use these pairs as the locations of the dynamic circuit.

\begin{definition}[Branch-location sets]
\label{def:branch-location-sets}
Fix a dynamic circuit \(\mathfrak C\). For an internal vertex
\(u\in V_{\mathrm{int}}\), define the
\emph{branch-location set at \(u\)} by
\begin{equation}
    \operatorname{BL}(u)
    =
    \{u\}\times L_u .
    \label{eq:vertex-branch-location-set}
\end{equation}
The \emph{branch-location set} of the dynamic circuit is the disjoint
union
\begin{equation}
    \operatorname{BL}
    =
    \bigsqcup_{u\in V_{\mathrm{int}}}
    \operatorname{BL}(u).
    \label{eq:branch-location-set}
\end{equation}
An element
\begin{equation}
    (u,\ell)
    \in
    \operatorname{BL}
\end{equation}
is called a \emph{branch location}.  It represents the occurrence of the
static-circuit location \(\ell\in L_u\) on the branch whose current
classical history is \(h(u)\).
\end{definition}

\begin{remark}[Vertices with multiple layers]
\label{rem:dynamic-circuit-multiple-layer-vertices}
Several consecutive layers whose gate choices do not depend on the
outcomes generated within those layers could instead be grouped into
one vertex. Grouping them would give a different tree description of
the same adaptive procedure.
\end{remark}

\begin{definition}[Ideal realization of a dynamic circuit]
\label{def:ideal-realization-of-dynamic-circuit}
Let
\begin{equation}
    \mathfrak{C}
    =
    \left(
        \mathscr{T},
        T,
        \beta,
        C_{\bullet}
    \right)
\end{equation}
be a dynamic circuit of physical gates, implemented between time steps
\(t_{\mathrm i}\) and \(t_{\mathrm f}\), where
\begin{equation}
    \mathscr{T}
    =
    (V,E)
\end{equation}
is its underlying rooted directed tree and, for every
\(u\in V_{\mathrm{int}}\),
\begin{equation}
    C_u
    =
    \left(
        L_u,
        T_u,
        \mathtt{M}_{u,\bullet}
    \right)
\end{equation}
is the vertex circuit at \(u\).

An \emph{ideal realization} of \(\mathfrak{C}\), denoted by
\(\overline{\mathfrak{C}}\), is a tuple
\begin{equation}
    \overline{\mathfrak{C}}
    =
    \left(
        \mathscr{T},
        T,
        \beta,
        \overline{C}_{\bullet}
    \right),
    \label{eq:ideal-realization-dynamic-circuit}
\end{equation}
where \(T\) and \(\beta\) are the time-label map and edge-label map of
\(\mathfrak C\), respectively, and, for every internal vertex
\(u\in V_{\mathrm{int}}\),
\begin{equation}
    \overline{C}_u
    =
    \left(
        L_u,
        T_u,
        \overline{\mathtt{M}}_{u,\bullet}
    \right)
    \label{eq:ideal-realization-vertex-circuit}
\end{equation}
is an ideal realization of the static circuit \(C_u\).
\end{definition}

The ideal realization keeps the same tree, edge labels, and derived
support \(Q_{\mathfrak C}\) as \(\mathfrak C\). It supplies apparatus data at each vertex; the
branch selected in an execution is still determined by the observed
outcome tuple. We next associate a linear map with each such branch.

\subsection{Edge and path maps}
\label{subsec:edge-and-path-maps}

An edge of the adaptive tree specifies a physical layer and its
outcome tuple. Its ideal edge map applies the instrument components
selected by that tuple. Composing these maps along a directed path
gives the path map. For a normalized input state, the trace of the
resulting output operator gives the probability of the selected outcomes.
We define these maps and show that the edge maps
are independent of the apparatus realization.

\begin{definition}[Ideal edge map]
\label{def:ideal-edge-map}
Let \(\mathfrak C\) be a dynamic circuit with tree
\(\mathscr T=(V,E)\), and let \(e=(u,v)\in E\). Write its
source vertex circuit as
\(C_u=(L_u,T_u,\mathtt M_{u,\bullet})\)
and write the edge label as
\begin{equation}
    \beta(e)
    =
    \left(
        \beta(e)_{\ell}
    \right)_{\ell\in L_u}
    \in
    B_u
    =
    B_{C_u}.
\end{equation}

For every location
\(\ell\in L_u\), let
\begin{equation}
    \mathcal{M}_{
        \mathtt{M}_{u,\ell},
        \beta(e)_{\ell}
    }
    :
    \mathcal{L}
    \left(
        \mathcal{H}_{Q_{\mathtt{M}_{u,\ell}}}
    \right)
    \longrightarrow
    \mathcal{L}
    \left(
        \mathcal{H}_{Q_{\mathtt{M}_{u,\ell}}}
    \right)
\end{equation}
be the instrument component of the physical gate
\(\mathtt{M}_{u,\ell}\) associated with the outcome
\(\beta(e)_{\ell}\).

The \emph{ideal edge map} associated with \(e\) is
\begin{equation}
    \mathcal{E}^{\operatorname{id}}_e
    :
    \mathcal{L}
    \left(
        \mathcal{H}_{Q_{\mathfrak{C}}}
    \right)
    \longrightarrow
    \mathcal{L}
    \left(
        \mathcal{H}_{Q_{\mathfrak{C}}}
    \right),
\end{equation}
defined by
\begin{equation}
    \mathcal{E}^{\operatorname{id}}_e
    :=
    \bigotimes_{\ell\in L_u}
        \mathcal{M}_{
            \mathtt{M}_{u,\ell},
            \beta(e)_{\ell}
        }.
    \label{eq:ideal-edge-map}
\end{equation}
The ideal edge map is completely positive and trace nonincreasing.
\end{definition}

The ideal edge map may equivalently be expressed using any ideal
realization of the dynamic circuit.  Let
\begin{equation}
    \overline{\mathfrak{C}}
    =
    \left(
        \mathscr{T},
        T,
        \beta,
        \overline{C}_{\bullet}
    \right)
\end{equation}
be an ideal realization of \(\mathfrak{C}\).  For every
\(\ell\in L_u\), let
\begin{equation}
    x
    =
    (u,\ell)
\end{equation}
be the corresponding branch location, and write
\begin{equation}
    \overline{\mathtt{M}}_{u,\ell}
    =
    \left(
        Q_x,
        A_x,
        \rho_x,
        U_x,
        \Pi_x
    \right).
\end{equation}
Here \(Q_x=Q_{\mathtt M_{u,\ell}}\subseteq Q_{\mathfrak C}\)
is the qubit support specified by the physical-gate tuple; the remaining
entries describe its ideal apparatus realization.
The apparatus support of the realized vertex circuit is
\begin{equation}
    A_u
    :=
    \bigsqcup_{\ell\in L_u}
    A_{(u,\ell)}.
    \label{eq:ideal-edge-apparatus-support}
\end{equation}
The apparatus supports in a layer are disjoint, and the ideal
realizations prepare them independently. Their joint ready state is
\begin{equation}
    \rho_{A_u}
    :=
    \bigotimes_{\ell\in L_u}
    \rho_{(u,\ell)}.
    \label{eq:ideal-edge-apparatus-state}
\end{equation}
Using the extension notation of
Definition~\ref{def:operator-superoperator-extension}, define the ideal
unitary layer at \(u\) by
\begin{equation}
    U_u
    :=
    \left(
        \bigotimes_{\ell\in L_u}
        U_{(u,\ell)}
    \right)_{Q_{\mathfrak{C}}\cup A_u},
    \label{eq:circuit-ideal-unitary-layer} %
\end{equation}
and define the pointer-projector layer associated with \(e\) by
\begin{equation}
    \Pi_e
    :=
    \left(
        \bigotimes_{\ell\in L_u}
        \Pi_{
            (u,\ell),
            \beta(e)_{\ell}
        }
    \right)_{Q_{\mathfrak{C}}\cup A_u}.
    \label{eq:circuit-ideal-edge-projector-layer} %
\end{equation}
Then, for every
\begin{equation}
    \rho
    \in
    \mathcal{L}
    \left(
        \mathcal{H}_{Q_{\mathfrak{C}}}
    \right),
\end{equation}
the ideal edge map satisfies
\begin{equation}
    \mathcal{E}^{\operatorname{id}}_e(\rho)
    =
    \operatorname{Tr}_{A_u}
    \left[
        \Pi_e
        U_u
        \left(
            \rho
            \otimes
            \rho_{A_u}
        \right)
        U_u^{\dagger}
        \Pi_e
    \right].
    \label{eq:ideal-edge-map-realization}
\end{equation}
Indeed, each ideal realization
\(\overline{\mathtt{M}}_{u,\ell}\) induces the instrument component
\(\mathcal{M}_{\mathtt{M}_{u,\ell},\beta(e)_{\ell}}\), and the
disjointness of the qubit and apparatus supports allows the resulting
maps to factor as the tensor product in
Eq.~\eqref{eq:ideal-edge-map}.  Consequently,
\(\mathcal{E}^{\operatorname{id}}_e\) depends only on the dynamic
circuit \(\mathfrak{C}\) and the edge \(e\), and not on the chosen
ideal realization.

\begin{definition}[Ideal path map (composition rule: {\cite[Definition~3.11]{HNP25}})]
\label{def:ideal-path-map}
Let
\begin{equation}
    p
    =
    \left(
        u_0
        \xrightarrow{e_0}
        u_1
        \xrightarrow{e_1}
        \cdots
        \xrightarrow{e_{m-1}}
        u_m
    \right)
    \label{eq:directed-path}
\end{equation}
be a directed path of length \(m\ge1\) in the tree of a dynamic
circuit \(\mathfrak C\), with \(e_i=(u_i,u_{i+1})\) for
\(i=0,\ldots,m-1\).
Its \emph{ideal path map} is the linear map on
\(\mathcal L(\mathcal H_{Q_{\mathfrak C}})\) defined by
\begin{equation}
    \mathcal{P}^{\operatorname{id}}_p
    =
    \mathcal{E}^{\operatorname{id}}_{e_{m-1}}
    \circ
    \cdots
    \circ
    \mathcal{E}^{\operatorname{id}}_{e_1}
    \circ
    \mathcal{E}^{\operatorname{id}}_{e_0}.
    \label{eq:ideal-path-map-product}
\end{equation}

A path from the root to a leaf is called a \emph{complete path}.
Its ideal path map is called a \emph{complete ideal path map}.
\end{definition}

\begin{remark}[Unnormalized path maps]
Every edge map is completely positive and trace nonincreasing, so its
composition along a path has the same properties. Let \(\rho\) be a
normalized input state at the starting vertex of \(p\). Then
the operator
\begin{equation}
    \mathcal P_p^{\mathrm{id}}(\rho)
\end{equation}
is generally unnormalized. Its trace is the probability of the
outcome sequence on \(p\), conditional on the state \(\rho\) at
that starting vertex. For a complete path, it is the branch probability
for the circuit's initial state.  Whenever
\begin{equation}
    \operatorname{Tr}
    \left[
        \mathcal P_p^{\mathrm{id}}(\rho)
    \right]
    >0,
\end{equation}
the normalized conditional output state is
\begin{equation}
    \frac{
        \mathcal P_p^{\mathrm{id}}(\rho)
    }{
        \operatorname{Tr}
        \left[
            \mathcal P_p^{\mathrm{id}}(\rho)
        \right]
    }.
\end{equation}
\end{remark}

At each internal vertex, the edge-label bijection includes every
outcome tuple exactly once. Summing its edge maps therefore gives a
trace-preserving map. Iterating this identity over the finite tree shows
that the complete-path probabilities sum to one, even when branches
terminate at different times.

\section{Noise model}
\label{sec:noise-model}

{\emergencystretch=3em In an adaptive circuit, the observed history selects the next gate
locations. An ordinary local-stochastic bound for fixed
locations~\cite{Got14,AGP07} need not survive conditioning on that
history.
This section introduces instant-adversarial, conditioning-stable
local-stochastic noise, combining fault distributions whose
local-stochastic bound survives conditioning on disjoint locations with
a causal restriction confining adversarial operations to past outcomes
and \mbox{revealed faults.}\par}

{\looseness=-1 For each fixed fault support---the set of faulty locations---we construct noisy edge and
path maps on the circuit qubits and the environment.
We assume that each outcome of each ideal physical gate has nonzero
probability for at least one input. Under this assumption, we expand
each conditioned path map into left--right Pauli insertions around ideal
gates~\cite{HNP25}. This expansion lets
Section~\ref{sec:fault-tolerance-of-dynamic-circuits} state
deterministic Pauli-fault gadget conditions.\par}

Throughout this section, fix a physical dynamic circuit
\(\mathfrak C=(\mathscr T,T,\beta,C_\bullet)\),
where \(\mathscr T=(V,E)\), and an ideal realization
\(\overline{\mathfrak C}\). Write \(\operatorname{BL}\) for its
branch-location set. For a branch location \(x=(u,\ell)\), let
\(Q_x:=Q_{\mathtt M_{u,\ell}}\subseteq Q_{\mathfrak C}\) be the
support in the physical-gate tuple. Use its local ideal-realization
data \((Q_x,A_x,\rho_x,U_x,\Pi_x)\) from
Subsection~\ref{subsec:edge-and-path-maps}, and abbreviate
\(\mathcal M_{\mathtt M_{u,\ell},b}\) by
\(\mathcal M_{u,\ell,b}\), a map on
\(\mathcal L(\mathcal H_{Q_x})\).

\subsection{Local stochastic adversarial noise}
\label{subsec:local-stochastic-adversarial-noise}

The noise model separates the distribution of faulty physical-gate locations from
the operations performed there. Conditioning stability controls how
revealing some faults changes the distribution of the remaining ones.
The instant-adversarial restriction specifies which faults can influence
the current operation, while a retained environment permits memory
of earlier operations.

\begin{definition}[Global fault support]
\label{def:noise-global-fault-support}
A \emph{global fault support} is a subset
\begin{equation}
    F\subseteq\operatorname{BL}.
\end{equation}
Its elements are the faulty physical-gate branch locations, and its weight is
\(|F|\).
\end{definition}

A global fault support may contain locations on multiple branches
of the adaptive tree.  The operations along a realized root-to-leaf path depend only on the
restriction of \(F\) to that path. The distribution of these restrictions
must nevertheless be specified jointly across the tree.

Independent faults with probability \(p\) at each branch location satisfy
the local-stochastic bound
\begin{equation}
    \Pr[S\subseteq F]
    \leq
    p^{|S|}
    \qquad
    \text{for every }S\subseteq\operatorname{BL}.
\end{equation}
This bound also permits correlated faults. For adaptive circuits, we
require it to hold after revealing the exact fault support on any
disjoint set of locations.

\begin{definition}[Conditioning-stable local-stochastic fault distribution]
\label{def:noise-local-stochastic-distribution}
Let \(p\in[0,1]\).  A probability distribution \(\mathsf w\) on subsets
\(F\subseteq\operatorname{BL}\) is a
\emph{conditioning-stable \(p\)-local-stochastic fault distribution} if,
for every bipartition
\begin{equation}
    \operatorname{BL}
    =
    \operatorname{BL}_1\sqcup\operatorname{BL}_2,
\end{equation}
every \(f_1\subseteq\operatorname{BL}_1\) such that
\begin{equation}
    \Pr_{F\sim\mathsf w}
    [F\cap\operatorname{BL}_1=f_1]
    >0,
\end{equation}
and every \(S\subseteq\operatorname{BL}_2\),
\begin{equation}
    \Pr_{F\sim\mathsf w}
    \!\left[
        S\subseteq F\cap\operatorname{BL}_2
        \,\middle|\,
        F\cap\operatorname{BL}_1=f_1
    \right]
    \leq
    p^{|S|}
    .
    \label{eq:noise-local-stochastic-bound}
\end{equation}
\end{definition}

Taking \(\operatorname{BL}_1=\varnothing\) recovers the ordinary
local-stochastic bound. Independent faults with probability at most
\(p\) satisfy the conditional bound as well. Independence is not
required: the definition restricts conditional fault probabilities.
For \(S=\varnothing\), the right-hand side is understood as \(1\),
including when \(p=0\).

\begin{remark}[Role of conditioning stability]
\label{rem:role-of-conditioning-stability}
An adaptive execution can use earlier outcomes to select a branch.
If earlier faults predict later faults, this selection can bias the
faults encountered on that branch. Conditioning stability bounds the
remaining fault probabilities after an exact restriction of \(F\)
is revealed. Combined with the causal adversarial strategy below,
it also supports conditioning on the realized outcome history, as used
in Lemma~\ref{lem:lep-fault-bound-conditioned-on-realized-history}.
The later proof needs this condition only for restrictions on
implemented path prefixes; imposing it on every bipartition gives a
single condition independent of which prefix is realized.
\end{remark}

For \(u\in V_{\mathrm{int}}\), define the faulty locations in the layer
at \(u\) by
\begin{equation}
    F_u
    =
    F\cap\operatorname{BL}(u).
    \label{eq:noise-faulty-layer-locations}
\end{equation}
Their joint qubit and apparatus supports are
\begin{equation}
    Q_{F,u}
    =
    \bigcup_{x\in F_u}Q_x,
    \qquad
    A_{F,u}
    =
    \bigsqcup_{x\in F_u}A_x.
    \label{eq:noise-faulty-layer-supports}
\end{equation}

\begin{definition}[Instant-adversarial conditioning-stable local-stochastic noise]
\label{def:noise-adversarial-local-stochastic}
For \(p\in[0,1]\), an
\emph{instant-adversarial conditioning-stable local-stochastic noise
model with parameter \(p\)} for the fixed ideal realization
\(\overline{\mathfrak C}\) of \(\mathfrak C\)
consists of the following data:
\begin{enumerate}
    \item a conditioning-stable \(p\)-local-stochastic fault
    distribution \(\mathsf w\) on the global fault supports
    \(F\subseteq\operatorname{BL}\);

    \item a noise-environment Hilbert space \(\mathcal{H}_N\);

    \item for every internal vertex \(u\in V_{\mathrm{int}}\) and
    every instant fault support \(F_u\subseteq\operatorname{BL}(u)\),
    a unitary map, chosen as a function of \(u\) and \(F_u\) only,
    \begin{equation}
        V_u(F_u)
        :
        \mathcal{H}_{Q_{F,u}}
        \otimes
        \mathcal{H}_{A_{F,u}}
        \otimes
        \mathcal{H}_N
        \longrightarrow
        \mathcal{H}_{Q_{F,u}}
        \otimes
        \mathcal{H}_{A_{F,u}}
        \otimes
        \mathcal{H}_N.
        \label{eq:noise-adversarial-layer-unitary}
    \end{equation}
\end{enumerate}
If \(F_u=\varnothing\), then \(V_u(F_u)\) is a unitary operator acting
on \(\mathcal{H}_N\). For conciseness, we use the shorthand notation
\begin{equation}
    V_{F,u}:=V_u(F_u),
    \qquad
    F_u=F\cap\operatorname{BL}(u).
\end{equation}
\end{definition}

\begin{figure}[tbp]
  \centering
  \includegraphics[width=\linewidth,height=0.67\textheight,keepaspectratio]{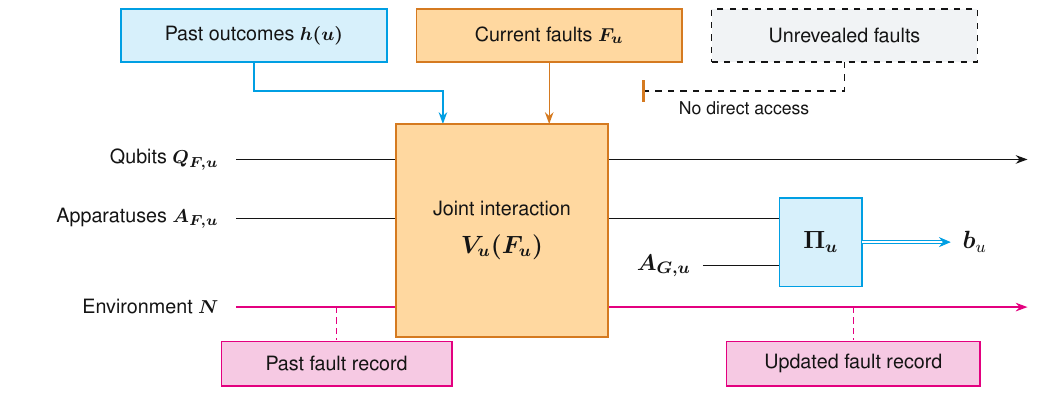}
  \caption{Instant-adversarial noise with memory of past faults.
At vertex $u$, the adversary can use the outcome history $h(u)$ and current fault
support $F_u$ to select $V_u(F_u)$, without direct access to unrevealed faults.
The unitary acts jointly on $Q_{F,u}$, $A_{F,u}$, and the environment $N$,
which can store a record of earlier faults. The pointer measurement $\Pi_u$
reads the apparatuses at both faulty and nonfaulty locations
($A_{F,u}$ and $A_{G,u}$) to produce the full outcome tuple $\boldsymbol b_u$.}\label{fig:revised-noise-memory}
\end{figure}

\begin{remark}[Operational interpretation of the noise model]
\label{rem:operational-interpretation-adversarial-noise}
Before the circuit is implemented, the adversary chooses its strategy
\begin{equation}
    \left\{
        V_u(F_u)
        :
        u\in V_{\mathrm{int}},\;
        F_u\subseteq\operatorname{BL}(u)
    \right\},
\end{equation}
that is, how the instant noise unitary is chosen as a function of the
instant fault support.  Subject to the support and unitarity conditions,
the adversary may optimize this strategy to maximize the probability
of a specified failure event in the physical execution.  Before each shot of the circuit, a global fault support
\(F\subseteq\operatorname{BL}\) is sampled from \(\mathsf w\).  Whenever the
execution reaches an internal vertex \(u\), only the instant fault
support \(F_u\)
is revealed to the adversary, and the adversary then applies
\(V_u(F_u)\) (Fig.~\ref{fig:revised-noise-memory}).

As a contrast, a \emph{global-adversarial noise model} operates as
follows.  Before the circuit is implemented, the adversary chooses a
strategy that specifies noise unitaries as functions of the global
fault support.  Once \(F\) is sampled, the entire global fault support is
revealed to the adversary.  Whenever the execution reaches a vertex
\(u\), the adversary applies a noise unitary depending on \(F\), rather
than only on the instant fault support \(F_u\).  The global-adversarial
model therefore allows the adversary, with the full knowledge of \(F\),
to use faults to increase the probability of a path on which the
specified failure event is more likely.  The instant-adversarial restriction removes this direct access to
unrevealed faults; conditioning stability controls the information
about them obtainable from revealed faults.
\end{remark}

\begin{remark}[Dependence on the outcome history]
The strategy may be adaptive to measurement outcomes obtained during
the computation.  Indeed, the index \(u\) labels a vertex of the
adaptive branch tree, and hence determines the classical measurement
history \(h(u)\) leading to that vertex.  Consequently, the adversary
may choose different unitary operators at different branch vertices,
even when those vertices occur at the same stage of the computation.
In this way, the action of the noise may depend on the measurement
outcomes observed so far.
\end{remark}

\begin{remark}[Dependence on the revealed fault history]
\label{rem:instant-adversary-memory}
Although the strategy is specified by instant noise unitaries
\(V_u(F_u)\), allowing each such unitary to depend explicitly on the
entire revealed fault history gives an equivalent model, provided that
the noise environment contains a sufficiently large memory initialized in a fixed pure state,
independently of the sampled fault support.
As shown in Fig.~\ref{fig:revised-noise-memory}, at each step a noise unitary can reversibly write the current vertex
\(u\) and support \(F_u\) into a fresh memory register.  Later noise unitaries may then be controlled by the accumulated
memory state.  Their effective action can consequently depend on the
entire revealed fault history, even though the strategy is written as
the family \(\{V_u(F_u)\}\).  This construction does not give the
adversary access to faults at vertices that have not yet been reached.
\end{remark}

\subsection{Noisy path maps for a fixed global fault support}
\label{subsec:noisy-path-maps-fixed-global-fault-support}

For a fixed global fault support, the physical circuit evolves by composing
outcome-selected maps on its qubits and the noise environment. Retaining
the environment preserves correlations between successive layers.
We first give the edge map and separate its ideal and faulty factors,
then compose these maps along a path to obtain its state and
conditional probability.

\begin{definition}[Noisy edge map conditioned on a global fault support]
\label{def:noisy-edge-map-conditioned-on-global-fault-support}
Fix a global fault support \(F\subseteq\operatorname{BL}\), and let
\(e=(u,v)\) be an edge.

Define the unitary acting at the nonfaulty locations of \(u\) by
\begin{equation}
    \widetilde{U}_{F,u}
    =
    \left(
    \bigotimes_{(u,\ell)\in \operatorname{BL}(u)\setminus F_u}
    U_{(u,\ell)}
    \right)_{Q_{\mathfrak{C}}\cup A_u\cup \{N\}},
    \label{eq:ideal-unitary-layer}
\end{equation}
and define the pointer-projector layer associated with \(e\) by
\begin{equation}
    \widetilde{\Pi}_e
    =
    \left(
    \bigotimes_{\ell\in L_u}
    \Pi_{(u,\ell),\beta(e)_{\ell}}
    \right)_{Q_{\mathfrak{C}}\cup A_u\cup \{N\}}.
    \label{eq:ideal-edge-projector-layer}
\end{equation}
Denote the extension of \(V_{F,u}\) by
\begin{equation}
    \widetilde{V}_{F,u} = \left(
    V_{F,u}
    \right)_{Q_{\mathfrak{C}}\cup A_u\cup \{N\}}.
\end{equation}

The \emph{noisy edge map conditioned on \(F\)} associated with \(e\)
acts on the circuit qubits and the noise environment:
\begin{equation}
    \mathcal{E}_{e\mid F}
    :
    \mathcal{L}
    \left(
        \mathcal{H}_{Q_{\mathfrak{C}}}
        \otimes
        \mathcal{H}_N
    \right)
    \longrightarrow
    \mathcal{L}
    \left(
        \mathcal{H}_{Q_{\mathfrak{C}}}
        \otimes
        \mathcal{H}_N
    \right).
\end{equation}
For \(\Omega\in\mathcal L(\mathcal H_{Q_{\mathfrak C}}\otimes
\mathcal H_N)\), prepare the apparatuses in the independent ready state
\(\rho_{A_u}\), apply the nonfaulty and faulty unitaries and the
outcome-selected pointer projection, and trace out \(A_u\):
\begin{align}
    \mathcal{E}_{e\mid F}(\Omega)
    &=
    \Tr_{A_u}
    \left[
        \widetilde{\Pi}_e
        \widetilde{V}_{F,u}
        \widetilde{U}_{F,u}
        \left(
            \Omega
            \otimes
            \rho_{A_u}
        \right)
        \widetilde{U}_{F,u}^{\dagger}
        \widetilde{V}_{F,u}^{\dagger}
        \widetilde{\Pi}_e
    \right].
    \label{eq:noisy-edge-map-conditioned-on-global-fault-support}
\end{align}
This map is completely positive and trace nonincreasing.
For fixed \(F\) and \(u\), summing over outgoing edges gives a
trace-preserving map, because the pointer projectors form a complete
measurement and the preceding evolution is unitary.
\end{definition}

Define the joint ready state of the apparatuses at the faulty locations
by
\begin{equation}
    \rho_{A_{F,u}}
    :=
    \bigotimes_{(u,\ell)\in F_u}
    \rho_{(u,\ell)},
    \label{eq:faulty-layer-apparatus-state}
\end{equation}
and define the corresponding pointer-projector layer by
\begin{equation}
    \Pi_{F,u,e}
    :=
    \left(
        \bigotimes_{(u,\ell)\in F_u}
        \Pi_{(u,\ell),\beta(e)_{\ell}}
    \right)_{Q_{F,u}\cup A_{F,u}\cup\{N\}}.
    \label{eq:faulty-layer-pointer-projector}
\end{equation}

The adversarial unitary \(V_{F,u}\), together with the apparatus
initialization and the outcome projection specified by \(e\), induces
the map
\begin{equation}
    \mathcal{N}_{F,u,e}
    :
    \mathcal{L}
    \left(
        \mathcal{H}_{Q_{F,u}}
        \otimes
        \mathcal{H}_{N}
    \right)
    \longrightarrow
    \mathcal{L}
    \left(
        \mathcal{H}_{Q_{F,u}}
        \otimes
        \mathcal{H}_{N}
    \right)
\end{equation}
defined by
\begin{align}
    \mathcal{N}_{F,u,e}(\Omega_{\mathrm{in}})
    =
    \Tr_{A_{F,u}}
    \left[
        \Pi_{F,u,e}
        V_{F,u}
        \left(
            \Omega_{\mathrm{in}}
            \otimes
            \rho_{A_{F,u}}
        \right)
        V_{F,u}^{\dagger}
        \Pi_{F,u,e}
    \right].
    \label{eq:adversarial-noisy-layer-map}
\end{align}
This map is completely positive and trace-nonincreasing.

The faulty and nonfaulty locations have disjoint supports and
independently prepared apparatuses. The nonfaulty unitaries act
trivially on the environment, so the noisy edge map factorizes as
\begin{equation}
    \mathcal{E}_{e\mid F}
    =
    \left(
        \bigotimes_{(u,\ell)\in \operatorname{BL}(u)\setminus F_u}
        \mathcal{M}_{u,\ell,\beta(e)_{\ell}}
        \;\otimes\;
        \mathcal{N}_{F,u,e}
    \right)_{Q_{\mathfrak{C}}\cup\{N\}}.
    \label{eq:noisy-edge-map-tensor-product}
\end{equation}
Thus, the nonfaulty locations contribute the ideal instrument components of their physical gates, whereas all faulty locations in the layer, together with
the noise environment, are described jointly by
\(\mathcal{N}_{F,u,e}\).

\begin{definition}[Noisy path map conditioned on a global fault support]
\label{def:noisy-path-map-conditioned-on-global-fault-support}
Fix a global fault support \(F\subseteq\operatorname{BL}\),
and let \(p\) be the directed path defined in
Eq.~\eqref{eq:directed-path}, with edges
\begin{equation}
    e_0,e_1,\ldots,e_{m-1}.
\end{equation}

The corresponding \emph{noisy path map conditioned on \(F\)} is the
completely positive, trace-nonincreasing map
\begin{equation}
    \mathcal{P}_{p\mid F}
    :
    \mathcal{L}
    \left(
        \mathcal{H}_{Q_{\mathfrak{C}}}
        \otimes
        \mathcal{H}_N
    \right)
    \longrightarrow
    \mathcal{L}
    \left(
        \mathcal{H}_{Q_{\mathfrak{C}}}
        \otimes
        \mathcal{H}_N
    \right)
\end{equation}
defined by
\begin{equation}
    \mathcal{P}_{p\mid F}
    =
    \mathcal{E}_{e_{m-1}\mid F}
    \circ
    \cdots
    \circ
    \mathcal{E}_{e_1\mid F}
    \circ
    \mathcal{E}_{e_0\mid F}.
    \label{eq:noisy-path-map-conditioned-on-global-fault-support-composition}
\end{equation}

\end{definition}

Suppose \(p\) is a complete path.  Let
\begin{equation}
    \Omega_0\in
    \mathsf D(\mathcal H_{Q_{\mathfrak C}}\otimes\mathcal H_N)
    \label{eq:noise-model-initial-state}
\end{equation}
be an arbitrary joint input state of the circuit qubits and environment.

For input \(\Omega_0\), the path map \(\mathcal P_{p\mid F}\) associated with
\(p\) has unnormalized output
\begin{equation}
    \Omega_{p\mid F}
    =
    \mathcal{P}_{p\mid F}
    \left(
        \Omega_0
    \right)
    .
    \label{eq:noise-model-complete-path-final-state}
\end{equation}
Its Born weight is
\begin{equation}
    \Pr_{p\mid F}(\Omega_0)
    =
    \operatorname{Tr}
    \left[
        \Omega_{p\mid F}
    \right].
    \label{eq:noise-model-complete-path-born-weight}
\end{equation}

For each \(F\), these Born weights sum to one over complete paths:
the outgoing edge maps at each vertex sum to a trace-preserving map,
and the tree is finite.
If the same initial state \(\Omega_0\) is used for every sampled
support, the joint probability of \(F\) and a complete path \(p\) is
\(\mathsf w(F)\,\Pr_{p\mid F}(\Omega_0)\).
Summing this expression over \(F\) gives the unconditional path
probability. These probabilities describe the physical execution;
the Pauli expansion below is an algebraic decomposition of its maps.

In Fig.~\ref{fig:revised-noise-memory}, the measurement outcomes
$\boldsymbol b_u$ determine which edge the circuit follows from $u$.
The corresponding edge map gives the unnormalized joint state of the qubits
and the environment for that outcome. The environment $N$ can carry
information about past faults into the next step.

\subsection{Pauli-fault expansion}
\label{subsec:pauli-fault-expansion}

The gadget conditions in Section~\ref{sec:fault-tolerance-of-dynamic-circuits} are stated for Pauli faults.
To apply them to the noise model above, we express each conditioned
noisy path map of the physical circuit as a sum of Pauli-fault path maps tensored with linear
maps on the environment. The key algebraic fact is that inserting
Pauli superoperators before and after any nonzero ideal map spans
all maps on the same physical qubit support. This yields a support-preserving
expansion without assuming stochastic Pauli noise.

For a finite qubit set \(Q\), define the phase-free Pauli set by
\begin{equation}
    \operatorname{Pauli}(Q)
    :=
    \left\{
        \bigotimes_{q\in Q}
        \sigma_q
        \mathrel{:}
        \sigma_q
        \in
        \{
            \mathbb{I},
            X,
            Y,
            Z
        \}
    \right\}.
    \label{eq:pauli-set}
\end{equation}
Let
\begin{equation}
    \operatorname{SOp}(Q)
    :=
    \mathcal{L}
    \left(
        \mathcal{L}(\mathcal{H}_{Q})
    \right)
    \label{eq:superoperator-space}
\end{equation}
denote the complex vector space of linear superoperators acting on
\(Q\).

\begin{definition}[Pauli superoperator (unit coefficient: {\cite[Definition~3.14]{HNP25}})]
\label{def:pauli-superoperator}
For \(\sigma,\tau\in\operatorname{Pauli}(Q)\), the \emph{Pauli
superoperator} \(\mathcal S_{\sigma,\tau}\in\operatorname{SOp}(Q)\)
is defined by
\begin{equation}
    \mathcal{S}_{\sigma,\tau}(M)
    :=
    \sigma M \tau,
    \qquad
    M\in\mathcal{L}(\mathcal{H}_{Q}).
    \label{eq:pauli-superoperator}
\end{equation}
For a Pauli operator \(\sigma\in\operatorname{Pauli}(Q)\), let
\(\operatorname{supp}(\sigma)\subseteq Q\) denote its qubit support.
We define the qubit support of \(\mathcal{S}_{\sigma,\tau}\) by
\begin{equation}
    \operatorname{supp}
    \left(
        \mathcal{S}_{\sigma,\tau}
    \right)
    :=
    \operatorname{supp}(\sigma)
    \cup
    \operatorname{supp}(\tau).
    \label{eq:pauli-superoperator-support}
\end{equation}
The set of Pauli superoperators acting on \(Q\) is
\begin{equation}
    \mathbb{S}(Q)
    :=
    \left\{
        \mathcal{S}_{\sigma,\tau}
        \mathrel{:}
        \sigma,\tau
        \in
        \operatorname{Pauli}(Q)
    \right\}.
    \label{eq:pauli-superoperator-set}
\end{equation}
\end{definition}

\begin{remark}[Coherent errors and off-diagonal Pauli terms]
A Pauli expansion is a linear decomposition, not an assumption about
the probability of Pauli errors. A stochastic Pauli channel has the form
\begin{equation}
    \mathcal N_{\mathrm{P}}(\rho)
    =
    \sum_{P\in\operatorname{Pauli}(Q)} p_P P\rho P,
    \qquad
    p_P\geq 0,\quad \sum_P p_P=1,
\end{equation}
which contains only diagonal Pauli terms
\(
\mathcal S_{P,P}.
\)

A coherent error can also contain off-diagonal terms
\(\mathcal S_{\sigma,\tau}\) with \(\sigma\ne\tau\).
For example, a single-qubit \(X\)-rotation through a real parameter
\(\theta\) is
\begin{equation}
U_\theta
=
e^{-i\theta X}
=
\cos\theta\,I-i\sin\theta\,X .
\end{equation} Its unitary channel satisfies
\begin{equation}
\begin{aligned}
\mathcal U_\theta(\rho)
={}&
\cos^2\theta\,\rho
+
\sin^2\theta\,X\rho X
\\
&+
i\cos\theta\sin\theta\,\rho X
-
i\cos\theta\sin\theta\,X\rho .
\end{aligned}
\end{equation}
Equivalently,
\begin{equation}
\begin{aligned}
\mathcal U_\theta
={}&
\cos^2\theta\,\mathcal S_{I,I}
+
\sin^2\theta\,\mathcal S_{X,X}
\\
&+
i\cos\theta\sin\theta\,\mathcal S_{I,X}
-
i\cos\theta\sin\theta\,\mathcal S_{X,I}.
\end{aligned}
\end{equation}
The off-diagonal terms \(\mathcal S_{I,X}\) and \(\mathcal S_{X,I}\)
describe interference between Pauli components.
\end{remark}

We use the following spanning property to express an arbitrary faulty
map through a prescribed nonzero ideal map. Allowing Pauli insertions
on both sides is essential for noninvertible operations such as
preparation and measurement.

\begin{proposition}[Spanning orbit of a nonzero superoperator]
\label{prop:pauli-superoperator-spanning-orbit}
Let
\begin{equation}
    \mathcal{M}
    \in
    \operatorname{SOp}(Q)
\end{equation}
be nonzero. Then
\begin{equation}
    \operatorname{span}_{\mathbb{C}}
    \left\{
        \mathcal{S}
        \circ
        \mathcal{M}
        \circ
        \mathcal{T}
        \mathrel{:}
        \mathcal{S},\mathcal{T}
        \in
        \mathbb{S}(Q)
    \right\}
    =
    \operatorname{SOp}(Q).
    \label{eq:pauli-superoperator-spanning-orbit}
\end{equation}
\end{proposition}

\begin{proof}
Set \(W=\mathcal L(\mathcal H_Q)\) and \(D=\dim W=4^{|Q|}\).
Under vectorization, \(\mathcal S_{\sigma,\tau}\) is represented by
\(\tau^{\mathsf T}\otimes\sigma\). Since the Pauli matrices form
a basis of \(\mathcal L(\mathcal H_Q)\), these \(D^2\) matrices
form a basis of \(\operatorname{SOp}(Q)=\mathcal L(W)\).
Choose a basis of \(W\), let \(E_{ij}\) be its matrix units, and
choose a nonzero matrix entry \(\mathcal M_{ab}\) of \(\mathcal M\).
For every \(i,j\),
\[
 E_{ia}\mathcal M E_{bj}=\mathcal M_{ab}E_{ij}.
\]
Both \(E_{ia}\) and \(E_{bj}\) are linear combinations of Pauli
superoperators. Thus every matrix unit \(E_{ij}\) belongs to the
span in Eq.~\eqref{eq:pauli-superoperator-spanning-orbit}, proving
the claim.
\end{proof}

\begin{definition}[Path map with Pauli faults (before/after insertions: {\cite[Definition~3.15]{HNP25}})]
\label{def:path-map-with-pauli-faults}
Fix a global fault support \(F \subseteq \operatorname{BL}\) and a directed path
\begin{equation}
    p
    =
    \left(
        u_0
        \xrightarrow{e_0}
        u_1
        \xrightarrow{e_1}
        \cdots
        \xrightarrow{e_{m-1}}
        u_m
    \right).
\end{equation}
For each internal vertex \(u\), define
\begin{equation}
    \mathbb{S}_{F,u}
    :=
    \left\{
        \mathcal{S}
        \in
        \mathbb{S}(Q_{\mathfrak{C}})
        \mathrel{:}
        \operatorname{supp}(\mathcal{S})
        \subseteq
        Q_{F,u}
    \right\}.
    \label{eq:pauli-superoperators-supported-on-faulty-layer}
\end{equation}
Thus, an element of \(\mathbb{S}_{F,u}\) acts nontrivially only on
\(Q_{F,u}\).

The set of \(F\)-supported Pauli-fault histories along \(p\) is
defined by
\begin{equation}
    \mathbb{S}_F(p)
    :=
    \prod_{i=0}^{m-1}
    \mathbb{S}_{F,u_i}.
    \label{eq:supported-pauli-fault-histories}
\end{equation}
Let
\begin{equation}
    \bar{\mathcal{S}}
    =
    \left(
        \mathcal{S}_0,
        \mathcal{S}_1,
        \ldots,
        \mathcal{S}_{m-1}
    \right),
    \qquad
    \bar{\mathcal{T}}
    =
    \left(
        \mathcal{T}_0,
        \mathcal{T}_1,
        \ldots,
        \mathcal{T}_{m-1}
    \right)
\end{equation}
be elements of \(\mathbb{S}_F(p)\).

The \emph{path map with Pauli faults} specified by \(F\)-supported
\(\bar{\mathcal{S}}\) and \(\bar{\mathcal{T}}\) is the linear map
\begin{equation}
    \mathcal{P}^{\operatorname{Pauli}}_
    {p\mid\bar{\mathcal{S}},\bar{\mathcal{T}}}
    :
    \mathcal{L}
    \left(
        \mathcal{H}_{Q_{\mathfrak{C}}}
    \right)
    \longrightarrow
    \mathcal{L}
    \left(
        \mathcal{H}_{Q_{\mathfrak{C}}}
    \right)
\end{equation}
defined by
\begin{align}
    \mathcal{P}^{\operatorname{Pauli}}_
    {p\mid\bar{\mathcal{S}},\bar{\mathcal{T}}}
    &:=
    \mathcal{S}_{m-1}
    \circ
    \mathcal{E}^{\operatorname{id}}_{e_{m-1}}
    \circ
    \mathcal{T}_{m-1}
    \circ
    \cdots
    \circ
    \mathcal{S}_1
    \circ
    \mathcal{E}^{\operatorname{id}}_{e_1}
    \circ
    \mathcal{T}_1
    \circ
    \mathcal{S}_0
    \circ
    \mathcal{E}^{\operatorname{id}}_{e_0}
    \circ
    \mathcal{T}_0.
    \label{eq:path-map-with-pauli-faults}
\end{align}

By construction, for every \(i\in\{0,\ldots,m-1\}\),
\begin{equation}
    \operatorname{supp}(\mathcal{S}_i)
    \subseteq
    Q_{F,u_i},
    \qquad
    \operatorname{supp}(\mathcal{T}_i)
    \subseteq
    Q_{F,u_i}.
    \label{eq:pauli-path-fault-support-condition}
\end{equation}
\end{definition}

The next lemma separates the circuit-qubit maps from their environment
coefficients. Its nonzero-component hypothesis concerns the ideal
instrument as a map, not the probability of that outcome for a
particular input state.
If \(\mathcal M_{\mathtt M,b}=0\), then every Pauli-inserted map
\(\mathcal S\circ\mathcal M_{\mathtt M,b}\circ\mathcal T\) is zero, even
though a fault may give outcome \(b\) a nonzero map.

\begin{lemma}[Pauli-fault expansion of a conditioned noisy path map]
\label{lem:conditioned-noisy-path-map-pauli-fault-expansion}
Consider the instant-adversarial conditioning-stable local-stochastic
noise model of
Definition~\ref{def:noise-adversarial-local-stochastic}. Assume that,
for every physical gate \(\mathtt M\) occurring in the fixed circuit
\(\mathfrak C\) and every \(b\in B_{\mathtt M}\), the ideal
instrument component is nonzero:
\begin{equation}
    \mathcal{M}_{\mathtt{M},b}
    \neq
    0.
    \label{eq:nonzero-ideal-instrument-components}
\end{equation}

Fix a global fault support \(F \subseteq \operatorname{BL}\) and a directed path
\begin{equation}
    p
    =
    \left(
        u_0
        \xrightarrow{e_0}
        u_1
        \xrightarrow{e_1}
        \cdots
        \xrightarrow{e_{m-1}}
        u_m
    \right).
\end{equation}
Then there exists a family of linear superoperators
\begin{equation}
    \mathcal{K}_{\bar{\mathcal{S}},\bar{\mathcal{T}}}
    :
    \mathcal{L}
    \left(
        \mathcal{H}_N
    \right)
    \longrightarrow
    \mathcal{L}
    \left(
        \mathcal{H}_N
    \right),
    \qquad
    \bar{\mathcal{S}},
    \bar{\mathcal{T}}
    \in
    \mathbb{S}_F(p),
    \label{eq:pauli-path-environment-coefficients}
\end{equation}
such that the noisy path map conditioned on \(F\) admits the
expansion
\begin{equation}
    \mathcal{P}_{p\mid F}
    =
    \sum_{
        \bar{\mathcal{S}},
        \bar{\mathcal{T}}
        \in
        \mathbb{S}_F(p)
    }
    \mathcal{P}^{\operatorname{Pauli}}_
    {p\mid\bar{\mathcal{S}},\bar{\mathcal{T}}}
    \otimes
    \mathcal{K}_{\bar{\mathcal{S}},\bar{\mathcal{T}}}.
    \label{eq:conditioned-noisy-path-map-pauli-fault-expansion}
\end{equation}
The coefficients may depend on \(F\), \(p\), and the noise-model and
realization data, but not on the input operator. They need not be
completely positive or trace preserving. The qubit factors are the
\(F\)-supported maps of Definition~\ref{def:path-map-with-pauli-faults}.
\end{lemma}

Proposition~\ref{prop:pauli-superoperator-spanning-orbit} gives the
layer expansion into Pauli insertions on the faulty qubit supports, with
coefficients acting on the environment.

\begin{proof}
We expand each faulty layer around its nonzero ideal component,
restore the nonfaulty factors, and compose along the path.

Fix
\begin{equation}
    i
    \in
    \{0,\ldots,m-1\}.
\end{equation}
For every faulty branch-location
\((u_i,\ell)\in F_{u_i}\), the ideal map
\begin{equation}
    \mathcal{M}_{u_i,\ell,\beta(e_i)_{\ell}}
\end{equation}
is nonzero by
Eq.~\eqref{eq:nonzero-ideal-instrument-components}. Because the
branch-locations within a layer have pairwise disjoint qubit
supports, their tensor product is well defined. Moreover, the tensor
product of finitely many nonzero linear maps is nonzero. Hence
\begin{equation}
    \bigotimes_{(u_i,\ell)\in F_{u_i}}
    \mathcal{M}_{u_i,\ell,\beta(e_i)_{\ell}}
    \neq
    0.
    \label{eq:nonzero-faulty-location-product}
\end{equation}
When \(F_{u_i}=\varnothing\), the empty tensor product is interpreted
as the identity superoperator on the one-dimensional operator space,
and is therefore also nonzero.

Proposition~\ref{prop:pauli-superoperator-spanning-orbit}, applied to
the qubit support \(Q_{F,u_i}\), implies that the family
\begin{equation}
    \left\{
        \mathcal{S}_i
        \circ
        \left(
            \bigotimes_{(u_i,\ell)\in F_{u_i}}
            \mathcal{M}_{u_i,\ell,\beta(e_i)_{\ell}}
        \right)
        \circ
        \mathcal{T}_i
        \mathrel{:}
        \mathcal{S}_i,
        \mathcal{T}_i
        \in
        \mathbb{S}(Q_{F,u_i})
    \right\}
    \label{eq:faulty-location-pauli-spanning-family}
\end{equation}
spans the full complex vector space of superoperators acting on
\(Q_{F,u_i}\).  Because the faulty-qubit operator space is finite dimensional, every
linear map on the faulty qubits and environment can be written as a
finite sum of qubit superoperators tensored with environment
superoperators. Expanding the qubit factors in this spanning family
gives
\begin{align}
    \mathcal{N}_{F,u_i,e_i}
    =
    \sum_{
        \mathcal{S}_i,
        \mathcal{T}_i
        \in
        \mathbb{S}(Q_{F,u_i})
    }
    &
    \left[
        \mathcal{S}_i
        \circ
        \left(
            \bigotimes_{(u_i,\ell)\in F_{u_i}}
            \mathcal{M}_{u_i,\ell,\beta(e_i)_{\ell}}
        \right)
        \circ
        \mathcal{T}_i
    \right]
    \otimes
    \mathcal{K}^{(i)}_{\mathcal{S}_i,\mathcal{T}_i},
    \label{eq:adversarial-layer-pauli-fault-expansion}
\end{align}
for suitable linear superoperators
\begin{equation}
    \mathcal{K}^{(i)}_{\mathcal{S}_i,\mathcal{T}_i}
    :
    \mathcal{L}
    \left(
        \mathcal{H}_N
    \right)
    \longrightarrow
    \mathcal{L}
    \left(
        \mathcal{H}_N
    \right).
\end{equation}
The expansion is an identity of linear maps, so it holds for inputs
correlated between the qubits and environment.

Substituting
Eq.~\eqref{eq:adversarial-layer-pauli-fault-expansion} into the
factorization
\begin{equation}
    \mathcal{E}_{e_i\mid F}
    =
    \left(
        \left(
            \bigotimes_{
                (u_i,\ell)
                \in
                \operatorname{BL}(u_i)\setminus F_{u_i}
            }
        \mathcal{M}_{u_i,\ell,\beta(e_i)_{\ell}}
        \right)
        \otimes
        \mathcal{N}_{F,u_i,e_i}
    \right)_{Q_{\mathfrak{C}}\cup\{N\}}
\end{equation}
gives
\begin{equation}
    \mathcal{E}_{e_i\mid F}
    =
    \sum_{
        \mathcal{S}_i,
        \mathcal{T}_i
        \in
        \mathbb{S}_{F,u_i}
    }
    \left(
        \mathcal{S}_i
        \circ
        \mathcal{E}^{\operatorname{id}}_{e_i}
        \circ
        \mathcal{T}_i
    \right)
    \otimes
    \mathcal{K}^{(i)}_{\mathcal{S}_i,\mathcal{T}_i}.
    \label{eq:noisy-edge-map-pauli-fault-expansion}
\end{equation}
Here, \(\mathcal{S}_i\) and \(\mathcal{T}_i\) are
extended by the identity superoperator on
\(Q_{\mathfrak{C}}\setminus Q_{F,u_i}\). This equality follows from
the disjointness of the faulty and nonfaulty branch-location
supports, together with the identity
\begin{equation}
    \mathcal{E}^{\operatorname{id}}_{e_i}
    =
    \left(
        \bigotimes_{\ell\in L_{u_i}}
        \mathcal{M}_{u_i,\ell,\beta(e_i)_{\ell}}
    \right)_{Q_{\mathfrak{C}}}.
\end{equation}

Composing the edge-map expansions along \(p\), we obtain
\begin{align}
    \mathcal{P}_{p\mid F}
    &=
    \mathcal{E}_{e_{m-1}\mid F}
    \circ
    \cdots
    \circ
    \mathcal{E}_{e_0\mid F}
    \nonumber
    \\
    &=
    \sum_{
        \bar{\mathcal{S}},
        \bar{\mathcal{T}}
        \in
        \mathbb{S}_F(p)
    }
    \mathcal{P}^{\operatorname{Pauli}}_
    {p\mid\bar{\mathcal{S}},\bar{\mathcal{T}}}
    \otimes
    \left(
        \mathcal{K}^{(m-1)}_
        {\mathcal{S}_{m-1},\mathcal{T}_{m-1}}
        \circ
        \cdots
        \circ
        \mathcal{K}^{(0)}_
        {\mathcal{S}_0,\mathcal{T}_0}
    \right).
    \label{eq:composed-edge-pauli-fault-expansions}
\end{align}
Define
\begin{equation}
    \mathcal{K}_{\bar{\mathcal{S}},\bar{\mathcal{T}}}
    :=
    \mathcal{K}^{(m-1)}_
    {\mathcal{S}_{m-1},\mathcal{T}_{m-1}}
    \circ
    \cdots
    \circ
    \mathcal{K}^{(0)}_
    {\mathcal{S}_0,\mathcal{T}_0}.
    \label{eq:composed-environment-coefficient}
\end{equation}
Substitution of this definition into
Eq.~\eqref{eq:composed-edge-pauli-fault-expansions} yields
Eq.~\eqref{eq:conditioned-noisy-path-map-pauli-fault-expansion}.
\end{proof}

The lemma is deterministic for each fixed \(F\) and path.
Its proof uses the spatial support of each faulty operation and the
nonzero ideal components, but not the probability bound on \(F\).
Conditioning stability enters later when these fixed-support
identities are combined with probabilities of bad supports.

\section{Generalized quantum gates and circuits}
\label{sec:generalised-quantum-gates-and-circuits}

{This section extends the circuit description to gates whose input and
output qubit supports may differ. We use finite-outcome quantum
instruments with separate input and output
spaces~\cite{Ozawa2001,ChiribellaEtAl2009Instruments}
to describe such gates, including state preparation and destructive
measurement. Building on this description, we formulate static and
adaptive circuits whose active qubit supports may change during
execution. The associated path maps describe the quantum evolution
along individual execution histories.}

Fix a finite ambient set \(Q_{\mathrm L}\) of qubit labels, with
\(\mathcal H_q\cong\mathbb C^2\) for each \(q\in Q_{\mathrm L}\).
The subscript \(\mathrm L\) denotes logical, anticipating the use of this
formalism for logical gates and circuits. For \(R\subseteq Q_{\mathrm L}\),
write \(\mathcal H_R=\bigotimes_{q\in R}\mathcal H_q\), with
\(\mathcal H_{\varnothing}=\mathbb C\). Fix an ordering of
\(Q_{\mathrm L}\) for all interface tensor products. We reuse the symbols
\(\mathtt M\), \(C\), and \(\mathfrak C\) for generalized gates,
static circuits, and dynamic circuits within this section.

\begingroup
\tcbset{use color stack,lines before break=4}

\subsection{Generalized gates and static circuits}
\label{subsec:generalised-gates-and-static-circuits}

A generalized gate specifies the quantum systems it receives and
returns as well as its classical outcomes. We use these separate
interfaces to define static circuits whose active qubit set can change
between layers. The layer supports are determined entirely by the
assigned gates, so preparation, retention, and discarding are explicit
operations in the circuit.

\begin{definition}[Generalized gate]
\label{def:generalised-gate}
A \emph{generalized gate} is a tuple
\begin{equation}
 \mathtt M=
 \left(Q_{\mathtt M,\mathrm{in}},Q_{\mathtt M,\mathrm{out}},
       B_{\mathtt M},\{\mathcal M_{\mathtt M,b}:b\in B_{\mathtt M}\}\right),
 \label{eq:generalised-gate-tuple}
\end{equation}
where \(Q_{\mathtt M,\mathrm{in}},Q_{\mathtt M,\mathrm{out}}\subseteq Q_{\mathrm L}\)
are its input and output qubit supports, \(B_{\mathtt M}\) is a
finite nonempty outcome set, and, for each \(b\in B_{\mathtt M}\),
\begin{equation}
 \mathcal M_{\mathtt M,b}:
 \mathcal L(\mathcal H_{Q_{\mathtt M,\mathrm{in}}})
   \longrightarrow
 \mathcal L(\mathcal H_{Q_{\mathtt M,\mathrm{out}}})
 \label{eq:generalised-gate-branch-map-type}
\end{equation}
is completely positive and trace nonincreasing. The sum
\(\sum_{b\in B_{\mathtt M}}\mathcal M_{\mathtt M,b}\) is trace
preserving. A gate with a single outcome uses \(B_{\mathtt M}=\{*\}\).
\end{definition}

For a normalized input \(\rho\) on
\(\mathcal H_{Q_{\mathtt M,\mathrm{in}}}\), outcome \(b\) has
probability \(\operatorname{Tr}[\mathcal M_{\mathtt M,b}(\rho)]\).
Dividing the branch output by this probability, when it is positive,
gives a normalized state on \(\mathcal H_{Q_{\mathtt M,\mathrm{out}}}\).
The two supports may overlap or be empty; no equality of their
cardinalities is required.

In particular, creation and removal of qubits are part of the gate
data. For \(R\subseteq Q_{\mathrm L}\) and a normalized state
\(\rho_R\in\mathsf D(\mathcal H_R)\), preparation has input
\(\varnothing\), output \(R\), and the single branch map
\begin{equation}
 \mathcal M_{\mathtt P_{\rho_R},*}(z)=z\rho_R,
 \qquad z\in\mathbb C.
 \label{eq:generalised-preparation-map}
\end{equation}
Discarding has input \(R\), output \(\varnothing\), and map
\begin{equation}
 \mathcal M_{\mathtt D_R,*}(X)=\operatorname{Tr}(X),
 \qquad X\in\mathcal L(\mathcal H_R).
 \label{eq:generalised-discard-map}
\end{equation}
A destructive measurement of \(q\in Q_{\mathrm L}\) in the computational
basis has input \(\{q\}\), output \(\varnothing\), outcome set
\(\{0,1\}\), and maps
\begin{equation}
 \mathcal M_{\mathtt Z_q,b}(X)
    =\operatorname{Tr}[|b\rangle\langle b|_qX],
 \qquad b\in\{0,1\}.
 \label{eq:generalised-destructive-measurement-map}
\end{equation}
The empty output is the scalar space \(\mathbb C\); the
measurement result is retained as its classical outcome label.

We keep the foliated location sets and time slots of
Definition~\ref{def:foliated-location-set}. Write
\(\operatorname{Gates}_{\mathrm L}\) for the generalized gates of
Definition~\ref{def:generalised-gate}. A static schedule now has a
separate input and output support at each time slot.

\begin{definition}[Generalized static circuit]
\label{def:generalised-static-circuit}
Let \(t_{\mathrm i},t_{\mathrm f}\in\mathbb Z_{\geq0}\) with
\(t_{\mathrm i}<t_{\mathrm f}\). A \emph{generalized static circuit}
is a tuple
\begin{equation}
 C=(L,T,\mathtt M_\bullet),
 \label{eq:generalised-static-circuit-tuple}
\end{equation}
where \((L,T)\) is a foliated location set between these time steps
and \(\mathtt M_\bullet:L\to\operatorname{Gates}_{\mathrm L}\) assigns a
generalized gate to each location. For every
\(t\in\{t_{\mathrm i}+1,\ldots,t_{\mathrm f}\}\), let
\(L(t)=T^{-1}(t)\). Distinct locations in \(L(t)\) have disjoint
input supports and disjoint output supports:
\begin{equation}
 Q_{\mathtt M_\ell,a}\cap Q_{\mathtt M_{\ell'},a}=\varnothing,
 \qquad a\in\{\mathrm{in},\mathrm{out}\},\quad
 \ell,\ell'\in L(t),\quad\ell\ne\ell'.
 \label{eq:generalised-layer-disjoint-supports}
\end{equation}
Define the layer interfaces by
\begin{equation}
 Q_{C,a}(t):=\bigsqcup_{\ell\in L(t)}Q_{\mathtt M_\ell,a},
 \qquad a\in\{\mathrm{in},\mathrm{out}\}.
 \label{eq:generalised-static-layer-supports}
\end{equation}
Successive layers satisfy
\begin{equation}
 Q_{C,\mathrm{out}}(t)=Q_{C,\mathrm{in}}(t+1),
 \qquad t_{\mathrm i}+1\leq t<t_{\mathrm f}.
 \label{eq:generalised-static-interface-consistency}
\end{equation}
The circuit input and output supports are
\begin{equation}
 Q_{C,\mathrm{in}}:=Q_{C,\mathrm{in}}(t_{\mathrm i}+1),
 \qquad Q_{C,\mathrm{out}}:=Q_{C,\mathrm{out}}(t_{\mathrm f}).
 \label{eq:generalised-static-boundary-supports}
\end{equation}
\end{definition}

Disjointness is required separately at the two interfaces; an input
label of one gate may be an output label of another. Input and output
tensor factors are ordered separately at their respective boundaries. Equation~\eqref{eq:generalised-static-layer-supports}
accounts for every input and output qubit of a layer. There is no
implicit identity map on qubits omitted from its gates. To retain a
qubit, the schedule must assign a gate with that qubit in its output.
An empty layer has empty input and output supports. The ambient set
\(Q_{\mathrm L}\) lists the available labels and is not itself a fixed circuit
interface.

The gate instruments determine the layer and circuit maps. Define
\begin{equation}
 B_C(t):=\prod_{\ell\in L(t)}B_{\mathtt M_\ell},
 \qquad B_C:=\prod_{\ell\in L}B_{\mathtt M_\ell}.
 \label{eq:generalised-static-outcome-sets}
\end{equation}
For \(\boldsymbol b_t=(b_\ell)_{\ell\in L(t)}\in B_C(t)\), the
layer map is
\begin{equation}
 \mathcal M_{C,t,\boldsymbol b_t}
    :=\bigotimes_{\ell\in L(t)}\mathcal M_{\mathtt M_\ell,b_\ell}:
 \mathcal L(\mathcal H_{Q_{C,\mathrm{in}}(t)})
   \longrightarrow\mathcal L(\mathcal H_{Q_{C,\mathrm{out}}(t)}).
 \label{eq:generalised-static-layer-map}
\end{equation}
The tensor factors at each boundary follow the fixed label ordering.
The empty tensor product is the identity map on \(\mathbb C\).
For a full outcome tuple \(\boldsymbol b=(b_\ell)_{\ell\in L}\in B_C\),
write \(\boldsymbol b_t\) for its restriction to \(L(t)\) and set
\begin{equation}
 \mathcal M_{C,\boldsymbol b}
   :=\mathcal M_{C,t_{\mathrm f},\boldsymbol b_{t_{\mathrm f}}}
           \circ\cdots\circ
     \mathcal M_{C,t_{\mathrm i}+1,\boldsymbol b_{t_{\mathrm i}+1}}:
 \mathcal L(\mathcal H_{Q_{C,\mathrm{in}}})
      \longrightarrow\mathcal L(\mathcal H_{Q_{C,\mathrm{out}}}).
 \label{eq:generalised-static-circuit-map}
\end{equation}
The interface equalities in
Eq.~\eqref{eq:generalised-static-interface-consistency} make every
composition in this formula well defined. Each branch map is
completely positive and trace nonincreasing. Summing over a layer's
outcomes gives the tensor product of its gates' trace-preserving
sums. Distributing composition over the finite sums then shows that
\(\sum_{\boldsymbol b\in B_C}\mathcal M_{C,\boldsymbol b}\) is
trace preserving. Thus the circuit defines an instrument between
its two boundary Hilbert spaces.

This schedule is fixed before its outcomes are observed. In a dynamic
circuit, the observed tuple instead selects the next layer, while the
same interface condition ensures that its input is the quantum output
just produced.

\endgroup

\begingroup
\tcbset{use color stack,lines before break=4}

\subsection{Generalized dynamic circuits and path maps}
\label{subsec:generalised-dynamic-circuits-and-path-maps}

We now allow the next generalized layer to depend on the outcome
history. The assigned vertex circuits induce the quantum interface
at every vertex, including terminal vertices.
Matching these interfaces makes the edge maps composable along each
path. We then show that their traces give a normalized distribution
of complete executions, even when different leaves retain different
qubit sets.

\begin{definition}[Generalized dynamic circuit]
\label{def:generalised-dynamic-circuit}
A \emph{generalized dynamic circuit} between time steps
\(t_{\mathrm i}\) and \(t_{\mathrm f}\) is a tuple
\begin{equation}
 \mathfrak C=(\mathscr T,T,\beta,C_\bullet),
 \label{eq:generalised-dynamic-circuit-tuple}
\end{equation}
where \((\mathscr T,T,\beta)\), with \(\mathscr T=(V,E)\), is an
adaptive branch tree of Definition~\ref{def:adaptive-branch-tree}.
For each internal vertex \(u\), the assignment \(C_\bullet\)
specifies a generalized static circuit between time steps \(T(u)\)
and \(T(u)+1\):
\begin{equation}
 C_u=(L_u,T_u,\mathtt M_{u,\bullet}),
 \qquad T_u(\ell)=T(u)+1\quad(\ell\in L_u).
 \label{eq:generalised-vertex-layer-circuit}
\end{equation}
The vertex supports are induced by these circuits. For each internal
vertex \(u\), set
\begin{equation}
 Q_u:=Q_{C_u,\mathrm{in}}.
 \label{eq:generalised-vertex-input-consistency}
\end{equation}
For a leaf \(\mu\) with parent \(u\), set
\(Q_\mu:=Q_{C_u,\mathrm{out}}\). The assignment
\(C_\bullet\) must satisfy
\begin{align}
 Q_{C_u,\mathrm{out}}&=Q_v\quad\text{for every }v\in\operatorname{Ch}(u),
 \label{eq:generalised-edge-interface-consistency}\\
 B_u&=B_{C_u}.
 \label{eq:generalised-vertex-outcome-set}
\end{align}

Here \(B_u\) is the outcome set of the adaptive branch tree, so its
outgoing edge labels enumerate every vertex-layer outcome tuple
exactly once. A leaf has an induced output support, but no vertex
circuit. The input support of \(\mathfrak C\) is \(Q_r\), where
\(r\) is the root; each leaf \(\mu\) has output support \(Q_\mu\).
\end{definition}

The vertex \(u\) determines the outcome history \(h(u)\), as in
Eq.~\eqref{eq:history-update}. Its assigned layer may therefore
depend on that history. Since a generalized gate has a fixed output
support for all its outcomes,
Eq.~\eqref{eq:generalised-edge-interface-consistency} gives the
same induced qubit support to all children of \(u\). Their subsequent layers
can nevertheless differ, and the active support may change at the
next step. In particular, supports can differ between leaves.

The branch-location sets keep their earlier meaning:
\begin{equation}
 \operatorname{BL}(u):=\{u\}\times L_u,
 \qquad\operatorname{BL}:=\bigsqcup_{u\in V_{\mathrm{int}}}\operatorname{BL}(u).
 \label{eq:generalised-branch-location-sets}
\end{equation}
At location \((u,\ell)\), the input and output qubits are the two
supports in the tuple for \(\mathtt M_{u,\ell}\). All the active
qubits at that step are accounted for by those tuples.

\begin{definition}[Generalized edge and path maps (composition rule: {\cite[Definition~3.11]{HNP25}})]
\label{def:generalised-edge-and-path-maps}
Let \(\mathfrak C\) be a generalized dynamic circuit. For an edge
\(e=(u,v)\in E\), write
\(\beta(e)=(\beta(e)_\ell)_{\ell\in L_u}\). Its \emph{ideal edge map}
is
\begin{equation}
 \mathcal E^{\mathrm{id}}_e
   :=\mathcal M_{C_u,\beta(e)}
    =\bigotimes_{\ell\in L_u}
         \mathcal M_{\mathtt M_{u,\ell},\beta(e)_\ell}:
 \mathcal L(\mathcal H_{Q_u})\longrightarrow\mathcal L(\mathcal H_{Q_v}).
 \label{eq:generalised-ideal-edge-map}
\end{equation}
For a directed path of length \(m\geq1\),
\begin{equation}
 p=(u_0\xrightarrow{e_0}u_1\xrightarrow{e_1}\cdots
                         \xrightarrow{e_{m-1}}u_m),
 \label{eq:generalised-directed-path}
\end{equation}
the \emph{ideal path map} is
\begin{equation}
 \mathcal P^{\mathrm{id}}_p
    :=\mathcal E^{\mathrm{id}}_{e_{m-1}}\circ\cdots
                                  \circ\mathcal E^{\mathrm{id}}_{e_0}:
 \mathcal L(\mathcal H_{Q_{u_0}})\longrightarrow
                                      \mathcal L(\mathcal H_{Q_{u_m}}).
 \label{eq:generalised-ideal-path-map}
\end{equation}
A path from the root to a leaf is \emph{complete}.
\end{definition}

The interfaces in Definition~\ref{def:generalised-dynamic-circuit}
ensure that the codomain of each edge map equals the domain of the
next one. Every edge and path map is completely positive and trace
nonincreasing. For an input state
\(\rho\in\mathsf D(\mathcal H_{Q_{u_0}})\), the unnormalized output
on \(p\) is \(\mathcal P^{\mathrm{id}}_p(\rho)\), a positive
operator on \(\mathcal H_{Q_{u_m}}\), with probability
\begin{equation}
 \Pr_p(\rho):=\operatorname{Tr}[\mathcal P^{\mathrm{id}}_p(\rho)].
 \label{eq:generalised-path-probability}
\end{equation}
This is the probability of the specified outcome sequence conditional
on the input at \(u_0\). When it is positive, division by \(\Pr_p(\rho)\)
gives the conditional output state.

We can express normalization without identifying the Hilbert spaces
at different leaves. Let \(p_\mu\) be the complete path to leaf
\(\mu\). Its trace-dual map
\((\mathcal P^{\mathrm{id}}_{p_\mu})^\dagger\) acts from
\(\mathcal L(\mathcal H_{Q_\mu})\) to
\(\mathcal L(\mathcal H_{Q_r})\). The complete-path effects
therefore all act on the root input space and satisfy
\begin{equation}
 E_\mu:=
   (\mathcal P^{\mathrm{id}}_{p_\mu})^\dagger(\mathbb I_{Q_\mu})\geq0,
 \qquad
 \sum_{\mu\in V_{\mathrm{leaf}}}E_\mu=\mathbb I_{Q_r}.
 \label{eq:generalised-complete-path-normalization}
\end{equation}
To prove the sum identity, assign \(D_\mu=\mathbb I_{Q_\mu}\) at
each leaf and recursively define \(D_u\in\mathcal L(\mathcal H_{Q_u})\) by
\[
 D_u=\sum_{v\in\operatorname{Ch}(u)}
          (\mathcal E^{\mathrm{id}}_{(u,v)})^\dagger(D_v).
\]
If every child has \(D_v=\mathbb I_{Q_v}\), the vertex-layer
instrument is trace preserving when its outcomes are summed, so
\(D_u=\mathbb I_{Q_u}\). Backward induction on the finite tree
gives \(D_r=\mathbb I_{Q_r}\). Expanding this recursion expresses
\(D_r\) as the sum of the complete-path effects in
Eq.~\eqref{eq:generalised-complete-path-normalization}.
Consequently \(\sum_\mu \Pr_{p_\mu}(\rho)=1\) for every normalized
root input, including when leaves occur at different times or have
different output supports.

\endgroup

\section{Fault tolerance of dynamic circuits}
\label{sec:fault-tolerance-of-dynamic-circuits}

{Adaptive circuits use measurement results to choose later operations,
so fault tolerance must control both encoded quantum states and the
logical outcomes driving those choices.
Building on the composable framework of Refs.~\cite{Nguyen,HNP25}, we
formulate deterministic gadget conditions for explicit physical circuit
trees and codes with gauge registers.
Each complete physical measurement record, represented by a leaf \(\mu\),
is assigned a logical outcome \(\omega(\mu)\) by a prescribed map.
This outcome identifies the corresponding branch map of the target logical gate.
Fault goodness is checked using the faults on that path's branch locations.
Thus, the same global fault support may be good on one path and bad on another.
Section~\ref{sec:logical-error-model} analyzes fault probabilities.

To describe encoded interfaces, input and output code types specify the
logical and gauge registers, decoders, and correctable error supports.
A good fault-tolerant gadget then implements its target logical
gate on inputs satisfying the input code type's prescribed avoidance conditions.
Motivated by Ref.~\cite{Zhang2026Accelerating}, we also define noisy
state-preparation gadgets to distinguish encoding protection from logical accuracy.
Avoiding a primary bad-support family guarantees a validly encoded output
for any physical input, while additionally avoiding supplementary fault
families restricts which logical qubits can suffer logical errors.
Finally, following reversible-decoder methods~\cite{AGP06,CFG24,HNP25},
we prove decoupling identities that separate the logical action from linear
residual maps on the joint gauge, syndrome, and auxiliary physical registers.}

\subsection{Code types}
\label{subsec:code-types}

Composing fault-tolerant gadgets requires a common description of
the logical information stored in a code block and the physical errors
that the block can tolerate. A code type provides this description by
specifying the physical qubits, a reversible decoder that separates
logical, gauge, and syndrome degrees of freedom, and a family of excluded error
supports. We first define these data and show that correctable deviations
leave the logical operator unchanged while modifying only the joint gauge and syndrome operator. We then extend this decoupling statement to auxiliary physical and
reference systems and show how code types combine across disjoint
blocks. These results provide the input and output conditions used in
the gadget definitions that follow.

\begin{definition}[$\mathcal{B}$-avoiding sets; {\cite[Definition~2.1]{HNP25}}]
\label{def:B-avoiding-set}
Let \(\Omega\) be a set, write \(2^\Omega\) for its power set, and let
\begin{equation}
    \mathcal{B}
    \subseteq
    2^\Omega
    \label{eq:bad-set-family}
\end{equation}
be a family of designated \emph{bad sets}.

A subset \(F\subseteq\Omega\) is called
\emph{\(\mathcal{B}\)-avoiding} if it contains no member of
\(\mathcal{B}\); that is,
\begin{equation}
    B
    \nsubseteq
    F
    \qquad
    \text{for every }
    B\in\mathcal{B}.
    \label{eq:B-avoiding-condition}
\end{equation}
Equivalently,
\begin{equation}
    \mathcal{B}
    \cap
    2^F
    =
    \varnothing.
    \label{eq:B-avoiding-equivalent-condition}
\end{equation}

The family of all \(\mathcal{B}\)-avoiding subsets of \(\Omega\) is
denoted by
\begin{align}
    \operatorname{Avoid}_{\Omega}(\mathcal{B})
    &:=
    \left\{
        F\subseteq\Omega
        \mathrel{:}
        B\nsubseteq F
        \text{ for every }
        B\in\mathcal{B}
    \right\}.
    \label{eq:B-avoiding-family}
\end{align}
\end{definition}

The avoiding condition lets us specify correctable supports without
restricting them to a bound on the number of erroneous qubits. For
example, if \(\Omega\) is finite and \(t\) is an integer with
\(0\leq t<|\Omega|\), choosing
\(\mathcal{B}=\{B\subseteq\Omega:|B|=t+1\}\) gives precisely the
supports of size at most \(t\). Other choices can account for the
geometry of the support. We next specify how an error on such a support
acts on an operator, including one correlated with a reference.

\begin{definition}[\(\mathcal{B}\)-avoiding deviation; without a reference: {\cite[Definition~4.1]{HNP25}}]
\label{def:reference-extension-of-avoiding-deviation}
Let \(Q_{\mathrm P}\) be a finite set of qubits, let
\(\mathcal{B} \subseteq 2^{Q_{\mathrm P}}\)
be a family of \emph{bad supports},
and let \(Q_{\mathrm R}\) be a finite set of reference qubits disjoint
from \(Q_{\mathrm P}\), with Hilbert space \(\mathcal H_{Q_{\mathrm R}}\).
For
\(\sigma,\tilde{\sigma} \in \mathcal{L} (\mathcal{H}_{Q_{\mathrm P}}\otimes \mathcal H_{Q_{\mathrm R}})\),
we write
\(\sigma \preceq_{\mathcal{B}}^{Q_{\mathrm P}} \tilde{\sigma}\)
and say that \(\tilde{\sigma}\) is a
\emph{\(Q_{\mathrm P}\)-supported \(\mathcal{B}\)-avoiding deviation} of
\(\sigma\) if there exist a support
\(F \in \operatorname{Avoid}_{Q_{\mathrm P}} (\mathcal{B})\)
and a linear map
\(\mathcal{N}_{F} : \mathcal{L} (\mathcal{H}_{F}) \to \mathcal{L} (\mathcal{H}_{F})\)
such that
\begin{equation}
    \tilde{\sigma}
    =
    \left[
        \left(
            \operatorname{id}_{Q_{\mathrm P}\setminus F}
            \otimes
            \mathcal{N}_{F}
        \right)
        \otimes
        \operatorname{id}_{Q_{\mathrm R}}
    \right]
    (\sigma).
    \label{eq:reference-preserving-avoiding-deviation}
\end{equation}
The deviation acts on \(F\) and leaves \(Q_{\mathrm R}\) untouched, even when
the input operator couples the block to the reference. No positivity or trace-preservation condition
is imposed on \(\mathcal{N}_{F}\).

For operators on \(Q_{\mathrm P}\) alone, take
\(Q_{\mathrm R}=\varnothing\).
Any finite-dimensional reference system can be embedded in a qubit register.
\end{definition}

\begin{figure}[tbp]
  \centering
  \includegraphics[width=\linewidth,height=0.67\textheight,keepaspectratio]{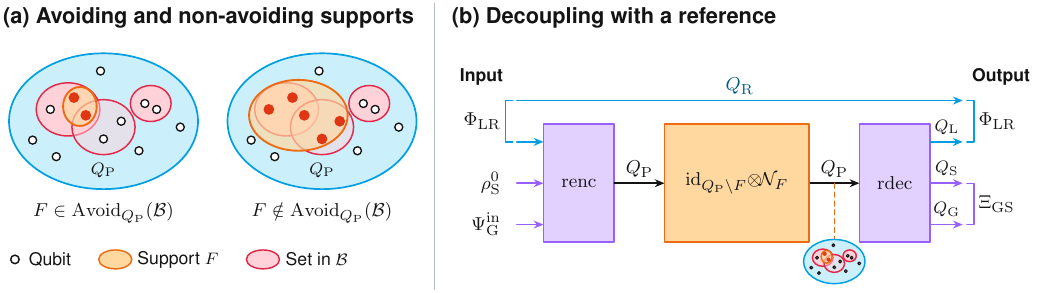}
  \caption{%
Avoiding supports and error decoupling with a reference.
(a) Red outlines mark the sets in $\mathcal B$. The orange support $F$
avoids $\mathcal B$ precisely when it contains none of these sets.
(b) The syndrome is initialized to $\rho_{\mathrm S}^0$. Between reversible
encoding and decoding, $\mathcal N_F$ acts only on an avoiding support
$F\subseteq Q_{\mathrm P}$, leaving the reference $Q_{\mathrm R}$ untouched.
Decoding preserves the joint logical--reference operator
$\Phi_{\mathrm{LR}}$ and leaves a gauge--syndrome operator
$\Xi_{\mathrm{GS}}$ independent of $\Phi_{\mathrm{LR}}$
(Corollary~\ref{cor:generalised-decoupling-of-errors} with
$Q_{\mathrm A}=\varnothing$).
The inset shows $F$ on the physical block before decoding.
}\label{fig:revised-code-decoupling}
\end{figure}

Fig.~\ref{fig:revised-code-decoupling}(a) illustrates how an error support can overlap a bad support without containing it.

Error expansions contain maps that need not be quantum channels
and operators that need not be normalized states. We therefore allow
arbitrary linear deviations and formulate correctability as an operator
identity. A code
type fixes both the encoded subspace and the decoder with respect to
which this identity holds; the encoded subspace alone does not specify
how errors outside it are decoded.

\begin{definition}[Code type; gauge-free correctability condition: {\cite[Definition~4.2]{HNP25}}]
\label{def:code-type}

Fix a quantum code space \(\mathcal C\) of dimension \(2^{k+g}\)
on \(n\) physical qubits \(Q_{\mathrm P}\subseteq Q\). The label sets
\(Q_{\mathrm L}, Q_{\mathrm G}, Q_{\mathrm S}\) for logical, gauge, and
syndrome qubits are pairwise disjoint and disjoint from \(Q\).
Their sizes are \(k\), \(g\), and \(r=n-k-g\), respectively.
The logical and gauge registers both participate in encoding. The logical register carries the protected information.
For disjoint qubit sets \(Q_A,Q_B\), write \(Q_{AB}:=Q_A\sqcup Q_B\).
The same convention applies to unions of more registers. An empty register has Hilbert space \(\mathbb C\).
A \emph{code type} for \(\mathcal{C}\) on \(Q_{\mathrm P}\) is a tuple
\begin{equation}
    \operatorname{ctype}
    =
    \left(
        Q_{\mathrm P},
        Q_{\mathrm L},
        Q_{\mathrm G},
        Q_{\mathrm S},
        U,
        \mathcal{B}
    \right),
    \label{eq:code-type}
\end{equation}
with the following data and the validity requirements stated below.

\begin{enumerate}
    \item The Hilbert space of the physical code block is
    \begin{equation}
        \mathcal{H}_{Q_{\mathrm P}}
        =
        \bigotimes_{q\in Q_{\mathrm P}}
        \mathcal{H}_{q}
        \cong
        \left(
            \mathbb{C}^{2}
        \right)^{\otimes n}.
        \label{eq:code-block-physical-hilbert-space}
    \end{equation}

    \item The logical support \(Q_{\mathrm L}\) determines the Hilbert space
    \begin{equation}
        \mathcal H_{Q_{\mathrm L}}
        =\bigotimes_{q\in Q_{\mathrm L}}\mathcal H_q
        \cong (\mathbb C^2)^{\otimes k}.
        \label{eq:code-type-logical-hilbert-space}
    \end{equation}

    \item The gauge support \(Q_{\mathrm G}\) determines the Hilbert space
    \begin{equation}
        \mathcal H_{Q_{\mathrm G}}=\bigotimes_{q\in Q_{\mathrm G}}\mathcal H_q\cong(\mathbb C^2)^{\otimes g}.
        \label{eq:code-type-gauge-hilbert-space}
    \end{equation}

    \item The syndrome support \(Q_{\mathrm S}\) determines the
    Hilbert space
    \begin{equation}
        \mathcal H_{Q_{\mathrm S}}
        =\bigotimes_{q\in Q_{\mathrm S}}\mathcal H_q
        \cong(\mathbb C^2)^{\otimes r}.
        \label{eq:code-type-syndrome-hilbert-space}
    \end{equation}

    \item The decoding unitary is
    \begin{equation}
        U
        :
        \mathcal{H}_{Q_{\mathrm P}}
        \longrightarrow
        \mathcal H_{Q_{\mathrm{LGS}}}.
        \label{eq:code-type-decoding-unitary}
    \end{equation}

    \item The family
    \begin{equation}
        \mathcal{B}
        \subseteq
        2^{Q_{\mathrm P}}
        \label{eq:code-type-bad-error-supports}
    \end{equation}
    is a family of \emph{bad supports}.
\end{enumerate}

Let
\(|0\rangle_{\mathrm S} = |0\rangle^{\otimes r} \in \mathcal H_{Q_{\mathrm S}}\),
and define the standard zero-syndrome state by
\begin{equation}
    \rho^{0}_{\mathrm S}
    =
    |0\rangle\langle 0|_{\mathrm S}
    \in
    \mathsf D
    \left(
        \mathcal H_{Q_{\mathrm S}}
    \right).
    \label{eq:code-type-zero-syndrome-state}
\end{equation}
The decoding unitary must identify the given code space with the
zero-syndrome subspace:
\begin{equation}
    \mathcal C=U^\dagger\bigl(\mathcal H_{Q_{\mathrm{LG}}}\otimes\operatorname{span}\{|0\rangle_{\mathrm S}\}\bigr)
    \subseteq\mathcal H_{Q_{\mathrm P}}.
    \label{eq:code-space-of-code-type}
\end{equation}

The \emph{reversible encoding channel} is
\(\operatorname{renc} : \mathcal{L} (\mathcal H_{Q_{\mathrm{LGS}}}) \to \mathcal{L} (\mathcal{H}_{Q_{\mathrm P}})\)
defined by
\begin{equation}
    \operatorname{renc}(X)=U^\dagger X U.
    \label{eq:code-type-reversible-encoding-map}
\end{equation}
Its inverse, the \emph{reversible decoding channel}, is
\(\operatorname{rdec} : \mathcal{L} (\mathcal{H}_{Q_{\mathrm P}}) \to \mathcal{L} (\mathcal H_{Q_{\mathrm{LGS}}})\)
defined by
\begin{equation}
    \operatorname{rdec}(Y)=U Y U^\dagger.
    \label{eq:code-type-reversible-decoding-map}
\end{equation}

The \emph{encoding channel} associated with
\(\operatorname{ctype}\) is
\(\operatorname{enc} : \mathcal L(\mathcal H_{Q_{\mathrm{LG}}}) \to \mathcal{L} (\mathcal{H}_{Q_{\mathrm P}})\)
defined by
\begin{equation}
    \operatorname{enc}(Z):=\operatorname{renc}(Z\otimes\rho^{0}_{\mathrm S})=U^\dagger(Z\otimes\rho^{0}_{\mathrm S})U.
    \label{eq:code-type-encoding-map}
\end{equation}
The \emph{decoding channel} associated with
\(\operatorname{ctype}\) is
\(\operatorname{dec} : \mathcal{L} (\mathcal{H}_{Q_{\mathrm P}}) \to \mathcal{L} (\mathcal H_{Q_{\mathrm{LG}}})\)
defined by
\begin{equation}
    \operatorname{dec}(\sigma):=\operatorname{Tr}_{Q_{\mathrm S}}[\operatorname{rdec}(\sigma)]=\operatorname{Tr}_{Q_{\mathrm S}}[U\sigma U^\dagger],
    \label{eq:code-type-decoding-map}
\end{equation}
where \(\operatorname{Tr}_{Q_{\mathrm S}}\) denotes the partial trace over
\(\mathcal H_{Q_{\mathrm S}}\).

The tuple is valid only if its decoding channel corrects every
\(\mathcal{B}\)-avoiding deviation in the following sense. For every
logical operator
\(\Phi_{\mathrm L}\in\mathcal L(\mathcal H_{Q_{\mathrm L}})\),
every gauge operator
\(\Psi_{\mathrm G}^{\mathrm{in}}\in\mathcal L(\mathcal H_{Q_{\mathrm G}})\),
and every \(\mathcal{B}\)-avoiding deviation
\begin{equation}
    \operatorname{enc}(\Phi_{\mathrm L}\otimes\Psi_{\mathrm G}^{\mathrm{in}})
    \preceq^{Q_{\mathrm P}}_{\mathcal{B}}
    \tilde{\sigma},
    \qquad
    \tilde{\sigma}
    \in
    \mathcal{L}
    \left(
        \mathcal{H}_{Q_{\mathrm P}}
    \right),
\end{equation}
there exists a gauge operator
\(\Psi_{\mathrm{G}}^{\mathrm{out}}\in\mathcal L(\mathcal H_{Q_{\mathrm G}})\)
such that
\begin{equation}
    \operatorname{dec}
    \left(
        \tilde{\sigma}
    \right)
    =
    \Phi_{\mathrm L}\otimes\Psi_{\mathrm{G}}^{\mathrm{out}}.
    \label{eq:code-type-error-correction-condition}
\end{equation}
\end{definition}

The family \(\mathcal{B}\) specifies a sufficient condition for
correctability: containing a designated bad support places an error
outside the guarantee, but need not imply that every error on that
support causes a logical failure. The maps defined above are ideal
mathematical maps used to state this guarantee; no efficient circuit for
\(U\) is assumed. The unitary \(U\) includes the chosen recovery action as well as
the change from physical to logical, gauge, and syndrome coordinates.

The validity condition preserves the logical factor after the
syndrome is discarded and allows the gauge operator to change. The
following lemma shows that, for a fixed deviation and gauge input,
the joint gauge and syndrome factor after reversible decoding is
independent of the logical input. The identity holds on the full logical operator space, so it can be
applied term by term in the Pauli expansion of Subsection~\ref{subsec:pauli-fault-expansion}.

\begin{lemma}[Decoupling of errors; gauge-free case: {\cite[Proposition~4.4]{HNP25}}]
\label{lem:decoupling-of-errors}
Let \(\operatorname{ctype}\) be a code type with the notation of
Definition~\ref{def:code-type}.
Fix \(F\in\operatorname{Avoid}_{Q_{\mathrm P}}(\mathcal B)\).
Let \(W:\mathcal H_{Q_{\mathrm{LG}}}\to\mathcal H_{Q_{\mathrm P}}\)
be the encoding isometry
\(W|\varphi\rangle=U^\dagger(|\varphi\rangle\otimes|0\rangle_{\mathrm S})\).
For \(A\in\mathcal L(\mathcal H_F)\), put
\(\widehat A:=\mathbb I_{Q_{\mathrm P}\setminus F}\otimes A\).
There is a unique linear operator
\(A_{\mathrm G}:\mathcal H_{Q_{\mathrm G}}\to\mathcal H_{Q_{\mathrm{GS}}}\),
depending linearly on \(A\), such that
\begin{equation}
 U\widehat A W=\mathbb I_{Q_{\mathrm L}}\otimes A_{\mathrm G}.
 \label{eq:decoupling-of-errors-operator-form}
\end{equation}
Let \(B_{\mathrm G}\) be the corresponding operator for
\(B\in\mathcal L(\mathcal H_F)\), and define \(\widehat B\) in the same
way as \(\widehat A\). For every
\(\Phi_{\mathrm L}\in\mathcal L(\mathcal H_{Q_{\mathrm L}})\) and
\(\Psi_{\mathrm G}^{\mathrm{in}}\in\mathcal L(\mathcal H_{Q_{\mathrm G}})\),
\begin{equation}
 \operatorname{rdec}\!\left[
   \widehat A\operatorname{enc}(\Phi_{\mathrm L}\otimes\Psi_{\mathrm G}^{\mathrm{in}})
       \widehat B^\dagger\right]
 =\Phi_{\mathrm L}\otimes A_{\mathrm G}\Psi_{\mathrm G}^{\mathrm{in}}B_{\mathrm G}^\dagger .
 \label{eq:decoupling-of-errors-operator-pairs}
\end{equation}

For every linear map
\(\mathcal N_F:\mathcal L(\mathcal H_F)\to\mathcal L(\mathcal H_F)\)
and every gauge operator \(\Psi_{\mathrm G}^{\mathrm{in}}\) as above,
there exists a gauge and syndrome operator
\(\Xi_{\mathrm{GS}}\in\mathcal L(\mathcal H_{Q_{\mathrm{GS}}})\) such that
\begin{equation}
    \operatorname{rdec}\!\left[
      (\operatorname{id}_{Q_{\mathrm P}\setminus F}\otimes\mathcal N_F)
      \bigl(\operatorname{enc}(\Phi_{\mathrm L}\otimes\Psi_{\mathrm G}^{\mathrm{in}})\bigr)\right]
    =\Phi_{\mathrm L}\otimes\Xi_{\mathrm{GS}}
    \label{eq:decoupling-of-errors}
\end{equation}
for every logical operator \(\Phi_{\mathrm L}\) as above.
Consequently,
\begin{equation}
    \operatorname{dec}\!\left[
      (\operatorname{id}_{Q_{\mathrm P}\setminus F}\otimes\mathcal N_F)
      \bigl(\operatorname{enc}(\Phi_{\mathrm L}\otimes\Psi_{\mathrm G}^{\mathrm{in}})\bigr)\right]
    =\Phi_{\mathrm L}\otimes\operatorname{Tr}_{Q_{\mathrm S}}(\Xi_{\mathrm{GS}}).
    \label{eq:decoupling-of-errors-decoding-form}
\end{equation}
Thus in Eq.~\eqref{eq:code-type-error-correction-condition}, one may take
\(\Psi_{\mathrm{G}}^{\mathrm{out}}=\operatorname{Tr}_{Q_{\mathrm S}}(\Xi_{\mathrm{GS}})\).
\end{lemma}

Starting from the correctability condition in
Definition~\ref{def:code-type}, we factor each supported error
operator through the decoder. The rank-one Choi matrix of the
identity channel forces the joint gauge and syndrome factor
to be independent of the logical input.

\begin{proof}
We first show that each error operator acts as the identity on
the decoded logical subsystem and maps the gauge input to the gauge and syndrome registers.
Expanding an arbitrary linear deviation into left-right multiplication
maps then gives \(\Xi_{\mathrm{GS}}\).

The encoding isometry in the statement satisfies
\begin{equation}
    \operatorname{enc}(\Phi_{\mathrm L}\otimes\Psi_{\mathrm G}^{\mathrm{in}})
    =
    W(\Phi_{\mathrm L}\otimes\Psi_{\mathrm G}^{\mathrm{in}})W^\dagger.
    \label{eq:decoupling-of-errors-encoding-isometry}
\end{equation}

We first take \(A\in\mathcal L(\mathcal H_F)\) and its
extension \(\widehat A\) from the statement.
Define
\begin{equation}
    V_A
    :=
    U\widehat{A}W
    :
    \mathcal H_{Q_{\mathrm{LG}}}
    \longrightarrow
    \mathcal H_{Q_{\mathrm{LGS}}}.
    \label{eq:decoupling-of-errors-VA}
\end{equation}
Choose an orthonormal gauge basis \(\{|v\rangle_{\mathrm G}\}_v\).
For a fixed basis element \(|v\rangle_{\mathrm G}\), put
\[
 V_{A,v}:=V_A(\mathbb I_{Q_{\mathrm L}}\otimes |v\rangle_{\mathrm G}).
\]

The map
\begin{equation}
    Z
    \longmapsto
    \widehat{A}Z\widehat{A}^{\dagger}
\end{equation}
is a deviation supported on the
\(\mathcal{B}\)-avoiding set \(F\). The defining validity condition
of the code type applies with gauge input
\(\Psi_{\mathrm G}^{\mathrm{in}}=|v\rangle\langle v|_{\mathrm G}\).
After tracing out the syndrome, the output has the form
\(\Phi_{\mathrm L}\otimes\Psi_{\mathrm{G}}^{\mathrm{out}}\).
Tracing over the gauge qubits gives
\(\lambda_{A,v,\Phi_{\mathrm L}}:=\operatorname{Tr}(\Psi_{\mathrm{G}}^{\mathrm{out}})\)
and
\begin{equation}
    \operatorname{Tr}_{Q_{\mathrm{GS}}}\!\left[V_{A,v}\Phi_{\mathrm L}V_{A,v}^\dagger\right]
     =\lambda_{A,v,\Phi_{\mathrm L}}\Phi_{\mathrm L}.
    \label{eq:decoupling-of-errors-validity-for-A}
\end{equation}

The left-hand side of
Eq.~\eqref{eq:decoupling-of-errors-validity-for-A} is linear in
\(\Phi_{\mathrm L}\). A linear map on a vector space that maps every vector into
its own one-dimensional span must be a scalar multiple of the
identity map. Hence a single scalar \(\lambda_{A,v}\) works for all
logical inputs and satisfies
\begin{equation}
    \operatorname{Tr}_{Q_{\mathrm{GS}}}\!\left[V_{A,v}\Phi_{\mathrm L}V_{A,v}^\dagger\right]
     =\lambda_{A,v}\Phi_{\mathrm L}
    \label{eq:decoupling-of-errors-scalar-identity-channel}
\end{equation}
for every \(\Phi_{\mathrm L}\).

Choose an orthonormal basis
\(\{|s\rangle_{\mathrm{GS}}\}_{s}\) of \(\mathcal H_{Q_{\mathrm{GS}}}\), and write
\begin{equation}
    V_{A,v}
    =
    \sum_s
    K_{A,v,s}
    \otimes
    |s\rangle_{\mathrm{GS}}
\end{equation}
for operators
\(K_{A,v,s}\in\mathcal{L}(\mathcal H_{Q_{\mathrm L}})\). Then
Eq.~\eqref{eq:decoupling-of-errors-scalar-identity-channel}
becomes
\begin{equation}
    \sum_s
    K_{A,v,s}\Phi_{\mathrm L} K_{A,v,s}^{\dagger}
    =
    \lambda_{A,v}\Phi_{\mathrm L}
    \label{eq:decoupling-of-errors-kraus-identity}
\end{equation}
for every \(\Phi_{\mathrm L}\).

The left-hand side is completely positive, so
\(\lambda_{A,v}\geq0\). If \(\lambda_{A,v}=0\), evaluating the map on
\(\mathbb I_{Q_{\mathrm L}}\) gives \(K_{A,v,s}=0\) for every \(s\). If
\(\lambda_{A,v}>0\), the map \(\Phi_{\mathrm L}\mapsto\lambda_{A,v}\Phi_{\mathrm L}\) has the
rank-one Choi matrix
\[
    J_{A,v}
    =\lambda_{A,v}|\mathbb I_{Q_{\mathrm L}}\rangle\!\rangle
        \langle\!\langle\mathbb I_{Q_{\mathrm L}}|
    =\sum_s|K_{A,v,s}\rangle\!\rangle
        \langle\!\langle K_{A,v,s}|,
\]
where \(|B\rangle\!\rangle:=\sum_i|i\rangle\otimes B|i\rangle\)
for an orthonormal basis \(\{|i\rangle\}\) of \(\mathcal H_{Q_{\mathrm L}}\).
Since each summand is positive semidefinite, every \(K_{A,v,s}\)
is proportional to \(\mathbb I_{Q_{\mathrm L}}\). Thus there are scalars \(c_{A,v,s}\) such that
\begin{equation}
    K_{A,v,s}
    =
    c_{A,v,s}\mathbb{I}_{Q_{\mathrm L}}.
\end{equation}
Define
\begin{equation}
    |a_v\rangle_{\mathrm{GS}}
    :=
    \sum_s
    c_{A,v,s}|s\rangle_{\mathrm{GS}}.
\end{equation}
Thus \(V_{A,v}=\mathbb I_{Q_{\mathrm L}}\otimes |a_v\rangle_{\mathrm{GS}}\).
Define \(A_{\mathrm G}\) on the gauge basis by
\(A_{\mathrm G}|v\rangle_{\mathrm G}=|a_v\rangle_{\mathrm{GS}}\) and extend linearly.
It follows that
\begin{equation}
    V_A
    =
    \mathbb{I}_{Q_{\mathrm L}}
    \otimes
    A_{\mathrm G}.
    \label{eq:decoupling-of-errors-VA-factorization}
\end{equation}

The operator \(A_{\mathrm G}\) is unique because the
logical identity is nonzero. Since \(A\mapsto U\widehat A W\)
is linear, so is \(A\mapsto A_{\mathrm G}\).
This proves Eq.~\eqref{eq:decoupling-of-errors-operator-form}.

For \(A,B\in\mathcal{L}(\mathcal{H}_{F})\), let
\(A_{\mathrm G}\) and \(B_{\mathrm G}\) be the gauge-to-gauge-and-syndrome operators
obtained in this way. Applying
Eq.~\eqref{eq:decoupling-of-errors-VA-factorization} to both
operators gives
\begin{align}
    &
    \operatorname{rdec}
    \left[
        \widehat{A}
        \operatorname{enc}(\Phi_{\mathrm L}\otimes\Psi_{\mathrm G}^{\mathrm{in}})
        \widehat{B}^{\dagger}
    \right]
    \nonumber\\
    &\qquad
    =
    V_A(\Phi_{\mathrm L}\otimes\Psi_{\mathrm G}^{\mathrm{in}})V_B^\dagger
    \nonumber\\
    &\qquad
    =
    \Phi_{\mathrm L}\otimes A_{\mathrm G}\Psi_{\mathrm G}^{\mathrm{in}}B_{\mathrm G}^\dagger.
    \label{eq:decoupling-of-errors-left-right-term}
\end{align}

Because \(\mathcal{H}_{F}\) is finite-dimensional, every linear map
on \(\mathcal{L}(\mathcal{H}_{F})\) is a finite linear combination
of left-right multiplication maps. Hence one may write
\begin{equation}
    \mathcal{N}_{F}(Z)
    =
    \sum_{\alpha}
    A_{\alpha}ZB_{\alpha}^{\dagger}
    \label{eq:decoupling-of-errors-deviation-expansion}
\end{equation}
for suitable operators
\(A_{\alpha},B_{\alpha}\in\mathcal{L}(\mathcal{H}_{F})\).
For brevity, define the extension of \(\mathcal{N}_{F}\) to the
entire code block by
\begin{equation}
    \widehat{\mathcal{N}}_{F}
    :=
    \operatorname{id}_{Q_{\mathrm P}\setminus F}
    \otimes
    \mathcal{N}_{F}.
\end{equation}
Using
Eqs.~\eqref{eq:decoupling-of-errors-encoding-isometry},
\eqref{eq:decoupling-of-errors-left-right-term}, and
\eqref{eq:decoupling-of-errors-deviation-expansion}, we obtain
\begin{align}
    &
    \operatorname{rdec}
    \left[
        \widehat{\mathcal{N}}_{F}
        \left(
            \operatorname{enc}(\Phi_{\mathrm L}\otimes\Psi_{\mathrm G}^{\mathrm{in}})
        \right)
    \right]
    \nonumber\\
    &\qquad
    =
    \sum_{\alpha}
    \operatorname{rdec}
    \left[
        \widehat{A}_{\alpha}
        \operatorname{enc}(\Phi_{\mathrm L}\otimes\Psi_{\mathrm G}^{\mathrm{in}})
        \widehat{B}_{\alpha}^{\dagger}
    \right]
    \nonumber\\
    &\qquad
    =
    \Phi_{\mathrm L}\otimes
    \sum_{\alpha}(A_\alpha)_{\mathrm G}\Psi_{\mathrm G}^{\mathrm{in}}(B_\alpha)_{\mathrm G}^\dagger.
\end{align}
Therefore Eq.~\eqref{eq:decoupling-of-errors}
holds with
\begin{equation}
    \Xi_{\mathrm{GS}}:=
    \sum_{\alpha}(A_\alpha)_{\mathrm G}\Psi_{\mathrm G}^{\mathrm{in}}(B_\alpha)_{\mathrm G}^\dagger.
\end{equation}

Finally, taking the partial trace over \(Q_{\mathrm S}\) gives
\begin{align}
    \operatorname{dec}
    \left[
        \widehat{\mathcal{N}}_{F}
        \left(
            \operatorname{enc}(\Phi_{\mathrm L}\otimes\Psi_{\mathrm G}^{\mathrm{in}})
        \right)
    \right]
    &=
    \operatorname{Tr}_{Q_{\mathrm S}}
    \left[
        \Phi_{\mathrm L}\otimes\Xi_{\mathrm{GS}}
    \right]
    \nonumber\\
    &=
    \Phi_{\mathrm L}\otimes\operatorname{Tr}_{Q_{\mathrm S}}(\Xi_{\mathrm{GS}}).
\end{align}
This proves all claims.
\end{proof}

A gadget may also contain qubits outside the code block. Errors can
couple those auxiliary physical qubits to the block, whereas an external
reference must remain untouched. The next corollary separates these
roles: \(Q_{\mathrm{A}}\) denotes the auxiliary physical qubits on which the deviation
may act, and \(Q_{\mathrm R}\) denotes the reference. The input
is a product across the logical--reference and gauge--auxiliary
registers. Within each pair, the registers can be correlated.
The proof expands the deviation and the two input operators in
tensor products and applies the preceding lemma to each block component.

\begin{corollary}[Generalized decoupling of errors; \(Q_{\mathrm G}=Q_{\mathrm A}=Q_{\mathrm R}=\varnothing\) case: {\cite[Proposition~4.4]{HNP25}}]
\label{cor:generalised-decoupling-of-errors}
Let \(\operatorname{ctype}\) be a code type with the notation of
Definition~\ref{def:code-type}.

Let \(Q_{\mathrm{A}}\subseteq Q\) be a finite auxiliary physical qubit set disjoint from
\(Q_{\mathrm P}\), and define
\(Q_{\mathrm{tot}} := Q_{\mathrm P} \sqcup Q_{\mathrm{A}}\).
Through the canonical inclusions
\(\mathcal{B} \subseteq 2^{Q_{\mathrm P}} \subseteq 2^{Q_{\mathrm{tot}}}\),
we regard \(\mathcal{B}\) as a family of subsets of \(Q_{\mathrm{tot}}\). Fix
\(F \in \operatorname{Avoid}_{Q_{\mathrm{tot}}} (\mathcal{B})\),
and let
\(\mathcal{N}_{F} : \mathcal{L} (\mathcal{H}_{F}) \to \mathcal{L} (\mathcal{H}_{F})\)
be a linear map acting on the qubits in \(F\).

Then, for every operator
\(\Psi_{\mathrm{GA}}^{\mathrm{in}} \in \mathcal{L} (\mathcal H_{Q_{\mathrm{GA}}})\),
there exists an operator
\(\Xi_{\mathrm{GSA}} \in \mathcal{L} (\mathcal H_{Q_{\mathrm{GSA}}})\)
such that, for every reference qubit set \(Q_{\mathrm R}\)
disjoint from
\(Q_{\mathrm{tot}}\cup Q_{\mathrm{LGS}}\), and every joint logical--reference
operator
\(\Phi_{\mathrm{LR}} \in \mathcal{L} (\mathcal H_{Q_{\mathrm{LR}}})\),
one has
\begin{align}
    &
    \left(
        \operatorname{rdec}
        \otimes
        \operatorname{id}_{Q_{\mathrm{AR}}}
    \right)
    \left[
        \left(
            \operatorname{id}_{Q_{\mathrm{tot}}\setminus F}
            \otimes
            \mathcal{N}_{F}
            \otimes
            \operatorname{id}_{Q_{\mathrm R}}
        \right)
        \left(
            \left(
                \operatorname{enc}
                \otimes
                \operatorname{id}_{Q_{\mathrm{AR}}}
            \right)
            \left(
                \Phi_{\mathrm{LR}}\otimes\Psi_{\mathrm{GA}}^{\mathrm{in}}
            \right)
        \right)
    \right]
    \nonumber\\
    &\qquad
    =
    \Phi_{\mathrm{LR}}
    \otimes
    \Xi_{\mathrm{GSA}}.
    \label{eq:generalised-decoupling-of-errors}
\end{align}
Canonical reorderings of tensor factors are understood. The operator
\(\Xi_{\mathrm{GSA}}\) may depend on \(F\),
\(\mathcal{N}_{F}\), and \(\Psi_{\mathrm{GA}}^{\mathrm{in}}\), but it does not depend on
the reference system \(Q_{\mathrm R}\) or the joint logical--reference
operator \(\Phi_{\mathrm{LR}}\). Moreover, the assignment
\(\Psi_{\mathrm{GA}}^{\mathrm{in}}\mapsto\Xi_{\mathrm{GSA}}\) can be chosen
as one linear map from \(\mathcal L(\mathcal H_{Q_{\mathrm{GA}}})\)
to \(\mathcal L(\mathcal H_{Q_{\mathrm{GSA}}})\).
\end{corollary}

\begin{proof}
We expand the deviation across the block and auxiliary physical
qubits and expand the joint gauge--auxiliary input in product operators.
Lemma~\ref{lem:decoupling-of-errors} then applies to each block component.
There exist linear maps
\begin{equation}
    \mathcal{A}_{\alpha}
    :
    \mathcal{L}
    \left(
        \mathcal{H}_{F\cap Q_{\mathrm P}}
    \right)
    \longrightarrow
    \mathcal{L}
    \left(
        \mathcal{H}_{F\cap Q_{\mathrm P}}
    \right)
\end{equation}
and
\begin{equation}
    \mathcal{K}_{\alpha}
    :
    \mathcal{L}
    \left(
        \mathcal{H}_{F\cap Q_{\mathrm{A}}}
    \right)
    \longrightarrow
    \mathcal{L}
    \left(
        \mathcal{H}_{F\cap Q_{\mathrm{A}}}
    \right)
\end{equation}
such that
\begin{equation}
    \mathcal{N}_{F}
    =
    \sum_{\alpha}
    \mathcal{A}_{\alpha}
    \otimes
    \mathcal{K}_{\alpha}.
    \label{eq:generalised-decoupling-of-errors-map-expansion}
\end{equation}

Fix an operator basis \(\{\Psi_{\mathrm A}^{(u)}\}_u\) on
\(\mathcal H_{Q_{\mathrm A}}\) and expand
\begin{equation}
    \Psi_{\mathrm{GA}}^{\mathrm{in}}
    =
    \sum_u \Psi_{\mathrm G}^{(u)}\otimes\Psi_{\mathrm A}^{(u)}.
\end{equation}
The gauge operators \(\Psi_{\mathrm G}^{(u)}\) depend linearly on
\(\Psi_{\mathrm{GA}}^{\mathrm{in}}\).

Because \(F\) is \(\mathcal{B}\)-avoiding in \(Q_{\mathrm{tot}}\), the set
\(F\cap Q_{\mathrm P}\) is \(\mathcal{B}\)-avoiding in
\(Q_{\mathrm P}\). By Lemma~\ref{lem:decoupling-of-errors},
for each \(\alpha,u\) there exists an operator
\(\Xi_{\mathrm{GS},\alpha,u} \in \mathcal{L} (\mathcal H_{Q_{\mathrm{GS}}})\)
such that
\begin{equation}
    \operatorname{rdec}
    \left[
        \left(
            \operatorname{id}_{Q_{\mathrm P}\setminus F}
            \otimes
            \mathcal{A}_{\alpha}
        \right)
        \left(
            \operatorname{enc}(\Phi_{\mathrm L}\otimes\Psi_{\mathrm G}^{(u)})
        \right)
    \right]
    =
    \Phi_{\mathrm L}
    \otimes
    \Xi_{\mathrm{GS},\alpha,u}
    \label{eq:generalised-decoupling-of-errors-component}
\end{equation}
for every
\(\Phi_{\mathrm L}\in\mathcal{L}(\mathcal H_{Q_{\mathrm L}})\), with the same
\(\Xi_{\mathrm{GS},\alpha,u}\) for all \(\Phi_{\mathrm L}\). The proof of Lemma~\ref{lem:decoupling-of-errors} gives \(\Xi_{\mathrm{GS},\alpha,u}\) as a linear function of \(\Psi_{\mathrm G}^{(u)}\).

Choose a finite expansion in product operators
\begin{equation}
    \Phi_{\mathrm{LR}}
    =
    \sum_t
    \Phi_{\mathrm L}^{(t)}
    \otimes
    \Phi_{\mathrm R}^{(t)}.
    \label{eq:generalised-decoupling-of-errors-reference-expansion}
\end{equation}
Applying
Eq.~\eqref{eq:generalised-decoupling-of-errors-component} to each term in
Eq.~\eqref{eq:generalised-decoupling-of-errors-reference-expansion}, and using
the fact that the deviation acts trivially on \(Q_{\mathrm R}\), gives
\begin{align}
    &
    \left(
        \operatorname{rdec}
        \otimes
        \operatorname{id}_{Q_{\mathrm R}}
    \right)
    \left[
        \left(
            \operatorname{id}_{Q_{\mathrm P}\setminus F}
            \otimes
            \mathcal{A}_{\alpha}
            \otimes
            \operatorname{id}_{Q_{\mathrm R}}
        \right)
        \left(
            \left(
                \operatorname{enc}
                \otimes
                \operatorname{id}_{Q_{\mathrm R}}
            \right)
            \left(
                \Phi_{\mathrm{LR}}\otimes\Psi_{\mathrm G}^{(u)}
            \right)
        \right)
    \right]
    \nonumber\\
    &\qquad
    =
    \Phi_{\mathrm{LR}}
    \otimes
    \Xi_{\mathrm{GS},\alpha,u}.
    \label{eq:generalised-decoupling-of-errors-with-reference}
\end{align}

Substitute the expansions of \(\mathcal N_F\) and \(\Psi_{\mathrm{GA}}^{\mathrm{in}}\)
into the left-hand side of Eq.~\eqref{eq:generalised-decoupling-of-errors}.
For each \(\alpha,u\), Eq.~\eqref{eq:generalised-decoupling-of-errors-with-reference}
gives the decoded factor on \(Q_{\mathrm{LGSR}}\), and the auxiliary
map acts on \(\Psi_{\mathrm A}^{(u)}\). Summing the terms gives
\(\Phi_{\mathrm{LR}}\otimes\Xi_{\mathrm{GSA}}\),
where
\begin{equation}
    \Xi_{\mathrm{GSA}}
    :=
    \sum_{\alpha,u}
    \Xi_{\mathrm{GS},\alpha,u}
    \otimes
    \left(
        \operatorname{id}_{Q_{\mathrm{A}}\setminus F}
        \otimes
        \mathcal{K}_{\alpha}
    \right)
    \left(
        \Psi_{\mathrm A}^{(u)}
    \right).
\end{equation}

For fixed \(F\) and \(\mathcal N_F\), each summand is linear in
\(\Psi_{\mathrm{GA}}^{\mathrm{in}}\) through \(\Psi_{\mathrm G}^{(u)}\). The
expression depends only on \(F\), \(\mathcal N_F\), and \(\Psi_{\mathrm{GA}}^{\mathrm{in}}\).
\end{proof}

Fig.~\ref{fig:revised-code-decoupling}(b) shows the case
\(Q_{\mathrm A}=\varnothing\) of Corollary~\ref{cor:generalised-decoupling-of-errors}.
Decoding preserves the logical system's correlations with the reference.

We finally combine disjoint code blocks so that the same correctness
conditions can be applied to a gadget acting on several blocks. The
logical, gauge, and syndrome spaces are grouped separately, and a
support is allowed precisely when its restriction to each block is
allowed. The proposition below verifies that blockwise avoidance also corrects
joint deviations that couple the blocks.

\begin{definition}[Product of code types; gauge-free blockwise encoders and bad supports: {\cite[Definition~4.7]{HNP25}}]
\label{def:product-of-code-types}
For \(j\in\{1,2\}\), let
\begin{equation}
    \operatorname{ctype}_j
    =
    \left(
        Q_{\mathrm P,j},
        Q_{\mathrm L,j},
        Q_{\mathrm G,j},
        Q_{\mathrm S,j},
        U_j,
        \mathcal{B}_j
    \right)
\end{equation}
be a code type, and suppose that
\(Q_{\mathrm P,1} \cap Q_{\mathrm P,2} = \varnothing\).
Require also that
\(Q_{\mathrm{LGS},1}\cap Q_{\mathrm{LGS},2}=\varnothing\).
For \(D\in\{\mathrm P,\mathrm L,\mathrm G,\mathrm S\}\), let
\(Q_{D,12}:=Q_{D,1}\sqcup Q_{D,2}\). Let
\begin{equation}
    \tau:
    \mathcal H_{Q_{\mathrm{LGS},1}}\otimes\mathcal H_{Q_{\mathrm{LGS},2}}
    \longrightarrow
    \mathcal H_{Q_{\mathrm L,12}}\otimes
    \mathcal H_{Q_{\mathrm G,12}}\otimes
    \mathcal H_{Q_{\mathrm S,12}}
\end{equation}
be the unitary that groups the logical, gauge, and syndrome factors
in that order, with block 1 before block 2 within each group. The zero-syndrome vector of the product is
\(|0\rangle_{\mathrm S,1}\otimes|0\rangle_{\mathrm S,2}\).

After identifying each \(Q_{\mathrm P,j}\) with its canonical subset of
\(Q_{\mathrm P,1}\sqcup Q_{\mathrm P,2}\), define
\begin{equation}
    \mathcal{B}_{12}
    :=
    \mathcal{B}_1
    \cup
    \mathcal{B}_2
    \subseteq
    2^{Q_{\mathrm P,1}\sqcup Q_{\mathrm P,2}}.
    \label{eq:product-code-type-bad-support-family}
\end{equation}

The \emph{product code type} is
\begin{equation}
    \operatorname{ctype}_1
    \otimes
    \operatorname{ctype}_2
    :=
    \left(
        Q_{\mathrm P,12},
        Q_{\mathrm L,12},
        Q_{\mathrm G,12},
        Q_{\mathrm S,12},
        \tau\circ(U_1\otimes U_2),
        \mathcal{B}_{12}
    \right).
    \label{eq:product-code-type}
\end{equation}
\end{definition}

\begin{proposition}[Validity of product code types]
\label{prop:validity-of-product-code-types}
The tuple
\(
    \operatorname{ctype}_1
    \otimes
    \operatorname{ctype}_2
\)
in Definition~\ref{def:product-of-code-types} is a code type in the
sense of Definition~\ref{def:code-type}.
\end{proposition}

\begin{proof}
The physical support and Hilbert-space dimensions have the required
form, and \(\tau\circ(U_1\otimes U_2)\) is unitary. Under this
decoder, the product of the two code spaces maps onto the
zero-syndrome subspace of the product registers. It remains
to check the error-correction condition for a joint deviation.

Fix \(F\in\operatorname{Avoid}_{Q_{\mathrm P,12}}(\mathcal B_{12})\)
and a linear map
\(\mathcal N_{F}:\mathcal L(\mathcal H_{F})\to
\mathcal L(\mathcal H_{F})\).
Set \(F_j=F\cap Q_{\mathrm P,j}\) for \(j=1,2\). Since
\(\mathcal B_{12}=\mathcal B_1\cup\mathcal B_2\), each \(F_j\)
is \(\mathcal B_j\)-avoiding. Expand
\begin{equation}
    \mathcal N_{F}
    =\sum_\alpha\mathcal N_{1,\alpha}\otimes\mathcal N_{2,\alpha},
    \qquad
    \mathcal N_{j,\alpha}:
    \mathcal L(\mathcal H_{F_j})\longrightarrow
    \mathcal L(\mathcal H_{F_j}).
    \label{eq:product-code-type-deviation-expansion}
\end{equation}
Such an expansion exists for every linear map on the finite-dimensional
operator space; its terms need not be positive. Extend each component
map by the identity to its block and denote it by
\(\widehat{\mathcal N}_{j,\alpha}\).

Fix a logical operator \(\Phi_{\mathrm L}\) on \(Q_{\mathrm L,12}\)
and a gauge operator \(\Psi_{\mathrm G}^{\mathrm{in}}\) on \(Q_{\mathrm G,12}\).
Expand both operators across the blocks,
\[
    \Phi_{\mathrm L}=\sum_t\Phi_{\mathrm L,1}^{(t)}\otimes\Phi_{\mathrm L,2}^{(t)},
    \qquad
    \Psi_{\mathrm G}^{\mathrm{in}}=\sum_u\Psi_{\mathrm G,1}^{(u)}\otimes\Psi_{\mathrm G,2}^{(u)},
\]
where \(\Phi_{\mathrm L,j}^{(t)}\) acts on \(Q_{\mathrm L,j}\) and
\(\Psi_{\mathrm G,j}^{(u)}\) acts on \(Q_{\mathrm G,j}\).
By Lemma~\ref{lem:decoupling-of-errors}, for each \(j,\alpha,u\)
there exists an operator
\(\Xi_{\mathrm{GS},j,\alpha,u}\in\mathcal L(\mathcal H_{Q_{\mathrm{GS},j}})\)
such that
\begin{equation}
    \operatorname{rdec}_j
    \left[\widehat{\mathcal N}_{j,\alpha}
    \bigl(\operatorname{enc}_j(\Phi_{\mathrm L,j}\otimes\Psi_{\mathrm G,j}^{(u)})\bigr)\right]
    =\Phi_{\mathrm L,j}\otimes\Xi_{\mathrm{GS},j,\alpha,u}
    \label{eq:product-code-type-component-decoupling}
\end{equation}
for every logical operator \(\Phi_{\mathrm L,j}\in\mathcal L(\mathcal H_{Q_{\mathrm L,j}})\).

Let \(\operatorname{enc}_{12}\) and \(\operatorname{rdec}_{12}\)
be the encoding and reversible decoding channels defined by the product
tuple, and write
\(\widehat{\mathcal N}_{F}=
\operatorname{id}_{Q_{\mathrm P,12}\setminus F}\otimes\mathcal N_{F}\)
for the deviation on both blocks.

The product encoder applies \(\operatorname{enc}_1\) and
\(\operatorname{enc}_2\) after regrouping the logical and gauge factors
by block. Applying Eq.~\eqref{eq:product-code-type-component-decoupling}
to each term and using \(\tau\) to regroup the decoded factors gives
\begin{align}
    \operatorname{rdec}_{12}\!
    \left[\widehat{\mathcal N}_{F}
    \bigl(\operatorname{enc}_{12}(\Phi_{\mathrm L}\otimes\Psi_{\mathrm G}^{\mathrm{in}})\bigr)\right]
    &=\sum_{\alpha,t,u}
    \bigl(\Phi_{\mathrm L,1}^{(t)}\otimes\Phi_{\mathrm L,2}^{(t)}\bigr)
    \otimes\bigl(\Xi_{\mathrm{GS},1,\alpha,u}\otimes\Xi_{\mathrm{GS},2,\alpha,u}\bigr)
    \nonumber\\
    &=\Phi_{\mathrm L}\otimes
    \sum_{\alpha,u}\bigl(\Xi_{\mathrm{GS},1,\alpha,u}\otimes\Xi_{\mathrm{GS},2,\alpha,u}\bigr).
    \label{eq:product-code-type-decoupling}
\end{align}
On the right, gauge and syndrome factors are regrouped by their qubit labels.
Tracing out \(Q_{\mathrm S,12}\) gives
Eq.~\eqref{eq:code-type-error-correction-condition}, with the remaining
gauge operator on \(Q_{\mathrm G,12}\). The logical input and the gauge input can each contain correlations between the blocks. Thus the product tuple is a code type.
\end{proof}

\subsection{Fault-tolerant and noisy gadgets}
\label{subsec:fault-tolerant-gadgets}
\begin{figure}[tbp]
  \centering
  \includegraphics[width=\linewidth,height=0.67\textheight,keepaspectratio]{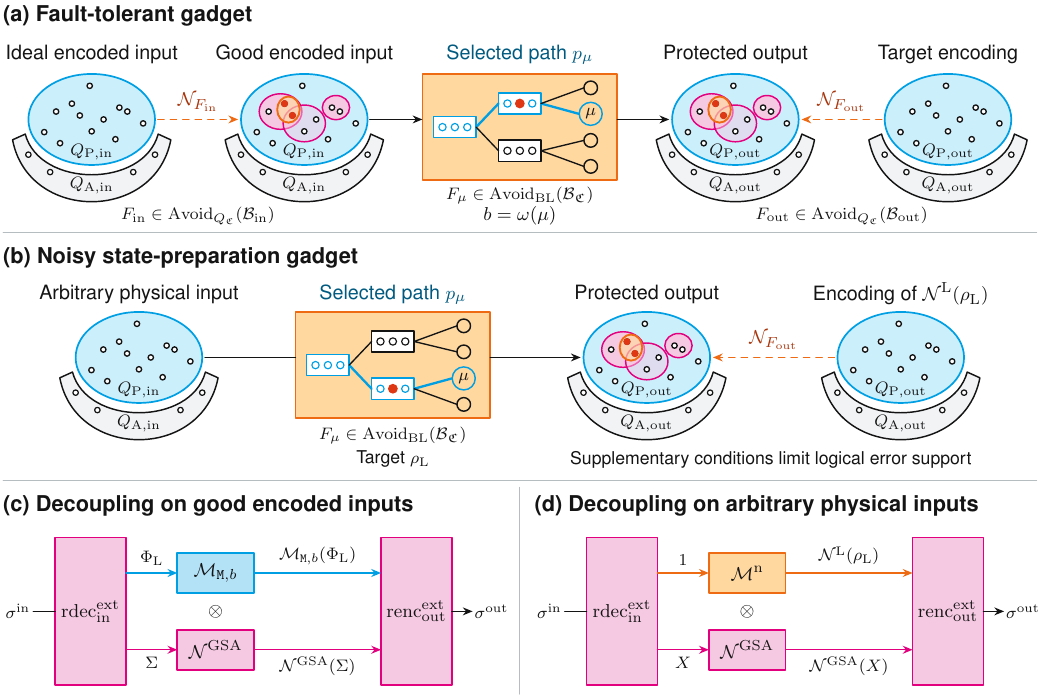}
  \caption{%
Gadget guarantees and their decoupled forms, for a fixed physical
leaf $\mu$, a good path fault support, and supported Pauli histories.
(a) A fault-tolerant gadget (Definition~\ref{def:fault-tolerant-gate-gadget}) maps a good encoded input to an
output-avoiding deviation of the intended branch encoding
$(\operatorname{enc}_{\mathrm{out}}\otimes\operatorname{id}_{Q_{\mathrm A,\mathrm{out}}})
\bigl(\mathcal M_{\mathtt M,b}(\Phi_{\mathrm L})\otimes\Psi_{\mathrm{GA}}^{\mathrm{out}}\bigr)$,
where $b=\omega(\mu)$ is the logical outcome assigned to leaf $\mu$.
The ovals and crescents distinguish the physical code block $Q_{\mathrm P,\theta}$ from the
auxiliary physical qubits $Q_{\mathrm A,\theta}=Q_{\mathfrak C}\setminus Q_{\mathrm P,\theta}$
at each boundary $\theta\in\{\mathrm{in},\mathrm{out}\}$, while the gauge register is encoded into
$Q_{\mathrm P,\theta}$ and may be correlated with $Q_{\mathrm A,\theta}$.
(b) A noisy state-preparation gadget (Definition~\ref{def:noisy-state-preparation-gadget}) accepts every physical input and
protects an encoding of $\mathcal N^{\mathrm L}(\rho_{\mathrm L})$.
Supplementary bad-support pairs $(\mathcal B_{\mathfrak C,i},\mathcal B^{\mathrm L}_{\mathfrak C,i})$
constrain the logical support of that same map $\mathcal N^{\mathrm L}$.
(c,d) Extended reversible boundary maps separate the logical action from a
linear map $\mathcal N^{\mathrm{GSA}}$ on the joint gauge, syndrome, and auxiliary
registers $Q_{\mathrm{GSA},\theta}$
(Lemmas~\ref{lem:decoupling-of-gate-gadget-errors}
and~\ref{lem:decoupling-of-noisy-state-preparation-gadget-errors}).
The fault-tolerant identity holds on good inputs, whereas the
preparation identity holds on the entire input operator space.
The scalar $1$ represents the empty logical input.
All factorizations concern one Pauli-fault history pair; summing over the pairs may correlate
logical and auxiliary systems.
}\label{fig:revised-gadget-guarantees}
\end{figure}

Fault-tolerant gadgets specify how a physical circuit implements a
generalized logical gate when its fault support avoids designated bad
sets [Fig.~\ref{fig:revised-gadget-guarantees}(a)]. The input and output code types may encode different logical
qubit sets. This includes operations on a protected register,
preparation with an empty logical input, and destructive measurement
with an empty logical output. The simulation condition applies to good
inputs. Every physical input is good for the zero-qubit input code type
defined below. At each boundary, the gauge register can be correlated with
the auxiliary physical qubits. Noisy state preparation instead guarantees a good encoding
of a possibly incorrect logical state for every input operator [Fig.~\ref{fig:revised-gadget-guarantees}(b)].
Supplementary fault conditions constrain the logical noise support, so
different conditions can certify different copies of an injected magic
state. We define these guarantees and then give the pathwise
bad-support families used to state them.

\begin{definition}[Fault-tolerant gadget; gauge-free good-input simulation condition: {\cite[Definition~4.8]{HNP25}}]
\label{def:fault-tolerant-gate-gadget}
Let
\begin{equation}
    \mathfrak{C}
    =
    \left(
        \mathscr{T},
        T,
        \beta,
        C_{\bullet}
    \right),
    \qquad
    \mathscr{T}
    =
    (V,E),
\end{equation}
be a physical dynamic circuit. Let
\begin{equation}
    \operatorname{ctype}_{\mathrm{in}}
    =
    \left(
        Q_{\mathrm P,\mathrm{in}},
        Q_{\mathrm L,\mathrm{in}},
        Q_{\mathrm G,\mathrm{in}},
        Q_{\mathrm S,\mathrm{in}},
        U_{\mathrm{in}},
        \mathcal{B}_{\mathrm{in}}
    \right)
\end{equation}
be its input code type. Let
\begin{equation}
    \operatorname{ctype}_{\mathrm{out}}
    =
    \left(
        Q_{\mathrm P,\mathrm{out}},
        Q_{\mathrm L,\mathrm{out}},
        Q_{\mathrm G,\mathrm{out}},
        Q_{\mathrm S,\mathrm{out}},
        U_{\mathrm{out}},
        \mathcal{B}_{\mathrm{out}}
    \right)
\end{equation}
be its output code type.
We require
\begin{equation}
    Q_{\mathrm P,\mathrm{in}}
    \subseteq
    Q_{\mathfrak{C}},
    \qquad
    Q_{\mathrm P,\mathrm{out}}
    \subseteq
    Q_{\mathfrak{C}}.
\end{equation}
The logical supports \(Q_{\mathrm L,\mathrm{in}}\) and
\(Q_{\mathrm L,\mathrm{out}}\) may differ, including in cardinality.

For \(\theta\in\{\mathrm{in},\mathrm{out}\}\), denote the encoding
and decoding maps of \(\operatorname{ctype}_\theta\) by
\(\operatorname{enc}_\theta\) and \(\operatorname{dec}_\theta\),
respectively. The auxiliary physical qubits at boundary \(\theta\)
are the gadget qubits outside the encoded block, with support
\begin{equation}
    Q_{\mathrm A,\theta} := Q_{\mathfrak C}\setminus Q_{\mathrm P,\theta}.
    \label{eq:fault-tolerant-gadget-complementary-qubit-sets}
\end{equation}

Let \(\mathtt M\) be a generalized gate of
Definition~\ref{def:generalised-gate}, with input support
\(Q_{\mathrm L,\mathrm{in}}\), output support \(Q_{\mathrm L,\mathrm{out}}\),
outcome set \(B_{\mathtt M}\), and branch maps
\begin{equation}
 \mathcal M_{\mathtt M,b}:
 \mathcal L(\mathcal H_{Q_{\mathrm L,\mathrm{in}}})\longrightarrow
 \mathcal L(\mathcal H_{Q_{\mathrm L,\mathrm{out}}}),
 \qquad b\in B_{\mathtt M}.
 \label{eq:fault-tolerant-gadget-logical-map-type}
\end{equation}
For every leaf \(\mu\), let \(p_{\mu}\) be the unique complete path
from the root to \(\mu\). Let
 \(\omega : V_{\mathrm{leaf}} \longrightarrow B_{\mathtt{M}}\)
 be a surjective map assigning a logical outcome to each physical
leaf. The simulated instrument and outcome map \(\omega\) are fixed gadget
data, although they are not entries of the tuple below.

Let \(\operatorname{BL}\) be the branch-location set of
\(\mathfrak{C}\), and let
\begin{equation}
    \mathcal{B}_{\mathfrak{C}}
    \subseteq
    2^{\operatorname{BL}}
    \label{eq:fault-tolerant-gate-gadget-bad-fault-support-family}
\end{equation}
be the gadget's \emph{(primary) bad-support family}. We say that
\begin{equation}
    \left(
        \mathfrak{C},
        \operatorname{ctype}_{\mathrm{in}},
        \operatorname{ctype}_{\mathrm{out}},
        \mathcal{B}_{\mathfrak{C}}
    \right)
\end{equation}
is a \emph{fault-tolerant gadget} simulating \(\mathtt{M}\) if
the following condition holds for every choice of leaf, good fault
support, and supported histories specified below.

Fix a leaf \(\mu\), and let \(\operatorname{BL}_\mu\)
denote the branch-location set \(L_{p_\mu}\) on that complete path.
Fix a fault support
\(F\subseteq\operatorname{BL}\) that is \emph{good along \(p_\mu\)},
meaning that
\begin{equation}
    F\cap\operatorname{BL}_\mu
       \in\operatorname{Avoid}_{\operatorname{BL}}
          \left(\mathcal B_{\mathfrak C}\right).
\end{equation}
Fix \(F\)-supported Pauli-fault histories
\[
    \bar{\mathcal S},\bar{\mathcal T}
       \in\mathbb S_F(p_\mu).
\]
 For arbitrary \(\Phi_{\mathrm L}\in\mathcal L(\mathcal H_{Q_{\mathrm L,\mathrm{in}}})\),
\(\Psi_{\mathrm{GA}}^{\mathrm{in}}\in\mathcal L(\mathcal H_{Q_{\mathrm{GA},\mathrm{in}}})\),
and every input operator
 \(\sigma_{\mathfrak{C}}^{\mathrm{in}} \in \mathcal{L} (\mathcal{H}_{Q_{\mathfrak{C}}})\)
satisfying
\begin{equation}
    \left(\operatorname{enc}_{\mathrm{in}}
        \otimes\operatorname{id}_{Q_{\mathrm{A},\mathrm{in}}}\right)
    \left(\Phi_{\mathrm L}\otimes\Psi_{\mathrm{GA}}^{\mathrm{in}}\right)
    \preceq_{\mathcal{B}_{\mathrm{in}}}^{Q_{\mathfrak{C}}}
    \sigma_{\mathfrak{C}}^{\mathrm{in}},
    \label{eq:fault-tolerant-gate-gadget-good-input}
\end{equation}
there exists
 \(\Psi_{\mathrm{GA}}^{\mathrm{out}} \in \mathcal L(\mathcal H_{Q_{\mathrm{GA},\mathrm{out}}})\)
such that
\begin{equation}
    (\operatorname{enc}_{\mathrm{out}}\otimes
        \operatorname{id}_{Q_{\mathrm A,\mathrm{out}}})
    \bigl(\mathcal M_{\mathtt M,\omega(\mu)}(\Phi_{\mathrm L})\otimes\Psi_{\mathrm{GA}}^{\mathrm{out}}\bigr)
    \preceq_{\mathcal B_{\mathrm{out}}}^{Q_{\mathfrak C}}
    \mathcal P^{\operatorname{Pauli}}_{p_\mu\mid\bar{\mathcal S},\bar{\mathcal T}}
        (\sigma_{\mathfrak C}^{\mathrm{in}}).
    \label{eq:fault-tolerant-gate-gadget-simulation}
\end{equation}
\end{definition}

\begin{remark}[Branch-dependent output code types]
More generally, one can define gadgets in which different output code
types are assigned to different branches. For simplicity, we assume
that all branches have the same output code type.
\end{remark}

\begin{remark}[Ambient qubit sets]
\label{rem:fault-tolerant-gadget-ambient-avoiding-supports}
Although
\(\mathcal{B}_{\mathrm{in}}\subseteq2^{Q_{\mathrm P,\mathrm{in}}}\) and
\(\mathcal{B}_{\mathrm{out}}
\subseteq2^{Q_{\mathrm P,\mathrm{out}}}\), the operators in
Eqs.~\eqref{eq:fault-tolerant-gate-gadget-good-input} and
\eqref{eq:fault-tolerant-gate-gadget-simulation} act on
\(Q_{\mathfrak{C}}\). The code-type bad-support families are therefore
included canonically in \(2^{Q_{\mathfrak{C}}}\). The notation
 \(X \preceq_{\mathcal{B}}^{Q_{\mathfrak{C}}} Y\)
means that the deviation support belongs to
\(\operatorname{Avoid}_{Q_{\mathfrak{C}}}(\mathcal{B})\). The
bad-support test depends on the intersection of the deviation support
with the physical block, so the support can include any auxiliary
physical qubits. The gauge register is encoded into the block, and the
same test applies when that register is correlated with auxiliary qubits.
\end{remark}

Preparation from arbitrary physical inputs is included by taking the
input code type to be the zero-qubit type
\((\varnothing,\varnothing,\varnothing,\varnothing,
\operatorname{id}_{\mathbb C},\varnothing)\). Then
\(Q_{\mathrm L,\mathrm{in}}=\varnothing\), and every incoming operator is
good: in Eq.~\eqref{eq:fault-tolerant-gate-gadget-good-input}, take
\(\Phi_{\mathrm L}=1\) and \(\Psi_{\mathrm{GA}}^{\mathrm{in}}=\sigma^{\mathrm{in}}_{\mathfrak C}\)
with the identity deviation. Preparing a target
\(\rho_{\mathrm L}\in\mathsf D(\mathcal H_{Q_{\mathrm L,\mathrm{out}}})\)
corresponds to \(B_{\mathtt M}=\{*\}\) and
\(\mathcal M_{\mathtt M,*}(z)=z\rho_{\mathrm L}\), \(z\in\mathbb C\).
Destructive measurement is included by taking the output code type to
be the zero-qubit type. Its logical branch maps are measurement
effects with scalar output. The output gauge register is empty. All retained physical qubits then belong
to \(Q_{\mathrm{A},\mathrm{out}}\); the definition requires the correct logical
effect on good inputs without asserting that those qubits remain
encoded.

The distinction between a correctable physical error and an incorrect
logical state is essential for injection. An injected state can be
well encoded while its logical value is noisy. We therefore separate protection of the encoding from restrictions
on its logical noise support. Several additional fault conditions can
certify different avoiding conditions for the same logical map.

For a linear map
\[
 \mathcal N^{\mathrm L}:\mathcal L(\mathcal H_{Q_{\mathrm L,\mathrm{out}}})
       \longrightarrow\mathcal L(\mathcal H_{Q_{\mathrm L,\mathrm{out}}}),
\]
write \(\operatorname{supp}(\mathcal N^{\mathrm L})\) for its smallest
logical-qubit support \(F^{\mathrm L}\subseteq Q_{\mathrm L,\mathrm{out}}\). Thus
\begin{equation}
 \mathcal N^{\mathrm L}
 =\operatorname{id}_{Q_{\mathrm L,\mathrm{out}}\setminus F^{\mathrm L}}
       \otimes\mathcal N_{F^{\mathrm L}},
 \label{eq:logical-noise-map-support}
\end{equation}
where \(\mathcal N_{F^{\mathrm L}}:\mathcal L(\mathcal H_{F^{\mathrm L}})
\to\mathcal L(\mathcal H_{F^{\mathrm L}})\) is linear.
This smallest support is the union of the supports of the nonzero
terms in the Pauli-superoperator expansion of \(\mathcal N^{\mathrm L}\).
In particular, every scalar multiple of the identity map, including
the zero map, has empty support.

\begin{definition}[Noisy state-preparation gadget]
\label{def:noisy-state-preparation-gadget}
Use the physical circuit, boundary code types, boundary register notation,
and outcome assignment of
Definition~\ref{def:fault-tolerant-gate-gadget}, without assuming its
simulation condition. Require
\(Q_{\mathrm L,\mathrm{in}}=\varnothing\), and fix a target
\(\rho_{\mathrm L}\in\mathsf D(\mathcal H_{Q_{\mathrm L,\mathrm{out}}})\).
The intended generalized gate has the singleton outcome set
\(\{*\}\) and map \(\mathcal M_{\mathtt M,*}(z)=z\rho_{\mathrm L}\),
\(z\in\mathbb C\). Let \(\mathcal B_{\mathfrak C}\subseteq
2^{\operatorname{BL}}\) be its \emph{primary bad-support family}, included in the tuple
\begin{equation}
 \left(\mathfrak C,\operatorname{ctype}_{\mathrm{in}},
              \operatorname{ctype}_{\mathrm{out}},
              \mathcal B_{\mathfrak C}\right).
 \label{eq:noisy-state-preparation-gadget-tuple}
\end{equation}

Fix an index set \(I\) and specify, as additional data outside the tuple,
the pairs of physical and logical bad-support families
\begin{equation}
 \begin{gathered}
 \left\{(\mathcal B_{\mathfrak C,i},
                 \mathcal B^{\mathrm L}_{\mathfrak C,i}):i\in I\right\},\\
 \mathcal B_{\mathfrak C,i}\subseteq2^{\operatorname{BL}},
 \qquad
 \mathcal B^{\mathrm L}_{\mathfrak C,i}\subseteq2^{Q_{\mathrm L,\mathrm{out}}}.
 \end{gathered}
 \label{eq:noisy-state-preparation-logical-map-data}
\end{equation}
The families \(\mathcal B_{\mathfrak C,i}\) are its
\emph{supplementary bad-support families}; the families
\(\mathcal B^{\mathrm L}_{\mathfrak C,i}\) are their
\emph{associated logical bad-support families}.
We call this tuple a \emph{noisy state-preparation gadget}
for \(\rho_{\mathrm L}\) if the following conditions hold with a single
logical noise map for each fixed choice of leaf and fault data.

\emph{Protected output.} Fix a leaf \(\mu\), a support \(F\subseteq\operatorname{BL}\)
with
\(F\cap\operatorname{BL}_\mu\in
\operatorname{Avoid}_{\operatorname{BL}}(\mathcal B_{\mathfrak C})\),
and histories
\(\bar{\mathcal S},\bar{\mathcal T}\in\mathbb S_F(p_\mu)\).
There exists a linear logical noise map
\[
 \mathcal N^{\mathrm L}:\mathcal L(\mathcal H_{Q_{\mathrm L,\mathrm{out}}})
       \longrightarrow\mathcal L(\mathcal H_{Q_{\mathrm L,\mathrm{out}}}),
\]
independent
of the input, such that for every
\(\sigma^{\mathrm{in}}_{\mathfrak C}\in
\mathcal L(\mathcal H_{Q_{\mathfrak C}})\) there is an operator
\(\Psi_{\mathrm{GA}}^{\mathrm{out}}\in\mathcal L(\mathcal H_{Q_{\mathrm{GA},\mathrm{out}}})\)
satisfying
\begin{equation}
    (\operatorname{enc}_{\mathrm{out}}\otimes
        \operatorname{id}_{Q_{\mathrm A,\mathrm{out}}})
    \bigl(\mathcal N^{\mathrm L}(\rho_{\mathrm L})\otimes\Psi_{\mathrm{GA}}^{\mathrm{out}}\bigr)
    \preceq_{\mathcal B_{\mathrm{out}}}^{Q_{\mathfrak C}}
    \mathcal P^{\operatorname{Pauli}}_{p_\mu\mid\bar{\mathcal S},\bar{\mathcal T}}
        (\sigma_{\mathfrak C}^{\mathrm{in}}).
    \label{eq:noisy-state-preparation-protected-output}
\end{equation}
\emph{Restrictions on the logical support.} The same map \(\mathcal N^{\mathrm L}\) must satisfy
\begin{equation}
 \begin{split}
 F\cap\operatorname{BL}_\mu
    &\in\operatorname{Avoid}_{\operatorname{BL}}
                    (\mathcal B_{\mathfrak C,i})
       \cap\operatorname{Avoid}_{\operatorname{BL}}
                    (\mathcal B_{\mathfrak C})\\
 &\Longrightarrow\quad
 \operatorname{supp}(\mathcal N^{\mathrm L})
   \in\operatorname{Avoid}_{Q_{\mathrm L,\mathrm{out}}}
                    (\mathcal B^{\mathrm L}_{\mathfrak C,i}),
 \qquad i\in I.
 \end{split}
 \label{eq:noisy-state-preparation-logical-map-constraints}
\end{equation}
Thus the support of one logical noise map must avoid every applicable
logical bad-support family simultaneously.
The logical noise map \(\mathcal N^{\mathrm L}\) may depend on the gadget data,
\(\mu\), \(F\), and the
pair of histories, while \(\Psi_{\mathrm{GA}}^{\mathrm{out}}\) and the avoiding
deviation may additionally depend on the input operator.
No positivity or normalization of \(\mathcal N^{\mathrm L}(\rho_{\mathrm L})\) is
required. The supplementary conditions constrain the support of the map,
not only its action on \(\rho_{\mathrm L}\).

\end{definition}

\begin{remark}[Preparing several magic states]
A noisy gadget may prepare several magic states simultaneously.
Suppose that the output logical support is the disjoint union of copy
supports \(Q_{\mathrm L,j}\) and the target is
\(\rho_{\mathrm L}=\bigotimes_j\rho_j\). To certify that copy \(i\) is good,
choose
\[
 \mathcal B^{\mathrm L}_{\mathfrak C,i}=\{\{q\}:q\in Q_{\mathrm L,i}\}.
\]
Avoiding this family means that
\(\operatorname{supp}(\mathcal N^{\mathrm L})\cap Q_{\mathrm L,i}=\varnothing\).
The corresponding physical avoidance condition, together with primary avoidance, then guarantees
\(\mathcal N^{\mathrm L}(\rho_{\mathrm L})=\rho_i\otimes\Theta_i\) for an operator
\(\Theta_i\) on the other copies. Thus the \(i\)-th copy has its
desired logical factor in the fixed Pauli-fault term, while the
other copies may be noisy.
\end{remark}

Input independence requires the logical factor
\(\mathcal N^{\mathrm L}(\rho_{\mathrm L})\) to be fixed for each choice of path and
fault data, even when the incoming state changes. This is the
preparation property used in
Lemma~\ref{lem:decoupling-of-noisy-state-preparation-gadget-errors}
to separate the logical output from the input-dependent joint operator
on the gauge, syndrome, and auxiliary physical qubits.

Both conditions apply without an input-goodness assumption. The
primary bad-support family guarantees an output-avoiding deviation from an encoding
of \(\mathcal N^{\mathrm L}(\rho_{\mathrm L})\); it does not by itself restrict the
logical map. Only its value at \(\rho_{\mathrm L}\) enters the output
condition, so that map need not be unique. The additional pairs restrict its logical-qubit support only when the
fault support on the realized path avoids both
\(\mathcal B_{\mathfrak C}\) and the corresponding
\(\mathcal B_{\mathfrak C,i}\).

Exact-target preparation is recovered by specifying a pair
\((\mathcal B_{\mathfrak C,\mathrm{tar}},
   \mathcal B^{\mathrm L}_{\mathfrak C,\mathrm{tar}})\), where
\begin{equation}
 \mathcal B^{\mathrm L}_{\mathfrak C,\mathrm{tar}}
 :=\{\{q\}:q\in Q_{\mathrm L,\mathrm{out}}\}.
 \label{eq:noisy-state-preparation-exact-target-special-case}
\end{equation}
Avoiding this logical family forces
\(\operatorname{supp}(\mathcal N^{\mathrm L})=\varnothing\), hence
\(\mathcal N^{\mathrm L}=\lambda\operatorname{id}_{Q_{\mathrm L,\mathrm{out}}}\)
for some \(\lambda\in\mathbb C\). With \(\mathcal M_{\mathtt M,*}(z)=z\rho_{\mathrm L}\),
Eq.~\eqref{eq:fault-tolerant-gate-gadget-simulation} holds for
\(z\ne0\) with the output operator \((\lambda/z)\Psi_{\mathrm{GA}}^{\mathrm{out}}\),
where \(\Psi_{\mathrm{GA}}^{\mathrm{out}}\) is the operator from
Eq.~\eqref{eq:noisy-state-preparation-protected-output}. If \(z=0\), the
good-input condition forces the physical input to be zero, and linearity
gives zero output. Thus replacing the primary bad-support family by \(\mathcal B_{\mathfrak C}\cup
\mathcal B_{\mathfrak C,\mathrm{tar}}\) gives a fault-tolerant gadget
for exact preparation. These guarantees concern individual Pauli-fault terms;
summing them may correlate logical and retained systems and does not
imply independence of injected states.

\begin{definition}[Canonical bad-fault-support family]
\label{def:canonical-bad-fault-support-family}
Let
\begin{equation}
    \mathfrak{C}
    =
    \left(
        \mathscr{T},
        T,
        \beta,
        C_{\bullet}
    \right),
    \qquad
    \mathscr{T}
    =
    (V,E),
\end{equation}
be a dynamic circuit, and let
\(\operatorname{BL}\) be its branch-location set.
Denote the unique complete path from the root to the leaf
\(\mu\in V_{\mathrm{leaf}}\) by \(p_{\mu}\).

For a complete path
\begin{equation}
    p_{\mu}
    =
    \left(
        u_0 = r
        \longrightarrow
        u_1
        \longrightarrow
        \cdots
        \longrightarrow
        u_m = \mu
    \right),
\end{equation}
define its \emph{branch-location set} by
\begin{equation}
    \operatorname{BL}_{p_{\mu}}
    :=
    \bigsqcup_{i=0}^{m-1}
    \operatorname{BL}(u_i)
    =
    L_{p_{\mu}}
    \subseteq
    \operatorname{BL}.
    \label{eq:complete-path-branch-location-set}
\end{equation}
For a leaf \(\mu\in V_{\mathrm{leaf}}\), we also write
\begin{equation}
    \operatorname{BL}_{\mu}
    :=
    \operatorname{BL}_{p_{\mu}}.
    \label{eq:leaf-branch-location-set}
\end{equation}

A bad fault-support family
 \(\mathcal{B}_{\mathfrak{C}} \subseteq 2^{\operatorname{BL}}\)
is said to be in \emph{canonical form} if there exists, for every
leaf \(\mu\in V_{\mathrm{leaf}}\), a family
\begin{equation}
    \mathcal{B}_{\mu}
    \subseteq
    2^{\operatorname{BL}_{\mu}}
    \label{eq:pathwise-bad-fault-support-family}
\end{equation}
such that
\begin{equation}
    \mathcal{B}_{\mathfrak{C}}
    =
    \bigcup_{
        \mu\in
        V_{\mathrm{leaf}}
    }
    \mathcal{B}_{\mu}.
    \label{eq:canonical-bad-fault-support-family}
\end{equation}
\end{definition}

\begin{proposition}[Canonicalization of bad fault supports]
\label{prop:canonicalization-of-bad-fault-supports}
Suppose that
\begin{equation}
    \left(
        \mathfrak{C},
        \operatorname{ctype}_{\mathrm{in}},
        \operatorname{ctype}_{\mathrm{out}},
        \mathcal{B}_{\mathfrak{C}}
    \right)
\end{equation}
 is a fault-tolerant gadget or a noisy state-preparation gadget, with specified logical operation
\(\mathtt M\). In the noisy case, let
\(\{(\mathcal B_{\mathfrak C,i},\mathcal B^{\mathrm L}_{\mathfrak C,i}):i\in I\}\)
be its additional data.

For every leaf \(\mu\in V_{\mathrm{leaf}}\), define
\begin{align}
    \mathcal{B}'_{\mu}
    &:=
    \left(
        \mathcal{B}_{\mathfrak{C}}
        \cap
        \left\{
            \varnothing
        \right\}
    \right)
    \nonumber\\
    &\qquad
    {}\cup
    \left\{
        B
        \cap
        \operatorname{BL}_{\mu}
        \mathrel{:}
        B\in\mathcal{B}_{\mathfrak{C}},
        \quad
        B\cap\operatorname{BL}_{\mu}
        \neq
        \varnothing
    \right\}.
    \label{eq:canonicalized-pathwise-bad-fault-support-family}
\end{align}
Set
\begin{equation}
    \mathcal{B}'_{\mathfrak{C}}
    :=
    \bigcup_{
        \mu\in
        V_{\mathrm{leaf}}
    }
    \mathcal{B}'_{\mu}.
    \label{eq:canonicalized-bad-fault-support-family}
\end{equation}
Then
\(\mathcal{B}'_{\mathfrak{C}}\) is in canonical form, and
\begin{equation}
    \left(
        \mathfrak{C},
        \operatorname{ctype}_{\mathrm{in}},
        \operatorname{ctype}_{\mathrm{out}},
        \mathcal{B}'_{\mathfrak{C}}
    \right)
\end{equation}
is a gadget of the same kind with the same logical operation.
For a noisy state-preparation gadget, replace its additional data by
\begin{equation}
 \{(\mathcal B_{\mathfrak C,i}',\mathcal B^{\mathrm L}_{\mathfrak C,i}):i\in I\}.
 \label{eq:noisy-preparation-canonical-indexed-families}
\end{equation}
Here \(\mathcal B_{\mathfrak C,i}'\) denotes the conversion in
Eqs.~\eqref{eq:canonicalized-pathwise-bad-fault-support-family}
and~\eqref{eq:canonicalized-bad-fault-support-family}, with
\(\mathcal B_{\mathfrak C}\) replaced by
\(\mathcal B_{\mathfrak C,i}\). Every supplementary bad-support family is then
canonical, and the noisy preparation conditions hold with the same
logical families \(\mathcal B^{\mathrm L}_{\mathfrak C,i}\).
\end{proposition}

\begin{proof}
It suffices to show that avoidance of each converted family along
a fixed path implies avoidance of the corresponding original family.
The gadget guarantees then apply without changing their witnesses.
Each member of \(\mathcal B'_\mu\) is a subset of
\(\operatorname{BL}_\mu\), so the union is canonical.
Fix a leaf \(\nu\) and a support \(F\) that is good on
\(p_\nu\) for the new family. Suppose, to the contrary, that
some \(B\in\mathcal B_{\mathfrak C}\) satisfies
\(B\subseteq F\cap\operatorname{BL}_\nu\).
If \(B=\varnothing\), it belongs to \(\mathcal B'_\nu\)
by the first term of
Eq.~\eqref{eq:canonicalized-pathwise-bad-fault-support-family}.
Otherwise \(B\cap\operatorname{BL}_\nu=B\ne\varnothing\),
so it belongs to that family by the second term. Both cases
contradict the new avoidance condition. Hence the old pathwise
goodness condition holds, and the original gadget guarantee applies
to every supported pair of histories and every input in its scope.

In the noisy case, each supplementary family
\(\mathcal B_{\mathfrak C,i}'\) is canonical by the same
construction. The preceding argument shows that the fixed new-good
support also avoids \(\mathcal B_{\mathfrak C}\) on \(p_\nu\).
The original noisy preparation condition therefore supplies one
logical noise map \(\mathcal N^{\mathrm L}\) that works for every input.
If \(F\cap\operatorname{BL}_\nu\) additionally avoids
\(\mathcal B_{\mathfrak C,i}'\), the same avoidance
argument, applied to \(\mathcal B_{\mathfrak C,i}\), shows that
it avoids the original supplementary family as well. Thus it belongs to
\[
 \operatorname{Avoid}_{\operatorname{BL}}
          (\mathcal B_{\mathfrak C,i})
 \cap\operatorname{Avoid}_{\operatorname{BL}}
          (\mathcal B_{\mathfrak C}).
\]
Equation~\eqref{eq:noisy-state-preparation-logical-map-constraints}
then gives
\(\operatorname{supp}(\mathcal N^{\mathrm L})\in
\operatorname{Avoid}_{Q_{\mathrm L,\mathrm{out}}}(\mathcal B^{\mathrm L}_{\mathfrak C,i})\)
for every index whose two new avoidance conditions hold. This proves all
supplementary support restrictions simultaneously and preserves the protected-output
guarantee.
\end{proof}

\subsection{Decoupling of gadget errors}
\label{subsec:decoupling-of-gadget-errors}

\begingroup
\tcbset{use color stack,lines before break=4}

Reversible decoding separates the logical subsystem from the
gauge, syndrome, and auxiliary physical qubits \mbox{[Fig.~\ref{fig:revised-gadget-guarantees}(c,d)]}. For a fixed physical leaf and pair
of Pauli-fault histories, we first factor a fault-tolerant gadget into
its generalized logical branch map and a linear auxiliary map on good
inputs. Empty logical interfaces include exact preparation and
destructive measurement in this same identity. We then establish the
corresponding factorization for noisy preparation on every input,
retaining the supplementary support restrictions on its logical noise support.
These two identities are the local ingredients for composing gadgets
into a logical circuit.

Use the circuit and boundary notation of
Definition~\ref{def:fault-tolerant-gate-gadget}. The residual auxiliary maps are
linear maps on the indicated operator spaces; positivity and complete
positivity are not assumed.
The decoded auxiliary spaces include the gauge, syndrome, and auxiliary
physical registers. The input and output spaces are, respectively,
\begin{equation}
 \mathcal H_{Q_{\mathrm{GSA},\mathrm{in}}},\qquad
 \mathcal H_{Q_{\mathrm{GSA},\mathrm{out}}}.
 \label{eq:gadget-errors-auxiliary-spaces}
\end{equation}
For \(\theta\in\{\mathrm{in},\mathrm{out}\}\), extend the boundary
maps to all gadget qubits by
\begin{align}
 \operatorname{renc}_{\theta}^{\mathrm{ext}}
   &:=\operatorname{renc}_{\theta}\otimes\operatorname{id}_{Q_{\mathrm A,\theta}},
 \label{eq:gadget-errors-extended-input-maps}\\
 \operatorname{rdec}_{\theta}^{\mathrm{ext}}
   &:=\operatorname{rdec}_{\theta}\otimes\operatorname{id}_{Q_{\mathrm A,\theta}}.
 \label{eq:gadget-errors-extended-output-maps}
\end{align}
Thus \(\operatorname{renc}_\theta^{\mathrm{ext}}\) is an isomorphism
from \(\mathcal L(\mathcal H_{Q_{\mathrm{LGSA},\theta}})\) onto
\(\mathcal L(\mathcal H_{Q_{\mathfrak C}})\). Its inverse is
\(\operatorname{rdec}_\theta^{\mathrm{ext}}\).
The auxiliary spaces may have different dimensions when the two
logical supports have different cardinalities. The auxiliary maps
below act from
\(\mathcal L(\mathcal H_{Q_{\mathrm{GSA},\mathrm{in}}})\) to
\(\mathcal L(\mathcal H_{Q_{\mathrm{GSA},\mathrm{out}}})\).

For an avoiding fault support, the gadget condition fixes the logical
action on every good input. The next lemma shows that a single linear
map describes the auxiliary action on all such inputs. This uniformity
allows the identity to be used on operator expansions, rather than
choosing a new residual map for each term.

\begin{lemma}[{Decoupling of gadget errors; gauge-free good-input factorization: {\cite[Lemma~4.10]{HNP25}}}]
\label{lem:decoupling-of-gate-gadget-errors}
\label{lem:decoupling-of-state-preparation-gadget-errors}
\label{lem:decoupling-of-measurement-gadget-errors}
 Use the standing notation above. Suppose that
\begin{equation}
    \left(
        \mathfrak{C},
        \operatorname{ctype}_{\mathrm{in}},
        \operatorname{ctype}_{\mathrm{out}},
        \mathcal{B}_{\mathfrak{C}}
    \right)
\end{equation}
is a fault-tolerant gadget simulating \(\mathtt{M}\). Fix a leaf \(\mu\) and a fault support
\(F\subseteq\operatorname{BL}\) that is \emph{good along \(p_\mu\)},
meaning that
\begin{equation}
    F\cap\operatorname{BL}_\mu
       \in\operatorname{Avoid}_{\operatorname{BL}}
          \left(\mathcal B_{\mathfrak C}\right).
\end{equation}
Fix \(F\)-supported Pauli-fault histories
\[
    \bar{\mathcal S},\bar{\mathcal T}
       \in\mathbb S_F(p_\mu).
\]

Call an operator
\begin{equation}
    \sigma_{\mathfrak{C}}^{\mathrm{in}}
    \in
    \mathcal{L}
    \left(
        \mathcal{H}_{Q_{\mathfrak{C}}}
    \right)
\end{equation}
\emph{good} if there exist
\begin{equation}
    \Phi_{\mathrm L}
    \in
    \mathcal{L}
    \left(
        \mathcal H_{Q_{\mathrm L,\mathrm{in}}}
    \right),
    \qquad
    \Psi_{\mathrm{GA}}^{\mathrm{in}}
    \in
    \mathcal{L}
    \left(
        \mathcal H_{Q_{\mathrm{GA},\mathrm{in}}}
    \right)
\end{equation}
such that
\begin{equation}
    (\operatorname{enc}_{\mathrm{in}}\otimes
     \operatorname{id}_{Q_{\mathrm A,\mathrm{in}}})
    \bigl(\Phi_{\mathrm L}\otimes\Psi_{\mathrm{GA}}^{\mathrm{in}}\bigr)
    \preceq_{\mathcal{B}_{\mathrm{in}}}^{Q_{\mathfrak{C}}}
    \sigma_{\mathfrak{C}}^{\mathrm{in}}.
    \label{eq:gate-gadget-errors-good-input}
\end{equation}
Then there exists a linear map
\begin{equation}
    \mathcal{N}^{\mathrm{GSA}}_{
        p_\mu
        \mid
        \bar{\mathcal{S}},
        \bar{\mathcal{T}}
    }
    :
    \mathcal{L}
    \left(
        \mathcal H_{Q_{\mathrm{GSA},\mathrm{in}}}
    \right)
    \longrightarrow
    \mathcal{L}
    \left(
        \mathcal H_{Q_{\mathrm{GSA},\mathrm{out}}}
    \right)
    \label{eq:gate-gadget-errors-auxiliary-noise-map-type}
\end{equation}
such that
\begin{equation}
    \mathcal P^{\operatorname{Pauli}}_{p_\mu\mid\bar{\mathcal S},\bar{\mathcal T}}
    (\sigma_{\mathfrak C}^{\mathrm{in}})
    =
    \bigl[
       \operatorname{renc}_{\mathrm{out}}^{\mathrm{ext}}
       \circ
       (\mathcal M_{\mathtt M,\omega(\mu)}
        \otimes\mathcal N^{\mathrm{GSA}}_{p_\mu\mid\bar{\mathcal S},\bar{\mathcal T}})
       \circ
       \operatorname{rdec}_{\mathrm{in}}^{\mathrm{ext}}
    \bigr](\sigma_{\mathfrak C}^{\mathrm{in}})
    \label{eq:decoupling-of-gate-gadget-errors}
\end{equation}
for every good input
\(\sigma_{\mathfrak{C}}^{\mathrm{in}}\). The auxiliary
map may depend on the fixed gadget, leaf, and fault data,
but not on the good input operator. The identity also holds on
every finite linear combination of good inputs, and remains valid
after tensoring with the identity on a finite-dimensional reference.

\end{lemma}

Corollary~\ref{cor:generalised-decoupling-of-errors} gives the
decoded form of good inputs and their outputs. Combining it with
the simulation condition in
Definition~\ref{def:fault-tolerant-gate-gadget}, we construct a
single residual map on the span of admissible gauge, syndrome,
and auxiliary operators.

\begin{proof}
We first identify the auxiliary operators that can occur on good
inputs, then construct a single linear map on their span.
For this proof, set
\begin{equation}
    \widetilde{\mathcal{P}}_{
        p_\mu
        \mid
        \bar{\mathcal{S}},
        \bar{\mathcal{T}}
    }
    :=
    \operatorname{rdec}_{\mathrm{out}}^{\mathrm{ext}}
    \circ
    \mathcal{P}^{\operatorname{Pauli}}_{
        p_\mu
        \mid
        \bar{\mathcal{S}},
        \bar{\mathcal{T}}
    }
    \circ
    \operatorname{renc}_{\mathrm{in}}^{\mathrm{ext}}.
\end{equation}
If \(\mathcal M_{\mathtt M,\omega(\mu)}=0\), the gadget condition
forces the physical path map to vanish on every good input: a linear
avoiding deviation sends the zero operator to zero. Taking
\(\mathcal N^{\mathrm{GSA}}=0\) proves the claim in this case.
Assume henceforth that the logical map is nonzero.

Call an operator
\(\Xi_{\mathrm{GSA}}\in\mathcal{L}(\mathcal H_{Q_{\mathrm{GSA},\mathrm{in}}})\)
\emph{admissible} if there exist
\begin{equation}
    F_{\mathrm{in}}
    \in
    \operatorname{Avoid}_{Q_{\mathfrak{C}}}
    \left(
        \mathcal{B}_{\mathrm{in}}
    \right),
\end{equation}
a linear map
\begin{equation}
    \mathcal{N}_{F_{\mathrm{in}}}
    :
    \mathcal{L}
    \left(
        \mathcal{H}_{F_{\mathrm{in}}}
    \right)
    \longrightarrow
    \mathcal{L}
    \left(
        \mathcal{H}_{F_{\mathrm{in}}}
    \right),
\end{equation}
and an operator
\(\Psi_{\mathrm{GA}}^{\mathrm{in}}\in
\mathcal{L}(\mathcal H_{Q_{\mathrm{GA},\mathrm{in}}})\) such that, for every
\(\Phi_{\mathrm L}\in\mathcal{L}(\mathcal H_{Q_{\mathrm L,\mathrm{in}}})\),
\begin{equation}
 \bigl[\operatorname{rdec}_{\mathrm{in}}^{\mathrm{ext}}
  \circ(\operatorname{id}_{Q_{\mathfrak C}\setminus F_{\mathrm{in}}}
         \otimes\mathcal N_{F_{\mathrm{in}}})
  \circ(\operatorname{enc}_{\mathrm{in}}\otimes\operatorname{id}_{Q_{\mathrm A,\mathrm{in}}})
 \bigr](\Phi_{\mathrm L}\otimes\Psi_{\mathrm{GA}}^{\mathrm{in}})
 =\Phi_{\mathrm L}\otimes\Xi_{\mathrm{GSA}}.
 \label{eq:gate-gadget-errors-admissible-operator}
\end{equation}
Here
\(\mathcal{B}_{\mathrm{in}}\subseteq2^{Q_{\mathrm P,\mathrm{in}}}\) is
regarded canonically as a family of subsets of
\(Q_{\mathfrak{C}}\). Corollary~\ref{cor:generalised-decoupling-of-errors}
shows that a fixed input deviation and a joint gauge--auxiliary operator
\(\Psi_{\mathrm{GA}}^{\mathrm{in}}\) determine an admissible \(\Xi_{\mathrm{GSA}}\).

Let \(\mathscr{G}_{\mathrm{in}}\) denote the set of admissible
operators. This set need not be a vector space; the construction below
uses its linear span. The corollary gives the following two facts.

First, for every \(\Xi_{\mathrm{GSA}}\in\mathscr{G}_{\mathrm{in}}\), the same
fixed deviation witnesses a good input whose decoded form is
\begin{equation}
    \Phi_{\mathrm L}
    \otimes
    \Xi_{\mathrm{GSA}}
    \label{eq:gate-gadget-errors-admissible-input}
\end{equation}
for every \(\Phi_{\mathrm L}\in\mathcal{L}(\mathcal H_{Q_{\mathrm L,\mathrm{in}}})\). Second, every good
input operator, after applying
\(\operatorname{rdec}_{\mathrm{in}}^{\mathrm{ext}}\), has the form in
Eq.~\eqref{eq:gate-gadget-errors-admissible-input} for some
\(\Xi_{\mathrm{GSA}}\in\mathscr{G}_{\mathrm{in}}\).

Fix \(\Xi_{\mathrm{GSA}}\in\mathscr{G}_{\mathrm{in}}\). For each \(\Phi_{\mathrm L}\),
the simulation condition gives a joint output operator
\(\Psi_{\mathrm{GA}}^{\mathrm{out}}\) and an output-avoiding deviation.
Applying Corollary~\ref{cor:generalised-decoupling-of-errors} to these
data gives an operator
\begin{equation}
 \Theta_{\Xi_{\mathrm{GSA}},\Phi_{\mathrm L}}\in\mathcal L(\mathcal H_{Q_{\mathrm{GSA},\mathrm{out}}})
\end{equation}
such that
\begin{equation}
 \widetilde{\mathcal P}_{p_\mu\mid\bar{\mathcal S},\bar{\mathcal T}}
    (\Phi_{\mathrm L}\otimes\Xi_{\mathrm{GSA}})
 =\mathcal M_{\mathtt M,\omega(\mu)}(\Phi_{\mathrm L})\otimes\Theta_{\Xi_{\mathrm{GSA}},\Phi_{\mathrm L}}.
 \label{eq:gate-gadget-errors-fixed-admissible-input}
\end{equation}

We use the elementary fact that if linear maps
\(A:V\to W\) and \(G:V\to W\otimes E\) satisfy
\begin{equation}
    G(v)
    =
    A(v)
    \otimes
    e_v
\end{equation}
for every \(v\in V\), then there exists a single \(e\in E\) such
that \(G(v)=A(v)\otimes e\) for every \(v\). To see this, first note
that \(G\) vanishes on \(\ker(A)\), and hence descends to
\(\operatorname{ran}(A)\).  For independent basis vectors \(w_i,w_j\) of
\(\operatorname{ran}(A)\), applying the descended map to
\(w_i+w_j\) gives
\(w_i\otimes e_i+w_j\otimes e_j=(w_i+w_j)\otimes e_{ij}\).
Taking the two coordinate functionals gives \(e_i=e_j=e_{ij}\).
Linearity then gives a common factor on the whole range.
A one-dimensional range has only one basis factor, and if \(A=0\)
then \(G=0\) and one may take \(e=0\).

Applying this fact to
Eq.~\eqref{eq:gate-gadget-errors-fixed-admissible-input} gives an
operator \(\Theta_{\Xi_{\mathrm{GSA}}}\), independent of \(\Phi_{\mathrm L}\), such that
\begin{equation}
 \widetilde{\mathcal P}_{p_\mu\mid\bar{\mathcal S},\bar{\mathcal T}}
    (\Phi_{\mathrm L}\otimes\Xi_{\mathrm{GSA}})
 =\mathcal M_{\mathtt M,\omega(\mu)}(\Phi_{\mathrm L})\otimes\Theta_{\Xi_{\mathrm{GSA}}}
 \label{eq:gate-gadget-errors-uniform-logical-input}
\end{equation}
for every \(\Phi_{\mathrm L}\).

Choose a basis
\(\{\Xi_{\mathrm{GSA},j}\}_{j=1}^{s}\) of
\(\operatorname{span}(\mathscr{G}_{\mathrm{in}})\) consisting of
admissible operators. Let \(\Theta_j\) be the operator obtained from
Eq.~\eqref{eq:gate-gadget-errors-uniform-logical-input} for
\(\Xi_{\mathrm{GSA},j}\). Define
\begin{equation}
    \mathcal{N}^{\mathrm{GSA}}_{
        p_\mu
        \mid
        \bar{\mathcal{S}},
        \bar{\mathcal{T}}
    }
    \left(
        \Xi_{\mathrm{GSA},j}
    \right)
    :=
    \Theta_j,
    \qquad
    1\leq j\leq s.
    \label{eq:gate-gadget-errors-auxiliary-map-on-basis}
\end{equation}
 Extend it linearly on \(\operatorname{span}(\mathscr G_{\mathrm{in}})\),
then choose a complementary subspace of
\(\mathcal L(\mathcal H_{Q_{\mathrm{GSA},\mathrm{in}}})\) and define it arbitrarily
there. If the span is zero, take
the zero map. Linearity and
Eq.~\eqref{eq:gate-gadget-errors-uniform-logical-input} give the
claimed identity after decoding every good input. Applying
\(\operatorname{renc}_{\mathrm{out}}^{\mathrm{ext}}\) gives
Eq.~\eqref{eq:decoupling-of-gate-gadget-errors}. The construction
depends only on the fixed path data and fixed bases, not on the input
operator. Linearity extends the identity to finite linear
combinations of good inputs. Tensoring this identity with an
identity map gives the asserted extension to a reference.
\end{proof}

For a preparation gadget with the zero-qubit input code type,
every input is good, so the preceding identity holds on the whole
physical input operator space. For destructive measurement with the
zero-qubit output code type, the logical branch map has scalar output.
The output gauge and syndrome registers are empty, so the auxiliary
map produces an operator on the retained physical qubits.

For noisy preparation, the protected-output condition supplies a
logical factor fixed by the leaf and fault histories. We extract the remaining operator using a linear functional. This also handles
logical factors of zero trace, which can occur in Pauli-fault terms.

\begin{lemma}[Decoupling of noisy state-preparation gadget errors]
\label{lem:decoupling-of-noisy-state-preparation-gadget-errors}
Use the standing boundary notation. Suppose that
\[
 \left(\mathfrak C,\operatorname{ctype}_{\mathrm{in}},
       \operatorname{ctype}_{\mathrm{out}},\mathcal B_{\mathfrak C}\right)
\]
is a noisy state-preparation gadget with
\(Q_{\mathrm L,\mathrm{in}}=\varnothing\), target
\(\rho_{\mathrm L}\in\mathsf D(\mathcal H_{Q_{\mathrm L,\mathrm{out}}})\), and
supplementary families indexed by \(I\). Fix a leaf \(\mu\), a fault
support \(F\subseteq\operatorname{BL}\) with
\[
 F\cap\operatorname{BL}_\mu\in
 \operatorname{Avoid}_{\operatorname{BL}}(\mathcal B_{\mathfrak C}),
\]
and histories \(\bar{\mathcal S},\bar{\mathcal T}\in\mathbb S_F(p_\mu)\).
Then there exist linear maps
\begin{align}
 \mathcal N^{\mathrm L}_{p_\mu\mid\bar{\mathcal S},\bar{\mathcal T}}:
 &\mathcal L(\mathcal H_{Q_{\mathrm L,\mathrm{out}}})\longrightarrow
             \mathcal L(\mathcal H_{Q_{\mathrm L,\mathrm{out}}}),\nonumber\\
 \mathcal N^{\mathrm{GSA}}_{p_\mu\mid\bar{\mathcal S},\bar{\mathcal T}}:
 &\mathcal L(\mathcal H_{Q_{\mathrm{GSA},\mathrm{in}}})\longrightarrow
             \mathcal L(\mathcal H_{Q_{\mathrm{GSA},\mathrm{out}}}),
 \label{eq:noisy-preparation-decoupling-map-types}
\end{align}
independent of the input operator. Define the effective logical map
\(\mathcal M^{\mathrm n}_{p_\mu\mid\bar{\mathcal S},\bar{\mathcal T}}:
\mathbb C\to\mathcal L(\mathcal H_{Q_{\mathrm L,\mathrm{out}}})\) by
\begin{equation}
 \mathcal M^{\mathrm n}_{p_\mu\mid\bar{\mathcal S},\bar{\mathcal T}}(z)
 :=z\,\mathcal N^{\mathrm L}_{p_\mu\mid\bar{\mathcal S},\bar{\mathcal T}}(\rho_{\mathrm L}),
 \qquad z\in\mathbb C.
 \label{eq:noisy-preparation-effective-logical-map}
\end{equation}
On the entire physical input operator space,
\begin{equation}
 \mathcal P^{\operatorname{Pauli}}_{p_\mu\mid\bar{\mathcal S},\bar{\mathcal T}}
 =
 \operatorname{renc}_{\mathrm{out}}^{\mathrm{ext}}
 \circ
 (\mathcal M^{\mathrm n}_{p_\mu\mid\bar{\mathcal S},\bar{\mathcal T}}
  \otimes\mathcal N^{\mathrm{GSA}}_{p_\mu\mid\bar{\mathcal S},\bar{\mathcal T}})
 \circ
 \operatorname{rdec}_{\mathrm{in}}^{\mathrm{ext}}.
 \label{eq:decoupling-of-noisy-state-preparation-gadget-errors}
\end{equation}
The map identity also holds with any finite-dimensional external
reference left untouched.
The same logical noise map can be chosen to satisfy every applicable
supplementary support restriction simultaneously:
\begin{equation}
 \begin{split}
 F\cap\operatorname{BL}_\mu
 &\in\operatorname{Avoid}_{\operatorname{BL}}(\mathcal B_{\mathfrak C})
       \cap\operatorname{Avoid}_{\operatorname{BL}}(\mathcal B_{\mathfrak C,i})\\
 &\Longrightarrow\quad
 \operatorname{supp}\!\left(
       \mathcal N^{\mathrm L}_{p_\mu\mid\bar{\mathcal S},\bar{\mathcal T}}
                       \right)
       \in\operatorname{Avoid}_{Q_{\mathrm L,\mathrm{out}}}
                            (\mathcal B^{\mathrm L}_{\mathfrak C,i}),
 \quad i\in I.
 \end{split}
 \label{eq:noisy-preparation-decoupling-logical-noise-choice}
\end{equation}
The maps may depend on the fixed gadget, leaf, support, and histories.
\end{lemma}

\begin{proof}
Suppress the fixed leaf and history indices. Choose the map
\(\mathcal N^{\mathrm L}\) in
Definition~\ref{def:noisy-state-preparation-gadget}, with all its
applicable logical-support restrictions, and set
\(\Phi_{\mathrm L}^{\mathrm n}:=\mathcal N^{\mathrm L}(\rho_{\mathrm L})\). Since the logical
input support is empty, define the decoded physical map by
\[
 \widetilde{\mathcal P}:=
 \operatorname{rdec}_{\mathrm{out}}^{\mathrm{ext}}
 \circ\mathcal P^{\operatorname{Pauli}}_{p_\mu\mid
                                \bar{\mathcal S},\bar{\mathcal T}}
 \circ\operatorname{renc}_{\mathrm{in}}^{\mathrm{ext}}:
 \mathcal L(\mathcal H_{Q_{\mathrm{GSA},\mathrm{in}}})\longrightarrow
 \mathcal L(\mathcal H_{Q_{\mathrm{LGSA},\mathrm{out}}}).
\]
For each \(X\in\mathcal L(\mathcal H_{Q_{\mathrm{GSA},\mathrm{in}}})\), apply the
protected-output condition to
\(\operatorname{renc}_{\mathrm{in}}^{\mathrm{ext}}(X)\).
The condition supplies a joint operator \(\Psi_{\mathrm{GA}}^{\mathrm{out}}\)
and an output-avoiding deviation. Applying
Corollary~\ref{cor:generalised-decoupling-of-errors} to these data gives
\begin{equation}
 \widetilde{\mathcal P}(X)=\Phi_{\mathrm L}^{\mathrm n}\otimes\Sigma_X,
 \qquad\Sigma_X\in\mathcal L(\mathcal H_{Q_{\mathrm{GSA},\mathrm{out}}}).
 \label{eq:noisy-preparation-decoupling-fixed-factor}
\end{equation}
If \(\Phi_{\mathrm L}^{\mathrm n}=0\), the decoded map is zero; take
\(\mathcal N^{\mathrm{GSA}}=0\), preserving the chosen
\(\mathcal N^{\mathrm L}\). Otherwise choose a linear functional
\(f:\mathcal L(\mathcal H_{Q_{\mathrm L,\mathrm{out}}})\to\mathbb C\)
with \(f(\Phi_{\mathrm L}^{\mathrm n})=1\), for example
\[
 f(A)=\frac{\operatorname{Tr}[(\Phi_{\mathrm L}^{\mathrm n})^\dagger A]}
                  {\operatorname{Tr}[(\Phi_{\mathrm L}^{\mathrm n})^\dagger
                                                \Phi_{\mathrm L}^{\mathrm n}]}.
\]
Set
\begin{equation}
 \mathcal N^{\mathrm{GSA}}
   :=(f\otimes\operatorname{id}_{Q_{\mathrm{GSA},\mathrm{out}}})
                                      \circ\widetilde{\mathcal P}.
 \label{eq:noisy-preparation-decoupling-auxiliary-extraction}
\end{equation}
This fixed linear map satisfies
\(\widetilde{\mathcal P}(X)=
\Phi_{\mathrm L}^{\mathrm n}\otimes\mathcal N^{\mathrm{GSA}}(X)\) for every
\(X\). The empty logical input identifies
\(\mathbb C\otimes\mathcal L(\mathcal H_{Q_{\mathrm{GSA},\mathrm{in}}})\)
with \(\mathcal L(\mathcal H_{Q_{\mathrm{GSA},\mathrm{in}}})\), so
\(\widetilde{\mathcal P}=
\mathcal M^{\mathrm n}\otimes\mathcal N^{\mathrm{GSA}}\).
Composing with the inverse boundary maps proves the claimed physical
identity. The construction does not change \(\mathcal N^{\mathrm L}\), so
all its supplementary support restrictions remain valid, including in the zero case.
Linearity also gives the identity with any external reference left
untouched.
\end{proof}

The effective logical map is
\(\mathcal M^{\mathrm n}=\mathcal N^{\mathrm L}\circ\mathcal M_{\mathtt M,*}\).
The auxiliary map contains all dependence on the incoming operator;
the logical output factor and its certified support are fixed by the
path and fault histories.

In Fig.~\ref{fig:revised-gadget-guarantees}(c), the logical
outcome \(b=\omega(\mu)\) selects the target logical instrument component
\(\mathcal M_{\mathtt M,b}\). In Fig.~\ref{fig:revised-gadget-guarantees}(d),
the prepared logical factor \(\mathcal N^{\mathrm L}(\rho_{\mathrm L})\)
can depend on the chosen path and the pair of Pauli-fault histories.
In both cases, the residual map acts on the joint gauge, syndrome, and
auxiliary registers.

\endgroup %

\section{Composition of circuits}
\label{sec:composition-of-gadgets}

{To assemble individual gadgets into a complete computation, we need
composition rules for matching quantum interfaces, selecting adaptive
continuations, and synchronizing parallel branches.
We first equip physical dynamic circuits with logical-outcome labels and
leaf-depth regulation conditions.
These labels and conditions specify how continuations are grafted in
conditional or uniform serial composition and how branches are paired at
matching time steps in parallel composition.
The resulting path-map identities follow directly from the composed edge
and layer maps.

We then define serial composition at a leaf and parallel composition for
generalized circuits with changing qubit supports and unequal branch depths.
In parallel composition, explicit identity gates preserve the outputs of
components that finish early while the remaining components continue.
Together, these constructions provide the compositional framework for the
gadget simulations of Section~\ref{sec:simulation-of-dynamic-circuits}.}

\subsection{Logical-outcome-equipped circuits and leaf-depth regulation}
\label{subsec:logical-outcome-circuits-and-leaf-depth-regulation}

 A continuation selected by a logical outcome must be available after
every physical record representing that outcome. We therefore specify
both the assignment of logical labels to physical leaves and the times
at which those leaves are reached. We introduce equipped circuits to
record this information independently of a fault-tolerance guarantee.
We define time translations and impose termination-time conditions
for conditional and uniform serial composition and synchronized parallel
composition.

\begin{definition}[Logical-outcome-equipped circuit]
\label{def:logical-outcome-circuit}
Let
\begin{equation}
    \mathfrak{C}
    =
    \left(
        \mathscr{T},
        T,
        \beta,
        C_{\bullet}
    \right),
    \qquad
    \mathscr{T}
    =
    (V,E),
\end{equation}
 be a dynamic circuit, and let \(V_{\mathrm{leaf}}\) be the leaf
set of \(\mathscr T\). A \emph{logical-outcome-equipped circuit}, called
an \emph{equipped circuit} for short, is a triple
\begin{equation}\mathfrak C^{\mathrm{eq}}:=
    \left(
        \mathfrak{C},
        B,
        \omega
    \right),
    \label{eq:logical-outcome-circuit}
\end{equation}
where \(B\) is a finite set of logical-outcome labels and
\begin{equation}
    \omega
    :
    V_{\mathrm{leaf}}
    \longrightarrow
    B
    \label{eq:logical-outcome-circuit-logical-outcome-map}
\end{equation}
is a surjective map assigning a logical outcome to each physical leaf.

For every \(b\in B\), define
\begin{equation}
    V_{\mathrm{leaf},b}
    :=
    \omega^{-1}(b).
    \label{eq:logical-outcome-leaf-set}
\end{equation}

\end{definition}

The map \(\omega\) assigns labels while retaining every physical
history in the adaptive tree. Surjectivity ensures that each label has
at least one physical leaf; it makes no assertion about that leaf's
probability for a given input. The code types, logical instrument, and
fault-support conditions needed for logical correctness are additional
gadget data.

For example, a fault-tolerant gadget simulating \(\mathtt M\)
with dynamic circuit \(\mathfrak C\) and outcome map \(\omega\)
has underlying equipped circuit
\((\mathfrak C,B_{\mathtt M},\omega)\).
Keeping this triple discards the fault-tolerance data but preserves
the information needed to assemble its adaptive tree with other
circuits. The same construction applies to noisy state-preparation gadgets
with their specified outcome maps.

The time labels of a component can be translated to match its
position in a larger circuit. We use the same convention for physical
and generalized circuits.

\begin{definition}[Time translation of circuits]
\label{def:circuit-time-translation}
Let a static or dynamic circuit begin at time \(t_{\mathrm i}\), and
let \(\delta\in\mathbb Z\) satisfy \(t_{\mathrm i}+\delta\geq0\).
Its \emph{time translation by \(\delta\)} adds \(\delta\) to every
time label. For a static circuit, define
\begin{equation}
 \operatorname{shift}_\delta(C)
 :=(L,T+\delta,\mathtt M_\bullet),
 \qquad (T+\delta)(\ell):=T(\ell)+\delta.
 \label{eq:static-circuit-time-translation}
\end{equation}
For a dynamic circuit
\(\mathfrak C=(\mathscr T,T,\beta,C_\bullet)\), with internal
vertex set \(V_{\mathrm{int}}\), define
\begin{equation}
 \operatorname{shift}_\delta(\mathfrak C)
 :=\bigl(\mathscr T,T+\delta,\beta,
          (\operatorname{shift}_\delta(C_u))_{u\in V_{\mathrm{int}}}\bigr),
 \label{eq:dynamic-circuit-time-translation}
\end{equation}
where \((T+\delta)(u):=T(u)+\delta\). The same formulas apply
to generalized static and dynamic circuits.
For an equipped circuit, set
\[
 \operatorname{shift}_\delta(\mathfrak C^{\mathrm{eq}})
 :=(\operatorname{shift}_\delta(\mathfrak C),B,\omega).
\]
For a gadget, translate its underlying circuit and retain its other
data. In every case, location and vertex labels, gate assignments,
qubit supports, and outcome labels are retained.
\end{definition}

The translated circuit runs between \(t_{\mathrm i}+\delta\) and
\(t_{\mathrm f}+\delta\). Time differences and gate assignments
are unchanged, so its path lengths and ideal path maps are unchanged.
Its branch-location set is also unchanged because branch locations
are pairs of vertex and location labels.

 If a continuation depends only on the logical outcome, a common
termination time for all physical leaves with that outcome provides a
well-defined starting time. The parallel composition of equipped circuits in
Subsection~\ref{subsec:serial-and-parallel-compositions} requires a
common termination time across all leaves.

\begin{definition}[Leaf-depth regulation]
\label{def:gadget-uniform-leaf-depth}
Let \((\mathfrak C,B,\omega)\) be an equipped circuit implemented
between time steps
\(t_{\mathrm{i}}\) and \(t_{\mathrm{f}}\), and let \(T\) be the
time-label map of the adaptive branch tree of \(\mathfrak{C}\).

The equipped circuit satisfies the \emph{outcome-wise leaf-depth
regulation} if
\begin{equation}
    T(\mu)
    =
    T(\nu)
    \qquad
    \text{whenever }
    \mu,\nu\in V_{\mathrm{leaf}}
    \text{ and }
    \omega(\mu)
    =
    \omega(\nu).
    \label{eq:partially-uniform-leaf-depth}
\end{equation}
 Equivalently, for every \(b\in B\), there is a unique time
\(t_{\mathrm{f},b}\) such that
\begin{equation}
    T(\mu)
    =
    t_{\mathrm{f},b}
    \qquad
    \text{for every }
    \mu\in V_{\mathrm{leaf},b}.
    \label{eq:logical-outcome-leaf-termination-time}
\end{equation}
The depth associated with logical outcome \(b\) is
\begin{equation}
    \operatorname{depth}_{b}
    \left(
        \mathfrak C^{\mathrm{eq}}
    \right)
    :=
    t_{\mathrm{f},b}
    -
    t_{\mathrm{i}}.
    \label{eq:logical-outcome-gadget-depth}
\end{equation}

The equipped circuit satisfies the \emph{global leaf-depth
regulation} if
\begin{equation}
    T(\mu)
    =
    t_{\mathrm{f}}
    \qquad
    \text{for every }
    \mu\in V_{\mathrm{leaf}}.
    \label{eq:completely-uniform-leaf-depth}
\end{equation}
In this case, its common depth is
\begin{equation}
    \operatorname{depth}
    \left(
        \mathfrak{C}
    \right)
    :=
    t_{\mathrm{f}}
    -
    t_{\mathrm{i}}.
    \label{eq:gadget-depth}
\end{equation}
 Global leaf-depth regulation is the special case of outcome-wise
regulation in which \(t_{\mathrm{f},b}=t_{\mathrm f}\) for all
\(b\in B\).
\end{definition}

Padding supplies explicit idle operations when circuits must wait or
use a common qubit support. We represent each idle time step by a
layer of one-qubit identity gates. These gates are physical locations
subject to the noise model, so the equipped-circuit construction below
does not by itself provide a fault-tolerance guarantee.

\begin{definition}[Padding gadget]
\label{def:padding-gadget}
Fix a physical qubit set \(Q_{\mathrm{pad}}\subseteq Q\) and time steps
\begin{equation}
    t_{\mathrm{i}},t_{\mathrm{f}}
    \in
    \mathbb{Z}_{\geq 0},
    \qquad
    t_{\mathrm{i}}<t_{\mathrm{f}}.
\end{equation}
Let
\begin{equation}
    \mathscr{T}_{\mathrm{pad}}
    =
    \left(
        V_{\mathrm{pad}},
        E_{\mathrm{pad}}
    \right)
    \label{eq:padding-gadget-tree}
\end{equation}
be the adaptive branch tree consisting of the single directed path
\begin{equation}
    v_{t_{\mathrm{i}}}
    \longrightarrow
    v_{t_{\mathrm{i}}+1}
    \longrightarrow
    \cdots
    \longrightarrow
    v_{t_{\mathrm{f}}},
    \qquad
    T_{\mathrm{pad}}(v_t)=t.
    \label{eq:padding-gadget-path}
\end{equation}
 Use \(*\) for the unique outcome of each identity-gate layer.
The edge-label map is
\begin{equation}
    \beta_{\mathrm{pad}}
    \left(
        v_t,v_{t+1}
    \right)
    =
    *.
    \label{eq:padding-gadget-edge-label-map}
\end{equation}

 For each \(q\in Q_{\mathrm{pad}}\), use the one-qubit physical
identity gate \(\mathtt I_q\), specified by
\begin{equation}
    Q_{\mathtt{I}_q}
    =
    \{q\},
    \qquad
    B_{\mathtt{I}_q}
    =
    \{*\},
    \qquad
    \mathcal{M}_{\mathtt{I}_q,*}
    =
    \operatorname{id}_q.
    \label{eq:padding-gadget-identity-gate}
\end{equation}
For every
\(t=t_{\mathrm{i}},\ldots,t_{\mathrm{f}}-1\), assign to
\(v_t\) the static circuit implemented between time steps
\(t\) and \(t+1\),
\begin{equation}
    C_{v_t}
    =
    \left(
        L_{v_t},
        T_{v_t},
        \mathtt{M}_{v_t,\bullet}
    \right),
    \qquad
    L_{v_t}
    =
    \left\{
        \ell_{t,q}
        \mathrel{:}
        q\in Q_{\mathrm{pad}}
    \right\},
    \label{eq:padding-gadget-identity-vertex-circuit}
\end{equation}
where
\begin{equation}
    T_{v_t}(\ell_{t,q})
    =
    t+1,
    \qquad
    \mathtt{M}_{v_t,\ell_{t,q}}
    =
    \mathtt{I}_q
    \label{eq:padding-gadget-identity-location-assignment}
\end{equation}
for every \(q\in Q_{\mathrm{pad}}\).  Thus each vertex circuit
contains exactly one identity-gate location on every qubit in
\(Q_{\mathrm{pad}}\), and all these gates are applied in parallel.
Every vertex circuit has support \(Q_{\mathrm{pad}}\). They define
a dynamic circuit with this same support,
\begin{equation}
    \mathfrak{C}_{\mathrm{pad}}
    =
    \left(
        \mathscr{T}_{\mathrm{pad}},
        T_{\mathrm{pad}},
        \beta_{\mathrm{pad}},
        C_{\bullet}
    \right).
    \label{eq:padding-dynamic-circuit}
\end{equation}

 Set \(B_{\mathrm{pad}}:=\{*\}\), and let
\begin{equation}
    \omega_{\mathrm{pad}}
    :
    \{v_{t_{\mathrm{f}}}\}
    \longrightarrow
    B_{\mathrm{pad}}
\end{equation}
be the unique map.  The equipped circuit
\begin{equation}
    \left(
        \mathfrak{C}_{\mathrm{pad}},
        B_{\mathrm{pad}},
        \omega_{\mathrm{pad}}
    \right)
    \label{eq:padding-gadget}
\end{equation}
is called the \emph{padding gadget} on \(Q_{\mathrm{pad}}\) between
time steps \(t_{\mathrm{i}}\) and \(t_{\mathrm{f}}\).
\end{definition}

The padding circuit has one leaf at \(t_{\mathrm f}\), hence satisfies
global leaf-depth regulation with depth \(t_{\mathrm f}-t_{\mathrm i}\).
Its ideal complete path map is \(\operatorname{id}_{Q_{\mathrm{pad}}}\),
while its branch-location set contains one location per qubit per time
step. The construction also allows \(Q_{\mathrm{pad}}=\varnothing\):
the vertex circuits then have no gates and their outcome strings are
empty, giving the singleton outcome convention used above.

\subsection{Serial and parallel compositions of equipped circuits}
\label{subsec:serial-and-parallel-compositions}

We now assemble equipped circuits while retaining their physical
histories and logical labels. Conditional serial composition attaches
a continuation only after a selected logical outcome; it requires a
common physical support, outcome-wise leaf-depth regulation, and a
continuation starting at that outcome's termination time. Uniform
serial composition attaches the same continuation at every leaf;
it requires a common physical support, global leaf-depth regulation,
and matching termination and starting times. Parallel composition runs
two circuits on disjoint physical supports over a common time interval,
with global leaf-depth regulation. The three validity lemmas verify
the resulting adaptive trees, timing conditions, and outcome maps, and
identify the ideal map along every complete path.

\begin{figure}[tbp]
  \centering
  \includegraphics[width=\linewidth,height=0.67\textheight,keepaspectratio]{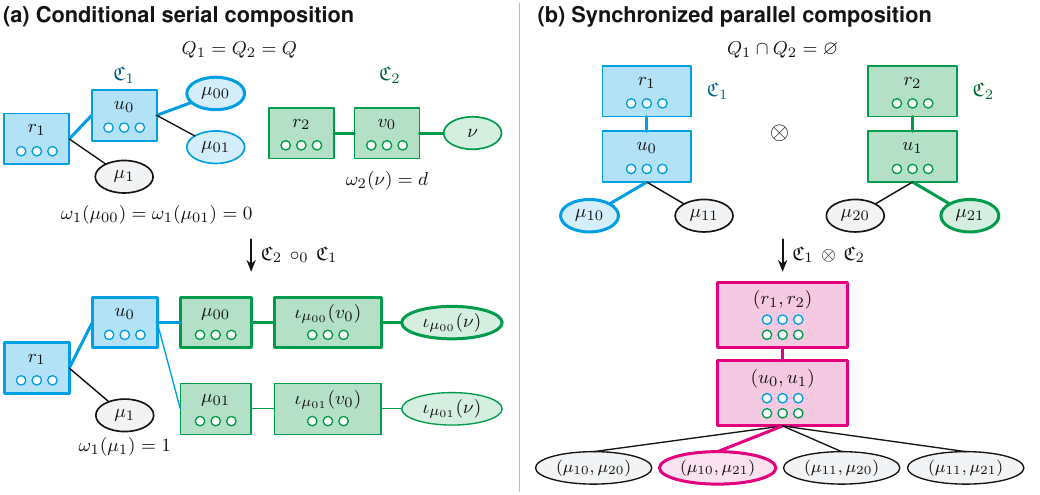}
  \caption{%
Conditional serial and synchronized parallel composition of equipped
circuits. Small circles denote gate locations.
(a) The two circuits have the same physical support
($Q_j:=Q_{\mathfrak C_j}$). The two outcome-zero leaves $\mu_{00}$ and
$\mu_{01}$ become the roots of separate copies of the second circuit. The outcome-one leaf
$\mu_1$ remains terminal. On the highlighted path ending at
$\iota_{\mu_{00}}(\nu)$, the second path map acts after the first
(Definition~\ref{def:serial-composition-of-equipped-circuits}
and Lemma~\ref{lem:serial-equipped-circuit-validity}).
(b) Globally regulated circuits on disjoint supports run over the same
time interval. Vertices at equal times are paired and their layers
combined. The highlighted path ends at $(\mu_{10},\mu_{21})$.
Its ideal map is the tensor product of the two component path maps
(Definition~\ref{def:parallel-composition-of-equipped-circuits}
and Lemma~\ref{lem:parallel-equipped-circuit-validity}).
}\label{fig:revised-circuit-composition}
\end{figure}

Fig.~\ref{fig:revised-circuit-composition}(a) shows how copies
of the continuation are attached to the leaves with the selected outcome.
Fig.~\ref{fig:revised-circuit-composition}(b) shows how parallel
composition pairs vertices at equal times. The component maps along the
selected complete paths are composed in execution order in (a) and
combined by tensor product in (b).

For conditional serial composition, choose the logical outcome at which the
second circuit will run. The common termination time of all leaves
with that outcome allows the same continuation to be attached without
changing its schedule; other leaves remain terminal.

\begin{definition}[Conditional serial composition of equipped circuits]
\label{def:serial-composition-of-equipped-circuits}
For \(j\in\{1,2\}\), let
\begin{equation}
    \mathfrak C_{j}^{\mathrm{eq}}
    :=
    \left(
        \mathfrak{C}_j,
        B_j,
        \omega_j
    \right)
\end{equation}
be an equipped circuit satisfying the outcome-wise leaf-depth
regulation.  Write
\begin{equation}
    \mathfrak{C}_j
    =
    \left(
        \mathscr{T}_j,
        T_j,
        \beta_j,
        C^{(j)}_{\bullet}
    \right),
    \qquad
    \mathscr{T}_j
    =
    \left(
        V_j,
        E_j
    \right).
    \label{eq:serial-equipped-circuit-factors}
\end{equation}
Assume that their derived supports coincide:
\(Q_{\mathfrak C_1}=Q_{\mathfrak C_2}\).
Let \(r_j\) denote the root of \(\mathscr{T}_j\), and let
\begin{equation}
    \omega_j
    :
    V_{j,\mathrm{leaf}}
    \longrightarrow
    B_j
\end{equation}
be the logical-outcome map.  Suppose that \(\mathfrak{C}_j\) starts at
time \(t^{(j)}_{\mathrm{i}}\).

Fix \(b\in B_1\), and define
\begin{equation}
    V_{1,\mathrm{leaf},b}
    :=
    \omega_1^{-1}(b).
\end{equation}
By the outcome-wise leaf-depth regulation, there exists a time
\(t^{(1)}_{\mathrm{f},b}\) such that
\begin{equation}
    T_1(\mu)
    =
    t^{(1)}_{\mathrm{f},b}
    \qquad
    \text{for every }
    \mu\in V_{1,\mathrm{leaf},b}.
    \label{eq:serial-equipped-circuit-selected-leaf-time}
\end{equation}
Suppose that the time intervals are compatible at \(b\), namely,
\begin{equation}
    t^{(1)}_{\mathrm{f},b}
    =
    t^{(2)}_{\mathrm{i}}
    =
    T_2(r_2).
    \label{eq:serial-equipped-circuit-time-compatibility}
\end{equation}

For every \(\mu\in V_{1,\mathrm{leaf},b}\), let
\begin{equation}
    \mathscr{T}^{(\mu)}_2
    =
    \left(
        V^{(\mu)}_2,
        E^{(\mu)}_2
    \right)
\end{equation}
 be a copy of \(\mathscr T_2\) disjoint from \(V_1\) and from
all other copies, and let
\begin{equation}
    \iota_{\mu}
    :
    V_2
    \longrightarrow
    V^{(\mu)}_2
\end{equation}
be the corresponding rooted-tree isomorphism.  Define the grafted tree
\begin{equation}
    \mathscr{T}_2
    \circ_b
    \mathscr{T}_1
    :=
    \left(
        \mathscr{T}_1
        \sqcup
        \bigsqcup_{
            \mu\in V_{1,\mathrm{leaf},b}
        }
        \mathscr{T}^{(\mu)}_2
    \right)
    \bigg/
    \left(
        \iota_{\mu}(r_2)
        \sim
        \mu
        \text{ for every }
        \mu\in V_{1,\mathrm{leaf},b}
    \right).
    \label{eq:serial-equipped-circuit-grafted-tree}
\end{equation}
 We use \(\iota_\mu\) also for the inclusion of the copied vertices
in the quotient, so \(\iota_\mu(r_2)=\mu\).
The grafted tree has root \(r_1\) and leaf set
\begin{equation}
    V_{\mathrm{leaf}}
    =
    \left(
        V_{1,\mathrm{leaf}}
        \setminus
        V_{1,\mathrm{leaf},b}
    \right)
    \sqcup
    \bigsqcup_{
        \mu\in V_{1,\mathrm{leaf},b}
    }
    \iota_{\mu}
    \left(
        V_{2,\mathrm{leaf}}
    \right).
    \label{eq:serial-equipped-circuit-leaf-set}
\end{equation}

Define the time-label map by
\begin{equation}
    T(w)
    :=
    \begin{cases}
        T_1(w),
        & w\in V_1,\\
        T_2(v),
        & w=\iota_\mu(v),\quad
          \mu\in V_{1,\mathrm{leaf},b},\quad v\in V_2.
    \end{cases}
    \label{eq:serial-equipped-circuit-time-label-map}
\end{equation}
The two cases agree at every identified vertex because
\(T_1(\mu)=T_2(r_2)\).  Define the edge-label map by
\begin{equation}
    \beta(e)
    :=
    \begin{cases}
        \beta_1(e),
        & e\in E_1,\\
        \beta_2(u,v),
        & e=\bigl(\iota_\mu(u),\iota_\mu(v)\bigr),\quad
          \mu\in V_{1,\mathrm{leaf},b},\quad (u,v)\in E_2.
    \end{cases}
    \label{eq:serial-equipped-circuit-edge-label-map}
\end{equation}
 Assign the original vertex circuits before the graft and the copied
vertex circuits after it:
\begin{align}
    C_u
    &=
    C^{(1)}_u,
    &&
    u\in V_{1,\mathrm{int}},
    \\
    C_{\iota_{\mu}(v)}
    &=
    C^{(2)}_v,
    &&
    \mu\in V_{1,\mathrm{leaf},b},
    \quad
    v\in V_{2,\mathrm{int}}.
\end{align}

These data define the dynamic circuit
\begin{equation}
    \mathfrak{C}_2
    \circ_b
    \mathfrak{C}_1
    :=
    \left(
        \mathscr{T}_2
        \circ_b
        \mathscr{T}_1,
        T,
        \beta,
        C_{\bullet}
    \right).
    \label{eq:serial-composition-of-equipped-dynamic-circuits}
\end{equation}

 Use a tagged disjoint union for the composite logical-outcome set,
\begin{equation}
    B_2
    \circ_b
    B_1
    :=
    \left(
        B_1
        \setminus
        \{b\}
    \right)
    \sqcup
    \left(
        \{b\}
        \times
        B_2
    \right),
    \label{eq:serial-equipped-circuit-outcome-set}
\end{equation}
and define
\begin{equation}
    \omega_2
    \circ_b
    \omega_1
    :
    V_{\mathrm{leaf}}
    \longrightarrow
    B_2
    \circ_b
    B_1
\end{equation}
by
\begin{align}
    \left(
        \omega_2
        \circ_b
        \omega_1
    \right)(\nu)
    &:=
    \omega_1(\nu),
    &&
    \nu\in
    V_{1,\mathrm{leaf}}
    \setminus
    V_{1,\mathrm{leaf},b},
    \label{eq:serial-equipped-circuit-uncontinued-outcome-map}
    \\
    \left(
        \omega_2
        \circ_b
        \omega_1
    \right)
    \left(
        \iota_{\mu}(\nu)
    \right)
    &:=
    \left(
        b,
        \omega_2(\nu)
    \right),
    &&
    \mu\in V_{1,\mathrm{leaf},b},
    \quad
    \nu\in V_{2,\mathrm{leaf}}.
    \label{eq:serial-equipped-circuit-continued-outcome-map}
\end{align}
 The triple
\begin{equation}
    \mathfrak C_{2}^{\mathrm{eq}}
    \circ_b
    \mathfrak C_{1}^{\mathrm{eq}}
    :=
    \left(
        \mathfrak{C}_2
        \circ_b
        \mathfrak{C}_1,
        B_2
        \circ_b
        B_1,
        \omega_2
        \circ_b
        \omega_1
    \right)
    \label{eq:serial-composition-of-equipped-circuits}
\end{equation}
 is called the \emph{conditional serial composition at \(b\)}.
\end{definition}

The next lemma verifies that grafting preserves the dynamic-circuit
conditions and adds the depths along continued branches. For a leaf
\(\eta\) of component \(j\), write \(p^{(j)}_\eta\) for its
complete path; write \(p_\eta\) for the complete path to a leaf of
the composite tree.

\begin{lemma}[{Validity of conditional serial composition}]
\label{lem:serial-equipped-circuit-validity}
Under the assumptions and notation of
Definition~\ref{def:serial-composition-of-equipped-circuits},
\(\mathfrak C_{2}^{\mathrm{eq}}\circ_b\mathfrak C_{1}^{\mathrm{eq}}\) is an equipped circuit
satisfying outcome-wise leaf-depth regulation. Its depths are
\begin{align}
    \operatorname{depth}_{c}
    \left(
        \mathfrak C_2^{\mathrm{eq}}
        \circ_b
        \mathfrak C_1^{\mathrm{eq}}
    \right)
    &=
    \operatorname{depth}_{c}
    \left(
        \mathfrak C_1^{\mathrm{eq}}
    \right),
    &&
    c\in B_1\setminus\{b\},
    \label{eq:serial-equipped-circuit-uncontinued-depth}
    \\
    \operatorname{depth}_{(b,d)}
    \left(
        \mathfrak C_2^{\mathrm{eq}}
        \circ_b
        \mathfrak C_1^{\mathrm{eq}}
    \right)
    &=
    \operatorname{depth}_{b}
    \left(
        \mathfrak C_1^{\mathrm{eq}}
    \right)
    +
    \operatorname{depth}_{d}
    \left(
        \mathfrak C_2^{\mathrm{eq}}
    \right),
    &&
    d\in B_2.
    \label{eq:serial-equipped-circuit-continued-depth}
\end{align}
The ideal path maps, acting on
\(\mathcal L(\mathcal H_{Q_{\mathfrak C_1}})\), satisfy
\begin{align}
 \mathcal P^{\operatorname{id}}_{p_\eta}
    &=\mathcal P^{\operatorname{id}}_{p^{(1)}_\eta},
       &&\eta\in V_{1,\mathrm{leaf}}\setminus V_{1,\mathrm{leaf},b},
       \label{eq:serial-equipped-uncontinued-path-map}\\
 \mathcal P^{\operatorname{id}}_{p_{\iota_\mu(\nu)}}
    &=\mathcal P^{\operatorname{id}}_{p^{(2)}_\nu}
         \circ\mathcal P^{\operatorname{id}}_{p^{(1)}_\mu},
       &&\mu\in V_{1,\mathrm{leaf},b},\quad\nu\in V_{2,\mathrm{leaf}}.
       \label{eq:serial-equipped-continued-path-map}
\end{align}
\end{lemma}
The proof verifies the tree and timing conditions and derives the
path-map identity by composing the edge maps in order.
\begin{proof}
Each copied tree is attached to the first tree at exactly one
vertex. Every vertex other than \(r_1\) therefore has a unique parent,
and its chain of parents reaches \(r_1\). The result is a finite
rooted tree. The time labels agree at the attachment vertices by
Eq.~\eqref{eq:serial-equipped-circuit-time-compatibility}, and increase
by one on every edge. Taking the maximum of the resulting leaf times
gives its final time.

An attachment vertex was a leaf of the first tree, so it had no
vertex circuit to conflict with the copied root circuit. Every
internal vertex thus inherits one valid layer whose gate supports
partition \(Q_{\mathfrak C_1}\), with a bijection between its children and its layer
outcomes. Hence all vertex circuits have support \(Q_{\mathfrak C_1}\), verifying
the dynamic-circuit conditions.

Surjectivity of \(\omega_1\) supplies a physical leaf for each
unchanged label \(c\ne b\). For a label \((b,d)\), choose
\(\mu\in\omega_1^{-1}(b)\) and \(\nu\in\omega_2^{-1}(d)\);
the leaf \(\iota_\mu(\nu)\) has that label. Hence the composite
outcome map is surjective. Uncontinued leaves keep their original
time. For a continued leaf, time compatibility gives
\[
 T_2(\nu)-t^{(1)}_{\mathrm i}
  =\bigl(t^{(1)}_{\mathrm f,b}-t^{(1)}_{\mathrm i}\bigr)
     +\bigl(T_2(\nu)-t^{(2)}_{\mathrm i}\bigr).
\]
For a fixed \(d=\omega_2(\nu)\), both terms on the right are
independent of the chosen physical leaves. Together with the unchanged
leaf times, this proves outcome-wise regulation and the two depth
formulas.

Finally, a continued complete path traverses \(p^{(1)}_\mu\)
and then the copied path \(p^{(2)}_\nu\). Its edge maps are inherited
in precisely that order. Splitting the product in
Eq.~\eqref{eq:ideal-path-map-product} at the attachment vertex proves
Eq.~\eqref{eq:serial-equipped-continued-path-map}. Uncontinued paths
inherit all their edge maps unchanged, proving
Eq.~\eqref{eq:serial-equipped-uncontinued-path-map}.
\end{proof}

\begin{remark}[Logical-outcome-dependent adaptation]
 The choice of the next equipped circuit in
Definition~\ref{def:serial-composition-of-equipped-circuits} depends
only on the logical outcome \(b\): every leaf in \(\omega_1^{-1}(b)\)
receives a copy of the same continuation. Each component may still
adapt its internal gates to its full physical measurement history.

If the next circuit must depend on finer physical information, one
can refine the logical labels to retain that information, such as a
success or failure flag. Each refined class still has a common
termination time because it is contained in an original class. A
continuation chosen for that class must start at this time. With the
original labels, Definition~\ref{def:serial-composition-of-equipped-circuits}
uses only the information retained by \(\omega_1\).
\end{remark}

\begingroup
\tcbset{use color stack,lines before break=4}

Uniform serial composition runs the same continuation after every
logical outcome of the first circuit. A common termination time for
all its physical leaves permits the continuation to use one fixed
schedule in every copy.

\begin{definition}[Uniform serial composition of equipped circuits]
\label{def:uniform-serial-composition-of-equipped-circuits}
For \(j=1,2\), let
\(\mathfrak C_{j}^{\mathrm{eq}}=(\mathfrak C_j,B_j,\omega_j)\) be an equipped
circuit on the same physical qubit support \(Q_{\mathfrak C_1}\), implemented
between \(t^{(j)}_{\mathrm i}\) and \(t^{(j)}_{\mathrm f}\).
Suppose that both circuits satisfy global leaf-depth regulation and
\(t^{(1)}_{\mathrm f}=t^{(2)}_{\mathrm i}\).
For every \(\mu\in V_{1,\mathrm{leaf}}\), take a disjoint copy
\(\mathscr T_2^{(\mu)}\) of the second tree, with copy map
\(\iota_\mu\), and identify its root with \(\mu\). Define
\begin{equation}
 \mathscr T_2\circ\mathscr T_1
 :=\left(\mathscr T_1\sqcup
       \bigsqcup_{\mu\in V_{1,\mathrm{leaf}}}\mathscr T_2^{(\mu)}\right)
     \big/\!\left(\iota_\mu(r_2)\sim\mu\right).
 \label{eq:uniform-serial-grafted-tree}
\end{equation}
Here \(r_2\) is the second tree's root, and the identifications
are made for every first-circuit leaf. As in conditional serial
composition, use \(\iota_\mu\) also for the copied vertices in
the quotient. Time labels, edge labels, and vertex circuits are
inherited as in
Definition~\ref{def:serial-composition-of-equipped-circuits}, with
\(V_{1,\mathrm{leaf},b}\) replaced by \(V_{1,\mathrm{leaf}}\).
Each identified vertex receives the copied root circuit when that
root is internal. These data define the physical circuit
\(\mathfrak C_2\circ\mathfrak C_1\) on \(Q_{\mathfrak C_1}\). Its leaves are
\begin{equation}
 V_{21,\mathrm{leaf}}
 :=\bigsqcup_{\mu\in V_{1,\mathrm{leaf}}}
                         \iota_\mu(V_{2,\mathrm{leaf}}).
 \label{eq:uniform-serial-leaves}
\end{equation}
Define its logical-outcome map
\(\omega_{21}:V_{21,\mathrm{leaf}}\to B_1\times B_2\) by
\begin{equation}
 \omega_{21}(\iota_\mu(\nu))
       :=(\omega_1(\mu),\omega_2(\nu)).
 \label{eq:uniform-serial-outcome-map}
\end{equation}
The \emph{uniform serial composition} is
\begin{equation}
 \mathfrak C_{2}^{\mathrm{eq}}\circ\mathfrak C_{1}^{\mathrm{eq}}
 :=(\mathfrak C_2\circ\mathfrak C_1,B_1\times B_2,\omega_{21}).
 \label{eq:uniform-serial-composition-of-equipped-circuits}
\end{equation}
\end{definition}

\begin{lemma}[{Validity of uniform serial composition}]
\label{lem:uniform-serial-equipped-circuit-validity}
Under the assumptions of
Definition~\ref{def:uniform-serial-composition-of-equipped-circuits},
\(\mathfrak C_{2}^{\mathrm{eq}}\circ\mathfrak C_{1}^{\mathrm{eq}}\) is an equipped circuit satisfying
global leaf-depth regulation, with
\begin{equation}
 \operatorname{depth}(\mathfrak C_2\circ\mathfrak C_1)
    =\operatorname{depth}(\mathfrak C_1)
       +\operatorname{depth}(\mathfrak C_2).
 \label{eq:uniform-serial-depth}
\end{equation}
For every pair of component leaves \(\mu,\nu\), its ideal complete
path map satisfies
\begin{equation}
 \mathcal P^{\operatorname{id}}_{p_{\iota_\mu(\nu)}}
   =\mathcal P^{\operatorname{id}}_{p^{(2)}_\nu}
           \circ\mathcal P^{\operatorname{id}}_{p^{(1)}_\mu}.
 \label{eq:uniform-serial-ideal-path-map}
\end{equation}
\end{lemma}

The proof uses the same tree and timing checks as
Lemma~\ref{lem:serial-equipped-circuit-validity}; the path-map identity
follows by composing the edge maps in order.
\begin{proof}
The grafting checks for conditional serial composition prove that the
composite is a dynamic circuit. Here global leaf-depth regulation gives
every first-circuit leaf time \(t^{(1)}_{\mathrm f}=t^{(2)}_{\mathrm i}\),
so the time labels agree at each attachment.

For every \((b_1,b_2)\in B_1\times B_2\), surjectivity of the
component outcome maps supplies leaves \(\mu,\nu\) with
\(\omega_1(\mu)=b_1\) and \(\omega_2(\nu)=b_2\); the composite
leaf \(\iota_\mu(\nu)\) has that label. All composite leaves have
time \(t^{(2)}_{\mathrm f}\). Hence the composition satisfies global
regulation, and subtracting \(t^{(1)}_{\mathrm i}\) gives the depth
sum. Every complete path traverses the first path to \(\mu\) and
then the copied second path to \(\nu\). Its inherited edge maps
occur in that order, proving the stated composition identity.
\end{proof}

\endgroup

Parallel composition uses disjoint qubit supports and a shared time
interval. Global leaf-depth regulation ensures that before the final
time both components still have a layer to execute. We therefore pair
vertices, and also edges, only when their time labels agree.

\begin{definition}[Parallel composition of equipped circuits]
\label{def:parallel-composition-of-equipped-circuits}
\label{def:parallel-composition-of-dynamic-circuits}
For \(j\in\{1,2\}\), let
\begin{equation}
    \mathfrak C_{j}^{\mathrm{eq}}
    :=
    \left(
        \mathfrak{C}_j,
        B_j,
        \omega_j
    \right)
\end{equation}
be an equipped circuit satisfying the global leaf-depth regulation.
Write
\begin{equation}
    \mathfrak{C}_j
    =
    \left(
        \mathscr{T}_j,
        T_j,
        \beta_j,
        C^{(j)}_{\bullet}
    \right),
    \qquad
    \mathscr{T}_j
    =
    \left(
        V_j,
        E_j
    \right).
    \label{eq:parallel-equipped-circuit-factors}
\end{equation}
Let \(r_j\) denote the root of \(\mathscr T_j\).

Suppose that the two
dynamic circuits start at the same time \(t_{\mathrm i}\) and
terminate at the same time \(t_{\mathrm f}\), that is,
\begin{align}
    T_1(r_1)
    &=
    T_2(r_2)
    =
    t_{\mathrm i},
    \\
    T_j(\mu)
    &=
    t_{\mathrm f},
    &&
    j\in\{1,2\},\quad
    \mu\in V_{j,\mathrm{leaf}}.
    \label{eq:parallel-equipped-circuit-common-time-interval}
\end{align}
Suppose also that their qubit supports are disjoint:
\begin{equation}
    Q_{\mathfrak C_1}
    \cap
    Q_{\mathfrak C_2}
    =
    \varnothing.
    \label{eq:parallel-equipped-circuit-disjoint-supports}
\end{equation}

Define the synchronized product tree
\begin{equation}
    \mathscr{T}_1
    \otimes
    \mathscr{T}_2
    =
    \left(
        V_{\otimes},
        E_{\otimes}
    \right)
    \label{eq:parallel-equipped-circuit-product-tree}
\end{equation}
by
\begin{equation}
    V_{\otimes}
    =
    \left\{
        (v_1,v_2)
        \in
        V_1\times V_2
        \mathrel{:}
        T_1(v_1)
        =
        T_2(v_2)
    \right\},
    \label{eq:parallel-equipped-circuit-product-vertices}
\end{equation}
and
\begin{equation}
    E_{\otimes}
    =
    \left\{
        \left(
            (u_1,u_2),
            (v_1,v_2)
        \right)
        \mathrel{:}
        (u_1,v_1)\in E_1,
        \ (u_2,v_2)\in E_2
        ,\quad T_1(u_1)=T_2(u_2)
    \right\}.
    \label{eq:parallel-equipped-circuit-product-edges}
\end{equation}
Its root is \((r_1,r_2)\), and its leaf set is
\begin{equation}
    V_{\otimes,\mathrm{leaf}}
    =
    V_{1,\mathrm{leaf}}
    \times
    V_{2,\mathrm{leaf}}.
    \label{eq:parallel-equipped-circuit-leaf-set}
\end{equation}

Its time-label map is
\begin{equation}
    T_{\otimes}(v_1,v_2)
    =
    T_1(v_1)
    =
    T_2(v_2).
\end{equation}

For an internal vertex
\(u=(u_1,u_2)\in V_{\otimes,\mathrm{int}}\), write
\begin{equation}
    C^{(j)}_{u_j}
    =
    \left(
        L^{(j)}_{u_j},
        T^{(j)}_{u_j},
        \mathtt{M}^{(j)}_{u_j,\bullet}
    \right),
    \qquad
    j\in\{1,2\}.
    \label{eq:parallel-equipped-circuit-component-vertex-circuits}
\end{equation}
Define
\begin{equation}
    L_u
    =
    \left(
        \{1\}\times L^{(1)}_{u_1}
    \right)
    \sqcup
    \left(
        \{2\}\times L^{(2)}_{u_2}
    \right).
\end{equation}
Define its time-label map by
\begin{equation}
    T_u(j,\ell)
    =
    T^{(j)}_{u_j}(\ell)
    =
    T_{\otimes}(u)+1,
    \qquad
    (j,\ell)\in L_u.
    \label{eq:parallel-equipped-circuit-location-time-label-map}
\end{equation}
Assign
\begin{equation}
    \mathtt{M}_{u,(j,\ell)}
    =
    \mathtt{M}^{(j)}_{u_j,\ell},
    \qquad
    (j,\ell)
    \in
    L_u.
\end{equation}
The corresponding vertex circuit is
\begin{equation}
    C_u
    =
    \left(
        L_u,
        T_u,
        \mathtt{M}_{u,\bullet}
    \right).
    \label{eq:parallel-equipped-circuit-vertex-circuit}
\end{equation}
 Under the canonical identification
\begin{equation}
    B_{C_u}
    \cong
    B_{C^{(1)}_{u_1}}
    \times
    B_{C^{(2)}_{u_2}},
\end{equation}
define the edge-label map on an edge
\(
    ((u_1,u_2),(v_1,v_2))
\)
by
\begin{equation}
    \beta_{\otimes}
    \left(
        (u_1,u_2),(v_1,v_2)
    \right)
    =
    \left(
        \beta_1(u_1,v_1),
        \beta_2(u_2,v_2)
    \right).
\end{equation}
The tagged location set keeps the two components' location labels
distinct. The edge labels range over the full product outcome set of
the two vertex circuits.

These data define the dynamic circuit
\begin{equation}
    \mathfrak{C}_1
    \otimes
    \mathfrak{C}_2
    :=
    \left(
        \mathscr{T}_1
        \otimes
        \mathscr{T}_2,
        T_{\otimes},
        \beta_{\otimes},
        C_{\bullet}
    \right).
    \label{eq:parallel-composition-of-equipped-dynamic-circuits}
\end{equation}

The composite logical-outcome set is
\begin{equation}
    B_\otimes
    :=
    B_1\times B_2.
    \label{eq:parallel-equipped-circuit-outcome-set}
\end{equation}
Define
\begin{equation}
    \omega_1
    \otimes
    \omega_2
    :
    V_{\otimes,\mathrm{leaf}}
    \longrightarrow
    B_\otimes
\end{equation}
by
\begin{equation}
    \left(
        \omega_1
        \otimes
        \omega_2
    \right)
    (\mu_1,\mu_2)
    :=
    \left(
        \omega_1(\mu_1),
        \omega_2(\mu_2)
    \right).
    \label{eq:parallel-equipped-circuit-outcome-map}
\end{equation}
 The triple
\begin{equation}
    \mathfrak C_{1}^{\mathrm{eq}}
    \otimes
    \mathfrak C_{2}^{\mathrm{eq}}
    :=
    \left(
        \mathfrak{C}_1
        \otimes
        \mathfrak{C}_2,
        B_\otimes,
        \omega_1
        \otimes
        \omega_2
    \right)
    \label{eq:parallel-composition-of-equipped-circuits}
\end{equation}
 is called the \emph{parallel composition}.
\end{definition}

The next lemma verifies that synchronization produces a valid adaptive
tree and pairs the complete paths of the two components. For leaves
\(\mu_j\in V_{j,\mathrm{leaf}}\), write \(p^{(j)}_{\mu_j}\)
for the component paths and \(p_{(\mu_1,\mu_2)}\) for the path
obtained by pairing their vertices at equal times.

\begin{lemma}[{Validity of parallel composition}]
\label{lem:parallel-equipped-circuit-validity}
Under the assumptions and notation of
Definition~\ref{def:parallel-composition-of-equipped-circuits},
\(\mathfrak C_{1}^{\mathrm{eq}}\otimes\mathfrak C_{2}^{\mathrm{eq}}\) is an equipped circuit
satisfying global leaf-depth regulation, and
\begin{equation}
    \operatorname{depth}
    \left(
        \mathfrak{C}_1
        \otimes
        \mathfrak{C}_2
    \right)
    =
    \operatorname{depth}
    \left(
        \mathfrak{C}_1
    \right)
    =
    \operatorname{depth}
    \left(
        \mathfrak{C}_2
    \right).
    \label{eq:parallel-equipped-circuit-depth}
\end{equation}
Its complete paths are in bijection with pairs of complete component
paths, obtained by pairing their vertices at equal times. For every
pair of leaves \(\mu_j\in V_{j,\mathrm{leaf}}\), the ideal path
maps satisfy the following identity on
\(\mathcal L(\mathcal H_{Q_{\mathfrak C_1}}\otimes\mathcal H_{Q_{\mathfrak C_2}})\),
\begin{equation}
 \mathcal P^{\operatorname{id}}_{p_{(\mu_1,\mu_2)}}
   =\mathcal P^{\operatorname{id}}_{p^{(1)}_{\mu_1}}
       \otimes\mathcal P^{\operatorname{id}}_{p^{(2)}_{\mu_2}}.
 \label{eq:parallel-equipped-path-map}
\end{equation}
\end{lemma}
The proof verifies the synchronized tree and derives the path-map
identity by composing the tensor-product layer maps.
\begin{proof}
Because time increases by one on every component edge, the
synchronization condition in
Eq.~\eqref{eq:parallel-equipped-circuit-product-edges} puts both
endpoints in \(V_\otimes\). For a vertex \((v_1,v_2)\) at a time
strictly greater than \(t_{\mathrm i}\), the unique parents of
\(v_1\) and \(v_2\) have the same time. They form its unique
parent in the product. Iterating reaches \((r_1,r_2)\), so the
product is a finite rooted tree.

At any time before \(t_{\mathrm f}\), both component vertices
are internal by global leaf-depth regulation. Their child pairs are
in bijection with the product of their outcome sets, as required by
the edge labels. Gates within either component layer have disjoint
supports, and gates from different components have disjoint supports
because \(Q_{\mathfrak C_1}\cap Q_{\mathfrak C_2}=\varnothing\). Their gate supports together
cover \(Q_{\mathfrak C_1}\sqcup Q_{\mathfrak C_2}\) at every internal vertex, so this union
is the support of the composite dynamic circuit. Thus every product vertex
circuit is a valid single layer with the prescribed outcome set.
The only leaves occur at \(t_{\mathrm f}\), and they are exactly
the pairs of component leaves. Surjectivity of the two outcome maps
then implies surjectivity of their product, and the common start and
end times give Eq.~\eqref{eq:parallel-equipped-circuit-depth}.

Projection onto either coordinate maps a complete path in the product
tree to a complete component path. Conversely, equal start and end times and unit time
increments give a unique synchronized path for every pair. Each edge
map on this path is the tensor product of the two component edge
maps. For linear endomorphisms \(\mathcal A_1,\mathcal A_2\) of
\(\mathcal L(\mathcal H_{Q_{\mathfrak C_1}})\) and \(\mathcal B_1,\mathcal B_2\)
of \(\mathcal L(\mathcal H_{Q_{\mathfrak C_2}})\), the identity
\[
 (\mathcal A_2\otimes\mathcal B_2)
       \circ(\mathcal A_1\otimes\mathcal B_1)
  =(\mathcal A_2\circ\mathcal A_1)
       \otimes(\mathcal B_2\circ\mathcal B_1)
\]
applied to successive edge maps proves
Eq.~\eqref{eq:parallel-equipped-path-map}.
\end{proof}

These constructions determine the physical histories and logical
labels of a composite circuit. The lemmas verify its ideal path maps. The inherited locations
are used in Proposition~\ref{prop:branch-location-equivalences-under-composition}
to construct pathwise bad families for composed circuits.

\begingroup
\tcbset{use color stack,lines before break=4}

\subsection{Composition of generalized circuits}
\label{subsec:composition-of-generalised-circuits}

Generalized circuits can create and discard qubits, and their
branches can finish at different times. We define serial composition
at one specified leaf by matching its quantum output to the next
circuit's input. For parallel composition, we retain the output of
whichever component finishes first by adding identity gates until
the other component finishes.  The validity lemmas identify the resulting complete
paths, their lengths, and their ideal maps.

Throughout this subsection, let
\(\mathfrak C_j=(\mathscr T_j,T_j,\beta_j,C^{(j)}_\bullet)\),
\(j=1,2\), be generalized dynamic circuits of
Definition~\ref{def:generalised-dynamic-circuit}. Write
\(\mathscr T_j=(V_j,E_j)\), let \(r_j\) be its root, and
denote its internal and leaf sets by \(V_{j,\mathrm{int}}\) and
\(V_{j,\mathrm{leaf}}\). Use \(Q^{(j)}_v\) for the induced
support at \(v\), and write each internal vertex circuit as
\[
 C^{(j)}_v=(L^{(j)}_v,T^{(j)}_v,\mathtt M^{(j)}_{v,\bullet}).
\]
For a leaf \(\eta\), let \(p^{(j)}_\eta\) be its complete path,
whose ideal map is \(\mathcal P^{\mathrm{id}}_{p^{(j)}_\eta}\), and set
\begin{equation}
 d_j(\eta):=T_j(\eta)-T_j(r_j).
 \label{eq:generalised-composition-path-length}
\end{equation}
This is the number of edges in the path to \(\eta\). Its map
acts from \(\mathcal L(\mathcal H_{Q^{(j)}_{r_j}})\) to
\(\mathcal L(\mathcal H_{Q^{(j)}_\eta})\).

\begin{definition}[Serial composition at a leaf]
\label{def:generalised-serial-composition}
Fix a single leaf \(\mu\in V_{1,\mathrm{leaf}}\) and suppose
that the quantum interfaces match:
\begin{equation}
 Q^{(1)}_\mu=Q^{(2)}_{r_2}.
 \label{eq:generalised-serial-interface}
\end{equation}
Take a copy of \(\mathscr T_2\) with fresh vertex labels and
identify its root with \(\mu\). Write \(\iota\) for its
vertex copy map after this identification, so \(\iota(r_2)=\mu\).
The resulting graph \(\mathscr T_\circ\) retains all edges of
\(\mathscr T_1\) and has one copied edge
\((\iota(v),\iota(w))\) for every \((v,w)\in E_2\).
Its leaf set is
\begin{equation}
 V_{\circ,\mathrm{leaf}}
   =(V_{1,\mathrm{leaf}}\setminus\{\mu\})
       \sqcup\iota(V_{2,\mathrm{leaf}}).
 \label{eq:generalised-serial-leaves}
\end{equation}
Set \(\delta:=T_1(\mu)-T_2(r_2)\) and assign times by
\begin{align}
 T_\circ(v)&:=T_1(v) &&(v\in V_1),\nonumber\\
 T_\circ(\iota(v))&:=T_2(v)+\delta &&(v\in V_2).
 \label{eq:generalised-serial-times}
\end{align}
These assignments agree at \(\mu\). Retain \(\beta_1\) on
the original edges and copy \(\beta_2\) onto the new edges.
Retain \(C^{(1)}_v\) at each original internal vertex. At
\(\iota(v)\), for \(v\in V_{2,\mathrm{int}}\), assign
\begin{equation}
 C^\circ_{\iota(v)}
   :=(L^{(2)}_v,T^{(2)}_v+\delta,\mathtt M^{(2)}_{v,\bullet}).
 \label{eq:generalised-serial-copied-layer}
\end{equation}
Thus \(C^\circ_{\iota(v)}=\operatorname{shift}_\delta(C^{(2)}_v)\),
as defined in Definition~\ref{def:circuit-time-translation}.
These data define the \emph{serial composition at \(\mu\)},
\begin{equation}
 \mathfrak C_2\circ_\mu\mathfrak C_1
   :=(\mathscr T_\circ,T_\circ,\beta_\circ,C^\circ_\bullet).
 \label{eq:generalised-serial-composite}
\end{equation}
Only the chosen leaf receives the continuation. The other leaves
retain their original output supports and termination times.
\end{definition}

\begin{lemma}[Validity and path maps of serial composition at a leaf]
\label{lem:generalised-serial-composition}
Under Definition~\ref{def:generalised-serial-composition},
\(\mathfrak C_2\circ_\mu\mathfrak C_1\) is a generalized
dynamic circuit with input support \(Q^{(1)}_{r_1}\).
For a composite leaf \(\xi\), write \(p_\xi\) for its complete path and
\(d_\circ(\xi):=T_\circ(\xi)-T_\circ(r_1)\). For
\(\nu\in V_{1,\mathrm{leaf}}\setminus\{\mu\}\),
\begin{equation}
 \mathcal P^{\mathrm{id}}_{p_{\nu}}=\mathcal P^{\mathrm{id}}_{p^{(1)}_{\nu}},
 \qquad d_\circ(\nu)=d_1(\nu),
 \label{eq:generalised-serial-unchanged-path}
\end{equation}
and its output support is \(Q^{(1)}_\nu\). For
\(\eta\in V_{2,\mathrm{leaf}}\),
\begin{align}
 \mathcal P^{\mathrm{id}}_{p_{\iota(\eta)}}
    &=\mathcal P^{\mathrm{id}}_{p^{(2)}_{\eta}}\circ\mathcal P^{\mathrm{id}}_{p^{(1)}_{\mu}},\nonumber\\
 d_\circ(\iota(\eta))&=d_1(\mu)+d_2(\eta),
 \label{eq:generalised-serial-continued-path}
\end{align}
and its output support is \(Q^{(2)}_\eta\).
\end{lemma}

\begin{proof}
Attaching a tree at one leaf produces a finite rooted tree with
root \(r_1\). The time assignments agree at the attachment,
increase by one along every edge, and remain nonnegative because
the copied root starts at \(T_1(\mu)\). Each original internal
vertex keeps its layer and outgoing outcome labels. The former
leaf \(\mu\) receives the copied root layer, whose input matches
the preceding output by Eq.~\eqref{eq:generalised-serial-interface}.
All other copied interfaces and outcome labels inherit their
consistency from \(\mathfrak C_2\). Thus the composite satisfies
Definition~\ref{def:generalised-dynamic-circuit}, with final time
equal to the maximum of its leaf times.

A path to an unchanged leaf uses precisely its original edge maps.
A path to \(\iota(\eta)\) first reaches \(\mu\) in
\(\mathfrak C_1\) and then traverses the copied path to \(\eta\)
in \(\mathfrak C_2\). Splitting the product of edge maps at the
attachment proves the two map identities. The corresponding edge
counts give the asserted lengths.
\end{proof}

For parallel composition, a component that has reached a leaf keeps
that leaf as its coordinate in the product tree. Its retained
qubits still receive explicit gates in each subsequent composite
layer. We use the generalized identity gate \(\mathtt I_q\)
with input and output \(\{q\}\), outcome set \(\{*\}\), and
branch map \(\operatorname{id}_q\).

\begin{definition}[Parallel composition of generalized circuits]
\label{def:generalised-parallel-composition}
Choose a common start time \(t_{\mathrm i}\in\mathbb Z_{\geq0}\).
Replace each component \(\mathfrak C_j\) by
\(\operatorname{shift}_{t_{\mathrm i}-T_j(r_j)}(\mathfrak C_j)\)
using Definition~\ref{def:circuit-time-translation}, so both roots
have time \(t_{\mathrm i}\). Use the same symbols for the translated data.
Suppose that their qubit labels are disjoint:
\begin{equation}
 \left(\bigcup_{v\in V_1}Q^{(1)}_v\right)
 \cap\left(\bigcup_{v\in V_2}Q^{(2)}_v\right)=\varnothing.
 \label{eq:generalised-parallel-disjointness}
\end{equation}
Let \(\operatorname{Ch}_j(v)\) be the children of \(v\) in
\(\mathscr T_j\), and define
\begin{equation}
 \mathsf{next}_j(v):=
 \begin{cases}
  \operatorname{Ch}_j(v),&v\in V_{j,\mathrm{int}},\\
  \{v\},&v\in V_{j,\mathrm{leaf}}.
 \end{cases}
 \label{eq:generalised-parallel-next}
\end{equation}
Starting at \((r_1,r_2)\), include a directed edge
\((v_1,v_2)\to(w_1,w_2)\) whenever at least one \(v_j\)
is internal and \(w_j\in\mathsf{next}_j(v_j)\) for both
\(j\). Include only reachable pairs, and stop when both
coordinates are leaves. Denote this graph by
\(\mathscr T_\otimes=(V_\otimes,E_\otimes)\).
For \(w=(v_1,v_2)\in V_\otimes\), set
\begin{align}
 T_\otimes(w)&:=\max\{T_1(v_1),T_2(v_2)\},\nonumber\\
 \mathsf{active}(w)&:=\{j\in\{1,2\}:v_j\in V_{j,\mathrm{int}}\}.
 \label{eq:generalised-parallel-time-active}
\end{align}

At an internal pair \(w\), take the location set
\begin{align}
 L_w&:=\bigsqcup_{j\in \mathsf{active}(w)}(\{j\}\times L^{(j)}_{v_j})\nonumber\\
    &\quad\sqcup\bigsqcup_{j\notin \mathsf{active}(w)}
         \{(j,\mathrm{id},q):q\in Q^{(j)}_{v_j}\},
 \label{eq:generalised-parallel-locations}
\end{align}
where component indices range over \(\{1,2\}\).
Set \(T_w(\ell):=T_\otimes(w)+1\) for every \(\ell\in L_w\),
and assign
\begin{align}
 \mathtt M^\otimes_{w,(j,\ell)}
    &:=\mathtt M^{(j)}_{v_j,\ell} &&(j\in \mathsf{active}(w)),\nonumber\\
 \mathtt M^\otimes_{w,(j,\mathrm{id},q)}
    &:=\mathtt I_q &&(j\notin \mathsf{active}(w)).
 \label{eq:generalised-parallel-gates}
\end{align}
This specifies the vertex circuit
\(C^\otimes_w=(L_w,T_w,\mathtt M^\otimes_{w,\bullet})\).
On an edge to \(w'=(w_1,w_2)\), the outcome at an active
location \((j,\ell)\) is \(\beta_j(v_j,w_j)_\ell\);
every identity location has outcome \(*\). These tuples define
\(\beta_\otimes\). The \emph{parallel composition} is
\begin{equation}
 \mathfrak C_1\otimes\mathfrak C_2
   :=(\mathscr T_\otimes,T_\otimes,\beta_\otimes,C^\otimes_\bullet).
 \label{eq:generalised-parallel-composite}
\end{equation}
\end{definition}

\begin{lemma}[Validity and path maps of generalized parallel composition]
\label{lem:generalised-parallel-composition}
Under Definition~\ref{def:generalised-parallel-composition},
\(\mathfrak C_1\otimes\mathfrak C_2\) is a generalized
dynamic circuit. Its support at \(w=(v_1,v_2)\) is
\(Q^{(1)}_{v_1}\sqcup Q^{(2)}_{v_2}\), and its leaf set is
\begin{equation}
 V_{\otimes,\mathrm{leaf}}
    =V_{1,\mathrm{leaf}}\times V_{2,\mathrm{leaf}}.
 \label{eq:generalised-parallel-leaves}
\end{equation}
Its complete paths are in bijection with pairs of component
complete paths. Write \(p_{(\mu_1,\mu_2)}\) for the composite path to
\((\mu_1,\mu_2)\), and define
\(d_\otimes(\mu_1,\mu_2):=T_\otimes(\mu_1,\mu_2)-t_{\mathrm i}\)
for the composite path length. This length and its ideal map satisfy
\begin{align}
 d_\otimes(\mu_1,\mu_2)&=\max\{d_1(\mu_1),d_2(\mu_2)\},\nonumber\\
 \mathcal P^{\mathrm{id}}_{p_{(\mu_1,\mu_2)}}
    &=\mathcal P^{\mathrm{id}}_{p^{(1)}_{\mu_1}}\otimes\mathcal P^{\mathrm{id}}_{p^{(2)}_{\mu_2}}.
 \label{eq:generalised-parallel-path-map}
\end{align}
The tensor factors are identified by their qubit labels at each
boundary.
\end{lemma}

\begin{proof}
Induction along a reachable path shows that, at a pair with time
\(t\), every internal component vertex has time \(t\), while
a component leaf has time at most \(t\). On the next edge all
internal components advance by one step and completed components
stay at their leaves. Hence \(T_\otimes\) increases by one.
For a nonroot pair at time \(t\), its parent is uniquely
determined: replace each coordinate of time \(t\) by its
original parent, and keep every coordinate of smaller time.
The reachable graph is therefore a rooted tree. It is finite
because it is a subset of \(V_1\times V_2\).

Disjoint component labels and the component layer conditions make
the input supports, and separately the output supports, of distinct
composite gates disjoint. An active coordinate returns the support
of its next vertex. A completed coordinate returns the same leaf
support through its identity gates. The output of every layer thus
matches the input at each child. Component outcomes bijectively
label component children, and the added identities have one outcome,
so the composite outcomes bijectively label its children. This
verifies the generalized dynamic-circuit conditions.

Given two complete component paths, advance along each until it
ends, retaining its terminal coordinate thereafter. This determines
one composite path, which ends precisely when both paths have ended.
Conversely, projecting a composite path onto each coordinate and
removing repetitions recovers those component paths. This proves
the leaf and path bijections and the maximum-length formula.

Along such a path, each edge map is the tensor product of the two
component edge maps, with an identity map on a completed component's
output. Successive factors have matching interfaces. For composable linear maps \(\mathcal A_j,\mathcal A_j^\prime\), the identity
\[
 (\mathcal A_1^\prime\otimes\mathcal A_2^\prime)\circ
 (\mathcal A_1\otimes\mathcal A_2)
   =(\mathcal A_1^\prime\circ\mathcal A_1)\otimes
     (\mathcal A_2^\prime\circ\mathcal A_2)
\]
separates the complete product into
the two component path maps. Removing the trailing identity factors
proves Eq.~\eqref{eq:generalised-parallel-path-map}.
\end{proof}

\endgroup

\section{Simulation of dynamic circuits}
\label{sec:simulation-of-dynamic-circuits}

{This section constructs physical gadget simulations of adaptive logical
circuits. We follow the gate-replacement approach to fault-tolerant
simulation~\cite{AGP06}, organizing gadgets into synchronized layers
with matching code interfaces~\cite{HNP25}. Block arrays specify the
full encoded interfaces, while logical-outcome labels select subsequent
layers. Every physical execution history is retained and assigned its
corresponding logical history. We prove that the construction is well
defined. Its behavior under faults is analyzed in
Section~\ref{sec:logical-error-model}.}

\subsection{Code-type and gadget libraries}
\label{subsec:code-type-and-gadget-libraries}

\begingroup
\tcbset{use color stack}

Fix a finite physical qubit set \(Q\).
This subsection specifies the components from which the simulation
is assembled. A code-type library lists available blocks with their
own logical, gauge, and syndrome supports. A block array selects
blocks that can coexist at an encoded interface.
A gadget library records the input and output blocks, the intended
generalized logical gates, and their fault guarantees. A gadget layer
selects simultaneous gadgets and determines a generalized logical
vertex circuit.
For noisy state preparation, the library also records the physical and
logical bad-support families that restrict its logical noise.

\begin{definition}[Code-type library]
\label{def:code-type-library}
A \emph{code-type library on \(Q\)} consists of a set
\begin{equation}
    \mathsf{ctypeLib}
    =
    \left\{
        \operatorname{ctype}_{\alpha}
        \mathrel{:}
        \alpha\in\mathsf{ctypeIdx}
    \right\}
    \label{eq:code-type-library}
\end{equation}
of code types indexed by \(\mathsf{ctypeIdx}\) in the sense of
Definition~\ref{def:code-type}. We call each
element a \emph{block}. For \(\alpha\in\mathsf{ctypeIdx}\), write
\begin{equation}
 \operatorname{ctype}_{\alpha}
   =(Q_{\mathrm P,\alpha},Q_{\mathrm L,\alpha},Q_{\mathrm G,\alpha},Q_{\mathrm S,\alpha},
                                  U_{\alpha},\mathcal B_{\alpha}),
 \label{eq:code-type-library-element}
\end{equation}
where \(Q_{\mathrm L,\alpha}\) is the block's own logical qubit support.
Require that its physical support lie in the ambient physical set:
\begin{equation}
 Q_{\mathrm P,\alpha}\subseteq Q.
 \label{eq:code-type-library-physical-logical-supports}
\end{equation}
As in Definition~\ref{def:code-type}, the logical, gauge, and syndrome
supports lie outside \(Q\). Choose the syndrome supports
\(Q_{\mathrm S,\alpha}\) pairwise disjoint and disjoint from every
logical support in the library.

We call \(Q_{\mathrm P,\alpha}\) and \(Q_{\mathrm L,\alpha}\), respectively, the
\emph{physical qubit support} and the \emph{logical qubit support} of
\(\operatorname{ctype}_{\alpha}\).

For a finite non-empty subset \(\mathsf{blocks}\subseteq\mathsf{ctypeLib}\)
whose blocks have pairwise disjoint physical supports and pairwise
disjoint decoded supports \(Q_{\mathrm{LGS},\alpha}\), define
\begin{equation}
    \operatorname{ctype}_{\mathsf{blocks}}
    :=
    \bigotimes_{
        \operatorname{ctype}_{\alpha}
        \in
        \mathsf{blocks}
    }
    \operatorname{ctype}_{\alpha}
    \label{eq:product-code-type-subset-notation}
\end{equation}
using the product of Definition~\ref{def:product-of-code-types}.
This product is
independent of the order of the factors up to the canonical
tensor-factor identifications.
Its physical, logical, gauge, and syndrome qubit supports are, respectively,
\begin{equation}
 Q_{\xi}(\mathsf{blocks})
  :=\bigsqcup_{\operatorname{ctype}_\alpha\in\mathsf{blocks}} Q_{\xi,\alpha},
 \qquad \xi\in\{\mathrm P,\mathrm L,\mathrm G,\mathrm S\}.
 \label{eq:code-type-subset-qubit-supports}
\end{equation}

For an empty selection, set
\(Q_{\mathrm P}(\varnothing)=Q_{\mathrm L}(\varnothing)
=Q_{\mathrm G}(\varnothing)=Q_{\mathrm S}(\varnothing)=\varnothing\) and use the zero-qubit
code type
\(\operatorname{ctype}_{\varnothing}
 :=(\varnothing,\varnothing,\varnothing,\varnothing,
                         \operatorname{id}_{\mathbb C},\varnothing)\).
This supplies the empty interface needed for preparation and discarding.
\end{definition}

The library can contain alternative encodings with overlapping
supports. A simultaneous encoding uses only a disjoint selection;
Proposition~\ref{prop:validity-of-product-code-types} ensures that its
product is a code type.

\begin{definition}[Block array]
\label{def:code-type-array}
Relative to a fixed code-type library \(\mathsf{ctypeLib}\), a
\emph{block array} is a finite subset
\(\mathsf{blocks}\subseteq\mathsf{ctypeLib}\) with pairwise disjoint
physical supports and pairwise disjoint decoded supports
\(Q_{\mathrm{LGS},\alpha}\).

\end{definition}

A gadget specifies both of its encoded interfaces. It may change
physical code supports, logical and gauge labels, or the numbers of
logical and gauge qubits.

\begin{definition}[Gadget library]
\label{def:gadget-library}
Let \(\mathsf{ctypeLib}\) be a code-type library on \(Q\). A
\emph{gadget library on \(Q\) relative to \(\mathsf{ctypeLib}\)}
is a set
\begin{equation}
    \mathsf{gadgetLib}
    =
    \left\{
        G_{\gamma}
        \mathrel{:}
        \gamma\in\mathsf{gadgetIdx}
    \right\}
    \label{eq:gadget-library}
\end{equation}
of gadgets indexed by \(\mathsf{gadgetIdx}\) with specified kinds and interface
data as follows. Each
entry is designated as a fault-tolerant gadget satisfying
Definition~\ref{def:fault-tolerant-gate-gadget}, or as a noisy
state-preparation gadget satisfying
Definition~\ref{def:noisy-state-preparation-gadget}. The designation
specifies which guarantee will be used. A zero-qubit input code type allows fault-tolerant preparation
from arbitrary physical inputs. A zero-qubit output code type gives
destructive measurement.
For synchronized scheduling, all entries have a common depth
\(D_{\mathrm{gad}}\in\mathbb Z_{\geq1}\) and satisfy global leaf-depth regulation
of Definition~\ref{def:gadget-uniform-leaf-depth}.

For each \(G\in\mathsf{gadgetLib}\), write
\begin{equation}
    \mathfrak{C}_G
    =
    \left(
        \mathscr{T}_G,
        T_G,
        \beta_G,
        C^{(G)}_{\bullet}
    \right)
\end{equation}
for its underlying dynamic circuit. Its physical support satisfies
\begin{equation}
    Q_{\mathfrak C_G}\subseteq Q.
    \label{eq:gadget-library-physical-support}
\end{equation}
Write \(\operatorname{BL}_G\) for the branch-location set of \(\mathfrak C_G\).
Specify block arrays
\begin{equation}
    \mathsf{blocks}_{\mathrm{in}}(G),
    \mathsf{blocks}_{\mathrm{out}}(G)
    \subseteq
    \mathsf{ctypeLib}
    \label{eq:gadget-input-output-code-type-supports}
\end{equation}
called the \emph{input block support} and the \emph{output block
support} of \(G\), respectively.
The gadget's input and output code types are required to be the products
\begin{align}
    \operatorname{ctype}_{\mathrm{in}}(G)
    &:=
    \operatorname{ctype}_{
        \mathsf{blocks}_{\mathrm{in}}(G)
    },
    \label{eq:gadget-library-input-code-type}
    \\
    \operatorname{ctype}_{\mathrm{out}}(G)
    &:=
    \operatorname{ctype}_{
        \mathsf{blocks}_{\mathrm{out}}(G)
    }.
    \label{eq:gadget-library-output-code-type}
\end{align}

The interface supports must lie within the circuit's physical support:
\begin{equation}
    Q_{\mathrm P}
    \left(
        \mathsf{blocks}_{\mathrm{in}}(G)
    \right),
    Q_{\mathrm P}
    \left(
        \mathsf{blocks}_{\mathrm{out}}(G)
    \right)
    \subseteq
    Q_{\mathfrak C_G}.
    \label{eq:gadget-input-output-physical-code-support}
\end{equation}
At each boundary, the logical, gauge, and syndrome supports are
\begin{equation}
 Q_{\xi,\theta,G}:=Q_{\xi}\bigl(\mathsf{blocks}_\theta(G)\bigr),
 \qquad \xi\in\{\mathrm L,\mathrm G,\mathrm S\},\quad
 \theta\in\{\mathrm{in},\mathrm{out}\}.
 \label{eq:gadget-input-output-logical-support}
\end{equation}
Each entry specifies an intended generalized logical gate
\begin{equation}
 \mathtt M_G=
 \left(Q_{\mathrm L,\mathrm{in},G},Q_{\mathrm L,\mathrm{out},G},
       B_{\mathtt M_G},
       \{\mathcal M_{\mathtt M_G,b}:b\in B_{\mathtt M_G}\}\right)
 \label{eq:gadget-library-logical-gate}
\end{equation}
in the sense of Definition~\ref{def:generalised-gate}. Its branch
maps act from \(\mathcal L(\mathcal H_{Q_{\mathrm L,\mathrm{in},G}})\) to
\(\mathcal L(\mathcal H_{Q_{\mathrm L,\mathrm{out},G}})\). The entry also
specifies the surjective outcome map
\(\omega_G:V_{G,\mathrm{leaf}}\to B_{\mathtt M_G}\), where
\(V_{G,\mathrm{leaf}}\) is the leaf set of \(\mathscr T_G\).
Writing \(\mathcal B_{\mathfrak C_G}\) for the gadget's primary bad-support family, its tuple is
\[
G=\bigl(\mathfrak C_G,\operatorname{ctype}_{\mathrm{in}}(G),
          \operatorname{ctype}_{\mathrm{out}}(G),
          \mathcal B_{\mathfrak C_G}\bigr).
\]
The designated kind, block supports, intended gate, and outcome
map are specified with the entry, outside this tuple.

For a noisy state-preparation entry, require
\(Q_{\mathrm L,\mathrm{in},G}=\varnothing\) and let
\(\rho_{\mathrm L,G}\in\mathsf D(\mathcal H_{Q_{\mathrm L,\mathrm{out},G}})\)
be the target of its intended generalized gate.
In addition, specify an index set
\(I_G\) and the pairs of physical and logical bad-support families
\begin{equation}
\bigl\{(\mathcal B_{\mathfrak C_G,i},
\mathcal B^{\mathrm L}_{\mathfrak C_G,i}):i\in I_G\bigr\}.
\label{eq:gadget-library-noisy-preparation-data}
\end{equation}
Here
\(\mathcal B_{\mathfrak C_G,i}\subseteq2^{\operatorname{BL}_G}\)
and \(\mathcal B^{\mathrm L}_{\mathfrak C_G,i}\subseteq2^{Q_{\mathrm L,\mathrm{out},G}}\).
The target is fixed by the intended operation, while the supplementary families are additional data outside the gadget tuple; together they
satisfy Definition~\ref{def:noisy-state-preparation-gadget}.
\end{definition}

Equations~\eqref{eq:noisy-state-preparation-protected-output}
and~\eqref{eq:noisy-state-preparation-logical-map-constraints} give the
protected-output guarantee and the supplementary restrictions on the
logical noise map, respectively.

The library describes individual components. A layer selects components
that can run together over a common time interval. Their physical
supports are disjoint, and their decoded supports are disjoint at
each boundary.

\begin{definition}[Gadget layer]
\label{def:gadget-layer}
Let \(\mathsf{gadgetLib}\) be a gadget library on \(Q\),
and fix a logical time step \(t\in\mathbb Z_{\geq0}\).
A \emph{gadget layer at time \(t\)} is a finite subset
\begin{equation}
    \mathsf{gadgets}
    \subseteq
    \mathsf{gadgetLib}
    \label{eq:gadget-layer}
\end{equation}
whose gadgets have pairwise disjoint physical supports and, for
each \(\theta\in\{\mathrm{in},\mathrm{out}\}\), pairwise disjoint
decoded supports \(Q_{\mathrm{LGS},\theta,G}\). Every underlying dynamic
circuit in the layer starts at
\begin{equation}
    t_{\mathrm{i}}
    =
    tD_{\mathrm{gad}}
\end{equation}
and all its leaves terminate at
\begin{equation}
    t_{\mathrm{f}}
    =
    (t+1)D_{\mathrm{gad}}.
\end{equation}
The associated equipped circuits
\((\mathfrak C_G,B_{\mathtt M_G},\omega_G)\) therefore satisfy
the support and timing conditions for parallel composition in
Definition~\ref{def:parallel-composition-of-equipped-circuits}.

Define the input and output block supports of the gadget layer by
\begin{align}
    \mathsf{blocks}_{\mathrm{in}}
    \left(
        \mathsf{gadgets}
    \right)
    &:=
    \bigcup_{G\in\mathsf{gadgets}}
    \mathsf{blocks}_{\mathrm{in}}(G),
    \label{eq:gadget-layer-input-code-type-support}
    \\
    \mathsf{blocks}_{\mathrm{out}}
    \left(
        \mathsf{gadgets}
    \right)
    &:=
    \bigcup_{G\in\mathsf{gadgets}}
    \mathsf{blocks}_{\mathrm{out}}(G).
    \label{eq:gadget-layer-output-code-type-support}
\end{align}
They are block arrays since the gadgets have disjoint physical
supports and disjoint decoded supports at each boundary. Define the
physical support of the layer by
\begin{equation}
 Q_{\mathsf{gadgets}}:=\bigsqcup_{G\in\mathsf{gadgets}}Q_{\mathfrak C_G}
                       \subseteq Q.
 \label{eq:gadget-layer-physical-support}
\end{equation}
Its logical, gauge, and syndrome supports at each boundary are
\begin{align}
 Q_{\xi,\theta,\mathsf{gadgets}}
    &:=\bigsqcup_{G\in\mathsf{gadgets}}Q_{\xi,\theta,G}
     =Q_{\xi}\bigl(\mathsf{blocks}_\theta(\mathsf{gadgets})\bigr),
       \nonumber\\
 &\qquad \xi\in\{\mathrm L,\mathrm G,\mathrm S\},\quad
 \theta\in\{\mathrm{in},\mathrm{out}\}.
 \label{eq:gadget-layer-logical-support}
\end{align}

Choose distinct location labels \(\ell_G\), one for each
\(G\in\mathsf{gadgets}\), and define
\begin{equation}
    L^{\mathrm L}_{\mathsf{gadgets}}
    :=
    \left\{
        \ell_G
        \mathrel{:}
        G\in\mathsf{gadgets}
    \right\},
    \qquad
    T^{\mathrm L}_{\mathsf{gadgets}}(\ell_G)
    :=
    t+1.
    \label{eq:gadget-layer-logical-location-set}
\end{equation}
For each \(G\in\mathsf{gadgets}\), assign to the corresponding
location \(\ell_G\) its intended logical operation:
\begin{equation}
    \mathtt{M}_{\mathsf{gadgets},\ell_G}
    :=
    \mathtt{M}_G.
    \label{eq:gadget-layer-logical-gate-assignment}
\end{equation}
The separate input and output disjointness conditions make
\begin{equation}
 C^{\mathrm L}_{\mathsf{gadgets}}
   :=\bigl(L^{\mathrm L}_{\mathsf{gadgets}},T^{\mathrm L}_{\mathsf{gadgets}},
                         \mathtt M_{\mathsf{gadgets},\bullet}\bigr)
 \label{eq:gadget-layer-logical-vertex-circuit}
\end{equation}
a generalized static circuit of
Definition~\ref{def:generalised-static-circuit}, implemented between
logical times \(t\) and \(t+1\). Its input and output supports
are \(Q_{\mathrm L,\mathrm{in},\mathsf{gadgets}}\) and
\(Q_{\mathrm L,\mathrm{out},\mathsf{gadgets}}\), respectively. Every
logical qubit at either interface belongs to a specified gate; there
is no implicit identity on omitted qubits. We call this circuit the
\emph{logical vertex circuit of the gadget layer}. Its outcome set is canonically identified with
\begin{equation}
    B_{C^{\mathrm L}_{\mathsf{gadgets}}}
    =
    \prod_{G\in\mathsf{gadgets}}
    B_{\mathtt{M}_G}.
    \label{eq:gadget-layer-logical-outcome-set}
\end{equation}

For an empty layer, both block arrays are empty. The logical
map is the identity on \(\mathbb C\), and the outcome set contains
the single empty tuple.
\end{definition}

\endgroup %

\subsection{Gadget simulation of dynamic circuits}
\label{subsec:gadget-simulation-of-dynamic-circuits}

\begingroup
\tcbset{use color stack}

This subsection constructs the physical circuit from the libraries.
Library compatibility matches each logical location to a gadget and
assigns a block array to every vertex of the generalized logical tree. Padding supplies idle
locations on physical qubits outside all gadget supports and interface
blocks; serial
composition then attaches the next layer to every physical record
with the corresponding logical history. The lemma verifies the full encoded interfaces, the physical circuit,
and the map from physical leaves
to logical leaves. Section~\ref{sec:logical-error-model} studies the
resulting simulation under faults.

\begin{definition}[Library-compatible generalized dynamic circuit]
\label{def:library-compatible-dynamic-circuit}
Let \(\mathsf{ctypeLib}\) and \(\mathsf{gadgetLib}\) be, respectively,
a code-type library and a gadget library on \(Q\), with
common gadget depth \(D_{\mathrm{gad}}\in\mathbb Z_{\geq1}\).
Let
\begin{equation}
 \mathfrak C^{\mathrm L}=(\mathscr T^{\mathrm L},T^{\mathrm L},\beta^{\mathrm L},C^{\mathrm L}_\bullet),
 \qquad \mathscr T^{\mathrm L}=(V^{\mathrm L},E^{\mathrm L}),
 \label{eq:logical-dynamic-circuit}
\end{equation}
be a generalized logical dynamic circuit in the sense of
Definition~\ref{def:generalised-dynamic-circuit}. Write \(r^{\mathrm L}\) for its root and
\(V^{\mathrm L}_{\mathrm{int}}\), \(V^{\mathrm L}_{\mathrm{leaf}}\) for its internal
vertices and leaves. For each internal vertex
\(u\in V^{\mathrm L}_{\mathrm{int}}\), write its vertex circuit as
\begin{equation}
 C^{\mathrm L}_u=(L^{\mathrm L}_u,T^{\mathrm L}_u,\mathtt M^{\mathrm L}_{u,\bullet}).
 \label{eq:logical-dynamic-circuit-vertex-circuit}
\end{equation}

For every vertex \(v\in V^{\mathrm L}\), let \(Q_{\mathrm L,v}\) be its induced
logical qubit support from Definition~\ref{def:generalised-dynamic-circuit}.
Thus \(Q_{\mathrm L,u}=Q_{C^{\mathrm L}_u,\mathrm{in}}\) for an internal vertex, and
\(Q_{\mathrm L,v}=Q_{C^{\mathrm L}_u,\mathrm{out}}\) for every edge \((u,v)\).
The circuit \(\mathfrak C^{\mathrm L}\), equipped with the following data,
is \emph{library-compatible} relative to
\((\mathsf{ctypeLib},\mathsf{gadgetLib})\) if the data satisfy all
three conditions below.

\begin{enumerate}
    \item  \emph{Gadget layers.} For each \(u\in V^{\mathrm L}_{\mathrm{int}}\),
    choose a gadget layer at logical time \(T^{\mathrm L}(u)\),
    \begin{equation}
        \mathsf{gadgets}_{u}
        \subseteq
        \mathsf{gadgetLib}.
        \label{eq:logical-vertex-gadget-layer}
    \end{equation}
    The underlying dynamic circuits of the gadgets in
    \(\mathsf{gadgets}_{u}\) start at
    \begin{equation}
        t_{\mathrm{i}}
        =
        T^{\mathrm L}(u)D_{\mathrm{gad}}
    \end{equation}
    and terminate at
    \begin{equation}
        t_{\mathrm{f}}
        =
        \bigl(T^{\mathrm L}(u)+1\bigr)D_{\mathrm{gad}}.
    \end{equation}

    \item  \emph{Logical operations.} For each \(u\in V^{\mathrm L}_{\mathrm{int}}\),
    choose a bijection
    \begin{equation}
        \gamma_u
        :
        L^{\mathrm L}_{u}
        \longrightarrow
        \mathsf{gadgets}_{u}
        \label{eq:logical-location-gadget-bijection}
    \end{equation}
    such that
    \begin{equation}
        \mathtt{M}^{\mathrm L}_{u,\ell}
        =
        \mathtt{M}_{\gamma_u(\ell)}
        \qquad
        \text{for every }
        \ell\in L^{\mathrm L}_{u}.
        \label{eq:logical-gate-gadget-matching}
    \end{equation}
    This equality matches both logical interface supports, outcome labels, and
    instrument maps. For a noisy state-preparation gadget, it matches
    the preparation gate with target \(\rho_{\mathrm L,G}\); the actual logical
    output is governed by the gadget's physical and logical
    bad-support families.

     Both vertex circuits place these operations at logical time
    \(T^{\mathrm L}(u)+1\). Relabeling \(\ell\) as
    \(\ell_{\gamma_u(\ell)}\) therefore identifies \(C^{\mathrm L}_u\) with
    \(C^{\mathrm L}_{\mathsf{gadgets}_u}\), including the outcome sets:
    \begin{equation}
        B_{C^{\mathrm L}_{u}}
        \cong
        \prod_{G\in\mathsf{gadgets}_{u}}
        B_{\mathtt{M}_G}.
        \label{eq:logical-vertex-layer-outcome-identification}
    \end{equation}
     We use this identification whenever an edge label leaving \(u\)
    is read as a tuple indexed by the gadgets in the layer.

    \item \emph{Code interfaces.} Assign a block array
    \(\mathsf{blocks}_v\subseteq\mathsf{ctypeLib}\) to every
    vertex \(v\in V^{\mathrm L}\), including the root and leaves. Require
    \begin{equation}
     Q_{\mathrm L}(\mathsf{blocks}_v)=Q_{\mathrm L,v},
     \qquad v\in V^{\mathrm L}.
     \label{eq:logical-tree-code-type-array}
    \end{equation}
    Every block at an input or output interface belongs to a gadget
    in that layer. More precisely, require
    \begin{align}
     \mathsf{blocks}_u
        &=\mathsf{blocks}_{\mathrm{in}}(\mathsf{gadgets}_u),
        &&u\in V^{\mathrm L}_{\mathrm{int}},
        \label{eq:logical-vertex-input-code-type-consistency}\\
     \mathsf{blocks}_v
        &=\mathsf{blocks}_{\mathrm{out}}(\mathsf{gadgets}_u),
        &&(u,v)\in E^{\mathrm L}.
        \label{eq:logical-edge-code-type-array-update}
    \end{align}
    These equalities match the full code types at successive
interfaces.
    Any logical qubit retained for a later layer must be an output
    of an explicitly specified gadget operation.
\end{enumerate}
\end{definition}

\begin{remark}[Leaf-dependent output code types]
Every gadget has a leaf-independent output code type, so all children
of a fixed logical vertex receive the same block array. A later layer
may still depend on the logical outcome. Allowing leaf-dependent
output code types would also allow those children to receive different
arrays.
\end{remark}

The interface assignments specify every encoded input and output
block of the layer. The following construction pads only the remaining
physical qubits unused by any gadget. Ancillas used inside a gadget
are part of its physical support and receive no separate padding.

\begin{definition}[Physical realization of a gadget layer]
\label{def:physical-realization-of-gadget-layer}
Let \(\mathfrak C^{\mathrm L}\) be a library-compatible dynamic circuit, and fix
an internal vertex \(u\in V^{\mathrm L}_{\mathrm{int}}\).  For every
\(G\in\mathsf{gadgets}_{u}\), let
\begin{equation}
    \left(
        \mathfrak{C}_{G},
        B_{\mathtt{M}_G},
        \omega_G
    \right)
    \label{eq:gadget-underlying-equipped-circuit}
\end{equation}
be the equipped circuit associated with \(G\).

Define the padding support at \(u\) by
\begin{equation}
    Q_{\mathrm{pad},u}
    :=
    Q
    \setminus
    Q_{\mathsf{gadgets}_{u}}.
    \label{eq:logical-vertex-padding-support}
\end{equation}
All input and output blocks lie within the active gadget supports.
Consequently, for every child \(v\) of \(u\),
\begin{equation}
 Q_{\mathrm{pad},u}\cap
   \bigl[Q_{\mathrm P}(\mathsf{blocks}_u)\cup Q_{\mathrm P}(\mathsf{blocks}_v)\bigr]
     =\varnothing.
 \label{eq:padding-disjoint-from-layer-code-blocks}
\end{equation}
Padding therefore acts outside all encoded blocks at either interface.

Let
\begin{equation}
    \left(
        \mathfrak{C}_{\mathrm{pad},u},
        \{*\},
        \omega_{\mathrm{pad},u}
    \right)
    \label{eq:physical-gadget-layer-padding-gadget}
\end{equation}
be the padding gadget of Definition~\ref{def:padding-gadget} on
\(Q_{\mathrm{pad},u}\), implemented between
\begin{equation}
    t_{\mathrm{i}}
    =
    T^{\mathrm L}(u)D_{\mathrm{gad}}
    \qquad\text{and}\qquad
    t_{\mathrm{f}}
    =
    \bigl(T^{\mathrm L}(u)+1\bigr)D_{\mathrm{gad}}.
\end{equation}
If \(Q_{\mathrm{pad},u}=\varnothing\), retain the padding tree
through this same time interval, with no gate locations at its internal
vertices. It still has one leaf at \(t_{\mathrm f}\).

Using the parallel composition of
Definition~\ref{def:parallel-composition-of-equipped-circuits},
define the underlying physical circuit by
\begin{equation}
    \mathfrak{C}_{\mathsf{gadgets}_{u}}
    :=
    \mathfrak{C}_{\mathrm{pad},u}
    \otimes
    \bigotimes_{G\in\mathsf{gadgets}_{u}}
    \mathfrak{C}_{G}.
    \label{eq:physical-dynamic-circuit-of-gadget-layer}
\end{equation}
Since
\begin{equation}
    Q
    =
    Q_{\mathrm{pad},u}
    \sqcup
    \bigsqcup_{G\in\mathsf{gadgets}_{u}}
    Q_{\mathfrak C_G},
\end{equation}
the gate supports in every physical layer partition \(Q\).
Thus this dynamic circuit has support \(Q\).

For a dynamic circuit \(\mathfrak{C}\), let
\(V_{\mathrm{leaf}}(\mathfrak{C})\) denote the leaf set of its
underlying adaptive branch tree.  The parallel composition gives the
canonical identification
\begin{equation}
    V_{\mathrm{leaf}}
    \left(
        \mathfrak{C}_{\mathsf{gadgets}_{u}}
    \right)
    \cong
    V_{\mathrm{leaf}}
    \left(
        \mathfrak{C}_{\mathrm{pad},u}
    \right)
    \times
    \prod_{G\in\mathsf{gadgets}_{u}}
    V_{\mathrm{leaf}}
    \left(
        \mathfrak{C}_{G}
    \right).
    \label{eq:physical-gadget-layer-leaf-set}
\end{equation}
Accordingly, under this identification, every physical leaf of
\(\mathfrak{C}_{\mathsf{gadgets}_{u}}\) can be written as
\begin{equation}
    \left(
        \mu_{\mathrm{pad}},
        (\mu_G)_{G\in\mathsf{gadgets}_{u}}
    \right),
    \label{eq:physical-gadget-layer-leaf-tuple}
\end{equation}
where \(\mu_{\mathrm{pad}}\) is the padding circuit's unique leaf
and each \(\mu_G\in V_{\mathrm{leaf}}(\mathfrak C_G)\) is a
physical leaf of gadget \(G\).

Define the logical-outcome set of the physical gadget layer by
\begin{equation}
    B_{\mathsf{gadgets}_{u}}
    :=
    \prod_{G\in\mathsf{gadgets}_{u}}
    B_{\mathtt{M}_G}
    \cong
    B_{C^{\mathrm L}_{u}},
    \label{eq:physical-gadget-layer-logical-outcome-set}
\end{equation}
where the canonical identification is given by
Eq.~\eqref{eq:logical-vertex-layer-outcome-identification}.  Define the
logical-outcome map by
\begin{align}
    \omega_{\mathsf{gadgets}_{u}}
    &:
    V_{\mathrm{leaf}}
    \left(
        \mathfrak{C}_{\mathsf{gadgets}_{u}}
    \right)
    \longrightarrow
    B_{\mathsf{gadgets}_{u}},
    \label{eq:physical-gadget-layer-logical-outcome-map}
    \\
    \omega_{\mathsf{gadgets}_{u}}
    \left(
        \mu_{\mathrm{pad}},
        (\mu_G)_{G\in\mathsf{gadgets}_{u}}
    \right)
    &:=
    \left(
        \omega_G(\mu_G)
    \right)_{G\in\mathsf{gadgets}_{u}}.
    \nonumber
\end{align}
The padding outcome is always \(*\), so it is omitted from the
logical tuple. If \(\mathsf{gadgets}_u=\varnothing\), the layer is
padding on all of \(Q\), with a single empty logical-outcome tuple.
Set
\begin{equation}
    \mathfrak C_{u}^{\mathrm{eq}}
    :=
    \left(
        \mathfrak{C}_{\mathsf{gadgets}_{u}},
        B_{\mathsf{gadgets}_{u}},
        \omega_{\mathsf{gadgets}_{u}}
    \right).
    \label{eq:physical-equipped-circuit-of-gadget-layer}
\end{equation}
\end{definition}

Each physical layer is now an equipped circuit on the same qubit
set \(Q\). To assemble the simulation, we follow the logical tree
from the root and attach a copy of the next layer at every physical
leaf representing the required logical history. Distinct physical
records with that history remain distinct branches of the simulation.

\begin{samepage}
Fig.~\ref{fig:revised-dynamic-simulation}(a) shows the gadgets and their logical outcome labels,
and Fig.~\ref{fig:revised-dynamic-simulation}(b) shows the corresponding logical circuit.
In Fig.~\ref{fig:revised-dynamic-simulation}(c), each of the two leaves of \(G_\alpha\) carrying \(b_0\) receives
its own copy of \(G_\beta\), and each leaf carrying \(b_1\) receives its
own copy of \(G_\gamma\).\par
\end{samepage}

\begin{definition}[Gadget simulation of a generalized dynamic circuit]
\label{def:gadget-simulation-of-dynamic-circuit}
Let \(\mathfrak C^{\mathrm L}\) be a library-compatible dynamic circuit.  For
each internal logical vertex \(u\in V^{\mathrm L}_{\mathrm{int}}\), let
\(\mathfrak C_{u}^{\mathrm{eq}}\) be the equipped circuit defined in
Definition~\ref{def:physical-realization-of-gadget-layer}.

Set \(n_{\mathrm{int}}:=|V^{\mathrm L}_{\mathrm{int}}|\). The adaptive-tree definition
requires a final time strictly later than the root time, so the root
is internal and \(n_{\mathrm{int}}\geq1\). Choose an ordering
\begin{equation}
    u_1,u_2,\ldots,u_{n_{\mathrm{int}}}
    \label{eq:logical-internal-vertex-order}
\end{equation}
with \(u_1=r^{\mathrm L}\) and every internal vertex preceding its proper
internal descendants.

We next introduce labels for the logical histories leading to the
vertices of \(\mathscr T^{\mathrm L}\).  For every nonroot vertex
\(v\in V^{\mathrm L}\setminus\{r^{\mathrm L}\}\), let
\(\operatorname{par}(v)\) denote its parent and define
\begin{equation}
    b(v)
    :=
    \beta^{\mathrm L}
    \left(
        \operatorname{par}(v),
        v
    \right).
    \label{eq:logical-vertex-incoming-edge-label}
\end{equation}
Define the cumulative logical-outcome label \(\mathbf b(v)\)
recursively by
\begin{equation}
    \mathbf b(v)
    :=
    \begin{cases}
        b(v),
        & \operatorname{par}(v)=r^{\mathrm L},
        \\[1mm]
        \bigl(
            \mathbf b(\operatorname{par}(v)),
            b(v)
        \bigr),
        & \operatorname{par}(v)\neq r^{\mathrm L}.
    \end{cases}
    \label{eq:logical-vertex-cumulative-outcome-label}
\end{equation}
Here \(\mathbf b(v)\) is a formal history in the tagged outcome
sets of Definition~\ref{def:serial-composition-of-equipped-circuits}.
A single outcome \(b(v)\) is treated as an atomic label even if it
is itself a tuple; forming \((\mathbf b(\operatorname{par}(v)),b(v))\)
appends a new outcome.

Start with the physical layer at the root:
\begin{equation}
    \mathfrak C^{\mathrm{eq},(1)}
    =
    \left(
        \mathfrak C^{(1)},
        B^{(1)},
        \omega^{(1)}
    \right)
    :=
    \mathfrak C_{r^{\mathrm L}}^{\mathrm{eq}}.
    \label{eq:gadget-simulation-initial-equipped-circuit}
\end{equation}
For \(j=2,\ldots,n_{\mathrm{int}}\), define recursively
\begin{align}
    \mathfrak C^{\mathrm{eq},(j)}
    &=
    \left(
        \mathfrak C^{(j)},
        B^{(j)},
        \omega^{(j)}
    \right)
    :=
    \mathfrak C_{u_j}^{\mathrm{eq}}
    \circ_{\mathbf b(u_j)}
    \mathfrak C^{\mathrm{eq},(j-1)}.
    \label{eq:gadget-simulation-forward-serial-recursion}
\end{align}
Here \(\circ_{\mathbf b(u_j)}\) denotes the serial composition at the
logical outcome \(\mathbf b(u_j)\), as defined in
Definition~\ref{def:serial-composition-of-equipped-circuits}.

After incorporating all internal logical vertices, define
\begin{equation}
    \left(
        \mathfrak C_{\mathrm{sim}},
        B_{\mathrm{sim}},
        \omega_{\mathrm{sim}}
    \right)
    :=
    \mathfrak C^{\mathrm{eq},(n_{\mathrm{int}})}.
    \label{eq:gadget-simulation-final-equipped-circuit}
\end{equation}
The resulting physical dynamic circuit has the form
\begin{equation}
    \mathfrak C_{\mathrm{sim}}
    =
    \left(
        \mathscr T_{\mathrm{sim}},
        T_{\mathrm{sim}},
        \beta_{\mathrm{sim}},
        C^{\mathrm{sim}}_{\bullet}
    \right).
    \label{eq:gadget-simulation-physical-dynamic-circuit}
\end{equation}
We call the triple in Eq.~\eqref{eq:gadget-simulation-final-equipped-circuit} the \emph{gadget simulation of \(\mathfrak C^{\mathrm L}\)}
relative to the chosen library data.
\end{definition}

\begin{figure}[tbp]
  \centering
  \includegraphics[width=\linewidth,height=0.67\textheight,keepaspectratio]{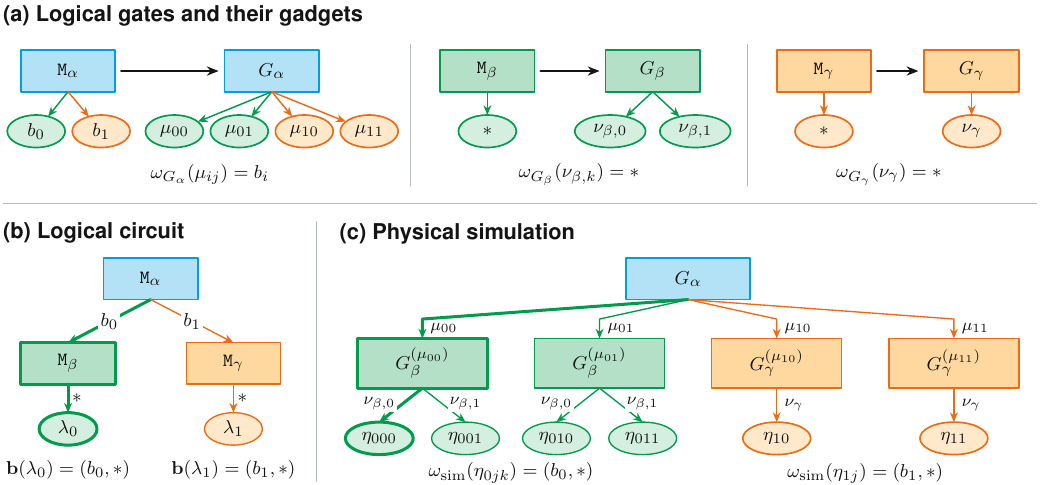}
  \caption{%
Logical gates, physical records, and adaptive simulation.
(a) The four leaves of $G_\alpha$ represent two logical outcomes,
with $\omega_{G_\alpha}(\mu_{ij})=b_i$. The two leaves of $G_\beta$
and the sole leaf of $G_\gamma$ all carry the logical label $*$.
(b) In the logical circuit, $b_0$ selects $\mathtt M_\beta$ and $b_1$
selects $\mathtt M_\gamma$.
(c) Each $\mu_{0j}$ receives its own copy of $G_\beta$ and each
$\mu_{1j}$ its own copy of $G_\gamma$
(Definition~\ref{def:gadget-simulation-of-dynamic-circuit}).
The six terminal histories remain distinct. Four project to $(b_0,*)$
and two to $(b_1,*)$ (Lemma~\ref{lem:gadget-simulation-well-defined}).
The highlighted history ends at $\eta_{000}$ and projects to $\lambda_0$.
}\label{fig:revised-dynamic-simulation}
\end{figure}

The proof applies the parallel and serial composition lemmas,
Lemmas~\ref{lem:parallel-equipped-circuit-validity}
and~\ref{lem:serial-equipped-circuit-validity}, and tracks the
logical histories by induction on the processed vertices.

\begin{lemma}[Well-definedness of gadget simulation]
\label{lem:gadget-simulation-well-defined}
For the circuit and choices of
Definition~\ref{def:gadget-simulation-of-dynamic-circuit}, the input and output code types of the layer at \(u\) are
\(\operatorname{ctype}_{\mathsf{blocks}_u}\) and
\(\operatorname{ctype}_{\mathsf{blocks}_v}\) for every child \(v\)
of \(u\). Each \(\mathfrak C_{u}^{\mathrm{eq}}\) is an equipped circuit on
\(Q\) satisfying global leaf-depth regulation with depth
\(D_{\mathrm{gad}}\), and the recursion in
Eq.~\eqref{eq:gadget-simulation-forward-serial-recursion} defines an
equipped circuit \((\mathfrak C_{\mathrm{sim}},B_{\mathrm{sim}},
\omega_{\mathrm{sim}})\) satisfying outcome-wise leaf-depth regulation.
Under the tagged-history identifications, its outcome set is
\begin{equation}
    B_{\mathrm{sim}}
    =
    \left\{
        \mathbf b(\lambda)
        \mathrel{:}
        \lambda\in V^{\mathrm L}_{\mathrm{leaf}}
    \right\}.
    \label{eq:gadget-simulation-logical-outcome-set}
\end{equation}
Define the map
\begin{align}
    \chi
    &:
    B_{\mathrm{sim}}
    \longrightarrow
    V^{\mathrm L}_{\mathrm{leaf}},
    \label{eq:gadget-simulation-outcome-to-logical-leaf-map}
    \\
    \chi
    \left(
        \mathbf b(\lambda)
    \right)
    &:=
    \lambda,
    \qquad
    \lambda\in V^{\mathrm L}_{\mathrm{leaf}}.
    \nonumber
\end{align}
Then \(\chi\) is a bijection, so \(\chi\circ\omega_{\mathrm{sim}}\)
maps the physical leaves surjectively onto the logical leaves.
Different allowed internal-vertex orderings give isomorphic equipped
circuits. The isomorphisms preserve time labels, vertex circuits,
physical edge outcomes, and the map to logical leaves; they only
rename copied vertices and formal logical-outcome labels.
\end{lemma}

\begin{proof}

For each layer, the input and output block unions are block arrays.
Each gadget's boundary block arrays already have disjoint physical
and decoded supports. Blocks in different gadgets lie in disjoint
physical gadget supports, and their decoded supports are disjoint
at each boundary by Definition~\ref{def:gadget-layer}. The corresponding
products are valid code types by
Proposition~\ref{prop:validity-of-product-code-types}, with the
zero-qubit convention for an empty array. The interface equalities
in Eqs.~\eqref{eq:logical-vertex-input-code-type-consistency}
and~\eqref{eq:logical-edge-code-type-array-update} identify these
products with the assigned input and child code types. Their logical supports are
\(Q_{\mathrm L,u}\) and \(Q_{\mathrm L,v}\), respectively. For every edge \((u,v)\), the layer at \(u\) has output block array
\(\mathsf{blocks}_v\). If \(v\) is internal, the layer at \(v\)
has this same input block array, so its input code type matches the
preceding layer's output code type
\(\operatorname{ctype}_{\mathsf{blocks}_v}\).

For a physical layer, the padding and gadget supports partition
\(Q\), and each factor's gate supports cover its own support in
every time slot. Thus every vertex circuit of their parallel
composition has support \(Q\). All factors have the same starting
and termination times.
This remains true for empty padding because its tree retains the full
time interval. Lemma~\ref{lem:parallel-equipped-circuit-validity}
therefore applies to their parallel composition. The leaf set is the
product in Eq.~\eqref{eq:physical-gadget-layer-leaf-set}; every logical
outcome tuple labels at least one physical leaf because each
\(\omega_G\) is surjective and padding has one leaf. For an empty gadget layer this statement
reduces to the padding circuit itself. Hence \(\mathfrak C_{u}^{\mathrm{eq}}\) has
the claimed support, outcome map, and global depth.

For the serial recursion, for \(j=1,\ldots,n_{\mathrm{int}}\), set
\(\mathsf{processed}_{j}:=\{u_1,\ldots,u_j\}\) and
define
\[
\mathsf{frontier}_{j}:=\{v\in V^{\mathrm L}\setminus \mathsf{processed}_{j}:
                    \operatorname{par}(v)\in \mathsf{processed}_{j}\}.
\]
The set \(\mathsf{frontier}_{j}\) is the boundary of the processed part of the tree:
its vertices have a processed parent but have not themselves been
processed. Since \(r^{\mathrm L}\in \mathsf{processed}_{j}\), the parent is defined for every
\(v\in V^{\mathrm L}\setminus \mathsf{processed}_{j}\).
We prove by induction that the current outcome labels are precisely
\(\{\mathbf b(v):v\in \mathsf{frontier}_{j}\}\), and that every physical leaf with
label \(\mathbf b(v)\) has time \(T^{\mathrm L}(v)D_{\mathrm{gad}}\).
The base case is \(\mathfrak C^{\mathrm{eq},(1)}=\mathfrak C_{r^{\mathrm L}}^{\mathrm{eq}}\): its outcomes
label the children of \(r^{\mathrm L}\), and its leaves have their common scaled
time. Formal histories distinguish these children because the outgoing
logical edge labels are distinct.

At step \(j\geq2\), the ordering ensures that the parent of
\(u_j\) is processed and \(u_j\) is not. Thus
\begin{equation}
\mathbf b(u_j)\in B^{(j-1)}.
\label{eq:gadget-simulation-current-outcome-label}
\end{equation}
The induction hypothesis places every leaf of that fiber at
\(T^{\mathrm L}(u_j)D_{\mathrm{gad}}\), exactly the starting time of
\(\mathfrak C_{u_j}^{\mathrm{eq}}\). Both circuits act on \(Q\).
Lemma~\ref{lem:serial-equipped-circuit-validity} therefore makes the
next serial composition well defined and preserves outcome-wise
leaf-depth regulation. It replaces the selected label by
\((\mathbf b(u_j),b(v))=\mathbf b(v)\) for the children \(v\) of
\(u_j\), leaving all other labels unchanged. The new leaves have time
\((T^{\mathrm L}(u_j)+1)D_{\mathrm{gad}}=T^{\mathrm L}(v)D_{\mathrm{gad}}\).
Since \(\mathsf{frontier}_{j}=(\mathsf{frontier}_{j-1}\setminus\{u_j\})\cup\operatorname{Ch}(u_j)\),
the induction closes. The disjoint-union tags retain the distinction
between an unchanged outcome and an extended history.

After the final step, \(\mathsf{frontier}_{n_{\mathrm{int}}}=V^{\mathrm L}_{\mathrm{leaf}}\), which proves
Eq.~\eqref{eq:gadget-simulation-logical-outcome-set}. A formal history
specifies one root-to-leaf path: at each vertex its next outcome selects
one child. Distinct logical leaves therefore have distinct histories,
so \(\chi\) is well defined and bijective. Surjectivity of the equipped
outcome map then proves the leaf-map assertion.
Finally, any two allowed orderings differ by adjacent swaps of
incomparable internal vertices. At each swap the two grafts act on
distinct logical-outcome fibers, so neither changes the other fiber or
its continuation time. Both orders attach the same continuation to each physical history.
Matching these histories identifies the resulting trees, preserves
their times, vertex circuits, and physical edge outcomes, and matches
formal labels that represent the same logical history. Repeating
these swaps proves the claimed isomorphism and preserves the map to
logical leaves.
\end{proof}

Library compatibility and well-definedness specify how the physical
circuit is assembled. They impose neither a good-input promise nor a
fault-support condition on its execution. Logical correctness must also
use the guarantees of the chosen gadget kinds, including the additional
conditions on logical noise for noisy state preparation.

\endgroup %

\section{Logical error model}
\label{sec:logical-error-model}

{Having constructed physical gadget simulations in
Section~\ref{sec:simulation-of-dynamic-circuits}, we now analyze their
behavior under the noise model of Section~\ref{sec:noise-model} for
classical-in adaptive circuits.
We first use branch-location equivalences to transport gadget bad-support
families across adaptive paths.
This yields conditional bounds on bad-gadget probabilities.

Applying the gadget decoupling results of
Section~\ref{sec:fault-tolerance-of-dynamic-circuits}, we next show that
good layers preserve output-block protection on jointly avoiding inputs.
In the resulting decoded expansion, logical Pauli insertions are confined
to noisy-preparation outputs, while residual maps act on the gauge,
syndrome, auxiliary physical, and environment systems.

Finally, we assume that the logical instruments have linearly independent
outcome effects (POVM elements), as holds for unitary gates and projective
measurements.
Under this assumption, we combine the probability bounds with the
decoupling results to control the error of each full layer's outcome
distribution on the actual decoded input.}

\subsection{Setup and assumptions}
\label{subsec:logical-error-setup}
\begingroup
\tcbset{use color stack,lines before break=4}

We fix the probability space for the physical execution and relate
its faults to the logical locations encountered along each complete
path. The good- and bad-gadget definitions specify which fault
supports meet the gadget guarantees, and classical-in circuits have no encoded blocks at the root.
We state the branch-location equivalence condition used to bound
bad-gadget probabilities and prove that it is preserved by uniform
serial and synchronized parallel composition. Finally, we impose the
linear-independence condition on logical effects needed to compare
outcome distributions.

\subsubsection[Sample space and fixed data]{Sample space and fixed data}

Let \(\allowbreak \mathfrak C^{\mathrm L}\) be a library-compatible logical dynamic
circuit, and let \(\mathfrak C_{\mathrm{sim}}\) be its gadget
simulation on \(Q\). Write \(\operatorname{BL}\) for its global
branch-location set and
\(\lambda_\mu:=\chi(\omega_{\mathrm{sim}}(\mu))\) for the logical
leaf corresponding to a physical leaf \(\mu\).
Here \(\chi\) is the leaf identification of
Lemma~\ref{lem:gadget-simulation-well-defined}. Write \(p_\mu\)
for the complete physical path to \(\mu\) and
\(p^{\mathrm L}_{\lambda_\mu}\) for the complete logical path to
\(\lambda_\mu\). Fix a noise parameter \(p\in[0,1]\).

Under the adversarial conditioning-stable local-stochastic noise
model of
Definition~\ref{def:noise-adversarial-local-stochastic}, fix a
conditioning-stable \(p\)-local-stochastic fault distribution
\(\mathsf w\), a noise environment \(N\), and an adversarial strategy
\begin{equation}
    \left\{
        V_v(f)
        \mathrel{:}
        v\in V_{\mathrm{int}}(\mathfrak C_{\mathrm{sim}}),
        \quad
        f\subseteq\operatorname{BL}(v)
    \right\},
    \label{eq:setup-fixed-adversarial-strategy}
\end{equation}
where \(V_{\mathrm{int}}(\mathfrak C_{\mathrm{sim}})\) is the set of internal
vertices of the physical simulation tree.
Here \(V_v(f)\) is the noise unitary applied at \(v\) when the
instant fault support is \(f\).  Thus the strategy specifies the
unitary for every physical vertex and every possible instant fault
support.  The vertex \(v\) also determines the preceding physical
measurement outcomes.
Let \(F\subseteq\operatorname{BL}\) denote the global fault
support sampled from \(\mathsf w\).

Fix a normalized overall initial state
\begin{equation}
    \allowbreak \Omega_0
    \in
    \mathsf D
    \left(
        \mathcal H_Q\otimes\mathcal H_N
    \right),
    \label{eq:setup-overall-initial-state}
\end{equation}
which is the joint state of the physical qubits and the noise
environment before the first physical operation.  This state is
fixed independently of the sampled global fault support \(F\).

Let
\begin{equation}
    \mathsf X
    :=
    \left\{
        (F,\mu)
        \mathrel{:}
        F\subseteq\operatorname{BL},
        \quad
        \mu\in
        V_{\mathrm{leaf}}(\mathfrak C_{\mathrm{sim}})
    \right\}
    \label{eq:setup-sample-space}
\end{equation}
be the sample space.  Here
\(V_{\mathrm{leaf}}(\mathfrak C_{\mathrm{sim}})\) denotes the leaf
set of the physical simulation tree.
For each sample point, define
\begin{equation}
    \Pr(F,\mu)
    :=
    \Pr\!\left[\{(F,\mu)\}\right]
    =
    \mathsf w(F)
    \operatorname{Tr}
    \left[
        \mathcal P_{p_\mu\mid F}
        \left(
            \allowbreak \Omega_0
        \right)
    \right],
    \label{eq:setup-global-joint-distribution}
\end{equation}
where \(\mathcal P_{p_\mu\mid F}\) is the noisy path map
conditioned on \(F\), as defined in
Definition~\ref{def:noisy-path-map-conditioned-on-global-fault-support}.
Thus \(\Pr(F,\mu)\) denotes the joint probability of the global
fault support \(F\) and the physical leaf \(\mu\).  In particular,
\begin{equation}
    \sum_{\mu\in V_{\mathrm{leaf}}(\mathfrak C_{\mathrm{sim}})}
    \Pr(F,\mu)
    =
    \mathsf w(F).
    \label{eq:setup-global-fault-marginal}
\end{equation}
For every fixed \(F\), the maps over all complete physical paths
form a normalized instrument. Hence the displayed marginal identity
also gives \(\sum_{(F,\mu)\in\mathsf X}\Pr(F,\mu)=1\).
We use this joint distribution for all fault and outcome events below;
the later bounds are uniform over the fixed strategy and initial
state satisfying these assumptions.

\subsubsection[Good and bad gadgets along a complete path]{Good and bad gadgets along a complete path}

Write \(V^{\mathrm L}_{\mathrm{int}}\) for the internal vertices of
\(\allowbreak \mathfrak C^{\mathrm L}\) and \(L^{\mathrm L}_u\) for the location set of its vertex
circuit at \(u\). Its logical branch-location set is
\begin{equation}
 \operatorname{BL}^{\mathrm L}
   :=\bigsqcup_{u\in V^{\mathrm L}_{\mathrm{int}}}
                      \bigl(\{u\}\times L^{\mathrm L}_u\bigr).
 \label{eq:setup-logical-branch-locations}
\end{equation}
For a sample \((F,\mu)\in\mathsf X\), the logical locations
encountered on \(p_\mu\) are those \((u,\ell)\in\operatorname{BL}^{\mathrm L}\)
with \(u\) on \(p^{\mathrm L}_{\lambda_\mu}\). The library assignment gives
\(G=\gamma_u(\ell)\in\mathsf{gadgets}_u\). Thus \(u\) is a logical
vertex; the physical path visits a copy of its gadget layer.

Fix an internal vertex \(u\) on the logical path to \(\lambda_\mu\),
and let \(v\) be its next vertex. The physical path through the
encountered copy of the layer is denoted by \(p_{\mu,u}\). Its leaf
and logical outcome are
\begin{equation}
 \mu_u=(\mu_{u,\mathrm{pad}},(\mu_G)_{G\in\mathsf{gadgets}_u}),
 \qquad
 \boldsymbol b=(\omega_G(\mu_G))_{G\in\mathsf{gadgets}_u}
                  =\beta^{\mathrm L}(u,v),
 \qquad b_G:=\omega_G(\mu_G).
 \label{eq:setup-layer-logical-outcome-vector}
\end{equation}
Write \(\operatorname{BL}_G\) for the branch-location set of
\(\mathfrak C_G\), and \(\operatorname{BL}_{\mu_G}\subseteq
\operatorname{BL}_G\) for the locations on its complete path to
\(\mu_G\). The set \(\operatorname{BL}_{p_{\mu,u}}\) consists of
the physical branch locations on the corresponding layer segment
of the simulation.
For each gadget occurrence \(G\) in this layer, the realized path
identifies its local branch locations with their locations in the
simulation through an injection
\begin{equation}
 \allowbreak \jmath_{\mu,u,G}:\operatorname{BL}_{\mu_G}
                     \longrightarrow\operatorname{BL}_{p_{\mu,u}}.
 \label{eq:setup-realized-gadget-location-injection}
\end{equation}
Define the local
fault support by
\begin{equation}
 f_{\mu,u,G}:=
   \allowbreak \jmath_{\mu,u,G}^{-1}
       \bigl(F\cap\allowbreak \jmath_{\mu,u,G}(\operatorname{BL}_{\mu_G})\bigr).
 \label{eq:setup-path-restricted-gadget-fault-support}
\end{equation}
The dependence of \(f_{\mu,u,G}\) on \(F\) is suppressed in
its notation. This set contains only faults at the realized locations
of this occurrence of \(G\), expressed in the gadget's own labels.

\begin{definition}[Good and bad gadgets on a complete path]
\label{def:setup-good-bad-gadgets}
Fix \((F,\mu)\in\mathsf X\) and \((u,\ell)\in\operatorname{BL}^{\mathrm L}\)
with \(u\) on \(p^{\mathrm L}_{\lambda_\mu}\), and put
\(G:=\gamma_u(\ell)\). The logical branch location \((u,\ell)\),
or equivalently this occurrence of \(G\), is \emph{good on \(p_\mu\)}
if
\begin{equation}
 f_{\mu,u,G}\in\operatorname{Avoid}_{\operatorname{BL}_G}
                      (\mathcal B_{\mathfrak C_G}),
 \label{eq:setup-good-logical-location}
\end{equation}
and is \emph{bad on \(p_\mu\)} otherwise.

For a noisy state-preparation gadget, let
\(\{(\mathcal B_{\mathfrak C_G,i},
      \mathcal B^{\mathrm L}_{\mathfrak C_G,i}):i\in I_G\}\)
be its additional physical and logical bad-support pairs from
Definition~\ref{def:noisy-state-preparation-gadget}.
For \(i\in I_G\), the logical branch location \((u,\ell)\),
or equivalently this occurrence of \(G\), is
\emph{\(i\)-good on \(p_\mu\)} if
\begin{equation}
 f_{\mu,u,G}\in
 \operatorname{Avoid}_{\operatorname{BL}_G}
                 (\mathcal B_{\mathfrak C_G,i})
 \cap
 \operatorname{Avoid}_{\operatorname{BL}_G}
                 (\mathcal B_{\mathfrak C_G}).
 \label{eq:setup-indexed-good-logical-location}
\end{equation}
Otherwise, we call it \emph{\(i\)-bad on \(p_\mu\)}.

\end{definition}

An \(i\)-good occurrence is good for the primary bad-support family
and also avoids the supplementary bad-support family. For each fixed pair of
supported Pauli-fault histories, the noisy-preparation guarantee then
supplies a logical noise map whose support avoids
\(\mathcal B^{\mathrm L}_{\mathfrak C_G,i}\). The same map satisfies the
restriction for every index at which the occurrence is \(i\)-good.
Goodness here classifies only the faults within the realized gadget
circuit. A good fault support and an input satisfying the input code
type's avoiding condition together guarantee an output satisfying the
output code type's avoiding condition.

\subsubsection[Classical-in circuits]{Classical-in circuits}

We require the simulation to start without encoded blocks. The
physical initial state remains arbitrary; encoded blocks are created
by gadgets as the logical circuit runs.

\begin{definition}[Classical-in circuit]
\label{def:classical-in-circuit}
A library-compatible logical dynamic circuit \(\allowbreak \mathfrak C^{\mathrm L}\)
with root \(r^{\mathrm L}\) is \emph{classical-in} if
\begin{equation}
 \mathsf{blocks}_{r^{\mathrm L}}=\varnothing.
 \label{eq:classical-in-root-block-array}
\end{equation}
\end{definition}

We assume throughout this section that \(\allowbreak \mathfrak C^{\mathrm L}\) is
classical-in. Its block interfaces satisfy
\(\mathsf{blocks}_u=\allowbreak \mathsf{blocks}_{\mathrm{in}}(\mathsf{gadgets}_u)\)
and
\(\mathsf{blocks}_v=\allowbreak \mathsf{blocks}_{\mathrm{out}}(\mathsf{gadgets}_u)\)
for every logical edge \((u,v)\). Thus the first layer has empty
logical input, and every subsequent encoded block is an output of a
gadget.

For later support statements, write
\begin{equation}
 \mathsf{gadgets}^{\mathrm{nprep}}_u
 :=\{G\in\mathsf{gadgets}_u:
          G\text{ is designated as a noisy state preparation}\}.
 \label{eq:setup-layer-noisy-preparation-subset}
\end{equation}
Every other entry of the layer is designated as a fault-tolerant
gadget in the library.

\subsubsection[Branch-location equivalences]{Branch-location equivalences}

The probability bound for an adaptive gadget uses compatible
identifications between its complete paths. These identifications
allow bad supports to be counted on one reference path.

Fix a gadget \(G\), with underlying dynamic circuit
\(\mathfrak C_G\) and leaf set \(V_{G,\mathrm{leaf}}\). Let
\(\allowbreak \mathcal B^{\mathrm{test}}_{G}\subseteq2^{\operatorname{BL}_G}\) be any physical
bad-support family associated with \(G\). It may be the primary bad-support family \(\mathcal B_{\mathfrak C_G}\), a supplementary bad-support family
\(\mathcal B_{\mathfrak C_G,i}\) of a noisy preparation, or their
union. Suppose \(\allowbreak \mathcal B^{\mathrm{test}}_{G}\) is in canonical form and choose
path-supported families such that
\begin{equation}
    \allowbreak \mathcal B^{\mathrm{test}}_{G}
    =
    \bigcup_{\eta\in V_{G,\mathrm{leaf}}}
    \allowbreak \mathcal B^{\mathrm{test}}_{G,\eta},
    \qquad
    \allowbreak \mathcal B^{\mathrm{test}}_{G,\eta}
    \subseteq
    2^{\operatorname{BL}_{G,\eta}}.
    \label{eq:setup-bad-gadget-canonical-family}
\end{equation}
Here \(\operatorname{BL}_{G,\eta}\) is the branch-location set of the
complete path in \(G\) ending at \(\eta\).

\begin{definition}[Branch-location equivalences]
\label{def:setup-branch-location-equivalences}
The complete paths of \(G\) and the chosen canonical physical
family \(\allowbreak \mathcal B^{\mathrm{test}}_{G}\) admit \emph{branch-location equivalences for
\(\allowbreak \mathcal B^{\mathrm{test}}_{G}\)} if there exist a reference leaf
\(\eta^\circ\in V_{G,\mathrm{leaf}}\) and a family of bijections
\begin{equation}
    \varphi^G_\eta
    :
    \operatorname{BL}_{G,\eta^\circ}
    \longrightarrow
    \operatorname{BL}_{G,\eta},
    \qquad
    \eta\in V_{G,\mathrm{leaf}},
    \label{eq:setup-bad-gadget-branch-location-equivalences}
\end{equation}
satisfying the following conditions.

First, the bijection associated with the reference leaf is the
identity:
\begin{equation}
    \varphi^G_{\eta^\circ}
    =
    \operatorname{id}_{\operatorname{BL}_{G,\eta^\circ}}.
    \label{eq:setup-bad-gadget-equivalence-identity}
\end{equation}
Second, for every \(\eta,\nu\in V_{G,\mathrm{leaf}}\), the
transition bijection
\begin{equation}
    \varphi^G_{\eta\to\nu}
    :=
    \varphi^G_\nu
    \circ
    \left(
        \varphi^G_\eta
    \right)^{-1}
    :
    \operatorname{BL}_{G,\eta}
    \longrightarrow
    \operatorname{BL}_{G,\nu}
    \label{eq:setup-bad-gadget-transition-branch-location-map}
\end{equation}
acts as the identity on the common branch locations:
\begin{equation}
    \varphi^G_{\eta\to\nu}(x)
    =
    x
    \qquad
    \text{for every }
    x\in
    \operatorname{BL}_{G,\eta}
    \cap
    \operatorname{BL}_{G,\nu}.
    \label{eq:setup-bad-gadget-equivalence-common-locations}
\end{equation}
Finally, the bijections identify the pathwise bad-fault-support
families:
\begin{equation}
    \allowbreak \mathcal B^{\mathrm{test}}_{G,\eta}
    =
    \left\{
        \varphi^G_\eta(S)
        \mathrel{:}
        S\in\allowbreak \mathcal B^{\mathrm{test}}_{G,\eta^\circ}
    \right\}
    \qquad
    \text{for every }
    \eta\in V_{G,\mathrm{leaf}}.
    \label{eq:setup-bad-gadget-equivalent-bad-families}
\end{equation}
Here \(\varphi^G_\eta(S)\) denotes the image of the set \(S\) under
\(\varphi^G_\eta\).  The transition bijections are automatically
coherent:
\begin{equation}
    \varphi^G_{\nu\to\xi}
    \circ
    \varphi^G_{\eta\to\nu}
    =
    \varphi^G_{\eta\to\xi},
    \qquad
    \eta,\nu,\xi\in V_{G,\mathrm{leaf}}.
    \label{eq:setup-bad-gadget-transition-map-coherence}
\end{equation}
\end{definition}

For a noisy state-preparation gadget \(G\), assume that its
primary bad-support family and every supplementary bad-support family are
canonical and admit branch-location equivalences with the same
reference leaf \(\eta^\circ\) and the same bijections
\(\{\varphi^G_\eta:\eta\in V_{G,\mathrm{leaf}}\}\). For each
\(i\in I_G\), the pathwise union of the two families is a canonical
representation of
\(\mathcal B_{\mathfrak C_G}\cup\mathcal B_{\mathfrak C_G,i}\).
The common bijections carry that union from the reference path to
every other path. Thus the union of the two families also admits
branch-location equivalences.

A composite path inherits its bad supports from the component paths.
For \(j=1,2\), write \(\operatorname{BL}_j\) for the branch-location
set of the component circuit, and \(\operatorname{BL}_{j,\mu_j}\) for
the locations on its complete path to \(\mu_j\). Choose the
path families \(\mathcal B^{\mathrm{test}}_{j,\mu_j}\) as in
Eq.~\eqref{eq:setup-bad-gadget-canonical-family}. For a location map
\(f\), write \(f(\mathcal B):=\{f(B):B\in\mathcal B\}\), where
\(f(B)\) is the image of \(B\).

In the uniform serial composition of
Definition~\ref{def:uniform-serial-composition-of-equipped-circuits},
the first circuit retains its locations. The continuation at
\(\mu\) copies the second circuit's locations using the vertex
copy map \(\iota_\mu\). The injections into the composite
branch-location set \(\operatorname{BL}_{21}\) are
\begin{align}
 \jmath_{21}^{(1)}(u,\ell)&:=(u,\ell),\nonumber\\
 \jmath_{21,\mu}^{(2)}(v,\ell)&:=(\iota_\mu(v),\ell).
 \label{eq:serial-branch-location-injections}
\end{align}
On the complete path to \(\eta=\iota_\mu(\nu)\), the two sets of
locations form the disjoint union
\begin{equation}
 \operatorname{BL}_{21,\eta}
  =\jmath_{21}^{(1)}(\operatorname{BL}_{1,\mu})
   \sqcup\jmath_{21,\mu}^{(2)}(\operatorname{BL}_{2,\nu}).
 \label{eq:serial-path-branch-location-set}
\end{equation}
The corresponding path family and its union over all composite
leaves are
\begin{align}
 \mathcal B_{21,\eta}
  &:=\jmath_{21}^{(1)}(\mathcal B^{\mathrm{test}}_{1,\mu})
    \cup\jmath_{21,\mu}^{(2)}(\mathcal B^{\mathrm{test}}_{2,\nu}),
 \label{eq:uniform-serial-pathwise-bad-family}\\
 \mathcal B_{21}&:=\bigcup_{\eta\in V_{21,\mathrm{leaf}}}
                             \mathcal B_{21,\eta}.
 \label{eq:uniform-serial-gadget-bad-family}
\end{align}

In the synchronized parallel composition of
Definition~\ref{def:parallel-composition-of-equipped-circuits},
each location carries its component tag \(j\). Let
\(\operatorname{BL}_\otimes^{(j)}\) be the locations with that tag
in the composite branch-location set \(\operatorname{BL}_\otimes\).
The projection onto component \(j\) is
\begin{equation}
 \pi_j\bigl(( (u_1,u_2),(j,\ell))\bigr):=(u_j,\ell).
 \label{eq:parallel-branch-location-projection}
\end{equation}
For the complete path to \(\eta=(\mu_1,\mu_2)\), write
\(\operatorname{BL}_{\otimes,\eta}\) for its branch locations.
The restricted projection is a bijection onto
\(\operatorname{BL}_{j,\mu_j}\) because the product path pairs the
two component paths at equal times. Its inverse is
\begin{equation}
 \jmath_{\otimes,\eta}^{(j)}
   :=\left(\pi_j\big|_{\operatorname{BL}_{\otimes,\eta}
                         \cap\operatorname{BL}_\otimes^{(j)}}\right)^{-1}.
 \label{eq:parallel-path-location-injections}
\end{equation}
Define
\begin{align}
 \mathcal B_{\otimes,\eta}
  &:=\jmath_{\otimes,\eta}^{(1)}(\mathcal B^{\mathrm{test}}_{1,\mu_1})
    \cup\jmath_{\otimes,\eta}^{(2)}(\mathcal B^{\mathrm{test}}_{2,\mu_2}),
 \label{eq:parallel-pathwise-bad-family}\\
 \mathcal B_\otimes&:=\bigcup_{\eta\in V_{\otimes,\mathrm{leaf}}}
                                  \mathcal B_{\otimes,\eta}.
 \label{eq:parallel-composite-gadget-bad-family}
\end{align}
Each embedded bad support lies on its composite path, so both
unions are canonical.

\begin{proposition}[Branch-location equivalences under composition]
\label{prop:branch-location-equivalences-under-composition}
Let two component gadgets have chosen canonical path families
\(\allowbreak \mathcal B^{\mathrm{test}}_{j,\mu_j}\), \(j\in\{1,2\}\), admitting
branch-location equivalences
\(\varphi^{(j)}_{\mu_j}\) with reference leaves \(\mu_j^\circ\).
For either of the equipped-circuit compositions above, form
the composite path families by
Eq.~\eqref{eq:uniform-serial-pathwise-bad-family} or
Eq.~\eqref{eq:parallel-pathwise-bad-family}, respectively.
Then the resulting composite family admits branch-location equivalences.

\end{proposition}

\begin{proof}
We construct a bijection on each disjoint component of a complete
composite path and check the common-location condition.
For serial composition, write \(\eta=\iota_\mu(\nu)\) and
\(\eta^\circ=\iota_{\mu_1^\circ}(\mu_2^\circ)\).
Using the injections in
Eq.~\eqref{eq:serial-branch-location-injections}, define
\begin{align}
 \varphi^{21}_\eta
       (\jmath_{21}^{(1)}(x))
   &:=\jmath_{21}^{(1)}(\varphi^{(1)}_\mu(x)),
       &&x\in\operatorname{BL}_{1,\mu_1^\circ},\nonumber\\
 \varphi^{21}_\eta
       (\jmath_{21,\mu_1^\circ}^{(2)}(y))
   &:=\jmath_{21,\mu}^{(2)}(\varphi^{(2)}_\nu(y)),
       &&y\in\operatorname{BL}_{2,\mu_2^\circ}.
 \label{eq:serial-composite-branch-location-equivalences}
\end{align}
The two source pieces and the two target pieces are disjoint and
exhaust their respective complete paths, so this is a bijection.
It is the identity at \(\eta^\circ\), and it carries the union
of the two reference families onto the composite path family.
A location common to two composite paths either belongs to their
first-component paths or to a common continuation copy. In the first
case, the transition fixes it by the first component's common-location
condition. In the second case, the continuation copies have the same
first leaf \(\mu\), and the second component's transition fixes the
location inside that copy. Distinct continuation copies are disjoint.
Thus every common location is fixed.

For parallel composition, write \(\eta=(\mu_1,\mu_2)\) and
\(\eta^\circ=(\mu_1^\circ,\mu_2^\circ)\).
With the path injections in
Eq.~\eqref{eq:parallel-path-location-injections}, set
\begin{equation}
 \varphi^\otimes_\eta
       (\jmath_{\otimes,\eta^\circ}^{(j)}(x))
 :=\jmath_{\otimes,\eta}^{(j)}(\varphi^{(j)}_{\mu_j}(x)),
 \quad x\in\operatorname{BL}_{j,\mu_j^\circ},\quad j=1,2.
 \label{eq:parallel-composite-branch-location-equivalences}
\end{equation}
The component tags give disjoint pieces. The displayed maps therefore
form a bijection, equal to the identity at the reference leaf, that
carries the reference family onto each product-path family.
It remains to check that the transition between two product paths
fixes every location they share. Let \(\eta=(\mu_1,\mu_2)\) and
\(\theta=(\nu_1,\nu_2)\), and let
\(z\in\operatorname{BL}_{\otimes,\eta}\cap
      \operatorname{BL}_{\otimes,\theta}\).
The location \(z\) has a unique component tag \(j\). Its projection
\(\pi_j(z)\) therefore belongs to both
\(\operatorname{BL}_{j,\mu_j}\) and
\(\operatorname{BL}_{j,\nu_j}\), so the component common-location
condition gives
\(\varphi^{(j)}_{\mu_j\to\nu_j}(\pi_j(z))=\pi_j(z)\).
The composite transition first projects \(z\), applies this component
transition, and then embeds the result in the path to \(\theta\):
\begin{equation*}
 \varphi^\otimes_{\eta\to\theta}(z)
 =\jmath_{\otimes,\theta}^{(j)}
      \bigl(\varphi^{(j)}_{\mu_j\to\nu_j}(\pi_j(z))\bigr)
 =\jmath_{\otimes,\theta}^{(j)}(\pi_j(z))
 =z.
\end{equation*}
The last equality holds because \(z\) lies on the path to
\(\theta\), where \(\jmath_{\otimes,\theta}^{(j)}\) is the
inverse of the restricted projection \(\pi_j\).
Thus the composite bijections satisfy all three conditions in
Definition~\ref{def:setup-branch-location-equivalences}.

The serial and parallel bijections were constructed from the
component bijections and location injections, without using the
bad-support families. If the same component bijections preserve
supplementary families, each embedded reference family is again mapped
onto its target-path family. Taking their union proves the family
condition for the corresponding composite family. Finally, applying the
two-component result successively proves the claim for any finite
composition for which the timing and support assumptions hold at every step.
\end{proof}

\subsubsection[Linearly independent effect operators]{Linearly independent effect operators}

An instrument's effect operators determine its outcome
probabilities. Their linear independence lets the outcome-distribution
argument identify coefficients in an expansion in these effects.

For an instrument
\begin{equation}
    \left\{
        \mathcal M_b
        \mathrel{:}
        b\in B
    \right\}
\end{equation}
with maps
\(\mathcal M_b:\mathcal L(\mathcal H_{\mathrm{in}})
\to\mathcal L(\mathcal H_{\mathrm{out}})\)
between finite-dimensional operator spaces, define its
\emph{effect operators} on \(\mathcal H_{\mathrm{in}}\) by
\begin{equation}
 E_b:=\mathcal M_b^\dagger(\mathbb I_{\mathcal H_{\mathrm{out}}}),
 \qquad b\in B.
 \label{eq:setup-instrument-effective-operators}
\end{equation}
Here \(\dagger\) denotes the Hilbert--Schmidt adjoint.
They satisfy
\begin{equation}
 E_b\geq0,\qquad \sum_{b\in B}E_b=\mathbb I_{\mathcal H_{\mathrm{in}}},
\end{equation}
and the probability of outcome \(b\) on an input state \(\rho\) is
\(\operatorname{Tr}(E_b\rho)\).

\begin{proposition}[Linear independence under tensor products]
\label{prop:setup-linear-independence-of-tensor-product-effective-operators}
Let \(J\) be a finite set.  For every \(j\in J\), let
\begin{equation}
    \left\{
        \mathcal M^{(j)}_{b_j}
        \mathrel{:}
        b_j\in B_j
    \right\}
\end{equation}
be an instrument from
\(\mathcal L(\mathcal H_{j,\mathrm{in}})\) to
\(\mathcal L(\mathcal H_{j,\mathrm{out}})\), with separately
disjoint input and output supports. Let
\begin{equation}
    E^{(j)}_{b_j}
    :=
    \left(
        \mathcal M^{(j)}_{b_j}
    \right)^\dagger
    \left(
        \mathbb I_{\mathcal H_{j,\mathrm{out}}}
    \right)
\end{equation}
be its effect operators.  If
\begin{equation}
    \left\{
        E^{(j)}_{b_j}
        \mathrel{:}
        b_j\in B_j
    \right\}
    \label{eq:setup-individual-effective-operator-independence}
\end{equation}
is linearly independent for every \(j\in J\), then the effect
operators of the tensor-product instrument,
\begin{equation}
    E_{\boldsymbol b}
    :=
    \bigotimes_{j\in J}
    E^{(j)}_{b_j},
    \qquad
    \boldsymbol b
    =
    (b_j)_{j\in J}
    \in
    \prod_{j\in J}B_j,
    \label{eq:setup-tensor-product-effective-operators}
\end{equation}
are linearly independent.
\end{proposition}

\begin{proof}
For each \(j\), linear independence gives a trace-dual family
\(\{H^{(j)}_{c_j}:c_j\in B_j\}\), with
\(\operatorname{Tr}(H^{(j)}_{c_j}E^{(j)}_{b_j})=\delta_{c_j,b_j}\).
Apply the functional
\(X\mapsto\operatorname{Tr}[(\bigotimes_jH^{(j)}_{c_j})X]\)
to a linear relation among the tensor-product effects. It returns
the coefficient indexed by \((c_j)_{j\in J}\), so every coefficient
vanishes. The empty product consists of the nonzero scalar \(1\).
\end{proof}

For the outcome-distribution analysis at an internal logical vertex
\(u\), use the ideal instruments of all gadgets in its layer.
For \(G\in\mathsf{gadgets}_u\), define the input effect
\begin{equation}
 \allowbreak E_{G,b_G}:=\mathcal M_{\mathtt M_G,b_G}^{\dagger}
                         (\mathbb I_{Q_{\mathrm L,\mathrm{out},G}}),
 \qquad b_G\in B_{\mathtt M_G},
 \label{eq:setup-selected-gadget-effective-operators}
\end{equation}
and assume that the family
\begin{equation}
 \{\allowbreak E_{G,b_G}:b_G\in B_{\mathtt M_G}\}
 \label{eq:setup-selected-gadget-effective-operator-independence}
\end{equation}
is linearly independent.

The outcome set and effects of the logical vertex instrument are
\begin{equation}
 B_u=\prod_{G\in\mathsf{gadgets}_u}B_{\mathtt M_G},
 \qquad\boldsymbol b=(b_G)_{G\in\mathsf{gadgets}_u},
 \label{eq:setup-selected-gadget-joint-outcome-set}
\end{equation}
\begin{equation}
 E_{u,\boldsymbol b}:=\bigotimes_{G\in\mathsf{gadgets}_u}\allowbreak E_{G,b_G}
       \in\mathcal L(\mathcal H_{Q_{\mathrm L,u}}),
 \qquad Q_{\mathrm L,u}=Q_{\mathrm L}(\mathsf{blocks}_u).
 \label{eq:setup-selected-gadget-joint-effective-operator}
\end{equation}
By Proposition~\ref{prop:setup-linear-independence-of-tensor-product-effective-operators},
the family
\begin{equation}
 \{E_{u,\boldsymbol b}:\boldsymbol b\in B_u\}
 \label{eq:setup-selected-gadget-joint-effective-operator-independence}
\end{equation}
is linearly independent.

\endgroup

\subsection{Logical error probabilities}
\label{subsec:logical-error-probabilities}
\begingroup
\tcbset{use color stack,lines before break=4}

We bound the probabilities of the bad-support events defined in
Subsection~\ref{subsec:logical-error-setup}. The estimates remain valid
conditioned on the physical path and faults preceding a gadget layer.
We first show that this conditioning preserves the local-stochastic
bound, then use branch-location equivalences to count bad supports on
one reference path. The same argument gives indexed bounds for noisy
preparations and a product bound for simultaneous indexed bad events
within a layer. A final union bound applies to the logical locations
encountered along the realized path. These fault-support estimates
require no goodness assumption on the layer input.

Use the sample space, joint distribution, and fixed noise-model
data of Subsection~\ref{subsec:logical-error-setup}. Fix a logical
branch location \((u,\ell)\in\operatorname{BL}^{\mathrm L}\), and let
\(G:=\gamma_u(\ell)\) be its assigned gadget.

Fix a physical path prefix
\begin{equation}
    a
    =
    \left(
        v_0
        \longrightarrow
        v_1
        \longrightarrow
        \cdots
        \longrightarrow
        v_s
    \right)
    \label{eq:lep-bad-gadget-past-physical-path}
\end{equation}
from the root of \(\mathfrak C_{\mathrm{sim}}\) to the root \(v_s\)
of a copy of the gadget layer at the internal logical vertex \(u\).
The branch locations implemented along this prefix, before the
vertex circuit at \(v_s\) is applied, form the set
\begin{equation}
    \operatorname{BL}_a
    :=
    \bigsqcup_{j=0}^{s-1}
    \operatorname{BL}(v_j),
    \label{eq:lep-bad-gadget-past-branch-locations}
\end{equation}
where \(\operatorname{BL}(v_j)\) is the branch-location set of the
vertex circuit at \(v_j\).  For an execution with global fault
support \(F\), the revealed fault history along \(a\) is
\begin{equation}
    f_a
    :=
    F\cap\operatorname{BL}_a.
    \label{eq:lep-bad-gadget-past-fault-history}
\end{equation}

For a fixed value \(f_a\subseteq\operatorname{BL}_a\), define the
history event
\begin{equation}
    \mathsf{Hist}(a,f_a)
    :=
    \left\{
        (F,\mu)\in\mathsf X
        \mathrel{:}
        a\preceq p_\mu,
        \quad
        F\cap\operatorname{BL}_a=f_a
    \right\},
    \label{eq:lep-bad-gadget-history-event}
\end{equation}
where \(a\preceq p_\mu\) means that \(a\) is an initial segment of
\(p_\mu\); that is, the complete path has the form
\begin{equation}
    p_\mu
    =
    \left(
        v_0
        \longrightarrow
        \cdots
        \longrightarrow
        v_s
        \longrightarrow
        \cdots
        \longrightarrow
        \mu
    \right).
\end{equation}
Thus \(\mathsf{Hist}(a,f_a)\) is the event that the
physical path begins with \(a\) and that the fault support on
\(\operatorname{BL}_a\) is exactly \(f_a\).  Throughout the
subsection, we condition only on history events of positive
probability.

\begin{lemma}[Fault bounds conditioned on a realized history]
\label{lem:lep-fault-bound-conditioned-on-realized-history}

For this lemma, let \(a\) be any physical path prefix from the
root, and let \(v_s\) be its endpoint. Starting from \(v_s\), let
\begin{equation}
    c
    =
    \left(
        v_s
        \longrightarrow
        v_{s+1}
        \longrightarrow
        \cdots
        \longrightarrow
        v_q
    \right)
    \label{eq:lep-bad-gadget-continuation-path}
\end{equation}
be any directed path in the physical branch tree, where
 \(q\geq s\).  When \(q=s\), this
denotes the trivial path consisting only of \(v_s\).  Thus \(c\) is
attached to \(a\) at \(v_s\), and their concatenation
\begin{equation}
    a\star c
    =
    \left(
        v_0
        \longrightarrow
        \cdots
        \longrightarrow
        v_s
        \longrightarrow
        \cdots
        \longrightarrow
        v_q
    \right)
    \label{eq:lep-bad-gadget-extended-physical-path}
\end{equation}
is a physical path.  We consider the instant at which the
execution has reached \(v_q\),  before any operation at \(v_q\).  The branch locations implemented by that instant are
\begin{equation}
    \operatorname{BL}_{a,c}
    :=
    \bigsqcup_{j=0}^{q-1}
    \operatorname{BL}(v_j).
    \label{eq:lep-bad-gadget-extended-path-branch-locations}
\end{equation}
The noisy prefix map \(\mathcal P_{a\star c\mid F}\) is the
composition in Eq.~\eqref{eq:noisy-path-map-conditioned-on-global-fault-support-composition},
with the empty composition taken to be the identity map.
It depends on \(F\) only through \(F\cap\operatorname{BL}_{a,c}\).
Suppose that the exact restriction
\begin{equation}
    F\cap\operatorname{BL}_{a,c}
    =
    f_{a,c}
    \label{eq:lep-bad-gadget-extended-fault-history}
\end{equation}
has been revealed.  Denote by
\(\mathsf{Hist}(a,c,f_{a,c})\) the event consisting of this fault
history and the physical path prefix \(a\star c\), and suppose that this
event has positive probability.  Then, for every set of branch
locations that have not yet been implemented,
\begin{equation}
    S
    \subseteq
    \operatorname{BL}
    \setminus
    \operatorname{BL}_{a,c},
\end{equation}
one has
\begin{equation}
    \Pr\!\left[
        S\subseteq F
        \,\middle|\,
        \mathsf{Hist}(a,c,f_{a,c})
    \right]
    \leq
    p^{|S|}.
    \label{eq:lep-bad-gadget-history-stable-local-stochastic-bound}
\end{equation}
\end{lemma}

\begin{proof}
Let \(P(a\star c\mid F)\) denote the probability of realizing the
physical path prefix \(a\star c\), conditional on the global fault
support \(F\).

The edge map leaving each implemented vertex \(v\) depends on
\(F\) only through \(F\cap\operatorname{BL}(v)\), which determines
the noise unitary \(V_v(F\cap\operatorname{BL}(v))\).
Composing these edge maps along the prefix gives
\begin{equation}
    F\cap\operatorname{BL}_{a,c}
    =
    F'\cap\operatorname{BL}_{a,c}
    \quad\Longrightarrow\quad
    \mathcal P_{a\star c\mid F}
    =
    \mathcal P_{a\star c\mid F'}.
    \label{eq:lep-bad-gadget-causality-of-prefix-probability}
\end{equation}
Evaluating the maps on the same initial state \(\Omega_0\) and taking
the trace gives equality of the two prefix probabilities.
Consequently, \(P(a\star c\mid F)\) has a common value, denoted by
\(P(a\star c\mid f_{a,c})\), on all global fault supports appearing in
the conditional probability.

By Eq.~\eqref{eq:setup-global-fault-marginal}, the fixed
\(\mathsf w\) is the marginal distribution of \(F\). Since the
history event has positive probability, its common path-probability
factor is nonzero.
It therefore cancels:
\begin{align}
    &\Pr\!\left[
        S\subseteq F
        \,\middle|\,
        \mathsf{Hist}(a,c,f_{a,c})
    \right]
    \nonumber\\
    &\quad=
    \frac{
        \displaystyle
        \sum_{\substack{F:\,
            F\cap\operatorname{BL}_{a,c}=f_{a,c}\\
            S\subseteq F}}
        \mathsf w(F)P(a\star c\mid F)
    }{
        \displaystyle
        \sum_{F:\,
            F\cap\operatorname{BL}_{a,c}=f_{a,c}}
        \mathsf w(F)P(a\star c\mid F)
    }
    \nonumber\\
    &\quad=
    \frac{
        \displaystyle
        \sum_{\substack{F:\,
            F\cap\operatorname{BL}_{a,c}=f_{a,c}\\
            S\subseteq F}}
        \mathsf w(F)
    }{
        \displaystyle
        \sum_{F:\,
            F\cap\operatorname{BL}_{a,c}=f_{a,c}}
        \mathsf w(F)
    }
    \nonumber\\
    &\quad\leq
    p^{|S|}.
    \label{eq:lep-bad-gadget-cancellation-of-path-probability}
\end{align}
The last inequality is the conditioning-stable local-stochastic bound
applied to the bipartition whose first part is
\(\operatorname{BL}_{a,c}\).
\end{proof}

For the primary bad-support family \(\mathcal B_{\mathfrak C_G}\), let \(r_G\)
be the root of \(\mathfrak C_G\). Use the canonical representation
in Eq.~\eqref{eq:setup-bad-gadget-canonical-family} with
\(\allowbreak \mathcal B^{\mathrm{test}}_{G}=\allowbreak \mathcal B_{\mathfrak C_G}\), writing
\(\mathcal B_{G,\eta}\) for its path-supported families. The
branch-location equivalences below are those of
Definition~\ref{def:setup-branch-location-equivalences}. Badness of
\((u,\ell)\) is tested using the realized local support
\(f_{\mu,u,G}\) in Definition~\ref{def:setup-good-bad-gadgets}.

\begin{theorem}[Conditional probability of a bad gadget]
\label{thm:lep-conditional-probability-of-bad-gadget}
Under the standing noise assumptions of
Subsection~\ref{subsec:logical-error-setup}, fix
\((u,\ell)\in\operatorname{BL}^{\mathrm L}\) with gadget
\(G=\gamma_u(\ell)\). Suppose that its canonical primary bad-support family
\(\allowbreak \mathcal B_{\mathfrak C_G}\) admits branch-location equivalences.
Fix any reference leaf \(\eta^\circ\in V_{G,\mathrm{leaf}}\), and
suppose that
\begin{equation}
    \sum_{S\in\mathcal B_{G,\eta^\circ}}
    p^{|S|}
    \leq
    \epsilon_G.
    \label{eq:lep-bad-gadget-reference-enumerator-bound}
\end{equation}

Let \(a\) be a physical path from the root of
\(\mathfrak C_{\mathrm{sim}}\) to the root of a copy of the gadget
layer at \(u\).  Then, for every
fixed \(f_a\subseteq\operatorname{BL}_a\) such that the history event
\(\mathsf{Hist}(a,f_a)\) has positive probability,
\begin{equation}
    \Pr\!\left[
        (u,\ell)\text{ is bad on }p_\mu
        \,\middle|\,
        \mathsf{Hist}(a,f_a)
    \right]
    \leq
    \epsilon_G.
    \label{eq:lep-bad-gadget-conditional-probability-bound}
\end{equation}
Here \(\mu\) denotes the eventual leaf of the overall physical
simulation circuit.  On \(\mathsf{Hist}(a,f_a)\), the path \(a\) is
the initial segment of \(p_\mu\) ending at the root of the specified
layer copy, and \(u\) lies on the corresponding logical path.
\end{theorem}

The proof first bounds the probability that an adaptively selected
support is entirely faulty, then applies a~union~bound.

\begin{proof}
We transport a fixed reference support along the realized
path and bound the probability that all of its locations are faulty.
The common-location condition makes each batch of required locations
fixed before its faults are revealed. A weighted-indicator argument
then gives the support bound, and a union bound completes the proof.

\emph{Transport a reference support.} Fix
\begin{equation}
    S
    \in
    \mathcal B_{G,\eta^\circ}.
\end{equation}
For an eventual global leaf \(\mu\), set
\begin{align}
    \eta
    &:=
    \mu_G,
    \\
    S_\eta
    &:=
    \varphi^G_\eta(S)
    \subseteq
    \operatorname{BL}_{G,\eta},
    \label{eq:lep-bad-gadget-transported-support}
    \\
    \widehat S_{\mu,u,G}
    &:=
    \allowbreak \jmath_{\mu,u,G}(S_\eta)
    \subseteq
    \operatorname{BL}.
    \label{eq:lep-bad-gadget-copied-transported-support}
\end{align}
Thus \(S_\eta\) is the representative of \(S\) on the realized path
of the original gadget circuit, whereas
\(\widehat S_{\mu,u,G}\) is the corresponding support in the actual
copy of \(G\) contained in \(\mathfrak C_{\mathrm{sim}}\).  Both maps preserve cardinality (the copy map is an injection), so
\begin{equation}
    \left|
        \widehat S_{\mu,u,G}
    \right|
    =
    |S_\eta|
    =
    |S|.
    \label{eq:lep-bad-gadget-transported-support-cardinality}
\end{equation}
We first prove the fixed-support estimate
\begin{equation}
    \Pr\!\left[
        \widehat S_{\mu,u,G}
        \subseteq
        F
        \,\middle|\,
        \mathsf{Hist}(a,f_a)
    \right]
    \leq
    p^{|S|}.
    \label{eq:lep-bad-gadget-fixed-support-bound}
\end{equation}

If \(S=\varnothing\), the claim is \(1\leq1\), with the usual
convention \(p^0=1\). If \(p=0\), the history-conditioned bound
on each unimplemented singleton implies that no remaining location is
faulty with positive probability. The claim then holds for every
nonempty \(S\) as well. Assume \(p>0\) below.

By global leaf-depth regulation, every complete path of \(G\)
has \(m=D_{\mathrm{gad}}\) edges.  Write
the path ending at \(\eta=\mu_G\) as
\begin{equation}
    p_{G,\eta}
    =
    \left(
        z_0(\eta)=r_G
        \longrightarrow
        z_1(\eta)
        \longrightarrow
        \cdots
        \longrightarrow
        z_m(\eta)=\eta
    \right).
    \label{eq:lep-bad-gadget-component-complete-path}
\end{equation}
For \(t=0,\ldots,m-1\), define the part of the copied support
implemented at the \(t\)-th vertex circuit by
\begin{align}
    S_t(\mu)
    &:=
    \allowbreak \jmath_{\mu,u,G}
    \left[
        S_\eta
        \cap
        \operatorname{BL}_G
        \bigl(
            z_t(\eta)
        \bigr)
    \right],
    \label{eq:lep-bad-gadget-instant-transported-support}
    \\
    R_t(\mu)
    &:=
    \bigsqcup_{j=0}^{t}
    S_j(\mu),
    \qquad
    R_{-1}(\mu):=\varnothing.
    \label{eq:lep-bad-gadget-accumulated-transported-support}
\end{align}
Here \(\operatorname{BL}_G(z_t(\eta))\) denotes the set of branch
locations belonging to the vertex circuit at \(z_t(\eta)\) in the
original gadget circuit \(\mathfrak C_G\).
At the end of the gadget,
\begin{equation}
    R_{m-1}(\mu)
    =
    \widehat S_{\mu,u,G}.
    \label{eq:lep-bad-gadget-complete-accumulated-support}
\end{equation}

\emph{Compatibility with the revealed history.} We next show that fixing the physical path from the root through
the current vertex fixes \(S_t(\mu)\), independently of how that
path continues.  Consider two eventual global leaves \(\mu\) and
\(\nu\) whose physical paths agree through the vertex at step \(t\)
of the layer.  Their component paths in \(G\), ending at
\(\eta:=\mu_G\) and \(\xi:=\nu_G\), visit the same vertices through
step \(t\):
\begin{equation}
    z_j(\eta)=z_j(\xi),
    \qquad
    j=0,\ldots,t.
\end{equation}
Write
\begin{equation}
    W_t
    :=
    \bigsqcup_{j=0}^{t}
    \operatorname{BL}_G(z_j(\eta))
    =
    \bigsqcup_{j=0}^{t}
    \operatorname{BL}_G(z_j(\xi))
\end{equation}
for the branch locations of these common vertex circuits.
In particular, \(W_t\) includes the locations of the current
vertex circuit, which is specified once the current vertex is
fixed, even before that circuit is implemented.

Both \(S_\eta\) and \(S_\xi\) are images of the same fixed reference
support \(S\), so
\begin{equation}
    S_\xi
    =
    \varphi^G_{\eta\to\xi}(S_\eta).
\end{equation}
The branch-location-equivalence condition ensures that
\(\varphi^G_{\eta\to\xi}\) fixes every location in \(W_t\).
Because this map is bijective, its inverse also fixes every such
location.  Therefore, for each \(x\in W_t\),
\begin{equation}
    x\in S_\xi
    \quad\Longleftrightarrow\quad
    \left(
        \varphi^G_{\eta\to\xi}
    \right)^{-1}(x)\in S_\eta
    \quad\Longleftrightarrow\quad
    x\in S_\eta.
\end{equation}
It follows that
\begin{equation}
    S_\eta\cap W_t
    =
    S_\xi\cap W_t.
    \label{eq:lep-bad-gadget-prefix-compatibility}
\end{equation}
Thus the transported supports agree on the locations of all common
vertex circuits, including the current one.

The copy-location maps \(\allowbreak \jmath_{\mu,u,G}\) and
\(\allowbreak \jmath_{\nu,u,G}\) identify the locations in \(W_t\) with the same
locations in the overall physical circuit, because the two physical
paths agree through the current vertex.  Consequently,
\begin{equation}
    S_t(\mu)
    =
    S_t(\nu),
    \qquad
    R_{t-1}(\mu)
    =
    R_{t-1}(\nu).
    \label{eq:lep-bad-gadget-copied-prefix-compatibility}
\end{equation}

This agreement is what permits the conditional fault bound to be
used below.  When we condition on the physical path through the
current vertex and the faults in the preceding vertex circuits,
\(S_t(\mu)\) is a fixed set.  It lies entirely in the current vertex
circuit and is therefore disjoint from the locations whose fault
status is specified by that history.  Hence
Lemma~\ref{lem:lep-fault-bound-conditioned-on-realized-history}
applies to this selected set.  Meanwhile, \(R_{t-1}(\mu)\) consists
of previously implemented locations, so the same history also
determines whether \(R_{t-1}(\mu)\subseteq F\).

\emph{Conditional support bound.} For \(t=-1,0,\ldots,m-1\), define
\begin{equation}
    Y_t(\mu,F)
    :=
    p^{-|R_t(\mu)|}
    \mathbf 1
    \left[
        R_t(\mu)\subseteq F
    \right].
    \label{eq:lep-bad-gadget-supermartingale}
\end{equation}
In particular, \(Y_{-1}=1\).

Consider a realized physical path through the layer, written as
\begin{equation}
    v_s
    \longrightarrow
    v_{s+1}
    \longrightarrow
    \cdots
    \longrightarrow
    v_{s+m}.
    \label{eq:lep-bad-gadget-realized-layer-path}
\end{equation}
At step \(t\), immediately before the vertex circuit at \(v_{s+t}\)
is implemented, let
\begin{equation}
    c_t
    =
    \left(
        v_s
        \longrightarrow
        v_{s+1}
        \longrightarrow
        \cdots
        \longrightarrow
        v_{s+t}
    \right)
    \label{eq:lep-bad-gadget-intermediate-continuation}
\end{equation}
be the continuation of the initial path \(a\).  Its projection onto
the \(G\)-component is
\begin{equation}
    \pi_G(c_t)
    =
    \left(
        z_0(\eta)
        \longrightarrow
        z_1(\eta)
        \longrightarrow
        \cdots
        \longrightarrow
        z_t(\eta)
    \right).
    \label{eq:lep-bad-gadget-intermediate-path-projection}
\end{equation}
Let
\begin{equation}
    f_{a,c_t}
    :=
    F\cap\operatorname{BL}_{a,c_t}
    \label{eq:lep-bad-gadget-intermediate-fault-history}
\end{equation}
be the exact fault support revealed by this instant.  On the event
\(\mathsf{Hist}(a,c_t,f_{a,c_t})\), the prefix-compatibility property
in Eq.~\eqref{eq:lep-bad-gadget-copied-prefix-compatibility} gives fixed
sets
\begin{equation}
    s_t(c_t)
    :=
    S_t(\mu'),
    \qquad
    r_{t-1}(c_t)
    :=
    R_{t-1}(\mu'),
    \label{eq:lep-bad-gadget-prefix-determined-supports}
\end{equation}
where \(\mu'\) is any eventual global leaf compatible with
\(a\star c_t\).  These definitions are independent of the choice of
\(\mu'\).  The set \(r_{t-1}(c_t)\) consists of already implemented
locations, while \(s_t(c_t)\) lies in the current vertex circuit and
has not yet been revealed.

On \(\mathsf{Hist}(a,c_t,f_{a,c_t})\), define
\begin{equation}
    y_{t-1}(c_t,f_{a,c_t})
    :=
    p^{-|r_{t-1}(c_t)|}
    \mathbf 1
    \left[
        r_{t-1}(c_t)
        \subseteq
        f_{a,c_t}
    \right].
    \label{eq:lep-bad-gadget-fixed-previous-value}
\end{equation}
Then \(Y_{t-1}\) has this fixed value, and
\begin{align}
    Y_t(\mu,F)
    =
    y_{t-1}(c_t,f_{a,c_t})
    p^{-|s_t(c_t)|}
    \mathbf 1
    \left[
        s_t(c_t)\subseteq F
    \right].
    \label{eq:lep-bad-gadget-current-value-given-history}
\end{align}
Lemma~\ref{lem:lep-fault-bound-conditioned-on-realized-history}, applied
to the as-yet unimplemented set \(s_t(c_t)\), therefore gives
\begin{align}
    &\mathbb E\!\left[
        Y_t(\mu,F)
        \,\middle|\,
        \mathsf{Hist}(a,c_t,f_{a,c_t})
    \right]
    \nonumber\\
    &\quad\leq
    y_{t-1}(c_t,f_{a,c_t})
    =
    \mathbb E\!\left[
        Y_{t-1}(\mu,F)
        \,\middle|\,
        \mathsf{Hist}(a,c_t,f_{a,c_t})
    \right].
    \label{eq:lep-bad-gadget-supermartingale-step}
\end{align}

For a fixed \(t\), the positive-probability events
\(\mathsf{Hist}(a,c,f)\) obtained by ranging over all possible
continuations \(c\) through step \(t\) and all compatible revealed
fault supports \(f\) form a finite partition of
\(\mathsf{Hist}(a,f_a)\).  Applying the law of total conditional
expectation to
Eq.~\eqref{eq:lep-bad-gadget-supermartingale-step} yields
\begin{align}
    &\mathbb E\!\left[
        Y_t(\mu,F)
        \,\middle|\,
        \mathsf{Hist}(a,f_a)
    \right]
    \nonumber\\
    &\quad\leq
    \mathbb E\!\left[
        Y_{t-1}(\mu,F)
        \,\middle|\,
        \mathsf{Hist}(a,f_a)
    \right].
    \label{eq:lep-bad-gadget-supermartingale-recursion}
\end{align}
Iterating this inequality for \(t=0,\ldots,m-1\) and using
\(Y_{-1}=1\) gives
\begin{equation}
    \mathbb E\!\left[
        Y_{m-1}(\mu,F)
        \,\middle|\,
        \mathsf{Hist}(a,f_a)
    \right]
    \leq
    1.
    \label{eq:lep-bad-gadget-supermartingale-final}
\end{equation}
By
Eqs.~\eqref{eq:lep-bad-gadget-complete-accumulated-support} and
\eqref{eq:lep-bad-gadget-transported-support-cardinality},
\begin{align}
    &\mathbb E\!\left[
        Y_{m-1}(\mu,F)
        \,\middle|\,
        \mathsf{Hist}(a,f_a)
    \right]
    \nonumber\\
    &\quad=
    p^{-|S|}
    \Pr\!\left[
        \widehat S_{\mu,u,G}
        \subseteq
        F
        \,\middle|\,
        \mathsf{Hist}(a,f_a)
    \right].
    \label{eq:lep-bad-gadget-final-expectation-as-probability}
\end{align}
This proves Eq.~\eqref{eq:lep-bad-gadget-fixed-support-bound}.

\emph{Sum over bad supports.} The realized bad event is defined by the full primary bad-support family
\(\allowbreak \mathcal B_{\mathfrak C_G}\). If \(B\in\mathcal B_{G,\nu}\) is contained in
\(f_{\mu,u,G}\), then \(B\) lies in the common locations of paths
\(\nu\) and \(\eta=\mu_G\). The transition map fixes \(B\), so
\(B\in\mathcal B_{G,\eta}\). Conversely, every member of
\(\mathcal B_{G,\eta}\) belongs to \(\allowbreak \mathcal B_{\mathfrak C_G}\).
The realized occurrence is therefore bad exactly when
\(\widehat S_{\mu,u,G}\subseteq F\) for some
\(S\in\mathcal B_{G,\eta^\circ}\).  The union bound,
Eq.~\eqref{eq:lep-bad-gadget-fixed-support-bound}, and
Eq.~\eqref{eq:lep-bad-gadget-reference-enumerator-bound} now give
\begin{align}
    &\Pr\!\left[
        (u,\ell)\text{ is bad on }p_\mu
        \,\middle|\,
        \mathsf{Hist}(a,f_a)
    \right]
    \nonumber\\
    &\quad\leq
    \sum_{S\in\mathcal B_{G,\eta^\circ}}
    \Pr\!\left[
        \widehat S_{\mu,u,G}
        \subseteq
        F
        \,\middle|\,
        \mathsf{Hist}(a,f_a)
    \right]
    \nonumber\\
    &\quad\leq
    \sum_{S\in\mathcal B_{G,\eta^\circ}}
    p^{|S|}
    \leq
    \epsilon_G.
    \label{eq:lep-bad-gadget-conditional-probability-conclusion}
\end{align}
\end{proof}

\begin{remark}[{A trivial bound without path equivalences}]
\label{rem:lep-bad-gadget-bound-without-path-equivalences}
Without branch-location equivalences, conditioning stability and
causality still give the trivial full-family bound
\begin{equation}
    \Pr\!\left[
        (u,\ell)\text{ is bad on }p_\mu
        \,\middle|\,
        \mathsf{Hist}(a,f_a)
    \right]
    \leq
    \sum_{B\in\allowbreak \mathcal B_{\mathfrak C_G}}
    p^{|B|}.
    \label{eq:lep-bad-gadget-full-family-union-bound}
\end{equation}
Here each \(B\in\allowbreak \mathcal B_{\mathfrak C_G}\) is a set of branch locations
on a path of the original gadget circuit. It contributes to the bad
event only if the realized gadget path contains all those locations;
they are then identified with their copies in the physical simulation
when compared with \(F\). This trivial union bound counts supports in the full canonical
family \(\allowbreak \mathcal B_{\mathfrak C_G}\), including separate copies of the same
failure pattern on different paths. It can therefore be much larger
than the reference-path bound in
Eq.~\eqref{eq:lep-bad-gadget-reference-enumerator-bound}, obtained
when these equivalences hold.
\end{remark}

\begin{remark}[{Relaxing the branch-location equivalence assumption}]
Branch-location equivalences are a convenient sufficient condition,
rather than a necessary one, for our probability analysis. The same
counting argument can be extended to rules that select locations at
each visited vertex based on the executed prefix, before the
corresponding faults are revealed. Every bad execution must be
covered by at least one rule whose selected locations are all faulty
and whose selection meets a prescribed minimum size. The resulting
probability bound is controlled by the number of rules and their
respective minimum sizes. This relaxation allows different branches
to have bad supports of different sizes without identifying entire
paths. The standing noise and circuit assumptions remain unchanged,
and we retain branch-location equivalences here to reduce the counting
to a single reference path.
\end{remark}

For a noisy state-preparation gadget \(G\) and \(i\in I_G\),
write \(\mathcal B_{G,i,\eta}\) for the chosen path-supported
families of \(\mathcal B_{\mathfrak C_G,i}\). As assumed in
Subsection~\ref{subsec:logical-error-setup}, these families and
\(\allowbreak \mathcal B_{\mathfrak C_G}\) use the same reference leaf and the same
branch-location bijections. For any \(\epsilon_{G,i}\geq0\) satisfying
\begin{equation}
 \sum_{S\in\mathcal B_{G,\eta^\circ}\,
                    \cup\,\mathcal B_{G,i,\eta^\circ}}p^{|S|}
 \leq\epsilon_{G,i},
 \label{eq:lep-indexed-reference-enumerator-bound}
\end{equation}
the following corollary bounds the failure of \(i\)-goodness. A
support belonging to both families is counted once in this sum.

\begin{corollary}[Conditional probability of an indexed bad gadget]
\label{cor:lep-conditional-probability-of-indexed-bad-gadget}
Under the standing noise assumptions, fix
\((u,\ell)\in\operatorname{BL}^{\mathrm L}\) with noisy state-preparation
gadget \(G=\gamma_u(\ell)\), and fix \(i\in I_G\). Suppose that
its primary and supplementary bad-support families satisfy the common
branch-location-equivalence assumption above and
Eq.~\eqref{eq:lep-indexed-reference-enumerator-bound}. For every
positive-probability history \(\mathsf{Hist}(a,f_a)\) ending at
the root of a copy of the layer at \(u\),
\begin{equation}
 \Pr\!\left[
    (u,\ell)\text{ is }i\text{-bad on }p_\mu
    \,\middle|\,\mathsf{Hist}(a,f_a)
 \right]\leq\epsilon_{G,i}.
 \label{eq:lep-indexed-bad-gadget-conditional-bound}
\end{equation}
\end{corollary}

\begin{proof}
By Definition~\ref{def:setup-good-bad-gadgets},
\(i\)-badness means failure to avoid at least one of
\(\allowbreak \mathcal B_{\mathfrak C_G}\) and \(\mathcal B_{\mathfrak C_G,i}\). Hence it is
exactly the event
\begin{equation}
 f_{\mu,u,G}\notin
 \operatorname{Avoid}_{\operatorname{BL}_G}
       (\allowbreak \mathcal B_{\mathfrak C_G}\cup\mathcal B_{\mathfrak C_G,i}).
 \label{eq:lep-indexed-bad-event-as-union}
\end{equation}
The union is canonical, and its path families
\(\mathcal B_{G,\eta}\cup\mathcal B_{G,i,\eta}\) are transported
by the common bijections. The proof of
Theorem~\ref{thm:lep-conditional-probability-of-bad-gadget} therefore
applies with \(\allowbreak \mathcal B_{\mathfrak C_G}\) replaced by this union: the fixed-support
bound is unchanged, and the final union bound is precisely
Eq.~\eqref{eq:lep-indexed-reference-enumerator-bound}.
\end{proof}

The product bound below controls simultaneous indexed bad
events for distinct noisy preparations in one layer. Their physical
location sets are disjoint, so the conditional fault bound can be
applied to the union of their required supports, even when their
faults are correlated. Enumerate the noisy preparations in the layer
at \(u\) as \(\{G_j:j\in J_u\}\), write
\(I_j:=I_{G_j}\), and let \(\ell_j\) be the unique logical location
with \(\gamma_u(\ell_j)=G_j\).

\begin{corollary}[Conditional joint probability of indexed bad gadgets]
\label{cor:lep-conditional-joint-probability-of-indexed-bad-gadgets}
Use the standing noise assumptions and the common
branch-location bijections for each noisy preparation's primary and supplementary bad-support families from
Subsection~\ref{subsec:logical-error-setup}.
Fix an internal logical vertex \(u\), and let
\begin{equation}
    J
    \subseteq
    J_u
\end{equation}
be a specified subset of the noisy-preparation labels, and choose \(i_j\in I_j\) for every \(j\in J\).  For every \(j\in J\),
suppose that the complete paths of \(G_j\), together with its relevant
canonical bad-fault-support family \((\allowbreak \mathcal B_{\mathfrak C_{G_j}}\cup\mathcal B_{\mathfrak C_{G_j},i_j})\), admit
branch-location equivalences.  For each \(j\in J\), fix any
reference leaf \(\eta_j^\circ\in V_{G_j,\mathrm{leaf}}\), and suppose
that
\begin{equation}
    \sum_{S\in\bigl(\mathcal B_{G_j,\eta_j^\circ}\cup\mathcal B_{G_j,i_j,\eta_j^\circ}\bigr)}
    p^{|S|}
    \leq
    \epsilon_{G_j,i_j}
    \qquad
    \text{for every }j\in J.
    \label{eq:lep-indexed-joint-reference-enumerator-bound}
\end{equation}

Let \(a\) be a physical path from the root of
\(\mathfrak C_{\mathrm{sim}}\) to the root of a copy of the gadget
layer at \(u\).  Then, for every fixed
\(f_a\subseteq\operatorname{BL}_a\) such that the history event
\(\mathsf{Hist}(a,f_a)\) has positive probability,
\begin{align}
    &\Pr\!\left[
        (u,\ell_j)\text{ is }i_j\text{-bad on }p_\mu
        \text{ for every }j\in J
        \,\middle|\,
        \mathsf{Hist}(a,f_a)
    \right]
    \nonumber\\
    &\qquad\leq
    \prod_{j\in J}
    \epsilon_{G_j,i_j}.
    \label{eq:lep-indexed-joint-bad-gadget-bound}
\end{align}
Here \(\mu\) denotes the eventual leaf of the overall physical
simulation circuit.  On \(\mathsf{Hist}(a,f_a)\), the path \(a\) is
the initial segment of \(p_\mu\) ending at the root of the specified
layer copy, and \(u\) lies on the corresponding logical path.
The empty set \(J=\varnothing\) is allowed, with the
convention that an empty product equals one.
No condition is imposed on the other gadgets in the layer.
\end{corollary}

\begin{proof}
Fix a history event \(\mathsf{Hist}(a,f_a)\) of positive probability.

The claim is immediate when \(J=\varnothing\), so assume
that \(J\neq\varnothing\).  For each \(j\in J\),
choose branch-location equivalences \(\varphi^{G_j}_\eta\) with reference
leaf \(\eta_j^\circ\), and consider any tuple
\begin{equation}
    \boldsymbol S
    =
    \left(
        S^j
    \right)_{j\in J}
    \in
    \prod_{j\in J}
    \bigl(\mathcal B_{G_j,\eta_j^\circ}\cup\mathcal B_{G_j,i_j,\eta_j^\circ}\bigr).
    \label{eq:lep-indexed-joint-reference-supports}
\end{equation}
For an eventual global leaf \(\mu\) whose physical path begins with
\(a\), let \(\mu_{G_j}\) be the component leaf of \(G_j\) determined by
the layer leaf \(\mu_u\).  Define
\begin{align}
    S^j_{\mu_{G_j}}
    &:=
    \varphi^{G_j}_{\mu_{G_j}}(S^j)
    \subseteq
    \operatorname{BL}_{G_j,\mu_{G_j}},
    \label{eq:lep-indexed-joint-component-support}
    \\
    \widehat S^j_{\mu,u}
    &:=
    \allowbreak \jmath_{\mu,u,G_j}
    \left(
        S^j_{\mu_{G_j}}
    \right)
    \subseteq
    \operatorname{BL}.
    \label{eq:lep-indexed-joint-transported-supports}
\end{align}
As in the single-gadget proof, these are the corresponding supports
on the realized path of the original gadget and on its copy in the
overall physical circuit, respectively.

Each transport preserves cardinality, and the copied branch-location
sets of distinct gadgets in the layer are disjoint.  Hence
\begin{equation}
    \left|
        \bigsqcup_{j\in J}
        \widehat S^j_{\mu,u}
    \right|
    =
    \sum_{j\in J}
    |S^j|.
    \label{eq:lep-indexed-joint-transported-cardinality}
\end{equation}
We first prove the fixed-tuple estimate
\begin{align}
    &\Pr\!\left[
        \widehat S^j_{\mu,u}
        \subseteq
        F
        \text{ for every }j\in J
        \,\middle|\,
        \mathsf{Hist}(a,f_a)
    \right]
    \nonumber\\
    &\qquad\leq
    p^{\sum_{j\in J}|S^j|}.
    \label{eq:lep-indexed-joint-fixed-support-bound}
\end{align}

If \(p=0\), the history-conditioned singleton bound implies that
no remaining physical location is faulty with positive probability.
The fixed-tuple estimate follows, with \(p^0=1\) when every support
is empty. Assume \(p>0\) for the remainder of the proof.

For each \(j\in J\), let \(r_{G_j}\) be the root of
\(\mathfrak C_{G_j}\).
All gadgets in the layer have the same depth \(m=D_{\mathrm{gad}}\) and satisfy
leaf-depth regulation.  For each \(j\in J\), write its
complete component path as
\begin{equation}
    p_{G_j,\mu_{G_j}}
    =
    \left(
        z^{G_j}_0(\mu_{G_j})=r_{G_j}
        \longrightarrow
        z^{G_j}_1(\mu_{G_j})
        \longrightarrow
        \cdots
        \longrightarrow
        z^{G_j}_m(\mu_{G_j})=\mu_{G_j}
    \right).
    \label{eq:lep-indexed-joint-component-path}
\end{equation}
For \(t=0,\ldots,m-1\), define the combined support selected at
step \(t\) and its accumulated support by
\begin{align}
    S_t(\mu)
    &:=
    \bigsqcup_{j\in J}
    \allowbreak \jmath_{\mu,u,G_j}
    \left[
        S^j_{\mu_{G_j}}
        \cap
        \operatorname{BL}_{G_j}
        \bigl(
            z^{G_j}_t(\mu_{G_j})
        \bigr)
    \right],
    \label{eq:lep-indexed-joint-step-support}
    \\
    R_t(\mu)
    &:=
    \bigsqcup_{r=0}^{t}
    S_r(\mu),
    \qquad
    R_{-1}(\mu):=\varnothing.
    \label{eq:lep-indexed-joint-accumulated-supports}
\end{align}
Thus
\begin{equation}
    R_{m-1}(\mu)
    =
    \bigsqcup_{j\in J}
    \widehat S^j_{\mu,u}.
    \label{eq:lep-indexed-joint-final-support}
\end{equation}

The same compatibility argument applies to the combined support.
Suppose that two eventual global leaves \(\mu\) and \(\nu\) have
the same physical path from the root through the current vertex at
step \(t\).  For every \(j\in J\),
Eqs.~\eqref{eq:lep-bad-gadget-prefix-compatibility} and
\eqref{eq:lep-bad-gadget-copied-prefix-compatibility}, applied to the
reference support \(S^j\), show that the selected locations in its
current and preceding vertex circuits agree for the two
continuations.  Taking the disjoint union over \(j\in J\)
gives
\begin{equation}
    S_t(\mu)
    =
    S_t(\nu),
    \qquad
    R_{t-1}(\mu)
    =
    R_{t-1}(\nu).
    \label{eq:lep-indexed-joint-prefix-compatibility}
\end{equation}
Thus conditioning on the physical path through the current vertex
and the faults in the preceding vertex circuits fixes the combined
set \(S_t(\mu)\).  This set lies entirely in the current physical
vertex circuit and is disjoint from the locations whose fault
status is specified by that history.  Consequently,
Lemma~\ref{lem:lep-fault-bound-conditioned-on-realized-history}
applies to the entire combined set.  The same history also
determines whether \(R_{t-1}(\mu)\subseteq F\), since
\(R_{t-1}(\mu)\) consists of previously implemented locations.

Define
\begin{equation}
    Y_t(\mu,F)
    :=
    p^{-|R_t(\mu)|}
    \mathbf 1
    \left[
        R_t(\mu)\subseteq F
    \right],
    \qquad
    t=-1,0,\ldots,m-1.
    \label{eq:lep-indexed-joint-supermartingale}
\end{equation}
In particular, \(Y_{-1}=1\).  At step \(t\), use the continuation
\(c_t\) and revealed fault history \(f_{a,c_t}\) defined as in the
single-gadget proof.  On
\(\mathsf{Hist}(a,c_t,f_{a,c_t})\), the sets \(R_{t-1}(\mu)\) and
\(S_t(\mu)\) are fixed, and the faults on \(R_{t-1}(\mu)\) have
already been revealed.  Applying
Lemma~\ref{lem:lep-fault-bound-conditioned-on-realized-history} to the
entire combined set \(S_t(\mu)\), the calculation in
Eq.~\eqref{eq:lep-bad-gadget-supermartingale-step} gives
\begin{align}
    &\mathbb E\!\left[
        Y_t(\mu,F)
        \,\middle|\,
        \mathsf{Hist}(a,c_t,f_{a,c_t})
    \right]
    \nonumber\\
    &\qquad\leq
    \mathbb E\!\left[
        Y_{t-1}(\mu,F)
        \,\middle|\,
        \mathsf{Hist}(a,c_t,f_{a,c_t})
    \right].
    \label{eq:lep-indexed-joint-conditional-step}
\end{align}
This application of the lemma allows correlations among faults in
different gadgets.

Averaging over the possible intermediate histories and iterating over
\(t=0,\ldots,m-1\), exactly as in the single-gadget proof, yields
\begin{equation}
    \mathbb E\!\left[
        Y_{m-1}(\mu,F)
        \,\middle|\,
        \mathsf{Hist}(a,f_a)
    \right]
    \leq
    1.
    \label{eq:lep-indexed-joint-supermartingale-final}
\end{equation}
By
Eqs.~\eqref{eq:lep-indexed-joint-transported-cardinality} and
\eqref{eq:lep-indexed-joint-final-support},
\begin{align}
    &\mathbb E\!\left[
        Y_{m-1}(\mu,F)
        \,\middle|\,
        \mathsf{Hist}(a,f_a)
    \right]
    \nonumber\\
    &\qquad=
    p^{-\sum_{j\in J}|S^j|}
    \Pr\!\left[
        \widehat S^j_{\mu,u}
        \subseteq
        F
        \text{ for every }j\in J
        \,\middle|\,
        \mathsf{Hist}(a,f_a)
    \right].
    \label{eq:lep-indexed-joint-final-expectation}
\end{align}
This proves Eq.~\eqref{eq:lep-indexed-joint-fixed-support-bound}.

Finally, by Eq.~\eqref{eq:lep-indexed-bad-event-as-union}, every
selected occurrence \((u,\ell_j)\) is \(i_j\)-bad precisely when
there is a tuple \(\boldsymbol S\) in
Eq.~\eqref{eq:lep-indexed-joint-reference-supports} such that
\(\widehat S^j_{\mu,u}\subseteq F\) for every \(j\in J\).
Taking a union bound over these tuples and using the fixed-tuple
estimate gives
\begin{align}
    &\Pr\!\left[
        (u,\ell_j)\text{ is }i_j\text{-bad on }p_\mu
        \text{ for every }j\in J
        \,\middle|\,
        \mathsf{Hist}(a,f_a)
    \right]
    \nonumber\\
    &\quad\leq
    \sum_{
        \boldsymbol S
        \in
        \prod_{j\in J}
        \bigl(\mathcal B_{G_j,\eta_j^\circ}\cup\mathcal B_{G_j,i_j,\eta_j^\circ}\bigr)
    }
    p^{\sum_{j\in J}|S^j|}
    \nonumber\\
    &\quad=
    \prod_{j\in J}
    \left(
        \sum_{S\in\bigl(\mathcal B_{G_j,\eta_j^\circ}\cup\mathcal B_{G_j,i_j,\eta_j^\circ}\bigr)}
        p^{|S|}
    \right)
    \nonumber\\
    &\quad\leq
    \prod_{j\in J}
    \epsilon_{G_j,i_j}.
    \label{eq:lep-indexed-joint-union-bound}
\end{align}
\end{proof}

To pass from one occurrence to an adaptive computation,
we average over the histories that reach each logical vertex. This
counts only locations encountered on the realized logical path.

\begin{corollary}[Probability of a bad gadget along the realized logical path]
\label{cor:lep-bad-gadget-on-selected-logical-path}
Use the fixed logical circuit \(\mathfrak C^{\mathrm L}\) and physical
simulation \(\mathfrak C_{\mathrm{sim}}\), and let
\begin{equation}
    S^{\mathrm L}
    \subseteq
    \operatorname{BL}^{\mathrm L}
    \label{eq:lep-selected-logical-branch-locations}
\end{equation}
be a fixed set of logical branch locations.  For each
\((u,\ell)\in S^{\mathrm L}\), write
\begin{equation}
    G_{u,\ell}:=\gamma_u(\ell),
    \qquad
    \epsilon_{u,\ell}:=\epsilon_{G_{u,\ell}},
    \label{eq:lep-selected-logical-location-gadget-and-bound}
\end{equation}
where \(\gamma_u\) is the logical-location--gadget bijection.
Assume that the hypotheses of
Theorem~\ref{thm:lep-conditional-probability-of-bad-gadget} hold for
every such gadget with parameter \(\epsilon_{u,\ell}\).

For each physical leaf
\(\mu\in V_{\mathrm{leaf}}(\mathfrak C_{\mathrm{sim}})\), define
\begin{equation}
    S^{\mathrm L}_{\mu}
    :=
    \left\{
        (u,\ell)\in S^{\mathrm L}
        \mathrel{:}
        u\in p^{\mathrm L}_{\lambda_\mu}
    \right\}.
    \label{eq:lep-selected-logical-locations-on-realized-path}
\end{equation}
Here \(V_{\mathrm{leaf}}(\mathfrak C_{\mathrm{sim}})\) is the leaf
set of the overall physical circuit, and
\(p^{\mathrm L}_{\lambda_\mu}\) is the corresponding complete
logical path.  Thus \(S^{\mathrm L}_{\mu}\) consists of the selected logical
locations encountered during that execution.

Let \(\mathsf{Bad}_{S^{\mathrm L}}\) be the event that at least one gadget
corresponding to a location in \(S^{\mathrm L}_{\mu}\) is pathwise bad.  Then
\begin{align}
    \Pr\!\left[\mathsf{Bad}_{S^{\mathrm L}}\right]
    &=
    \sum_{\substack{
        F,\mu:\ \exists (u,\ell)\in S^{\mathrm L}_{\mu}\\
        (u,\ell)\text{ is bad on }p_\mu
    }}
    \Pr(F,\mu)
    \nonumber\\
    &\leq
    \mathbb E_{\mu}\!\left[
        \sum_{(u,\ell)\in S^{\mathrm L}_{\mu}}\epsilon_{u,\ell}
    \right]
    \nonumber\\
    &\leq
    \max_{\mu\in V_{\mathrm{leaf}}(\mathfrak C_{\mathrm{sim}})}
    \sum_{(u,\ell)\in S^{\mathrm L}_{\mu}}\epsilon_{u,\ell}.
    \label{eq:lep-selected-logical-path-bad-gadget-probability}
\end{align}
The expectation is taken with respect to the physical-leaf marginal
of \(\Pr(F,\mu)\).
\end{corollary}

\begin{proof}
For an internal logical vertex \(u\), let
\(\mathsf{Reach}_u\) be the event that the corresponding logical
path visits \(u\).  For \((u,\ell)\in S^{\mathrm L}\), let
\(\mathsf{Bad}_{u,\ell}\) be the event that the execution reaches \(u\) and
the realized copy of \(G_{u,\ell}\) is pathwise bad.

The event \(\mathsf{Reach}_u\) is partitioned by the histories
\(\mathsf{Hist}(a,f_a)\), where \(a\) runs from the overall physical
root to the root of a copy of the gadget layer at \(u\), and
\(f_a\) specifies the faults along that path.  Summing over all such
histories of positive probability and applying
Theorem~\ref{thm:lep-conditional-probability-of-bad-gadget} gives
\begin{align}
    \Pr\!\left[\mathsf{Bad}_{u,\ell}\right]
    &=
    \sum_{(a,f_a)}
    \Pr\!\left[\mathsf{Hist}(a,f_a)\right]
    \Pr\!\left[
        \mathsf{Bad}_{u,\ell}
        \,\middle|\,
        \mathsf{Hist}(a,f_a)
    \right]
    \nonumber\\
    &\leq
    \epsilon_{u,\ell}
    \sum_{(a,f_a)}
    \Pr\!\left[\mathsf{Hist}(a,f_a)\right]
    \nonumber\\
    &=
    \epsilon_{u,\ell}\Pr\!\left[\mathsf{Reach}_u\right].
    \label{eq:lep-selected-logical-location-reached-and-bad-bound}
\end{align}
If \(u\) is reached with probability zero, the same bound holds
because \(\mathsf{Bad}_{u,\ell}\subseteq\mathsf{Reach}_u\).

Since
\(\mathsf{Bad}_{S^{\mathrm L}}=\bigcup_{(u,\ell)\in S^{\mathrm L}}\mathsf{Bad}_{u,\ell}\), the union
bound yields
\begin{align}
    \Pr\!\left[\mathsf{Bad}_{S^{\mathrm L}}\right]
    &\leq
    \sum_{(u,\ell)\in S^{\mathrm L}}
    \epsilon_{u,\ell}\Pr\!\left[\mathsf{Reach}_u\right]
    \nonumber\\
    &=
    \mathbb E_{\mu}\!\left[
        \sum_{(u,\ell)\in S^{\mathrm L}}
        \epsilon_{u,\ell}
        \mathbf 1\!\left[
            u\in p^{\mathrm L}_{\lambda_\mu}
        \right]
    \right]
    \nonumber\\
    &=
    \mathbb E_{\mu}\!\left[
        \sum_{(u,\ell)\in S^{\mathrm L}_{\mu}}\epsilon_{u,\ell}
    \right].
    \label{eq:lep-selected-logical-path-expected-error-sum}
\end{align}
The expectation is bounded by the largest value of the sum over
physical leaves, proving
Eq.~\eqref{eq:lep-selected-logical-path-bad-gadget-probability}.
\end{proof}

\endgroup

\subsection{Correctness of good gadget layers}
\label{subsec:correctness-of-good-gadget-layers}
\begingroup
\tcbset{use color stack,lines before break=4}

We combine protection of the entire input block array with goodness
of every gadget in a layer. The input condition permits correlations
among the logical and gauge registers of all blocks, auxiliary physical
qubits, and the noise environment.
Under these conditions, reversible decoding separates the ideal
logical operation from auxiliary noise. Logical Pauli deviations
remain only on the output blocks of noisy state preparations. We also
prove that the entire output block array is jointly avoiding, so this
input condition propagates along paths of good gadgets.

Use the classical-in simulation and fixed noise model of
Subsection~\ref{subsec:logical-error-setup}. The following definition
specifies the joint input condition independently of the realized
faults.

\begin{definition}[Jointly avoiding form on a block array]
\label{def:dg-jointly-avoiding-form-on-good-blocks}
Let \(\mathsf{blocks}\) be a block array on the physical qubit set
\(Q\), and let \(N\) be the noise environment. Write
\begin{equation}
 \begin{gathered}
 Q_{\mathrm A,\mathsf{blocks}}:=Q\setminus Q_{\mathrm P}(\mathsf{blocks}),\\
 \operatorname{enc}_{\mathsf{blocks}}
 :=\bigotimes_{\operatorname{ctype}_\alpha\in\mathsf{blocks}}\operatorname{enc}_\alpha.
 \end{gathered}
 \label{eq:dg-encoded-block-joint-system-data}
\end{equation}
Write \(Q_{\mathrm{LG},\mathsf{blocks}}:=
Q_{\mathrm L}(\mathsf{blocks})\sqcup Q_{\mathrm G}(\mathsf{blocks})\).
A normalized state \(\rho_{QN}\) is \emph{jointly avoiding on
\(\mathsf{blocks}\)} if it admits a finite decomposition
\begin{equation}
 \rho_{QN}=\sum_{j\in\mathsf{decompIdx}}
    (\allowbreak \mathcal D_j)_{Q\sqcup N}
    \left[(\operatorname{enc}_{\mathsf{blocks}}
         \otimes\operatorname{id}_{Q_{\mathrm{A},\mathsf{blocks}}\sqcup N})(\allowbreak \Upsilon_j)\right],
 \label{eq:dg-jointly-avoiding-good-block-form}
\end{equation}
where \(\allowbreak \mathsf{decompIdx}\) is finite,
\(\allowbreak \Upsilon_j\in\mathcal L(\mathcal H_{\allowbreak Q_{\mathrm{LG},\mathsf{blocks}}}
                         \otimes\mathcal H_{Q_{\mathrm{A},\mathsf{blocks}}\sqcup N})\),
and \(\allowbreak \mathcal D_j:\mathcal L(\mathcal H_{\allowbreak F_{\mathrm P,j}})
\to\mathcal L(\mathcal H_{\allowbreak F_{\mathrm P,j}})\) is a linear map on a support
\(\allowbreak F_{\mathrm P,j}\subseteq Q\) satisfying
\begin{equation}
 \allowbreak F_{\mathrm P,j}\cap Q_{\mathrm P,\alpha}\in\operatorname{Avoid}_{Q_{\mathrm P,\alpha}}(\mathcal B_\alpha)
 \quad\text{for every }\operatorname{ctype}_\alpha\in\mathsf{blocks}.
 \label{eq:dg-jointly-avoiding-good-block-support}
\end{equation}
Its extension \((\allowbreak \mathcal D_j)_{Q\sqcup N}\) acts identically
outside \(\allowbreak F_{\mathrm P,j}\). Neither \(\allowbreak \Upsilon_j\) nor an individual summand
is required to be positive. Denote this class of normalized states
by \(\mathfrak J(\mathsf{blocks})\).
\end{definition}

\begin{proposition}[Arbitrary initial state]
\label{prop:dg-arbitrary-state-empty-good-block-set}

Every normalized state of the full system \(QN\) belongs to
\(\mathfrak J(\varnothing)\).
\end{proposition}

\begin{proof}
For the empty block array, the encoding is \(\operatorname{id}_{\mathbb C}\) and \(Q_{\mathrm{A},\varnothing}=Q\). In
Eq.~\eqref{eq:dg-jointly-avoiding-good-block-form}, take one term,
\(\Upsilon_0=\rho_{QN}\), \(\allowbreak F_{\mathrm P,0}=\varnothing\), and the identity
deviation. The support conditions are vacuous.
\end{proof}

Fix a physical leaf \(\mu\), a global fault support \(F\), and
an internal logical vertex \(u\) on the path to \(\lambda_\mu\).

The layer's logical input and output supports are
\begin{equation}
 Q_{\mathrm L,\theta,u}:=\bigsqcup_{G\in\mathsf{gadgets}_u}Q_{\mathrm L,\theta,G},
 \qquad \theta\in\{\mathrm{in},\mathrm{out}\}.
 \label{eq:dg-active-and-padding-supports}
\end{equation}
Write \(\mathsf{blocks}_{\theta,u}:=\mathsf{blocks}_{\theta}(\mathsf{gadgets}_u)\)
for the corresponding input or output block array. In particular,
\(\mathsf{blocks}_{\mathrm{in},u}=\mathsf{blocks}_u\) and
\(Q_{\mathrm L,\mathrm{in},u}=Q_{\mathrm L}(\mathsf{blocks}_u)\).

Only noisy preparations can contribute logical noise to a good layer.
Their joint output support is
\begin{equation}
 \allowbreak Q^{\mathrm{nprep}}_{\mathrm L,\mathrm{out},u}
 :=\bigsqcup_{G\in\mathsf{gadgets}^{\mathrm{nprep}}_u}
                              Q_{\mathrm L,\mathrm{out},G}
 \subseteq Q_{\mathrm L,\mathrm{out},u}.
 \label{eq:dg-logical-kind-supports}
\end{equation}

For each gadget \(G\) and \(\theta\in\{\mathrm{in},\mathrm{out}\}\),
use the extended boundary decoding
\(\operatorname{rdec}_{\theta,G}^{\mathrm{ext}}\) of
Subsection~\ref{subsec:decoupling-of-gadget-errors}. Its auxiliary
space is
\(\mathcal H_{Q_{\mathrm{GSA},\theta,G}}\), where \(Q_{\mathrm{A},\theta,G}:=Q_{\mathfrak C_G}\setminus Q_{\mathrm P,\theta,G}\).
Here \(Q_{\mathrm{GSA},\theta,G}\) is the disjoint union of
\(Q_{\mathrm G,\theta,G}\), \(Q_{\mathrm S,\theta,G}\), and \(Q_{\mathrm A,\theta,G}\),
and \(Q_{\mathrm{GA},\theta,G}:=Q_{\mathrm G,\theta,G}\sqcup Q_{\mathrm A,\theta,G}\).
Let \(Q_{\mathrm{pad},u}:=Q\setminus\bigsqcup_G Q_{\mathfrak C_G}\)
be the physical padding support. It is disjoint from all input and
output code blocks, and hence belongs entirely to the auxiliary
system. Define
\begin{align}&\begin{gathered}
 Q_{\mathrm G,\theta,u}:=\bigsqcup_{G\in\mathsf{gadgets}_u}Q_{\mathrm G,\theta,G},\\
 Q_{\mathrm S,\theta,u}:=\bigsqcup_{G\in\mathsf{gadgets}_u}Q_{\mathrm S,\theta,G},\\
 Q_{\mathrm A,\theta,u}:=\left(\bigsqcup_{G\in\mathsf{gadgets}_u}Q_{\mathrm A,\theta,G}\right)
 \sqcup Q_{\mathrm{pad},u}.
 \end{gathered}
 \label{eq:dg-effective-environment}\\
 \allowbreak \operatorname{rdec}_{\theta,u}^{\mathrm{ext}}
   &:=\left(\bigotimes_{G\in\mathsf{gadgets}_u}
                    \operatorname{rdec}_{\theta,G}^{\mathrm{ext}}\right)
          \otimes\operatorname{id}_{Q_{\mathrm{pad},u}\sqcup N}.
 \label{eq:dg-layer-decoding}
\end{align}
Write \(Q_{\mathrm{GSA},\theta,u}:=Q_{\mathrm G,\theta,u}
 \sqcup Q_{\mathrm S,\theta,u}\sqcup Q_{\mathrm A,\theta,u}\)
and \(Q_{\mathrm{LGSA},\theta,u}:=Q_{\mathrm L,\theta,u}\sqcup Q_{\mathrm{GSA},\theta,u}\).
After regrouping tensor factors, these maps are isomorphisms
\begin{equation*}
 \operatorname{rdec}_{\theta,u}^{\mathrm{ext}}:
 \mathcal L(\mathcal H_Q\otimes\mathcal H_N)
 \longrightarrow \mathcal L(\mathcal H_{Q_{\mathrm{LGSA},\theta,u}}\otimes\mathcal H_N).
\end{equation*}
The auxiliary spaces need not have the same dimension.

For the layer outcome \(\boldsymbol b=(b_G)_{G\in\mathsf{gadgets}_u}\),
the ideal logical branch map is
\begin{equation}
 \allowbreak \mathcal M_{C^{\mathrm L}_u,\boldsymbol b}
 =\bigotimes_{G\in\mathsf{gadgets}_u}\mathcal M_{\mathtt M_G,b_G}:
 \mathcal L(\mathcal H_{Q_{\mathrm L,\mathrm{in},u}})\longrightarrow
 \mathcal L(\mathcal H_{Q_{\mathrm L,\mathrm{out},u}}).
 \label{eq:dg-ideal-logical-layer}
\end{equation}
This is the logical vertex map; every retained logical block belongs
to an explicit gadget interface. Use the Pauli superoperators
\(\mathbb S(Q_{\mathrm L,\mathrm{out},u})\) of Definition~\ref{def:pauli-superoperator},
with action \(X\mapsto\sigma X\tau\) and support
\(\operatorname{supp}(\sigma)\cup\operatorname{supp}(\tau)\).
For an empty index set, the tensor product of Hilbert spaces is
\(\mathbb C\), and the tensor product of maps is the identity on
\(\mathcal L(\mathbb C)\cong\mathbb C\).

\begin{theorem}[Correctness and closure of good gadget layers]
\label{the:dg-correctness-and-closure}
Under the setup above, fix \(F\), \(\mu\), and \(u\).
Assume every ideal physical instrument component in the simulation
is nonzero and every \((u,\ell)\), \(\ell\in L^{\mathrm L}_u\), is good
on \(p_\mu\). There are a finite index set \(\allowbreak \mathsf{pauliIdx}\),
Pauli superoperators \(\allowbreak \mathcal S^{\mathrm L}_{\zeta}\in\mathbb S(Q_{\mathrm L,\mathrm{out},u})\),
and linear maps
\begin{equation}\begin{aligned}
 \mathcal K_\zeta &:\mathcal L(\mathcal H_{Q_{\mathrm{GSA},\mathrm{in},u}}\mathbin{\otimes}\allowbreak\mathcal H_N)
                   \\&\longrightarrow\mathcal L(\mathcal H_{Q_{\mathrm{GSA},\mathrm{out},u}}\mathbin{\otimes}\allowbreak\mathcal H_N),
 \qquad\zeta\in\allowbreak \mathsf{pauliIdx},
 \end{aligned}\label{eq:dg-environment-map-type}
\end{equation}
chosen independently of the input state, such that for every
\(\rho^{\mathrm{in}}_{u,QN}\in\mathfrak J(\mathsf{blocks}_u)\),
\begin{align}
 \widehat\rho^{\mathrm{in}}_u
   &:=\allowbreak \operatorname{rdec}_{\mathrm{in},u}^{\mathrm{ext}}(\rho^{\mathrm{in}}_{u,QN}),
 \label{eq:dg-decoded-input}\\
 \widehat\rho^{\mathrm{out}}_{\mu,u\mid F}
   &:=\allowbreak \operatorname{rdec}_{\mathrm{out},u}^{\mathrm{ext}}
          [\mathcal P_{p_{\mu,u}\mid F}(\rho^{\mathrm{in}}_{u,QN})]
 \label{eq:dg-decoded-output}
\end{align}
satisfy
\begin{equation}
 \widehat\rho^{\mathrm{out}}_{\mu,u\mid F}
  =\sum_{\zeta\in\allowbreak \mathsf{pauliIdx}}
   \left[(\allowbreak \mathcal S^{\mathrm L}_{\zeta}\circ\allowbreak \mathcal M_{C^{\mathrm L}_u,\boldsymbol b})
           \otimes\mathcal K_\zeta\right](\widehat\rho^{\mathrm{in}}_u),
 \label{eq:dg-logical-pauli-expansion}
\end{equation}
with
\begin{equation}
 \operatorname{supp}(\allowbreak \mathcal S^{\mathrm L}_{\zeta})
       \subseteq \allowbreak Q^{\mathrm{nprep}}_{\mathrm L,\mathrm{out},u}.
 \label{eq:dg-post-pauli-support}
\end{equation}
For each noisy preparation \(G=\gamma_u(\ell)\) and \(i\in I_G\),
\begin{equation}
 \begin{split}
 &(u,\ell)\text{ is \(i\)-good on }p_\mu\\
 &\quad\Longrightarrow\quad
 \operatorname{supp}(\allowbreak \mathcal S^{\mathrm L}_{\zeta})\cap Q_{\mathrm L,\mathrm{out},G}
       \in\operatorname{Avoid}_{Q_{\mathrm L,\mathrm{out},G}}
                              (\mathcal B^{\mathrm L}_{\mathfrak C_G,i})
       \quad\text{for every }\zeta\in\allowbreak \mathsf{pauliIdx}.
 \end{split}
 \label{eq:dg-indexed-logical-support}
\end{equation}
All applicable supplementary support restrictions hold in the same expansion.
The maps \(\allowbreak \mathcal S^{\mathrm L}_{\zeta}\) and \(\mathcal K_\zeta\) may
depend on the fixed gadget layer at \(u\), the physical leaf \(\mu\),
the global fault support \(F\), the noise strategy specified in
Eq.~\eqref{eq:setup-fixed-adversarial-strategy}, and the chosen
boundary maps. Individual summands need not be positive or
trace preserving.

If \(q:=\operatorname{Tr}[\mathcal P_{p_{\mu,u}\mid F}
                           (\rho^{\mathrm{in}}_{u,QN})]>0\), then
\begin{equation}
 \rho^{\mathrm{out}}_{\mu,u\mid F}
   :=q^{-1}\mathcal P_{p_{\mu,u}\mid F}(\rho^{\mathrm{in}}_{u,QN})
       \in\mathfrak J(\mathsf{blocks}_{\mathrm{out},u}).
 \label{eq:dg-gadget-layer-output-invariant}
\end{equation}
\end{theorem}

We apply Lemmas~\ref{lem:decoupling-of-gate-gadget-errors}
and~\ref{lem:decoupling-of-noisy-state-preparation-gadget-errors}
to fixed physical Pauli histories, then combine the resulting auxiliary
maps and expansion coefficients with the padding and environment maps.

\begin{proof}
We expand correlated good inputs as sums of tensor products of good
gadget inputs, apply the uniform local factorizations, and expand only
the logical noise maps of noisy preparations. The final step uses
the gadget definitions to prove physical output avoidance.

\emph{Local inputs and physical histories.} Choose a decomposition in
Eq.~\eqref{eq:dg-jointly-avoiding-good-block-form}.
Expand each \(\allowbreak \Upsilon_j\) in tensor bases across the gadgets' logical
input registers, their joint gauge and auxiliary physical inputs,
and padding,
with operator coefficients on \(N\). Expand \(\allowbreak \mathcal D_j\)
in tensor bases of linear maps on \(\allowbreak F_{\mathrm P,j}\cap Q_{\mathfrak C_G}\) and
\(\allowbreak F_{\mathrm P,j}\cap Q_{\mathrm{pad},u}\).
They give
\begin{equation}
 \rho^{\mathrm{in}}_{u,QN}
   =\sum_\eta\left(\bigotimes_{G\in\mathsf{gadgets}_u}
                          \sigma^{\mathrm{in}}_{G,\eta}\right)
             \otimes\sigma^{\mathrm{in}}_{\mathrm{pad},\eta}
             \otimes\sigma_{N,\eta}.
 \label{eq:dg-proof-simultaneous-input-tensor-expansion}
\end{equation}
Every gadget factor has a good-input witness
\begin{equation}
 (\operatorname{enc}_{\mathrm{in},G}\otimes
    \operatorname{id}_{Q_{\mathrm A,\mathrm{in},G}})
       (X_{G,\eta}\otimes\Psi_{\mathrm{GA},G,\eta}^{\mathrm{in}})
       \preceq_{\mathcal B_{\mathrm{in},G}}^{Q_{\mathfrak C_G}}
                         \sigma^{\mathrm{in}}_{G,\eta},
 \label{eq:dg-proof-local-gadget-input-is-good}
\end{equation}
where \(X_{G,\eta}\in\mathcal L(\mathcal H_{Q_{\mathrm L,\mathrm{in},G}})\)
and \(\Psi_{\mathrm{GA},G,\eta}^{\mathrm{in}}\in\mathcal L(\mathcal H_{Q_{\mathrm{GA},\mathrm{in},G}})\).
Indeed, each local deviation is supported in \(\allowbreak F_{\mathrm P,j}\cap Q_{\mathfrak C_G}\),
whose intersection with every input block avoids that block's family.
The product-code family is the union of the embedded block families,
so this is precisely its input-avoidance condition. For an empty input block array the
avoidance condition is vacuous. Padding factors may be arbitrary.
No separability of the actual input state is assumed.

For this proof, define the finite index set
\begin{equation}
 \mathsf{histIdx}
 :=\mathbb S_F(p_{\mu,u})\times\mathbb S_F(p_{\mu,u}),
 \label{eq:dg-physical-history-index-set}
\end{equation}
where \(\mathbb S_F(p_{\mu,u})\) is the set of supported
Pauli-fault histories in Eq.~\eqref{eq:supported-pauli-fault-histories}.
Lemma~\ref{lem:conditioned-noisy-path-map-pauli-fault-expansion}
then gives the expansion
\begin{equation}
 \mathcal P_{p_{\mu,u}\mid F}
   =\sum_{\xi\in\allowbreak \mathsf{histIdx}}
      \left[\left(\bigotimes_{G\in\mathsf{gadgets}_u}\mathcal P_{G,\xi}\right)
                   \otimes\mathcal P_{\mathrm{pad},\xi}\right]
                   \otimes\mathcal K^N_\xi.
 \label{eq:dg-layer-physical-pauli-expansion}
\end{equation}
Here \(\xi\) specifies a pair of supported physical Pauli-fault
histories, \(\mathcal P_{G,\xi}\) is its restriction to \(G\),
\(\mathcal P_{\mathrm{pad},\xi}\) is its padding restriction,
and \(\mathcal K^N_\xi:\mathcal L(\mathcal H_N)
\to\mathcal L(\mathcal H_N)\) is the environment coefficient.
The product form of the ideal physical layer permits these
restrictions even when the noise couples different components.
The restrictions on \(G\) are supported on \(f_{\mu,u,G}\).

\emph{Local decoupling and logical Pauli expansion.} For a fault-tolerant entry, Lemma~\ref{lem:decoupling-of-gate-gadget-errors}
gives, on the span of its good inputs,
\begin{equation}
 \operatorname{rdec}_{\mathrm{out},G}^{\mathrm{ext}}
 \circ\mathcal P_{G,\xi}\circ\operatorname{renc}_{\mathrm{in},G}^{\mathrm{ext}}
   =\mathcal M_{\mathtt M_G,b_G}\otimes\mathcal N^{\mathrm{GSA}}_{G,\xi}.
 \label{eq:dg-local-fault-tolerant-factorization}
\end{equation}
For a noisy preparation, Lemma~\ref{lem:decoupling-of-noisy-state-preparation-gadget-errors}
gives on its entire input space
\begin{equation}
 \operatorname{rdec}_{\mathrm{out},G}^{\mathrm{ext}}
 \circ\mathcal P_{G,\xi}\circ\operatorname{renc}_{\mathrm{in},G}^{\mathrm{ext}}
  =(\mathcal N^{\mathrm L}_{G,\xi}\circ\mathcal M_{\mathtt M_G,*})
                            \otimes\mathcal N^{\mathrm{GSA}}_{G,\xi}.
 \label{eq:dg-local-noisy-preparation-factorization}
\end{equation}
All auxiliary maps take
\(\mathcal L(\mathcal H_{Q_{\mathrm{GSA},\mathrm{in},G}})\) to
\(\mathcal L(\mathcal H_{Q_{\mathrm{GSA},\mathrm{out},G}})\) and are independent
of the input operator. For a noisy preparation choose the same
logical noise map for all applicable indices and set
\(\allowbreak F^{\mathrm L}_{G,\xi}:=\operatorname{supp}(\mathcal N^{\mathrm L}_{G,\xi})\).
Then
\begin{equation}
 \allowbreak F^{\mathrm L}_{G,\xi}\in\operatorname{Avoid}_{Q_{\mathrm L,\mathrm{out},G}}
                    (\mathcal B^{\mathrm L}_{\mathfrak C_G,i})
 \quad\text{whenever }(u,\ell)\text{ is \(i\)-good and }G=\gamma_u(\ell).
 \label{eq:dg-local-logical-support-choice}
\end{equation}

The phase-free Pauli maps \(X\mapsto\sigma X\tau\) form a
basis of linear maps on an operator space: their vectorized matrices
are the basis \(\tau^{\mathsf T}\otimes\sigma\).
Expand the factor of \(\mathcal N^{\mathrm L}_{G,\xi}\) on \(\allowbreak F^{\mathrm L}_{G,\xi}\)
and leave the identity on the other logical qubits unchanged. Thus
\begin{equation}
 \mathcal N^{\mathrm L}_{G,\xi}
   =\sum_{\substack{\mathcal S\in\mathbb S(Q_{\mathrm L,\mathrm{out},G})\\
                    \operatorname{supp}(\mathcal S)\subseteq \allowbreak F^{\mathrm L}_{G,\xi}}}
                          c_{G,\xi,\mathcal S}\mathcal S,
 \qquad c_{G,\xi,\mathcal S}\in\mathbb C.
 \label{eq:dg-noisy-logical-pauli-expansion}
\end{equation}
For a fault-tolerant gadget use only
\(\mathcal S_G=\operatorname{id}_{Q_{\mathrm L,\mathrm{out},G}}\)
with coefficient \(c_{G,\xi,\mathcal S_G}=1\).
Let \(\zeta\) collect \(\xi\) and the Pauli indices of all noisy
preparations, and let \(\allowbreak \mathsf{pauliIdx}\) be the finite set of these
indices. Define
\begin{align}
 \allowbreak \mathcal S^{\mathrm L}_{\zeta}
   &:=\bigotimes_{G\in\mathsf{gadgets}_u}\mathcal S_G,
 \label{eq:dg-global-pauli-factors}\\
 \mathcal K_\zeta
   &:=\left(\bigotimes_{G\in\mathsf{gadgets}_u}
             c_{G,\xi,\mathcal S_G}\mathcal N^{\mathrm{GSA}}_{G,\xi}\right)
                   \otimes\mathcal P_{\mathrm{pad},\xi}
                   \otimes\mathcal K^N_\xi.
 \label{eq:dg-global-environment-coefficient}
\end{align}
Apply the local identities to
Eq.~\eqref{eq:dg-proof-simultaneous-input-tensor-expansion},
then sum over \(\eta\) and \(\xi\). This proves
Eq.~\eqref{eq:dg-logical-pauli-expansion}. All local maps were
chosen before the input, so the resulting expansion is uniform on
\(\mathfrak J(\mathsf{blocks}_u)\).
Its Pauli support is contained in the noisy preparations' output
supports. On each such support it is a subset of \(\allowbreak F^{\mathrm L}_{G,\xi}\).
Avoidance is inherited by subsets, so
Eq.~\eqref{eq:dg-local-logical-support-choice} proves all supplementary support restrictions in the same expansion.

\emph{Physical output avoidance.} Fix a pair \(\tau=(\eta,\xi)\) from the input and physical-history
expansions. Every gadget \(G\) is good on the realized path, and its
input factor satisfies Eq.~\eqref{eq:dg-proof-local-gadget-input-is-good}.
For a fault-tolerant entry, apply
Eq.~\eqref{eq:fault-tolerant-gate-gadget-simulation}; for a noisy
preparation, apply Eq.~\eqref{eq:noisy-state-preparation-protected-output}
with the logical noise map chosen above. By the definition of an
avoiding deviation, these conditions provide a linear map
\(\mathcal D^{\mathrm{out}}_{G,\tau}\) supported on a set
\(\allowbreak F^{\mathrm{out}}_{\mathrm P,G,\tau}\subseteq Q_{\mathfrak C_G}\), and an operator
\(\Psi_{\mathrm{GA},G,\tau}^{\mathrm{out}}\in\mathcal L(\mathcal H_{Q_{\mathrm{GA},\mathrm{out},G}})\),
such that
\begin{equation}
 \mathcal P_{G,\xi}(\sigma^{\mathrm{in}}_{G,\eta})
   =(\mathcal D^{\mathrm{out}}_{G,\tau})_{Q_{\mathfrak C_G}}
     \bigl[(\operatorname{enc}_{\mathrm{out},G}\otimes\operatorname{id}_{Q_{\mathrm A,\mathrm{out},G}})
          (\Phi_{\mathrm L,G,\tau}^{\mathrm{out}}\otimes\Psi_{\mathrm{GA},G,\tau}^{\mathrm{out}})\bigr].
 \label{eq:dg-output-invariance-unified-local-output}
\end{equation}
\par\noindent The logical factor is
\(\Phi^{\mathrm{out}}_{\mathrm L,G,\tau}=\mathcal M_{\mathtt M_G,b_G}(X_{G,\eta})\)
for a fault-tolerant entry and
\(\Phi^{\mathrm{out}}_{\mathrm L,G,\tau}=\mathcal N^{\mathrm L}_{G,\xi}(\rho_{\mathrm L,G})\)
for a noisy preparation.
The output code-type family is the union of its embedded block
families. The local output-avoidance condition therefore gives
\begin{equation*}
 \allowbreak F^{\mathrm{out}}_{\mathrm P,G,\tau}\cap Q_{\mathrm P,\alpha}
   \in\operatorname{Avoid}_{Q_{\mathrm P,\alpha}}(\mathcal B_\alpha)
 \qquad\text{for every }\operatorname{ctype}_\alpha
                  \in\mathsf{blocks}_{\mathrm{out}}(G).
\end{equation*}

Take
\begin{equation}
 \allowbreak F^{\mathrm{out}}_{\mathrm P,\tau}
 :=\bigsqcup_{G\in\mathsf{gadgets}_u}\allowbreak F^{\mathrm{out}}_{\mathrm P,G,\tau},
 \qquad
 \mathcal D^{\mathrm{out}}_\tau
 :=\bigotimes_{G\in\mathsf{gadgets}_u}\mathcal D^{\mathrm{out}}_{G,\tau}.
 \label{eq:dg-combined-encoded-output-deviation}
\end{equation}
Every output block \(\operatorname{ctype}_\alpha\in\mathsf{blocks}_{\mathrm{out},u}\)
belongs to one gadget \(G\). Since the physical gadget supports are
disjoint and \(Q_{\mathrm P,\alpha}\subseteq Q_{\mathfrak C_G}\),
\begin{equation*}
 \allowbreak F^{\mathrm{out}}_{\mathrm P,\tau}\cap Q_{\mathrm P,\alpha}
  =\allowbreak F^{\mathrm{out}}_{\mathrm P,G,\tau}\cap Q_{\mathrm P,\alpha}
  \in\operatorname{Avoid}_{Q_{\mathrm P,\alpha}}(\mathcal B_\alpha).
\end{equation*}
Thus \(\mathcal D^{\mathrm{out}}_\tau\) has an avoiding support
on every output block simultaneously. It acts as the identity on
padding and the noise environment when extended to \(Q\sqcup N\).

The auxiliary physical output register is
\begin{equation*}
 Q_{\mathrm{A},\mathsf{blocks}_{\mathrm{out},u}}
  =\left(\bigsqcup_{G\in\mathsf{gadgets}_u}Q_{\mathrm{A},\mathrm{out},G}\right)
       \sqcup Q_{\mathrm{pad},u}.
\end{equation*}
With the logical and gauge factors grouped on the input of the
output encoder, define
\begin{equation*}
 \Upsilon_\tau^{\mathrm{out}}
 :=\biggl[\bigotimes_{G\in\mathsf{gadgets}_u}
             (\Phi_{\mathrm L,G,\tau}^{\mathrm{out}}\otimes\Psi_{\mathrm{GA},G,\tau}^{\mathrm{out}})\biggr]
     \otimes\mathcal P_{\mathrm{pad},\xi}(\sigma^{\mathrm{in}}_{\mathrm{pad},\eta})
     \otimes\mathcal K^N_\xi(\sigma_{N,\eta}).
\end{equation*}
This operator acts on
\(\mathcal H_{\allowbreak Q_{\mathrm{LG},\mathsf{blocks}_{\mathrm{out},u}}}\otimes
  \mathcal H_{Q_{\mathrm{A},\mathsf{blocks}_{\mathrm{out},u}}}\otimes\mathcal H_N\).
Also, \(\operatorname{enc}_{\mathsf{blocks}_{\mathrm{out},u}}\) is the tensor
product of the gadgets' output encoders. Substituting the local
output identities into the finite input expansion
\eqref{eq:dg-proof-simultaneous-input-tensor-expansion} and physical-map
expansion \eqref{eq:dg-layer-physical-pauli-expansion} therefore gives
\begin{equation}
 \mathcal P_{p_{\mu,u}\mid F}(\rho^{\mathrm{in}}_{u,QN})
  =\sum_\tau(\mathcal D^{\mathrm{out}}_\tau)_{Q\sqcup N}
     [(\operatorname{enc}_{\mathsf{blocks}_{\mathrm{out},u}}
       \otimes\operatorname{id}_{Q_{\mathrm{A},\mathsf{blocks}_{\mathrm{out},u}}\sqcup N})
                                      (\Upsilon_\tau^{\mathrm{out}})].
 \label{eq:dg-physical-output-sum-of-jointly-avoiding-terms}
\end{equation}
The input is a normalized state and the full physical conditioned
map is completely positive, so the sum in
Eq.~\eqref{eq:dg-physical-output-sum-of-jointly-avoiding-terms} is positive.
When its trace \(q\) is positive, divide each
\(\Upsilon_\tau^{\mathrm{out}}\) by \(q\). The resulting sum is
normalized, and its deviation supports still satisfy the avoiding
condition for every output block. It is therefore a decomposition of
the form required by
Definition~\ref{def:dg-jointly-avoiding-form-on-good-blocks}, proving
Eq.~\eqref{eq:dg-gadget-layer-output-invariant}.
\end{proof}

At the root of a classical-in circuit the block array is empty,
so Proposition~\ref{prop:dg-arbitrary-state-empty-good-block-set}
provides the input condition for any normalized physical initial
state. Applying the closure statement successively along a history
on which every preceding gadget is good gives
\(\mathfrak J(\mathsf{blocks}_u)\) at the next layer of positive
weight. Indexed avoidance is unnecessary for this physical closure;
it constrains the logical noise on the protected outputs of noisy
preparations.

\endgroup

\subsection{Correctness of logical-outcome distributions}
\label{subsec:correctness-of-logical-outcome-distributions}

We compare the outcome distribution of an entire gadget layer with
its ideal logical instrument on the actual decoded input. The input
must be jointly avoiding on all blocks. Linear independence of the
ideal effects then converts the uniform probability of a bad gadget
into a total-variation bound, even when physical records depend on
gauge, syndrome, auxiliary physical, and environment operators.

Fix an internal logical vertex \(u\in V^{\mathrm L}_{\mathrm{int}}\) and
a positive-probability history \(\mathsf{Hist}(a,f_a)\) entering
a copy of its gadget layer. By
Lemma~\ref{lem:lep-fault-bound-conditioned-on-realized-history},
 with \(c\) trivial, the prefix map depends on \(F\) only through \(f_a\).
Write
\begin{equation}
 \mathcal P_{a\mid f_a}:=\mathcal P_{a\mid F}
 \quad\text{for any }F\text{ with }F\cap\operatorname{BL}_a=f_a.
 \label{eq:logical-outcome-history-determined-path-map}
\end{equation}
The actual normalized input is
\begin{equation}
 \rho^{\mathrm{in}}_{u,QN}
 :=\frac{\mathcal P_{a\mid f_a}(\allowbreak \Omega_0)}
             {\operatorname{Tr}[\mathcal P_{a\mid f_a}(\allowbreak \Omega_0)]}.
 \label{eq:logical-outcome-history-conditioned-layer-input}
\end{equation}
We require
\begin{equation}
 \rho^{\mathrm{in}}_{u,QN}\in\mathfrak J(\mathsf{blocks}_u).
 \label{eq:logical-outcome-admissible-physical-input-state}
\end{equation}
For a classical-in circuit, this condition follows from
Theorem~\ref{the:dg-correctness-and-closure} whenever all preceding
gadgets on the incoming history are good.

Use the full-layer effects \(E_{u,\boldsymbol b}\) and outcome
set \(B_u\) from Subsection~\ref{subsec:logical-error-setup}.
Their linear independence gives Hermitian trace-dual operators
\(H_{u,\boldsymbol b}\in\mathcal L(\mathcal H_{Q_{\mathrm L,\mathrm{in},u}})\).
Fix a choice satisfying
\begin{align}
 \operatorname{Tr}(H_{u,\boldsymbol b}E_{u,\boldsymbol b'})
       &=\delta_{\boldsymbol b,\boldsymbol b'},
 \label{eq:selected-gadget-joint-effective-operator-duals}\\
 \allowbreak c_{\mathrm{dual},u}&:=\max_{\boldsymbol b\in B_u}\|H_{u,\boldsymbol b}\|_1.
 \label{eq:selected-gadget-effect-stability-constant}
\end{align}
The actual decoded input is
\begin{equation}
 \widehat\rho^{\mathrm{in}}_u
 :=\allowbreak \operatorname{rdec}_{\mathrm{in},u}^{\mathrm{ext}}(\rho^{\mathrm{in}}_{u,QN})
 \in\mathsf D(\mathcal H_{Q_{\mathrm L,\mathrm{in},u}}\otimes\mathcal H_{Q_{\mathrm{GSA},\mathrm{in},u}}\mathbin{\otimes}\allowbreak\mathcal H_N).
 \label{eq:logical-outcome-decoded-input-state}
\end{equation}
Here \(\allowbreak \operatorname{rdec}_{\mathrm{in},u}^{\mathrm{ext}}\) and
\(\mathcal H_{Q_{\mathrm{GSA},\mathrm{in},u}}\mathbin{\otimes}\allowbreak\mathcal H_N\) are the boundary decoder and
auxiliary space in Eqs.~\eqref{eq:dg-layer-decoding} and
\eqref{eq:dg-effective-environment}. Define the ideal and actual
distributions on \(B_u\) by
\begin{align}
 p^{\mathrm{ideal}}_{u,\boldsymbol b}
   &:=\operatorname{Tr}[(E_{u,\boldsymbol b}\otimes
                \mathbb I_{\mathcal H_{Q_{\mathrm{GSA},\mathrm{in},u}}\mathbin{\otimes}\allowbreak\mathcal H_N})
                                     \widehat\rho^{\mathrm{in}}_u],
 \label{eq:selected-gadget-ideal-outcome-distribution}\\
 \widetilde p_{u,\boldsymbol b\mid a,f_a}
   &:=\Pr[(\omega_G(\mu_G))_{G\in\mathsf{gadgets}_u}
              =\boldsymbol b\mid\mathsf{Hist}(a,f_a)].
 \label{eq:selected-gadget-actual-outcome-distribution}
\end{align}
The second probability uses the joint law in
Eq.~\eqref{eq:setup-global-joint-distribution}. For distributions
\(p,q\) on \(B_u\), write
\begin{equation}
 d_{\mathrm{TV}}(p,q):=\frac12\sum_{\boldsymbol b\in B_u}
                                  |p_{\boldsymbol b}-q_{\boldsymbol b}|.
 \label{eq:logical-outcome-total-variation-distance}
\end{equation}

Each actual outcome probability is the sum of its good and bad
contributions. The bad-gadget bound controls the total bad
contribution, but we must also compare each good contribution with
its ideal probability. On jointly avoiding inputs, the logical
dependence of a good contribution is given by the ideal effect; its
remaining coefficient acts on the auxiliary input. Normalization of
the full layer instrument relates these coefficients to the bad
contributions. The trace-dual operator \(H_{u,\boldsymbol b}\) has
trace pairing one with \(E_{u,\boldsymbol b}\) and zero with the
other ideal effects, so it isolates that outcome's coefficient and
yields the required probability bound.

\begin{theorem}[Correctness of the logical-outcome distribution]
\label{thm:correctness-of-logical-outcome-distribution}
Under the standing circuit and noise assumptions of
Subsection~\ref{subsec:logical-error-setup}, assume every ideal
physical instrument component is nonzero. Fix an internal logical
vertex \(u\) and a positive-probability incoming history
\(\mathsf{Hist}(a,f_a)\) whose input satisfies
Eq.~\eqref{eq:logical-outcome-admissible-physical-input-state}.
For every \(G\in\mathsf{gadgets}_u\), assume its ideal effects
are linearly independent and the hypotheses of
Theorem~\ref{thm:lep-conditional-probability-of-bad-gadget}
hold with bound \(\epsilon_G\). Set
\begin{equation}
 \epsilon_u:=\sum_{G\in\mathsf{gadgets}_u}\epsilon_G.
 \label{eq:selected-gadget-total-error-bound}
\end{equation}
Then
\begin{equation}
 d_{\mathrm{TV}}(\widetilde p_{u,\bullet\mid a,f_a},
                       p^{\mathrm{ideal}}_{u,\bullet})
       \leq\frac{\allowbreak c_{\mathrm{dual},u}+1}{2}\epsilon_u.
 \label{eq:logical-outcome-distribution-error-bound}
\end{equation}
\end{theorem}

\begin{proof}
We split the conditioned instrument into good and bad realizations,
bound the bad part uniformly over test inputs, and factor each good
outcome's logical dependence on jointly avoiding inputs. Duality
and normalization then bound the difference of the distributions.

\emph{Conditioned layer instrument.} Causality of the prefix map gives the conditional fault law
\begin{equation}
 \mathsf w_{a,f_a}(F)
 :=\Pr[F\mid\mathsf{Hist}(a,f_a)]
 =\frac{\mathsf w(F)\mathbf1[F\cap\operatorname{BL}_a=f_a]}
        {\displaystyle\sum_{F'}\mathsf w(F')\mathbf1[F'\cap\operatorname{BL}_a=f_a]}.
 \label{eq:logical-outcome-conditional-fault-law}
\end{equation}
The common probability of the prefix \(a\) cancels between numerator
and denominator. Let \(\eta\) range over the physical leaves of
the encountered layer copy, let \(p_{u,\eta}\) be its complete
path, and write
\(\boldsymbol b(\eta):=(\omega_G(\eta_G))_{G\in\mathsf{gadgets}_u}\).
For each compatible support \(F\) define
\begin{equation}
 \mathcal I_{F,\eta\mid a,f_a}
 :=\mathsf w_{a,f_a}(F)\,
       \allowbreak \operatorname{rdec}_{\mathrm{out},u}^{\mathrm{ext}}\circ\mathcal P_{p_{u,\eta}\mid F}
                                  \circ\allowbreak \bigl(\operatorname{rdec}_{\mathrm{in},u}^{\mathrm{ext}}\bigr)^{-1}.
 \label{eq:selected-gadget-fault-leaf-instrument}
\end{equation}
These maps act between the decoded input and output operator spaces
associated with \(\allowbreak \operatorname{rdec}_{\mathrm{in},u}^{\mathrm{ext}}\) and
\(\allowbreak \operatorname{rdec}_{\mathrm{out},u}^{\mathrm{ext}}\).
They are completely positive and their sum over \(F,\eta\) is
trace preserving. Their traces on \(\widehat\rho^{\mathrm{in}}_u\)
are the conditional probabilities of \(F\) and the layer leaf.
Summing all subsequent physical continuations is trace preserving
for each \(F\), so this layer instrument gives the probabilities
in Eq.~\eqref{eq:selected-gadget-actual-outcome-distribution}.

A pair \((F,\eta)\) is called bad if some logical location
\((u,\ell)\), \(\ell\in L_u^{\mathrm L}\), is bad on the realized layer
path. Let \(\mathsf{Bad}_u\) denote these pairs.
\label{eq:selected-gadget-bad-event}
For each \(\boldsymbol b\in B_u\), define input effects
\begin{align}
 \widetilde E^{\mathrm{good}}_{u,\boldsymbol b}
   &:=\sum_{\substack{(F,\eta)\notin\mathsf{Bad}_u\\
                       \boldsymbol b(\eta)=\boldsymbol b}}
       \mathcal I_{F,\eta\mid a,f_a}^{\dagger}
                       (\mathbb I_{\mathcal H_{Q_{\mathrm L,\mathrm{out},u}}\otimes\mathcal H_{Q_{\mathrm{GSA},\mathrm{out},u}}\mathbin{\otimes}\allowbreak\mathcal H_N}),
 \label{eq:selected-gadget-good-effect-definition}\\
 \allowbreak \widetilde E^{\mathrm{bad}}_{u,\boldsymbol b}
   &:=\sum_{\substack{(F,\eta)\in\mathsf{Bad}_u\\
                       \boldsymbol b(\eta)=\boldsymbol b}}
       \mathcal I_{F,\eta\mid a,f_a}^{\dagger}
                       (\mathbb I_{\mathcal H_{Q_{\mathrm L,\mathrm{out},u}}\otimes\mathcal H_{Q_{\mathrm{GSA},\mathrm{out},u}}\mathbin{\otimes}\allowbreak\mathcal H_N}),
 \label{eq:selected-gadget-bad-effect-definition}\\
 \allowbreak \widetilde E^{\mathrm{bad}}_{u}&:=\sum_{\boldsymbol b\in B_u}\allowbreak \widetilde E^{\mathrm{bad}}_{u,\boldsymbol b}.
 \label{eq:selected-gadget-total-bad-effect}
\end{align}
All these effects are positive. Their dependence on \(a,f_a\) is
suppressed, and normalization gives
\begin{equation}
 \sum_{\boldsymbol b\in B_u}\widetilde E^{\mathrm{good}}_{u,\boldsymbol b}
       +\allowbreak \widetilde E^{\mathrm{bad}}_{u}
   =\mathbb I_{Q_{\mathrm L,\mathrm{in},u}}\otimes\mathbb I_{\mathcal H_{Q_{\mathrm{GSA},\mathrm{in},u}}\mathbin{\otimes}\allowbreak\mathcal H_N}.
 \label{eq:selected-gadget-actual-effect-normalization}
\end{equation}

\emph{Uniform bound on the bad effect.} The union bound and
Theorem~\ref{thm:lep-conditional-probability-of-bad-gadget}
give
\(\operatorname{Tr}(\allowbreak \widetilde E^{\mathrm{bad}}_{u}\widehat\rho^{\mathrm{in}}_u)\leq\epsilon_u\).
To obtain an operator bound, fix an arbitrary decoded test state
\begin{equation*}
 \tau\in\mathsf D(\mathcal H_{Q_{\mathrm L,\mathrm{in},u}}
                         \otimes\mathcal H_{Q_{\mathrm{GSA},\mathrm{in},u}}\mathbin{\otimes}\allowbreak\mathcal H_N).
\end{equation*}
Here \(\tau\) is a positive operator of trace one on the logical
input and its auxiliary system. It may correlate these systems and
need not come from a jointly avoiding physical state. We use it to
test \(\allowbreak \widetilde E^{\mathrm{bad}}_{u}\) on the entire decoded input space, rather than only on
the actual state \(\widehat\rho^{\mathrm{in}}_u\).

Consider an experiment that starts at this layer with the physical
state \(\allowbreak \bigl(\operatorname{rdec}_{\mathrm{in},u}^{\mathrm{ext}}\bigr)^{-1}(\tau)\), chosen independently
of \(F\), and uses the fixed conditional fault law
\(\mathsf w_{a,f_a}\) and the unchanged instantaneous strategy.
Reversible encoding makes this a normalized physical state.
By the definition of \(\allowbreak \widetilde E^{\mathrm{bad}}_{u}\), its bad-layer probability is exactly
\(\operatorname{Tr}(\allowbreak \widetilde E^{\mathrm{bad}}_{u}\tau)\). If \(\Lambda_a\) is the
continuation subtree's branch-location set, then
\(\Lambda_a\cap\operatorname{BL}_a=\varnothing\), and the
induced law
\begin{equation}
 \mathsf w^{\mathrm{cont}}_{a,f_a}(f)
 :=\sum_{F:F\cap\Lambda_a=f}\mathsf w_{a,f_a}(F),
 \qquad f\subseteq\Lambda_a,
 \label{eq:selected-gadget-continuation-fault-distribution}
\end{equation}
is conditioning-stable \(p\)-local-stochastic. Indeed, for disjoint
\(R,S\subseteq\Lambda_a\) and \(r\subseteq R\), on a
positive-probability conditioning event,
\begin{equation}
 \Pr[S\subseteq F\mid F\cap\operatorname{BL}_a=f_a,\ F\cap R=r]
       \leq p^{|S|}.
 \label{eq:selected-gadget-continuation-conditioning-stability}
\end{equation}
This is the original conditioning-stability condition applied to
\(\operatorname{BL}_a\sqcup R\). The counting proof of
Theorem~\ref{thm:lep-conditional-probability-of-bad-gadget} uses
only this fault law, the instantaneous strategy, and a normalized
initial quantum state independent of the faults. It therefore applies
to this continuation experiment for every \(\tau\), with the same
reference support bounds. Applying it to each gadget and taking a
union bound gives \(\operatorname{Tr}(\allowbreak \widetilde E^{\mathrm{bad}}_{u}\tau)\leq\epsilon_u\).
In particular, every unit vector \(|\psi\rangle\) in the decoded
input space gives a test state \(\tau=|\psi\rangle\langle\psi|\),
so \(\langle\psi|\allowbreak \widetilde E^{\mathrm{bad}}_{u}|\psi\rangle\leq\epsilon_u\).
Since \(\allowbreak \widetilde E^{\mathrm{bad}}_{u}\) is positive, this proves the operator bound
\begin{equation}
 \operatorname{Tr}(\allowbreak \widetilde E^{\mathrm{bad}}_{u}\tau)\leq\epsilon_u
 \quad\text{for every test state }\tau,
 \qquad 0\leq \allowbreak \widetilde E^{\mathrm{bad}}_{u}\leq\epsilon_u\mathbb I.
 \label{eq:selected-gadget-total-bad-effect-bound}
\end{equation}

\emph{Admissible auxiliary operators.} For each \(\operatorname{ctype}_\alpha\in\mathsf{blocks}_u\),
fix a linear deviation \(\mathcal D_\alpha\) supported on an avoiding
subset of \(Q_{\mathrm P,\alpha}\) and a gauge input
\(\Psi_{\mathrm G,\alpha}^{\mathrm{in}}\in\mathcal L(\mathcal H_{Q_{\mathrm G,\alpha}})\).
By Lemma~\ref{lem:decoupling-of-errors}, there is an operator
\(\Xi_{\mathrm{GS},\alpha}\in\mathcal L(\mathcal H_{Q_{\mathrm{GS},\alpha}})\)
that can depend on \(\mathcal D_\alpha\) and \(\Psi_{\mathrm G,\alpha}^{\mathrm{in}}\)
and satisfies the following identity for every
\(X\in\mathcal L(\mathcal H_{Q_{\mathrm L,\alpha}})\)
\begin{equation}
 (\operatorname{rdec}_\alpha\circ\mathcal D_\alpha\circ\operatorname{enc}_\alpha)
     (X\otimes\Psi_{\mathrm G,\alpha}^{\mathrm{in}})
      =X\otimes\Xi_{\mathrm{GS},\alpha}.
 \label{eq:selected-gadget-input-syndrome-factor}
\end{equation}
Define
\begin{equation}
 \mathcal W_\alpha:=\operatorname{span}_{\mathbb C}
 \{\Xi_{\mathrm{GS},\alpha}:\mathcal D_\alpha,\Psi_{\mathrm G,\alpha}^{\mathrm{in}}
                              \text{ vary as above}\}.
 \label{eq:selected-gadget-input-syndrome-operator-space}
\end{equation}
For the full layer, set
\begin{equation}
 \mathcal Z_u:=\left(\bigotimes_{\operatorname{ctype}_\alpha\in\mathsf{blocks}_u}
                         \mathcal W_\alpha\right)
             \otimes\mathcal L(\mathcal H_{Q_{\mathrm{A},\mathsf{blocks}_u}}\otimes\mathcal H_N)
       \subseteq\mathcal L(\mathcal H_{Q_{\mathrm{GSA},\mathrm{in},u}}\mathbin{\otimes}\allowbreak\mathcal H_N).
 \label{eq:selected-gadget-complementary-operator-space}
\end{equation}
The inclusion groups the gauge, syndrome, and auxiliary physical
registers of the layer, together with the environment. Expand each
pre-encoding operator into logical, gauge, physical auxiliary,
and environment factors, separately for each block where applicable.
Expand each deviation into block and physical auxiliary factors,
then apply Eq.~\eqref{eq:selected-gadget-input-syndrome-factor}.
This gives a finite expansion
\begin{equation}
 \widehat\rho^{\mathrm{in}}_u=\sum_{j\in J}X_j\otimes Z_j,
 \quad X_j\in\mathcal L(\mathcal H_{Q_{\mathrm L,\mathrm{in},u}}),\quad Z_j\in\mathcal Z_u.
 \label{eq:selected-gadget-admissible-input-tensor-expansion}
\end{equation}
Individual factors need not be positive.

\emph{Good-outcome factorization.} Fix a good pair \((F,\eta)\) with \(\boldsymbol b(\eta)=\boldsymbol b\).
We verify the local factorizations on the admissible operator space.
Take tensor-product inputs
\(X=\bigotimes_G X_G\) and
\(Z=(\bigotimes_G Z_G)\otimes Z_{\mathrm{pad}}\otimes Z_N\)
from a spanning set of that space. Here
\(X_G\in\mathcal L(\mathcal H_{Q_{\mathrm L,\mathrm{in},G}})\),
the local auxiliary operator satisfies
\begin{equation*}
 Z_G\in\left(\bigotimes_{\operatorname{ctype}_\alpha
                       \in\mathsf{blocks}_{\mathrm{in}}(G)}\mathcal W_\alpha\right)
                   \otimes\mathcal L(\mathcal H_{Q_{\mathrm{A},\mathrm{in},G}})
       \subseteq\mathcal L(\mathcal H_{Q_{\mathrm{GSA},\mathrm{in},G}}),
\end{equation*}
and \(Z_{\mathrm{pad}}\in\mathcal L(\mathcal H_{Q_{\mathrm{pad},u}})\)
and \(Z_N\in\mathcal L(\mathcal H_N)\) act on the padding and
environment, respectively.

For a spanning product \(Z_G=(\bigotimes_\alpha\Xi_{\mathrm{GS},\alpha})\otimes Y_G\)
of the displayed space, choose \(\mathcal D_\alpha\) and
\(\Psi_{\mathrm G,\alpha}^{\mathrm{in}}\) giving each \(\Xi_{\mathrm{GS},\alpha}\)
in Eq.~\eqref{eq:selected-gadget-input-syndrome-factor}.
Encode \(X_G\) with these gauge inputs, leave the auxiliary physical
operator \(Y_G\) as it is, and apply \(\bigotimes_\alpha\mathcal D_\alpha\)
on the physical blocks. This is a good input for \(G\), since the
union of the deviation supports avoids the embedded block families.
After reversible decoding it equals \(X_G\otimes Z_G\) by
Eq.~\eqref{eq:selected-gadget-input-syndrome-factor} and linearity
in \(X_G\). The local factorizations in the proof of
Theorem~\ref{the:dg-correctness-and-closure} thus apply to every
\(X_G\otimes Z_G\) in the span.

For each physical Pauli-history term \(\xi\), a fault-tolerant
gadget contributes the trace
\begin{equation*}
 \begin{split}
 &\operatorname{Tr}\bigl[
    \mathcal M_{\mathtt M_G,b_G}(X_G)\otimes
                    \mathcal N^{\mathrm{GSA}}_{G,\xi}(Z_G)\bigr]\\
 &\qquad=\operatorname{Tr}(\allowbreak E_{G,b_G}X_G)
              \operatorname{Tr}[\mathcal N^{\mathrm{GSA}}_{G,\xi}(Z_G)].
 \end{split}
\end{equation*}
For a noisy preparation, \(Q_{\mathrm L,\mathrm{in},G}=\varnothing\),
so \(X_G\) is a scalar, \(\allowbreak E_{G,*}=1\), and
\(\mathcal M_{\mathtt M_G,*}(X_G)=X_G\rho_{\mathrm L,G}\).
Its logical noise map therefore contributes
\begin{equation*}
 \begin{split}
 &\operatorname{Tr}\bigl[
    \mathcal N^{\mathrm L}_{G,\xi}(X_G\rho_{\mathrm L,G})\otimes
                    \mathcal N^{\mathrm{GSA}}_{G,\xi}(Z_G)\bigr]\\
 &\qquad=\operatorname{Tr}(\allowbreak E_{G,*}X_G)\,
       \operatorname{Tr}[\mathcal N^{\mathrm L}_{G,\xi}(\rho_{\mathrm L,G})]\,
       \operatorname{Tr}[\mathcal N^{\mathrm{GSA}}_{G,\xi}(Z_G)].
 \end{split}
\end{equation*}
The middle factor depends on the fixed target and noise map, but
not on the logical input. It need not equal one.

Multiplying these local traces gives the logical factor
\(\prod_G\operatorname{Tr}(\allowbreak E_{G,b_G}X_G)
  =\operatorname{Tr}(E_{u,\boldsymbol b}X)\).
All remaining factors, including padding and environment terms, are
linear in the joint auxiliary operator \(Z\). Summing the finite
physical-history expansion and multiplying by
\(\mathsf w_{a,f_a}(F)\) thus defines a linear functional
\(\kappa_{F,\eta}:\mathcal Z_u\to\mathbb C\) satisfying
\begin{equation*}
 \operatorname{Tr}[\mathcal I_{F,\eta\mid a,f_a}(X\otimes Z)]
   =\operatorname{Tr}(E_{u,\boldsymbol b}X)\kappa_{F,\eta}(Z).
\end{equation*}
Linearity extends this identity from the spanning products to every
\(X\in\mathcal L(\mathcal H_{Q_{\mathrm L,\mathrm{in},u}})\) and
\(Z\in\mathcal Z_u\), including correlated auxiliary operators.
Define
\begin{equation*}
 \allowbreak \kappa^{\mathrm{good}}_{u,\boldsymbol b}(Z)
 :=\sum_{\substack{(F,\eta)\notin\mathsf{Bad}_u\\
                    \boldsymbol b(\eta)=\boldsymbol b}}
                                      \kappa_{F,\eta}(Z).
\end{equation*}
Using the definition of \(\widetilde E^{\mathrm{good}}_{u,\boldsymbol b}\)
now gives
\begin{equation}
 \operatorname{Tr}[\widetilde E^{\mathrm{good}}_{u,\boldsymbol b}(X\otimes Z)]
   =\operatorname{Tr}(E_{u,\boldsymbol b}X)\allowbreak \kappa^{\mathrm{good}}_{u,\boldsymbol b}(Z).
 \label{eq:selected-gadget-good-effect-functional-factorization}
\end{equation}
The functional is fixed by the history and outcome, not by \(X\).

\emph{Normalization and duality.} Evaluate Eq.~\eqref{eq:selected-gadget-actual-effect-normalization}
on \(X\otimes Z\), and use
\(\sum_{\boldsymbol b}E_{u,\boldsymbol b}=\mathbb I_{Q_{\mathrm L,\mathrm{in},u}}\).
Then
\begin{equation}
 \sum_{\boldsymbol b\in B_u}\operatorname{Tr}(E_{u,\boldsymbol b}X)
       [\kappa^{\mathrm{good}}_{u,\boldsymbol b}(Z)-\operatorname{Tr}Z]
       =-\operatorname{Tr}[\widetilde E^{\mathrm{bad}}_{u}(X\otimes Z)].
 \label{eq:selected-gadget-functional-normalization-identity}
\end{equation}
Taking \(X=H_{u,\boldsymbol b}\) isolates the corresponding
coefficient. Define the auxiliary operator
\begin{equation}
\begin{aligned}
 \allowbreak \Delta_{u,\boldsymbol b}&:=-\operatorname{Tr}_{Q_{\mathrm L,\mathrm{in},u}}
          [(H_{u,\boldsymbol b}\otimes\mathbb I_{\mathcal H_{Q_{\mathrm{GSA},\mathrm{in},u}}\mathbin{\otimes}\allowbreak\mathcal H_N})\allowbreak \widetilde E^{\mathrm{bad}}_{u}]
\\
 &\quad\in\mathcal L(\mathcal H_{Q_{\mathrm{GSA},\mathrm{in},u}}\mathbin{\otimes}\allowbreak\mathcal H_N).
 \end{aligned}
 \label{eq:selected-gadget-complementary-deviation-operator}
\end{equation}
Thus, for every \(Z\in\mathcal Z_u\),
\begin{equation}
 \allowbreak \kappa^{\mathrm{good}}_{u,\boldsymbol b}(Z)-\operatorname{Tr}Z
       =\operatorname{Tr}(\allowbreak \Delta_{u,\boldsymbol b}Z).
 \label{eq:selected-gadget-complementary-functional-deviation}
\end{equation}
Partial-trace cyclicity on the logical factor shows that
\(\allowbreak \Delta_{u,\boldsymbol b}\) is Hermitian. For a unit vector
\[
 |\psi\rangle\in\mathcal H_{Q_{\mathrm{GSA},\mathrm{in},u}}
 \otimes\mathcal H_N,
\]
H\"older's
inequality and Eq.~\eqref{eq:selected-gadget-total-bad-effect-bound}
give
\begin{equation}
 |\langle\psi|\allowbreak \Delta_{u,\boldsymbol b}|\psi\rangle|
  =|\operatorname{Tr}[(H_{u,\boldsymbol b}\otimes
                                 |\psi\rangle\langle\psi|)\allowbreak \widetilde E^{\mathrm{bad}}_{u}]|
  \leq\|H_{u,\boldsymbol b}\|_1\|\allowbreak \widetilde E^{\mathrm{bad}}_{u}\|_\infty
  \leq\allowbreak c_{\mathrm{dual},u}\epsilon_u.
\end{equation}
Consequently,
\begin{equation}
 \|\allowbreak \Delta_{u,\boldsymbol b}\|_\infty\leq\allowbreak c_{\mathrm{dual},u}\epsilon_u.
 \label{eq:selected-gadget-complementary-deviation-bound}
\end{equation}

\emph{Total-variation bound.} Apply Eqs.~\eqref{eq:selected-gadget-good-effect-functional-factorization}
and \eqref{eq:selected-gadget-complementary-functional-deviation}
to the finite input expansion. This yields
\begin{equation}
 \operatorname{Tr}(\widetilde E^{\mathrm{good}}_{u,\boldsymbol b}
                                     \widehat\rho^{\mathrm{in}}_u)
       -p^{\mathrm{ideal}}_{u,\boldsymbol b}
   =\operatorname{Tr}[(E_{u,\boldsymbol b}\otimes \allowbreak \Delta_{u,\boldsymbol b})
                                     \widehat\rho^{\mathrm{in}}_u].
 \label{eq:selected-gadget-good-probability-difference}
\end{equation}
Since the ideal effect and the actual decoded state are positive,
\begin{equation}
 |\operatorname{Tr}[(E_{u,\boldsymbol b}\otimes \allowbreak \Delta_{u,\boldsymbol b})
                                     \widehat\rho^{\mathrm{in}}_u]|
       \leq\allowbreak c_{\mathrm{dual},u}\epsilon_u p^{\mathrm{ideal}}_{u,\boldsymbol b}.
 \label{eq:selected-gadget-good-probability-error}
\end{equation}
The actual outcome probability is the good contribution plus
\(\operatorname{Tr}(\allowbreak \widetilde E^{\mathrm{bad}}_{u,\boldsymbol b}\widehat\rho^{\mathrm{in}}_u)\).
The latter is nonnegative, and its sum is at most \(\epsilon_u\).
The triangle inequality therefore gives
\begin{equation}
 2d_{\mathrm{TV}}(\widetilde p_{u,\bullet\mid a,f_a},p^{\mathrm{ideal}}_{u,\bullet})
       \leq\allowbreak c_{\mathrm{dual},u}\epsilon_u\sum_{\boldsymbol b}p^{\mathrm{ideal}}_{u,\boldsymbol b}
                   +\operatorname{Tr}(\allowbreak \widetilde E^{\mathrm{bad}}_{u}\widehat\rho^{\mathrm{in}}_u)
       \leq(\allowbreak c_{\mathrm{dual},u}+1)\epsilon_u.
\end{equation}
This proves the claimed bound.
\end{proof}

\begin{remark}[Projective logical measurements]
\label{rem:projective-logical-outcome-distribution}
If the full-layer effects \(E_{u,\boldsymbol b}\) are mutually
orthogonal projectors, linear independence makes each nonzero.
Choose
\begin{equation}
 H_{u,\boldsymbol b}:=\frac{E_{u,\boldsymbol b}}{\operatorname{Tr}E_{u,\boldsymbol b}}.
\end{equation}
These operators are trace dual and have trace norm \(1\). Hence
\(\allowbreak c_{\mathrm{dual},u}=1\) and the bound is
\(d_{\mathrm{TV}}(\widetilde p_{u,\bullet\mid a,f_a},
p^{\mathrm{ideal}}_{u,\bullet})\leq\epsilon_u\).
\end{remark}

\section{Magic state distillation and simulation of classical-in-classical-out circuits}
\label{sec:magic-distillation-and-classical-simulation}

Noisy preparation gadgets can protect an encoding while leaving logical
errors in the prepared states.
{This section develops distillation from these outputs and uses the
resulting resources to simulate circuits with classical input and output. Following the input-support criterion of
Ref.~\cite{NP25full}, we formulate finite adaptive
distillation workshops that account for both incorrect accepted
states and shortages. We illustrate the construction with the
15-to-1 protocol~\cite{BK05} and multilevel CCZ
distillation~\cite{NP25full}. Combining
these workshops with logical compilation and physical gadget
simulation bounds the total-variation distance from the ideal
classical output distribution.}

\subsection{Magic state distillation}
\begingroup
\tcbset{use color stack,lines before break=4}

\label{subsec:magic-state-distillation}

A distillation workshop includes all distillation levels and converts
a finite supply of raw magic states into a fixed number of output
copies. Its bad-support family accounts for both incorrect accepted
states and shortages, including when faulty copies are correlated
with other systems. After establishing the reference-system
guarantee, we analyze finite-pool concatenation of the 15-to-1
circuit, proving its correctness and bounding its error probability
and space and time overhead. The second part uses multilevel Reed--Solomon
distillation to illustrate a protocol based on error correction.

Fix a pure state \(\sigma=|\psi\rangle\langle\psi|\) on \(m\geq1\)
qubits. Each copy support has a specified identification with these
\(m\) qubits. Let \(N_{\mathrm{in}},N_{\mathrm{out}}\geq1\)
be the numbers of input and output copies, respectively. The input
qubits consist exactly of the \(N_{\mathrm{in}}\) copies, and every
branch ends with exactly the \(N_{\mathrm{out}}\) output copies. Ancillary qubits
are created and discarded inside the workshop.
Let \(\mathfrak W\) be a finite generalized
dynamic circuit with root \(r\), leaf set \(V_{\mathrm{leaf}}(\mathfrak W)\),
and complete paths \(p_\eta^{\mathfrak W}\) to its leaves, with ideal path maps
\[
 \allowbreak \mathcal P_{p_{\eta}^{\mathfrak W}}^{\mathrm{id}}:
 \mathcal L(\mathcal H_{Q_r})\longrightarrow
 \mathcal L(\mathcal H_{Q_\eta}),
 \qquad \eta\in V_{\mathrm{leaf}}(\mathfrak W).
\]
Write \(\allowbreak Q_{\mathfrak W,\mathrm{in}}=Q_r\) and \(\allowbreak Q_{\mathfrak W,\mathrm{out}}=Q_\eta\)
for the input support and the common output support at every leaf.
Let \(\allowbreak \mathsf{copyPart}_{\mathrm{in}}\) and \(\allowbreak \mathsf{copyPart}_{\mathrm{out}}\)
be their partitions into \(m\)-qubit copy supports. A set
\(F\subseteq\allowbreak \mathsf{copyPart}_{\mathrm{in}}\) labels the input copies
that may be faulty. Each label \(R\in\allowbreak \mathsf{copyPart}_{\mathrm{in}}\)
is an \(m\)-qubit support, and \(Q_F\) is the union of the
supports in \(F\).
Write
\begin{equation}
 N_{\mathrm{in}}=|\allowbreak \mathsf{copyPart}_{\mathrm{in}}|,\quad
 N_{\mathrm{out}}=|\allowbreak \mathsf{copyPart}_{\mathrm{out}}|,\quad
 Q_F:=\bigcup_{R\in F}R.
 \label{eq:workshop-register-data}
\end{equation}

For each copy support \(R\), let \(\sigma_R\) denote the copy
of \(\sigma\) on the qubit set \(R\), using its specified
identification with the target's \(m\) qubits.
For a collection \(\allowbreak \mathsf{copyPart}\) of copy supports, let
\(\sigma_{\allowbreak \mathsf{copyPart}}:=\bigotimes_{R\in\allowbreak \mathsf{copyPart}}\sigma_R\).
All workshop gates are ideal. For a specified faulty-copy set \(F\),
the copies outside \(F\) are in their pure target states. The copies
in \(F\) may have an arbitrary joint state and may be correlated
with an external reference system.

\begin{definition}[{Distillation workshop; input-support criterion of
\cite[Definition~4.6]{NP25full}}]
\label{def:distillation-workshop}
The circuit and interface data above form a
\emph{distillation workshop}
with bad-support family
\(\mathcal B_{\mathfrak W}\subseteq2^{\allowbreak \mathsf{copyPart}_{\mathrm{in}}}\)
if, for every
\(F\in\operatorname{Avoid}_{\allowbreak \mathsf{copyPart}_{\mathrm{in}}}
(\mathcal B_{\mathfrak W})\) and leaf \(\eta\), there is a linear functional
\[
 \mathcal A_{\eta,F}:
 \mathcal L(\mathcal H_{Q_F})
 \longrightarrow\mathbb C
\]
such that, for every finite reference-qubit register \(\allowbreak Q_{\mathrm R}\), disjoint from the workshop registers, and every
\(X\in\mathcal L(\mathcal H_{Q_F}\otimes\mathcal H_{\allowbreak Q_{\mathrm R}})\),
\begin{equation}
 (\allowbreak \mathcal P_{p_{\eta}^{\mathfrak W}}^{\mathrm{id}}\otimes\operatorname{id}_{\allowbreak Q_{\mathrm R}})
       (\sigma_{\allowbreak \mathsf{copyPart}_{\mathrm{in}}\setminus F}\otimes X)
 =\sigma_{\allowbreak \mathsf{copyPart}_{\mathrm{out}}}\otimes
             (\mathcal A_{\eta,F}\otimes\operatorname{id}_{\allowbreak Q_{\mathrm R}})(X).
 \label{eq:workshop-branch-factorization}
\end{equation}
Tensor factors are ordered by their named supports. The same
functional \(\mathcal A_{\eta,F}\) must work for all \(X\) and \(\allowbreak Q_{\mathrm R}\).
Arbitrary finite-dimensional reference systems are included by isometric
embedding into such a register.
\end{definition}

In a gadget simulation, the workshop's copy supports are logical.
The reference in Eq.~\eqref{eq:workshop-branch-factorization} can
include the decoded gauge and syndrome registers of the implementing
code blocks, together with the other auxiliary systems.

Taking the trace over the output in
Eq.~\eqref{eq:workshop-branch-factorization} determines the functional
uniquely:
\begin{equation}
 \mathcal A_{\eta,F}(Y)
 :=\operatorname{Tr}\!\left[
       \allowbreak \mathcal P_{p_{\eta}^{\mathfrak W}}^{\mathrm{id}}
       (\sigma_{\allowbreak \mathsf{copyPart}_{\mathrm{in}}\setminus F}\otimes Y)\right],
 \qquad Y\in\mathcal L(\mathcal H_{Q_F}).
 \label{eq:workshop-trace-functional}
\end{equation}
For a density operator \(Y\), this is the probability of leaf
\(\eta\); summing over all leaves gives \(\operatorname{Tr}Y\).
The operator identity also applies to individual Pauli-fault terms.
The following lemma reduces its verification to a pure-output
condition on density operators, before adjoining a reference.

\begin{lemma}[Pure outputs and reference systems]
\label{lem:workshop-pure-output-extension}
Use the circuit and interface data above. Fix
\(F\subseteq\allowbreak \mathsf{copyPart}_{\mathrm{in}}\) and
\(\Lambda\subseteq V_{\mathrm{leaf}}(\mathfrak W)\). Suppose that
for every \(\tau\in\mathsf D(\mathcal H_{Q_F})\),
\begin{equation*}
 \sum_{\eta\in\Lambda}\allowbreak \mathcal P_{p_{\eta}^{\mathfrak W}}^{\mathrm{id}}
       (\sigma_{\allowbreak \mathsf{copyPart}_{\mathrm{in}}\setminus F}\otimes\tau)
   =p_\Lambda(\tau)\,\sigma_{\allowbreak \mathsf{copyPart}_{\mathrm{out}}}
 \quad\text{for some }p_\Lambda(\tau)\geq0.
\end{equation*}
Then every \(\eta\in\Lambda\) satisfies
Eq.~\eqref{eq:workshop-branch-factorization}, with the functional in
Eq.~\eqref{eq:workshop-trace-functional}. If
\(p_\Lambda(\tau)=0\) for every \(\tau\), all these branch maps
vanish on the specified input operator space, also after adjoining
a reference.
\end{lemma}

\begin{proof}
Fix \(\tau\in\mathsf D(\mathcal H_{Q_F})\) and
\(\eta\in\Lambda\). Complete positivity of the branch maps and
the assumed sum give
\begin{equation*}
 0\leq\allowbreak \mathcal P_{p_{\eta}^{\mathfrak W}}^{\mathrm{id}}
       (\sigma_{\allowbreak \mathsf{copyPart}_{\mathrm{in}}\setminus F}\otimes\tau)
 \leq p_\Lambda(\tau)\,\sigma_{\allowbreak \mathsf{copyPart}_{\mathrm{out}}}.
\end{equation*}
Since \(\sigma_{\allowbreak \mathsf{copyPart}_{\mathrm{out}}}\) is a pure state, the
branch output is supported on the one-dimensional range of
\(\sigma_{\allowbreak \mathsf{copyPart}_{\mathrm{out}}}\). It is a scalar multiple of
this operator:
\begin{equation*}
 \allowbreak \mathcal P_{p_{\eta}^{\mathfrak W}}^{\mathrm{id}}
       (\sigma_{\allowbreak \mathsf{copyPart}_{\mathrm{in}}\setminus F}\otimes\tau)
 =\mathcal A_{\eta,F}(\tau)\,\sigma_{\allowbreak \mathsf{copyPart}_{\mathrm{out}}}.
\end{equation*}
Here \(\mathcal A_{\eta,F}\) is the fixed linear functional in
Eq.~\eqref{eq:workshop-trace-functional}.

Every operator is a complex linear combination of density operators.
Linearity therefore extends the displayed identity
from \(\tau\) to every \(Y\in\mathcal L(\mathcal H_{Q_F})\).
For a finite reference-qubit register \(\allowbreak Q_{\mathrm R}\), choose an orthonormal basis
\(\{|i\rangle\}\) and write
\(X=\sum_{i,j}X_{ij}\otimes|i\rangle\langle j|\), where
\(X_{ij}\in\mathcal L(\mathcal H_{Q_F})\). Applying that identity
to every coefficient gives
\begin{align*}
 &(\allowbreak \mathcal P_{p_{\eta}^{\mathfrak W}}^{\mathrm{id}}\otimes\operatorname{id}_{\allowbreak Q_{\mathrm R}})
       (\sigma_{\allowbreak \mathsf{copyPart}_{\mathrm{in}}\setminus F}\otimes X)\\
 &\quad=\sum_{i,j}\mathcal A_{\eta,F}(X_{ij})\,
       \sigma_{\allowbreak \mathsf{copyPart}_{\mathrm{out}}}\otimes|i\rangle\langle j|\\
 &\quad=\sigma_{\allowbreak \mathsf{copyPart}_{\mathrm{out}}}\otimes
       (\mathcal A_{\eta,F}\otimes\operatorname{id}_{\allowbreak Q_{\mathrm R}})(X).
\end{align*}
This is Eq.~\eqref{eq:workshop-branch-factorization}. If
\(p_\Lambda(\tau)=0\) for every \(\tau\), the first inequality
forces every branch output to be zero. The same linear extensions
then give the zero map on all specified operators, including those
correlated with \(\allowbreak Q_{\mathrm R}\).
\end{proof}

Complete workshop paths may be made equally deep by inserting explicit
identity gates after shorter branches. This preserves their maximum
depth and output maps. These identities acquire memory-gadget costs
when the workshop is implemented physically.

For the probability bounds below, let \(F\) be a random faulty-copy
set satisfying the local-stochastic bound
\begin{equation}
 \Pr[S\subseteq F]\leq x^{|S|}
 \qquad(S\subseteq\allowbreak \mathsf{copyPart}_{\mathrm{in}}),\qquad x\geq0.
 \label{eq:workshop-raw-copy-noise-bound}
\end{equation}
For a family \(\mathcal B\) of subsets of \(\allowbreak \mathsf{copyPart}_{\mathrm{in}}\),
the event that \(F\) fails to avoid \(\mathcal B\) is the union
of the events \(S\subseteq F\) over \(S\in\mathcal B\).
The union bound therefore gives
\begin{equation}
 \Pr[F\notin\operatorname{Avoid}_{\allowbreak \mathsf{copyPart}_{\mathrm{in}}}(\mathcal B)]
       \leq\sum_{S\in\mathcal B}x^{|S|}.
 \label{eq:workshop-weight-enumerator}
\end{equation}
No independence of the faulty copies is required.

\phantomsection\label{disc:workshop-post-selection}
\label{disc:workshop-fifteen-to-one}
\label{prop:workshop-fifteen-to-one}%
\subsubsection[Protocols based on post-selection]{Protocols based on post-selection}

A \emph{building block} is a distillation circuit used for one run
at a single workshop level.
We use the 15-to-1 circuit of Ref.~\cite[Sec.~VI]{BK05} as the
building block, with target \(\sigma=|A\rangle\langle A|\), where
\(|A\rangle=(|0\rangle+e^{i\pi/4}|1\rangle)/\sqrt2\).
An \emph{attempt} is one run of this circuit on 15 input copies.
It either rejects, according to the outcomes of certain stabilizer
measurements, or returns one candidate copy of the target state.

For a protocol with rejection, partition the complete measurement
records into accepted and rejected records. Here an accepted record
returns one output copy. On rejection, a fixed dummy state can be
returned on the same output register, so summing all branch maps
still gives a trace-preserving map. The two relevant guarantees are
that ideal inputs always accept, and that an accepted output is
ideal whenever fewer than three inputs are faulty. They hold for
arbitrary joint states of the faulty copies, including correlations
with a reference. On the building block's input labels \([15]\),
the corresponding families are
\begin{equation}
 \mathcal B_{\mathrm{fail}}:=\{\{s\}:s\in[15]\},\qquad
 \mathcal B_{\mathrm{acc}}:=\{T\subseteq[15]:|T|=3\}.
 \label{eq:workshop-fifteen-level-families}
\end{equation}
Avoiding the first guarantees acceptance. Avoiding the second
guarantees that any accepted output is ideal.

\emph{Finite pools.} A \emph{pool} reserves inputs for a fixed number of possible
attempts and supplies one output copy if at least one attempt
accepts. It reports a \emph{shortage} if none accepts, including
when no attempt has enough inputs to run. For each possible attempt above level 1, assign 15 pools at the
preceding level. Its inputs are the selected output copies of these
pools, one copy from each. A
shortage in one supplier prevents its assigned parent attempt from
running; the other attempts can still supply the parent pool.

Fix integers \(\allowbreak n_{\mathrm{slot}}\geq3\) and \(L\geq1\), and set
\(N_{\mathrm{out}}=1\). A level-0 pool is one raw input
copy, declared available. A level-\(j\) pool has \(\allowbreak n_{\mathrm{slot}}\)
attempt slots, labeled \(r=1,\ldots,\allowbreak n_{\mathrm{slot}}\), each reserved for one
possible run of the 15-to-1 circuit. Before the
workshop runs, assign 15 separate level-\((j-1)\) supplier
pools to each slot. All \(15\allowbreak n_{\mathrm{slot}}\) suppliers have disjoint raw input
sets, and each supplier's selected output has only this assigned use.

Run the workshop from the bottom level upward. All level-1 attempts run in
parallel on their assigned raw copies. At each higher level, after
the supplier pools have finished, execute the 15-to-1 circuit in a
slot exactly when all 15 suppliers provide a copy. If any supplier
reports a shortage, leave that slot unexecuted and continue with the
other slots. The attempts that run in one pool operate
in parallel on their assigned inputs. If any accept, retain the
output of the accepted attempt with the lowest label \(r\) in
the fixed ordering \(1,\ldots,\allowbreak n_{\mathrm{slot}}\), and discard the other outputs.
If none accepts, the pool reports a shortage and
supplies no copy to its parent. The final level-\(L\) pool returns
its selected copy on success, or a fixed dummy state on the same
output register on shortage.
An internal pool's shortage affects only its assigned parent
slot; it does not end the workshop. The workshop reports shortage
exactly when the final pool has no accepted output. A rejection in
one final-level attempt therefore causes no shortage if another
final-level attempt accepts.

There are \((15\allowbreak n_{\mathrm{slot}})^{L-j}\) pools at level \(j\in[L]\),
and all pools at the same level can run in parallel. The raw input
count and final output count are
\begin{equation}
 N_{\mathrm{in}}=(15\allowbreak n_{\mathrm{slot}})^L,\qquad N_{\mathrm{out}}=1.
 \label{eq:workshop-fifteen-pool-input-count}
\end{equation}

We track shortages and incorrect accepted outputs separately,
using the building-block families \(\mathcal B_{\mathrm{fail}}\)
and \(\mathcal B_{\mathrm{acc}}\) in
Eq.~\eqref{eq:workshop-fifteen-level-families}. Let \(\allowbreak \mathcal B_{0}^{\mathrm{pool}}\) consist of the singleton
of one raw input. For a level-\(j\) pool with \(j\geq1\), let
\(\allowbreak \mathcal B_{j-1}^{\mathrm{pool},(r,s)}\) be the copy of the preceding
family on the raw inputs of supplier \(s\in[15]\) for attempt
\(r\in[n_{\mathrm{slot}}]\). Define
\begin{align}
 \allowbreak \mathcal B_{\mathrm{fail},j}^{\mathrm{pool}}
 &:=\left\{\bigcup_{r=1}^{\allowbreak n_{\mathrm{slot}}} S_r:
       \{s_r\}\in\mathcal B_{\mathrm{fail}},\
       S_r\in\allowbreak \mathcal B_{j-1}^{\mathrm{pool},(r,s_r)}
                       \ \text{for every }r\in[n_{\mathrm{slot}}]\right\},
 \label{eq:workshop-fifteen-pool-failure-family}\\
 \allowbreak \mathcal B_{\mathrm{acc},j}^{\mathrm{pool}}
 &:=\bigcup_{r=1}^{\allowbreak n_{\mathrm{slot}}}\ \bigcup_{T\in\mathcal B_{\mathrm{acc}}}
    \left\{\bigcup_{s\in T}S_s:
       S_s\in\allowbreak \mathcal B_{j-1}^{\mathrm{pool},(r,s)}
                       \ \text{for every }s\in T\right\},
 \label{eq:workshop-fifteen-pool-accepted-family}\\
 \allowbreak \mathcal B_{j}^{\mathrm{pool}}
 &:=\allowbreak \mathcal B_{\mathrm{fail},j}^{\mathrm{pool}}
                 \cup\allowbreak \mathcal B_{\mathrm{acc},j}^{\mathrm{pool}}.
 \label{eq:workshop-fifteen-recursive-union}
\end{align}
The family \(\allowbreak \mathcal B_{\mathrm{fail},j}^{\mathrm{pool}}\) places a bad
support in one supplier of every attempt slot; its avoidance
certifies that the pool supplies a copy. The family
\(\allowbreak \mathcal B_{\mathrm{acc},j}^{\mathrm{pool}}\) places bad supports in the
three suppliers of a pattern \(T\in\mathcal B_{\mathrm{acc}}\)
within one attempt; its avoidance certifies that every accepted
output is ideal. Avoiding their union therefore guarantees an
available ideal copy under the fixed selection rule. The full workshop uses
\begin{equation}
 \mathcal B_{\mathfrak W}:=\allowbreak \mathcal B_{L}^{\mathrm{pool}}.
 \label{eq:workshop-fifteen-overall-families}
\end{equation}

To verify these families, fix a raw faulty-copy set \(F\) and call
a supplier bad when the restriction of \(F\) to its raw inputs
fails to avoid its family \(\allowbreak \mathcal B_{j-1}^{\mathrm{pool}}\). By induction,
every other supplier provides an accepted ideal copy that factors
from all remaining systems. If \(F\) avoids
\(\allowbreak \mathcal B_{\mathrm{acc},j}^{\mathrm{pool}}\), every attempt has at most
two bad suppliers. Any accepted attempt therefore returns an
ideal output, even for correlated states of the bad suppliers.
If \(F\) avoids \(\allowbreak \mathcal B_{\mathrm{fail},j}^{\mathrm{pool}}\), some
attempt has no bad supplier.
That attempt runs on 15 ideal inputs and accepts with certainty,
so the pool has an output to select. Together, these conclusions prove the induction
step for \(\allowbreak \mathcal B_{j}^{\mathrm{pool}}\); the level-0 case follows from the definition of a faulty raw
copy. At level \(L\), avoidance guarantees success and the ideal
output. Lemma~\ref{lem:workshop-pure-output-extension} then proves
the workshop factorization on every success record and a zero map
on every shortage record. Hence the circuit satisfies
Definition~\ref{def:distillation-workshop} with family
\(\allowbreak \mathcal B_{L}^{\mathrm{pool}}\).

For the probability bound, use the local abbreviation
\(\allowbreak w_{j}^{\mathrm{pool}}(x):=\sum_{S\in\allowbreak \mathcal B_{j}^{\mathrm{pool}}}x^{|S|}\), with
\(\allowbreak w_{0}^{\mathrm{pool}}(x)=x\). Distinct suppliers have disjoint raw supports, so
cardinalities add in the unions. The construction of
\(\allowbreak \mathcal B_{\mathrm{acc},j}^{\mathrm{pool}}\) has
\(\allowbreak n_{\mathrm{slot}}\binom{15}{3}=455\allowbreak n_{\mathrm{slot}}\) choices of an attempt and a triple;
that of \(\allowbreak \mathcal B_{\mathrm{fail},j}^{\mathrm{pool}}\) has \(15^{\allowbreak n_{\mathrm{slot}}}\)
choices of one supplier per attempt.
Consequently,
\begin{equation}
 \allowbreak w_{j}^{\mathrm{pool}}(x)\leq455\allowbreak n_{\mathrm{slot}}\,\allowbreak w_{j-1}^{\mathrm{pool}}(x)^3
                   +15^{\allowbreak n_{\mathrm{slot}}} \allowbreak w_{j-1}^{\mathrm{pool}}(x)^{\allowbreak n_{\mathrm{slot}}}.
 \label{eq:workshop-fifteen-pool-recurrence}
\end{equation}
The terms have orders three and \(\allowbreak n_{\mathrm{slot}}\), respectively. Choosing
\(\allowbreak n_{\mathrm{slot}}\geq3\) makes both at least cubic. In particular, for
\(\allowbreak c_{\mathrm{pool}}:=455\allowbreak n_{\mathrm{slot}}+15^{\allowbreak n_{\mathrm{slot}}}\), the recurrence is at most
\(\allowbreak c_{\mathrm{pool}} \allowbreak w_{j-1}^{\mathrm{pool}}(x)^3\) whenever \(\allowbreak w_{j-1}^{\mathrm{pool}}(x)\leq1\).
At level 1 the support sum is at most
\begin{equation}
 455\allowbreak n_{\mathrm{slot}} x^3+15^{\allowbreak n_{\mathrm{slot}}} x^{\allowbreak n_{\mathrm{slot}}}.
 \label{eq:workshop-fifteen-pool-bound}
\end{equation}
For \(0\leq x\leq \allowbreak c_{\mathrm{pool}}^{-1/2}\), induction gives
\begin{equation}
 \sum_{S\in\mathcal B_{\mathfrak W}}x^{|S|}
 \leq \allowbreak c_{\mathrm{pool}}^{-1/2}\bigl(\sqrt{\allowbreak c_{\mathrm{pool}}}\,x\bigr)^{3^L}.
 \label{eq:workshop-fifteen-multilevel-bound}
\end{equation}
Indeed, the same bound at each intermediate level is at most
\(\allowbreak c_{\mathrm{pool}}^{-1/2}<1\), verifying the recurrence's hypothesis.
Equation~\eqref{eq:workshop-raw-copy-noise-bound} and the union
bound make this an upper bound on the probability of a bad raw
support. For fixed \(\allowbreak n_{\mathrm{slot}}\) and \(0<x<\allowbreak c_{\mathrm{pool}}^{-1/2}\), it decreases
exponentially in \(3^L\), with a positive sufficient threshold
independent of \(L\). The argument assumes no independence of
faulty copies and does not condition on final acceptance.
For example, \(\allowbreak n_{\mathrm{slot}}=3\) gives \(\allowbreak c_{\mathrm{pool}}=4740\) and threshold
\(\allowbreak c_{\mathrm{pool}}^{-1/2}\approx0.0145\).

\emph{Space and time overhead.} Fix \(\allowbreak n_{\mathrm{slot}}\) and implement the building block with elementary
Clifford gates, stabilizer preparations, and measurements. Its size
and depth are constants, as are the operations selecting one of
\(\allowbreak n_{\mathrm{slot}}\) outputs, with no geometric restriction on routing.
The workshop's maximum number of live qubits is
\(O((15\allowbreak n_{\mathrm{slot}})^L)\), including ancillas, and its depth is \(O(L)\).

For a fixed raw-copy parameter \(0<x<\allowbreak c_{\mathrm{pool}}^{-1/2}\) and a
 target probability \(0<\varepsilon<1\), choose the least
 \(L\geq1\) such that
 \begin{equation}
  \allowbreak c_{\mathrm{pool}}^{-1/2}(\sqrt{\allowbreak c_{\mathrm{pool}}}\,x)^{3^L}\leq\varepsilon.
  \label{eq:workshop-fifteen-target-level}
 \end{equation}
 Equations~\eqref{eq:workshop-weight-enumerator}
 and~\eqref{eq:workshop-fifteen-multilevel-bound} then bound the
 probability of a bad raw support by \(\varepsilon\). As
 \(\varepsilon\to0\), this choice gives
 \(L=\log_3\log(1/\varepsilon)+O(1)\), and hence
 \begin{align}
  \text{space per output}
    &=O\!\left([\log(1/\varepsilon)]^{\log_3(15\allowbreak n_{\mathrm{slot}})}\right),\nonumber\\
  \text{time}
    &=O\!\left(\log\log(1/\varepsilon)\right).
  \label{eq:workshop-fifteen-target-resources}
 \end{align}
 Here space per output is the maximum number of live qubits divided
 by \(N_{\mathrm{out}}=1\), and time is the circuit depth. The
 constants may depend on \(\allowbreak n_{\mathrm{slot}}\), \(x\), and the fixed implementation,
 but not on \(\varepsilon\).

\phantomsection\label{disc:workshop-finite-pool}
\label{prop:workshop-finite-pool}%
\emph{Generalization.} The same approach applies to other distillation circuits once their
input-support guarantees for rejection and accepted-output errors
are known. Use finite pools at every level. For each bad input pattern of an
attempt, choose one bad support from the family of each lower-level
supplier pool whose output appears in that pattern. Take their union
to express the pattern in terms of raw-copy labels, and use these
unions in the pool's recursive bad-support construction, as in
Eq.~\eqref{eq:workshop-fifteen-recursive-union}. If an accepted attempt returns several copies, route
at most one of them into any given higher-level attempt, so
correlations within a batch do not invalidate the input-support
guarantee. Larger requested output counts can be obtained from
disjoint copies of the complete workshop, with their bad families
combined by a union. The resulting bounds depend on the chosen
building block, pool sizes, and number of outputs.

\phantomsection\label{disc:workshop-error-correction}
\phantomsection\label{disc:workshop-reed-solomon}
\subsubsection[Protocols based on error correction]{Protocols based on error correction}

The Reed--Solomon workshop distills the three-qubit state
\(|\mathrm{CCZ}\rangle:=\mathrm{CCZ}|+\rangle^{\otimes3}\)
by error correction at each level. Fault supports label whole
input copies of this state. Fix \(L\geq1\). A round at
level \(j\in[L]\) uses a CSS qudit code with parameters
\([[n_j,k_j,d_j]]_{q_j}\), where each qudit has local
Hilbert-space dimension \(q_j=2^{r_j}\) and is represented
by \(r_j\) qubits. Define its guaranteed correction radius by
\begin{equation}
 t_j:=\left\lfloor\frac{d_j-1}{2}\right\rfloor.
 \label{eq:workshop-rs-correction-radius}
\end{equation}

The round prepares three blocks in their logical uniform-superposition
states and applies a transversal layer of \(n_j\) qudit
\(\mathrm{CCZ}_{q_j}\) gates, one at each corresponding
position of the blocks. The code and its transversal gate are those
of Ref.~\cite[Theorem~5.1]{NP25full}. Each such qudit gate
can be implemented with at most \(r_j^3\) qubit-CCZ gates,
using one input magic-state copy per gate
\cite[Lemma~5.18 and Algorithm~2]{NP25full}.
Allocating \(r_j^3\) copies to each position fixes the input count
\begin{equation}
 \allowbreak N_{\mathrm{in},j}:=n_jr_j^3.
 \label{eq:workshop-rs-round-copy-counts}
\end{equation}
Unused copies can be discarded. After syndrome measurement and
error correction, decoding the three blocks gives \(k_j\)
qudit-CCZ states. A change of basis and Clifford measurements
convert each of them into one qubit-CCZ state
\cite[Proposition~5.16 and Lemma~5.17]{NP25full}.
The round therefore returns \(k_j\) output copies.

\phantomsection\label{prop:workshop-reed-solomon}%
For the multilevel construction, choose the code sequence of
Ref.~\cite[Sec.~5.4.3]{NP25full}:
\begin{align}
 q_j&:=64\,2^{\lceil\log_2j\rceil},\nonumber\\
 n_j&:=3q_j/4,\qquad k_j:=q_j/4,\qquad
 d_j:=\lfloor q_j/3\rfloor-q_j/4+1.
 \label{eq:workshop-rs-parameters}
\end{align}
These parameters give \(t_j=\lfloor q_j/24\rfloor\geq j\).

To state the single-round support guarantee, label its input
copies by \([N_{\mathrm{in},j}]\). A faulty copy can affect only the
transversal position where it is used, in each of the three
blocks. At most \(j\) faulty input copies therefore affect
at most \(j\leq t_j\) positions per block, so all \(k_j\)
outputs are ideal, including for correlated faulty inputs
\cite[Proposition~5.19]{NP25full}. A sufficient single-round
bad family is
\begin{equation}
 \allowbreak \mathcal B_{\mathrm{round},j}^{\mathrm{RS}}
   :=\{T\subseteq[N_{\mathrm{in},j}]:|T|=j+1\}.
 \label{eq:workshop-rs-round-bad-family}
\end{equation}
Avoiding this family means that at most \(j\) input copies
are faulty.

\emph{Arrangement of levels and input-support criterion.} Label the \(\allowbreak N_{\mathrm{in},L}\cdots \allowbreak N_{\mathrm{in},1}\) raw copies by tuples
\((i_L,\ldots,i_1)\), with \(i_h\in[N_{\mathrm{in},h}]\).
After level \(j\in\{0,\ldots,L\}\), the copy-label set is
\begin{equation}
 \mathsf{copies}_j
   :=[N_{\mathrm{in},L}]\times\cdots\times[N_{\mathrm{in},j+1}]
          \times[k_j]\times\cdots\times[k_1].
 \label{eq:workshop-rs-copy-labels}
\end{equation}
Thus an output label after level \(j\) has the form
\((i_L,\ldots,i_{j+1};b_j,\ldots,b_1)\), where
\(b_h\in[k_h]\). The semicolon separates the remaining
input indices from the output indices already produced.
At level 0 there are only input indices; at level \(L\)
there are only output indices. An empty coordinate tuple is
written \(()\), and empty products of label sets contain this
one tuple. We use the raw tuples as labels for the corresponding
copy supports in \(\allowbreak \mathsf{copyPart}_{\mathrm{in}}\). The raw fault
set \(F\) is written in these tuple labels as well.

For a level-\(j\) round, fix the tuples
\(I=(i_L,\ldots,i_{j+1})\) and
\(J=(b_{j-1},\ldots,b_1)\). The round takes the \(\allowbreak N_{\mathrm{in},j}\)
copies with labels \((I,v;J)\), \(v\in[N_{\mathrm{in},j}]\), and
returns the \(k_j\) copies with labels \((I;c,J)\),
\(c\in[k_j]\). Here \((I,v)\) appends the input index
\(v\) to \(I\), and \((c,J)\) prepends the new output
index \(c\) to \(J\). Run these rounds for every pair
\((I,J)\). Their inputs are disjoint, so all rounds at that
level run in parallel and every preceding copy is used once.
In particular, level 1 groups raw copies having the same
\((i_L,\ldots,i_2)\), and replaces the index \(i_1\)
by an output index \(b_1\).

For \(j\geq1\), a \emph{level-\(j\) batch} is the set of copies with a fixed
remaining-input tuple \(I\):
\begin{equation}
 \mathsf{batch}_j(I)
  :=\{(I;c,J):(c,J)\in[k_j]\times\cdots\times[k_1]\}.
 \label{eq:workshop-rs-labelled-batch}
\end{equation}
It contains \(k_j\cdots k_1\) copies.
At level 0, set \(\mathsf{batch}_0(I):=\{I\}\). The input batches
used to produce \(\mathsf{batch}_j(I)\) are precisely
\(\mathsf{batch}_{j-1}(I,v)\), \(v\in[N_{\mathrm{in},j}]\).
For each fixed \(J\), the level-\(j\) round takes the
copy \((I,v;J)\) from each of these input batches. This is
how outputs from the preceding level become inputs of the next
round. After level \(j\), there are
\(\allowbreak N_{\mathrm{in},L}\cdots \allowbreak N_{\mathrm{in},j+1}\) batches, each containing
\(k_j\cdots k_1\) copies. The whole workshop therefore has
\begin{equation}
 N_{\mathrm{in}}=\prod_{j=1}^L \allowbreak N_{\mathrm{in},j},\qquad
 N_{\mathrm{out}}=\prod_{j=1}^L k_j.
 \label{eq:workshop-rs-copy-counts}
\end{equation}

The original raw copies used to produce batch
\(\mathsf{batch}_j(I)\) have labels in
\begin{equation}
 \allowbreak \mathsf{copies}_{j}^{\mathrm{raw}}(I)
  :=\{(I,i_j,\ldots,i_1):i_h\in[N_{\mathrm{in},h}]\}
     \subseteq\mathsf{copies}_0.
 \label{eq:workshop-rs-batch-raw-labels}
\end{equation}
At level 0, \(\allowbreak \mathsf{copies}_{0}^{\mathrm{raw}}(I)=\{I\}\). At level 1 these are
the \(\allowbreak N_{\mathrm{in},1}\) raw labels
\((I,i_1)\) with \(i_1\in[N_{\mathrm{in},1}]\). More generally,
\(\allowbreak \mathsf{copies}_{j-1}^{\mathrm{raw}}(I,v)\) is the original raw-input set
for the preceding batch \(\mathsf{batch}_{j-1}(I,v)\).
These sets are pairwise disjoint for \(v\in[N_{\mathrm{in},j}]\), and
\begin{equation*}
 \allowbreak \mathsf{copies}_{j}^{\mathrm{raw}}(I)
    =\bigsqcup_{v=1}^{\allowbreak N_{\mathrm{in},j}}\allowbreak \mathsf{copies}_{j-1}^{\mathrm{raw}}(I,v).
\end{equation*}

Define \(\allowbreak \mathcal B_{j}^{\mathrm{RS}}(I)\subseteq2^{\allowbreak \mathsf{copies}_{j}^{\mathrm{raw}}(I)}\)
to be the raw bad-support family for batch
\(\mathsf{batch}_j(I)\), recursively as follows.
At level 0 the batch consists of one raw copy labeled \(I\),
so set \(\allowbreak \mathcal B_{0}^{\mathrm{RS}}(I):=\{\{I\}\}\).
For \(j\geq1\), the family
\(\allowbreak \mathcal B_{j-1}^{\mathrm{RS}}(I,v)\) is already defined for the input
batch \(\mathsf{batch}_{j-1}(I,v)\); its members are sets
of original raw labels in \(\allowbreak \mathsf{copies}_{j-1}^{\mathrm{raw}}(I,v)\).
Substitute these families into the input patterns of
\(\allowbreak \mathcal B_{\mathrm{round},j}^{\mathrm{RS}}\):
\begin{equation}
 \allowbreak \mathcal B_{j}^{\mathrm{RS}}(I):=
 \left\{\bigcup_{v\in T}S_v:
          T\in\allowbreak \mathcal B_{\mathrm{round},j}^{\mathrm{RS}},\
          S_v\in\allowbreak \mathcal B_{j-1}^{\mathrm{RS}}(I,v)\right\}.
 \label{eq:workshop-rs-recursive-family}
\end{equation}
A member of this family chooses \(j+1\) input batches and
one bad raw support from each. Thus \(\allowbreak \mathcal B_{j}^{\mathrm{RS}}(I)\)
is a family on the original raw inputs, whereas
\(\allowbreak \mathcal B_{\mathrm{round},j}^{\mathrm{RS}}\) is a family on the
\(\allowbreak N_{\mathrm{in},j}\) copy labels of a single level-\(j\) round.

Call input batch \(\mathsf{batch}_{j-1}(I,v)\) \emph{bad}
when \(F\cap\allowbreak \mathsf{copies}_{j-1}^{\mathrm{raw}}(I,v)\) contains a member of
\(\allowbreak \mathcal B_{j-1}^{\mathrm{RS}}(I,v)\). If
\(F\cap\allowbreak \mathsf{copies}_{j}^{\mathrm{raw}}(I)\) avoids \(\allowbreak \mathcal B_{j}^{\mathrm{RS}}(I)\),
at most \(j\) input batches are bad. By induction, every
other batch supplies ideal copies jointly in a pure product state.
Each level-\(j\) round takes one copy from each input batch,
so it receives at most \(j\) possibly faulty copies and
returns ideal outputs by the single-round guarantee. Purity and
Lemma~\ref{lem:workshop-pure-output-extension} extend this conclusion
to correlations and individual measurement records. At level
\(L\), the remaining-input tuple is empty and the sole batch
contains all final outputs. Hence the workshop has raw bad family
\begin{equation}
 \mathcal B_{\mathfrak W}:=\allowbreak \mathcal B_{L}^{\mathrm{RS}}(()).
 \label{eq:workshop-rs-overall-families}
\end{equation}

\emph{Bound on bad supports.} Every support in an input-batch family is nonempty, and the
sets \(\allowbreak \mathsf{copies}_{j-1}^{\mathrm{raw}}(I,v)\) are disjoint. A union in
Eq.~\eqref{eq:workshop-rs-recursive-family} therefore determines
\(T\) and each \(S_v\) uniquely. All batches at one level
have the same construction with different raw labels, so the
support sum
\(\allowbreak w_{j}^{\mathrm{RS}}(x):=\sum_{S\in\allowbreak \mathcal B_{j}^{\mathrm{RS}}(I)}x^{|S|}\)
is independent of \(I\). Consequently,
\begin{equation*}
 \allowbreak w_{0}^{\mathrm{RS}}(x)=x,\qquad
 \allowbreak w_{j}^{\mathrm{RS}}(x)=\binom{\allowbreak N_{\mathrm{in},j}}{j+1}\allowbreak w_{j-1}^{\mathrm{RS}}(x)^{j+1}.
\end{equation*}
Since \(\allowbreak N_{\mathrm{in},j}=O(j[\log(j+2)]^3)\), the positive constant \(\allowbreak c_{\mathrm{RS}}\)
defined by
\begin{equation}
 \log\allowbreak c_{\mathrm{RS}}:=\sum_{j=1}^{\infty}
                 \frac{\log\binom{\allowbreak N_{\mathrm{in},j}}{j+1}}{(j+1)!}
 \label{eq:workshop-rs-beta}
\end{equation}
is finite: the numerator is \(O(j\log(j+2))\), whereas the
denominator is factorial. Unrolling the exact recurrence gives
\begin{equation*}
 \allowbreak w_{L}^{\mathrm{RS}}(x)=\left[x\exp\!\left(
          \sum_{j=1}^L\frac{\log\binom{\allowbreak N_{\mathrm{in},j}}{j+1}}{(j+1)!}
                         \right)\right]^{(L+1)!}
          \leq(\allowbreak c_{\mathrm{RS}} x)^{(L+1)!}.
\end{equation*}
Consequently, the workshop bad family satisfies
\begin{equation}
 \sum_{S\in\mathcal B_{\mathfrak W}}x^{|S|}
       \leq(\allowbreak c_{\mathrm{RS}} x)^{(L+1)!},
 \qquad 0\leq x\leq\allowbreak c_{\mathrm{RS}}^{-1}.
 \label{eq:workshop-rs-enumerator}
\end{equation}
Combining this estimate with
Eq.~\eqref{eq:workshop-weight-enumerator} bounds the probability
of a bad raw support for the entire output batch. For fixed
\(0<x<\allowbreak c_{\mathrm{RS}}^{-1}\), the bound decreases exponentially in
\((L+1)!\).

\emph{Space and time overhead.} Use the parallel arrangement and elementary-gate schedules of
Ref.~\cite[Sec.~5.4.3]{NP25full}, with unrestricted routing.

The maximum number of live qubits, including the ancillas used in distillation, is
\(O(N_{\mathrm{in}})\). The schedule at level \(j\) has depth
at most \(O(j^3[\log(j+2)]^3)\); summing over the levels gives
\begin{align}
 \text{space per output}
   &=O\!\left(\frac{N_{\mathrm{in}}}{N_{\mathrm{out}}}\right)
     =O\!\left(\prod_{j=1}^L3r_j^3\right)
     =\exp\{O(L\log\log(L+2))\},\nonumber\\
 \text{time}
   &=O\!\left(L^4[\log(L+2)]^3\right).
 \label{eq:workshop-rs-level-resources}
\end{align}
Space is divided by the number of final copies; time is the circuit depth
required to complete the entire workshop.

For fixed \(0<x<\allowbreak c_{\mathrm{RS}}^{-1}\) and a target probability
\(0<\varepsilon<1\), choose the least \(L\geq1\) such that
\begin{equation}
 (\allowbreak c_{\mathrm{RS}} x)^{(L+1)!}\leq\varepsilon.
 \label{eq:workshop-rs-target-level}
\end{equation}
The probability of a bad raw support is then at most
\(\varepsilon\). For sufficiently small \(\varepsilon\),
minimality gives
\begin{equation*}
 L!\log\frac1{\allowbreak c_{\mathrm{RS}} x}<\log\frac1\varepsilon
       \leq(L+1)!\log\frac1{\allowbreak c_{\mathrm{RS}} x}.
\end{equation*}
Set \(s_\varepsilon:=\log\log(1/\varepsilon)\).
Stirling's formula yields
\(s_\varepsilon=\Theta(L\log(L+2))\), or equivalently
\(L=\Theta(s_\varepsilon/\log s_\varepsilon)\).
Substituting this level count into
Eq.~\eqref{eq:workshop-rs-level-resources} gives
\begin{align}
 \text{space per output}
   &=\exp\!\left\{O\!\left(
       \frac{s_\varepsilon\log\log s_\varepsilon}
            {\log s_\varepsilon}\right)\right\}
     =[\log(1/\varepsilon)]^{o(1)},\nonumber\\
 \text{time}
   &=O\!\left(\frac{s_\varepsilon^4}{\log s_\varepsilon}\right),
 \qquad\varepsilon\to0.
 \label{eq:workshop-rs-target-resources}
\end{align}
The constants may depend on the fixed \(x\) and implementation,
but not on \(\varepsilon\). Multiplying these two costs also
gives a spacetime cost per output of
\([\log(1/\varepsilon)]^{o(1)}\). The probability bound applies
to the entire batch of \(N_{\mathrm{out}}\) copies, whose size
increases with the chosen number of levels.

\endgroup

\subsection{Intermediate compiled circuits}
\begingroup
\tcbset{use color stack,lines before break=4}

\label{subsec:intermediate-compiled-circuits}

We separate compilation with ideal magic states from their supply
by noisy preparations and distillation. The first circuit fixes the
target logical computation. The second replaces each ideal supply
layer by a magic-state factory circuit. Specifying both circuits also specifies which
physical outcomes contribute to each requested classical output.

For simplicity, assume that only one kind of magic state is used:
the pure \(m\)-qubit state \(\sigma\) of
Subsection~\ref{subsec:magic-state-distillation}. Protocols may use
several kinds of magic states to improve efficiency.

\begin{definition}[Classical interfaces and circuit resources]
\label{def:magic-classical-circuit-resources}
A generalized dynamic circuit \(\mathfrak C\) is
\emph{classical-in-classical-out} if its root and every leaf have
empty assigned quantum support. Its classical input is a fixed
parameter selecting the circuit, and its classical output is its
leaf label, or a specified function of that label.
Write \(V(\mathfrak C)\) and
\(V_{\mathrm{leaf}}(\mathfrak C)\) for the vertex and leaf sets of
its adaptive branch tree. Extend the depth notation of
Definition~\ref{def:gadget-uniform-leaf-depth} to unequal path lengths by taking the maximum. Its width and depth are
\begin{equation}
 \allowbreak \operatorname{width}(\mathfrak C):=\max_{v\in V(\mathfrak C)}|Q_v|,
 \qquad
 \allowbreak \operatorname{depth}(\mathfrak C):=\max_{\mu\in V_{\mathrm{leaf}}(\mathfrak C)}\allowbreak \lvert p_\mu\rvert.
 \label{eq:magic-circuit-width-depth}
\end{equation}
Here \(\allowbreak \lvert p_\mu\rvert\) is the
number of edges on the complete root-to-leaf path
\(p_\mu\). Each edge corresponds to one layer, as in
Definition~\ref{def:generalised-dynamic-circuit}.
\end{definition}

For each circuit \(\mathfrak C_j\) below, write \(\allowbreak T_{j}\) for its
vertex-time map, \(\allowbreak Q_{v}^{(j)}\) for its vertex supports, and
\(p_\mu^{(j)}\) for its complete path to \(\mu\), whose ideal map is
\(\allowbreak \mathcal P_{p_{\mu}^{(j)}}^{\mathrm{id}}\).

For a classical-in-classical-out target \(\mathfrak C_0\), the
ideal path map \(\allowbreak \mathcal P_{p_{\mu}^{(0)}}^{\mathrm{id}}:\mathbb C\to\mathbb C\) gives
\begin{equation}
 \allowbreak p_{\mu}^{\mathrm{tar}}:=\allowbreak \mathcal P_{p_{\mu}^{(0)}}^{\mathrm{id}}(1),\qquad
 \sum_{\mu\in V_{\mathrm{leaf}}(\mathfrak C_0)}\allowbreak p_{\mu}^{\mathrm{tar}}=1.
 \label{eq:magic-target-distribution}
\end{equation}
The empty quantum input makes this distribution independent of
any initial physical state used to implement the circuit.

Fix a workshop \(\mathfrak W\) with target \(\sigma\) and
copy counts \(N_{\mathrm{in}}\) and \(N_{\mathrm{out}}\).
For a partition \(\allowbreak \mathsf{copyPart}\) into \(N_{\mathrm{out}}\)
identified \(m\)-qubit copy supports, let
\(\mathtt P_{\sigma_{\allowbreak \mathsf{copyPart}}}\) be the generalized
\emph{magic-state creation gate}. It has empty input support,
output support \(\bigsqcup_{R\in\allowbreak \mathsf{copyPart}}R\), outcome set
\(\{*\}\), and branch map
\begin{equation}
 \mathcal M_{\mathtt P_{\sigma_{\allowbreak \mathsf{copyPart}}},*}(z)
       :=z\sigma_{\allowbreak \mathsf{copyPart}},\qquad z\in\mathbb C.
 \label{eq:magic-state-creation-gate}
\end{equation}
Here \(\sigma_{\allowbreak \mathsf{copyPart}}\) is the product target state defined
in Subsection~\ref{subsec:magic-state-distillation}.
For a logical qubit label \(q\), let \(\mathtt I_q\) denote the
generalized identity gate with input and output \(\{q\}\),
outcome set \(\{*\}\), and branch map \(X\mapsto X\) on
\(\mathcal L(\mathcal H_{\{q\}})\).

\begin{definition}[Ideal-magic compiled circuit]
\label{def:ideal-magic-compiled-circuit}
Let \(\mathfrak C_0\) be classical-in-classical-out.
An \emph{ideal-magic compiled circuit} for \(\mathfrak C_0\) is a
classical-in-classical-out
generalized dynamic circuit \(\mathfrak C_1\), together with a surjection
\[
 \allowbreak \chi_{1\to0}:V_{\mathrm{leaf}}(\mathfrak C_1)
                    \longrightarrow V_{\mathrm{leaf}}(\mathfrak C_0)
\]
such that
\begin{equation}
 \allowbreak \mathcal P_{p_{\mu}^{(0)}}^{\mathrm{id}}
   =\sum_{\nu:\,\allowbreak \chi_{1\to0}(\nu)=\mu}\allowbreak \mathcal P_{p_{\nu}^{(1)}}^{\mathrm{id}}
 \quad\text{for every }\mu\in V_{\mathrm{leaf}}(\mathfrak C_0).
 \label{eq:magic-ideal-compilation-equivalence}
\end{equation}
Every layer is designated as either a
\emph{computation layer}, whose gates are generalized gates, or an
\emph{ideal-magic layer}. At an ideal-magic vertex \(u\), choose
\(\allowbreak n_{\mathrm{batch},u}\geq1\) batches with copy partitions
\(\allowbreak \mathsf{copyPart}_{\mathrm{out},u,j}\), \(j\in[n_{\mathrm{batch},u}]\), each
containing \(N_{\mathrm{out}}\) identified copies. Their supports
\begin{equation}
 \allowbreak Q_{\mathrm{batch},u,j}:=\bigsqcup_{R\in\allowbreak \mathsf{copyPart}_{\mathrm{out},u,j}}R
 \label{eq:magic-layer-batch-supports}
\end{equation}
are pairwise disjoint and disjoint from the input support
\(\allowbreak Q_{u}^{(1)}\). Define the support of all magic-state creation
operations at \(u\) by
\begin{equation}
 \allowbreak Q_{\mathrm{mag},u}:=\bigsqcup_{j=1}^{\allowbreak n_{\mathrm{batch},u}}\allowbreak Q_{\mathrm{batch},u,j}.
 \label{eq:ideal-magic-operation-support}
\end{equation}
Identity gates retain the qubits in
\(\allowbreak Q_{u}^{(1)}\).
Using distinct location labels for batch creation and qubit
retention, specify the vertex circuit by
\begin{align}
 \allowbreak C_{u}^{(1)}&=(\allowbreak L_{u}^{(1)},\allowbreak T_{u}^{(1)},\allowbreak \mathtt M_{u,\bullet}^{(1)}),\nonumber\\
 \allowbreak L_{u}^{(1)}&:=\{\ell^{\mathrm{mag}}_{u,j}:j\in[n_{\mathrm{batch},u}]\}
      \sqcup\{\ell^{\mathrm{id}}_{u,q}:q\in
        \allowbreak Q_{u}^{(1)}\},\nonumber\\
 \allowbreak T_{u}^{(1)}(\ell)&:=\allowbreak T_{1}(u)+1\qquad(\ell\in \allowbreak L_{u}^{(1)}),\nonumber\\
 \allowbreak \mathtt M_{u,\ell^{\mathrm{mag}}_{u,j}}^{(1)}
      &:=\mathtt P_{\sigma_{\allowbreak \mathsf{copyPart}_{\mathrm{out},u,j}}}
                             \qquad(j\in[n_{\mathrm{batch},u}]),\nonumber\\
 \allowbreak \mathtt M_{u,\ell^{\mathrm{id}}_{u,q}}^{(1)}
      &:=\mathtt I_q\qquad(q\in
        \allowbreak Q_{u}^{(1)}).
 \label{eq:ideal-magic-vertex-circuit-data}
\end{align}
The layer has a unique outcome and output support
\(\allowbreak Q_{u}^{(1)}\cup \allowbreak Q_{\mathrm{mag},u}\).

\end{definition}

 Equation~\eqref{eq:magic-ideal-compilation-equivalence}
is an exact compilation requirement. We assume such a compilation
is given; an arbitrary finite gate library need not compile every
generalized circuit exactly.

To replace the supply layer at
an ideal-magic vertex \(u\), set \(\allowbreak n_{\mathrm{batch}}=\allowbreak n_{\mathrm{batch},u}\), its number of
workshop output batches. Each available noisy preparation
has target \(\sigma^{\otimes \allowbreak N_{\mathrm{copy}}}\), with \(\allowbreak N_{\mathrm{copy}}\geq1\) copies of the
\(m\)-qubit state. Thus \(\allowbreak N_{\mathrm{copy}}\) counts copies, while \(m\) counts qubits
per copy. The \(N_{\mathrm{in}}\) inputs of one workshop must come
from distinct noisy-preparation occurrences. This condition permits
use of the joint indexed bound of Corollary~\ref{cor:lep-conditional-joint-probability-of-indexed-bad-gadgets} even when different copies from one
preparation have correlated errors.

\begin{proposition}[Assignment of raw copies]
\label{prop:magic-raw-copy-assignment}
There is an assignment of all \(n_{\mathrm{batch}}N_{\mathrm{in}}\) workshop inputs
to distinct output copies of
\begin{equation}
 \allowbreak n_{\mathrm{prep}}:=\max\{N_{\mathrm{in}},
                            \lceil n_{\mathrm{batch}}N_{\mathrm{in}}/\allowbreak N_{\mathrm{copy}}\rceil\}
 \label{eq:magic-raw-preparation-count}
\end{equation}
noisy preparations, such that each workshop uses distinct
preparations and each preparation supplies at most \(\allowbreak N_{\mathrm{copy}}\) copies.

\end{proposition}

\begin{proof}
Number workshops by  \(j\in[n_{\mathrm{batch}}]\)
and their inputs by  \(s\in[N_{\mathrm{in}}]\).
Assign input \((j,s)\) to preparation
\(1+\bigl(((j-1)N_{\mathrm{in}}+s-1)\bmod n_{\mathrm{prep}}\bigr)\),
using a fresh output slot of that preparation.

Each workshop uses distinct residues
because \(\allowbreak n_{\mathrm{prep}}\geq N_{\mathrm{in}}\). Each residue occurs
at most \(\lceil n_{\mathrm{batch}}N_{\mathrm{in}}/\allowbreak n_{\mathrm{prep}}\rceil\leq \allowbreak N_{\mathrm{copy}}\)
times.
\end{proof}

We now specify the generalized circuit that supplies the magic
batches at an ideal-magic vertex \(u\).

For each
\(j\in[n_{\mathrm{batch}}]\), construct \(\mathfrak W_{u,j}\) by a
single injective relabeling of all qubits of the template workshop
\(\mathfrak W\). First map its output copies to the prescribed copies
in \(\mathsf{copyPart}_{\mathrm{out},u,j}\), respecting the
identification of each copy's qubits with the target state. Give every
remaining template qubit a fresh label outside \(Q_u^{(1)}\), all
prescribed output supports, and the other workshops' labels. The
images of the template input copies form
\(\mathsf{copyPart}_{\mathrm{in},u,j}\). Any shared input and
output labels of the template are thus preserved within the copy.

Use the assignment of Proposition~\ref{prop:magic-raw-copy-assignment}
to place each workshop input support in its assigned preparation slot.
Give unused slots fresh \(m\)-qubit supports, disjoint from one another,
the workshops, and \(Q_u^{(1)}\). For each
\(k\in[n_{\mathrm{prep}}]\), the supports of its \(N_{\mathrm{copy}}\)
slots form \(\mathsf{copyPart}_{\mathrm{raw},u,k}\).
Define the total raw support and the unused raw support by
\begin{align}
 \allowbreak Q_{\mathrm{raw},u}
   &:=\bigsqcup_{k=1}^{\allowbreak n_{\mathrm{prep}}}
                      \bigsqcup_{R\in\allowbreak \mathsf{copyPart}_{\mathrm{raw},u,k}}R,\nonumber\\
 \allowbreak Q_{\mathrm{unused},u}&:=\allowbreak Q_{\mathrm{raw},u}\setminus
          \bigsqcup_{j=1}^{\allowbreak n_{\mathrm{batch}}}\bigsqcup_{R\in\allowbreak \mathsf{copyPart}_{\mathrm{in},u,j}}R.
 \label{eq:magic-factory-raw-supports}
\end{align}

Pad  the shorter paths of each workshop
with explicit identity gates on the final output registers so that every path has depth
\(\allowbreak \operatorname{depth}(\mathfrak W)\). The labels of the
raw and final copy supports respect each copy's specified
identifications with the target's \(m\) qubits.

We build the replacement from the following generalized circuits,
with component times starting at zero. The serial and parallel
compositions below are those of
Definitions~\ref{def:generalised-serial-composition}
and~\ref{def:generalised-parallel-composition}.
\begin{enumerate}
 \item The \emph{raw magic-state generation layer}, viewed as
 a one-step circuit \(\allowbreak \mathfrak C_{\mathrm{raw},u}\), consists of
 \(\mathtt P_{\sigma_{\allowbreak \mathsf{copyPart}_{\mathrm{raw},u,k}}}\) for
 \(k\in[n_{\mathrm{prep}}]\) and \(\mathtt I_q\) for
 \(q\in \allowbreak Q_{u}^{(1)}\). Its unique outcome leads to a leaf
 \(\pi_u\), with input and output supports
 \(\allowbreak Q_{u}^{(1)}\) and \(\allowbreak Q_{u}^{(1)}\sqcup \allowbreak Q_{\mathrm{raw},u}\), respectively.
 The preparation gates have the intended maps of
 Eq.~\eqref{eq:generalised-preparation-map}; their implementations
 will be noisy state-preparation gadgets.

 \item To run the \emph{distillation workshops}
 \(\mathfrak W_{u,j}\) while retaining the other qubits, let
 \(\allowbreak \mathfrak C_{\mathrm{id},u}\) be the one-step circuit consisting of
 \(\mathtt I_q\) for every \(q\in \allowbreak Q_{u}^{(1)}\sqcup \allowbreak Q_{\mathrm{unused},u}\).
 Define
 \begin{equation}
  \allowbreak \mathfrak C_{\mathrm{dist},u}
    :=\allowbreak \mathfrak C_{\mathrm{id},u}\otimes\mathfrak W_{u,1}\otimes\cdots
               \otimes\mathfrak W_{u,\allowbreak n_{\mathrm{batch}}},
  \label{eq:magic-parallel-distillation-circuit}
 \end{equation}
 taking the parallel compositions successively from left to right.
 Parallel composition extends the identity gates
 through the workshop execution. Its input is
 \(\allowbreak Q_{u}^{(1)}\sqcup \allowbreak Q_{\mathrm{raw},u}\), and every leaf has
 output \(\allowbreak Q_{u}^{(1)}\sqcup \allowbreak Q_{\mathrm{mag},u}\sqcup \allowbreak Q_{\mathrm{unused},u}\).
 The disjoint register choices make each parallel composition
 valid; every complete path has length \(\allowbreak \operatorname{depth}(\mathfrak W)\).

 \item The \emph{cleanup layer}, viewed as a one-step circuit
 \(\allowbreak \mathfrak C_{\mathrm{clean},u}\), consists of the destructive measurements
 \(\mathtt Z_q\) of
 Eq.~\eqref{eq:generalised-destructive-measurement-map} for
 \(q\in \allowbreak Q_{\mathrm{unused},u}\), and \(\mathtt I_q\) for
 \(q\in \allowbreak Q_{u}^{(1)}\sqcup \allowbreak Q_{\mathrm{mag},u}\).
 Its input is \(\allowbreak Q_{u}^{(1)}\sqcup \allowbreak Q_{\mathrm{mag},u}\sqcup \allowbreak Q_{\mathrm{unused},u}\),
 and every outcome has output \(\allowbreak Q_{u}^{(1)}\cup \allowbreak Q_{\mathrm{mag},u}\).
\end{enumerate}

First form \(\allowbreak \mathfrak C_{\mathrm{dist},u}\circ_{\pi_u}\allowbreak \mathfrak C_{\mathrm{raw},u}\).
Then attach a fresh copy of \(\allowbreak \mathfrak C_{\mathrm{clean},u}\) at each of its
leaves by serial composition at that leaf. This defines the
\emph{magic-state factory circuit}, denoted by
\(\allowbreak \mathfrak C_{\mathrm{fac},u}\), which satisfies
\begin{equation}
 \allowbreak \operatorname{depth}(\allowbreak \mathfrak C_{\mathrm{fac},u})=\allowbreak \operatorname{depth}(\mathfrak W)+2.
 \label{eq:magic-factory-block-composition}
\end{equation}
All its complete paths have this depth.
Each attachment matches the preceding output support to the next
input support. Lemmas~\ref{lem:generalised-serial-composition}
and~\ref{lem:generalised-parallel-composition} therefore ensure
that \(\allowbreak \mathfrak C_{\mathrm{fac},u}\) is a generalized dynamic circuit.
It retains the input qubits \(\allowbreak Q_{u}^{(1)}\) and has the same final
support \(\allowbreak Q_{u}^{(1)}\cup \allowbreak Q_{\mathrm{mag},u}\) as the ideal-magic layer.

\begin{definition}[Noisy-magic compiled circuit]
\label{def:noisy-magic-compiled-circuit}

Given an ideal-magic compiled circuit \(\mathfrak C_1\)
and a magic-state factory circuit \(\allowbreak \mathfrak C_{\mathrm{fac},u}\) for each
ideal-magic vertex \(u\), a \emph{noisy-magic compiled circuit}
\(\mathfrak C_2\) is constructed as follows.

Write \(\allowbreak V_{1,\mathrm{int}}\) for the internal vertex set of
\(\mathfrak C_1\), let \(r_1\) be its root, and set
\(\allowbreak n_{\mathrm{int}}:=|\allowbreak V_{1,\mathrm{int}}|\). Choose an ordering
\begin{equation}
 u_1,u_2,\ldots,\allowbreak u_{n_{\mathrm{int}}},
 \label{eq:magic-compiled-internal-vertex-order}
\end{equation}
with \(u_1=r_1\) and every internal vertex preceding its proper
internal descendants.

For each computation vertex \(u\), let \(\allowbreak \mathfrak C_{\mathrm{comp},u}^{(1)}\)
be the one-step generalized circuit with layer \(\allowbreak C_{u}^{(1)}\)
and one leaf for each layer outcome. Thus
\(\allowbreak \mathfrak C_{\mathrm{comp},u}^{(1)}\) and \(\allowbreak C_{u}^{(1)}\) represent the same circuit
in dynamic and static form, respectively. Associate each such leaf
with the corresponding child of \(u\) in \(\mathfrak C_1\).
For an ideal-magic vertex \(u\), associate every leaf of
\(\allowbreak \mathfrak C_{\mathrm{fac},u}\), including shortage leaves, with the unique
child of \(u\).

Initialize the partial circuit by
\begin{equation}
 \allowbreak \mathfrak C_{\mathrm{part}}^{(1)}:=
 \begin{cases}
  \allowbreak \mathfrak C_{\mathrm{comp},u_1}^{(1)},&u_1\text{ is a computation vertex},\\
  \allowbreak \mathfrak C_{\mathrm{fac},u_1},&u_1\text{ is an ideal-magic vertex},
 \end{cases}
 \label{eq:magic-compiled-initial-circuit}
\end{equation}
where the selected component is translated using
Definition~\ref{def:circuit-time-translation} so that its root time is
\(T_1(r_1)\).
For \(j=2,\ldots,\allowbreak n_{\mathrm{int}}\), let \(\Lambda_j\) be the set of
leaves of \(\allowbreak \mathfrak C_{\mathrm{part}}^{(j-1)}\) associated with \(u_j\).
List these leaves in any order as
\(\lambda_{j,1},\ldots,\lambda_{j,\allowbreak n_{\mathrm{leaf},j}}\), where
\(\allowbreak n_{\mathrm{leaf},j}:=|\Lambda_j|\). Set
\(\allowbreak \mathfrak C_{\mathrm{part}}^{(j,0)}:=\allowbreak \mathfrak C_{\mathrm{part}}^{(j-1)}\), and for
\(k=1,\ldots,\allowbreak n_{\mathrm{leaf},j}\) form
\begin{equation}
 \allowbreak \mathfrak C_{\mathrm{part}}^{(j,k)}:=
 \begin{cases}
  \allowbreak \mathfrak C_{\mathrm{comp},u_j}^{(1)}\circ_{\lambda_{j,k}}\allowbreak \mathfrak C_{\mathrm{part}}^{(j,k-1)},
      &u_j\text{ is a computation vertex},\\
  \allowbreak \mathfrak C_{\mathrm{fac},u_j}\circ_{\lambda_{j,k}}\allowbreak \mathfrak C_{\mathrm{part}}^{(j,k-1)},
      &u_j\text{ is an ideal-magic vertex}.
 \end{cases}
 \label{eq:magic-compiled-forward-serial-recursion}
\end{equation}
Each serial composition is that of
Definition~\ref{def:generalised-serial-composition}, using a
fresh component copy and the time translation of
Definition~\ref{def:circuit-time-translation}. Give the new
leaves the child associations specified above, and retain all other
leaf associations. Set
\(\allowbreak \mathfrak C_{\mathrm{part}}^{(j)}:=\allowbreak \mathfrak C_{\mathrm{part}}^{(j,\allowbreak n_{\mathrm{leaf},j})}\).
After incorporating all internal vertices, define
\begin{equation}
 \mathfrak C_2:=\allowbreak \mathfrak C_{\mathrm{part}}^{(\allowbreak n_{\mathrm{int}})}.
 \label{eq:magic-compiled-final-circuit}
\end{equation}
Its leaves are associated with terminal vertices of
\(\mathfrak C_1\). These associations define
\begin{equation}
 \allowbreak \chi_{2\to1}:V_{\mathrm{leaf}}(\mathfrak C_2)
      \longrightarrow V_{\mathrm{leaf}}(\mathfrak C_1),
 \qquad \allowbreak \chi_{2\to1}(\lambda):=\text{the vertex associated with }\lambda.
 \label{eq:magic-factory-leaf-projection}
\end{equation}
Workshop and cleanup records select operations within each
magic-state factory circuit. The retained computation outcomes
select the subsequent computation.

\end{definition}

The ordering ensures that the parent of \(u_j\) has already
been processed when step \(j\) begins. Each leaf associated with
\(u_j\) has support \(\allowbreak Q_{u_j}^{(1)}\), which matches the input
of its computation vertex circuit or magic-state factory circuit.
Serial composition is therefore valid at every attachment.
Induction shows that after step \(j\), the leaves are associated
with unprocessed vertices or original terminal vertices. After
step \(\allowbreak n_{\mathrm{int}}\), all are terminal, and \(\mathfrak C_2\) is
classical-in-classical-out.

\begin{definition}[Compilation compatible with a gadget library]
\label{def:magic-library-compatible-compilation}
Let \(\mathsf{ctypeLib}\) be a code-type library on a finite
physical qubit set \(Q\), and let \(\mathsf{gadgetLib}\) be
a gadget library on \(Q\) relative to \(\mathsf{ctypeLib}\),
as in Definitions~\ref{def:code-type-library}
and~\ref{def:gadget-library}.
A compilation
\((\mathfrak C_0,\mathfrak C_1,\mathfrak C_2,\allowbreak \chi_{1\to0},\allowbreak \chi_{2\to1})\)
is \emph{compatible with \(\mathsf{gadgetLib}\)} if
\(\mathfrak C_2\), equipped with a block array at every vertex
and a chosen gadget at every logical location, satisfies
Definition~\ref{def:library-compatible-dynamic-circuit} relative
to \((\mathsf{ctypeLib},\mathsf{gadgetLib})\).
In each magic-state factory circuit, the raw-preparation
locations are
assigned noisy state-preparation gadgets with intended target
\(\sigma_{\allowbreak \mathsf{copyPart}_{\mathrm{raw},u,k}}\). Every other location in that
sub-circuit is assigned a fault-tolerant gadget for its specified
generalized gate.
\end{definition}

Assume that the compilation is compatible with the chosen gadget
library. The interface conditions match the full block arrays along every logical
edge of \(\mathfrak C_2\).
For the correctness results of
Subsection~\ref{subsec:magic-correctness-of-simulation}, also assume
that the root block array of \(\mathfrak C_2\) is empty, as in
Definition~\ref{def:classical-in-circuit}, and
that each gadget assigned to a copied computation location satisfies
Definition~\ref{def:fault-tolerant-gate-gadget} for its intended gate.
A root block with no logical qubits would satisfy the empty
logical input condition. The proof uses an initial physical
interface with no encoded blocks.

The noisy entries' intended logical channels still prepare their
exact targets. Consequently, if
\(\varnothing\in\operatorname{Avoid}(\mathcal B_{\mathfrak W})\),
the ideal circuit \(\mathfrak C_2\) prepares the correct magic
batches with certainty. Summing its internal workshop outcomes and
using Eq.~\eqref{eq:workshop-branch-factorization} gives
\begin{equation}
 \sum_{\lambda:\,\allowbreak \chi_{2\to1}(\lambda)=\nu}\allowbreak \mathcal P_{p_{\lambda}^{(2)}}^{\mathrm{id}}
      =\allowbreak \mathcal P_{p_{\nu}^{(1)}}^{\mathrm{id}}.
 \label{eq:magic-noisy-compilation-ideal-equivalence}
\end{equation}
The definition requires a continuation for every magic-state factory leaf, so
\(\allowbreak \chi_{2\to1}\) is defined even on a failed replacement. The circuit-tree
construction copies all subsequent computation branches at each
replacement leaf; hence \(\allowbreak \chi_{2\to1}\) is surjective as a map of formal leaves.

Apply Definition~\ref{def:gadget-simulation-of-dynamic-circuit} to
\(\mathfrak C_2\), obtaining the physical simulation
\(\mathfrak C_{\mathrm{sim}}\). Its physical-to-logical leaf map is
\(\chi\circ\omega_{\mathrm{sim}}\), as in
Lemma~\ref{lem:gadget-simulation-well-defined}. The requested
classical output is therefore
\begin{equation}
 \allowbreak \chi_{\mathrm{out}}:=\allowbreak \chi_{1\to0}\circ \allowbreak \chi_{2\to1}\circ\chi\circ\omega_{\mathrm{sim}}:
 V_{\mathrm{leaf}}(\mathfrak C_{\mathrm{sim}})
                   \longrightarrow V_{\mathrm{leaf}}(\mathfrak C_0).
 \label{eq:magic-physical-output-map}
\end{equation}
All logical padding identities, routing, unused-copy measurements, and memory gadgets
are counted among the locations of \(\mathfrak C_2\).

\endgroup

\subsection{Correctness of simulation}
\begingroup
\tcbset{use color stack,lines before break=4}

\label{subsec:magic-correctness-of-simulation}

The factory analysis uses the decoupling identities in
Theorem~\ref{the:dg-correctness-and-closure} and the workshop input-support
criterion in Definition~\ref{def:distillation-workshop}.
For each copied magic-state factory, we first bound two failure contributions:
failures of the primary gadget conditions, and events where the raw copies
without guaranteed logical accuracy contain a bad support of the workshop.
We then show that factories satisfying the stated fault-support conditions
retain the computation state and supply the exact target batches.
Finally, the layer outcome bound converts these conditional guarantees
into a total-variation estimate for the final classical output, including
executions with shortages.

Fix a classical-in-classical-out target \(\mathfrak C_0\), a
library-compatible compilation
\((\mathfrak C_0,\mathfrak C_1,\mathfrak C_2,\allowbreak \chi_{1\to0},\allowbreak \chi_{2\to1})\),
and its physical gadget simulation \(\mathfrak C_{\mathrm{sim}}\),
as in Subsection~\ref{subsec:intermediate-compiled-circuits}.
Every copied computation location is assigned a fault-tolerant
gadget for its intended generalized gate. Use the standing noise
and circuit assumptions of
Subsection~\ref{subsec:logical-error-setup} for
\(\mathfrak C^{\mathrm L}=\mathfrak C_2\). The root block array is
empty, as required by Definition~\ref{def:classical-in-circuit}. In particular, fix any normalized
initial physical and environment state \(\allowbreak \Omega_0\)
independently of the sampled support \(F\), and fix an allowed
adversarial strategy. Assume all ideal physical instrument components
are nonzero, as required by the Pauli-fault expansion. Every primary bad-support family \(\mathcal B_{\mathfrak C_G}\) is canonical and admits
the branch-location equivalences of
Definition~\ref{def:setup-branch-location-equivalences}, with a
reference-path support bound \(\epsilon_G\) as in
Theorem~\ref{thm:lep-conditional-probability-of-bad-gadget}.

For every raw noisy preparation \(G\), its primary bad-support family and
each supplementary bad-support family
\(\mathcal B_{\mathfrak C_G,i}\) used to certify a raw copy
are canonical and admit the same reference leaf and branch-location
bijections. Their union therefore has these equivalences as well.
Choose \(\epsilon_{G,i}\) satisfying
Eq.~\eqref{eq:lep-indexed-reference-enumerator-bound} for that union.
These hypotheses allow the conditional indexed bounds of
Corollaries~\ref{cor:lep-conditional-probability-of-indexed-bad-gadget}
and~\ref{cor:lep-conditional-joint-probability-of-indexed-bad-gadgets}
to be applied to the raw preparations.

At every copied computation layer, assume that the effect operators
of each gadget's intended logical instrument are linearly independent,
as required by
Theorem~\ref{thm:correctness-of-logical-outcome-distribution}.
This assumption is used for the comparison of computation outcomes.

Each internal vertex \(u\) of \(\mathfrak C_1\) is represented
by a logical component: \(\allowbreak \mathfrak C_{\mathrm{comp},u}^{(1)}\) for a computation
vertex, or \(\allowbreak \mathfrak C_{\mathrm{fac},u}\) for an ideal-magic vertex. The
construction in Definition~\ref{def:noisy-magic-compiled-circuit}
initializes the partial circuit with the component for the root of
\(\mathfrak C_1\). For each later vertex \(u\), it attaches a
fresh copy of the corresponding component at every current leaf
associated with \(u\). Serial composition identifies each copied
component's root with its attachment leaf. This vertex is therefore
the entrance to that component copy in \(\mathfrak C_2\).
Writing \(\allowbreak V_{2,\mathrm{int}}\) for the internal vertices of
\(\mathfrak C_2\), define
\begin{equation}
 \mathsf{roots}(u):=
 \{\widetilde u\in \allowbreak V_{2,\mathrm{int}}:
       \text{a component for }u\text{ starts at }\widetilde u\}.
 \label{eq:magic-copied-component-roots}
\end{equation}
For the root of \(\mathfrak C_1\), this set consists of the root
of the initial component, which is also the root of \(\mathfrak C_2\).
For a later vertex, it consists of the attachment leaves associated
with \(u\) when its components are inserted.

The set \(\mathsf{roots}(u)\) collects the entrances of all
component copies representing the same original vertex \(u\).
The incoming history selects one of these entrances when \(u\)
is reached. We choose the error budgets below uniformly over the
copies, so that the bound applies at whichever entrance is selected.

For each output copy \(R\) of a raw noisy preparation \(G\), specify
an index \(i(G,R)\in I_G\) whose logical family is
\begin{equation}
 \mathcal B^{\mathrm L}_{\mathfrak C_G,i(G,R)}
       =\{\{q\}:q\in R\}.
 \label{eq:magic-copy-logical-certificate}
\end{equation}
Avoiding this logical family forces the chosen logical noise map
to have support disjoint from \(R\). Hence, when the physical fault
support is \(i(G,R)\)-good, the decoded logical output in each
Pauli-fault term has the target factor \(\sigma_R\), even if other
copies from \(G\) are noisy. The supplementary condition is
additional to the primary condition: the latter protects the
encoding, while the indexed condition certifies this copy's logical
value. The indexed bound \(\epsilon_{G,i(G,R)}\) is the one
specified in the setup above.

Fix an ideal-magic vertex \(v\) of \(\mathfrak C_1\). Its ideal
layer retains the computation qubits \(\allowbreak Q_{v}^{(1)}\) and creates
\(\allowbreak n_{\mathrm{batch},v}\) batches, each containing \(N_{\mathrm{out}}\) copies
of \(\sigma\). The factory \(\allowbreak \mathfrak C_{\mathrm{fac},v}\) implementing this layer generates
raw copies, runs \(\allowbreak n_{\mathrm{batch},v}\) workshops in parallel, and measures the
unused raw copies in its cleanup layer.

A single workshop \(\mathfrak W\) takes
\(N_{\mathrm{in}}\) raw copies and returns
\(N_{\mathrm{out}}\) final copies. When a multilevel protocol is
used, \(\mathfrak W\) includes every distillation level from these
raw inputs to the final output batch, together with its internal
measurement records and any rejection or shortage branches.
Its family \(\mathcal B_{\mathfrak W}\) consists of sets of
original raw-input copy labels. It certifies the final output batch
of this entire workshop.

The raw-generation layer uses \(\allowbreak n_{\mathrm{prep}}\) noisy
preparations, each with target \(\sigma^{\otimes \allowbreak N_{\mathrm{copy}}}\), as in
Eq.~\eqref{eq:magic-raw-preparation-count}. Preparation \(k\)
has output-copy partition \(\allowbreak \mathsf{copyPart}_{\mathrm{raw},v,k}\). The assignment of
Proposition~\ref{prop:magic-raw-copy-assignment} selects the
\(N_{\mathrm{in}}\) inputs for workshop \(w\in[n_{\mathrm{batch},v}]\);
these copy supports form \(\allowbreak \mathsf{copyPart}_{\mathrm{in},v,w}\). Each member
\(R\in\allowbreak \mathsf{copyPart}_{\mathrm{in},v,w}\) is an \(m\)-qubit logical support in
\(\mathfrak C_2\), supplied by one of these raw preparations.
The supports assigned to different workshops are disjoint. Within
one workshop, the assigned copies come from distinct preparation
occurrences. One preparation may supply different output copies to
different workshops, so errors between those workshops may be
correlated. Unassigned raw qubits form \(\allowbreak Q_{\mathrm{unused},v}\).

The labeled workshop \(\mathfrak W_{v,w}\) has input partition
\(\allowbreak \mathsf{copyPart}_{\mathrm{in},v,w}\) and output partition
\(\allowbreak \mathsf{copyPart}_{\mathrm{out},v,w}\). Let
\(\iota_{v,w}:\allowbreak \mathsf{copyPart}_{\mathrm{in}}\to\allowbreak \mathsf{copyPart}_{\mathrm{in},v,w}\)
be the copy-label bijection used to form it, preserving the
specified identification of each copy with the target's \(m\) qubits.
Its raw bad-support family is
\begin{equation}
 \allowbreak \mathcal B_{\mathfrak W_{v,w}}:=
       \{\iota_{v,w}(S):S\in\mathcal B_{\mathfrak W}\}
       \subseteq2^{\allowbreak \mathsf{copyPart}_{\mathrm{in},v,w}}.
 \label{eq:magic-labelled-workshop-bad-family}
\end{equation}
Thus a forbidden raw-input pattern of the template workshop is
expressed using the actual copy supports assigned to workshop \(w\).

Choose a factory entrance
\(\widetilde v\in\mathsf{roots}(v)\). Its first logical layer
is the copied raw-generation layer. For
\(R\in\allowbreak \mathsf{copyPart}_{\mathrm{in},v,w}\), let \(\ell_{\widetilde v,w,R}\)
be the logical location of the preparation supplying that copy.
The library assigns a physical noisy-preparation gadget to this
location. Denote that gadget and the index certifying its copy \(R\)
by
\begin{equation}
 G_{\widetilde v,w,R}:=
          \gamma_{\widetilde v}(\ell_{\widetilde v,w,R}),
 \qquad
 i_{\widetilde v,w,R}:=i(G_{\widetilde v,w,R},R).
 \label{eq:magic-raw-copy-gadget-location}
\end{equation}
The subscript \(R\) selects the output copy of this preparation
used by workshop \(w\). For a fixed \(w\), the locations
\(\ell_{\widetilde v,w,R}\), \(R\in\allowbreak \mathsf{copyPart}_{\mathrm{in},v,w}\),
are distinct by the copy assignment above.

On a realized physical path \(p_\mu\), define
\begin{equation}
 F^{\mathrm{raw}}_{\widetilde v,w}
 :=\{R\in\allowbreak \mathsf{copyPart}_{\mathrm{in},v,w}:
       (\widetilde v,\ell_{\widetilde v,w,R})
       \text{ is }i_{\widetilde v,w,R}\text{-bad on }p_\mu\}.
 \label{eq:magic-effective-raw-fault-set}
\end{equation}
This set contains the workshop inputs whose suppliers are indexed-bad;
the indexed guarantee therefore need not fix their logical values.
By Definition~\ref{def:setup-good-bad-gadgets}, indexed badness
means failure to avoid the primary bad-support family or the relevant
supplementary bad-support family. Outside
\(F^{\mathrm{raw}}_{\widetilde v,w}\), the indexed guarantee
supplies the ideal logical factors \(\sigma_R\). The raw copies inside this set can be correlated with one another,
with raw copies assigned to other workshops, and with the decoded
gauge, syndrome, auxiliary physical, and environment registers. If every gadget in the
factory is good with respect to its primary bad-support family, the raw
encodings are protected even for copies in this effective fault set.
If the set also avoids \(\allowbreak \mathcal B_{\mathfrak W_{v,w}}\), the workshop
input-support criterion applies to the decoded raw factors.

For a fixed physical gadget entry \(G\) and certificate index
\(i\), the bound \(\epsilon_{G,i}\) is the same for every copied
occurrence. Corollary~\ref{cor:lep-conditional-probability-of-indexed-bad-gadget}
applies that bound to every positive-probability incoming history.
Thus copying the same gadget and its certificate data leaves the
bound unchanged.

The compilation first copies logical components of
\(\mathfrak C_2\). Definition~\ref{def:magic-library-compatible-compilation}
then permits a compatible physical gadget entry to be chosen at each
logical location. It does not require these physical assignments to
coincide across component copies. Different preparation entries can
therefore have different bounds
\(\epsilon_{G_{\widetilde v,w,R},i_{\widetilde v,w,R}}\).
To cover those permitted choices with one raw-copy bound, set
\begin{equation}
 x_{v,w,R}:=\max_{\widetilde v\in\mathsf{roots}(v)}
              \epsilon_{G_{\widetilde v,w,R},i_{\widetilde v,w,R}}.
 \label{eq:magic-uniform-raw-copy-bound}
\end{equation}
If all copied occurrences supplying \(R\) use the same physical
preparation entry \(G\) and index \(i=i(G,R)\), this reduces to
\begin{equation*}
 x_{v,w,R}=\epsilon_{G,i}.
\end{equation*}
For each support \(S\in\allowbreak \mathcal B_{\mathfrak W_{v,w}}\), the event
\(S\subseteq F^{\mathrm{raw}}_{\widetilde v,w}\) means that all
copies in that forbidden pattern have indexed-bad suppliers.
Their distinct suppliers permit the joint indexed bound of Corollary~\ref{cor:lep-conditional-joint-probability-of-indexed-bad-gadgets} to use
\(\prod_{R\in S}x_{v,w,R}\), without assuming independence of
faults. Summing over the forbidden patterns defines the uniform
workshop budget
\begin{equation}
 \allowbreak \epsilon_{v,w}^{\mathrm{ws}}:=\min\left\{1,\sum_{S\in\allowbreak \mathcal B_{\mathfrak W_{v,w}}}
                              \prod_{R\in S}x_{v,w,R}\right\}.
 \label{eq:magic-workshop-error-budget}
\end{equation}
The next lemma bounds the probability that the effective raw-copy
set fails to avoid the workshop's bad family, conditioned at any
entrance to a copy of \(\allowbreak \mathfrak C_{\mathrm{fac},v}\).

\begin{lemma}[Conditional workshop error bound]
\label{lem:magic-workshop-error-bound}
Fix \(\widetilde v\in\mathsf{roots}(v)\). For every
positive-probability physical history entering the copied factory,
\begin{equation}
 \Pr\!\left[F^{\mathrm{raw}}_{\widetilde v,w}\notin
             \operatorname{Avoid}_{\allowbreak \mathsf{copyPart}_{\mathrm{in},v,w}}(\allowbreak \mathcal B_{\mathfrak W_{v,w}})
              \,\middle|\,\mathsf{Hist}(a,f_a)\right]\leq\allowbreak \epsilon_{v,w}^{\mathrm{ws}}.
 \label{eq:magic-conditional-workshop-error}
\end{equation}
\end{lemma}

\begin{proof}
The raw-generation circuit \(\allowbreak \mathfrak C_{\mathrm{raw},v}\) is the first layer
of the factory. For \(S\in\allowbreak \mathcal B_{\mathfrak W_{v,w}}\), the locations
\((\widetilde v,\ell_{\widetilde v,w,R})\), \(R\in S\),
therefore lie in one layer and are distinct.
Corollary~\ref{cor:lep-conditional-joint-probability-of-indexed-bad-gadgets}
gives
\begin{equation*}
 \Pr[S\subseteq F^{\mathrm{raw}}_{\widetilde v,w}
          \mid\mathsf{Hist}(a,f_a)]
 \leq\prod_{R\in S}
             \epsilon_{G_{\widetilde v,w,R},i_{\widetilde v,w,R}}
 \leq\prod_{R\in S}x_{v,w,R}.
\end{equation*}
The event in Eq.~\eqref{eq:magic-conditional-workshop-error} is the
union over these supports. The union bound, together with the
probability bound of one, proves the claim. Correlations between
workshops, including copies supplied by the same preparation to
different workshops, do not enter this single-workshop estimate.
\end{proof}

A completed factory copy rooted at
\(\widetilde v\in\mathsf{roots}(v)\) is \emph{certified} on a
physical history if every gadget executed in this copy is good with
respect to its primary bad-support family and
\[
 F^{\mathrm{raw}}_{\widetilde v,w}\in
       \operatorname{Avoid}_{\allowbreak \mathsf{copyPart}_{\mathrm{in},v,w}}(\allowbreak \mathcal B_{\mathfrak W_{v,w}})
       \qquad\text{for every }w\in[n_{\mathrm{batch},v}].
\]
Certification is an analysis condition determined by the executed
factory path and its revealed faults. It allows indexed-bad raw
copies whenever their set avoids the workshop's bad family.

A boundary corresponding to \(\mathfrak C_1\) is the initial
interface, or an interface reached after the physical implementation
of an entire copied component has finished and before the next
component begins. Consider a physical history ending at such a
boundary. For each completed gadget \(G\), map its physical leaf
\(\mu_G\) to the logical outcome \(\omega_G(\mu_G)\). The tuples
of these outcomes specify the completed gadget layers and hence a
path prefix in \(\mathfrak C_2\), by
Lemma~\ref{lem:gadget-simulation-well-defined}.

Now use the component associations of
Definition~\ref{def:noisy-magic-compiled-circuit}. For a completed
computation component \(\allowbreak \mathfrak C_{\mathrm{comp},u}^{(1)}\), retain its logical
outcome tuple as the outcome at \(u\) in \(\mathfrak C_1\).
For a completed factory \(\allowbreak \mathfrak C_{\mathrm{fac},v}\), replace its entire
internal path by the unique outgoing edge of the ideal-magic vertex
\(v\). Every factory leaf, including a shortage leaf, is associated
with the same child of \(v\). Workshop and cleanup records therefore
select a copied continuation in \(\mathfrak C_2\), while its
corresponding successor in \(\mathfrak C_1\) is fixed.
The result is a path
\[
 s=(r_1=u_0\longrightarrow u_1\longrightarrow\cdots
                               \longrightarrow u_j=u),\qquad j\geq0,
\]
from the root \(r_1\) to a vertex \(u\) of \(\mathfrak C_1\).
We call this path the \emph{projected ideal prefix}. It records the
outcomes of the completed layers at \(u_0,\ldots,u_{j-1}\);
the layer at its endpoint \(u\), when \(u\) is internal, has not
yet been applied. The case \(j=0\) is the initial boundary.
The physical record and revealed fault support remain in the
conditioning data for the physical state. On a complete execution,
this procedure is the leaf projection
\(\allowbreak \chi_{2\to1}\circ\chi\circ\omega_{\mathrm{sim}}\).

Let
\(\allowbreak \mathcal P_{s}^{\mathrm{id}}:\mathbb C\to\mathcal L(\mathcal H_{\allowbreak Q_{u}^{(1)}})\)
be the composition of the ideal layer branch maps along these edges;
for \(j=0\), it is the identity on \(\mathbb C\). The operator
\(\allowbreak \mathcal P_{s}^{\mathrm{id}}(1)\) is the unnormalized logical state at the
interface \(\allowbreak Q_{u}^{(1)}\), and its trace is the ideal probability of
following these edges.
For a prefix with positive ideal probability, define the normalized
logical state by
\begin{equation}
 \allowbreak \rho_{s}^{(1)}:=\frac{\allowbreak \mathcal P_{s}^{\mathrm{id}}(1)}
                      {\operatorname{Tr}[\mathcal P_{s}^{\mathrm{id}}(1)]}.
 \label{eq:magic-ideal-prefix-state}
\end{equation}
We now specify the physical state at a boundary. Let
\(\mathsf{Hist}(a,f_a)\) be a positive-probability history ending
at a gadget-layer boundary of \(\mathfrak C_2\). Here \(a\) is
the physical path from the simulation root to that boundary and
\(f_a=F\cap\operatorname{BL}_a\) is its revealed fault support,
as in Eq.~\eqref{eq:lep-bad-gadget-history-event}. Write \(\allowbreak z\)
for the corresponding vertex of \(\mathfrak C_2\), which may be
terminal, and \(\mathsf{blocks}_z\) for its assigned block array.
Compatibility gives \(Q_{\mathrm L}(\mathsf{blocks}_z)=\allowbreak Q_{\allowbreak z}^{(2)}\). Define
\begin{align}&\begin{gathered}
 Q_{\mathrm G,\allowbreak z}:=Q_{\mathrm G}(\mathsf{blocks}_z),\\
 Q_{\mathrm S,\allowbreak z}:=\bigsqcup_{\operatorname{ctype}_\alpha\in\mathsf{blocks}_z}Q_{\mathrm S,\alpha},\\
 Q_{\mathrm A,\allowbreak z}:=Q\setminus Q_{\mathrm P}(\mathsf{blocks}_z).
 \end{gathered}\nonumber\\
 \allowbreak \operatorname{rdec}_{\allowbreak z}^{\mathrm{ext}}
  &:=\left(\bigotimes_{\operatorname{ctype}_\alpha\in\mathsf{blocks}_z}
                              \operatorname{rdec}_\alpha\right)
       \otimes\operatorname{id}_{(Q\setminus Q_{\mathrm P}(\mathsf{blocks}_z))\sqcup N}.
 \label{eq:magic-boundary-decoder}
\end{align}
Write \(Q_{\mathrm{GSA},z}:=Q_{\mathrm G,z}\sqcup Q_{\mathrm S,z}\sqcup Q_{\mathrm A,z}\).
After grouping all logical factors first, \(\allowbreak \operatorname{rdec}_{\allowbreak z}^{\mathrm{ext}}\) maps
\(\mathcal L(\mathcal H_Q\otimes\mathcal H_N)\) isomorphically
to \(\mathcal L(\mathcal H_{\allowbreak Q_{\allowbreak z}^{(2)}}\otimes\mathcal H_{Q_{\mathrm{GSA},\allowbreak z}}\mathbin{\otimes}\allowbreak\mathcal H_N)\).
It is the boundary decoder of Eq.~\eqref{eq:dg-layer-decoding},
written using the block array so that it also covers terminal
boundaries. Its auxiliary factors comprise the gauge and syndrome
registers, auxiliary physical qubits, and noise environment.
For any global fault support \(F\) with
\(F\cap\operatorname{BL}_a=f_a\), define the prefix map
\(\mathcal P_{a\mid f_a}:=\mathcal P_{a\mid F}\) on
\(\mathcal L(\mathcal H_Q\otimes\mathcal H_N)\).

Lemma~\ref{lem:lep-fault-bound-conditioned-on-realized-history}
with trivial continuation gives this map equality at every boundary,
including terminal boundaries. The history-conditioned physical and decoded
states are
\begin{align}
 \rho^{\mathrm{phys}}_{a,f_a}
   &:=\frac{\mathcal P_{a\mid f_a}(\allowbreak \Omega_0)}
       {\operatorname{Tr}[\mathcal P_{a\mid f_a}(\allowbreak \Omega_0)]},
       \nonumber\\
 \widehat\rho_{a,f_a}&:=\allowbreak \operatorname{rdec}_{\allowbreak z}^{\mathrm{ext}}(\rho^{\mathrm{phys}}_{a,f_a}).
 \label{eq:magic-physical-prefix-state}
\end{align}
Different physical histories can project to the same ideal prefix
\(s\), so their states retain the indices \((a,f_a)\).

A physical history at a boundary corresponding to \(\mathfrak C_1\)
is called \emph{certified} if every preceding executed computation
gadget is good and every completed factory copy is certified in the
sense defined above. These are fault-support conditions; joint
avoidance and the logical state asserted below are their consequences.
At such a boundary with projected prefix ending at \(u\), one has
\(\allowbreak Q_{\allowbreak z}^{(2)}=\allowbreak Q_{u}^{(1)}\).

Inside an unfinished factory at \(v\), project only the completed
components: \(s\) still ends at \(v\), before its ideal-magic
layer. At an internal gadget-layer boundary \(\allowbreak z\) of that factory,
write
\(\allowbreak Q_{\mathrm{fac},z}:=\allowbreak Q_{\allowbreak z}^{(2)}\setminus \allowbreak Q_{v}^{(1)}\) for its current factory logical
registers. The projection advances along the unique edge from
\(v\) only after the factory's cleanup layer has finished.
The next lemma states both the boundary guarantee and the guarantee
while that factory is running.

\begin{lemma}[Logical state along certified histories]
\label{lem:magic-certified-history-factorization}
Under the standing assumptions of this subsection, the following
statements hold.
\begin{enumerate}
 \item Let \(\mathsf{Hist}(a,f_a)\) be a certified
 positive-probability physical history at a boundary corresponding
 to \(\mathfrak C_1\). Let \(s\) end at \(u\) and let
 \(\allowbreak z\) be the corresponding boundary vertex of \(\mathfrak C_2\).
 Then \(\operatorname{Tr}[\mathcal P_{s}^{\mathrm{id}}(1)]>0\),
 \(\rho^{\mathrm{phys}}_{a,f_a}\in\mathfrak J(\mathsf{blocks}_z)\),
 and there is a density operator
 \(\tau_{a,f_a}\in\mathsf D(\mathcal H_{Q_{\mathrm{GSA},\allowbreak z}}\mathbin{\otimes}\allowbreak\mathcal H_N)\) such that
 \begin{equation}
  \widehat\rho_{a,f_a}=\allowbreak \rho_{s}^{(1)}\otimes\tau_{a,f_a}.
  \label{eq:magic-certified-boundary-factorization}
 \end{equation}
 Here \(\mathfrak J\) is the jointly avoiding class of
 Definition~\ref{def:dg-jointly-avoiding-form-on-good-blocks}.

 \item Suppose that such a history enters a factory for an
 ideal-magic vertex \(v\). Let
 \(\mathsf{Hist}(a',f_{a'})\) be a positive-probability extension
 ending at an intermediate gadget-layer boundary \(\allowbreak z\) inside that factory.
 If every gadget executed in the factory up to this boundary is
 good, then
 \(\rho^{\mathrm{phys}}_{a',f_{a'}}\in\mathfrak J(\mathsf{blocks}_z)\)
 and there is
 \(\allowbreak \tau_{a',f_{a'}}^{\mathrm{fac}}\in\mathsf D(\mathcal H_{\allowbreak Q_{\mathrm{fac},z}}\otimes\mathcal H_{Q_{\mathrm{GSA},\allowbreak z}}\mathbin{\otimes}\allowbreak\mathcal H_N)\)
 with
 \begin{equation}
  \widehat\rho_{a',f_{a'}}=\allowbreak \rho_{s}^{(1)}\otimes\allowbreak \tau_{a',f_{a'}}^{\mathrm{fac}}.
  \label{eq:magic-factory-interior-factorization}
 \end{equation}
 The prefix \(s\) is the entrance prefix ending at \(v\).

 \item Suppose a positive-probability extension
 \(\mathsf{Hist}(a',f_{a'})\) of the same entrance history ends
 at the factory exit \(\allowbreak z\), just after cleanup. If the entire
 factory copy is certified, its logical output support is
 \(\allowbreak Q_{v}^{(1)}\cup \allowbreak Q_{\mathrm{mag},v}\), and
 \begin{equation}
  \widehat\rho_{a',f_{a'}}=
   \allowbreak \rho_{s}^{(1)}\otimes
   \sigma_{\bigcup_{w=1}^{\allowbreak n_{\mathrm{batch},v}}\allowbreak \mathsf{copyPart}_{\mathrm{out},v,w}}
       \otimes\tau_{a',f_{a'}},
  \label{eq:magic-certified-factory-output}
 \end{equation}
 for \(\tau_{a',f_{a'}}\in\mathsf D(\mathcal H_{Q_{\mathrm{GSA},\allowbreak z}}\mathbin{\otimes}\allowbreak\mathcal H_N)\).
 The state is jointly avoiding on \(\mathsf{blocks}_z\).
 If \(s^+\) extends \(s\) along the unique edge from \(v\),
 its first two factors equal \(\allowbreak \rho_{s^+}^{(1)}\).
\end{enumerate}
\end{lemma}

\begin{proof}
We induct over the completed components, retaining the full physical
history \((a,f_a)\). At a component boundary we first prove the
unnormalized identity
\[
 \allowbreak \operatorname{rdec}_{\allowbreak z}^{\mathrm{ext}}[\mathcal P_{a\mid f_a}(\allowbreak \Omega_0)]
     =\allowbreak \mathcal P_{s}^{\mathrm{id}}(1)\otimes Z_{a,f_a}
 \quad\text{for some }Z_{a,f_a}\in\mathcal L(\mathcal H_{Q_{\mathrm{GSA},\allowbreak z}}\mathbin{\otimes}\allowbreak\mathcal H_N).
\]
The root block array is empty, so this holds with ideal factor \(1\in\mathbb C\). Every initial physical state is jointly
avoiding on the empty block array by
Proposition~\ref{prop:dg-arbitrary-state-empty-good-block-set}.
On a good computation layer, the decoupling in
Theorem~\ref{the:dg-correctness-and-closure} applies the prescribed
ideal logical branch map to \(\allowbreak \mathcal P_{s}^{\mathrm{id}}(1)\). This gives
\(\allowbreak \mathcal P_{s'}^{\mathrm{id}}(1)\), where \(s'\) is \(s\) extended by
that layer's decoded outcome. Every Pauli-fault term has this same
logical factor. The coefficient maps act on the joint gauge,
syndrome, physical auxiliary, and environment operator. Summing
the terms preserves the displayed identity, and closure gives joint
avoidance at the next boundary.

The circuits \(\allowbreak \mathfrak C_{\mathrm{raw},v}\), \(\allowbreak \mathfrak C_{\mathrm{dist},v}\), and
\(\allowbreak \mathfrak C_{\mathrm{clean},v}\) contain explicit identities on \(\allowbreak Q_{v}^{(1)}\).
Their good implementations retain the logical computation factor.
The raw preparations and workshop gates act on disjoint factory
logical supports. For a copied raw layer rooted at \(\widetilde v\),
Eqs.~\eqref{eq:dg-post-pauli-support} and
\eqref{eq:dg-indexed-logical-support}, with
Eq.~\eqref{eq:magic-copy-logical-certificate}, imply that every
logical Pauli term acts trivially on every indexed-good raw copy.
All applicable restrictions hold in the same expansion. The
remaining raw copies, including unused copies, and the auxiliary
systems carry an operator \(X\).
Here \(\allowbreak z\) is the boundary immediately after raw generation and
\[
 X\in\mathcal L\!\left(
   \mathcal H_{\,\allowbreak Q_{\mathrm{unused},v}\sqcup\bigsqcup_{w=1}^{\allowbreak n_{\mathrm{batch},v}}
                     \bigsqcup_{R\in F^{\mathrm{raw}}_{\widetilde v,w}}R}
      \otimes\mathcal H_{Q_{\mathrm{GSA},\allowbreak z}}\mathbin{\otimes}\allowbreak\mathcal H_N\right).
\]

Each decoded raw-layer summand has the form
\begin{equation}
 \allowbreak \rho_{s}^{(1)}\otimes
 \left(\bigotimes_{w=1}^{\allowbreak n_{\mathrm{batch},v}}
       \sigma_{\allowbreak \mathsf{copyPart}_{\mathrm{in},v,w}\setminus
                         F^{\mathrm{raw}}_{\widetilde v,w}}\right)
       \otimes X.
 \label{eq:magic-certified-raw-logical-factor}
\end{equation}
The operator \(X\) can correlate indexed-bad assigned copies and
unused raw qubits with the decoded gauge and syndrome registers,
auxiliary physical qubits, and the environment. It need not be positive. Subsequent good factory layers act as the
identity on \(\allowbreak Q_{v}^{(1)}\), so they preserve the factor \(\allowbreak \rho_{s}^{(1)}\)
even when the factory has not yet met its output certification
condition. Closure gives joint avoidance at each such layer boundary.

Fix the internal workshop outcomes. At each distillation layer,
the input is jointly avoiding by closure, so
Theorem~\ref{the:dg-correctness-and-closure} applies to the actual
decoded state. The layer expansion tensors the ideal logical branch
map with linear maps on the joint decoded auxiliary operator.
Composing these expansions acts by each ideal workshop path map on
its assigned logical copies and by the composed auxiliary maps on
the joint auxiliary system. Linearity extends each layer identity
to the corresponding unnormalized prefix operator, so the successive
expansions can be substituted before distributing the sums.
The code interfaces match the auxiliary spaces at
successive boundaries even when a gadget changes the gauge support.
If the factory is certified, apply
Eq.~\eqref{eq:workshop-branch-factorization} to each
\(\mathfrak W_{v,w}\), using \(F^{\mathrm{raw}}_{\widetilde v,w}\)
and \(\allowbreak \mathcal B_{\mathfrak W_{v,w}}\). Its reference can contain
the other logical registers and the joint decoded auxiliary system,
including all gauge registers. The operator identity extracts the pure
output factor \(\sigma_{\allowbreak \mathsf{copyPart}_{\mathrm{out},v,w}}\)
for every workshop, even for the correlated operator \(X\).
Padding identities retain completed workshop outputs. The cleanup
circuit measures \(\allowbreak Q_{\mathrm{unused},v}\) and retains
\(\allowbreak Q_{v}^{(1)}\cup \allowbreak Q_{\mathrm{mag},v}\). Its logical identity maps
preserve these factors, while its auxiliary maps can change the
gauge registers of the retained blocks.

These arguments are linear and apply to every Pauli-fault term.
The effective sets \(F^{\mathrm{raw}}_{\widetilde v,w}\) depend on the fixed
physical support and leaf, not on a choice of Pauli expansion term.
Summing the Pauli-fault terms preserves the extracted logical factors.
Closure of each
good gadget layer proves the stated joint avoidance. At a component
boundary with positive physical probability, the unnormalized identity
at the start of the proof forces \(\allowbreak \mathcal P_{s}^{\mathrm{id}}(1)\ne0\).
This operator is positive, so its trace is positive and \(\allowbreak \rho_{s}^{(1)}\)
is well defined. After normalization, partial trace of the decoded
physical state over all logical qubits gives the positive, trace-one
operator \(\tau_{a,f_a}\). The same partial-trace argument gives
\(\allowbreak \tau_{a',f_{a'}}^{\mathrm{fac}}\) at an internal factory boundary by
tracing over \(Q_v^{(1)}\). At a
certified exit, every workshop has contributed its target batch and
cleanup has retained precisely \(\allowbreak Q_{v}^{(1)}\cup \allowbreak Q_{\mathrm{mag},v}\).
These are the ideal state and support after the supply layer, proving
all three assertions and closing the induction.
\end{proof}

To infer a classical distribution, we also need to control the
weights of these physical histories. The following corollary records the good-outcome estimate established
in the proof of
Theorem~\ref{thm:correctness-of-logical-outcome-distribution}.
It keeps the probability of a bad layer separate from the outcome
probabilities on good layers.

\begin{corollary}[Outcome comparison on good layers]
\label{cor:magic-good-outcome-bound}
\label{lem:magic-flagged-outcome-bound}%
At a copied computation layer \(\widetilde u\) of \(\mathfrak C_2\),
fix a positive-probability incoming history \(\mathsf{Hist}(a,f_a)\)
with \(\rho^{\mathrm{phys}}_{a,f_a}\in\mathfrak J(\mathsf{blocks}_{\widetilde u})\).
Impose the remaining hypotheses of
Theorem~\ref{thm:correctness-of-logical-outcome-distribution}.
Write \(\epsilon_{\widetilde u}=\sum_{G\in\mathsf{gadgets}_{\widetilde u}}\epsilon_G\),
and choose the trace-dual constant \(\allowbreak c_{\mathrm{dual},\widetilde u}\) in
Eq.~\eqref{eq:selected-gadget-effect-stability-constant}.

Let \(B_{\widetilde u}\) be the layer's logical outcome set.
For each \(\boldsymbol b\in B_{\widetilde u}\), write
\(\allowbreak \widetilde p_{\boldsymbol b}^{\mathrm{good}}\) for the conditional probability
of that outcome and goodness of every gadget in the layer, given
\(\mathsf{Hist}(a,f_a)\). Let
\(p^{\mathrm{ideal}}_{\boldsymbol b}\) be the ideal probability on
\(\widehat\rho_{a,f_a}\) from
Eq.~\eqref{eq:selected-gadget-ideal-outcome-distribution}.
The conditional probability of at least one bad gadget is
\(\allowbreak p_{\mathrm{bad}}:=1-\sum_{\boldsymbol b\in B_{\widetilde u}}
\allowbreak \widetilde p_{\boldsymbol b}^{\mathrm{good}}\). Then
\begin{equation}
 \frac12\left(\sum_{\boldsymbol b\in B_{\widetilde u}}
       |\allowbreak \widetilde p_{\boldsymbol b}^{\mathrm{good}}
                  -p^{\mathrm{ideal}}_{\boldsymbol b}|+\allowbreak p_{\mathrm{bad}}\right)
 \leq \allowbreak c_{\mathrm{TV},\widetilde u}\epsilon_{\widetilde u},
 \qquad \allowbreak c_{\mathrm{TV},\widetilde u}:=(\allowbreak c_{\mathrm{dual},\widetilde u}+1)/2.
 \label{eq:magic-good-layer-bound}
\end{equation}
\end{corollary}

\begin{proof}

Equation~\eqref{eq:selected-gadget-good-probability-error}, proved
in Theorem~\ref{thm:correctness-of-logical-outcome-distribution}, gives
\[
 |\allowbreak \widetilde p_{\boldsymbol b}^{\mathrm{good}}-p^{\mathrm{ideal}}_{\boldsymbol b}|
 \leq\allowbreak c_{\mathrm{dual},\widetilde u}\epsilon_{\widetilde u}
                                  p^{\mathrm{ideal}}_{\boldsymbol b}.
\]
Summing over \(\boldsymbol b\) gives at most
\(\allowbreak c_{\mathrm{dual},\widetilde u}\epsilon_{\widetilde u}\).
The conditional bad-gadget bound and a union bound give
\(\allowbreak p_{\mathrm{bad}}\leq\epsilon_{\widetilde u}\). Adding the two bounds and
dividing by two proves the claim.
\end{proof}

We now specify budgets for every copied component. Let
\(\allowbreak V_{1,\mathrm{comp}}\) and \(\allowbreak V_{1,\mathrm{mag}}\)
be the computation and ideal-magic internal vertices of
\(\mathfrak C_1\). For \(v\in\allowbreak V_{1,\mathrm{mag}}\), let
\(\allowbreak \mathsf{paths}_{\mathrm{fac},v}\) be the set of complete logical factory paths through all
copies rooted at \(\mathsf{roots}(v)\), ending after cleanup.
Write \(\allowbreak d_{\mathrm{fac},v}:=\allowbreak \operatorname{depth}(\allowbreak \mathfrak C_{\mathrm{fac},v})\). A path
\(\allowbreak p_{\mathrm{fac}}=(\widetilde v=\allowbreak z_0\to\cdots\to \allowbreak z_{\allowbreak d_{\mathrm{fac},v}})\in\allowbreak \mathsf{paths}_{\mathrm{fac},v}\)
executes the factory layers at \(\allowbreak z_0,\ldots,\allowbreak z_{\allowbreak d_{\mathrm{fac},v}-1}\).
If \(\allowbreak L_{\allowbreak z}^{(2)}\) is the location set of layer \(\allowbreak C_{\allowbreak z}^{(2)}\), define
\begin{equation}
 \allowbreak \operatorname{BL}_{p_{\mathrm{fac}}}:=
   \bigsqcup_{j=0}^{\allowbreak d_{\mathrm{fac},v}-1}(\{\allowbreak z_j\}\times \allowbreak L_{\allowbreak z_j}^{(2)}).
 \label{eq:magic-factory-path-locations}
\end{equation}
This is exactly the set of logical locations in those factory layers.
Write \(G_{\allowbreak z,\ell}:=\gamma_z(\ell)\) for the physical gadget assigned
to \((\allowbreak z,\ell)\), and define
\begin{equation}
 \allowbreak \epsilon_{v}^{\mathrm{gad}}:=\max_{\allowbreak p_{\mathrm{fac}}\in\allowbreak \mathsf{paths}_{\mathrm{fac},v}}
           \sum_{(\allowbreak z,\ell)\in\allowbreak \operatorname{BL}_{p_{\mathrm{fac}}}}\epsilon_{G_{\allowbreak z,\ell}},
 \qquad
 \allowbreak \epsilon_{v}^{\mathrm{fac}}:=\allowbreak \epsilon_{v}^{\mathrm{gad}}+\sum_{w=1}^{\allowbreak n_{\mathrm{batch},v}}\allowbreak \epsilon_{v,w}^{\mathrm{ws}}.
 \label{eq:magic-replacement-error-budget}
\end{equation}
The sum includes raw
preparations, identities retaining the computation and unused raw
qubits, all workshop operations and padding, and cleanup measurements.
For \(u\in\allowbreak V_{1,\mathrm{comp}}\), choose uniform bounds
\begin{align}
 \allowbreak \epsilon_{u}^{\mathrm{gad}}&:=\max_{\widetilde u\in\mathsf{roots}(u)}
                  \sum_{G\in\mathsf{gadgets}_{\widetilde u}}\epsilon_G,
                  \nonumber\\
 \allowbreak c_{\mathrm{dual},u}&:=\max_{\widetilde u\in\mathsf{roots}(u)}\allowbreak c_{\mathrm{dual},\widetilde u},
 \qquad \allowbreak c_{\mathrm{TV},u}:=(\allowbreak c_{\mathrm{dual},u}+1)/2.
 \label{eq:magic-copied-computation-budget}
\end{align}
Corollary~\ref{cor:magic-good-outcome-bound} then gives the budget
\(\allowbreak c_{\mathrm{TV},u}\allowbreak \epsilon_{u}^{\mathrm{gad}}\) for every copied computation layer at \(u\).
For a leaf \(\nu\) of \(\mathfrak C_1\),
let \(\allowbreak p_{\nu}^{(1)}\) be its complete root-to-leaf path; intersections
with \(\allowbreak p_{\nu}^{(1)}\) below select the vertices on this path. Define
\begin{equation}
 \allowbreak \epsilon_{\mathrm{tot}}:=\max_{\nu\in V_{\mathrm{leaf}}(\mathfrak C_1)}
 \left\{
  \sum_{u\in \allowbreak p_{\nu}^{(1)}\cap\allowbreak V_{1,\mathrm{comp}}}\allowbreak c_{\mathrm{TV},u}\allowbreak \epsilon_{u}^{\mathrm{gad}}
  +\sum_{v\in \allowbreak p_{\nu}^{(1)}\cap\allowbreak V_{1,\mathrm{mag}}}\allowbreak \epsilon_{v}^{\mathrm{fac}}
 \right\}.
 \label{eq:magic-total-simulation-budget}
\end{equation}
For each fixed \(\nu\), the expression in braces sums the budgets
at the internal vertices of \(\allowbreak p_{\nu}^{(1)}\). Vertices on other branches
do not contribute to that sum. The maximum then selects the largest
of these path totals.

\begin{theorem}[Correctness of the classical output distribution]
\label{thm:magic-classical-simulation-correctness}
Let \(\mathfrak C_0\) be classical-in-classical-out, and let
\(\mathfrak C_0,\mathfrak C_1,\mathfrak C_2\) and
\(\mathfrak C_{\mathrm{sim}}\) satisfy
Definitions~\ref{def:ideal-magic-compiled-circuit},
\ref{def:noisy-magic-compiled-circuit}, and
\ref{def:magic-library-compatible-compilation}, with physical
simulation given by Definition~\ref{def:gadget-simulation-of-dynamic-circuit}.
Use workshops satisfying
Definition~\ref{def:distillation-workshop} with
\(\varnothing\in\operatorname{Avoid}(\mathcal B_{\mathfrak W})\).
Assume the circuit, noise, primary- and supplementary-family hypotheses
stated at the beginning of this subsection, including linear
independence of the copied computation instruments' effects.
For the physical joint law \(\Pr(F,\lambda)\) and output map
\(\allowbreak \chi_{\mathrm{out}}\) of Eq.~\eqref{eq:magic-physical-output-map}, define
\begin{equation}
 \widetilde p_\mu
    :=\sum_{F,\lambda:\,\allowbreak \chi_{\mathrm{out}}(\lambda)=\mu}\Pr(F,\lambda).
 \label{eq:magic-simulated-output-distribution}
\end{equation}
For every allowed initial physical state and adversarial strategy,
\begin{equation}
 d_{\mathrm{TV}}(\widetilde p,\allowbreak p^{\mathrm{tar}})\leq\min\{1,\allowbreak \epsilon_{\mathrm{tot}}\}.
 \label{eq:magic-final-total-variation-bound}
\end{equation}
If the computation-layer effects are mutually orthogonal nonzero
projectors, one can take \(\allowbreak c_{\mathrm{TV},u}=1\) throughout.
\end{theorem}

\begin{proof}

We compare the conditional final-output distributions by backward
induction on the finite tree of \(\mathfrak C_1\). A computation
component contributes the good-outcome error bound above; a factory
contributes its probability of not being certified. The remaining
error is bounded by the largest budget along a continuation path.
Distributions multiplying a zero probability may be chosen arbitrarily.

For each vertex \(u\) of \(\mathfrak C_1\), let
\(\allowbreak \epsilon_{u}^{\mathrm{rem}}\) be the largest sum of component budgets along a
path from \(u\) to a leaf, including the budget at \(u\) when
it is internal. Thus \(\allowbreak \epsilon_{u}^{\mathrm{rem}}=0\) at a leaf. For an ideal-magic
vertex \(u\), write \(u^+\) for its unique child. At internal
vertices these remaining budgets satisfy
\begin{equation}
 \allowbreak \epsilon_{u}^{\mathrm{rem}}=
 \begin{cases}
 \allowbreak c_{\mathrm{TV},u}\allowbreak \epsilon_{u}^{\mathrm{gad}}+\displaystyle\max_{u':\,u\to u'}\allowbreak \epsilon_{u'}^{\mathrm{rem}},
                          &u\in\allowbreak V_{1,\mathrm{comp}},\\[2pt]
 \allowbreak \epsilon_{u}^{\mathrm{fac}}+\allowbreak \epsilon_{u^+}^{\mathrm{rem}},         &u\in\allowbreak V_{1,\mathrm{mag}}
 \end{cases}.
 \label{eq:magic-remaining-error-budget}
\end{equation}
Equation~\eqref{eq:magic-total-simulation-budget} gives
\(\allowbreak \epsilon_{r_1}^{\mathrm{rem}}=\allowbreak \epsilon_{\mathrm{tot}}\) at the root.

Fix a certified positive-probability physical history
\(\mathsf{Hist}(a,f_a)\) whose projected ideal prefix \(s\)
ends at \(u\). Let \(\widetilde P_{a,f_a}\) be the conditional
probability distribution of the final target leaf \(\allowbreak \chi_{\mathrm{out}}(\lambda)\)
under the physical execution. Let \(P_s\) be the distribution of
\(\allowbreak \chi_{1\to0}(\nu)\) obtained by continuing the ideal circuit
\(\mathfrak C_1\) from \(\allowbreak \rho_{s}^{(1)}\), where \(\nu\) is its
final leaf. Both distributions are on
\(V_{\mathrm{leaf}}(\mathfrak C_0)\).
Lemma~\ref{lem:magic-certified-history-factorization} ensures that
\(\allowbreak \rho_{s}^{(1)}\) is defined and that the physical input is jointly
avoiding with decoded logical factor \(\allowbreak \rho_{s}^{(1)}\). We prove
\begin{equation}
 d_{\mathrm{TV}}(\widetilde P_{a,f_a},P_s)\leq\allowbreak \epsilon_{u}^{\mathrm{rem}}
 \label{eq:magic-conditional-continuation-bound}
\end{equation}
for every such history. At a leaf \(u\), both distributions are
concentrated on \(\allowbreak \chi_{1\to0}(u)\), by the definition of the physical
output map \(\allowbreak \chi_{\mathrm{out}}\). This proves the induction base.

\emph{Computation component.} Suppose that \(u\in\allowbreak V_{1,\mathrm{comp}}\), and condition
throughout this step on \(\mathsf{Hist}(a,f_a)\). Let \(\allowbreak B_{C_{u}^{(1)}}\)
be the ideal layer's outcome set. For
\(\boldsymbol b\in \allowbreak B_{C_{u}^{(1)}}\), let \(u_{\boldsymbol b}\) be the
child selected by that tuple and let
\(s_{\boldsymbol b}=(s\to u_{\boldsymbol b})\).
The ideal probability of this outcome is
\[
 \allowbreak p_{\boldsymbol b}^{\mathrm{ideal}}:=
 \frac{\operatorname{Tr}[\mathcal P_{s_{\boldsymbol b}}^{\mathrm{id}}(1)]}
      {\operatorname{Tr}[\mathcal P_{s}^{\mathrm{id}}(1)]}.
\]
This is also the ideal-effect probability on the decoded input in
Eq.~\eqref{eq:selected-gadget-ideal-outcome-distribution}.
Taking the trace against the identity on the gauge and other
auxiliary registers leaves the logical marginal \(\rho_s^{(1)}\).
Write \(\allowbreak \widetilde p_{\boldsymbol b}^{\mathrm{good}}\) for the conditional probability that
all gadgets in the copied layer are good and their decoded tuple
is \(\boldsymbol b\), and put
\(\allowbreak p_{\mathrm{bad}}=1-\sum_{\boldsymbol b}\allowbreak \widetilde p_{\boldsymbol b}^{\mathrm{good}}\).
Corollary~\ref{cor:magic-good-outcome-bound} and the uniform budgets
in Eq.~\eqref{eq:magic-copied-computation-budget} give
\begin{equation}
 \frac12\left(\sum_{\boldsymbol b\in \allowbreak B_{C_{u}^{(1)}}}
                   |\allowbreak \widetilde p_{\boldsymbol b}^{\mathrm{good}}-\allowbreak p_{\boldsymbol b}^{\mathrm{ideal}}|+\allowbreak p_{\mathrm{bad}}\right)
       \leq \allowbreak c_{\mathrm{TV},u}\allowbreak \epsilon_{u}^{\mathrm{gad}}.
 \label{eq:magic-computation-local-comparison}
\end{equation}

For \(\allowbreak \widetilde p_{\boldsymbol b}^{\mathrm{good}}>0\), let
\(\widetilde P_{\boldsymbol b}\) be the physical final-output
distribution conditional on this good-layer event and tuple.
Every resulting full physical history is certified and projects to
\(s_{\boldsymbol b}\). The state lemma gives its logical factor
\(\allowbreak \rho_{s_{\boldsymbol b}}^{(1)}\) and joint avoidance at the next
boundary; in particular, \(\allowbreak p_{\boldsymbol b}^{\mathrm{ideal}}>0\).
The induction hypothesis applies to each such history. Averaging
over them and using convexity of total variation gives
\[
 d_{\mathrm{TV}}(\widetilde P_{\boldsymbol b},P_{s_{\boldsymbol b}})
        \leq\allowbreak \epsilon_{u_{\boldsymbol b}}^{\mathrm{rem}}.
\]
Let \(\widetilde P_{\mathrm{bad}}\) be the conditional final-output
distribution when the layer contains a bad gadget. In particular, if \(\allowbreak p_{\boldsymbol b}^{\mathrm{ideal}}=0\), then
\(\allowbreak \widetilde p_{\boldsymbol b}^{\mathrm{good}}=0\), and no continuation from that zero-probability
ideal prefix is needed.

The law of total probability gives
\[
 \widetilde P_{a,f_a}
   =\sum_{\boldsymbol b}\allowbreak \widetilde p_{\boldsymbol b}^{\mathrm{good}}\widetilde P_{\boldsymbol b}
       +\allowbreak p_{\mathrm{bad}}\widetilde P_{\mathrm{bad}},
 \qquad
 P_s=\sum_{\boldsymbol b}\allowbreak p_{\boldsymbol b}^{\mathrm{ideal}}P_{s_{\boldsymbol b}}.
\]
Subtract these identities, add and subtract
\(\sum_{\boldsymbol b}\allowbreak \widetilde p_{\boldsymbol b}^{\mathrm{good}}P_{s_{\boldsymbol b}}\),
and use the triangle inequality. Since every continuation
distribution has \(\ell^1\)-norm one,
\begin{align*}
 d_{\mathrm{TV}}(\widetilde P_{a,f_a},P_s)
 &\leq\sum_{\boldsymbol b}\allowbreak \widetilde p_{\boldsymbol b}^{\mathrm{good}}
       d_{\mathrm{TV}}(\widetilde P_{\boldsymbol b},P_{s_{\boldsymbol b}})
       +\frac12\left(\sum_{\boldsymbol b}
                    |\allowbreak \widetilde p_{\boldsymbol b}^{\mathrm{good}}-\allowbreak p_{\boldsymbol b}^{\mathrm{ideal}}|+\allowbreak p_{\mathrm{bad}}\right)\\
 &\leq\max_{u':\,u\to u'}\allowbreak \epsilon_{u'}^{\mathrm{rem}}+\allowbreak c_{\mathrm{TV},u}\allowbreak \epsilon_{u}^{\mathrm{gad}}
  =\allowbreak \epsilon_{u}^{\mathrm{rem}}.
\end{align*}
The first term propagates the error after good outcomes; the second
bounds the change in their probabilities together with the entire
bad-layer contribution.

\emph{Factory component.} At an ideal-magic vertex \(v\), let \(v^+\) be its unique child
and \(s^+=(s\to v^+)\). For the encountered factory copy rooted
at \(\widetilde v\in\mathsf{roots}(v)\), write \(\allowbreak p_{\mathrm{bad}}\) for the
conditional probability, given the incoming physical history, that
the completed factory is not certified. At each reached internal layer, apply
Theorem~\ref{thm:lep-conditional-probability-of-bad-gadget}
conditioned on its incoming physical history. Summing over those
histories and over the executed locations gives
\begin{equation*}
 \Pr[\text{some primary bad gadget in the factory}
                  \mid\mathsf{Hist}(a,f_a)]
 \leq\mathbb E\!\left[
       \sum_{(\allowbreak z,\ell)\in\allowbreak \operatorname{BL}_{p_{\mathrm{fac}}}}\epsilon_{G_{\allowbreak z,\ell}}
                  \,\middle|\,\mathsf{Hist}(a,f_a)\right]
 \leq \allowbreak \epsilon_{v}^{\mathrm{gad}},
\end{equation*}
where \(\allowbreak p_{\mathrm{fac}}\) is its realized logical factory path. This is the
selected-path argument of
Corollary~\ref{cor:lep-bad-gadget-on-selected-logical-path}, restricted
to this component. Lemma~\ref{lem:magic-workshop-error-bound}
and a union bound add at most \(\sum_w\allowbreak \epsilon_{v,w}^{\mathrm{ws}}\), all conditioned
at the same factory entrance. Thus \(\allowbreak p_{\mathrm{bad}}\leq \allowbreak \epsilon_{v}^{\mathrm{fac}}\).

For a certified factory exit,
Eq.~\eqref{eq:magic-certified-factory-output} gives the ideal
logical state \(\allowbreak \rho_{s^+}^{(1)}\) on the required output support,
and the resulting physical history is certified. Let
\(\widetilde P_{\mathrm{cert}}\) and
\(\widetilde P_{\mathrm{bad}}\) be the conditional physical
final-output distributions given a certified or noncertified exit,
respectively.
When \(1-\allowbreak p_{\mathrm{bad}}>0\), convexity and the induction hypothesis give
\(d_{\mathrm{TV}}(\widetilde P_{\mathrm{cert}},P_{s^+})
\leq\allowbreak \epsilon_{v^+}^{\mathrm{rem}}\). The ideal layer has only one outcome, so
\(P_s=P_{s^+}\), whereas
\(\widetilde P_{a,f_a}=(1-\allowbreak p_{\mathrm{bad}})\widetilde P_{\mathrm{cert}}
+\allowbreak p_{\mathrm{bad}}\widetilde P_{\mathrm{bad}}\). Therefore
\[
 d_{\mathrm{TV}}(\widetilde P_{a,f_a},P_s)
 \leq(1-\allowbreak p_{\mathrm{bad}})\allowbreak \epsilon_{v^+}^{\mathrm{rem}}+\allowbreak p_{\mathrm{bad}}
 \leq\allowbreak \epsilon_{v^+}^{\mathrm{rem}}+\allowbreak \epsilon_{v}^{\mathrm{fac}}=\allowbreak \epsilon_{v}^{\mathrm{rem}}.
\]
Here we used only the bound of one for the total-variation distance
of the noncertified continuation from the ideal continuation.
This proves Eq.~\eqref{eq:magic-conditional-continuation-bound}
for factory components and completes the induction.

\emph{Final output.} The initial physical history is certified and its projected prefix
is the zero-edge path at \(r_1\). At this history,
\(\widetilde P_{a,f_a}=\widetilde p\), and
Eq.~\eqref{eq:magic-ideal-compilation-equivalence} identifies
\(P_s=\allowbreak p^{\mathrm{tar}}\). The induction bound at the root gives
\(d_{\mathrm{TV}}(\widetilde p,\allowbreak p^{\mathrm{tar}})\leq\allowbreak \epsilon_{\mathrm{tot}}\).
Combining it with the bound of one proves
Eq.~\eqref{eq:magic-final-total-variation-bound}.
For orthogonal projective effects,
\(H_{\widetilde u,\boldsymbol b}=E_{\widetilde u,\boldsymbol b}/\operatorname{Tr}E_{\widetilde u,\boldsymbol b}\)
has trace norm one, so \(\allowbreak c_{\mathrm{dual},u}=\allowbreak c_{\mathrm{TV},u}=1\).
\end{proof}

If all uniform raw-copy bounds satisfy \(x_{v,w,R}\leq x\),
label transport preserves support cardinalities and gives
\begin{equation*}
 \allowbreak \epsilon_{v,w}^{\mathrm{ws}}\leq\min\left\{1,
                   \sum_{S\in\mathcal B_{\mathfrak W}}x^{|S|}\right\}.
\end{equation*}
For a complete \(L\)-level 15-to-1 workshop with pool parameter
\(n_{\mathrm{slot}}\geq3\), Eq.~\eqref{eq:workshop-fifteen-multilevel-bound} gives
\(\allowbreak \epsilon_{v,w}^{\mathrm{ws}}\leq \allowbreak c_{\mathrm{pool}}^{-1/2}(\sqrt{\allowbreak c_{\mathrm{pool}}}\,x)^{3^L}\)
when \(0\leq x\leq \allowbreak c_{\mathrm{pool}}^{-1/2}\). For the Reed--Solomon
workshop, Eq.~\eqref{eq:workshop-rs-enumerator} gives
\(\allowbreak \epsilon_{v,w}^{\mathrm{ws}}\leq(\allowbreak c_{\mathrm{RS}} x)^{(L+1)!}\) when
\(0\leq x\leq\allowbreak c_{\mathrm{RS}}^{-1}\). The latter workshop produces
\(N_{\mathrm{out}}=\prod_{j=1}^L k_j\) copies; its budget
bounds failure of the certificate for the entire batch.
These estimates enter \(\allowbreak \epsilon_{v}^{\mathrm{fac}}\) once for each workshop, while
\(\allowbreak \epsilon_{v}^{\mathrm{gad}}\) counts all implemented gadget layers of the full factory.
The level choices and space and time bounds in
Subsection~\ref{subsec:magic-state-distillation} can therefore be
used to assign a desired value to each workshop budget. In the
projective case, \(\allowbreak c_{\mathrm{TV},u}=1\), and \(\allowbreak \epsilon_{\mathrm{tot}}\) sums the primary
gadget and workshop budgets along one ideal computation path.
Shortages contribute to this unconditional classical-output bound;
no conditioning on final acceptance is imposed.

\phantomsection\label{disc:magic-positive-threshold}
\subsubsection[Threshold and exponential error suppression]{Threshold and exponential error suppression}

For a fixed finite target, consider implementation families with a
common primary-gadget threshold \(p_{\mathrm{gad}}>0\). Write
\(\epsilon_G(p,d)\) for a gadget's primary bound at physical rate
\(p\) and distance parameter \(d\), and assume uniform constants
\(A,C,\alpha>0\) and \(s\geq0\) such that
\begin{equation}
 \epsilon_G(p,d)\leq A d^s(Cp^\alpha)^d,
 \qquad 0<p\leq p_{\mathrm{gad}}.
 \label{eq:magic-uniform-primary-distance-bound}
\end{equation}
The estimates for the qLDPC gadgets analyzed in
Section~\ref{sec:qldpc-codes-primitive-gadgets} have this form when
check-weight bounds and density parameters are fixed, block and
deformation sizes grow polynomially in \(d\), and the extraction
and deformation distances scale proportionally to \(d\).
In particular, the time distance must grow with \(d\) for error
correction and state preparation; see
Eq.~\eqref{eq:ec-distance-time-probability-bound}.

For raw magic-state preparation, we require a supplementary error
bound proportional to \(p\) that does not grow with the code distance
or the number of distillation levels. Let \(G\) prepare a raw copy
\(R\), let \(i=i(G,R)\) be its certification index, and let
\(\eta^\circ\) be the reference leaf chosen for \(G\).
Assume there is one constant \(K>0\), independent of \(G,R,d,L\),
such that
\[
 \sum_{S\in\mathcal B_{G,i,\eta^\circ}}p^{|S|}\leq Kp.
\]
The sum runs over the supplementary bad supports on this reference
path and bounds the copy's conditional supplementary failure
probability. We take \(p_{\mathrm{gad}}\) small enough that both
this estimate and Eq.~\eqref{eq:magic-uniform-primary-distance-bound}
hold for every \(0<p\leq p_{\mathrm{gad}}\). Surface-code injection has this
property by Eq.~\eqref{eq:surface-injection-target-bound} and
Proposition~\ref{prop:surface-injection-error-probabilities}.
A copy fails its indexed certificate if either its primary or its
supplementary condition fails. We can therefore choose the bound in
Eq.~\eqref{eq:lep-indexed-reference-enumerator-bound} so that
\(\epsilon_{G,i}\leq\epsilon_G(p,d)+Kp\). The common branch-location
equivalences assumed above allow the same bounds to be used in the
joint probability estimate of
Corollary~\ref{cor:lep-conditional-joint-probability-of-indexed-bad-gadgets}.

For the distillation stage, let \(x_{\mathrm{dist}}=c_{\mathrm{pool}}^{-1/2}\) for a fixed
15-to-1 pool size, or \(x_{\mathrm{dist}}=c_{\mathrm{RS}}^{-1}\)
for Reed--Solomon distillation, and choose
\begin{equation}
 0<p_{\mathrm{th}}<\min\left\{
     1,p_{\mathrm{gad}},C^{-2/\alpha},
     \left(\frac{x_{\mathrm{dist}}}{K+1}\right)^2\right\}.
 \label{eq:magic-sufficient-physical-threshold}
\end{equation}
This choice ensures \(Cp^\alpha\leq p^{\alpha/2}\) whenever
\(0<p\leq p_{\mathrm{th}}\). For all sufficiently large \(d\),
\(Ad^s\leq p_{\mathrm{th}}^{-\alpha d/4}\leq p^{-\alpha d/4}\).
Substituting these inequalities into
Eq.~\eqref{eq:magic-uniform-primary-distance-bound} gives
\(\epsilon_G(p,d)\leq p^{\alpha d/4}\), which is at most \(p\)
once \(d\geq4/\alpha\). The required lower bound on \(d\) is
independent of \(p\) in this range. Consequently, every raw copy
has the indexed bound
\(x_{v,w,R}\leq x(p):=(K+1)p\).
The threshold choice also gives
\(x(p)/x_{\mathrm{dist}}\leq\sqrt p\), which will control the
distillation error.

We now choose the distillation level so that the workshop error also
decreases exponentially with \(d\). For 15-to-1 distillation, use
the least \(L\geq1\) satisfying \(3^L\geq d\); for Reed--Solomon
distillation, use the least \(L\geq1\) satisfying \((L+1)!\geq d\).
The ratio bound above and the workshop estimates then give
\(\epsilon^{\mathrm{ws}}_{v,w}=O(p^{d/2})\).

For these level choices, assume that the target circuit can be
compiled so that a fixed polynomial in the code distance bounds the
number of gadget occurrences on every complete factory path.
Also assume fixed polynomial bounds in \(d\) for the number of
computation gadget and workshop occurrences on each ideal computation
path and for the comparison constants \(c_{\mathrm{TV},u}\).
All these bounds are uniform in \(p\).
Under the theorem's standing hypotheses, the total budget is then
bounded by a polynomial in \(d\) times
\(p^{\alpha d/4}+p^{d/2}\). Since \(p_{\mathrm{th}}<1\),
these polynomial factors can be absorbed by decreasing the exponent.
Taking \(\kappa:=\min\{\alpha/8,1/4\}>0\), there is a constant
\(d_0\), independent of \(p,d\), such that
\begin{equation}
 d_{\mathrm{TV}}(\widetilde p,p^{\mathrm{tar}})
 \leq\epsilon_{\mathrm{tot}}\leq p^{\kappa d},
 \qquad 0<p\leq p_{\mathrm{th}},\quad d\geq d_0.
 \label{eq:magic-exponential-output-error}
\end{equation}
Hence the sufficient physical threshold is positive, the output
error decreases as \(p^{\Omega(d)}\), and every fixed
\(0<p\leq p_{\mathrm{th}}\) permits arbitrarily small distribution
error by increasing \(d\) and choosing \(L\) as above.

\endgroup

\section{qLDPC codes and some primitive gadgets}
\label{sec:qldpc-codes-primitive-gadgets}

{To instantiate the abstract code-type and gadget libraries of
Sections~\ref{sec:fault-tolerance-of-dynamic-circuits}--\ref{sec:magic-distillation-and-classical-simulation},
this section constructs CSS qLDPC code types with gauge registers and
verifies a library of primitive physical gadgets.
Starting from CSS codes~\cite{CS96,Ste96}, we define correctable-support
families via connected-error and cluster
arguments~\cite{AGP07,KP13,Got14,HNP25}.
We then build a shared
repeated-syndrome-extraction framework using coloration
schedules~\cite{TDB22}, two-stage bulk-and-boundary decoding, and
extended-spacetime fault witnesses~\cite{Got14,HNP25}.
The repeated-extraction framework yields error-correction gadgets under
the prescribed input-error conditions, and transversal state-preparation
gadgets from arbitrary physical inputs.
Complementing them, single-layer circuits without ancillas realize
destructive measurements as well as five transversal Clifford gadgets:
Pauli, CNOT, same-code and code-dual Hadamard, and self-dual phase
gates~\cite{HNP25,TTF25}.}

{Within the same repeated-extraction framework, we also adapt
homological code surgery~\cite{Zhang2025Injection} to codes with gauge
registers for nondestructive logical Pauli measurements using
deformed-check rounds and two-stage boundary decoding.
Finally, we analyze surface-code magic-state injection by
combining triangular initialization~\cite{Li_2015} with a circuit-level
spacetime adaptation of the corner-distance argument of
Ref.~\cite[Lemma~32]{Zhang2026Accelerating}.
This yields primary and supplementary bad-support families that
separate \(p^{\Omega(d)}\)
encoding failure from \(O(p)\) logical target error.}

In every physical circuit specified below, each layer includes a
one-qubit identity-gate location on every qubit of the stated circuit
support that is unused by the other gates in that layer. These
locations are subject to the noise model and are included in the
circuit's branch-location sets and fault-response maps.

The probability bounds concern executed locations \((u,\ell)\) on
the realized physical path, conditioned on a positive-probability
incoming history. The branch-location identifications of
Subsection~\ref{subsec:logical-error-setup} transport the relevant
physical families, including each \allowbreak{}supplementary family of a noisy
preparation. Indexed badness is failure to avoid either the \allowbreak{}primary
or \allowbreak{}supplementary family, so its probability bound uses their union.

\subsection{Linear codes, CSS codes, and qLDPC codes}
\label{subsec:linear-css-and-qldpc-codes}

We fix the binary notation and decoder conventions used in the
primitive gadgets. Here and below, CSS codes come with
specified logical qubits and may have gauge qubits.
Classical minimum-weight decoding supplies the corrections for the
two Pauli sectors of a CSS code. We specify how
these corrections determine the syndrome and logical residual, then
state the bounded-check-weight assumptions for a qLDPC family.

\subsubsection[Binary linear codes]{Binary linear codes}

Let \(I\) be a finite set.  All binary vectors are column vectors.
For \(e\in\mathbb F_2^I\), define its support and Hamming weight by
\begin{equation}
    \operatorname{supp}(e):=\{i\in I:e_i=1\},
    \qquad
    \operatorname{wt}(e):=|\operatorname{supp}(e)|.
    \label{eq:qldpc-binary-support-weight}
\end{equation}
For \(A\subseteq I\), the notation \(e|_A\in\mathbb F_2^I\)
denotes restriction to \(A\), extended by zero to the original
coordinate set:
\begin{equation}
    (e|_A)_i=
    \begin{cases}
        e_i,&i\in A,\\
        0,&i\notin A.
    \end{cases}
    \label{eq:qldpc-vector-restriction}
\end{equation}
We identify vectors on \(A\) with their zero extensions to \(I\).
Accordingly, \(e|_A\) may also denote the subvector \((e_i)_{i\in A}\)
when the ambient space is \(\mathbb F_2^A\).

\begin{definition}[Binary linear code]
\label{def:binary-linear-code}
Let \(I\) and \(J\) be finite sets.  A binary check matrix
\(H\in\mathbb F_2^{J\times I}\) defines the binary linear code
\begin{equation}
    \mathcal C_{\mathrm{lin}}(H)
       :=\ker H
       =\{x\in\mathbb F_2^I:Hx=0\}.
    \label{eq:linear-code-check-matrix}
\end{equation}
Its elements are called \emph{codewords}. The code has length
\(n\), dimension \(k\), and distance \(d\), defined by
\begin{equation}
    n:=|I|,
    \qquad
    k:=\dim_{\mathbb F_2}\mathcal C_{\mathrm{lin}}(H)
      =n-\operatorname{rank}H,
    \qquad
    d:=\min_{x\in\mathcal C_{\mathrm{lin}}(H)\setminus\{0\}}
           \operatorname{wt}(x).
    \label{eq:linear-code-parameters}
\end{equation}
We use the convention \(\min\varnothing=+\infty\), so that
\(d=+\infty\) when \(k=0\).
The code parameters are denoted by \([n,k,d]\).
\end{definition}

If an error vector \(e\in\mathbb F_2^I\) changes a codeword \(x\)
to \(x+e\), the check outcomes satisfy
\begin{equation}
    H(x+e)=Hx+He=He.
    \label{eq:linear-code-error-checks}
\end{equation}
Thus the check outcomes depend only on \(e\), independently of
the codeword \(x\).

\begin{definition}[Consistent syndrome]
\label{def:consistent-syndrome}
Let \(H\in\mathbb F_2^{J\times I}\) be a binary check matrix.
The syndrome of an error vector
\(e\in\mathbb F_2^I\) is
\begin{equation}
    \operatorname{syn}_H(e):=He\in\mathbb F_2^J.
    \label{eq:general-check-syndrome}
\end{equation}
A vector \(s\in\mathbb F_2^J\) is called a
\emph{consistent syndrome for \(H\)} if there exists
\(e\in\mathbb F_2^I\) such that \(He=s\).
The set of consistent syndromes is therefore
\begin{equation}
    \operatorname{im}H=\{He:e\in\mathbb F_2^I\}.
    \label{eq:general-consistent-syndromes}
\end{equation}
\end{definition}

A syndrome specifies the feasible corrections, but may not select
one uniquely. We fix tie breaking once, so all gadget data and proofs
use the same correction for a given syndrome.

\begin{definition}[Minimum-weight decoder; {\cite[Definition~6.1]{HNP25}}]
\label{def:minimum-weight-decoder}
Let \(H\in\mathbb F_2^{J\times I}\) be a binary check matrix.
Fix a total ordering of \(\mathbb F_2^I\).
The associated \emph{minimum-weight decoder} is the map
\begin{equation}
    D_H:\operatorname{im}H\longrightarrow\mathbb F_2^I
    \label{eq:general-minimum-weight-decoder-domain}
\end{equation}
that assigns to each \(s\in\operatorname{im}H\)
the first vector, in the fixed ordering, among the minimizers
\begin{equation}
    D_H(s)\in
    \underset{\substack{e\in\mathbb F_2^I\\He=s}}
               {\operatorname{argmin}}
    \operatorname{wt}(e).
    \label{eq:general-minimum-weight-decoder}
\end{equation}
For an error vector \(e\), the residual vector after correction is
\begin{equation}
    \ell:=e+D_H(He),
    \qquad H\ell=0.
    \label{eq:general-decoder-residual}
\end{equation}
\end{definition}

\subsubsection[Calderbank--Shor--Steane (CSS) codes and Pauli errors]{Calderbank--Shor--Steane (CSS) codes and Pauli errors}

Fix a physical qubit support \(Q_{\mathrm P}\) with
\(|Q_{\mathrm P}|=n\), together with an ordering of its qubits.
The \(X\)- and \(Z\)-type Pauli operators associated with \(e\in \mathbb F_2^{Q_{\mathrm P}}\) are
\begin{equation}
    X(e):=\bigotimes_{q\in Q_{\mathrm P}}X_q^{e_q},
    \qquad
    Z(e):=\bigotimes_{q\in Q_{\mathrm P}}Z_q^{e_q}.
    \label{eq:qldpc-binary-paulis}
\end{equation}
Here \(X_q,Y_q,Z_q\) are the usual single-qubit Pauli  operators on
\(\mathcal H_q\), and \(X_q^0=Z_q^0=\mathbb I_q\).
Every \(P\in\operatorname{Pauli}(Q_{\mathrm P})\), with the
convention of Eq.~\eqref{eq:pauli-set}, has a unique representation
\begin{equation}
    P=P(e_X,e_Z)
    :=i^{|\operatorname{supp}(e_X)\cap\operatorname{supp}(e_Z)|}
      X(e_X)Z(e_Z).
    \label{eq:qldpc-pauli-binary-representation}
\end{equation}
We call \(X(e_X)\) and \(Z(e_Z)\) the \(X\) and \(Z\) components
of \(P\), respectively.
The support and weight of \(P\) are
\begin{equation}
    \operatorname{supp}(P)
    =\operatorname{supp}(e_X)\cup\operatorname{supp}(e_Z),
    \qquad
    \operatorname{wt}(P)=|\operatorname{supp}(P)|.
    \label{eq:qldpc-pauli-support-weight}
\end{equation}
Write \(A\sim_{\mathrm P}B\) if \(A=\zeta B\) for a Pauli phase
\(\zeta\in\{1,-1,i,-i\}\).
Then
\begin{align}
    P(e_X,e_Z)P(f_X,f_Z)
       &\sim_{\mathrm P}P(e_X+f_X,e_Z+f_Z),\\
    X(e)Z(f)&=(-1)^{e^{\T}f}Z(f)X(e).
    \label{eq:qldpc-pauli-multiplication}
\end{align}
The additions and the inner product in the exponent of \((-1)\)
are binary.

\begin{definition}[CSS code with specified logical qubits; stabilizer construction: {\cite{CS96,Ste96}}]
\label{def:qldpc-css-code}

A CSS code on \(Q_{\mathrm P}\)
encoding the specified logical qubits \(Q_{\mathrm L}\)
is defined by two binary check matrices \(H_X,H_Z\) and two logical
generator matrices \(L_X,L_Z\).
\begin{equation}
    H_X\in\mathbb F_2^{J_X\times Q_{\mathrm P}},
    \qquad
    H_Z\in\mathbb F_2^{J_Z\times Q_{\mathrm P}},
    \qquad
    L_X,L_Z\in\mathbb F_2^{Q_{\mathrm L}\times Q_{\mathrm P}}.
    \label{eq:qldpc-css-check-matrices}
\end{equation}
Here \(J_X\) and \(J_Z\) index the check rows.
Redundant check rows are allowed. The four matrices satisfy
\begin{equation}
    H_XH_Z^{\T}=0,\qquad
    H_ZL_X^{\T}=0,\qquad
    H_XL_Z^{\T}=0,\qquad
    L_XL_Z^{\T}=I_{Q_{\mathrm L}},
    \label{eq:css-protected-logical-matrices}
\end{equation}
where \(I_{Q_{\mathrm L}}\) is the binary identity matrix on
\(\mathbb F_2^{Q_{\mathrm L}}\).

The stabilizer group is
\begin{equation}
    \mathcal S_{\mathcal C}
    :=\left\langle
        \{X((H_X)_{a,\bullet}^{\T}):a\in J_X\}
        \cup\{Z((H_Z)_{b,\bullet}^{\T}):b\in J_Z\}
      \right\rangle.
    \label{eq:qldpc-css-stabilizer}
\end{equation}
For each \(q\in Q_{\mathrm L}\),
\(X((L_X)_{q,\bullet}^{\T})\) and \(Z((L_Z)_{q,\bullet}^{\T})\) act
as \(X\) and \(Z\), respectively, on logical qubit \(q\).
The code space is
\begin{equation}
    \mathcal C:=
      \{|\psi\rangle\in\mathcal H_{Q_{\mathrm P}}:
           g|\psi\rangle=|\psi\rangle
           \text{ for all }g\in\mathcal S_{\mathcal C}\}.
    \label{eq:qldpc-css-code-space}
\end{equation}

Let \(n:=|Q_{\mathrm P}|\) and \(k:=|Q_{\mathrm L}|\).
Define
\begin{equation}
    r_X:=\operatorname{rank}H_X,
    \qquad r_Z:=\operatorname{rank}H_Z,
    \qquad r:=r_X+r_Z.
    \label{eq:qldpc-check-ranks}
\end{equation}
The code-space projector and the dimension of \(\mathcal C\) are
\begin{equation}
    \Pi_0=2^{-r}\sum_{g\in\mathcal S_{\mathcal C}}g,
    \qquad
    \dim\mathcal C=\operatorname{Tr}\Pi_0=2^{n-r}.
    \label{eq:qldpc-code-dimension}
\end{equation}
Thus the code space encodes \(n-r\) qubits.
The relations in Eq.~\eqref{eq:css-protected-logical-matrices} imply \(k\le n-r\).

The remaining encoded qubits form the gauge register \(Q_{\mathrm G}\), with
\(|Q_{\mathrm G}|=n-r-k\). If \(Q_{\mathrm G}\ne\varnothing\), choose gauge generator
matrices \(F_X,F_Z\in\mathbb F_2^{Q_{\mathrm G}\times Q_{\mathrm P}}\) satisfying
\begin{align}
    H_ZF_X^{\T}&=0, & H_XF_Z^{\T}&=0,\nonumber\\
    L_ZF_X^{\T}&=0, & L_XF_Z^{\T}&=0,\nonumber\\
    F_XF_Z^{\T}&=I_{Q_{\mathrm G}}.
    \label{eq:css-gauge-generator-matrices}
\end{align}
Here \(I_{Q_{\mathrm G}}\) is the binary identity matrix on \(\mathbb F_2^{Q_{\mathrm G}}\).
The rows indexed by \(q\in Q_{\mathrm G}\) give the \(X\) and \(Z\) operators
on gauge qubit \(q\).

The \(X\)- and \(Z\)-sector distances and the code distance for the
specified logical qubits are
\begin{align}
    d_X&:=\min\{\operatorname{wt}(e):H_Ze=0,\ L_Ze\ne0\},\nonumber\\
    d_Z&:=\min\{\operatorname{wt}(e):H_Xe=0,\ L_Xe\ne0\},\nonumber\\
    d&:=\min\{d_X,d_Z\}.
    \label{eq:css-specified-logical-distances}
\end{align}
The minima defining \(d_X\) and \(d_Z\) range over
\(e\in\mathbb F_2^{Q_{\mathrm P}}\).
The code parameters are denoted by \([[n,k,d]]\).
\end{definition}

The code distance is the minimum weight of  a Pauli operator that
preserves \(\mathcal C\) and anticommutes with a logical  Pauli operator on \(Q_{\mathrm L}\). Thus
\begin{equation}
    d=\min\left\{\operatorname{wt}(P):
        \begin{array}{l}
            P\in\operatorname{Pauli}(Q_{\mathrm P}),\quad P\mathcal C=\mathcal C,\\
            P\text{ anticommutes with }
            X((L_X)_{q,\bullet}^{\T})\text{ or }Z((L_Z)_{q,\bullet}^{\T})
            \text{ for some }q\in Q_{\mathrm L}
        \end{array}
        \right\}.
    \label{eq:css-specified-distance-paulis}
\end{equation}
For a code-preserving \(P(e_X,e_Z)\), anticommutation with one of
the logical Pauli operators on \(Q_{\mathrm L}\) is equivalent to
\(L_Ze_X\ne0\) or \(L_Xe_Z\ne0\).
The corresponding pure \(X\) or \(Z\) component also preserves
\(\mathcal C\) and has weight at most \(\operatorname{wt}(P)\).
Conversely, every pure \(X\) or \(Z\) Pauli operator contributing to the Pauli-sector
minima in Eq.~\eqref{eq:css-specified-logical-distances} is a
candidate
for the minimum in Eq.~\eqref{eq:css-specified-distance-paulis},
which therefore equals
\(\min\{d_X,d_Z\}\).

A Pauli error \(P(e_X,e_Z)\) is \emph{trivial}, meaning
that it preserves \(\mathcal C\) and acts trivially on the logical
qubits, exactly when
\(e_X\in\ker H_Z\cap\ker L_Z\) and \(e_Z\in\ker H_X\cap\ker L_X\).

For a conventional CSS code, \(k=n-r\) and all encoded qubits are
logical qubits. The distances \(d_X,d_Z,d\) then coincide with the
ordinary CSS distances, with
\begin{align}
    d_X&=\min\left\{
        \operatorname{wt}(e):
        e\in\ker H_Z\setminus\operatorname{im}H_X^{\T}
    \right\},\label{eq:qldpc-x-distance}\\
    d_Z&=\min\left\{
        \operatorname{wt}(e):
        e\in\ker H_X\setminus\operatorname{im}H_Z^{\T}
    \right\}.
    \label{eq:qldpc-z-distance}
\end{align}

\subsubsection[CSS syndromes and minimum-weight decoding]{CSS syndromes and minimum-weight decoding}

For \(P=P(e_X,e_Z)\), the commutation relations with the
stabilizer checks are
\begin{align}
    X((H_X)_{a,\bullet}^{\T})P
    &=(-1)^{(H_Xe_Z)_a}P X((H_X)_{a,\bullet}^{\T}),\\
    Z((H_Z)_{b,\bullet}^{\T})P
    &=(-1)^{(H_Ze_X)_b}P Z((H_Z)_{b,\bullet}^{\T}).
    \label{eq:qldpc-check-error-commutation}
\end{align}
Every vector in \(\mathcal C\) is fixed by these checks.
Consequently, for every nonzero \(|\psi\rangle\in\mathcal C\),
the vector \(P|\psi\rangle\) is a simultaneous eigenvector of
all the checks, with
\begin{align}
    X((H_X)_{a,\bullet}^{\T})P|\psi\rangle
    &=(-1)^{(H_Xe_Z)_a}P|\psi\rangle,
    &&a\in J_X,\\
    Z((H_Z)_{b,\bullet}^{\T})P|\psi\rangle
    &=(-1)^{(H_Ze_X)_b}P|\psi\rangle,
    &&b\in J_Z.
\end{align}
Recording an eigenvalue \(+1\) as the bit zero and an eigenvalue
\(-1\) as the bit one, we define the syndrome of \(P\) by
\begin{equation}
    \operatorname{syn}(P(e_X,e_Z))
    :=(s_Z,s_X)
    =\bigl(\operatorname{syn}_{H_X}(e_Z),
           \operatorname{syn}_{H_Z}(e_X)\bigr)
    =(H_Xe_Z,H_Ze_X).
    \label{eq:qldpc-css-syndrome}
\end{equation}
Here \(s_Z\in\mathbb F_2^{J_X}\) records the outcomes of the
\(X\) checks and depends only on the \(Z\)-error vector \(e_Z\),
whereas \(s_X\in\mathbb F_2^{J_Z}\) records the outcomes of the
\(Z\) checks and depends only on the \(X\)-error vector \(e_X\).
The subscript of a syndrome block names the Pauli sector detected by the checks.
In particular, the syndrome depends on the Pauli error \(P\),
but not on the encoded vector \(|\psi\rangle\).

For the CSS code with check matrices \((H_X,H_Z)\), the
consistent Pauli syndromes are the pairs in
\begin{equation}
    \operatorname{im}H_X\times\operatorname{im}H_Z.
    \label{eq:qldpc-consistent-syndromes}
\end{equation}

\begin{definition}[CSS minimum-weight decoder; {\cite[Definition~6.1]{HNP25}}]
\label{def:qldpc-minimum-weight-decoder}
Fix minimum-weight decoders for \(H_Z\) and \(H_X\), and set
\begin{align}
    D_X&:=D_{H_Z}:
        \operatorname{im}H_Z
        \longrightarrow\mathbb F_2^{Q_{\mathrm P}},
        \label{eq:qldpc-mw-x}\\
    D_Z&:=D_{H_X}:
        \operatorname{im}H_X
        \longrightarrow\mathbb F_2^{Q_{\mathrm P}}.
        \label{eq:qldpc-mw-z}
\end{align}
Thus \(D_X(s_X)\) is the binary correction for the \(X\)-error
component, determined by the \(Z\)-check syndrome \(s_X\);
\(D_Z(s_Z)\) is the binary correction for the \(Z\)-error
component, determined by the \(X\)-check syndrome \(s_Z\).

The \emph{CSS minimum-weight decoder} assigns to each
\(s=(s_Z,s_X)\in
\operatorname{im}H_X\times\operatorname{im}H_Z\) the Hermitian Pauli
correction
\begin{equation}
    D(s):=P\bigl(D_X(s_X),D_Z(s_Z)\bigr).
    \label{eq:qldpc-css-correction}
\end{equation}
The identities
\[
    H_ZD_X(s_X)=s_X,
    \qquad
    H_XD_Z(s_Z)=s_Z
\]
imply
\begin{equation}
    \operatorname{syn}(D(s))=s.
\end{equation}
\end{definition}

For an actual error
\(P(e_X,e_Z)\), write
\begin{equation}
    \widehat e_X:=D_X(H_Ze_X),
    \qquad \widehat e_Z:=D_Z(H_Xe_Z),
    \qquad
    \widetilde e_X:=e_X+\widehat e_X,
    \quad \widetilde e_Z:=e_Z+\widehat e_Z.
    \label{eq:qldpc-decoder-residual-vectors}
\end{equation}
The \emph{corrected Pauli operator}  is \(D(s)P(e_X,e_Z)\), where
\(s=\operatorname{syn}(P(e_X,e_Z))\).  It satisfies
\begin{equation}
    D(s)P(e_X,e_Z)\sim_{\mathrm P}P(\widetilde e_X,\widetilde e_Z),
    \qquad H_Z\widetilde e_X=0,\quad H_X\widetilde e_Z=0.
    \label{eq:qldpc-corrected-pauli}
\end{equation}
We say that decoding \emph{succeeds} for this error if
\(D(s)P(e_X,e_Z)\) is trivial.
Since the corrected operator preserves \(\mathcal C\), this is
equivalent to
\begin{equation}
    \widetilde e_X\in\ker L_Z,
    \qquad
    \widetilde e_Z\in\ker L_X.
    \label{eq:qldpc-decoding-success}
\end{equation}

The decoder is defined by a finite minimization. Its correctness
arguments below do not assume that this minimization can be carried
out efficiently.

\subsubsection[Quantum low-density parity-check (qLDPC) codes]{Quantum low-density parity-check (qLDPC) codes}

Consider a family \(\{\mathcal C_j\}_{j\ge1}\) of CSS codes of
lengths \(n_j\to\infty\), with parameters \([[n_j,k_j,d_j]]\).
It is a \emph{qLDPC family} if its check matrices can be chosen
with row weights at most \(w_{\mathrm{row}}\) and column weights
at most \(w_{\mathrm{col}}\), for fixed positive integers
\(w_{\mathrm{row}},w_{\mathrm{col}}\) independent of \(j\).
Both bounds apply to each of \(H_X^{(j)}\) and \(H_Z^{(j)}\).
We refer to a member, equipped with these check matrices, as a
CSS qLDPC code, and suppress \(j\) when discussing that member.

\subsection{qLDPC code types}
\label{subsec:qldpc-code-types}

A qLDPC code type must specify both a decoder and the physical
supports on which arbitrary linear deviations are correctable. We
construct its reversible decoder from the fixed CSS correction map
and define bad supports by error density in connected sets. The
component and counting results below provide the deterministic
correctability criterion and the probability estimates used by the
primitive gadgets.

\begin{definition}[Adjacency graphs and connected components; adjacency graph: {\cite[Definition~6.2]{HNP25}}]
\label{def:qldpc-adjacency-components}
For a binary matrix \(H\) with columns indexed by
\(I\), define its adjacency graph
\(G_{\mathrm{adj}}[H]\) as the simple undirected graph with vertex
set \(I\), where distinct vertices \(q,q'\) are
adjacent if some row of \(H\) is nonzero in both columns.
For the CSS code, set
\begin{equation}
    G_X:=G_{\mathrm{adj}}[H_Z],
    \qquad
    G_Z:=G_{\mathrm{adj}}[H_X].
    \label{eq:qldpc-sector-adjacency-graphs}
\end{equation}
The subscripts label the error component: \(G_X\) is associated
with \(X\) errors and \(G_Z\) with \(Z\) errors.

For a finite simple undirected graph \(G=(V,E)\) and
\(A\subseteq V\), write \(G[A]\) for the induced subgraph on \(A\).
Define the family of nonempty connected vertex sets by
\begin{equation}
    \operatorname{Conn}(G)
    :=\{C\subseteq V:C\ne\varnothing,\ G[C]\text{ is connected}\}
    \subseteq 2^V.
    \label{eq:qldpc-connected-set-family}
\end{equation}
Write \(\operatorname{Comp}_G(A)\) for the family of vertex sets
of the connected components of \(G[A]\):
\begin{equation}
    \operatorname{Comp}_G(A)
    :=\{C\subseteq A:G[C]\text{ is a connected component of }G[A]\}
    \subseteq 2^V.
    \label{eq:qldpc-component-family}
\end{equation}
\end{definition}

Let \(w_{\mathrm{row}}\) and \(w_{\mathrm{col}}\) bound the row
and column weights of a check matrix \(H\), respectively.
Then \(G_{\mathrm{adj}}[H]\) has maximum degree at most
\begin{equation}
    w_{\mathrm{col}}(w_{\mathrm{row}}-1),
    \label{eq:qldpc-adjacency-degree-bound}
\end{equation}
because each qubit belongs to at most \(w_{\mathrm{col}}\) checks,
each of which contributes at most \(w_{\mathrm{row}}-1\) neighbors.

\begin{proposition}[Logical errors contain a large connected component;
    gauge-free case: {\cite[Lemma~1]{KP13}} and
    {\cite[proof of Theorem~3]{Got14}}]
\label{prop:qldpc-logical-error-component}
Let \(\mathcal C\) be a CSS code with adjacency graphs
\(G_X=G_{\mathrm{adj}}[H_Z]\) and
\(G_Z=G_{\mathrm{adj}}[H_X]\).

For every \(\ell\in\ker H_Z\),
\begin{equation}
    \ell|_C\in\ker H_Z
    \qquad
    \text{for every }
    C\in\operatorname{Comp}_{G_X}(\operatorname{supp}(\ell)).
    \label{eq:qldpc-component-zero-syndrome}
\end{equation}
If \(\ell\notin\ker L_Z\), then at least one
such component \(C\) satisfies
\begin{equation}
    \ell|_C\notin\ker L_Z,
    \qquad
    |C|=\operatorname{wt}(\ell|_C)\ge d_X\ge d.
    \label{eq:qldpc-large-logical-component}
\end{equation}

Similarly, for every \(\ell\in\ker H_X\),
\begin{equation}
    \ell|_C\in\ker H_X
    \qquad
    \text{for every }
    C\in\operatorname{Comp}_{G_Z}(\operatorname{supp}(\ell)).
    \label{eq:qldpc-z-component-zero-syndrome}
\end{equation}
If \(\ell\notin\ker L_X\), then at least one
such component \(C\) satisfies
\begin{equation}
    \ell|_C\notin\ker L_X,
    \qquad
    |C|=\operatorname{wt}(\ell|_C)\ge d_Z\ge d.
    \label{eq:qldpc-large-z-logical-component}
\end{equation}

Consequently, for every
Pauli operator \(P(e_X,e_Z)\) that preserves
\(\mathcal C\) and acts nontrivially on the logical qubits, there exists
\begin{equation}
    C\in
    \operatorname{Comp}_{G_X}(\operatorname{supp}(e_X))
    \cup
    \operatorname{Comp}_{G_Z}(\operatorname{supp}(e_Z))
    \qquad\text{with}\qquad |C|\ge d.
\end{equation}
\end{proposition}

\begin{proof}
For an \(X\)-sector component \(C\), a row of \(H_Z\) cannot meet
two different components of \(\operatorname{supp}(\ell)\): its
nonzero columns are pairwise adjacent. Thus every check parity on
\(\ell|_C\) equals the corresponding parity on \(\ell\), or is zero,
so \(H_Z(\ell|_C)=0\). If every component restriction belonged to
\(\ker L_Z\), their sum
\(\ell\) would belong to that space too. A component with nontrivial logical action therefore
exists, and its weight is at least \(d_X\). Exchanging \(X\) and
\(Z\) proves the other Pauli-sector statement.
A code-preserving Pauli operator that acts nontrivially on the
logical qubits has \(L_Ze_X\ne0\) or \(L_Xe_Z\ne0\), so one of the two
Pauli-sector statements gives the claimed component.
\end{proof}

We count connected sets and subsets of them to bound the number of
possible fault witnesses. The following notation will also describe
the code-type bad families.

\begin{definition}[Clustering sets; {\cite[Definition~6.4]{HNP25}}]
\label{def:qldpc-clustering-sets}
For a finite graph \(G=(V,E)\) and integers \(1\le t\le m\le|V|\),
define the family of \((m,t)\)-clustering sets by
\begin{equation}
    \mathcal C_G(m,t)
    :=\bigcup_{\substack{C\in\operatorname{Conn}(G)\\|C|=m}}
       \{B\subseteq C:|B|=t\}
    \subseteq 2^V.
    \label{eq:qldpc-clustering-sets}
\end{equation}
In particular, \(\mathcal C_G(m,m)\) is the family of connected
sets of size \(m\).  A clustering set \(B\) with \(t<m\) need
not itself be connected.
\end{definition}

For \(F\subseteq V\), the notation of
Definition~\ref{def:B-avoiding-set} gives
\begin{equation}
    F\in\operatorname{Avoid}_V(\mathcal C_G(m,t))
    \quad\Longleftrightarrow\quad
    |F\cap C|<t
    \quad\text{for every }C\in\mathcal C_G(m,m).
    \label{eq:qldpc-clustering-avoidance}
\end{equation}
Indeed, \(F\) contains a member of \(\mathcal C_G(m,t)\) if and
only if some connected \(m\)-vertex set contains at least \(t\)
vertices of \(F\).

\begin{lemma}[Cluster counting: connected sets and cluster covers;
    {\cite[Lemma~5]{AGP07}} and {\cite[Lemma~2]{Got14}}]
\label{lem:qldpc-cluster-counting}
Let \(G=(V,E)\) be a finite graph of maximum degree at most
\(\Delta\), where \(\Delta\ge1\).  Fix a nonempty set
\(S\subseteq V\), and let \(m\) be an integer with
\(|S|\le m\le|V|\).
\begin{enumerate}
    \item The number of connected vertex sets of size \(m\)
    containing \(S\) satisfies
    \begin{equation}
        M_G^{\mathrm{conn}}(m,S)
        :=\left|\{C\in\operatorname{Conn}(G):
                    |C|=m, S\subseteq C\}\right|
        \le e^{|S|-1}(e\Delta)^{m-|S|}.
        \label{eq:qldpc-connected-count}
    \end{equation}
    \item Define the family of cluster covers of \(S\) by
    \begin{equation}
        \operatorname{CO}_G(m,S)
        :=\left\{C\subseteq V:
          \begin{array}{l}
             |C|=m,\quad S\subseteq C,\\
             K\cap S\ne\varnothing
                \text{ for every }K\in\operatorname{Comp}_G(C)
          \end{array}
           \right\}.
        \label{eq:qldpc-cluster-cover-family}
    \end{equation}
    Their number obeys the same bound:
    \begin{equation}
        M_G^{\mathrm{cov}}(m,S)
        :=|\operatorname{CO}_G(m,S)|
        \le e^{|S|-1}(e\Delta)^{m-|S|}.
        \label{eq:qldpc-cluster-cover-count}
    \end{equation}
\end{enumerate}
Here \(e\) is the base of the natural logarithm.
\end{lemma}

\begin{remark}[Interpretation of cluster covers]
A cover may equivalently be written as
\(C=\bigcup_{i=1}^{a}C_i\), with
\(C_i\in\operatorname{Conn}(G)\), \(C_i\cap S\ne\varnothing\)
for every \(i\), and \(S\subseteq C\).
To see the equivalence, one may take the \(C_i\) to be the
components of \(G[C]\).  Conversely, every component of a union
of such \(C_i\) contains one of those sets and therefore meets \(S\).
\end{remark}

Use the specified logical and gauge registers \(Q_{\mathrm L}\)
and \(Q_{\mathrm G}\) in the code type.
Choose the labels of these registers disjoint from one another and
from the ambient physical set \(Q\), and put \(g:=|Q_{\mathrm G}|=n-r-k\).
 Construct an encoding isometry
\begin{equation}
    W:\mathcal H_{Q_{\mathrm{LG}}}\longrightarrow\mathcal H_{Q_{\mathrm P}},
    \qquad
    \operatorname{im}W=\mathcal C,
    \qquad
    \mathcal H_{Q_{\mathrm{LG}}}\cong(\mathbb C^2)^{\otimes(k+g)}.
    \label{eq:qldpc-encoding-isometry}
\end{equation}

For \(\tau\in\{X,Z\}\) and \(q\in Q_{\mathrm{LG}}\), write the specified
physical Pauli generators as
\[
    \overline{\tau}_q:=
    \begin{cases}
        \tau((L_\tau)_{q,\bullet}^{\T}), & q\in Q_{\mathrm L},\\
        \tau((F_\tau)_{q,\bullet}^{\T}), & q\in Q_{\mathrm G}.
    \end{cases}
\]
By Eqs.~\eqref{eq:css-protected-logical-matrices}
and~\eqref{eq:css-gauge-generator-matrices}, these operators preserve
\(\mathcal C\) and satisfy
\(\overline Z_p\overline X_q=(-1)^{\delta_{pq}}\overline X_q\overline Z_p\)
for all \(p,q\in Q_{\mathrm{LG}}\).
For \(u\in\mathbb F_2^{Q_{\mathrm{LG}}}\), let \(\mathcal C_u\) be the
joint eigenspace in \(\mathcal C\) with eigenvalue \((-1)^{u_q}\) for each
\(\overline Z_q\). For \(v\in\mathbb F_2^{Q_{\mathrm{LG}}}\), the product
\(\prod_{q\in Q_{\mathrm{LG}}}\overline X_q^{v_q}\) maps
\(\mathcal C_u\) unitarily onto \(\mathcal C_{u+v}\).
These \(2^{k+g}\) eigenspaces thus have equal dimensions and form an
orthogonal decomposition of \(\mathcal C\). Since \(\dim\mathcal C=2^{k+g}\),
each is one-dimensional.
Choose a unit vector \(|0_{\mathcal C}\rangle\in\mathcal C_0\) and set
\[
    W|u\rangle
      :=\left(\prod_{q\in Q_{\mathrm{LG}}}\overline X_q^{u_q}\right)
          |0_{\mathcal C}\rangle .
\]
Then \(WX_q=\overline X_q W\) and \(WZ_q=\overline Z_q W\), where
\(X_q\) and \(Z_q\) act on the input qubit \(q\).
Thus \(W^{\dagger}W=\mathbb I_{Q_{\mathrm{LG}}}\) and \(WW^{\dagger}=\Pi_0\).

For \(s=(s_Z,s_X)\in\operatorname{im}H_X\times\operatorname{im}H_Z\),
let \(\mathcal H(s)\) be the simultaneous check eigenspace
\begin{equation}
    \mathcal H(s):=
    \left\{|\psi\rangle\in\mathcal H_{Q_{\mathrm P}}:
      \begin{array}{ll}
      X((H_X)_{a,\bullet}^{\T})|\psi\rangle=(-1)^{(s_Z)_a}|\psi\rangle
        &a\in J_X,\\
      Z((H_Z)_{b,\bullet}^{\T})|\psi\rangle=(-1)^{(s_X)_b}|\psi\rangle
        &b\in J_Z
      \end{array}
    \right\}.
    \label{eq:qldpc-syndrome-eigenspace}
\end{equation}
The orthogonal projector onto this space is
\begin{equation}
    \Pi_s=
      \prod_{a\in J_X}
         \frac{\mathbb I+(-1)^{(s_Z)_a}X((H_X)_{a,\bullet}^{\T})}{2}
      \prod_{b\in J_Z}
         \frac{\mathbb I+(-1)^{(s_X)_b}Z((H_Z)_{b,\bullet}^{\T})}{2}.
    \label{eq:qldpc-syndrome-projector}
\end{equation}
All factors commute.  For a consistent \(s\), factors for dependent
checks impose no additional conditions once a set of \(r\)
independent checks is fixed.  Expanding the product for those
independent checks, only the identity term has nonzero trace,
so \(\operatorname{Tr}\Pi_s=2^{n-r}=2^{k+g}\).
Different syndromes specify different eigenvalues of at least one
check, and their eigenspaces are orthogonal.  Since there are
\(2^r\) consistent syndromes, their dimensions sum to \(2^n\).
Consequently,
\begin{equation}
    \Pi_s\Pi_t=\delta_{s,t}\Pi_s,\qquad
    \sum_s\Pi_s
       =\mathbb I_{Q_{\mathrm P}}.
    \label{eq:qldpc-syndrome-resolution}
\end{equation}
Here \(\delta_{s,t}\) is one when \(s=t\) and zero otherwise.
Syndrome labels and sums range over
\(\operatorname{im}H_X\times\operatorname{im}H_Z\).
Choose a linear bijection \(\iota:\mathbb F_2^r\to
\operatorname{im}H_X\times\operatorname{im}H_Z\).
Choose an ordered set \(Q_{\mathrm S}\) of \(r\) syndrome-qubit
labels disjoint from  \(Q\sqcup Q_{\mathrm{LG}}\). For
\(\mathcal H_{Q_{\mathrm S}}
\cong(\mathbb C^2)^{\otimes r}\), write
\begin{equation}
    |s\rangle_{\mathrm S}:=|\iota^{-1}(s)\rangle_{\mathrm S}.
    \label{eq:qldpc-syndrome-basis}
\end{equation}
In particular, the zero syndrome labels \(|0\rangle^{\otimes r}\).
The check matrices may be redundant, but this register still
contains exactly  \(r=n-k-g\) qubits.

For each \(s\), define an isometry that appends its syndrome label:
\begin{equation}
    J_s:\mathcal H_{Q_{\mathrm{LG}}}\longrightarrow\mathcal H_{Q_{\mathrm{LGS}}},
    \qquad J_s|\varphi\rangle=|\varphi\rangle\otimes|s\rangle_{\mathrm S}.
    \label{eq:qldpc-syndrome-embedding}
\end{equation}
Thus \(J_s^{\dagger}J_t=\delta_{s,t}\mathbb I_{Q_{\mathrm{LG}}}\).
Using the fixed correction \(D\), define
\begin{equation}
    U_D:=\sum_s J_sW^{\dagger}D(s)\Pi_s
    :\mathcal H_{Q_{\mathrm P}}\longrightarrow\mathcal H_{Q_{\mathrm{LGS}}}.
    \label{eq:qldpc-decoding-unitary}
\end{equation}
Equation~\eqref{eq:qldpc-check-error-commutation} implies that a
Pauli operator with syndrome \(s\) maps \(\mathcal H(t)\) onto
\(\mathcal H(t+s)\).  In particular,
\begin{equation}
    D(s)\Pi_0D(s)=\Pi_s,\qquad
    \Pi_tD(s)W=\delta_{s,t}D(s)W.
    \label{eq:qldpc-correction-syndrome-sector}
\end{equation}
Since \(D(s)\) is Hermitian, the adjoint of
Eq.~\eqref{eq:qldpc-decoding-unitary} therefore satisfies
\begin{equation}
    U_D^{\dagger}(|\varphi\rangle_{\mathrm{LG}}
        \otimes|s\rangle_{\mathrm S})
       =D(s)W|\varphi\rangle_{\mathrm{LG}}.
    \label{eq:qldpc-inverse-decoding-unitary}
\end{equation}
These identities give both unitary relations explicitly:
\begin{align}
    U_D^{\dagger}U_D
       &=\sum_s\Pi_sD(s)WW^{\dagger}D(s)\Pi_s
         =\sum_s\Pi_s=\mathbb I_{Q_{\mathrm P}},\\
    U_DU_D^{\dagger}
       &=\sum_sJ_sW^{\dagger}D(s)\Pi_sD(s)WJ_s^{\dagger}
         =\sum_sJ_sJ_s^{\dagger}=\mathbb I_{Q_{\mathrm{LGS}}}.
    \label{eq:qldpc-unitarity-identities}
\end{align}
 Also, \(D(0)=\mathbb I\) gives
\begin{equation}
    U_DW|\varphi\rangle_{\mathrm{LG}}
        =|\varphi\rangle_{\mathrm{LG}}\otimes|0\rangle_{\mathrm S},
    \qquad
    \operatorname{enc}(Z)=WZW^{\dagger}.
    \label{eq:qldpc-zero-syndrome-encoding}
\end{equation}
The associated maps, with the conventions of
Definition~\ref{def:code-type}, are
\begin{equation}
    \operatorname{renc}(\Theta)=U_D^{\dagger}\Theta U_D,
    \label{eq:qldpc-reversible-encoding-map}
\end{equation}
and
\begin{equation}
    \operatorname{rdec}(\sigma)=U_D\sigma U_D^{\dagger},
    \qquad
    \operatorname{dec}(\sigma)
      =\operatorname{Tr}_{Q_{\mathrm S}}[U_D\sigma U_D^{\dagger}].
    \label{eq:qldpc-decoding-maps}
\end{equation}
These formulas hold for every
\(Z\in\mathcal L(\mathcal H_{Q_{\mathrm{LG}}})\),
\(\Theta\in\mathcal L(\mathcal H_{Q_{\mathrm{LGS}}})\), and
\(\sigma\in\mathcal L(\mathcal H_{Q_{\mathrm P}})\).

\begin{definition}[qLDPC code types; bad-support families: {\cite[Definition~6.8]{HNP25}}]
\label{def:qldpc-code-types}
Fix the CSS qLDPC code, its encoding isometry \(W\), and its
minimum-weight decoder \(D\), together with the ordered syndrome
support \(Q_{\mathrm S}\) and syndrome labeling \(\iota\), as above.  For a density parameter
\(0<c\le1/2\), define
\begin{align}
    \mathcal B_X(c)
      &:=\bigcup_{m=d}^{n}\mathcal C_{G_X}(m,\lceil cm\rceil),
        \label{eq:qldpc-x-bad-supports}\\
    \mathcal B_Z(c)
      &:=\bigcup_{m=d}^{n}\mathcal C_{G_Z}(m,\lceil cm\rceil),
        \label{eq:qldpc-z-bad-supports}\\
    \mathcal B(c)&:=\mathcal B_X(c)\cup\mathcal B_Z(c)
                   \subseteq2^{Q_{\mathrm P}}.
        \label{eq:qldpc-bad-supports}
\end{align}
 If \(d=+\infty\), the unions above are empty.

The associated tuple is
\begin{equation}
    \operatorname{ctype}_{\mathcal C}(c)
    :=\left(
        Q_{\mathrm P},Q_{\mathrm L},Q_{\mathrm G},Q_{\mathrm S},
        U_D,\mathcal B(c)
      \right).
    \label{eq:qldpc-code-type-tuple}
\end{equation}
Both bad-support families are subsets of the same physical power
set.  Thus a support \(F\) avoids \(\mathcal B(c)\) exactly when
it avoids both \(\mathcal B_X(c)\) and \(\mathcal B_Z(c)\).
This simultaneous condition is used because a linear deviation
supported on \(F\) may contain both \(X\)- and \(Z\)-type Pauli
factors.
\end{definition}

A support \(F\subseteq Q_{\mathrm P}\) is
\(\mathcal B(c)\)-avoiding precisely when
\begin{equation}
    |F\cap C|<c|C|
    \quad\text{for every }C\in
        \operatorname{Conn}(G_X)\cup\operatorname{Conn}(G_Z)
        \text{ with }|C|\ge d.
    \label{eq:qldpc-density-avoidance}
\end{equation}
The parameter \(c\) is therefore the
allowed density threshold in every connected set of size at least
\(d\).
Moreover,
\begin{equation}
    0<c_1\le c_2\le\tfrac12
    \quad\Longrightarrow\quad
    \operatorname{Avoid}_{Q_{\mathrm P}}(\mathcal B(c_1))
       \subseteq
    \operatorname{Avoid}_{Q_{\mathrm P}}(\mathcal B(c_2)),
    \label{eq:qldpc-avoiding-monotonicity}
\end{equation}
because \(|F\cap C|<c_1|C|\) implies
\(|F\cap C|<c_2|C|\) for each tested \(C\).

\begin{proposition}[Validity of qLDPC code types;
     gauge-free case: {\cite[Proposition~6.9]{HNP25}}]
\label{prop:qldpc-code-type-validity}
For every \(0<c\le1/2\), the tuple
\(\operatorname{ctype}_{\mathcal C}(c)\) is a valid code type in
the sense of Definition~\ref{def:code-type}.
More precisely, for every
\(F\in\operatorname{Avoid}_{Q_{\mathrm P}}(\mathcal B(c))\),
every linear map
\(\mathcal N_F:\mathcal L(\mathcal H_F)\to\mathcal L(\mathcal H_F)\),
and every gauge operator
\(\Psi_{\mathrm G}^{\mathrm{in}}\in\mathcal L(\mathcal H_{Q_{\mathrm G}})\),
there is an operator
\(\Xi_{\mathrm{GS}}\in\mathcal L(\mathcal H_{Q_{\mathrm{GS}}})\) such that
for every \(\Phi_{\mathrm L}\in\mathcal L(\mathcal H_{Q_{\mathrm L}})\),
\begin{equation}
    \operatorname{rdec}\!\left[
      (\operatorname{id}_{Q_{\mathrm P}\setminus F}\otimes\mathcal N_F)
      \bigl(\operatorname{enc}(\Phi_{\mathrm L}\otimes\Psi_{\mathrm G}^{\mathrm{in}})\bigr)
    \right]
       =\Phi_{\mathrm L}\otimes\Xi_{\mathrm{GS}}.
    \label{eq:qldpc-code-type-decoupling}
\end{equation}

Consequently, decoding returns \(\Phi_{\mathrm L}\otimes\Psi_{\mathrm G}^{\mathrm{out}}\)
with \(\Psi_{\mathrm G}^{\mathrm{out}}=\operatorname{Tr}_{Q_{\mathrm S}}\Xi_{\mathrm{GS}}\).
\end{proposition}

We use Proposition~\ref{prop:qldpc-logical-error-component}
and a minimum-weight comparison on each connected component, then
apply the Pauli-superoperator basis of
Proposition~\ref{prop:pauli-superoperator-spanning-orbit}.
The proof below allows the residual Pauli operators to act
on the gauge register and retains this action after decoding.

\begin{proof}

We first prove that correcting any Pauli error supported on an
avoiding set gives a trivial error, then use its decoded action to
evaluate a general linear deviation.

\emph{Correction of each supported Pauli operator.} Fix \(P=P(e_X,e_Z)\in\operatorname{Pauli}(Q_{\mathrm P})\)
with \(\operatorname{supp}(P)\subseteq F\), and let
\(\widehat e_X,\widehat e_Z,\widetilde e_X,\widetilde e_Z\) be as in
Eq.~\eqref{eq:qldpc-decoder-residual-vectors}.
We first show that \(\widetilde e_X\in\ker H_Z\cap\ker L_Z\).
Equation~\eqref{eq:qldpc-corrected-pauli} gives
\(H_Z\widetilde e_X=0\). If \(L_Z\widetilde e_X\ne0\),
Proposition~\ref{prop:qldpc-logical-error-component}
provides a component
\begin{equation}
    C\in\operatorname{Comp}_{G_X}(\operatorname{supp}(\widetilde e_X)),
    \qquad m:=|C|\ge d,
    \qquad H_Z(\widetilde e_X|_C)=0.
    \label{eq:qldpc-validity-witness-component}
\end{equation}
The vector
\begin{equation}
    \widehat e'_X:=\widehat e_X+\widetilde e_X|_C
    \label{eq:qldpc-switched-correction}
\end{equation}
has the following properties:
\begin{align}
    H_Z\widehat e'_X
       &=H_Z\widehat e_X+H_Z(\widetilde e_X|_C)=H_Ze_X,\\
    \widehat e'_X|_C&=e_X|_C,\qquad
    \widehat e'_X|_{Q_{\mathrm P}\setminus C}
       =\widehat e_X|_{Q_{\mathrm P}\setminus C}.
    \label{eq:qldpc-switched-correction-properties}
\end{align}
It is therefore a feasible alternative in the minimization
defining \(\widehat e_X\).  Comparing their total weights gives
\begin{align}
    &\operatorname{wt}(\widehat e_X|_C)
      +\operatorname{wt}(\widehat e_X|_{Q_{\mathrm P}\setminus C})
      =\operatorname{wt}(\widehat e_X)\\
    &\qquad\le\operatorname{wt}(\widehat e'_X)
      =\operatorname{wt}(e_X|_C)
       +\operatorname{wt}(\widehat e_X|_{Q_{\mathrm P}\setminus C}).
    \label{eq:qldpc-total-weight-comparison}
\end{align}
Canceling the common weight outside \(C\) yields
\begin{equation}
    \operatorname{wt}(\widehat e_X|_C)
       \le\operatorname{wt}(e_X|_C).
    \label{eq:qldpc-local-minimum-weight-inequality}
\end{equation}
On every vertex of \(C\), the vectors \(e_X\) and
\(\widehat e_X\) differ, since \(C\subseteq\operatorname{supp}(\widetilde e_X)\).
Hence
\(\operatorname{wt}(e_X|_C)+
  \operatorname{wt}(\widehat e_X|_C)=m\).
Combining this equality with
Eq.~\eqref{eq:qldpc-local-minimum-weight-inequality},
\(\operatorname{supp}(e_X)\subseteq F\), and \(c\le1/2\), gives
\begin{equation}
    |F\cap C|
       \ge\operatorname{wt}(e_X|_C)
       \ge\frac m2
       \ge cm.
    \label{eq:qldpc-half-density-witness}
\end{equation}
This contradicts Eq.~\eqref{eq:qldpc-density-avoidance}.
The same argument with \(X\) and \(Z\) interchanged gives
\(\widetilde e_Z\in\ker H_X\cap\ker L_X\).

Thus \(D(s_P)P\) is trivial for \(s_P:=\operatorname{syn}(P)\).
It preserves \(\mathcal C\) and commutes with the logical Pauli
generators. Under \(W\), its action on the code space is therefore
\[
    W^\dagger D(s_P)PW=\mathbb I_{Q_{\mathrm L}}\otimes P_{\mathrm G},
\]
where \(P_{\mathrm G}\) is a unitary on \(\mathcal H_{Q_{\mathrm G}}\)
that includes the Pauli phase. Since \(\Pi_s PW=\delta_{s,s_P}PW\),
the definition of \(U_D\) gives
\begin{equation}
    U_DPW=\mathbb I_{Q_{\mathrm L}}\otimes V_P,
    \qquad
    V_P|\gamma\rangle=(P_{\mathrm G}|\gamma\rangle)\otimes|s_P\rangle_{\mathrm S},
    \label{eq:qldpc-supported-pauli-factorization}
\end{equation}
with \(V_P:\mathcal H_{Q_{\mathrm G}}\to\mathcal H_{Q_{\mathrm{GS}}}\).

\emph{Arbitrary linear deviations.} Define the set of Pauli operators supported on \(F\), already extended to
the entire block, by
\begin{equation}
    \mathfrak P_F:=
       \{P\in\operatorname{Pauli}(Q_{\mathrm P}):
                      \operatorname{supp}(P)\subseteq F\}.
    \label{eq:qldpc-supported-pauli-set}
\end{equation}
On \(\mathcal H_F\), the maps \(M\mapsto PMP'\), with the Pauli
factors restricted to \(F\), form a basis of the vector space of
linear superoperators.  They are the Pauli superoperators of
Definition~\ref{def:pauli-superoperator}.
There are therefore complex coefficients \(a_{P,P'}\), determined
by \(\mathcal N_F\), such that its extension obeys
\begin{equation}
    \widehat{\mathcal N}_F(M)
    :=(\operatorname{id}_{Q_{\mathrm P}\setminus F}
          \otimes\mathcal N_F)(M)
     =\sum_{P,P'\in\mathfrak P_F}a_{P,P'}PMP',
    \label{eq:qldpc-linear-deviation-expansion}
\end{equation}
for every \(M\in\mathcal L(\mathcal H_{Q_{\mathrm P}})\).

Each Pauli operator in the sum is Hermitian. Applying
Eq.~\eqref{eq:qldpc-supported-pauli-factorization} on both sides of
the encoded input gives
\begin{align}
    U_D\widehat{\mathcal N}_F
      \bigl(W(\Phi_{\mathrm L}\otimes\Psi_{\mathrm G}^{\mathrm{in}})W^\dagger\bigr)
        U_D^\dagger
       &=\Phi_{\mathrm L}\otimes\Xi_{\mathrm{GS}},
        \label{eq:qldpc-linear-deviation-factorization}\\
    \Xi_{\mathrm{GS}}
       &:=\sum_{P,P'\in\mathfrak P_F}a_{P,P'}\,
              V_P\Psi_{\mathrm G}^{\mathrm{in}}V_{P'}^\dagger.
        \label{eq:qldpc-residual-syndrome-operator}
\end{align}
For fixed \(F,\mathcal N_F\) and \(\Psi_{\mathrm G}^{\mathrm{in}}\),
the operator \(\Xi_{\mathrm{GS}}\) is independent of \(\Phi_{\mathrm L}\).
Taking the partial trace over \(Q_{\mathrm S}\) gives the gauge
output
\begin{equation}
    \Psi_{\mathrm G}^{\mathrm{out}}
      =\sum_{\substack{P,P'\in\mathfrak P_F\\s_P=s_{P'}}}
         a_{P,P'}\,P_{\mathrm G}\Psi_{\mathrm G}^{\mathrm{in}}
                   (P'_{\mathrm G})^\dagger,
    \label{eq:qldpc-decoded-gauge-operator}
\end{equation}
and proves the error-correction condition of
Definition~\ref{def:code-type}.
The dimensions, code space, and unitarity requirements
were established in Eqs.~\eqref{eq:qldpc-check-ranks} and
\eqref{eq:qldpc-encoding-isometry}--\eqref{eq:qldpc-zero-syndrome-encoding}.
Thus all requirements of Definition~\ref{def:code-type} hold.
\end{proof}

For a gauge density operator \(\Psi_{\mathrm G}^{\mathrm{in}}\),
complete positivity of \(\mathcal N_F\) implies \(\Xi_{\mathrm{GS}}\ge0\),
and trace preservation implies \(\operatorname{Tr}\Xi_{\mathrm{GS}}=1\).
Both claims follow from Eq.~\eqref{eq:qldpc-code-type-decoupling} by
taking \(\Phi_{\mathrm L}\) to be a density operator.

Let \(Q_{\mathrm R}\) be a reference register disjoint from the code
registers, on which the deviation acts as the identity. For the same
\(\Xi_{\mathrm{GS}}\) and every
\(\Phi_{\mathrm{LR}}\in\mathcal L(\mathcal H_{Q_{\mathrm{LR}}})\),
\begin{equation}
    \begin{split}
      (\operatorname{rdec}\otimes\operatorname{id}_{Q_{\mathrm R}})&
      \left[(\widehat{\mathcal N}_F\otimes\operatorname{id}_{Q_{\mathrm R}})
      \bigl((\operatorname{enc}\otimes\operatorname{id}_{Q_{\mathrm R}})
              (\Phi_{\mathrm{LR}}\otimes\Psi_{\mathrm G}^{\mathrm{in}})\bigr)\right]\\
        &=\Phi_{\mathrm{LR}}\otimes\Xi_{\mathrm{GS}}.
    \end{split}
    \label{eq:qldpc-reference-factorization}
\end{equation}
Use the canonical reordering of tensor factors. Expanding
\(\Phi_{\mathrm{LR}}\) in products of logical and reference operators
and applying Eq.~\eqref{eq:qldpc-code-type-decoupling} to each logical
factor gives the identity, as in
Corollary~\ref{cor:generalised-decoupling-of-errors}.

\subsection[Gadgets with repeated syndrome extraction]{Gadgets with repeated syndrome extraction}
\label{subsec:repeated-syndrome-extraction}

We use a common repeated-extraction circuit to analyze error
correction, transversal CSS state preparation, code surgery, and
surface-code magic-state injection. Each gadget specifies the CSS
checks measured during extraction, the data qubits to initialize
and read out, and the checks whose syndromes the decoder uses at
each boundary. Decoding proceeds in two stages. The first uses
differences between consecutive syndrome records to estimate bulk
faults. The second decodes the selected boundary syndromes. The
estimates and the data-qubit readout determine the final Pauli
feedback.

The analysis builds on the spacetime component methods of
Refs.~\cite{Dennis02,Got14,HNP25}. We extend the spacetime graph with effective
boundary errors computed from circuit faults alone. The input code
type controls the incoming data error separately. Connected sets
and cluster covers in this graph define \emph{fault witnesses},
specified nonempty sets of circuit-error coordinates. A circuit-error
support avoids a witness family if it contains none of its members.
Joint avoidance of the bulk and boundary witnesses bounds the size
of residual components and enforces the boundary allowances. The
application subsections verify these allowances for each gadget.
Counting minimal circuit covers of the witnesses bounds the
probability of a bad occurrence conditional on the preceding
history. The injection analysis also bounds the probability of
preparing an incorrect logical state.

\begin{figure}[tbp]
  \centering
  \includegraphics[width=\linewidth,height=0.67\textheight,keepaspectratio]{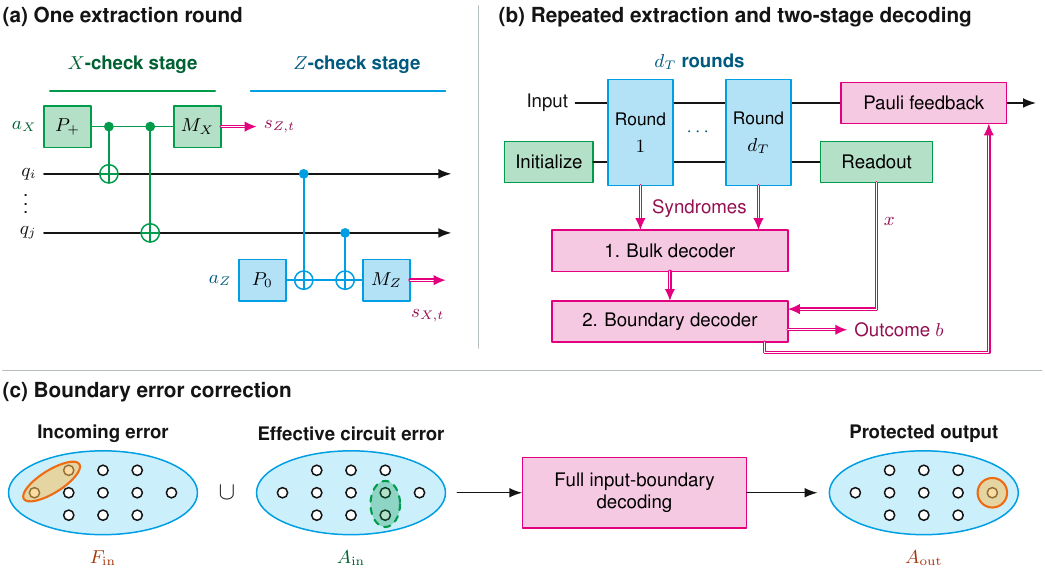}
  \caption{%
Repeated syndrome extraction and boundary error correction on CSS qLDPC codes.
(a) In one complete $X$-then-$Z$ extraction round, the $X$ and $Z$ checks
yield the records $s_{Z,t}$ and $s_{X,t}$, respectively.
(b) Over $d_T$ rounds, the bulk decoder uses differences between consecutive syndrome records
to estimate bulk faults. The boundary decoder uses selected check outcomes from the first and last rounds,
corrected for the record flips estimated by the bulk decoder.
The measurement record and both estimates determine the outcome $b=\omega(\mu)$ and the final Pauli feedback.
(c) In boundary error correction, the incoming error support $F_{\mathrm{in}}$ and the effective
input-boundary circuit error support $A_{\mathrm{in}}$ together avoid $\mathcal B(1/2)$
under the stated allowances. Minimum-weight decoding at the full input boundary preserves the
logical state. The residual output support $A_{\mathrm{out}}$ avoids $\mathcal B(c_{\mathrm{out}})$.
}\label{fig:revised-repeated-extraction-ec}
\end{figure}

\subsubsection[Gadget circuits]{Gadget circuits}
\label{subsubsec:extraction-gadget-circuits}

Let \(Q_{\mathrm P,\mathrm{in}}\) and \(Q_{\mathrm P,\mathrm{out}}\)
be the input and output data-qubit sets. The circuit measures the checks of a CSS code on
\(Q_{\mathrm P}\), which we call the \emph{working code}.
Write \(H_X,H_Z\) and \(L_X,L_Z\) for its check and specified
logical generator matrices, using the matrix indices of
Eq.~\eqref{eq:qldpc-css-check-matrices}. The input and output
supports satisfy
\[
 Q_{\mathrm P,\mathrm{in}},Q_{\mathrm P,\mathrm{out}}
       \subseteq Q_{\mathrm P}.
\]
 Fix an integer \(d_T\ge1\). For each data qubit to be initialized,
fix a pure one-qubit state \(|\phi_q\rangle\), which may be
\(|+\rangle\), \(|0\rangle\), or another prescribed state.
For each data qubit to be measured, choose either the \(X\) or
\(Z\) basis.
The circuit performs the following operations in order.
\begin{enumerate}
 \item Initialize each data qubit in
 \(Q_{\mathrm P}\setminus Q_{\mathrm P,\mathrm{in}}\)
 in its chosen state.
 \item Perform \(d_T\) syndrome-extraction rounds. In each round,
 measure all checks of \(H_X\) and \(H_Z\).
 \item Measure each data qubit in
 \(Q_{\mathrm P}\setminus Q_{\mathrm P,\mathrm{out}}\)
 in its chosen basis.
 \item Apply one layer of single-qubit Pauli gates on
 \(Q_{\mathrm P,\mathrm{out}}\), allowing the identity gate.
 The gate on each qubit is a fixed function of the complete
 measurement record, including all syndrome-extraction outcomes
 and the final data-qubit readouts.
\end{enumerate}
The initialization states, readout bases, and functions specifying the feedback Pauli operators are part of the circuit specification. An initialization
or  data-qubit readout stage with an empty qubit set is omitted.
In each scheduled layer, qubits without a prescribed
operation receive single-qubit identity gates. The branch tree
includes every layer outcome tuple, so each full syndrome and
readout record labels a leaf.

\emph{The syndrome-extraction circuit.} Let
\(\mathsf T_X,\mathsf T_Z\) be the Tanner graphs of \(H_X,H_Z\),
and let their maximum degrees be \(\Delta_X,\Delta_Z\), respectively.
Set \(\Delta:=\max\{\Delta_X,\Delta_Z\}\).
Choose a proper edge coloring of \(\mathsf T_X\) with
\(\Delta_X\) colors and one of \(\mathsf T_Z\) with
\(\Delta_Z\) colors; these exist by the bipartite edge-coloring
theorem.  Let
\[
    Q_{\mathrm A,X}:=\{a_{X,j}:j\in J_X\},\qquad
    Q_{\mathrm A,Z}:=\{a_{Z,j}:j\in J_Z\}
\]
be disjoint ancilla sets, also disjoint from \(Q_{\mathrm P}\).
Set \(Q_{\mathrm A}:=Q_{\mathrm A,X}\sqcup Q_{\mathrm A,Z}\).
One complete round consists of the following operations.
\begin{enumerate}
    \item Prepare each \(a_{X,j}\) in \(|+\rangle\).
    For each color, apply simultaneously the gates
    \(\operatorname{CNOT}_{a_{X,j}\to q}\) on the edges
    \((j,q)\) of that color.  Then measure all \(Q_{\mathrm A,X}\) ancillas
    in the \(X\) basis.
    \item Prepare each \(a_{Z,j}\) in \(|0\rangle\).
    For each color, apply simultaneously the gates
    \(\operatorname{CNOT}_{q\to a_{Z,j}}\) on the edges
    \((j,q)\) of that color.  Then measure all \(Q_{\mathrm A,Z}\) ancillas
    in the \(Z\) basis.
\end{enumerate}
Thus all \(X\) checks are measured before all \(Z\) checks.
The CNOTs of one color have disjoint supports.  The two stages
use exactly \(\Delta_X\) and \(\Delta_Z\) CNOT layers, respectively.
In particular, for \(\Delta\ge1\), their total CNOT depth lies
between \(\Delta\) and \(2\Delta\).
Allocate one preparation layer and one measurement layer to
each check type. The round depth is
\begin{equation}
    D_{\mathrm{round}}:=\Delta_X+\Delta_Z+4.
    \label{eq:primitive-round-depth}
\end{equation}

Fig.~\ref{fig:revised-repeated-extraction-ec}(a) shows the \(X\)-check and \(Z\)-check
stages of one extraction round. Panel~(b) shows bulk and boundary decoding
using the syndrome records from \(d_T\) rounds.

\emph{Bijections between branch locations.} All complete paths follow the same ordered schedule of locations
and qubit supports. Only the Pauli gates in the final feedback layer
depend on the measurement record. Before that layer, corresponding
locations carry the same physical gate, with the path specifying its
recorded outcome. This gives bijections between the branch-location
sets of different paths.

Let \(\mathfrak C\) denote the gadget circuit, with leaf set
\(V_{\mathrm{leaf}}\). For each leaf \(\mu\), write
\(p_\mu\) for its complete path. Its branch-location set
\(\operatorname{BL}_\mu\) is the union of the sets
\(\operatorname{BL}(u)\) over internal vertices \(u\) on \(p_\mu\),
with \(\operatorname{BL}(u)\) as in
Definition~\ref{def:branch-location-sets}. For every time-step and
gate-support pair \((t,S)\) in the fixed schedule, denote the
corresponding branch location on \(p_\mu\) by \(x_\mu(t,S)\).
It is unique because the scheduled gates have nonempty, pairwise
disjoint supports within each layer. Include the idle identity
locations in this notation.

Choose a reference leaf \(\mu^\circ\). Define
\begin{equation}
 \varphi_\mu:\operatorname{BL}_{\mu^\circ}
                    \longrightarrow\operatorname{BL}_\mu,
 \qquad
 \varphi_\mu\bigl(x_{\mu^\circ}(t,S)\bigr):=x_\mu(t,S).
 \label{eq:extraction-schedule-location-bijections}
\end{equation}
Every path has exactly one location for each scheduled pair, so
\(\varphi_\mu\) is a bijection and
\(\varphi_{\mu^\circ}=\operatorname{id}_{\operatorname{BL}_{\mu^\circ}}\).
The resulting transition maps are
\begin{equation}
 \varphi_{\mu\to\nu}:=\varphi_\nu\circ\varphi_\mu^{-1},
 \qquad
 \varphi_{\mu\to\nu}\bigl(x_\mu(t,S)\bigr)=x_\nu(t,S).
 \label{eq:extraction-schedule-transition-bijections}
\end{equation}
They preserve the time and qubit support of each location and fix
every location in
\(\operatorname{BL}_\mu\cap\operatorname{BL}_\nu\).

In particular, let \(t_{\mathrm f}\) be the time of the final
feedback layer. For every \(q\in Q_{\mathrm P,\mathrm{out}}\),
\begin{equation}
 \varphi_{\mu\to\nu}\bigl(x_\mu(t_{\mathrm f},\{q\})\bigr)
     =x_\nu(t_{\mathrm f},\{q\}).
 \label{eq:extraction-feedback-location-matching}
\end{equation}
These bijections
also match the propagated fault supports, as shown in
Proposition~\ref{prop:extraction-response-branch-independence}.

\subsubsection[Conditions for the ideal logical action]{Conditions for the ideal logical action}
\label{subsubsec:extraction-ideal-logical-action}

Fix input and output code types on the  data-qubit supports specified above,
with encoding isometries
\[
 W_\theta:\mathcal H_{Q_{\mathrm{LG},\theta}}
       \longrightarrow\mathcal H_{Q_{\mathrm P,\theta}},
 \qquad \theta\in\{\mathrm{in},\mathrm{out}\}.
\]
Let \(\mathtt M\) be the intended generalized logical gate, with
outcome set \(B_{\mathtt M}\) and instrument
\(\{\mathcal M_{\mathtt M,b}:b\in B_{\mathtt M}\}\), as in
Definition~\ref{def:generalised-gate}. We focus on the case in which
each logical outcome has a single Kraus operator. For
\(X\in\mathcal L(\mathcal H_{Q_{\mathrm L,\mathrm{in}}})\), write
\begin{equation}
\begin{gathered}
 \mathcal M_{\mathtt M,b}(X)
      =K_{\mathtt M,b}XK_{\mathtt M,b}^{\dagger},
 \qquad
 K_{\mathtt M,b}:\mathcal H_{Q_{\mathrm L,\mathrm{in}}}
           \longrightarrow\mathcal H_{Q_{\mathrm L,\mathrm{out}}},
 \\
 \sum_{b\in B_{\mathtt M}}K_{\mathtt M,b}^{\dagger}
                           K_{\mathtt M,b}=\mathbb I_{Q_{\mathrm L,\mathrm{in}}}.
\end{gathered}
 \label{eq:extraction-single-logical-kraus-instrument}
\end{equation}
 The error correction, code-surgery, and pure-state
preparation gadgets introduced below satisfy this single-operator
condition.

Let \(\mathfrak C\) be the physical gadget circuit, with support
\(Q_{\mathfrak C}=Q_{\mathrm P}\sqcup Q_{\mathrm A}\) and leaf set
\(V_{\mathrm{leaf}}\). For \(\mu\in V_{\mathrm{leaf}}\), let
\(p_\mu\) be the complete path ending at the leaf \(\mu\).
Choose an execution-order list
\((\ell_1^\circ,\ldots,\ell_N^\circ)\) of the locations on the
reference path \(p_{\mu^\circ}\), fixing an order within each
parallel layer. For every leaf \(\mu\), list the locations on
\(p_\mu\) by
\[
 \ell_i(\mu):=\varphi_\mu(\ell_i^\circ),\qquad 1\le i\le N.
\]
Thus equal indices identify locations matched by the bijections of
Eq.~\eqref{eq:extraction-schedule-location-bijections}.
Expanding each layer-outcome tuple in this common order, write the
history of Eq.~\eqref{eq:history-update} in flattened form as
\[
 h(\mu)=(b_1(\mu),\ldots,b_N(\mu)),
\]
where \(b_i(\mu)\) is the outcome at \(\ell_i(\mu)\).
For a fixed leaf, abbreviate
\(\ell_i=\ell_i(\mu)\) and \(b_i=b_i(\mu)\).
For this leaf, let \(\mathcal M_{\ell_i,b_i}\) denote the ideal
gate component at the branch location \(\ell_i\) with outcome
\(b_i\). Choose a finite Kraus-index set
\(\mathsf A_{\ell_i,b_i}\) for this component, and write
\begin{equation}
 \mathcal M_{\ell_i,b_i}(Z)
   =\sum_{\alpha_i\in\mathsf A_{\ell_i,b_i}}
       K_{\ell_i,b_i,\alpha_i}ZK_{\ell_i,b_i,\alpha_i}^{\dagger}.
 \label{eq:extraction-ideal-location-kraus-expansion}
\end{equation}
Here \(\mathsf A_{\ell_i,b_i}\) indexes the Kraus operators
associated with the outcome \(b_i\) at \(\ell_i\).
The operators and maps are extended by identities to
\(Q_{\mathfrak C}\).
The complete ideal path map is
\begin{equation}
 \mathcal P^{\operatorname{id}}_{p_\mu}(Z)
   =\sum_{\boldsymbol\alpha}
       K^{\operatorname{id}}_{\mu,\boldsymbol\alpha}
       Z\bigl(K^{\operatorname{id}}_{\mu,\boldsymbol\alpha}\bigr)^{\dagger},
 \qquad
 K^{\operatorname{id}}_{\mu,\boldsymbol\alpha}
       :=K_{\ell_N,b_N,\alpha_N}\cdots K_{\ell_1,b_1,\alpha_1},
 \label{eq:extraction-ideal-path-kraus-expansion}
\end{equation}
where \(Z\in\mathcal L(\mathcal H_{Q_{\mathfrak C}})\) and
\(\boldsymbol\alpha=(\alpha_1,\ldots,\alpha_N)\) ranges over
\(\prod_{i=1}^N\mathsf A_{\ell_i,b_i}\), the set of unrecorded
Kraus-index tuples. A unitary gate contributes its unitary,
a projective measurement its selected projector, and a reset to
\(|\phi\rangle\) the operators
\(|\phi\rangle\langle\alpha|\), with \(\{|\alpha\rangle\}\)
the computational basis of the reset qubit.

For these gadget circuits, the factors can be grouped by their
initialization, extraction,  data-qubit readout, and feedback stages.
Collect the syndrome and final  data-qubit outcomes from \(h(\mu)\) as
\[
\begin{gathered}
 h(\mu)\longmapsto(s,x),\qquad s:=(s_1,\ldots,s_{d_T}),\\
 s_t=(s_{Z,t},s_{X,t})\in
       \mathbb F_2^{J_X}\oplus\mathbb F_2^{J_Z},
 \qquad
 x\in\mathbb F_2^{Q_{\mathrm P}},\qquad x|_{Q_{\mathrm P,\mathrm{out}}}=0,
\end{gathered}
\]
omitting the trivial outcomes of initialization and unitary gates.
The vector \(s\) collects the syndrome outcomes from all
\(d_T\) rounds in measurement order, and \(x\)
records the final single-qubit measurements on the data qubits.
Here \(s_{Z,t}\) records the \(X\)-check outcomes in round \(t\),
and \(s_{X,t}\)
records the \(Z\)-check outcomes. Let \(i_X(t,c)\) be the index in the common location list of
the measurement of the \(X\)-check ancilla \(a_{X,c}\) in round
\(t\), and define \(i_Z(t,c)\) similarly for the \(Z\)-check
ancillas. Let \(i_{\mathrm{data}}(q)\) index the final data-qubit
measurement on \(q\). Then
\begin{equation}
 \begin{aligned}
 (s_{Z,t})_c&=b_{i_X(t,c)}(\mu),\qquad
 (s_{X,t})_c=b_{i_Z(t,c)}(\mu),\\
 x_q&=b_{i_{\mathrm{data}}(q)}(\mu),\qquad q\in Q_{\mathrm P}\setminus Q_{\mathrm P,\mathrm{out}}.
 \end{aligned}
 \label{eq:extraction-outcome-record-components}
\end{equation}
All other entries \(b_i(\mu)\) are the trivial outcome \(*\).

For \(\tau\in\{X,Z\}\), let \(Q_{\mathrm P,\mathrm{out},\tau}\)
be the data qubits measured in basis \(\tau\). Define
\(x_\tau\in\mathbb F_2^{Q_{\mathrm P}}\) by taking
\((x_\tau)_q=x_q\) on \(Q_{\mathrm P,\mathrm{out},\tau}\) and zero
elsewhere. Thus \(x=x_X+x_Z\).

With these Pauli sector conventions,
the joint stabilizer projector on \(Q_{\mathrm P}\) is
\begin{equation}
 \Pi_{s_t}
  :=\prod_{c\in J_X}
      \frac{\mathbb I_{Q_{\mathrm P}}+
           (-1)^{(s_{Z,t})_c}X((H_X)_{c,\bullet}^{\T})}{2}
    \prod_{c\in J_Z}
      \frac{\mathbb I_{Q_{\mathrm P}}+
           (-1)^{(s_{X,t})_c}Z((H_Z)_{c,\bullet}^{\T})}{2}.
 \label{eq:extraction-ideal-deformed-round-projector}
\end{equation}
The check operators commute. Within each check type
the CNOTs commute, so each ancilla measurement contributes
the projector of its own check. Multiplying these projectors
over both check types gives \(\Pi_{s_t}\).

Use the unitary, projector, and reset Kraus operators specified above.
Let \(\alpha^{\mathrm{init}}\) collect the  data-qubit reset indices and
\(\alpha_t^{\mathrm A}\) the check-ancilla reset indices in round
\(t\); these are components of \(\boldsymbol\alpha\).
For the prescribed  data-qubit reset states \(|\phi_q\rangle\) and
readout bases \(\mathsf b_q\in\{X,Z\}\), define operators on
\(\mathcal H_{Q_{\mathrm P}}\) by
\begin{align}
 K^{\mathrm{init}}_{\alpha^{\mathrm{init}}}
  &:=\mathbb I_{Q_{\mathrm P,\mathrm{in}}}\otimes
      \bigotimes_{q\in Q_{\mathrm P}\setminus Q_{\mathrm P,\mathrm{in}}}
           |\phi_q\rangle\langle\alpha_q^{\mathrm{init}}|,
            \nonumber\\
 \Pi^{\mathrm{data}}_x
  &:=\mathbb I_{Q_{\mathrm P,\mathrm{out}}}\otimes
      \bigotimes_{q\in Q_{\mathrm P}\setminus Q_{\mathrm P,\mathrm{out}}}
           |x_q\rangle_{\mathsf b_q}\langle x_q|_{\mathsf b_q}.
 \label{eq:extraction-ideal-data-endpoint-operators}
\end{align}
The readout state \(|x_q\rangle_{\mathsf b_q}\) has eigenvalue \((-1)^{x_q}\) in
the chosen readout basis. Tensor factors follow the fixed qubit
ordering.

Let \(|s_t\rangle_{\mathrm A}\) be the product of the recorded
\(X\)-basis eigenstates on \(Q_{\mathrm A,X}\) and \(Z\)-basis
eigenstates on \(Q_{\mathrm A,Z}\).
Write \(\langle\alpha_t^{\mathrm A}|_{\mathrm A}\) for the
product of the reset bras in round \(t\).
The complete round operator is
\begin{equation}
 K^{\operatorname{id}}_{t,\alpha_t^{\mathrm A}}
    =\Pi_{s_t}\otimes
       |s_t\rangle_{\mathrm A}\langle\alpha_t^{\mathrm A}|_{\mathrm A}.
 \label{eq:extraction-local-round-kraus-derivation}
\end{equation}
Write \(C(s,x)\) for the final layer of Pauli gates on
\(Q_{\mathrm P,\mathrm{out}}\), extended by the identity to
\(Q_{\mathrm P}\). The complete path operator is therefore
\begin{equation}
\begin{aligned}
 K^{\operatorname{id}}_{\mu,\boldsymbol\alpha}
  &=(C(s,x)\otimes\mathbb I_{Q_{\mathrm A}})
        (\Pi^{\mathrm{data}}_x\otimes\mathbb I_{Q_{\mathrm A}})\\
  &\quad\cdot
    \bigl(\Pi_{s_{d_T}}\otimes
      |s_{d_T}\rangle_{\mathrm A}
         \langle\alpha_{d_T}^{\mathrm A}|_{\mathrm A}\bigr)
    \cdots
    \bigl(\Pi_{s_1}\otimes
      |s_1\rangle_{\mathrm A}\langle\alpha_1^{\mathrm A}|_{\mathrm A}\bigr)\\
  &\quad\cdot
    (K^{\mathrm{init}}_{\alpha^{\mathrm{init}}}
                          \otimes\mathbb I_{Q_{\mathrm A}}).
\end{aligned}
 \label{eq:extraction-ideal-path-stage-product}
\end{equation}
Here and below, the round product has one factor for
each \(t=d_T,\ldots,1\).

To test the logical action, group the physical qubits at boundary
\(\theta\) into \(Q_{\mathrm P,\theta}\) and
\(Q_{\mathrm A,\theta}:=Q_{\mathfrak C}\setminus Q_{\mathrm P,\theta}\).
 Let \(\omega:V_{\mathrm{leaf}}\to B_{\mathtt M}\) be a surjective
logical-outcome map, specified in
part~\ref{subsubsec:extraction-logical-outcome-decoding}.
It assigns a decoded logical outcome to each complete physical
measurement record.

 Write \(Q_{\mathrm{GA},\theta}:=Q_{\mathrm G,\theta}\sqcup Q_{\mathrm A,\theta}\).
A sufficient condition is that for every \(\mu\) and
\(\boldsymbol\alpha\) there is an operator
\(B_{\mu,\boldsymbol\alpha}:\mathcal H_{Q_{\mathrm{GA},\mathrm{in}}}
\to\mathcal H_{Q_{\mathrm{GA},\mathrm{out}}}\) satisfying
\begin{equation}
 K^{\operatorname{id}}_{\mu,\boldsymbol\alpha}
     \bigl(W_{\mathrm{in}}\otimes\mathbb I_{Q_{\mathrm A,\mathrm{in}}}\bigr)
  =\bigl(W_{\mathrm{out}}\otimes\mathbb I_{Q_{\mathrm A,\mathrm{out}}}\bigr)
      \bigl(K_{\mathtt M,\omega(\mu)}\otimes B_{\mu,\boldsymbol\alpha}\bigr).
 \label{eq:extraction-ideal-path-encoding-condition}
\end{equation}
For every \(b\) with \(K_{\mathtt M,b}\ne0\), also require
\begin{equation}
 \sum_{\mu:\omega(\mu)=b}\sum_{\boldsymbol\alpha}
     B_{\mu,\boldsymbol\alpha}^{\dagger}B_{\mu,\boldsymbol\alpha}
       =\mathbb I_{Q_{\mathrm{GA},\mathrm{in}}}.
 \label{eq:extraction-ideal-outcome-normalization}
\end{equation}
The first identity fixes the logical operation on each path, and the
second fixes the total weight of the paths assigned to each logical outcome.

For input operators \(X\in\mathcal L(\mathcal H_{Q_{\mathrm L,\mathrm{in}}})\)
and \(Y\in\mathcal L(\mathcal H_{Q_{\mathrm{GA},\mathrm{in}}})\),
define \(\mathcal A_\mu^{\operatorname{id}}(Y):=\sum_{\boldsymbol\alpha}
B_{\mu,\boldsymbol\alpha}YB_{\mu,\boldsymbol\alpha}^{\dagger}\).
The path Kraus expansion gives
\begin{equation}
\begin{aligned}
 &\mathcal P^{\operatorname{id}}_{p_\mu}\Bigl[
     \bigl(W_{\mathrm{in}}\otimes\mathbb I_{Q_{\mathrm A,\mathrm{in}}}\bigr)
     (X\otimes Y)
     \bigl(W_{\mathrm{in}}^\dagger\otimes\mathbb I_{Q_{\mathrm A,\mathrm{in}}}\bigr)
     \Bigr]\\
 &\quad=\bigl(W_{\mathrm{out}}\otimes\mathbb I_{Q_{\mathrm A,\mathrm{out}}}\bigr)
     \bigl(\mathcal M_{\mathtt M,\omega(\mu)}(X)
                      \otimes\mathcal A_\mu^{\operatorname{id}}(Y)\bigr)
     \bigl(W_{\mathrm{out}}^\dagger\otimes\mathbb I_{Q_{\mathrm A,\mathrm{out}}}\bigr).
\end{aligned}
 \label{eq:extraction-ideal-path-factorization}
\end{equation}
Summing over \(\omega(\mu)=b\), undoing the output encoding on its
image, and tracing out \(Q_{\mathrm{GA},\mathrm{out}}\) gives
\(\mathcal M_{\mathtt M,b}(X)\operatorname{Tr}(Y)\) by
Eq.~\eqref{eq:extraction-ideal-outcome-normalization}.
For normalized inputs this gives the logical outcome probability
and, when it is positive, the conditional logical state.

\subsubsection[Circuit Pauli faults and bulk checks]{Circuit Pauli faults and bulk checks}
\label{subsubsec:extraction-circuit-pauli-faults}

Circuit faults can apply Pauli operators to data qubits and flip
recorded check outcomes. We first express these effects as binary
vectors, then compare consecutive extraction records to obtain the
bulk checks.
Write binary error vectors as columns.

Fix a circuit fault support \(F\subseteq\operatorname{BL}\), a leaf
\(\mu\), and histories
\(\bar{\mathcal S},\bar{\mathcal T}\in\mathbb S_F(p_\mu)\) of
Definition~\ref{def:path-map-with-pauli-faults}. The history
\(\bar{\mathcal T}\) inserts Pauli superoperators before ideal
layers, and \(\bar{\mathcal S}\) inserts them after those layers.
At a branch location \(\ell\) with qubit support \(Q_\ell\), write
\(P_{\ell,\eta}^{(j)}(\bar{\mathcal S},\bar{\mathcal T})\in\operatorname{Pauli}(Q_\ell)\) for the
factor determined by the histories, where \(\eta\in\{\mathrm{pre},\mathrm{post}\}\)
and \(j\in\{\mathrm l,\mathrm r\}\) labels its left or right operator
side. These factors are identities outside
\(F\cap\operatorname{BL}_\mu\). We use
\(\mathcal P^{\operatorname{Pauli}}_{p_\mu\mid
\bar{\mathcal S},\bar{\mathcal T}}\) to denote the resulting path map.

\emph{Propagation and binary responses.} Within each extraction round, move every  inserted Pauli operator through
the remaining gates to the end of that round.  The resulting data-qubit Pauli operators and flips of the recorded
check outcomes describe the effect of these insertions.  We first
write this propagation at the operator level, then collect the  Pauli operators on data qubits and outcome flips into binary vectors.

Using the location order and Kraus indices of
Eq.~\eqref{eq:extraction-ideal-path-kraus-expansion}, define, for
\(j\in\{\mathrm l,\mathrm r\}\),
\begin{equation}
\begin{aligned}
 &K^{\operatorname{Pauli},(j)}_{\mu,\boldsymbol\alpha}
                         (\bar{\mathcal S},\bar{\mathcal T})\\
 &\quad:=
 \bigl[P_{\ell_N,\mathrm{post}}^{(j)}(\bar{\mathcal S},\bar{\mathcal T})
       K_{\ell_N,b_N,\alpha_N}
       P_{\ell_N,\mathrm{pre}}^{(j)}(\bar{\mathcal S},\bar{\mathcal T})\bigr]
 \cdots
 \bigl[P_{\ell_1,\mathrm{post}}^{(j)}(\bar{\mathcal S},\bar{\mathcal T})
       K_{\ell_1,b_1,\alpha_1}
       P_{\ell_1,\mathrm{pre}}^{(j)}(\bar{\mathcal S},\bar{\mathcal T})\bigr].
\end{aligned}
 \label{eq:extraction-pauli-path-operators}
\end{equation}
The Pauli-fault path map is therefore
\begin{equation}
\begin{aligned}
 &\mathcal P^{\operatorname{Pauli}}_{p_\mu\mid
                          \bar{\mathcal S},\bar{\mathcal T}}(Z)\\
 &\quad=\sum_{\boldsymbol\alpha}
       K^{\operatorname{Pauli},(\mathrm l)}_{\mu,\boldsymbol\alpha}
                          (\bar{\mathcal S},\bar{\mathcal T})\,
       Z\,
       \bigl(K^{\operatorname{Pauli},(\mathrm r)}_{\mu,\boldsymbol\alpha}
                          (\bar{\mathcal S},\bar{\mathcal T})\bigr)^\dagger.
\end{aligned}
 \label{eq:extraction-pauli-path-kraus-expansion}
\end{equation}
 In the following
propagation formulas the leaf and histories are fixed, and their
arguments are suppressed.

For each side \(j\) and each \(1\le t<d_T\), let \(E_t^{(j)}\)
be the Pauli operator remaining on the data qubits after propagation within extraction
round \(t\). Let \(E_0^{(j)}\) be the Pauli operator on the data qubits after initialization.
The factor \(E_{d_T}^{(j)}\) includes the Pauli operator from the last
extraction round and the insertions of Pauli operators before readout on the
measured data qubits \(Q_{\mathrm P}\setminus Q_{\mathrm P,\mathrm{out}}\).
It also includes insertions on the retained data qubits
\(Q_{\mathrm P,\mathrm{out}}\) in the readout and feedback layers,
commuted back through feedback up to scalar phases. For
\(1\le t\le d_T\), let
\(m_t^{(j)}\in\mathbb F_2^{J_X}\oplus
\mathbb F_2^{J_Z}\) record the flips of the check outcomes
in round \(t\), in the same order as \(s_t\). These flips select
the check projector \(\Pi_{s_t+m_t^{(j)}}\). For each fixed
\(\boldsymbol\alpha\), propagation within the rounds gives the
following counterpart of Eq.~\eqref{eq:extraction-ideal-path-stage-product}.
\begin{equation}
\begin{aligned}
 K^{\operatorname{Pauli},(j)}_{\mu,\boldsymbol\alpha}
  &=(R_{\mathrm{read}}^{(j)}C(s,x)\otimes\mathbb I_{Q_{\mathrm A}})
       (\Pi_x^{\mathrm{data}}\otimes\mathbb I_{Q_{\mathrm A}})\\
  &\quad\cdot
    \bigl(E_{d_T}^{(j)}\Pi_{s_{d_T}+m_{d_T}^{(j)}}
                     \otimes B_{d_T,\boldsymbol\alpha}^{(j)}\bigr)
    \cdots
    \bigl(E_1^{(j)}\Pi_{s_1+m_1^{(j)}}
                     \otimes B_{1,\boldsymbol\alpha}^{(j)}\bigr)\\
  &\quad\cdot
    \bigl(E_0^{(j)}
       K^{\mathrm{init}}_{\alpha^{\mathrm{init}}+
                                  \delta_{\mathrm{init}}^{(j)}}
                     \otimes B_{0,\boldsymbol\alpha}^{(j)}\bigr).
\end{aligned}
 \label{eq:extraction-pauli-path-stage-product}
\end{equation}
Here \(\delta_{\mathrm{init}}^{(j)}\) is the binary shift of the
data-qubit reset indices caused by insertions before those resets.
For \(0\le t\le d_T\), the factor \(B_{t,\boldsymbol\alpha}^{(j)}\)
acts on \(\mathcal H_{Q_{\mathrm A}}\) and collects the check-ancilla
factors, including reset-index shifts, insertions of Pauli operators on measured
ancilla kets, and scalar phases. This factor may be zero. The
initial and final layers contribute their check-ancilla factors to
\(B_{0,\boldsymbol\alpha}^{(j)}\) and
\(B_{d_T,\boldsymbol\alpha}^{(j)}\), respectively. Finally,
\(R_{\mathrm{read}}^{(j)}\) collects the Pauli operators inserted on
\(Q_{\mathrm P}\setminus Q_{\mathrm P,\mathrm{out}}\) after data-qubit readout. It acts on the measured output states with their readout
bits already recorded.

 The data-qubit error and measurement-outcome blocks in
Eq.~\eqref{eq:extraction-pauli-path-stage-product} motivate the
following coordinates. For Pauli sector \(\tau\in\{X,Z\}\), let
\(\operatorname{dual}(\tau)\) denote the opposite check type:
\(\operatorname{dual}(X)=Z\) and \(\operatorname{dual}(Z)=X\).
For \(0\le t\le d_T\) and \(1\le r\le d_T\), use the tagged sets
\begin{equation}
\begin{gathered}
 I_t^{\mathrm d}:=\{(\mathrm d,t,q):q\in Q_{\mathrm P}\},\qquad
 I_{\tau,r}^{\mathrm m}
   :=\{(\mathrm m,r,c):c\in J_{\operatorname{dual}(\tau)}\},\\
 I_\tau^{\mathrm{bulk}}
    :=\left(\bigsqcup_{t=1}^{d_T}I_{\tau,t}^{\mathrm m}\right)
       \sqcup\left(\bigsqcup_{t=1}^{d_T-1}I_t^{\mathrm d}\right),\qquad
 I_\tau^{\mathrm{st}}
    :=I_0^{\mathrm d}\sqcup I_\tau^{\mathrm{bulk}}\sqcup I_{d_T}^{\mathrm d}.
\end{gathered}
 \label{eq:extraction-general-fault-coordinates}%
\csname ltx@label\endcsname{eq:surgery-bulk-coordinates}
\end{equation}
The bulk coordinates contain every measurement-error block and
only the data-qubit error blocks strictly between the endpoints.

  Write
\begin{equation}
 E_t^{(j)}=P( e_{X,t}^{(j)}, e_{Z,t}^{(j)}),\qquad
 m_t^{(j)}=(m_{Z,t}^{(j)},m_{X,t}^{(j)}).
 \label{eq:extraction-stage-error-binary-blocks}
\end{equation}

Thus \( e_{\tau,t}^{(j)}\) is the  data-qubit error vector at boundary
\(t\), and \(m_{\tau,t}^{(j)}\) flips the recorded checks that
detect errors in Pauli sector \(\tau\).
The binary error vector on side \(j\) has the block form
\[
 g_\tau^{(j)}=
 ( e_{\tau,0}^{(j)};
       m_{\tau,1}^{(j)}, e_{\tau,1}^{(j)};\ldots;
       m_{\tau,d_T}^{(j)}, e_{\tau,d_T}^{(j)})
                         \in\mathbb F_2^{I_\tau^{\mathrm{st}}}.
\]
Each  data-qubit error block is a vector on \(Q_{\mathrm P}\), and each
measurement block is a vector on
\(J_{\operatorname{dual}(\tau)}\).

  To define the response to one Pauli operator \(P\) inserted at
location \(\ell\), before or after the ideal gate as specified by
\(\eta\), set  all other Pauli operators to the identity and apply the same propagation and endpoint
conventions.  An inserted Pauli operator in round \(t\) contributes only to
\(m_{\tau,t}\) and \( e_{\tau,t}\); it is not propagated through
later rounds.  An inserted Pauli operator in the initial layer contributes only
to \( e_{\tau,0}\), and one in the final layers contributes only
to \( e_{\tau,d_T}\).
 Denote the vector \(g_\tau^{(j)}\) generated by inserting only
\(P\) at \((\ell,\eta)\) by
\(g_{\tau,\mu}(\ell,\eta,P)\in\mathbb F_2^{I_\tau^{\mathrm{st}}}\),
for \(\ell\in\operatorname{BL}_\mu\),
\(\eta\in\{\mathrm{pre},\mathrm{post}\}\), and
\(P\in\operatorname{Pauli}(Q_\ell)\).
 Propagation of Pauli operators is linear on their binary vectors, so the
response of the complete history is
\begin{equation}
 g_\tau^{(j)}=
   \sum_{\ell\in F\cap\operatorname{BL}_\mu}
   \ \sum_{\eta\in\{\mathrm{pre},\mathrm{post}\}}
      g_{\tau,\mu}(\ell,\eta,P_{\ell,\eta}^{(j)}(\bar{\mathcal S},\bar{\mathcal T})).
 \label{eq:extraction-general-history-errors}
\end{equation}
 These vectors describe circuit Pauli errors only. Incoming
data-qubit errors will be introduced  separately.

\emph{Propagated fault supports.} Define
\begin{equation}
\begin{aligned}
 \Gamma_{\tau,\mu}(\ell)
  &:=\bigcup_{\substack{\eta\in\{\mathrm{pre},\mathrm{post}\}\\
                        P\in\operatorname{Pauli}(Q_\ell)}}
                 \operatorname{supp}g_{\tau,\mu}(\ell,\eta,P),\\
 \Gamma_{\tau,\mu}(F)
  &:=\bigcup_{\ell\in F\cap\operatorname{BL}_\mu}
                                  \Gamma_{\tau,\mu}(\ell).
\end{aligned}
 \label{eq:extraction-general-response-supports}%
\csname ltx@label\endcsname{eq:extraction-joint-response-supports}
\end{equation}
The set \(\Gamma_{\tau,\mu}(\ell)\subseteq I_\tau^{\mathrm{st}}\)
contains every  data-qubit error or check-outcome coordinate in Pauli sector
\(\tau\) that  an inserted Pauli operator at \(\ell\) can affect, allowing
both insertion positions and all  Pauli operators on \(Q_\ell\).
The union \(\Gamma_{\tau,\mu}(F)\) contains all such coordinates
for the faulty locations on \(p_\mu\). A particular history may
affect only a subset of these coordinates.
Then \(\operatorname{supp}g_\tau^{(j)}
\subseteq\Gamma_{\tau,\mu}(F)\) on both sides. Choose positive
integers \(\nu_{\mathrm{prop}},\rho_{\mathrm{prop}}\) such that
\begin{equation}
 |\Gamma_{\tau,\mu}(\ell)|\le\nu_{\mathrm{prop}},\qquad
 \bigl|\{\ell\in\operatorname{BL}_\mu:
                   v\in\Gamma_{\tau,\mu}(\ell)\}\bigr|
                       \le\rho_{\mathrm{prop}}
 \label{eq:extraction-general-response-bounds}%
\csname ltx@label\endcsname{eq:extraction-joint-response-bounds}
\csname ltx@label\endcsname{eq:primitive-response-multiplicities}
\end{equation}
for every Pauli sector, leaf, location, and \(v\in I_\tau^{\mathrm{st}}\).
The first constant bounds the number of coordinates influenced by
one faulty location; the second bounds the number of locations
that can influence one coordinate. For bounded row and column check weights and
the fixed extraction schedule, forward and backward circuit cones
within one round or an endpoint layer bound both constants
independently of the block size and \(d_T\).

\begin{proposition}[Propagated fault supports under branch-location matching]
\label{prop:extraction-response-branch-independence}
For every pair of leaves \(\mu,\nu\), Pauli sector \(\tau\), and
location \(\ell\in\operatorname{BL}_\mu\), the transition
bijection in Eq.~\eqref{eq:extraction-schedule-transition-bijections}
satisfies
\begin{equation}
 \Gamma_{\tau,\nu}\bigl(\varphi_{\mu\to\nu}(\ell)\bigr)
     =\Gamma_{\tau,\mu}(\ell).
 \label{eq:extraction-response-branch-independence}
\csname ltx@label\endcsname{eq:primitive-response-equivariance}
\end{equation}
\end{proposition}
\begin{proof}
Match the insertion position and the Pauli operator at the two
locations, which have the same qubit support. Before feedback,
the gates, reset states and measurement bases agree across the
two paths. The binary Pauli propagation uses the same Clifford
conjugations. The flip of a measured bit is determined by
commutation with its measured Pauli operator, independently of
the recorded bit.

Pauli errors also propagate in the same way on both paths during
initial state preparation and during final measurement and feedback.
Commuting through either final Pauli feedback changes only a phase.
Thus the two insertions give the same binary vector in
\(I_\tau^{\mathrm{st}}\). Taking the union over both insertion
positions and all Pauli operators proves the equality.
\end{proof}

\emph{Bulk checks.} If the action on side \(j\) is nonzero, that is,
\(K^{\operatorname{Pauli},(j)}_{\mu,\boldsymbol\alpha}\ne0\),
commuting the Pauli operators on data qubits between consecutive
joint check projectors gives
\begin{equation}
 s_{\tau,t+1}+s_{\tau,t}
   =H_{\operatorname{dual}(\tau)} e_{\tau,t}^{(j)}
         +m_{\tau,t}^{(j)}+m_{\tau,t+1}^{(j)},
 \qquad 1\le t<d_T.
 \label{eq:extraction-bulk-nonvanishing}
\end{equation}
Indeed, after removing the recorded-bit flips,  a Pauli operator between two
rounds shifts their syndromes by
\(H_{\operatorname{dual}(\tau)} e_{\tau,t}^{(j)}\);
projectors with different shifted syndromes have zero product.
Suppressing the operator-side index, let
\(g_\tau\in\mathbb F_2^{I_\tau^{\mathrm{st}}}\) have the blocks
\(e_{\tau,t}\) and \(m_{\tau,t}\) specified above.
Its bulk coordinate block is
\(g_\tau^{\mathrm{bulk}}:=g_\tau|_{I_\tau^{\mathrm{bulk}}}
\in\mathbb F_2^{I_\tau^{\mathrm{bulk}}}\).
Define the bulk spacetime check matrix by
\begin{equation}
\begin{aligned}
 H_\tau^{\mathrm{bulk}}:
 \mathbb F_2^{I_\tau^{\mathrm{bulk}}}
    &\longrightarrow
       \mathbb F_2^{[d_T-1]\times J_{\operatorname{dual}(\tau)}},\\
  H_\tau^{\mathrm{bulk}}(g_\tau^{\mathrm{bulk}})
    &:=\bigl(H_{\operatorname{dual}(\tau)} e_{\tau,t}
                     + m_{\tau,t}+ m_{\tau,t+1}\bigr)_{1\le t<d_T}.
\end{aligned}
 \label{eq:extraction-general-bulk-matrix}
\end{equation}
With
\(v_\tau^{\mathrm{bulk}}:=(s_{\tau,t+1}+s_{\tau,t})_{1\le t<d_T}\),
Eq.~\eqref{eq:extraction-bulk-nonvanishing} becomes
\begin{equation}
 v_\tau^{\mathrm{bulk}}
   =H_\tau^{\mathrm{bulk}}
                  (g_\tau^{\mathrm{bulk},(j)}).
 \label{eq:extraction-bulk-matrix-equation}%
\csname ltx@label\endcsname{eq:surface-injection-detector-matrix}%
\csname ltx@label\endcsname{eq:surgery-internal-detector-identity}
\csname ltx@label\endcsname{eq:surgery-internal-x-detectors}
\end{equation}
\begin{remark}[Nonzero action]
\label{rem:extraction-bulk-nonzero-action}
The bulk equations in both Pauli sectors are necessary but not
sufficient for nonzero action. Nonzero action also requires the
output-boundary condition in
Eq.~\eqref{eq:extraction-output-factor-nonvanishing} below.
\end{remark}

The bulk checks involve only comparisons between extraction rounds.
The input code type and the prescribed initialization and data-qubit
readout patterns supply additional boundary conditions, which we
derive next.

\subsubsection[Input Pauli faults and boundary checks]{\texorpdfstring{ Input Pauli faults and boundary checks}{Input Pauli faults and boundary checks}}
\label{subsubsec:extraction-boundary-pauli-faults}

\emph{Boundary conditions.} Assume the input and output code types are CSS code types, with
\[
 H_{\tau,\theta}\in
 \mathbb F_2^{J_{\tau,\theta}\times Q_{\mathrm P,\theta}},
 \qquad \tau\in\{X,Z\},\quad
 \theta\in\{\mathrm{in},\mathrm{out}\}.
\]
Their check operators fix the images of \(W_\theta\) with eigenvalue
\(+1\).
\begin{remark}[State preparation]
For a state-preparation gadget, take
\(Q_{\mathrm P,\mathrm{in}}=J_{X,\mathrm{in}}=J_{Z,\mathrm{in}}
=\varnothing\). Thus \(H_{X,\mathrm{in}}\) and
\(H_{Z,\mathrm{in}}\) have no rows or columns.
\end{remark}

Partition the data qubits at each boundary as
\begin{equation}
 Q_{\mathrm P}=Q_{\mathrm P,\theta}\sqcup
 Q_{\mathrm P,\theta,X}\sqcup Q_{\mathrm P,\theta,Z}\sqcup
 Q_{\mathrm P,\theta,\mathrm o}.
 \label{eq:extraction-boundary-column-partitions}
\end{equation}
At the input boundary, the second and third groups are initialized
in \(|+\rangle\) and \(|0\rangle\), respectively; the fourth
contains qubits initialized in other prescribed pure states.
At the output boundary, the second and third groups are measured
in the \(X\) and \(Z\) bases. The present circuit uses only these
readout bases, so \(Q_{\mathrm P,\mathrm{out},\mathrm o}=\varnothing\).

For each check type \(\tau\) and boundary \(\theta\), let
\(\pi^{\mathrm{row}}_{\tau,\theta}\)
permute the checks of type \(\tau\),
and let \(\pi^{\mathrm{col}}_\theta\) permute the data qubits.
We use the same symbols for their permutation matrices.

At the input boundary, require
\begin{equation}
\begin{aligned}
 H_X
 &=\pi^{\mathrm{row}}_{X,\mathrm{in}}\left(\begin{array}{cccc}
 H_{X,\mathrm{in}}&A_{X,\mathrm{in}}&0&0\\
 0&B_{X,\mathrm{in}}&0&0\\
 \multicolumn{4}{c}{H_{X,\mathrm{in}}^{\mathrm{others}}}
 \end{array}\right)\pi^{\mathrm{col}}_{\mathrm{in}},\\[2pt]
 H_Z
 &=\pi^{\mathrm{row}}_{Z,\mathrm{in}}\left(\begin{array}{cccc}
 H_{Z,\mathrm{in}}&0&A_{Z,\mathrm{in}}&0\\
 0&0&B_{Z,\mathrm{in}}&0\\
 \multicolumn{4}{c}{H_{Z,\mathrm{in}}^{\mathrm{others}}}
 \end{array}\right)\pi^{\mathrm{col}}_{\mathrm{in}}.
\end{aligned}
 \label{eq:extraction-input-check-blocks}
\end{equation}
The first row group contains one row for each input-code check.
The second contains checks supported only on qubits initialized
in the matching \(+1\) eigenstates. Both groups therefore have
known eigenvalue \(+1\) on the ideally initialized encoded  input. The remaining
rows have no additional support restrictions.

At the output boundary, require
\begin{equation}
\begin{aligned}
 H_X
 &=\pi^{\mathrm{row}}_{X,\mathrm{out}}\left(\begin{array}{cccc}
 H_{X,\mathrm{out}}&A_{X,\mathrm{out}}&0&0\\
 0&B_{X,\mathrm{out}}&0&0\\
 \multicolumn{4}{c}{H_{X,\mathrm{out}}^{\mathrm{others}}}
 \end{array}\right)\pi^{\mathrm{col}}_{\mathrm{out}},\\[2pt]
 H_Z
 &=\pi^{\mathrm{row}}_{Z,\mathrm{out}}\left(\begin{array}{cccc}
 H_{Z,\mathrm{out}}&0&A_{Z,\mathrm{out}}&0\\
 0&0&B_{Z,\mathrm{out}}&0\\
 \multicolumn{4}{c}{H_{Z,\mathrm{out}}^{\mathrm{others}}}
 \end{array}\right)\pi^{\mathrm{col}}_{\mathrm{out}}.
\end{aligned}
 \label{eq:extraction-output-check-blocks}
\end{equation}
  The
first output row group recovers output-code check eigenvalues
from the extraction outcomes and readout bits. The second group
is supported entirely on measured data qubits, so it supplies
boundary checks for errors after the final extraction round.

For either boundary, index the second and third row groups by
\(J_{\tau,\theta}^{(2)}\) and \(J_{\tau,\theta}^{(3)}\).
Thus \(A_{\tau,\theta}\) and \(B_{\tau,\theta}\) have column
set \(Q_{\mathrm P,\theta,\tau}\) and row sets
\(J_{\tau,\theta}\) and \(J_{\tau,\theta}^{(2)}\), respectively;
\(H_{\tau,\theta}^{\mathrm{others}}\) has column set
\(Q_{\mathrm P}\) and row set \(J_{\tau,\theta}^{(3)}\).
For each check type \(\tau\), define one selector at each
boundary. The input selector keeps the first two row groups;
the output selector keeps the second row group:
\begin{equation}
\begin{aligned}
 \mathsf S_{\tau,\mathrm{in}}:
  \mathbb F_2^{J_{\tau}}
  &\longrightarrow
  \mathbb F_2^{J_{\tau,\mathrm{in}}
       \sqcup J_{\tau,\mathrm{in}}^{(2)}},\\
 \mathsf S_{\tau,\mathrm{out}}:
  \mathbb F_2^{J_{\tau}}
  &\longrightarrow
  \mathbb F_2^{J_{\tau,\mathrm{out}}^{(2)}}.
\end{aligned}
 \label{eq:extraction-boundary-row-selectors}
\end{equation}
In terms of the fixed row permutations,
\begin{equation}
\begin{aligned}
 \mathsf S_{\tau,\mathrm{in}}
   &=\begin{pmatrix}I&0&0\\0&I&0\end{pmatrix}
       \bigl(\pi^{\mathrm{row}}_{\tau,\mathrm{in}}\bigr)^{-1},\\
 \mathsf S_{\tau,\mathrm{out}}
   &=\begin{pmatrix}0&I&0\end{pmatrix}
       \bigl(\pi^{\mathrm{row}}_{\tau,\mathrm{out}}\bigr)^{-1}.
\end{aligned}
 \label{eq:extraction-output-row-selection}
\end{equation}
 Assume
that both \(H_X\) and \(H_Z\) have row weights
at most \(w_{\mathrm{row}}\) and column weights at most
\(w_{\mathrm{col}}\), uniformly in the block size,
as in the qLDPC convention of
Subsection~\ref{subsec:linear-css-and-qldpc-codes}.
All displayed submatrices inherit these bounds.

\emph{Input errors.} Fix an input fault support
\(F_{\mathrm{in}}\subseteq Q_{\mathrm P,\mathrm{in}}\) and input
 Pauli operators \( E_{\mathrm{in}}^{(\mathrm l)}, E_{\mathrm{in}}^{(\mathrm r)}\in
\operatorname{Pauli}(F_{\mathrm{in}})\), extended by identities to
the  input data-qubit block. Write them, up to phase, as
\begin{equation}
  E_{\mathrm{in}}^{(\mathrm l)}=P( e_{X,\mathrm{in}}^{(\mathrm l)}, e_{Z,\mathrm{in}}^{(\mathrm l)}),\qquad
  E_{\mathrm{in}}^{(\mathrm r)}=P( e_{X,\mathrm{in}}^{(\mathrm r)}, e_{Z,\mathrm{in}}^{(\mathrm r)}),
 \label{eq:extraction-boundary-input-paulis}
\end{equation}
where the vectors are extended by zero to \(Q_{\mathrm P}\) and
supported on \(F_{\mathrm{in}}\).  For
\(X\in\mathcal L(\mathcal H_{Q_{\mathrm{LG},\mathrm{in}}})\) and
\(Y\in\mathcal L(\mathcal H_{Q_{\mathrm A,\mathrm{in}}})\),
consider the input operator
\begin{equation}
 \sigma_{\mathrm{in}}
  :=\bigl( E_{\mathrm{in}}^{(\mathrm l)}W_{\mathrm{in}}XW_{\mathrm{in}}^\dagger
                          \bigl(E_{\mathrm{in}}^{(\mathrm r)}\bigr)^\dagger\bigr)\otimes Y,
 \label{eq:extraction-pauli-deviated-input-operator}
\end{equation}
 to which the path map
\(\mathcal P^{\operatorname{Pauli}}_{p_\mu\mid
                       \bar{\mathcal S},\bar{\mathcal T}}\)
is applied.

\emph{First-round boundary checks.} Fix \(j\in\{\mathrm l,\mathrm r\}\) and a Kraus-index tuple
\(\boldsymbol\alpha\). We call
\(K^{\operatorname{Pauli},(j)}_{\mu,\boldsymbol\alpha}
(E_{\mathrm{in}}^{(j)}W_{\mathrm{in}}\otimes
\mathbb I_{Q_{\mathrm A,\mathrm{in}}})\) the restricted path
operator on side \(j\). Its input includes the logical and gauge
registers and the auxiliary physical qubits. The isometry
\(E_{\mathrm{in}}^{(j)}W_{\mathrm{in}}\) restricts the physical
data-qubit input to the image of the encoding after the input
Pauli error. The operator acts nontrivially on this input space if
\begin{equation}
 K^{\operatorname{Pauli},(j)}_{\mu,\boldsymbol\alpha}
 \bigl(E_{\mathrm{in}}^{(j)}W_{\mathrm{in}}
                  \otimes\mathbb I_{Q_{\mathrm A,\mathrm{in}}}\bigr)
 \ne0.
 \label{eq:extraction-input-restricted-nonvanishing}
\end{equation}
Under this condition, the first two input row groups obey
\begin{equation}
 \mathsf S_{\operatorname{dual}(\tau),\mathrm{in}}
       (s_{\tau,1}+m_{\tau,1}^{(j)})
 =\mathsf S_{\operatorname{dual}(\tau),\mathrm{in}}H_{\operatorname{dual}(\tau)}
       (e_{\tau,\mathrm{in}}^{(j)}+e_{\tau,0}^{(j)}).
 \label{eq:extraction-input-boundary-nonvanishing}
\end{equation}
These equations involve only the incoming errors, the circuit
errors \(e_{\tau,0}^{(j)}\) before extraction begins, and the
first-round record and outcome flips.

The selected checks have eigenvalue \(+1\) on the ideally
initialized encoded input. Commuting the incoming and initial
circuit Pauli operators through their projectors in the
first-round factor \(\Pi_{s_1+m_1^{(j)}}E_0^{(j)}\) of
Eq.~\eqref{eq:extraction-pauli-path-stage-product} gives
Eq.~\eqref{eq:extraction-input-boundary-nonvanishing}.

\emph{Final-round boundary checks.} At the output boundary, nonzero action of the restricted path
operator requires
\begin{equation}
 \Pi_x^{\mathrm{data}}E_{d_T}^{(j)}
        \Pi_{s_{d_T}+m_{d_T}^{(j)}}\ne0.
 \label{eq:extraction-output-factor-nonvanishing}
\end{equation}
Condition~\eqref{eq:extraction-input-restricted-nonvanishing}
implies this condition by the product expression in
Eq.~\eqref{eq:extraction-pauli-path-stage-product}.
Whenever the displayed final-round/readout factor is nonzero,
the second output row group obeys
\begin{equation}
 \mathsf S_{\operatorname{dual}(\tau),\mathrm{out}}
       (s_{\tau,d_T}+m_{\tau,d_T}^{(j)})
 =\mathsf S_{\operatorname{dual}(\tau),\mathrm{out}}H_{\operatorname{dual}(\tau)}
       (e_{\tau,d_T}^{(j)}+x_{\operatorname{dual}(\tau)}).
 \label{eq:extraction-output-boundary-nonvanishing}
\end{equation}
These checks are supported only on qubits measured in their own
basis. Commuting \(E_{d_T}^{(j)}\) through their projectors
relates the final-round signs to the readout signs and gives
Eq.~\eqref{eq:extraction-output-boundary-nonvanishing}.

\emph{Restricted path operator in binary coordinates.} The vectors \(g_\tau^{(j)}\) supply the data-qubit error blocks
\(e_{\tau,t}^{(j)}\) and the check-outcome flips \(m_{\tau,t}^{(j)}\)
in Eq.~\eqref{eq:extraction-pauli-path-stage-product}.
Choose the representative of the input Pauli operator in
Eq.~\eqref{eq:extraction-boundary-input-paulis}, restricting the input
error vectors to \(Q_{\mathrm P,\mathrm{in}}\) when forming that operator.
The Pauli-fault path operator on the Pauli-deviated encoded input is
\begin{equation}
\begin{aligned}
 &K^{\operatorname{Pauli},(j)}_{\mu,\boldsymbol\alpha}
   \bigl(E_{\mathrm{in}}^{(j)}W_{\mathrm{in}}
                     \otimes\mathbb I_{Q_{\mathrm A,\mathrm{in}}}\bigr)\\
 &\quad=
   \bigl(R_{\mathrm{read}}^{(j)}C(s,x)\Pi_x^{\mathrm{data}}
                     \otimes\mathbb I_{Q_{\mathrm A}}\bigr)\\
 &\qquad{}\cdot
   \bigl(P(e_{X,d_T}^{(j)},e_{Z,d_T}^{(j)})
            \Pi_{s_{d_T}+m_{d_T}^{(j)}}
                     \otimes B_{d_T,\boldsymbol\alpha}^{(j)}\bigr)
   \cdots
   \bigl(P(e_{X,1}^{(j)},e_{Z,1}^{(j)})\Pi_{s_1+m_1^{(j)}}
                     \otimes B_{1,\boldsymbol\alpha}^{(j)}\bigr)\\
 &\qquad{}\cdot
   \bigl(P(e_{X,0}^{(j)},e_{Z,0}^{(j)})
     K^{\mathrm{init}}_{\alpha^{\mathrm{init}}+\delta_{\mathrm{init}}^{(j)}}
                     \otimes B_{0,\boldsymbol\alpha}^{(j)}\bigr)\\
 &\qquad{}\cdot
   \bigl(P(e_{X,\mathrm{in}}^{(j)},e_{Z,\mathrm{in}}^{(j)})W_{\mathrm{in}}
                     \otimes\mathbb I_{Q_{\mathrm A,\mathrm{in}}}\bigr).
\end{aligned}
 \label{eq:extraction-restricted-pauli-path-operator}%
\csname ltx@label\endcsname{eq:surgery-faulty-data-path-operator}
\end{equation}
If this operator is nonzero, the bulk equation
\eqref{eq:extraction-bulk-matrix-equation} and the boundary equations
\eqref{eq:extraction-input-boundary-nonvanishing}
and~\eqref{eq:extraction-output-boundary-nonvanishing} hold in both
Pauli sectors. The final-round factor also satisfies the nonzero
condition in Eq.~\eqref{eq:extraction-output-factor-nonvanishing}.

\subsubsection[Two-stage decoding and output Pauli faults]{Two-stage decoding and output Pauli faults}
\label{subsubsec:extraction-two-stage-output-pauli-faults}

The final Pauli layer combines the bulk correction, the boundary
correction, and the ideal-gadget feedback. All three are functions
of the observed record \((s,x)\).

\emph{Bulk decoding.} The first stage estimates only the errors on
\(I_\tau^{\mathrm{bulk}}\). Grouping the full circuit-error vector
into its initial, bulk, and final coordinate blocks gives
\begin{equation}
 g_\tau^{(j)}=e_{\tau,0}^{(j)}\oplus
             g_\tau^{\mathrm{bulk},(j)}\oplus e_{\tau,d_T}^{(j)}.
 \label{eq:extraction-boundary-coordinate-partition}
\end{equation}
Here endpoint vectors on \(Q_{\mathrm P}\) are identified with their
tagged copies on \(I_0^{\mathrm d}\) and \(I_{d_T}^{\mathrm d}\).
Fix minimum-weight decoders as in
Eq.~\eqref{eq:general-minimum-weight-decoder}.
Using the bulk equation
\eqref{eq:extraction-bulk-matrix-equation}, define
\begin{equation}
 \widehat g_\tau^{\mathrm{bulk}}
    :=D_{H_\tau^{\mathrm{bulk}}}(v_\tau^{\mathrm{bulk}})
                      \in\mathbb F_2^{I_\tau^{\mathrm{bulk}}}.
 \label{eq:extraction-output-bulk-estimate}%
\csname ltx@label\endcsname{eq:surface-injection-two-stage-bulk}%
\csname ltx@label\endcsname{eq:surgery-two-stage-bulk}
\end{equation}
The syndrome \(v_\tau^{\mathrm{bulk}}\) is always consistent with
\(H_\tau^{\mathrm{bulk}}\): setting the measurement blocks to
\(s_{\tau,t}\) and the internal data-qubit error blocks to zero gives an
error vector whose syndrome is \(v_\tau^{\mathrm{bulk}}\). Write the blocks of this
estimate as \(\widehat m_{\tau,t}\), \(1\le t\le d_T\), and
\(\widehat e_{\tau,t}\), \(1\le t<d_T\).

Define the corrected bulk error and its blocks by
\begin{equation}
\begin{aligned}
 \widetilde g_\tau^{\mathrm{bulk},(j)}
    &:=g_\tau^{\mathrm{bulk},(j)}+\widehat g_\tau^{\mathrm{bulk}},\\
 \widetilde m_{\tau,t}^{(j)}
    &:=m_{\tau,t}^{(j)}+\widehat m_{\tau,t},
 &&1\le t\le d_T,\\
 \widetilde e_{\tau,t}^{(j)}
    &:=e_{\tau,t}^{(j)}+\widehat e_{\tau,t},
 &&1\le t<d_T.
\end{aligned}
 \label{eq:extraction-output-bulk-residual}
\end{equation}

On a side with nonzero action,
\(H_\tau^{\mathrm{bulk}}\widetilde g_\tau^{\mathrm{bulk},(j)}=0\)
because the actual bulk error and the estimate have the same
syndrome in Eqs.~\eqref{eq:extraction-bulk-matrix-equation}
and~\eqref{eq:extraction-output-bulk-estimate}.

The bulk contribution to the final feedback on the retained
output qubits is
\begin{equation}
 C^{\mathrm{bulk}}(s,x)
   :=P\!\left(
    \left.\sum_{t=1}^{d_T-1}\widehat e_{X,t}\right|_{Q_{\mathrm P,\mathrm{out}}},
    \left.\sum_{t=1}^{d_T-1}\widehat e_{Z,t}\right|_{Q_{\mathrm P,\mathrm{out}}}
 \right).
 \label{eq:extraction-output-bulk-correction}
\end{equation}
The bulk contribution depends only on \(s\).

\emph{Boundary decoding.} The second stage uses the first and last records after correcting
their estimated flips. Define the observed boundary syndromes
\begin{equation}
\begin{aligned}
 s_{\tau,\mathrm{in}}
   &:=\mathsf S_{\operatorname{dual}(\tau),\mathrm{in}}
                        (s_{\tau,1}+\widehat m_{\tau,1}),\\
 s_{\tau,\mathrm{out}}
   &:=\mathsf S_{\operatorname{dual}(\tau),\mathrm{out}}
       (s_{\tau,d_T}+\widehat m_{\tau,d_T}
          +H_{\operatorname{dual}(\tau)}x_{\operatorname{dual}(\tau)}).
\end{aligned}
 \label{eq:extraction-output-decoder-data}
\end{equation}
On each side satisfying
Eq.~\eqref{eq:extraction-input-restricted-nonvanishing}, the
boundary identities become
\begin{equation}
\begin{aligned}
 s_{\tau,\mathrm{in}}
   &=\mathsf S_{\operatorname{dual}(\tau),\mathrm{in}}
        H_{\operatorname{dual}(\tau)}
                  (e_{\tau,\mathrm{in}}^{(j)}+e_{\tau,0}^{(j)})\\
   &\quad+\mathsf S_{\operatorname{dual}(\tau),\mathrm{in}}
                           \widetilde m_{\tau,1}^{(j)},\\
 s_{\tau,\mathrm{out}}
   &=\mathsf S_{\operatorname{dual}(\tau),\mathrm{out}}
        H_{\operatorname{dual}(\tau)}e_{\tau,d_T}^{(j)}
     +\mathsf S_{\operatorname{dual}(\tau),\mathrm{out}}
                           \widetilde m_{\tau,d_T}^{(j)}.
\end{aligned}
 \label{eq:extraction-complete-boundary-checks}
\end{equation}
These are syndrome equations for
\(e_{\tau,\mathrm{in}}^{(j)}+e_{\tau,0}^{(j)}\) on
\(I_0^{\mathrm d}\) and \(e_{\tau,d_T}^{(j)}\) on
\(I_{d_T}^{\mathrm d}\), with the remaining record errors
\(\widetilde m_{\tau,1}^{(j)}\) and
\(\widetilde m_{\tau,d_T}^{(j)}\), respectively.
They follow by adding the estimated flips to
Eqs.~\eqref{eq:extraction-input-boundary-nonvanishing}
and~\eqref{eq:extraction-output-boundary-nonvanishing}.

For each Pauli sector \(\tau\) and boundary
\(\theta\in\{\mathrm{in},\mathrm{out}\}\), fix a decoder
\(D^{\mathrm{bd}}_{\tau,\theta}\) that maps syndromes of
\(\mathsf S_{\operatorname{dual}(\tau),\theta}H_{\operatorname{dual}(\tau)}\)
to vectors in \(\mathbb F_2^{Q_{\mathrm P}}\). Require
\begin{equation}
 \mathsf S_{\operatorname{dual}(\tau),\theta}H_{\operatorname{dual}(\tau)}
       D^{\mathrm{bd}}_{\tau,\theta}(s)=s,\qquad
 D^{\mathrm{bd}}_{\tau,\theta}(0)=0
 \label{eq:extraction-boundary-decoder-requirements}
\end{equation}
for every syndrome \(s\) of the selected matrix.
By default, use the minimum-weight decoder from
Definition~\ref{def:minimum-weight-decoder} for that matrix.
The two boundary estimates are
\begin{equation}
\begin{aligned}
 \widehat e_{\tau,0}
   &:=
      D^{\mathrm{bd}}_{\tau,\mathrm{in}}(s_{\tau,\mathrm{in}}),\\
 \widehat e_{\tau,d_T}
   &:=
      D^{\mathrm{bd}}_{\tau,\mathrm{out}}(s_{\tau,\mathrm{out}}).
\end{aligned}
 \label{eq:extraction-output-two-stage-estimates}%
\csname ltx@label\endcsname{eq:surface-injection-two-stage-boundary}
\end{equation}

For this boundary decoding, assume that
\(H_X\) and \(H_Z\) each have full row rank
over \(\mathbb F_2\).
Each selector keeps distinct rows, so
\(\mathsf S_{\operatorname{dual}(\tau),\theta}
H_{\operatorname{dual}(\tau)}\) also has full row rank
for \(\theta\in\{\mathrm{in},\mathrm{out}\}\).
It therefore maps onto its full codomain:
\(s_{\tau,\theta}\) is always consistent, and both boundary
estimates are defined for every measurement record.

With these boundary estimates, the corrected endpoint errors are
\begin{equation}
\begin{aligned}
 \widetilde e_{\tau,0}^{(j)}
   &:=e_{\tau,\mathrm{in}}^{(j)}+e_{\tau,0}^{(j)}
                                          +\widehat e_{\tau,0},\\
 \widetilde e_{\tau,d_T}^{(j)}
   &:=e_{\tau,d_T}^{(j)}+\widehat e_{\tau,d_T}.
\end{aligned}
 \label{eq:extraction-boundary-error-blocks}
\end{equation}
They are vectors on \(I_0^{\mathrm d}\) and
\(I_{d_T}^{\mathrm d}\), respectively. On a side satisfying
Eq.~\eqref{eq:extraction-input-restricted-nonvanishing}, their
syndromes satisfy
\begin{equation}
\begin{aligned}
 \mathsf S_{\operatorname{dual}(\tau),\mathrm{in}}
       H_{\operatorname{dual}(\tau)}
                         \widetilde e_{\tau,0}^{(j)}
   &=\mathsf S_{\operatorname{dual}(\tau),\mathrm{in}}
                         \widetilde m_{\tau,1}^{(j)},\\
 \mathsf S_{\operatorname{dual}(\tau),\mathrm{out}}
       H_{\operatorname{dual}(\tau)}
                         \widetilde e_{\tau,d_T}^{(j)}
   &=\mathsf S_{\operatorname{dual}(\tau),\mathrm{out}}
                         \widetilde m_{\tau,d_T}^{(j)}.
\end{aligned}
 \label{eq:extraction-output-boundary-residual-syndromes}
\end{equation}
The boundary contribution to the final feedback Pauli operator on
the retained output qubits is
\begin{equation}
 C^{\mathrm{bd}}(s,x)
   :=P\!\left(
       (\widehat e_{X,0}+\widehat e_{X,d_T})|_{Q_{\mathrm P,\mathrm{out}}},
       (\widehat e_{Z,0}+\widehat e_{Z,d_T})|_{Q_{\mathrm P,\mathrm{out}}}
        \right).
 \label{eq:extraction-output-boundary-correction}
\end{equation}

\emph{Corrected measurement outcomes.} The two decoder stages
give the corrected syndrome and data-qubit readout records
\begin{equation}
\begin{aligned}
 \widetilde{s}_{\tau,t}
   &:=s_{\tau,t}+\widehat m_{\tau,t}
      +H_{\operatorname{dual}(\tau)}
                          \sum_{r=0}^{t-1}\widehat e_{\tau,r},
       \qquad 1\le t\le d_T,\\
 (\widetilde{x}_\tau)_q
   &{}:=\begin{cases}
      x_q+\displaystyle\sum_{r=0}^{d_T}
               (\widehat e_{\operatorname{dual}(\tau),r})_q,
         &q\in Q_{\mathrm P,\mathrm{out},\tau},\\
      0,&q\in Q_{\mathrm P}\setminus Q_{\mathrm P,\mathrm{out},\tau}
      \end{cases}.
\end{aligned}
 \label{eq:extraction-boundary-updated-records}%
\csname ltx@label\endcsname{eq:surface-injection-normalized-records}%
\csname ltx@label\endcsname{eq:surgery-corrected-records}
\end{equation}

Each \(\widetilde{x}_\tau\) is a vector on \(Q_{\mathrm P}\),
supported on \(Q_{\mathrm P,\mathrm{out},\tau}\).
Define the common syndrome by
\begin{equation}
 \widetilde{s}_{\tau,\mathrm{con}}:=\widetilde{s}_{\tau,1},
 \qquad
 \widetilde{s}_{\mathrm{con}}
   :=(\widetilde{s}_{Z,\mathrm{con}},\widetilde{s}_{X,\mathrm{con}}).
 \label{eq:extraction-output-normalized-records}
\end{equation}
The corrected data-qubit readout is
\begin{equation}
 \widetilde{x}:=\widetilde{x}_X+\widetilde{x}_Z
      \in\mathbb F_2^{Q_{\mathrm P}},\qquad
 \widetilde{x}|_{Q_{\mathrm P,\mathrm{out}}}=0.
 \label{eq:extraction-normalized-data-readout}
\end{equation}
These records satisfy
\begin{equation}
\begin{aligned}
 \widetilde{s}_{\tau,t}
   &=\widetilde{s}_{\tau,\mathrm{con}},\qquad 1\le t\le d_T,\\
 \mathsf S_{\operatorname{dual}(\tau),\mathrm{in}}\widetilde{s}_{\tau,\mathrm{con}}
   &=0,\\
 \mathsf S_{\operatorname{dual}(\tau),\mathrm{out}}
  (\widetilde{s}_{\tau,\mathrm{con}}+H_{\operatorname{dual}(\tau)}
                         \widetilde{x}_{\operatorname{dual}(\tau)})
   &=0.
\end{aligned}
 \label{eq:extraction-normalised-record-conditions}
\end{equation}

The bulk decoder matches \(v_\tau^{\mathrm{bulk}}\) in
Eq.~\eqref{eq:extraction-output-bulk-estimate}, which gives the
first identity. The syndrome-matching
condition in Eq.~\eqref{eq:extraction-boundary-decoder-requirements} gives the
other two identities. For the output condition, the
selected check rows act only on qubits measured in the matching
basis. On those rows, the readout update cancels the estimated
data-qubit shifts through \(t=d_T-1\) in the final corrected
syndrome, leaving the output-boundary estimate. The corrected
records depend only on the observed syndromes and data-qubit readout.

\emph{Ideal-gadget feedback.} For an error-free circuit on an encoded input, the records \(s\)
and \(x\) of each nonzero branch satisfy the three conditions in
Eq.~\eqref{eq:extraction-normalised-record-conditions} with \(s\)
and \(x\) in place of the corrected records. These conditions
follow by setting the input and circuit Pauli errors and the
outcome flips to zero in Eqs.~\eqref{eq:extraction-bulk-nonvanishing},
\eqref{eq:extraction-input-boundary-nonvanishing},
and~\eqref{eq:extraction-output-boundary-nonvanishing}.
The first condition gives the common ideal syndrome
\begin{equation}
 s_t=s_{\mathrm{con}}:=(s_{Z,\mathrm{con}},s_{X,\mathrm{con}}),
 \qquad 1\le t\le d_T.
 \label{eq:extraction-ideal-constant-syndrome}
\end{equation}
Represent a constant syndrome record \(s\) by its common value
\(s_{\mathrm{con}}=s_1\). The space of common syndrome and readout
pairs is
\begin{equation}
 \mathsf{Rec}:=
 \bigl(\mathbb F_2^{J_X}\oplus
       \mathbb F_2^{J_Z}\bigr)
       \times
       \{x\in\mathbb F_2^{Q_{\mathrm P}}:x|_{Q_{\mathrm P,\mathrm{out}}}=0\}.
 \label{eq:extraction-constant-record-space}
\end{equation}
Define \(\mathsf{Rec}^{\operatorname{id}}\subseteq\mathsf{Rec}\)
as the pairs \((s_{\mathrm{con}},x)\) for which the record with
\(s_t=s_{\mathrm{con}}\) for every round and readout \(x\)
satisfies the three conditions in
Eq.~\eqref{eq:extraction-normalised-record-conditions}. Both the
error-free pair \((s_{\mathrm{con}},x)\)
and the corrected pair \((\widetilde{s}_{\mathrm{con}},\widetilde{x})\)
belong to \(\mathsf{Rec}^{\operatorname{id}}\). This set can
also include pairs whose ideal branches have zero action on an
encoded input. The decoder estimates vanish on the error-free
records because all the decoder syndromes are zero.

For each Pauli sector, choose a feedback function
\begin{equation}
 \varphi_\tau:\mathsf{Rec}^{\operatorname{id}}
      \longrightarrow \mathbb F_2^{Q_{\mathrm P,\mathrm{out}}},
 \qquad \tau\in\{X,Z\}.
 \label{eq:extraction-output-syndrome-section}
\end{equation}
Choose these functions jointly with the ideal outcome assignment
of Subsubsection~\ref{subsubsec:extraction-logical-outcome-decoding}.
Whether an ideal branch has nonzero action on the
encoded input is determined before the feedback layer, since
the feedback is unitary. For every nonzero error-free branch, applying the feedback
\[
 P\bigl(\varphi_X(s_{\mathrm{con}},x),
        \varphi_Z(s_{\mathrm{con}},x)\bigr)
\]
must give the ideal-action identity
\eqref{eq:extraction-ideal-path-encoding-condition}.

On such a branch, the inferred syndrome of the retained
\(\tau\)-type checks before feedback is
\begin{equation}
 s^{\mathrm{code}}_{\tau,\mathrm{out}}(s_{\mathrm{con}},x)
   :=\begin{pmatrix}I&0&0\end{pmatrix}
      \bigl(\pi^{\mathrm{row}}_{\tau,\mathrm{out}}\bigr)^{-1}
      (s_{\operatorname{dual}(\tau),\mathrm{con}}+H_\tau x_\tau).
 \label{eq:extraction-output-frame-syndrome}
\end{equation}
The feedback Pauli operator shifts this syndrome by the syndrome
of its error vector in Pauli sector \(\operatorname{dual}(\tau)\). The
ideal-action identity places the post-feedback output in the
codespace, so it implies
\[
 H_{\tau,\mathrm{out}}\varphi_{\operatorname{dual}(\tau)}(s_{\mathrm{con}},x)
    =s^{\mathrm{code}}_{\tau,\mathrm{out}}(s_{\mathrm{con}},x)
\]
for both check types.

Assume that \(H_{X,\mathrm{out}}\) and \(H_{Z,\mathrm{out}}\)
have full row rank over \(\mathbb F_2\). Then the syndrome
equation has a solution for every inferred syndrome.

For a possibly faulty circuit with observed record \((s,x)\),
evaluate the feedback functions on the corrected pair
\((\widetilde{s}_{\mathrm{con}},\widetilde{x})\) and define
\begin{equation}
 C^{\mathrm{ig}}(s,x)
   :=P\bigl(\varphi_X(\widetilde{s}_{\mathrm{con}},\widetilde{x}),
            \varphi_Z(\widetilde{s}_{\mathrm{con}},\widetilde{x})\bigr).
 \label{eq:extraction-three-feedback-contributions}
\end{equation}

\emph{Residual errors and the corrected path operator.} The full decoder estimate and the residual error on operator side
\(j\) are
\begin{equation}
\begin{aligned}
 \widehat g_\tau
   &:=\widehat e_{\tau,0}\oplus\widehat g_\tau^{\mathrm{bulk}}
                              \oplus\widehat e_{\tau,d_T},\\
 \widetilde g_\tau^{(j)}
   &:=(e_{\tau,\mathrm{in}}^{(j)}\oplus 0\oplus 0)
                      +g_\tau^{(j)}+\widehat g_\tau\\
   &=\widetilde e_{\tau,0}^{(j)}\oplus
        \widetilde g_\tau^{\mathrm{bulk},(j)}
                      \oplus\widetilde e_{\tau,d_T}^{(j)}.
\end{aligned}
 \label{eq:extraction-effective-corrected-errors}
\end{equation}
Both vectors use the coordinate set \(I_\tau^{\mathrm{st}}\) of
Eq.~\eqref{eq:extraction-general-fault-coordinates}. The incoming
Pauli error contributes to the initial data-qubit block. The bulk blocks
\(\widetilde e_{\tau,t}^{(j)}\) and \(\widetilde m_{\tau,t}^{(j)}\)
and the two endpoint blocks are those in
Eqs.~\eqref{eq:extraction-output-bulk-residual}
and~\eqref{eq:extraction-boundary-error-blocks}.
Write \(\widetilde m_t^{(j)}
=(\widetilde m_{Z,t}^{(j)},\widetilde m_{X,t}^{(j)})\).
The post-readout Pauli operator in the corrected path operator is
\begin{equation}
 \widetilde R_{\mathrm{read}}^{(j)}
   :=R_{\mathrm{read}}^{(j)}
      P\!\left(
       \left.\sum_{t=0}^{d_T}\widehat e_{X,t}
                \right|_{Q_{\mathrm P}\setminus Q_{\mathrm P,\mathrm{out}}},
       \left.\sum_{t=0}^{d_T}\widehat e_{Z,t}
                \right|_{Q_{\mathrm P}\setminus Q_{\mathrm P,\mathrm{out}}}
       \right)^\dagger.
 \label{eq:extraction-output-assembled-estimates}
\end{equation}
Extend the inverse of the estimated Pauli operator by the identity on the retained
qubits. Both factors act on the measured data qubits. The inverse
estimate takes the output states selected by \(\widetilde{x}\)
to those selected by \(x\) before \(R_{\mathrm{read}}^{(j)}\) acts.

The overall feedback is, up to a Pauli phase,
\begin{equation}
 C(s,x)=C^{\mathrm{ig}}(s,x)C^{\mathrm{bd}}(s,x)C^{\mathrm{bulk}}(s,x).
 \label{eq:extraction-three-part-feedback}%
\csname ltx@label\endcsname{eq:surface-injection-feedback}
\end{equation}
Substituting this product into
Eq.~\eqref{eq:extraction-restricted-pauli-path-operator} gives
\begin{equation}
\begin{aligned}
 &K^{\operatorname{Pauli},(j)}_{\mu,\boldsymbol\alpha}
   \bigl(E_{\mathrm{in}}^{(j)} W_{\mathrm{in}}
          \otimes\mathbb I_{Q_{\mathrm A,\mathrm{in}}}\bigr)\\
 &\quad=\eta_{\mu,\boldsymbol\alpha}^{\mathrm{corr},(j)}
   \bigl(
          \widetilde R_{\mathrm{read}}^{(j)}
          C^{\mathrm{ig}}(s,x)\Pi_{\widetilde{x}}^{\mathrm{data}}
          \otimes\mathbb I_{Q_{\mathrm A}}\bigr)\\
 &\qquad{}\cdot
   \bigl(
       P(\widetilde e_{X,d_T}^{(j)},\widetilde e_{Z,d_T}^{(j)})
       \Pi_{\widetilde{s}_{\mathrm{con}}+\widetilde m_{d_T}^{(j)}}
       \otimes B_{d_T,\boldsymbol\alpha}^{(j)}\bigr)\\
 &\qquad{}\cdots
   \bigl(
       P(\widetilde e_{X,1}^{(j)},\widetilde e_{Z,1}^{(j)})
       \Pi_{\widetilde{s}_{\mathrm{con}}+\widetilde m_1^{(j)}}
       \otimes B_{1,\boldsymbol\alpha}^{(j)}\bigr)\\
 &\qquad{}\cdot
   \bigl(
       P(\widetilde e_{X,0}^{(j)},\widetilde e_{Z,0}^{(j)})
        K^{\mathrm{init}}_{\alpha^{\mathrm{init}}+
                                      \delta_{\mathrm{init}}^{(j)}}
       \otimes B_{0,\boldsymbol\alpha}^{(j)}\bigr)
   \bigl(W_{\mathrm{in}}\otimes\mathbb I_{Q_{\mathrm A,\mathrm{in}}}\bigr),
\end{aligned}
 \label{eq:extraction-corrected-pauli-path-operator}
\end{equation}
where \(\eta_{\mu,\boldsymbol\alpha}^{\mathrm{corr},(j)}\)
is a scalar phase.
The reset-index shift and check-ancilla factors are inherited from
the original path operator.

\subsubsection[Output errors and decoded logical outcomes]{Output errors and decoded logical outcomes}
\label{subsubsec:extraction-logical-outcome-decoding}

\emph{True records and output Pauli errors.} Fix the fault histories, the input Pauli operators of
Eq.~\eqref{eq:extraction-boundary-input-paulis}, and a leaf
\(\mu\). For each side \(j\in\{\mathrm l,\mathrm r\}\), commute the
residual Pauli operators on the data qubits in
Eq.~\eqref{eq:extraction-corrected-pauli-path-operator} through
the check projectors and the data-qubit readout projector.
The accumulated error vector on \(Q_{\mathrm P}\) in Pauli sector
\(\tau\) is
\begin{equation}
 \widetilde e_{\tau,\mathrm{flat}}^{(j)}
    :=\sum_{t=0}^{d_T}\widetilde e_{\tau,t}^{(j)}.
 \label{eq:extraction-flattened-data-errors}
\end{equation}
The Pauli operator formed from this vector and the vector in the
other Pauli sector acts after the readout. Commuting the Pauli operators
changes the projector records to
\begin{equation}
\begin{aligned}
 s_{\tau,t}^{\mathrm{true},(j)}
   &:=\widetilde s_{\tau,t}+\widetilde m_{\tau,t}^{(j)}
       +H_{\operatorname{dual}(\tau)}
                       \sum_{r=0}^{t-1}\widetilde e_{\tau,r}^{(j)},\\
 x_\tau^{\mathrm{true},(j)}
   &:=\widetilde x_\tau+
       \left.\widetilde e_{\operatorname{dual}(\tau),\mathrm{flat}}^{(j)}
                         \right|_{Q_{\mathrm P,\mathrm{out},\tau}}.
\end{aligned}
 \label{eq:extraction-true-boundary-records}
\end{equation}
Extend the restriction of
\(\widetilde e_{\operatorname{dual}(\tau),\mathrm{flat}}^{(j)}\)
in Eq.~\eqref{eq:extraction-true-boundary-records} by zero to
\(Q_{\mathrm P}\).
Write \(s_t^{\mathrm{true},(j)}
=(s_{Z,t}^{\mathrm{true},(j)},s_{X,t}^{\mathrm{true},(j)})\),
\(s^{\mathrm{true},(j)}=(s_t^{\mathrm{true},(j)})_{t=1}^{d_T}\),
and \(x^{\mathrm{true},(j)}=x_X^{\mathrm{true},(j)}+x_Z^{\mathrm{true},(j)}\).

After commuting the residual Pauli operators, the check and
readout projectors and the initialized kets match those of
the ideal branch with records
\((s^{\mathrm{true},(j)},x^{\mathrm{true},(j)})\).
The post-readout Pauli operators are unitary, and the
check-ancilla factors act on separate qubits. Thus nonzero
action of the restricted path operator implies nonzero action
of the corresponding ideal operator on the data qubits.
For the ideal check ancillas, choose each reset index so its bra
has nonzero overlap with the preceding ancilla state. The resulting
ideal branch has nonzero action on the encoded input, so its
true records satisfy the three conditions in
Eq.~\eqref{eq:extraction-normalised-record-conditions}.
In particular their syndrome is constant across rounds.
Write \(s_{\mathrm{con}}^{\mathrm{true},(j)}
:=s_1^{\mathrm{true},(j)}\) for its common value.

The Pauli operator on the retained output qubits relative to
the feedback on the true records is given up to phase by
\[
 E_{\mathrm{out}}^{(j)}
 = C^{\mathrm{ig}}(s,x)
   P\!\bigl(
      \widetilde e_{X,\mathrm{flat}}^{(j)}|_{Q_{\mathrm P,\mathrm{out}}},
      \widetilde e_{Z,\mathrm{flat}}^{(j)}|_{Q_{\mathrm P,\mathrm{out}}}
   \bigr)
   C^{\mathrm{ig}}(s^{\mathrm{true},(j)},x^{\mathrm{true},(j)})^\dagger.
\]
The adjoint removes the feedback evaluated on the true records.
Thus \(E_{\mathrm{out}}^{(j)}=P(e_{X,\mathrm{out}}^{(j)},e_{Z,\mathrm{out}}^{(j)})\)
up to a phase. On a nonzero side the error vectors are
\begin{equation}
 e_{\tau,\mathrm{out}}^{(j)}
   =\widetilde e_{\tau,\mathrm{flat}}^{(j)}|_{Q_{\mathrm P,\mathrm{out}}}
       +\varphi_\tau(\widetilde{s}_{\mathrm{con}},\widetilde{x})
       +\varphi_\tau(s_{\mathrm{con}}^{\mathrm{true},(j)},x^{\mathrm{true},(j)}).
 \label{eq:extraction-boundary-output-pauli-vectors}
\end{equation}
On a nonzero side, the decoder estimates vanish on the true
records.

The accumulated Pauli operator on the measured data qubits
combines with \(\widetilde R_{\mathrm{read}}^{(j)}\) to give
\begin{equation}
 R_{\mathrm{read}}^{\mathrm{true},(j)}
   :=\widetilde R_{\mathrm{read}}^{(j)}
      P\!\left(
       \left.\widetilde e_{X,\mathrm{flat}}^{(j)}
                     \right|_{Q_{\mathrm P}\setminus Q_{\mathrm P,\mathrm{out}}},
       \left.\widetilde e_{Z,\mathrm{flat}}^{(j)}
                     \right|_{Q_{\mathrm P}\setminus Q_{\mathrm P,\mathrm{out}}}
       \right).
 \label{eq:extraction-true-readout-pauli}
\end{equation}
This operator takes the measured qubits from the eigenstates
selected by \(x^{\mathrm{true},(j)}\) to their actual output
states, up to phase. Extend both it and \(E_{\mathrm{out}}^{(j)}\)
by identities when acting on \(Q_{\mathrm P}\).

With these output errors, the path operator takes the form
\begin{equation}
\begin{aligned}
 &K^{\operatorname{Pauli},(j)}_{\mu,\boldsymbol\alpha}
   \bigl(E_{\mathrm{in}}^{(j)}W_{\mathrm{in}}
         \otimes\mathbb I_{Q_{\mathrm A,\mathrm{in}}}\bigr)\\
 &\quad=\eta_{\mu,\boldsymbol\alpha}^{\mathrm{true},(j)}
   \bigl(R_{\mathrm{read}}^{\mathrm{true},(j)}
          E_{\mathrm{out}}^{(j)}
          C^{\mathrm{ig}}(s^{\mathrm{true},(j)},x^{\mathrm{true},(j)})
          \Pi_{x^{\mathrm{true},(j)}}^{\mathrm{data}}
          \otimes\mathbb I_{Q_{\mathrm A}}\bigr)\\
 &\qquad{}\cdot
   \bigl(\Pi_{s_{d_T}^{\mathrm{true},(j)}}
          \otimes B_{d_T,\boldsymbol\alpha}^{(j)}\bigr)
   \cdots
   \bigl(\Pi_{s_1^{\mathrm{true},(j)}}
          \otimes B_{1,\boldsymbol\alpha}^{(j)}\bigr)\\
 &\qquad{}\cdot
   \bigl(K^{\mathrm{init}}_{\alpha^{\mathrm{init}}+
                                      \delta_{\mathrm{init}}^{(j)}}
          \otimes B_{0,\boldsymbol\alpha}^{(j)}\bigr)
   \bigl(W_{\mathrm{in}}\otimes\mathbb I_{Q_{\mathrm A,\mathrm{in}}}\bigr).
\end{aligned}
 \label{eq:extraction-true-record-path-operator}
\end{equation}
The scalar phase
\(\eta_{\mu,\boldsymbol\alpha}^{\mathrm{true},(j)}\) combines
\(\eta_{\mu,\boldsymbol\alpha}^{\mathrm{corr},(j)}\) with the phases
from the Pauli products and commutations used to obtain the
true-record form.

\emph{Logical-outcome decoding.} The feedback Pauli operator corrects the quantum output, while the map
\(\omega\) interprets the physical measurement record as a logical
outcome. We specify this interpretation first for ideal records,
then apply it to the records produced by the two-stage decoder.

Choose an ideal outcome assignment
\begin{equation}
 \omega^{\operatorname{id}}:
       \mathsf{Rec}^{\operatorname{id}}\longrightarrow B_{\mathtt M}.
 \label{eq:extraction-ideal-outcome-assignment}
\end{equation}
Together with the feedback vectors \(\varphi_\tau(s_{\mathrm{con}},x)\), this
assignment must realize the desired logical instrument. Evaluating
the ideal branches with nonzero action on the encoded input using
feedback \(P(\varphi_X(s_{\mathrm{con}},x),\varphi_Z(s_{\mathrm{con}},x))\)
and label \(\omega^{\operatorname{id}}(s_{\mathrm{con}},x)\) must
satisfy Eqs.~\eqref{eq:extraction-ideal-path-encoding-condition}
and~\eqref{eq:extraction-ideal-outcome-normalization}.

For an observed leaf \(\mu\), define
\begin{equation}
 \omega(\mu):=\omega^{\operatorname{id}}(\widetilde{s}_{\mathrm{con},\mu},\widetilde{x}_\mu),
 \label{eq:extraction-decoded-logical-outcome}
\end{equation}
where \((\widetilde{s}_{\mathrm{con},\mu},\widetilde{x}_\mu)\)
is the corrected pair obtained from the observed record \((s,x)\)
of \(\mu\).

We first verify the logical action when the circuit is error-free
and the input is encoded. On every branch with nonzero action,
the syndrome record \(s\) is constant across rounds.
Its differences between rounds vanish, so the bulk decoder
returns the zero estimate. The ideal-record boundary conditions
also give zero boundary estimates by
Eq.~\eqref{eq:extraction-boundary-decoder-requirements}. Thus the normalized records
are the observed records, \((\widetilde{s}_{\mathrm{con},\mu},\widetilde{x}_\mu)=(s_{\mathrm{con}},x)\),
and the physical feedback is
\(C^{\mathrm{ig}}(s,x)\). Consequently,
\(\omega(\mu)=\omega^{\operatorname{id}}(s_{\mathrm{con}},x)\), and the ideal
branch identity and outcome-weight normalization give the target
logical instrument, including its outcome probabilities.

On a nonzero operator side \(j\in\{\mathrm l,\mathrm r\}\),
the true logical label is
\begin{equation}
 b_j
    :=\omega^{\operatorname{id}}
          (s_{\mathrm{con}}^{\mathrm{true},(j)},x^{\mathrm{true},(j)}).
 \label{eq:extraction-true-logical-outcomes}
\end{equation}
The ideal-action identity
\eqref{eq:extraction-ideal-path-encoding-condition} therefore gives
\begin{equation}
\begin{aligned}
 &K^{\operatorname{Pauli},(j)}_{\mu,\boldsymbol\alpha}
   \bigl(E_{\mathrm{in}}^{(j)}W_{\mathrm{in}}
         \otimes\mathbb I_{Q_{\mathrm A,\mathrm{in}}}\bigr)\\
 &\quad=\bigl(E_{\mathrm{out}}^{(j)}W_{\mathrm{out}}
                 \otimes\mathbb I_{Q_{\mathrm A,\mathrm{out}}}\bigr)
           \bigl(K_{\mathtt M,b_j}\otimes B_{\mu,\boldsymbol\alpha}^{(j)}\bigr).
\end{aligned}
 \label{eq:extraction-paired-boundary-normal-form}
\end{equation}
The initialized kets and readout bras in
Eq.~\eqref{eq:extraction-true-record-path-operator} coincide with
those of the ideal branch with the true records.

The factor \(B_{\mu,\boldsymbol\alpha}^{(j)}\) maps
\(\mathcal H_{Q_{\mathrm{GA},\mathrm{in}}}\) to
\(\mathcal H_{Q_{\mathrm{GA},\mathrm{out}}}\). It includes the ideal
gauge action, actual reset bras, check-ancilla factors,
measured-qubit output kets, and scalar phase.

\emph{Equivalent output Pauli errors.} Let \(L_{X,\mathrm{out}}\) and \(L_{Z,\mathrm{out}}\) be the specified
logical generator matrices of the output CSS code.
For an output Pauli error
\(E_{\mathrm{out}}^{(j)}\),
an \emph{equivalent output Pauli error} is
\(E_{\mathrm{out}}^{\mathrm{eq},(j)}:=
  E_{\mathrm{out}}^{(j)}T^{(j)}\),
where  \(T^{(j)}=P(t_X^{(j)},t_Z^{(j)})\) up to phase and
\begin{equation}
 \begin{aligned}
 t_X^{(j)} &\in \ker H_{Z,\mathrm{out}}\cap\ker L_{Z,\mathrm{out}},\\
 t_Z^{(j)} &\in \ker H_{X,\mathrm{out}}\cap\ker L_{X,\mathrm{out}}.
 \end{aligned}
 \label{eq:extraction-branch-scalar-pauli}
\end{equation}

These conditions make \(T^{(j)}\) preserve the output codespace and
act trivially on its logical qubits. It therefore satisfies
\[
 T^{(j)}W_{\mathrm{out}}
   =W_{\mathrm{out}}
      \bigl(\mathbb I_{Q_{\mathrm L,\mathrm{out}}}\otimes T_{\mathrm G}^{(j)}\bigr)
\]
for a gauge unitary \(T_{\mathrm G}^{(j)}\), which includes the Pauli phase.
One can use \(E_{\mathrm{out}}^{\mathrm{eq},(j)}\) in
Eq.~\eqref{eq:extraction-paired-boundary-normal-form} by replacing
\(B_{\mu,\boldsymbol\alpha}^{(j)}\) with
\(\bigl((T_{\mathrm G}^{(j)})^\dagger\otimes
\mathbb I_{Q_{\mathrm A,\mathrm{out}}}\bigr)B_{\mu,\boldsymbol\alpha}^{(j)}\).

\begin{definition}[Good collection of restricted path operators]
\label{def:extraction-good-path-operator}

Fix a leaf \(\mu\), a pair of Pauli-fault histories on
\(p_\mu\), and an input support \(F_{\mathrm{in}}\subseteq Q_{\mathrm P,\mathrm{in}}\).
Consider the collection of restricted path operators
\[
 K^{\operatorname{Pauli},(j)}_{\mu,\boldsymbol\alpha}
  \bigl(E_{\mathrm{in}}^{(j)}W_{\mathrm{in}}\otimes
                \mathbb I_{Q_{\mathrm A,\mathrm{in}}}\bigr)
\]
over both sides \(j\in\{\mathrm l,\mathrm r\}\), all Kraus-index
tuples \(\boldsymbol\alpha\), and all incoming Pauli operators
\(E_{\mathrm{in}}^{(j)}\) supported on \(F_{\mathrm{in}}\).

The collection is \emph{good} if there exists a support
\(F_{\mathrm{out}}\in
\operatorname{Avoid}_{Q_{\mathrm P,\mathrm{out}}}(\mathcal B_{\mathrm{out}})\)
and, for each side \(j\), a Pauli operator \(E_{\mathrm{out}}^{\mathrm{eq},(j)}\)
with the following property. For every nonzero member on side \(j\), there is
a factorization of the form
\eqref{eq:extraction-paired-boundary-normal-form}  such that \(E_{\mathrm{out}}^{\mathrm{eq},(j)}\) is equivalent
to the output Pauli error in that factorization and
\begin{equation}
 b_j=\omega(\mu),\qquad
 \operatorname{supp}\bigl(E_{\mathrm{out}}^{\mathrm{eq},(j)}\bigr)
    \subseteq F_{\mathrm{out}}.
 \label{eq:extraction-logical-outcome-correctness}
\end{equation}
The same \(F_{\mathrm{out}}\) applies to all members of the collection.

Using the gauge unitary for each nonzero member on side \(j\) gives
\begin{equation}
 \begin{aligned}
 &K^{\operatorname{Pauli},(j)}_{\mu,\boldsymbol\alpha}
    \bigl(E_{\mathrm{in}}^{(j)}W_{\mathrm{in}}
          \otimes\mathbb I_{Q_{\mathrm A,\mathrm{in}}}\bigr)\\
 &\quad=\bigl(E_{\mathrm{out}}^{\mathrm{eq},(j)}W_{\mathrm{out}}
           \otimes\mathbb I_{Q_{\mathrm A,\mathrm{out}}}\bigr)
    \Bigl(K_{\mathtt M,\omega(\mu)}
       \otimes\bigl[
          \bigl((T_{\mathrm G}^{(j)})^\dagger
             \otimes\mathbb I_{Q_{\mathrm A,\mathrm{out}}}\bigr)
          B_{\mu,\boldsymbol\alpha}^{(j)}
       \bigr]\Bigr).
 \end{aligned}
 \label{eq:extraction-common-output-pauli-factorization}
\end{equation}
\end{definition}

\subsubsection[Bulk fault witnesses]{Bulk fault witnesses}
\label{subsubsec:extraction-bulk-witnesses}

\begingroup
\tcbset{use color stack}

We now bound the residual after bulk decoding by completing its
spacetime graph with two effective boundary-error layers. The
resulting witnesses contain only actual circuit-error coordinates.
Their avoidance excludes components large enough to cause a logical
Pauli error on the working code or to span the extraction rounds.
The remaining components can still affect a temporal boundary;
their boundary representatives will be controlled in the next part.

Let \(d\) be the distance of the working code as defined in
Eq.~\eqref{eq:css-specified-logical-distances}. A zero-syndrome
Pauli error of weight less than \(d\) acts trivially on the specified
logical qubits and may act on the gauge qubits.
Choose a positive integer
\(d^{\mathrm{bulk}}\), called the \emph{bulk distance}, satisfying
\begin{equation}
 d^{\mathrm{bulk}}\le\min\{d,d_T\}.
 \label{eq:extraction-bulk-effective-distance}
\end{equation}
A bulk component meeting both the first and last measurement
blocks has at least \(d_T\) vertices.

\emph{Effective boundary errors after bulk decoding.}  Fix the
minimum-weight decoders for the full check matrices and
define
\begin{equation}
 \begin{aligned}
 e_{\tau,0}^{\mathrm{eff}}(g_\tau^{(j)})
  &:=D_{H_{\operatorname{dual}(\tau)}}
       \!\left(H_{\operatorname{dual}(\tau)}e_{\tau,0}^{(j)}
                                +\widetilde m_{\tau,1}^{(j)}\right),\\
 e_{\tau,d_T}^{\mathrm{eff}}(g_\tau^{(j)})
  &:=D_{H_{\operatorname{dual}(\tau)}}
       \!\left(H_{\operatorname{dual}(\tau)}e_{\tau,d_T}^{(j)}
                                +\widetilde m_{\tau,d_T}^{(j)}\right).
 \end{aligned}
 \label{eq:extraction-circuit-only-boundary-lifts}%
\csname ltx@label\endcsname{eq:surface-injection-output-completion}
 \csname ltx@label\endcsname{eq:extraction-component-effective-boundary-map}
\end{equation}
The standing full-row-rank assumption makes both syndromes
consistent. These vectors are minimum-weight representatives of
the full boundary syndromes left by circuit faults and bulk
decoding. On a nonzero restricted path operator,
Eq.~\eqref{eq:extraction-bulk-matrix-equation} determines the bulk
estimate from \(g_\tau^{(j)}\). The effective errors therefore
depend only on \(g_\tau^{(j)}\) on such a side. They are analysis vectors; the implemented
boundary decoder still uses the selectors in
Eq.~\eqref{eq:extraction-output-two-stage-estimates}.

\emph{Extended spacetime check matrix and graph.} For \(t\in\{0,d_T\}\), let
\(Q_t^{\mathrm{eff}}=\{(\mathrm{eff},t,q):q\in Q_{\mathrm P}\}\)
be a disjoint copy of the data-qubit set. The extended coordinate
set is
\begin{equation}
 I_\tau^{\mathrm{ext}}
 :=Q_0^{\mathrm{eff}}\sqcup I_\tau^{\mathrm{st}}
            \sqcup Q_{d_T}^{\mathrm{eff}}.
 \label{eq:extraction-completed-vertex-set}
\end{equation}
For \(z\in\mathbb F_2^{I_\tau^{\mathrm{ext}}}\), write
\(z_t^{\mathrm d}\) and \(z_t^{\mathrm m}\) for its data-qubit
and measurement-error blocks on \(I_t^{\mathrm d}\) and
\(I_{\tau,t}^{\mathrm m}\), and \(z_0^{\mathrm{eff}}\) and
\(z_{d_T}^{\mathrm{eff}}\) for its effective-error blocks on the
two copies. Identify each data-qubit block with a vector on
\(Q_{\mathrm P}\) using its physical-qubit labels. Write
\(z^{\mathrm{bulk}}:=z|_{I_\tau^{\mathrm{bulk}}}\).
For the circuit-error vector \(g_\tau^{(j)}\), define the
extended residual
\begin{equation}
 z(g_\tau^{(j)})
   := e_{\tau,0}^{\mathrm{eff}}(g_\tau^{(j)})\oplus
      e_{\tau,0}^{(j)}\oplus\widetilde g_\tau^{\mathrm{bulk},(j)}
      \oplus e_{\tau,d_T}^{(j)}
      \oplus e_{\tau,d_T}^{\mathrm{eff}}(g_\tau^{(j)}).
 \label{eq:extraction-completed-graph-vector}
 \csname ltx@label\endcsname{eq:extraction-component-endpoint-vectors}
\end{equation}
Define the extended check matrix by its action on \(z\),
\begin{equation}
 H_\tau^{\mathrm{ext}}z
 :=\begin{pmatrix}
 z_1^{\mathrm m}
       +H_{\operatorname{dual}(\tau)}
                            (z_0^{\mathrm d}+z_0^{\mathrm{eff}})\\
 H_\tau^{\mathrm{bulk}}z^{\mathrm{bulk}}\\
 z_{d_T}^{\mathrm m}
       +H_{\operatorname{dual}(\tau)}
                            (z_{d_T}^{\mathrm d}+z_{d_T}^{\mathrm{eff}})
 \end{pmatrix}.
 \label{eq:extraction-completed-check-matrix}%
\csname ltx@label\endcsname{eq:surface-injection-extended-detectors}
\end{equation}
The graph \(G_{\mathrm{adj}}[H_\tau^{\mathrm{ext}}]\) has degree at most
\((2w_{\mathrm{row}}+1)\max\{w_{\mathrm{col}},2\}\),\allowbreak{} where \(w_{\mathrm{row}}\) and
\(w_{\mathrm{col}}\) bound the row and column weights of the
working-code check matrices.
Each column belongs to at most
\(\max\{w_{\mathrm{col}},2\}\) check rows. A bulk row contributes
at most \(w_{\mathrm{row}}+1\) neighbors per vertex, and a
boundary row contributes at most \(2w_{\mathrm{row}}\).
The copied vertices describe boundary
representatives, not additional circuit locations. An endpoint
circuit error and its effective representative occupy distinct
vertices; only coordinates in \(I_\tau^{\mathrm{st}}\) count
towards the circuit-fault density.

Write
\begin{equation}
 \mathcal D_\tau(g_\tau^{(j)}):=
 \operatorname{Comp}_{G_{\mathrm{adj}}[H_\tau^{\mathrm{ext}}]}
          \bigl(\operatorname{supp}(z(g_\tau^{(j)}))\bigr).
 \label{eq:extraction-residual-component-family}%
\csname ltx@label\endcsname{eq:surface-injection-component-families}
\end{equation}
Thus each \(C\in\mathcal D_\tau(g_\tau^{(j)})\) is a vertex set of
one connected residual component, and these sets are disjoint.

\begin{definition}[Bulk fault witnesses in the extended graph;
clustering construction as in
{\cite[Definition~6.4 and proof of Lemma~6.22]{HNP25}}]
\label{def:extraction-bulk-witnesses}
Define
\begin{equation}
 \mathscr F_\tau^{\mathrm{bulk}}
   :=\bigcup_{\substack{U\in\operatorname{Conn}(G_{\mathrm{adj}}[H_\tau^{\mathrm{ext}}])\\
                         |U|\ge d^{\mathrm{bulk}}}}
       \{B\subseteq U\cap I_\tau^{\mathrm{st}}:
                                   |B|=\lceil|U|/4\rceil\}.
 \label{eq:extraction-bulk-witness-family}
\end{equation}

\end{definition}

\emph{Minimum-weight comparisons.} Given a binary check matrix \(H\in\mathbb F_2^{J\times I}\)
on finite index sets \(I,J\), fix its minimum-weight decoder
\(D_H\) as in Definition~\ref{def:minimum-weight-decoder}.
For an error vector \(g\in\mathbb F_2^I\), set \(v:=Hg\) and
\(\widehat g:=D_H(v)\). If
\(C\subseteq\operatorname{supp}(g+\widehat g)\) satisfies
\(H\mathbf1_C=0\), where \(\mathbf1_C\in\mathbb F_2^I\) is the
binary indicator vector of \(C\), then
\begin{equation}
 |\operatorname{supp}(g)\cap C|\ge\lceil |C|/2\rceil.
 \label{eq:primitive-half-density}
\end{equation}
 Indeed, \(H(\widehat g+\mathbf1_C)=v\), so
\(\widehat g+\mathbf1_C\) is a feasible correction.
It agrees with \(\widehat g\) outside \(C\) and with \(g\) on \(C\).
Minimum weight therefore gives
\(\operatorname{wt}(\widehat g|_C)\le\operatorname{wt}(g|_C)\).
Since \(g\) and \(\widehat g\) differ at every coordinate of \(C\),
\(\operatorname{wt}(g|_C)+\operatorname{wt}(\widehat g|_C)=|C|\).
These two relations prove Eq.~\eqref{eq:primitive-half-density}.

In particular, each
\(C\in\operatorname{Comp}_{G_{\mathrm{adj}}[H]}
       (\operatorname{supp}(g+\widehat g))\)
satisfies \(H\mathbf1_C=0\): the full residual has zero syndrome,
and no row of \(H\) can meet two distinct residual components.
Thus Eq.~\eqref{eq:primitive-half-density} applies to every such component.

A second comparison applies to restrictions of a minimum-weight
vector. For \(S\subseteq I\), extend \(\widehat g|_S\) by zero
outside \(S\). For any \(u\in\mathbb F_2^I\),
\begin{equation}
 Hu=H(\widehat g|_S)
 \quad\Longrightarrow\quad
 \operatorname{wt}(\widehat g|_S)\le\operatorname{wt}(u).
 \label{eq:primitive-restricted-minimum-weight}
\end{equation}
Indeed, \(\widehat g+\widehat g|_S+u\) has the same syndrome
as \(\widehat g\), so minimum weight gives
\[
 \operatorname{wt}(\widehat g)
 \le\operatorname{wt}(\widehat g+\widehat g|_S+u)
 \le\operatorname{wt}(\widehat g)
       -\operatorname{wt}(\widehat g|_S)+\operatorname{wt}(u).
\]
This argument allows \(u\) to have support outside \(S\).

\emph{Fault density of extended components.}
The proof below uses the fact that each connected component of the residual error has zero syndrome,
together with the minimum-weight comparisons in
Eqs.~\eqref{eq:primitive-half-density}
and~\eqref{eq:primitive-restricted-minimum-weight}.
The construction extends the residual-layer and boundary-comparison
approach of Ref.~\cite[Definition~6.18; Lemmas~6.16--6.17 and~6.19]{HNP25} to the present circuit-level setting
with two effective boundaries.

For the extended coordinates in
Eq.~\eqref{eq:extraction-completed-vertex-set}, define the linear
\emph{flattening map}
\begin{equation}
 \begin{aligned}
 \phi_\tau&:\mathbb F_2^{I_\tau^{\mathrm{ext}}}
                 \longrightarrow\mathbb F_2^{Q_{\mathrm P}},\\
 \phi_\tau(z)&:=z_0^{\mathrm{eff}}+\sum_{t=0}^{d_T}z_t^{\mathrm d}
                         +z_{d_T}^{\mathrm{eff}}.
 \end{aligned}
 \label{eq:extraction-completed-component-projection}%
\csname ltx@label\endcsname{eq:surface-injection-flattening}
\end{equation}
The map sums the data-qubit blocks over \(\mathbb F_2\). For
\(C\subseteq I_\tau^{\mathrm{ext}}\), its indicator
\(\mathbf1_C\) has flattened vector \(\phi_\tau(\mathbf1_C)\).

\begin{lemma}[Circuit-fault density in the extended spacetime graph; single-boundary construction: {\cite[Lemmas~6.19 and~6.22]{HNP25}}]
\label{lem:extraction-boundary-completion-density}%
\csname ltx@label\endcsname{lem:mem-two-stage-density}
\csname ltx@label\endcsname{lem:surface-injection-components}
Use the extended check matrix in
Eq.~\eqref{eq:extraction-completed-check-matrix}%
.
Fix a leaf \(\mu\), an operator
side \(j\in\{\mathrm l,\mathrm r\}\), a Kraus-index tuple
\(\boldsymbol\alpha\), and an incoming Pauli operator
\(E_{\mathrm{in}}^{(j)}\) satisfying the nonzero-action condition
\eqref{eq:extraction-input-restricted-nonvanishing}. Then
\(H_\tau^{\mathrm{ext}}z(g_\tau^{(j)})=0\).
If \(\operatorname{supp}(g_\tau^{(j)})\) avoids
\(\mathscr F_\tau^{\mathrm{bulk}}\), every
\(C\in\mathcal D_\tau(g_\tau^{(j)})\) has nonempty circuit part
\(C^{\mathrm{st}}:=C\cap I_\tau^{\mathrm{st}}\) and satisfies
\begin{equation}
 \begin{aligned}
 H_\tau^{\mathrm{ext}}\mathbf1_C&=0,\\
 |C\setminus I_\tau^{\mathrm{st}}|&\le |C^{\mathrm{st}}|,\\
 |\operatorname{supp}(g_\tau^{(j)})\cap C^{\mathrm{st}}|
          &\ge\tfrac12|C^{\mathrm{st}}|\ge\tfrac14|C|,\\
 |C|&<d^{\mathrm{bulk}}.
 \end{aligned}
 \label{eq:extraction-completed-component-density}
\end{equation}

The flattened vector satisfies
\[
 \phi_\tau(\mathbf1_C)\in
 \ker H_{\operatorname{dual}(\tau)}
 \cap\ker L_{\operatorname{dual}(\tau)}.
\]

\end{lemma}

\begin{proof}
The nonzero-action assumption gives
\(H_\tau^{\mathrm{bulk}}\widetilde g_\tau^{\mathrm{bulk},(j)}=0\).
Together with the defining boundary syndromes in
Eq.~\eqref{eq:extraction-circuit-only-boundary-lifts}, this makes
\(H_\tau^{\mathrm{ext}}z(g_\tau^{(j)})=0\).
A check row cannot meet two distinct support components, so
each extended component separately has zero syndrome.

Assume witness avoidance. Let \(K\) be a component of
\(\operatorname{supp}(\widetilde g_\tau^{\mathrm{bulk},(j)})\) in
\(G_{\mathrm{adj}}[H_\tau^{\mathrm{bulk}}]\).
It has zero bulk syndrome by the same row argument. Bulk minimum
weight and Eq.~\eqref{eq:primitive-half-density} therefore give
\[
 |K\cap\operatorname{supp}(g_\tau^{\mathrm{bulk},(j)})|
                              \ge\lceil |K|/2\rceil.
\]
Every edge of \(G_{\mathrm{adj}}[H_\tau^{\mathrm{bulk}}]\) also occurs in
\(G_{\mathrm{adj}}[H_\tau^{\mathrm{ext}}]\). If
\(|K|\ge d^{\mathrm{bulk}}\), choose
\(\lceil|K|/4\rceil\) actual error coordinates in \(K\).
They form a member of \(\mathscr F_\tau^{\mathrm{bulk}}\)
inside the circuit-error support, contradicting avoidance.
Hence \(|K|<d^{\mathrm{bulk}}\le d_T\).
Adjacent bulk vertices have time labels differing by at most one,
so a component meeting both the first and last measurement blocks
would have at least \(d_T\) vertices. No such \(K\) meets both.

Fix an extended component \(C\). Its circuit part \(C^{\mathrm{st}}\) is
a union of whole bulk components \(K\) and raw endpoint-error
coordinates. At least half the coordinates in each \(K\) are
actual bulk-error coordinates, and every raw endpoint vertex is an
actual circuit-error coordinate. Thus
\[
 |\operatorname{supp}(g_\tau^{(j)})\cap C^{\mathrm{st}}|\ge |C^{\mathrm{st}}|/2.
\]

For each bulk residual component \(K\subseteq C\), sum its
consecutive-round check equations to obtain
\[
 H_{\operatorname{dual}(\tau)}
       \sum_{t=1}^{d_T-1}(\mathbf1_K)_t^{\mathrm d}
       =(\mathbf1_K)_1^{\mathrm m}
                          +(\mathbf1_K)_{d_T}^{\mathrm m}.
\]
Here \((\mathbf1_K)_t^{\mathrm m}\) denotes the measurement
block of its indicator. Define \(r_{\tau,\mathrm{in}}^C,r_{\tau,\mathrm{out}}^C
\in\mathbb F_2^{Q_{\mathrm P}}\) by
\[
 \begin{aligned}
 r_{\tau,\mathrm{in}}^C
  &:=\sum_{\substack{K\subseteq C\\
                      K\cap I_{\tau,1}^{\mathrm m}\ne\varnothing}}
          \ \sum_{t=1}^{d_T-1}(\mathbf1_K)_t^{\mathrm d},\\
 r_{\tau,\mathrm{out}}^C
  &:=\sum_{\substack{K\subseteq C\\
                      K\cap I_{\tau,d_T}^{\mathrm m}\ne\varnothing}}
          \ \sum_{t=1}^{d_T-1}(\mathbf1_K)_t^{\mathrm d}.
 \end{aligned}
\]
Both outer sums range over bulk residual components \(K\).
Thus the initial vector collects exactly those components meeting
the first measurement block, and the final vector collects those
meeting the last. Since no
component meets both, the two sums use disjoint bulk components and
satisfy
\begin{equation}
 \begin{aligned}
 H_{\operatorname{dual}(\tau)}r_{\tau,\mathrm{in}}^C
   &=(\mathbf1_C)_1^{\mathrm m},\\
 H_{\operatorname{dual}(\tau)}r_{\tau,\mathrm{out}}^C
   &=(\mathbf1_C)_{d_T}^{\mathrm m},\\
 \operatorname{wt}(r_{\tau,\mathrm{in}}^C)
   +\operatorname{wt}(r_{\tau,\mathrm{out}}^C)
   &\le |C\cap I_\tau^{\mathrm{bulk}}|.
 \end{aligned}
 \label{eq:extraction-completed-component-lifts}%
\csname ltx@label\endcsname{eq:mem-short-component-lifts}%
\csname ltx@label\endcsname{eq:surgery-component-cuts}
\end{equation}

Because \(C\) is a component of \(\operatorname{supp}(z(g_\tau^{(j)}))\),
the blocks \((\mathbf1_C)_t^{\mathrm d}\) and
\((\mathbf1_C)_t^{\mathrm{eff}}\), for \(t\in\{0,d_T\}\), are
the circuit and effective endpoint errors restricted to \(C\)
and extended by zero. The endpoint rows of
\(H_\tau^{\mathrm{ext}}\mathbf1_C=0\) and
Eq.~\eqref{eq:extraction-completed-component-lifts} give
\[
 \begin{aligned}
 H_{\operatorname{dual}(\tau)}(\mathbf1_C)_0^{\mathrm{eff}}
  &=H_{\operatorname{dual}(\tau)}
                  \bigl((\mathbf1_C)_0^{\mathrm d}
                                  +r_{\tau,\mathrm{in}}^C\bigr),\\
 H_{\operatorname{dual}(\tau)}(\mathbf1_C)_{d_T}^{\mathrm{eff}}
  &=H_{\operatorname{dual}(\tau)}
                  \bigl((\mathbf1_C)_{d_T}^{\mathrm d}
                                  +r_{\tau,\mathrm{out}}^C\bigr).
 \end{aligned}
\]
Apply Eq.~\eqref{eq:primitive-restricted-minimum-weight} to the
two restricted effective errors. Subadditivity and
Eq.~\eqref{eq:extraction-completed-component-lifts} give
\[
 \begin{aligned}
 |C\setminus I_\tau^{\mathrm{st}}|
  &=\operatorname{wt}((\mathbf1_C)_0^{\mathrm{eff}})
    +\operatorname{wt}((\mathbf1_C)_{d_T}^{\mathrm{eff}})\\
  &\le\operatorname{wt}((\mathbf1_C)_0^{\mathrm d}+r_{\tau,\mathrm{in}}^C)
    +\operatorname{wt}((\mathbf1_C)_{d_T}^{\mathrm d}+r_{\tau,\mathrm{out}}^C)\\
  &\le\operatorname{wt}((\mathbf1_C)_0^{\mathrm d})
    +\operatorname{wt}((\mathbf1_C)_{d_T}^{\mathrm d})
    +|C\cap I_\tau^{\mathrm{bulk}}|\le |C^{\mathrm{st}}|.
 \end{aligned}
\]
Thus \(|C|\le2|C^{\mathrm{st}}|\), giving quarter-density and
\(C^{\mathrm{st}}\ne\varnothing\). A component with
\(|C|\ge d^{\mathrm{bulk}}\) would then contain
a witness of size \(\lceil|C|/4\rceil\), again contradicting
avoidance. This proves all bounds in
Eq.~\eqref{eq:extraction-completed-component-density}.

Summing the row blocks of \(H_\tau^{\mathrm{ext}}\mathbf1_C=0\)
cancels the measurement blocks and gives
\[
 H_{\operatorname{dual}(\tau)}\phi_\tau(\mathbf1_C)=0.
\]
Since \(\operatorname{wt}(\phi_\tau(\mathbf1_C))\le |C|<d^{\mathrm{bulk}}\le d\),
the working-code distance implies
\(L_{\operatorname{dual}(\tau)}\phi_\tau(\mathbf1_C)=0\).

\end{proof}

\emph{Path-operator interpretation of the effective boundary errors.} The bulk correction gives a constant syndrome record and
a shifted data-qubit readout.
With those records, the effective boundary Pauli operators
and a residual Pauli operator before readout reproduce the
restricted path operator up to phase whenever the bulk witnesses
are avoided.

Recover the records after bulk decoding by subtracting the
boundary contributions in Eq.~\eqref{eq:extraction-boundary-updated-records}.
For \(1\le t\le d_T\) and \(\tau\in\{X,Z\}\), set
\begin{align*}
 s_{\tau,t}^{\mathrm{bulk}}
   &:=\widetilde s_{\tau,t}
       -H_{\operatorname{dual}(\tau)}\widehat e_{\tau,0},\\
 x_\tau^{\mathrm{bulk}}
   &:=\widetilde x_\tau
       -\left.
         \bigl(\widehat e_{\operatorname{dual}(\tau),0}
                +\widehat e_{\operatorname{dual}(\tau),d_T}\bigr)
         \right|_{Q_{\mathrm P,\mathrm{out},\tau}}.
\end{align*}
The restriction in the readout formula is extended by zero to
\(Q_{\mathrm P}\). All operations are over \(\mathbb F_2\).
Write \(s_t^{\mathrm{bulk}}=(s_{Z,t}^{\mathrm{bulk}},s_{X,t}^{\mathrm{bulk}})\),
\(s^{\mathrm{bulk}}=(s_t^{\mathrm{bulk}})_{t=1}^{d_T}\), and
\(x^{\mathrm{bulk}}=x_X^{\mathrm{bulk}}+x_Z^{\mathrm{bulk}}\).
Since \(\widetilde s_{\tau,t}\) is constant across rounds by
Eq.~\eqref{eq:extraction-normalised-record-conditions}, the
same holds for \(s_{\tau,t}^{\mathrm{bulk}}\). Denote the
common syndrome by \(s_{\mathrm{con}}^{\mathrm{bulk}}\).

\begin{lemma}[Restricted path operator with effective boundary errors]
\label{lem:extraction-effective-endpoint-path}
Fix a leaf \(\mu\), a Pauli-fault history on side
\(j\in\{\mathrm l,\mathrm r\}\), an incoming Pauli operator
\(E_{\mathrm{in}}^{(j)}\), and a Kraus-index tuple
\(\boldsymbol\alpha\) for which the restricted path operator in
Eq.~\eqref{eq:extraction-input-restricted-nonvanishing} is nonzero.
Let \((s,x)\) be the observed record of \(\mu\).

For each Pauli sector \(\tau\), the syndromes of the implemented
boundary decoders satisfy
\begin{equation}
\begin{aligned}
 s_{\tau,\mathrm{in}}
  &=\mathsf S_{\operatorname{dual}(\tau),\mathrm{in}}
                            s_{\tau,\mathrm{con}}^{\mathrm{bulk}}\\
  &=\mathsf S_{\operatorname{dual}(\tau),\mathrm{in}}
       H_{\operatorname{dual}(\tau)}
       \bigl(e_{\tau,\mathrm{in}}^{(j)}
                          +e_{\tau,0}^{\mathrm{eff}}(g_\tau^{(j)})\bigr),\\
 s_{\tau,\mathrm{out}}
  &=\mathsf S_{\operatorname{dual}(\tau),\mathrm{out}}
        \bigl(s_{\tau,\mathrm{con}}^{\mathrm{bulk}}
             +H_{\operatorname{dual}(\tau)}
                          x_{\operatorname{dual}(\tau)}^{\mathrm{bulk}}\bigr)\\
  &=\mathsf S_{\operatorname{dual}(\tau),\mathrm{out}}
       H_{\operatorname{dual}(\tau)}
                            e_{\tau,d_T}^{\mathrm{eff}}(g_\tau^{(j)}).
\end{aligned}
 \label{eq:extraction-effective-boundary-syndromes}
\end{equation}

Assume that \(\operatorname{supp}(g_\tau^{(j)})\) avoids
\(\mathscr F_\tau^{\mathrm{bulk}}\) in each Pauli sector.
Define \(R_{\mathrm{read}}^{\mathrm{bulk},(j)}\) by
Eq.~\eqref{eq:extraction-output-assembled-estimates} with both sums
restricted to \(1\le t<d_T\). Define the residual vectors and Pauli
operator on \(Q_{\mathrm P}\) by
\begin{equation}
 t_\tau^{(j)}:=\phi_\tau(z(g_\tau^{(j)})),\qquad
 T^{(j)}
    :=P\bigl(t_X^{(j)},t_Z^{(j)}\bigr).
 \label{eq:extraction-flattened-bulk-residual}
\end{equation}
Each residual vector lies in
\(\ker H_{\operatorname{dual}(\tau)}
\cap\ker L_{\operatorname{dual}(\tau)}\).
The restricted path operator is
\begin{equation}
\begin{aligned}
 &K^{\operatorname{Pauli},(j)}_{\mu,\boldsymbol\alpha}
   \bigl(E_{\mathrm{in}}^{(j)}W_{\mathrm{in}}
                 \otimes\mathbb I_{Q_{\mathrm A,\mathrm{in}}}\bigr)\\
 &\quad=\eta_{\mu,\boldsymbol\alpha}^{\mathrm{eff},(j)}
   \bigl(R_{\mathrm{read}}^{\mathrm{bulk},(j)}
          C^{\mathrm{ig}}(s,x)C^{\mathrm{bd}}(s,x)
          \Pi_{x^{\mathrm{bulk}}}^{\mathrm{data}}
                  \otimes\mathbb I_{Q_{\mathrm A}}\bigr)\\
 &\qquad{}\cdot
   \bigl(P\bigl(e_{X,d_T}^{\mathrm{eff}}(g_X^{(j)}),
               e_{Z,d_T}^{\mathrm{eff}}(g_Z^{(j)})\bigr)
        T^{(j)}\Pi_{s_{\mathrm{con}}^{\mathrm{bulk}}}
                  \otimes B_{d_T,\boldsymbol\alpha}^{(j)}\bigr)
   \\
 &\qquad{}\cdot \bigl(\Pi_{s_{\mathrm{con}}^{\mathrm{bulk}}}
                  \otimes B_{d_T-1,\boldsymbol\alpha}^{(j)}\bigr)
   \cdots
   \bigl(\Pi_{s_{\mathrm{con}}^{\mathrm{bulk}}}
                  \otimes B_{1,\boldsymbol\alpha}^{(j)}\bigr)\\
 &\qquad{}\cdot
   \bigl(P\bigl(e_{X,0}^{\mathrm{eff}}(g_X^{(j)}),
               e_{Z,0}^{\mathrm{eff}}(g_Z^{(j)})\bigr)
       K^{\mathrm{init}}_{\alpha^{\mathrm{init}}+
                                    \delta_{\mathrm{init}}^{(j)}}
                  \otimes B_{0,\boldsymbol\alpha}^{(j)}\bigr)
   \bigl(E_{\mathrm{in}}^{(j)}W_{\mathrm{in}}
                  \otimes\mathbb I_{Q_{\mathrm A,\mathrm{in}}}\bigr).
\end{aligned}
 \label{eq:extraction-effective-endpoint-path}
\end{equation}
Here \(\eta_{\mu,\boldsymbol\alpha}^{\mathrm{eff},(j)}\) is a
scalar phase.
\end{lemma}

\begin{proof}

At the first round, removing
the initial boundary contribution gives
\(s_{\tau,\mathrm{con}}^{\mathrm{bulk}}=s_{\tau,1}+\widehat m_{\tau,1}\).
Its selected rows give \(s_{\tau,\mathrm{in}}\) in
Eq.~\eqref{eq:extraction-output-decoder-data}. At the last round,
the data-qubit shift in \(s_{\tau,d_T}^{\mathrm{bulk}}\) comes
from \(\sum_{t=1}^{d_T-1}\widehat e_{\tau,t}\). The update
from \(x_{\operatorname{dual}(\tau)}\) to
\(x_{\operatorname{dual}(\tau)}^{\mathrm{bulk}}\) uses the same
sum restricted to \(Q_{\mathrm P,\mathrm{out},\operatorname{dual}(\tau)}\).
The selected output rows are supported on this set, so the two
shifts cancel on those rows. This proves the first equality for
each boundary syndrome in
Eq.~\eqref{eq:extraction-effective-boundary-syndromes}.
For the second equalities, substitute the effective-error
syndromes in Eq.~\eqref{eq:extraction-circuit-only-boundary-lifts}
into Eq.~\eqref{eq:extraction-complete-boundary-checks}.

Let \(P_{\mathrm{bulk}}\)
be the Pauli operator on \(Q_{\mathrm P}\) with Pauli sector vectors
\(\sum_{t=1}^{d_T-1}\widehat e_{\tau,t}\). Its restriction to
the retained data qubits gives \(C^{\mathrm{bulk}}(s,x)\) up
to phase. On the measured qubits, its inverse is the right
factor of \(R_{\mathrm{read}}^{\mathrm{bulk},(j)}\).
The readout update gives
\[
 \Pi_{x^{\mathrm{bulk}}}^{\mathrm{data}}P_{\mathrm{bulk}}
      =P_{\mathrm{bulk}}\Pi_x^{\mathrm{data}}.
\]
Thus, up to phase, the readout and feedback factor of
Eq.~\eqref{eq:extraction-restricted-pauli-path-operator} on the
data qubits can be written as
\[
 R_{\mathrm{read}}^{\mathrm{bulk},(j)}
 C^{\mathrm{ig}}(s,x)C^{\mathrm{bd}}(s,x)
 \Pi_{x^{\mathrm{bulk}}}^{\mathrm{data}}P_{\mathrm{bulk}}.
\]
Indeed, commuting \(P_{\mathrm{bulk}}\) through the projector
restores \(x\). Its measured-qubit part cancels the inverse
in \(R_{\mathrm{read}}^{\mathrm{bulk},(j)}\), while its
retained-qubit part supplies the bulk feedback in
Eq.~\eqref{eq:extraction-three-part-feedback}.

In each
product, the incoming Pauli operator commutes with the reset
on the newly introduced data qubits because their supports
are disjoint. Move the data-qubit Pauli operators up to the
readout. Moving a Pauli operator
with error vector \(v\) in Pauli sector \(\tau\) to the left of a check projector
shifts the corresponding syndrome by
\(H_{\operatorname{dual}(\tau)}v\).
In the original path operator, the syndrome in round \(t\)
therefore becomes
\[
 s_{\tau,t}+m_{\tau,t}^{(j)}
 +H_{\operatorname{dual}(\tau)}
     \left(e_{\tau,\mathrm{in}}^{(j)}+\sum_{r=0}^{t-1}e_{\tau,r}^{(j)}\right)
 =s_{\tau,t}^{\mathrm{true},(j)}.
\]
The equality follows from Eq.~\eqref{eq:extraction-true-boundary-records}
because the decoder estimates cancel in that expression.
These true syndromes are constant on the nonzero path.
In Eq.~\eqref{eq:extraction-effective-endpoint-path}, each check
projector instead receives the same shift from the incoming
and initial effective Pauli operators. By the first-round
formula for \(s_{\tau,\mathrm{con}}^{\mathrm{bulk}}\) and
Eq.~\eqref{eq:extraction-circuit-only-boundary-lifts},
\begin{align*}
 &s_{\tau,\mathrm{con}}^{\mathrm{bulk}}
  +H_{\operatorname{dual}(\tau)}
       \bigl(e_{\tau,\mathrm{in}}^{(j)}+e_{\tau,0}^{\mathrm{eff}}(g_\tau^{(j)})\bigr)\\
 &\quad=s_{\tau,1}+m_{\tau,1}^{(j)}
  +H_{\operatorname{dual}(\tau)}
       \bigl(e_{\tau,\mathrm{in}}^{(j)}+e_{\tau,0}^{(j)}\bigr)
  =s_{\tau,\mathrm{con}}^{\mathrm{true},(j)}.
\end{align*}
Hence both products have the same check projector in every round.

The accumulated Pauli operator just before readout has
Pauli sector vector
\[
 e_{\tau,\mathrm{in}}^{(j)}+e_{\tau,0}^{(j)}
     +\sum_{t=1}^{d_T-1}\widetilde e_{\tau,t}^{(j)}+e_{\tau,d_T}^{(j)}
\]
for the original path, including \(P_{\mathrm{bulk}}\). For the
effective path without \(T^{(j)}\), the vector is
\(e_{\tau,\mathrm{in}}^{(j)}+e_{\tau,0}^{\mathrm{eff}}(g_\tau^{(j)})
 +e_{\tau,d_T}^{\mathrm{eff}}(g_\tau^{(j)})\).
Their difference is
\[
 t_\tau^{(j)}=\phi_\tau(z(g_\tau^{(j)}))
   =\sum_{C\in\mathcal D_\tau(g_\tau^{(j)})}\phi_\tau(\mathbf1_C),
\]
since the incoming vector cancels and the component indicators
sum to \(z(g_\tau^{(j)})\). By witness avoidance and
Lemma~\ref{lem:extraction-boundary-completion-density}, every summand
lies in \(\ker H_{\operatorname{dual}(\tau)}
\cap\ker L_{\operatorname{dual}(\tau)}\), so the sum
lies in that intersection as well.
Placing \(T^{(j)}\) immediately to the right of the final effective
Pauli operator adds \(t_\tau^{(j)}\) to the accumulated vector in
each Pauli sector. The resulting Pauli operator agrees with the original
up to the scalar phase in Eq.~\eqref{eq:extraction-effective-endpoint-path}.
\end{proof}

\endgroup

\subsubsection[Boundary fault witnesses]{Boundary fault witnesses}
\label{subsubsec:extraction-boundary-witnesses}

\begingroup
\tcbset{use color stack}

We control the effective boundary errors through their forbidden
supports. These supports may be disconnected. If one occurs, the
extended graph supplies a union of connected clusters covering it.

\emph{Boundary allowances.} Set \(t_{\mathrm{in}}=0\) and \(t_{\mathrm{out}}=d_T\).
For a support \(B\subseteq Q_{\mathrm P}\) and a boundary
\(\theta\in\{\mathrm{in},\mathrm{out}\}\), write
\(B^\theta=\{(\mathrm{eff},t_\theta,q):q\in B\}\)
for its copy in \(Q_{t_\theta}^{\mathrm{eff}}\).

\begin{definition}[Boundary allowance families]
\label{def:extraction-endpoint-witnesses}
For each Pauli sector \(\tau\) and boundary \(\theta\), fix a
family
\begin{equation}
 \mathcal B_{\tau,\theta}^{\partial}
 \subseteq 2^{Q_{t_\theta}^{\mathrm{eff}}}\setminus\{\varnothing\}.
 \label{eq:extraction-endpoint-local-family}
\end{equation}

Fix any leaf \(\mu\), any pair of Pauli-fault histories on
\(p_\mu\), and any input support
\(F_{\mathrm{in}}\in
\operatorname{Avoid}_{Q_{\mathrm P,\mathrm{in}}}(\mathcal B_{\mathrm{in}})\).
Use the collection in Definition~\ref{def:extraction-good-path-operator}.
Assume
\(\operatorname{supp}(g_\tau^{(j)})\in
\operatorname{Avoid}_{I_\tau^{\mathrm{st}}}(\mathscr F_\tau^{\mathrm{bulk}})\)
for both Pauli sectors and each side \(j\) with at least one
nonzero member. The families are
\emph{boundary allowance families} if satisfying
\begin{equation}
 \bigl(\operatorname{supp}(e_{\tau,t_\theta}^{\mathrm{eff}}
                         (g_\tau^{(j)}))\bigr)^\theta
    \in\operatorname{Avoid}(\mathcal B_{\tau,\theta}^{\partial})
       \qquad
 \label{eq:extraction-boundary-allowance-implication}
\end{equation}
for both Pauli sectors and both boundaries on each such side is sufficient
for the collection to be good.
\end{definition}

\emph{Cluster covers in the extended graph.} Let \(G\) be a finite graph with vertex set \(V\).
For a nonempty \(B\subseteq V\), take the union of the size-\(m\)
cluster covers from Eq.~\eqref{eq:qldpc-cluster-cover-family}.
\begin{equation}
 \operatorname{CO}_G(B)
 :=\bigcup_{m=|B|}^{|V|}\operatorname{CO}_G(m,B).
 \label{eq:extraction-completed-long-and-boundary-shapes}
\end{equation}

We call each \(R\in\operatorname{CO}_G(B)\) a \emph{cluster cover} of \(B\).
It may have several connected components, each anchored at \(B\).
This is the cluster-cover construction of
Ref.~\cite[Lemma~6.5 and Eq.~(6.42)]{HNP25}.

\begin{definition}[Boundary fault witnesses from cluster covers; construction at density \(1/4\): {\cite[Eq.~(6.42)]{HNP25}}]
\label{def:extraction-boundary-fault-witnesses}
Define
\begin{equation}
 \begin{aligned}
 \mathscr U_{\tau,\theta}^{\partial}
   &:=\bigcup_{B\in\mathcal B_{\tau,\theta}^{\partial}}
                    \operatorname{CO}_{G_{\mathrm{adj}}[H_\tau^{\mathrm{ext}}]}(B),\\
 \mathscr F_{\tau,\theta}^{\partial}
   &:=\bigcup_{R\in\mathscr U_{\tau,\theta}^{\partial}}
      \{T\subseteq R\cap I_\tau^{\mathrm{st}}:
                           |T|=\lceil|R|/4\rceil\}.
 \end{aligned}
 \label{eq:extraction-graph-boundary-witness-family}
\end{equation}

\end{definition}

Consider a nonzero restricted path operator on side \(j\).
If \(\operatorname{supp}(g_\tau^{(j)})\) avoids both
\(\mathscr F_\tau^{\mathrm{bulk}}\) and
\(\mathscr F_{\tau,\theta}^{\partial}\), then the support
\(\bigl(\operatorname{supp}(e_{\tau,t_\theta}^{\mathrm{eff}}
(g_\tau^{(j)}))\bigr)^\theta\) avoids
\(\mathcal B_{\tau,\theta}^{\partial}\).
Indeed, suppose the support contains
\(B\in\mathcal B_{\tau,\theta}^{\partial}\). Let \(R\) be the
union of the extended residual components meeting \(B\).
\(R\) is a cluster cover because the selected components
cover \(B\) and each meets \(B\). By Lemma~\ref{lem:extraction-boundary-completion-density},
each selected component has circuit-fault density at least
\(1/4\). Summing over these disjoint components gives
\begin{equation}
 |\operatorname{supp}(g_\tau^{(j)})\cap R\cap I_\tau^{\mathrm{st}}|
                                  \ge|R|/4.
 \label{eq:extraction-cover-density-certificate}
\end{equation}
Choosing \(\lceil |R|/4\rceil\) circuit-error coordinates in
\(R\) now produces a member of
\(\mathscr F_{\tau,\theta}^{\partial}\) contained in
\(\operatorname{supp}(g_\tau^{(j)})\), contradicting its
avoidance.
For a fixed collection, apply the argument in both Pauli sectors
and at both boundaries on each side with a nonzero member.
These are the boundary tests in
Definition~\ref{def:extraction-endpoint-witnesses}.

\endgroup

\subsubsection[Circuit-location fault witnesses]{Circuit-location fault witnesses}
\label{subsubsec:extraction-location-witnesses}

\begingroup
\tcbset{use color stack}

For each Pauli sector \(\tau\), combine the bulk and boundary
witnesses on circuit-error coordinates as
\begin{equation}
 \mathscr F_\tau
   :=\mathscr F_\tau^{\mathrm{bulk}}
       \cup\mathscr F_{\tau,\mathrm{in}}^{\partial}
       \cup\mathscr F_{\tau,\mathrm{out}}^{\partial}.
 \label{eq:extraction-separated-coordinate-witnesses}
 \csname ltx@label\endcsname{eq:extraction-full-graph-coordinate-family}
\end{equation}
These families are fixed across the leaves.

For a set \(B\subseteq I_\tau^{\mathrm{st}}\) of circuit-error coordinates,
a circuit cover is a set \(S\subseteq\operatorname{BL}_\mu\) with
\(B\subseteq\Gamma_{\tau,\mu}(S)\). It is inclusion-minimal if
no proper subset still covers \(B\). The family of such covers is
\begin{equation}
 \begin{aligned}
 \operatorname{Cov}_{\tau,\mu}(B)
 :=\bigl\{S\subseteq\operatorname{BL}_\mu:\;&
 B\subseteq\Gamma_{\tau,\mu}(S),\\
 &B\nsubseteq\Gamma_{\tau,\mu}(S\setminus\{\ell\})
                 \text{ for every }\ell\in S\bigr\}.
 \end{aligned}
 \label{eq:primitive-minimal-circuit-covers}
 \csname ltx@label\endcsname{eq:extraction-joint-minimal-covers}
\end{equation}
For the witnesses \(B\in\mathscr F_\tau\), define
\begin{equation}
 \mathcal B_{\mathfrak C,\mu}
    :=\bigcup_{\tau\in\{X,Z\}}\ \bigcup_{B\in\mathscr F_\tau}
            \operatorname{Cov}_{\tau,\mu}(B),
 \qquad
 \mathcal B_{\mathfrak C}
    :=\bigcup_{\mu\in V_{\mathrm{leaf}}}\mathcal B_{\mathfrak C,\mu}.
 \label{eq:extraction-physical-bad-support-family}
\csname ltx@label\endcsname{eq:primitive-cover-family}
\end{equation}
The union over leaves is the canonical family of
Eq.~\eqref{eq:setup-bad-gadget-canonical-family}.

\begin{proposition}[Avoidance of circuit-location witnesses]
\label{prop:extraction-location-witness-avoidance}
For each leaf \(\mu\) and fault support \(F\subseteq\operatorname{BL}\),
\begin{equation}
 \begin{aligned}
 F\cap\operatorname{BL}_\mu
       &\in\operatorname{Avoid}(\mathcal B_{\mathfrak C,\mu})\\
 &\Longleftrightarrow\quad
 \Gamma_{\tau,\mu}(F)\in\operatorname{Avoid}(\mathscr F_\tau)
                    \qquad(\tau\in\{X,Z\}).
 \end{aligned}
 \label{eq:extraction-physical-coordinate-avoidance}
\csname ltx@label\endcsname{eq:primitive-cover-avoidance}
\end{equation}
Under these conditions, \(\operatorname{supp}(g_\tau^{(j)})\)
avoids \(\mathscr F_\tau\) for every Pauli-fault history on
\(F\) and both operator sides.
Assume that the boundary families satisfy
Definition~\ref{def:extraction-endpoint-witnesses}.

Then, for any \(F\)-supported pair of histories and any input
support \(F_{\mathrm{in}}\) avoiding \(\mathcal B_{\mathrm{in}}\),
the collection of Definition~\ref{def:extraction-good-path-operator}
is good.
\end{proposition}
\begin{proof}
If \(B\in\mathscr F_\tau\) is contained in
\(\Gamma_{\tau,\mu}(F)\), the set \(F\cap\operatorname{BL}_\mu\)
contains an inclusion-minimal cover of \(B\). Conversely, any
such cover contained in \(F\cap\operatorname{BL}_\mu\) gives
\(B\subseteq\Gamma_{\tau,\mu}(F)\). The support inclusion
\(\operatorname{supp}(g_\tau^{(j)})\subseteq\Gamma_{\tau,\mu}(F)\)
then gives avoidance of all three coordinate families.

The cluster-cover argument in
Subsubsection~\ref{subsubsec:extraction-boundary-witnesses} applies
on each side with a nonzero member. The effective boundary
supports on those sides pass the boundary tests, so
Definition~\ref{def:extraction-endpoint-witnesses} gives a good
collection.
\end{proof}

\begin{proposition}[Branch-location equivalences for circuit-location witnesses]
\label{prop:extraction-location-branch-equivalences}%
\csname ltx@label\endcsname{prop:surgery-branch-location-equivalences}
\csname ltx@label\endcsname{prop:primitive-branch-equivalences}
The bijections in Eq.~\eqref{eq:extraction-schedule-location-bijections}
give branch-location equivalences for \(\mathcal B_{\mathfrak C}\)
in the sense of Definition~\ref{def:setup-branch-location-equivalences}.
Moreover,
\(\mathcal B_{\mathfrak C}\cap 2^{\operatorname{BL}_\mu}
  =\mathcal B_{\mathfrak C,\mu}\) for every leaf \(\mu\).
\end{proposition}
\begin{proof}
By Proposition~\ref{prop:extraction-response-branch-independence},
\(\Gamma_{\tau,\nu}(\varphi_{\mu\to\nu}(S))=\Gamma_{\tau,\mu}(S)\)
for every \(S\subseteq\operatorname{BL}_\mu\). The transition
bijection therefore maps covers of each fixed \(B\) to covers of
the same \(B\) and preserves inclusion-minimality. Taking the
unions in Eq.~\eqref{eq:extraction-physical-bad-support-family}
gives
\[
 \{\varphi_{\mu\to\nu}(S):S\in\mathcal B_{\mathfrak C,\mu}\}
      =\mathcal B_{\mathfrak C,\nu}.
\]

The map \(\varphi_{\mu^\circ}\) is the identity on
\(\operatorname{BL}_{\mu^\circ}\). The transition maps fix every
shared location by Eq.~\eqref{eq:extraction-schedule-transition-bijections}.
These are the branch-location equivalence conditions.
If a member of \(\mathcal B_{\mathfrak C,\nu}\) is contained
in \(\operatorname{BL}_\mu\), the transition to \(\mu\)
fixes all its locations, so it belongs to
\(\mathcal B_{\mathfrak C,\mu}\). The canonical union gives
the reverse inclusion.
\end{proof}

\endgroup

\subsubsection[Gadget data and validity]{Gadget data and validity}
\label{subsubsec:extraction-gadget-data}

\begingroup
\tcbset{use color stack}
Let \(\operatorname{ctype}_{\mathrm{in}}\) and
\(\operatorname{ctype}_{\mathrm{out}}\) be the input and output
code types, with physical qubit supports \(Q_{\mathrm P,\mathrm{in}}\)
and \(Q_{\mathrm P,\mathrm{out}}\), respectively. Use the circuit
\(\mathfrak C\) of Subsubsection~\ref{subsubsec:extraction-gadget-circuits}
and the bad-support family \(\mathcal B_{\mathfrak C}\) of
Subsubsection~\ref{subsubsec:extraction-location-witnesses}.
The gadget data are
\begin{equation}
 \bigl(\mathfrak C,\operatorname{ctype}_{\mathrm{in}},
        \operatorname{ctype}_{\mathrm{out}},\mathcal B_{\mathfrak C}\bigr).
 \label{eq:extraction-certified-gadget-tuple}
\end{equation}
The associated logical instrument \(\mathtt M\) has one Kraus
operator \(K_{\mathtt M,b}\) per outcome, as in
Eq.~\eqref{eq:extraction-single-logical-kraus-instrument}.
Use the surjective outcome map \(\omega\) of
Eq.~\eqref{eq:extraction-decoded-logical-outcome}.

\begin{theorem}[Validity of repeated-extraction gadgets]
\label{thm:extraction-gadget-validity}
If the boundary decoders satisfy
Eq.~\eqref{eq:extraction-boundary-decoder-requirements} and the boundary
families satisfy Definition~\ref{def:extraction-endpoint-witnesses}
for those decoders, then
the tuple in Eq.~\eqref{eq:extraction-certified-gadget-tuple}
is a fault-tolerant gadget simulating \(\mathtt M\) in the sense
of Definition~\ref{def:fault-tolerant-gate-gadget}.
\end{theorem}
\begin{proof}

Fix a leaf \(\mu\), a fault support \(F\subseteq\operatorname{BL}\)
such that \(F\cap\operatorname{BL}_\mu\) avoids
\(\mathcal B_{\mathfrak C,\mu}\), and an \(F\)-supported pair of
Pauli-fault histories. By
Proposition~\ref{prop:extraction-location-branch-equivalences},
this path avoidance condition is equivalent to goodness along
\(p_\mu\) in Definition~\ref{def:fault-tolerant-gate-gadget}.
Write
\(Q_{\mathrm A,\theta}=Q_{\mathfrak C}\setminus Q_{\mathrm P,\theta}\)
for the auxiliary qubits at boundary \(\theta\). For an input
satisfying Eq.~\eqref{eq:fault-tolerant-gate-gadget-good-input},
choose a witnessing deviation supported on
\(F_{\mathrm{in}}\cup Q_{\mathrm A,\mathrm{in}}\) with
\(F_{\mathrm{in}}\) avoiding \(\mathcal B_{\mathrm{in}}\).
Let \(P_{\mathrm{in},a}\) range over the Pauli basis on
\(F_{\mathrm{in}}\), extended by identities on the rest of the
input data. The maps \(M\mapsto P_{\mathrm{in},a}MP_{\mathrm{in},b}^\dagger\)
form a basis for linear maps on the operator space of
\(F_{\mathrm{in}}\). Thus, for this fixed gauge and auxiliary input, the
physical input has an expansion
\begin{equation}
 \sigma_{\mathfrak C}^{\mathrm{in}}
   =\sum_{a,b}
    \bigl(P_{\mathrm{in},a}W_{\mathrm{in}}
           \otimes\mathbb I_{Q_{\mathrm A,\mathrm{in}}}\bigr)
    (\Phi_{\mathrm L}\otimes Y_{a,b})
    \bigl(P_{\mathrm{in},b}W_{\mathrm{in}}
           \otimes\mathbb I_{Q_{\mathrm A,\mathrm{in}}}\bigr)^\dagger,
 \label{eq:primitive-input-pauli-expansion}
\end{equation}
where \(Y_{a,b}\) is obtained by applying the corresponding coefficient
map on \(Q_{\mathrm A,\mathrm{in}}\) to \(\Psi_{\mathrm{GA}}^{\mathrm{in}}\),
with the identity on \(Q_{\mathrm G,\mathrm{in}}\).

By Proposition~\ref{prop:extraction-location-witness-avoidance},
the collection for these histories and \(F_{\mathrm{in}}\) is good.
Choose the common support \(F_{\mathrm{out}}\) and the equivalent
output Pauli operators \(E_{\mathrm{out}}^{\mathrm{eq},(j)}\) on each side \(j\) supplied by
Definition~\ref{def:extraction-good-path-operator}.

Extend these operators by identities to \(Q_{\mathfrak C}\), and choose
the identity as the representative on a side with no nonzero member.
For input Pauli operator \(P_{\mathrm{in},a}\) on side \(j\), let
\(B_{\mu,\boldsymbol\alpha,a}^{(j)}\) denote the gauge and auxiliary factor
in Eq.~\eqref{eq:extraction-common-output-pauli-factorization}, including
the inverse gauge unitary for that member. Take the factor to be zero
when the corresponding restricted operator is zero. The representatives
are common to all Kraus indices and input Pauli operators on their
respective sides. Substituting into
Eq.~\eqref{eq:extraction-pauli-path-kraus-expansion} gives
\begin{equation}
 \mathcal P^{\mathrm{Pauli}}_{p_\mu\mid\bar{\mathcal S},\bar{\mathcal T}}
     (\sigma_{\mathfrak C}^{\mathrm{in}})
   = E_{\mathrm{out}}^{\mathrm{eq},(\mathrm l)}
     \bigl(\operatorname{enc}_{\mathrm{out}}
           \otimes\operatorname{id}_{Q_{\mathrm A,\mathrm{out}}}\bigr)
     \bigl(\Phi_{\mathrm L}^{\mathrm{out}}\otimes\Psi_{\mathrm{GA}}^{\mathrm{out}}\bigr)
     \bigl(E_{\mathrm{out}}^{\mathrm{eq},(\mathrm r)}\bigr)^\dagger,
 \label{eq:extraction-output-pauli-expansion}
\end{equation}
where
\[
 \begin{aligned}
 \Phi_{\mathrm L}^{\mathrm{out}}
   &:=\mathcal M_{\mathtt M,\omega(\mu)}(\Phi_{\mathrm L}),\\
 \Psi_{\mathrm{GA}}^{\mathrm{out}}
   &:=\sum_{\boldsymbol\alpha,a,b}
      B_{\mu,\boldsymbol\alpha,a}^{(\mathrm l)}Y_{a,b}
      \bigl(B_{\mu,\boldsymbol\alpha,b}^{(\mathrm r)}\bigr)^\dagger.
 \end{aligned}
\]

The map
\begin{equation}
 \mathcal N_{\mathrm{out}}(Z):=
      E_{\mathrm{out}}^{\mathrm{eq},(\mathrm l)}Z
      \bigl(E_{\mathrm{out}}^{\mathrm{eq},(\mathrm r)}\bigr)^\dagger
 \label{eq:extraction-supported-output-map}
\end{equation}
is supported on \(F_{\mathrm{out}}\) and gives the deviation in
Eq.~\eqref{eq:extraction-output-pauli-expansion}. Since \(F_{\mathrm{out}}\)
avoids \(\mathcal B_{\mathrm{out}}\), this is
Eq.~\eqref{eq:fault-tolerant-gate-gadget-simulation}.
\end{proof}
\endgroup

\subsubsection{Logical error probability bounds}
\label{subsubsec:extraction-logical-error-bounds}
\csname ltx@label\endcsname{subsubsec:extraction-supports}

\begingroup
\tcbset{use color stack}

On an input satisfying the input code-type condition, the gadget
simulation guarantee holds whenever the fault support is good
along the realized path. The probability of a bad occurrence
can be bounded by counting the minimal circuit covers of the
bulk and boundary witnesses on one reference path.

Let \(p\in[0,1]\) be the physical fault parameter of
Subsection~\ref{subsec:logical-error-setup}, and use the response
bounds of Eq.~\eqref{eq:extraction-general-response-bounds}.
Define the effective noise parameter
\begin{equation}
 q_{\mathrm{eff}}:=\rho_{\mathrm{prop}}p^{1/\nu_{\mathrm{prop}}}.
 \label{eq:extraction-effective-noise}
 \csname ltx@label\endcsname{eq:extraction-joint-effective-noise}
\end{equation}
For a fixed reference leaf \(\mu^\circ\)
and a witness \(B\) in Pauli sector \(\tau\), each location of a minimal cover \(S\) of \(B\)
covers at least one coordinate of \(B\) that no other location
in \(S\) covers. Thus one can assign each coordinate of \(B\)
to a covering location so that the image of the assignment is
\(S\). Each coordinate has at most \(\rho_{\mathrm{prop}}\)
choices, so there are at most \(\rho_{\mathrm{prop}}^{|B|}\)
distinct minimal covers.
Each location covers at most \(\nu_{\mathrm{prop}}\)
coordinates of \(B\) in Pauli sector \(\tau\), so a cover uses at least
\(|B|/\nu_{\mathrm{prop}}\) locations. Since \(p\le1\),
\begin{equation}
 \sum_{S\in\operatorname{Cov}_{\tau,\mu^\circ}(B)}p^{|S|}
      \le q_{\mathrm{eff}}^{|B|}.
 \label{eq:extraction-sector-cover-sum}
\end{equation}

Let \(\mathscr F_\tau^{\mathrm{bulk}}\) and
\(\mathscr F_{\tau,\theta}^{\partial}\) denote the coordinate
witnesses used to construct the physical bad-support family.
Define their weighted sums
\begin{equation}
 \begin{aligned}
 \epsilon_{\mathrm{bulk}}(p)
   &:=\sum_{\tau\in\{X,Z\}}\sum_{B\in\mathscr F_\tau^{\mathrm{bulk}}}q_{\mathrm{eff}}^{|B|},\\
 \epsilon_\theta(p)
   &:=\sum_{\tau\in\{X,Z\}}\sum_{B\in\mathscr F_{\tau,\theta}^{\partial}}
                q_{\mathrm{eff}}^{|B|},\qquad \theta\in\{\mathrm{in},\mathrm{out}\}.
 \end{aligned}
 \label{eq:extraction-separated-probability-sums}
\end{equation}

The estimate below combines the conditional-probability
framework of Theorem~\ref{thm:lep-conditional-probability-of-bad-gadget}
with the minimal-cover estimate \eqref{eq:extraction-sector-cover-sum}
and the connected-set and cluster-cover bounds of
Lemma~\ref{lem:qldpc-cluster-counting}.
The boundary-counting method follows
Ref.~\cite[proof of Lemma~6.22]{HNP25}.

\begin{theorem}[Conditional error bound for repeated extraction]
\label{thm:extraction-separated-error-bound}%
\csname ltx@label\endcsname{thm:primitive-witness-bound}
Use the bulk and boundary witnesses in the circuit-location
construction of Eq.~\eqref{eq:extraction-physical-bad-support-family}, the
response bounds above, and the noise assumptions of
Subsection~\ref{subsec:logical-error-setup}. For an executed
gadget occurrence \((u,\ell)\) and every positive-probability
history \(\mathsf{Hist}(a,f_a)\) ending at the root of the
corresponding layer copy,
\begin{equation}
 \begin{aligned}
 &\Pr\!\left[(u,\ell)\text{ is bad on }p_\mu
                      \,\middle|\,\mathsf{Hist}(a,f_a)\right]\\
 &\qquad\le
 \min\{1,\epsilon_{\mathrm{bulk}}(p)+
                 \epsilon_{\mathrm{in}}(p)+\epsilon_{\mathrm{out}}(p)\}.
 \end{aligned}
 \label{eq:extraction-separated-conditional-bound}
\end{equation}
Here \(p_\mu\) is the realized complete path of the simulation.
For the bulk witnesses of
Eq.~\eqref{eq:extraction-bulk-witness-family}, let \(\delta\ge1\)
bound the degrees of the two extended spacetime graphs
\(G_{\mathrm{adj}}[H_\tau^{\mathrm{ext}}]\), and let \(N_{\mathrm{ext}}\) be the
total number of vertices in the two graphs. Put
\begin{equation}
 r_{\mathrm{ext}}:=2e\delta q_{\mathrm{eff}}^{1/4}.
 \label{eq:extraction-graph-counting-parameters}
\end{equation}
If \(r_{\mathrm{ext}}<1\), then
\begin{equation}
 \epsilon_{\mathrm{bulk}}(p)
   \le N_{\mathrm{ext}}\frac{r_{\mathrm{ext}}^{d^{\mathrm{bulk}}}}
                                {1-r_{\mathrm{ext}}}.
 \label{eq:extraction-bulk-probability-bound}
\end{equation}
For the boundary witnesses of
Eq.~\eqref{eq:extraction-graph-boundary-witness-family}, the same condition gives
\begin{equation}
 \epsilon_\theta(p)
   \le\frac{1}{e(1-r_{\mathrm{ext}})}
        \sum_{\tau\in\{X,Z\}}\sum_{B\in\mathcal B_{\tau,\theta}^\partial}
                            (2e q_{\mathrm{eff}}^{1/4})^{|B|}.
 \label{eq:extraction-direct-endpoint-bound}
\end{equation}
\end{theorem}
\begin{proof}
Proposition~\ref{prop:extraction-location-branch-equivalences}
gives branch-location equivalences.
Theorem~\ref{thm:lep-conditional-probability-of-bad-gadget}
then bounds the conditional probability by the sum of \(p^{|S|}\)
over bad supports \(S\) on the reference path. Each such support
is a minimal cover of a bulk or boundary witness. Summing
Eq.~\eqref{eq:extraction-sector-cover-sum} over these witnesses
gives Eq.~\eqref{eq:extraction-separated-conditional-bound}.

For the bulk sum, Lemma~\ref{lem:qldpc-cluster-counting}
bounds the number of connected \(m\)-vertex sets in the two
extended graphs together by \(N_{\mathrm{ext}}(e\delta)^{m-1}\).
Each set contributes at most \(2^m\) witnesses of size
\(\lceil m/4\rceil\). For each witness, the conditional probability
that the fault support contains a minimal circuit cover on the
reference path is at most \(q_{\mathrm{eff}}^{\lceil m/4\rceil}\le q_{\mathrm{eff}}^{m/4}\). Summing over \(m\ge d^{\mathrm{bulk}}\)
gives
\[
 \epsilon_{\mathrm{bulk}}(p)
  \le N_{\mathrm{ext}}\sum_{m=d^{\mathrm{bulk}}}^\infty r_{\mathrm{ext}}^m
  =N_{\mathrm{ext}}\frac{r_{\mathrm{ext}}^{d^{\mathrm{bulk}}}}{1-r_{\mathrm{ext}}}.
\]

For a boundary allowance support \(B\in\mathcal B_{\tau,\theta}^\partial\)
of size \(b\), Lemma~\ref{lem:qldpc-cluster-counting} bounds the
number of \(m\)-vertex covers by \(e^{b-1}(e\delta)^{m-b}\).
 Thus the
covers of \(B\) contribute at most
\[
 \sum_{m=b}^\infty e^{b-1}(e\delta)^{m-b}2^m q_{\mathrm{eff}}^{m/4}
   =\frac{(2e q_{\mathrm{eff}}^{1/4})^b}{e(1-r_{\mathrm{ext}})}.
\]
Sum over the allowance supports in both Pauli sectors to obtain
Eq.~\eqref{eq:extraction-direct-endpoint-bound}.

\end{proof}

Applying Lemma~\ref{lem:qldpc-cluster-counting} to the
CSS bad-support family bounds the sum in
Eq.~\eqref{eq:extraction-direct-endpoint-bound}, using
\(|B^\theta|=|B|\). This specializes the connected-set method of
Ref.~\cite[Lemma~6.6]{HNP25} to the present boundary estimate.

\begin{corollary}[CSS boundary-allowance bound]
\label{cor:extraction-endpoint-probability-bound}

Fix \(\theta\in\{\mathrm{in},\mathrm{out}\}\) with
\(Q_{\mathrm P,\theta}\ne\varnothing\). Let \(\mathcal C_\theta\) be
the CSS code on \(Q_{\mathrm P,\theta}\), with
\(n_\theta=|Q_{\mathrm P,\theta}|\), distance \(d_\theta\), and check
matrices \(H_{X,\theta},H_{Z,\theta}\). Write
\(\mathcal B_{\mathcal C_\theta}(c)\) for the family \(\mathcal B(c)\)
of Definition~\ref{def:qldpc-code-types} for this code.
For \(0<c_\theta^\partial/4\le1/2\), take the boundary allowance
families to be
\[
 \mathcal B_{\tau,\theta}^\partial
 =\{B^\theta:B\in\mathcal B_{\mathcal C_\theta}(c_\theta^\partial/4)\},
 \qquad \tau\in\{X,Z\},
\]
where \(B^\theta\) is the copy of \(B\) in
\(Q_{t_\theta}^{\mathrm{eff}}\). Use these families in
Eq.~\eqref{eq:extraction-graph-boundary-witness-family} to define
the boundary witnesses and in
Eq.~\eqref{eq:extraction-separated-probability-sums} to define
\(\epsilon_\theta(p)\) from those witnesses.

Let \(q_{\mathrm{eff}}\) and \(r_{\mathrm{ext}}\) be as in
Eqs.~\eqref{eq:extraction-effective-noise}
and~\eqref{eq:extraction-graph-counting-parameters}.
Let \(\delta_\theta\ge1\) bound the maximum degrees of
\(G_{\mathrm{adj}}[H_{X,\theta}]\) and
\(G_{\mathrm{adj}}[H_{Z,\theta}]\). Define
\begin{equation}
 \eta_\theta(p):=2e\delta_\theta(2e q_{\mathrm{eff}}^{1/4})^{c_\theta^\partial/4}.
 \label{eq:extraction-boundary-css-counting-ratio}
\end{equation}
If \(r_{\mathrm{ext}}<1\) and \(\eta_\theta(p)<1\), then
\begin{equation}
 \epsilon_\theta(p)
   \le \frac{4n_\theta}{e(1-r_{\mathrm{ext}})}
          \frac{\eta_\theta(p)^{d_\theta}}{1-\eta_\theta(p)} .
 \label{eq:extraction-graph-endpoint-volume-bound}
\end{equation}
For \(d_\theta=+\infty\), the boundary allowance families are empty
and the right-hand side is interpreted as zero.
\end{corollary}
\begin{proof}
For \(0\le y<1\), set \(\eta=2e\delta_\theta y^{c_\theta^\partial/4}\).
Each support in \(\mathcal B_{\mathcal C_\theta}(c_\theta^\partial/4)\)
is a subset of size \(\lceil c_\theta^\partial m/4\rceil\) of a
connected set of size \(m\ge d_\theta\) in a code adjacency graph.
By Lemma~\ref{lem:qldpc-cluster-counting} there are at most
\(n_\theta(e\delta_\theta)^{m-1}\) such sets per graph and at
most \(2^m\) supports per set.
Each support contributes at most \(y^{c_\theta^\partial m/4}\).
Summing over the connected sets in both graphs and over the two
Pauli sectors gives, for \(\eta<1\),
\begin{equation}
 \sum_{\tau\in\{X,Z\}}\sum_{B\in\mathcal B_{\tau,\theta}^\partial} y^{|B|}
       \le 4n_\theta\frac{\eta^{d_\theta}}{1-\eta}.
 \label{eq:css-boundary-support-sum}
\end{equation}

Since \(r_{\mathrm{ext}}<1\), the value \(y=2e q_{\mathrm{eff}}^{1/4}\)
lies in \([0,1)\). With this choice, \(\eta=\eta_\theta(p)\).
Combine Eqs.~\eqref{eq:css-boundary-support-sum}
and~\eqref{eq:extraction-direct-endpoint-bound}.
\end{proof}

\endgroup

\subsection{Error correction gadgets}
\label{subsec:error-correction-gadgets}

An error correction gadget implements the logical identity using
the same CSS code at both boundaries. We use the repeated-extraction
circuit of Subsection~\ref{subsec:repeated-syndrome-extraction}
with all input-boundary checks \mbox{[Fig.~\ref{fig:revised-repeated-extraction-ec}(c)]}. This choice follows the full-boundary
construction of Ref.~\cite[Theorem~6.23]{HNP25}.

\subsubsection{Code types and circuit}
Fix an \([[n,k,d]]\) CSS qLDPC code \(\mathcal C\), \(k\ge1\),
with independent rows in each check matrix \(H_X,H_Z\)
and with specified logical generator matrices \(L_X,L_Z\). Fix the
physical, logical, and gauge qubit sets \(Q_{\mathrm P},Q_{\mathrm L},Q_{\mathrm G}\), the
encoding \(W\), the minimum-weight CSS decoder \(D\), the ordered
syndrome support \(Q_{\mathrm S}\), and the labeling \(\iota\).
These choices determine \(U_D\) in Eq.~\eqref{eq:qldpc-code-type-tuple}.
For \(0<c_{\mathrm{in}},c_{\mathrm{out}}<1/2\), take
\begin{equation}
 \operatorname{ctype}_\theta
  =(Q_{\mathrm P},Q_{\mathrm L},Q_{\mathrm G},Q_{\mathrm S},U_D,
                                      \mathcal B(c_\theta)),
 \qquad \theta\in\{\mathrm{in},\mathrm{out}\}.
 \label{eq:ec-interface-code-types}
\end{equation}
The density parameter \(c_\theta\) specifies the bad-support
family at boundary \(\theta\). Selecting a
basis from the check rows preserves the CSS code and its bounds on row
and column weights.

Use \(\mathcal C\) as the working code, with
\(Q_{\mathrm P,\mathrm{in}}=Q_{\mathrm P,\mathrm{out}}=Q_{\mathrm P}\). Use full input-boundary selectors
\(\mathsf S_{X,\mathrm{in}}=\mathsf S_{Z,\mathrm{in}}=I\) and take
\(\mathsf S_{X,\mathrm{out}}\) and \(\mathsf S_{Z,\mathrm{out}}\)
to have zero rows.
For each selected boundary check matrix, use the minimum-weight
decoder from Definition~\ref{def:minimum-weight-decoder}.
There is no data-qubit initialization or readout. Perform \(d_T\ge1\) syndrome-extraction rounds as in
Subsubsection~\ref{subsubsec:extraction-gadget-circuits},
then apply the feedback in Eq.~\eqref{eq:extraction-three-part-feedback}.
With these input selectors,
Eq.~\eqref{eq:extraction-normalised-record-conditions} gives
\(\widetilde{s}_{\mathrm{con}}=0\) for the common syndrome of the
corrected record. The readout vector is \(x=0\).
The only pair in \(\mathsf{Rec}^{\operatorname{id}}\) is \((0,0)\).
Set \(\varphi_X(0,0)=\varphi_Z(0,0)=0\), so
\(C^{\mathrm{ig}}(s,x)=\mathbb I_{Q_{\mathrm P}}\).

The logical instrument has one outcome, with
\(\omega^{\operatorname{id}}(0,0)=*\), hence
\(\omega(\mu)=*\) on every leaf, and Kraus operator
\(K_{\mathtt M,*}=\mathbb I_{Q_{\mathrm L}}\).

The projectors in Eq.~\eqref{eq:extraction-ideal-deformed-round-projector}
satisfy \(\Pi_0 W=W\) and \(\Pi_{s_t}W=0\) for \(s_t\ne0\).
For the all-zero syndrome record, the bulk and boundary decoder
estimates are zero, so \(C(s,x)=C^{\mathrm{ig}}(s,x)=\mathbb I_{Q_{\mathrm P}}\).
For this record, take \(B_{\mu,\boldsymbol\alpha}\) to be the
identity on \(Q_{\mathrm G}\) tensored with the ordered product of the
round ancilla operators in Eq.~\eqref{eq:extraction-ideal-path-stage-product}.
For every other record, set \(B_{\mu,\boldsymbol\alpha}=0\).
The path operator therefore satisfies
\[
 K^{\operatorname{id}}_{\mu,\boldsymbol\alpha}
      (W\otimes\mathbb I_{Q_{\mathrm A}})
   =(W\otimes\mathbb I_{Q_{\mathrm A}})
    (\mathbb I_{Q_{\mathrm L}}\otimes B_{\mu,\boldsymbol\alpha}).
\]
This gives Eq.~\eqref{eq:extraction-ideal-path-encoding-condition}
with \(W_{\mathrm{in}}=W_{\mathrm{out}}=W\) and
\(K_{\mathtt M,*}=\mathbb I_{Q_{\mathrm L}}\).
The map \(\sum_\mu\mathcal P^{\operatorname{id}}_{p_\mu}\) is trace
preserving, so
\[
 \sum_{\mu,\boldsymbol\alpha}
  \bigl(K^{\operatorname{id}}_{\mu,\boldsymbol\alpha}\bigr)^\dagger
  K^{\operatorname{id}}_{\mu,\boldsymbol\alpha}
 =\mathbb I_{Q_{\mathfrak C}}.
\]
Multiplying by \(W\otimes\mathbb I_{Q_{\mathrm A}}\) on the right and
its adjoint on the left and using the path identity gives
\[
 \sum_{\mu,\boldsymbol\alpha}
 B_{\mu,\boldsymbol\alpha}^{\dagger}B_{\mu,\boldsymbol\alpha}
 =\mathbb I_{Q_{\mathrm{GA}}},
\]
as required by Eq.~\eqref{eq:extraction-ideal-outcome-normalization}.

Denote the circuit by \(\mathfrak C_{\mathrm{EC}}(\mathcal C,d_T)\).
Its physical support is \(Q_{\mathrm P}\sqcup Q_{\mathrm A,X}\sqcup Q_{\mathrm A,Z}\),
and both auxiliary interfaces have support \(Q_{\mathrm A}\).
The \(d_T\) extraction rounds and one feedback layer give depth
\(d_TD_{\mathrm{round}}+1\).

\subsubsection{Boundary allowances and validity}

Set
\begin{equation}
 \begin{gathered}
 c_{\mathrm{in}}^\partial:=1/2-c_{\mathrm{in}},\qquad
 c_{\mathrm{out}}^\partial:=c_{\mathrm{out}},\\
 \mathcal B_{\tau,\theta}^\partial
   :=\{B^\theta:B\in\mathcal B(c_\theta^\partial/4)\},
 \qquad \mathcal B_\theta^\partial:=\mathcal B(c_\theta^\partial).
 \end{gathered}
 \label{eq:ec-boundary-allowance-families}
\end{equation}

Here \(B^\theta\subseteq Q_{t_\theta}^{\mathrm{eff}}\) is the copy
of \(B\) defined in Subsubsection~\ref{subsubsec:extraction-boundary-witnesses}.
The density parameters satisfy
\(c_{\mathrm{in}}+c_{\mathrm{in}}^\partial=1/2\) for the union of
incoming and effective input error supports, and
\(c_{\mathrm{out}}^\partial=c_{\mathrm{out}}\) for the effective
output error supports.

Take \(d^{\mathrm{bulk}}=\min\{d,d_T\}\) in
Eq.~\eqref{eq:extraction-bulk-effective-distance}.
Set \(\mathcal B_{\mathrm{EC},\mu}=\mathcal B_{\mathfrak C,\mu}\)
and \(\mathcal B_{\mathrm{EC}}=\mathcal B_{\mathfrak C}\) using
Eq.~\eqref{eq:extraction-physical-bad-support-family} with
\(\mathfrak C=\mathfrak C_{\mathrm{EC}}(\mathcal C,d_T)\) and
the boundary allowance families in
Eq.~\eqref{eq:ec-boundary-allowance-families}.
Write \(G_{\mathrm{EC}}(d_T;c_{\mathrm{in}},c_{\mathrm{out}})\)
for the resulting tuple in Eq.~\eqref{eq:extraction-certified-gadget-tuple}.

In the following estimate, every family \(\mathcal B(c)\) is
for the code \(\mathcal C\).
If \(E_j\subseteq Q_{\mathrm P}\) avoids \(\mathcal B(c_j)\)
for \(1\le j\le m\), with \(c_j>0\) and \(\sum_jc_j\le1/2\), then
\begin{equation}
 \bigcup_{j=1}^m E_j\in
 \operatorname{Avoid}_{Q_{\mathrm P}}\!\left(
     \mathcal B\!\left(\sum_{j=1}^m c_j\right)\right).
 \label{eq:primitive-density-union}
\end{equation}
For each connected test set, the union meets it in at most the
sum of the individual intersection sizes. The strict density bounds
in Eq.~\eqref{eq:qldpc-density-avoidance} therefore add.

Consider the collection of restricted path operators in
Definition~\ref{def:extraction-good-path-operator} under the
hypotheses of Definition~\ref{def:extraction-endpoint-witnesses},
including Eq.~\eqref{eq:extraction-boundary-allowance-implication}
for each side with a nonzero member. The effective error supports at boundary
\(\theta\) then each avoid \(\mathcal B(c_\theta^\partial/4)\).
Their union
\begin{equation}
 A_\theta:=
 \bigcup_{\substack{j\in\{\mathrm l,\mathrm r\}\\
                        \text{with a nonzero member}}}
 \ \bigcup_{\tau\in\{X,Z\}}
   \operatorname{supp}\bigl(e_{\tau,t_\theta}^{\mathrm{eff}}(g_\tau^{(j)})\bigr)
 \in\operatorname{Avoid}_{Q_{\mathrm P}}(\mathcal B_\theta^\partial)
 \label{eq:extraction-common-boundary-allowance}
\end{equation}
satisfies the displayed avoidance condition by
Eq.~\eqref{eq:primitive-density-union}, since the two operator sides
and two Pauli sectors contribute at most four supports. The incoming
support \(F_{\mathrm{in}}\) avoids \(\mathcal B(c_{\mathrm{in}})\),
so \(F_{\mathrm{in}}\cup A_{\mathrm{in}}\) avoids \(\mathcal B(1/2)\).

For a nonzero restricted path operator on side \(j\), the Pauli
error before the syndrome projectors in
Eq.~\eqref{eq:extraction-effective-endpoint-path} has vectors
\[
 v_\tau:=e_{\tau,\mathrm{in}}^{(j)}
                   +e_{\tau,0}^{\mathrm{eff}}(g_\tau^{(j)}),\qquad \tau\in\{X,Z\}.
\]
The syndrome of \(v_\tau\) is \(s_{\tau,\mathrm{con}}^{\mathrm{bulk}}\) by
Eq.~\eqref{eq:extraction-effective-boundary-syndromes} and the full
input selectors, so the projectors fix \(P(v_X,v_Z)W\).
The input-boundary estimate in
Eq.~\eqref{eq:extraction-output-two-stage-estimates} is therefore
\begin{equation}
 \widehat e_{\tau,0}
   =D_{H_{\operatorname{dual}(\tau)}}(H_{\operatorname{dual}(\tau)}v_\tau).
 \label{eq:ec-decoder-and-correction-vector}
\end{equation} Since the support of
\(v_\tau\) lies in \(F_{\mathrm{in}}\cup A_{\mathrm{in}}\),
the minimum-weight decoding argument of
Proposition~\ref{prop:qldpc-code-type-validity} gives
\[
 v_\tau+\widehat e_{\tau,0}\in\ker H_{\operatorname{dual}(\tau)}\cap\ker L_{\operatorname{dual}(\tau)}.
\]
Here
\(\Pi_{x^{\mathrm{bulk}}}^{\mathrm{data}}
=R_{\mathrm{read}}^{\mathrm{bulk},(j)}=\mathbb I_{Q_{\mathrm P}}\),
\(\widehat e_{\tau,d_T}=0\), and
\(C^{\mathrm{ig}}(s,x)=\mathbb I_{Q_{\mathrm P}}\). Commuting the boundary
feedback past the effective final Pauli operator changes only a scalar
phase. There is no data readout, so
\(T^{(j)}\)
can also be commuted past the effective final Pauli operator and the boundary
feedback up to phase. On the codespace it acts as the
identity on \(Q_{\mathrm L}\) and as a Pauli operator on \(Q_{\mathrm G}\) by
Eq.~\eqref{eq:extraction-flattened-bulk-residual}. Include this action
in the gauge and auxiliary factor.
The corrected input Pauli operator acts as the logical identity and a
gauge Pauli operator, which is absorbed into the factor on
\(Q_{\mathrm G}\sqcup Q_{\mathrm A}\). The effective path gives
the factorization
\eqref{eq:extraction-paired-boundary-normal-form} with \(b_j=*\)
and output error vectors \(e_{\tau,d_T}^{\mathrm{eff}}(g_\tau^{(j)})\) for
\(\tau\in\{X,Z\}\). The associated output Pauli operator is
\[
 E_{\mathrm{out}}^{\mathrm{eq},(j)}:=
 P\bigl(e_{X,d_T}^{\mathrm{eff}}(g_X^{(j)}),
        e_{Z,d_T}^{\mathrm{eff}}(g_Z^{(j)})\bigr).
\]
For every nonzero member, the supports of both output error vectors lie in
\(A_{\mathrm{out}}\), which avoids \(\mathcal B(c_{\mathrm{out}})\).
The displayed output Pauli error depends only on the circuit
error vector on side \(j\), so it serves as the representative for
every nonzero member on that side.
Thus \(F_{\mathrm{out}}=A_{\mathrm{out}}\) serves as the common
support for the collection and verifies the boundary allowance
condition. Theorem~\ref{thm:extraction-gadget-validity} establishes
fault tolerance, and
Proposition~\ref{prop:extraction-location-branch-equivalences}
gives the branch-location equivalences.

\subsubsection{Logical error probability bounds}

Evaluate \(q_{\mathrm{eff}}\) from Eq.~\eqref{eq:extraction-effective-noise}
using the response bounds in
Eq.~\eqref{eq:extraction-general-response-bounds}. Let
\(w_{\mathrm{row}},w_{\mathrm{col}}\ge1\) bound the check row and
column weights of \(H_X,H_Z\). Set
\begin{equation}
 \begin{aligned}
 \delta_{\mathrm{EC}}&:=(2w_{\mathrm{row}}+1)
                                \max\{w_{\mathrm{col}},2\},\\
 N_{\mathrm{EC}}&:=\sum_\tau|I_\tau^{\mathrm{ext}}|
      =d_T(2n+|J_X|+|J_Z|)+6n,\\
 r_{\mathrm{ext}}&:=2e\delta_{\mathrm{EC}}q_{\mathrm{eff}}^{1/4},\qquad
 \eta_\theta:=2e\delta_{\mathrm{EC}}
                        (2e q_{\mathrm{eff}}^{1/4})^{c_\theta^\partial/4}.
 \end{aligned}
 \label{eq:ec-counting-volumes}
\end{equation}

The parameter \(\delta_{\mathrm{EC}}\) bounds the maximum degrees of
\(G_{\mathrm{adj}}[H_X^{\mathrm{ext}}]\) and
\(G_{\mathrm{adj}}[H_Z^{\mathrm{ext}}]\), as well as those of
\(G_X=G_{\mathrm{adj}}[H_Z]\) and \(G_Z=G_{\mathrm{adj}}[H_X]\).
The number \(N_{\mathrm{EC}}\) counts the vertices of the two
extended spacetime graphs.

Theorem~\ref{thm:extraction-separated-error-bound} and
Corollary~\ref{cor:extraction-endpoint-probability-bound} give
\begin{equation}
 \begin{aligned}
 \epsilon_{\mathrm{EC}}(p)
 &:=N_{\mathrm{EC}}\frac{r_{\mathrm{ext}}^{d^{\mathrm{bulk}}}}{1-r_{\mathrm{ext}}}\\
 &\quad+\frac{4n}{e(1-r_{\mathrm{ext}})}
       \sum_{\theta\in\{\mathrm{in},\mathrm{out}\}}
                        \frac{\eta_\theta^d}{1-\eta_\theta}.
 \end{aligned}
 \label{eq:ec-bad-gadget-probability-bound}
\end{equation}
When \(r_{\mathrm{ext}}\), \(\eta_{\mathrm{in}}\), and
\(\eta_{\mathrm{out}}\) are less than one, an executed occurrence is
bad with probability at most \(\min\{1,\epsilon_{\mathrm{EC}}(p)\}\)
conditional on any positive-probability preceding history allowed by
Subsection~\ref{subsec:logical-error-setup}.

To bound the probability for small values of the physical fault
parameter \(p\), define \(p_{\mathrm{EC}}\) so that
\(r_{\mathrm{ext}},\eta_{\mathrm{in}},\eta_{\mathrm{out}}\)
are at most \(1/2\) whenever \(0\le p\le p_{\mathrm{EC}}\). Set
\begin{equation}
 \begin{aligned}
 \beta_{\mathrm{EC}}&:=\tfrac14\min\{1/2-c_{\mathrm{in}},c_{\mathrm{out}}\},\\
 q_{\mathrm{EC}}^*&:=(2e)^{-4}(4e\delta_{\mathrm{EC}})^{-4/\beta_{\mathrm{EC}}},\\
 p_{\mathrm{EC}}&:=(q_{\mathrm{EC}}^*/\rho_{\mathrm{prop}})
                               ^{\nu_{\mathrm{prop}}}>0 .
 \end{aligned}
 \label{eq:ec-noise-threshold}
\end{equation}
At \(p=p_{\mathrm{EC}}\) one has
\(2e q_{\mathrm{eff}}^{1/4}=(4e\delta_{\mathrm{EC}})^{-1/\beta_{\mathrm{EC}}}\).
Since \(c_\theta^\partial/4\ge\beta_{\mathrm{EC}}\) and
\(\beta_{\mathrm{EC}}\le1\), the values of \(r_{\mathrm{ext}}\),
\(\eta_{\mathrm{in}}\), and \(\eta_{\mathrm{out}}\) at
\(p_{\mathrm{EC}}\) are at most \(1/2\).
By Eqs.~\eqref{eq:extraction-effective-noise}
and~\eqref{eq:ec-counting-volumes},
\(r_{\mathrm{ext}}\) is proportional to \(p^{1/(4\nu_{\mathrm{prop}})}\),
and \(\eta_\theta\) is proportional to
\(p^{c_\theta^\partial/(16\nu_{\mathrm{prop}})}\) for
\(\theta\in\{\mathrm{in},\mathrm{out}\}\). All three exponents
are at least \(\beta_{\mathrm{EC}}/(4\nu_{\mathrm{prop}})\).
Thus for \(0\le p\le p_{\mathrm{EC}}\), each of \(r_{\mathrm{ext}}\), \(\eta_{\mathrm{in}}\), and \(\eta_{\mathrm{out}}\) is at most
\(\tfrac12(p/p_{\mathrm{EC}})^{\beta_{\mathrm{EC}}/(4\nu_{\mathrm{prop}})}\).
In Eq.~\eqref{eq:ec-bad-gadget-probability-bound}, the denominators
\(1-r_{\mathrm{ext}}\) and \(1-\eta_\theta\) are each at least \(1/2\).
Using \(d\ge d^{\mathrm{bulk}}\) and
\(2N_{\mathrm{EC}}+32n/e\le12N_{\mathrm{EC}}\) gives
\begin{equation}
 \epsilon_{\mathrm{EC}}(p)
 \le 12N_{\mathrm{EC}}
  \left[\frac12(p/p_{\mathrm{EC}})^{
       \beta_{\mathrm{EC}}/(4\nu_{\mathrm{prop}})}\right]^{d^{\mathrm{bulk}}}.
 \label{eq:ec-distance-time-probability-bound}
\end{equation}

For a code family with fixed \(c_{\mathrm{in}},c_{\mathrm{out}}\)
and uniform bounds on \(w_{\mathrm{row}},w_{\mathrm{col}},
\nu_{\mathrm{prop}},\rho_{\mathrm{prop}}\), the same positive
\(p_{\mathrm{EC}}\) can be used throughout the family, independently
of \(n\) and \(d_T\). With \(d_T=d\), one has \(d^{\mathrm{bulk}}=d\). For
\(0\le p\le p_{\mathrm{EC}}\), the bulk term of
Eq.~\eqref{eq:ec-bad-gadget-probability-bound} is at most
\(2N_{\mathrm{EC}}2^{-d}\), and the two boundary terms together are
\(O(n2^{-d})\). The independent check rows give
\(N_{\mathrm{EC}}\le (4d+6)n\). If \(\log n=o(d)\), the total bound
is at most \(\exp[-(\log 2)d/2]\) for all sufficiently large \(d\),
uniformly over \(0\le p\le p_{\mathrm{EC}}\).

\subsection[Transversal gate gadgets]{Transversal gate gadgets}
\label{subsec:transversal-gates}

A transversal layer confines error propagation to the support of each
physical gate. We use single-qubit layers to implement logical Pauli
gates and a layer of pairwise CNOT gates to couple corresponding
logical qubits in two copies of a CSS block. A Hadamard layer
implements logical Hadamards in the encoding with exchanged check
matrices. With equal check matrices and equal \(X\) and \(Z\)
representatives for each logical qubit, Hadamard and phase layers can
act within the same encoding. For all five gadgets, the output density
allowance covers propagated input errors and faults in the layer.

Fix an \([[n,k,d]]\) CSS qLDPC code \(\mathcal C\), with
\(k\ge1\), on the ordered support \(Q_{\mathrm P}\).
Write \(H_X,H_Z\) for its check matrices and \(L_X,L_Z\) for
its specified logical generator matrices. Choose the gauge generator
matrices \(F_X,F_Z\) as in Eq.~\eqref{eq:css-gauge-generator-matrices},
with empty matrices when there are no gauge qubits.
Use the adjacency graphs, minimum-weight decoders,
and code-type construction of
Subsections~\ref{subsec:linear-css-and-qldpc-codes}
and~\ref{subsec:qldpc-code-types}.

The choice of logical and gauge representatives fixes the encoding and hence
the logical action assigned to each transversal layer.

\subsubsection[Logical representatives and encoding]{Logical representatives and encoding}
Write
\[
    R_X:=\operatorname{im}H_X^{\T},\qquad
    R_Z:=\operatorname{im}H_Z^{\T}
       \subseteq\mathbb F_2^{Q_{\mathrm P}}.
\]
Order \(Q_{\mathrm{LG}}\) with its \(k\) logical qubits first and its
\(g\) gauge qubits last. For \(1\le j\le k+g\), let \(x_j\) and \(z_j\)
be the transposed rows of \(L_X,L_Z\) or \(F_X,F_Z\), respectively,
for qubit \(j\) in this order. Their cosets are dual bases of
\(\ker H_Z/R_X\) and \(\ker H_X/R_Z\):
\begin{equation}
    x_i^{\T}z_j=\delta_{ij}\quad\text{in }\mathbb F_2.
    \label{eq:transversal-dual-logical-representatives}
\end{equation}
The generator relations give duality and independence modulo the
check row spaces, and each quotient has dimension \(k+g\).
For \(u\in\mathbb F_2^{k+g}\), write
\(x(u):=\sum_j u_jx_j\) and \(z(u):=\sum_j u_jz_j\).
When separating the registers, write \(u=(u_{\mathrm L},u_{\mathrm G})\)
with \(u_{\mathrm L}\in\mathbb F_2^k\) and \(u_{\mathrm G}\in\mathbb F_2^g\).

Choose the encoding isometry
\begin{equation}
    W:\allowbreak{}\mathcal H_{Q_{\mathrm{LG}}}\longrightarrow\mathcal H_{Q_{\mathrm P}},
    \qquad
    W|u\rangle
      :=|R_X|^{-1/2}\sum_{a\in R_X}|a+x(u)\rangle\allowbreak{}.
    \label{eq:transversal-css-encoding}
\end{equation}
The summation cosets are disjoint, and their uniform superpositions
are fixed by all stabilizers.  Thus these vectors form an
orthonormal basis of \(\mathcal C\).  In this convention,
\[
    X(x_j)W=WX_j,\qquad Z(z_j)W=WZ_j,
\]
where the operators on the right act on input qubit \(j\) of \(Q_{\mathrm{LG}}\).
Fix \(W\), the decoder \(D\), and the syndrome labeling
\(\iota\) when constructing \(\operatorname{ctype}_{\mathcal C}(c)\).

Let \(\mathcal C^\vee\) be the CSS code on the same physical
support with
\begin{equation}
    H_X^\vee:=H_Z,\qquad H_Z^\vee:=H_X.
    \label{eq:transversal-dual-check-matrices}
\end{equation}
Its encoding isometry is chosen to be
\begin{equation}
    W^\vee:\allowbreak{}\mathcal H_{Q_{\mathrm{LG}}}\longrightarrow
                    \mathcal H_{Q_{\mathrm P}},
    \qquad
    W^\vee|v\rangle
       :=|R_Z|^{-1/2}\sum_{b\in R_Z}|b+z(v)\rangle.
    \label{eq:transversal-dual-encoding}
\end{equation}
The dual code has the same logical and gauge labels. Its
\(X\) and \(Z\) representatives are \(z_j\) and \(x_j\) on both
registers, corresponding to the exchange of \(L_X,L_Z\) and of
\(F_X,F_Z\).  Construct its decoder
using the same two fixed classical minimum-weight decoders with
their roles interchanged, and use
\(\iota^\vee(t)=(s_X,s_Z)\) whenever
\(\iota(t)=(s_Z,s_X)\).
These choices specify \(\operatorname{ctype}_{\mathcal C^\vee}(c)\).
The dual code has the same \(n,k,d\), while its two Pauli-sector
distances and adjacency graphs are interchanged.  In particular,
as families on the same physical support,
\begin{equation}
    \mathcal B_{\mathcal C^\vee}(c)
        =\mathcal B_{\mathcal C}(c)=\mathcal B(c).
    \label{eq:transversal-dual-bad-family}
\end{equation}
The subscript on \(\mathcal B\) here only indicates which code
is used in Definition~\ref{def:qldpc-code-types}.

\subsubsection[Self-dual CSS codes and transversal phase patterns]{Self-dual CSS codes and transversal phase patterns}
A CSS code is called \emph{self-dual} here when \(R_X=R_Z\).
A same-code gadget uses the same CSS code and encoding isometry at
its input and output.
For the same-code Hadamard and phase constructions, choose equal
check matrices and logical representatives satisfying
\begin{equation}
    H_X=H_Z,\qquad z_j=x_j\quad(1\le j\le k).
    \label{eq:transversal-hadamard-conditions}
\end{equation}
Write \(R:=R_X=R_Z\) in this self-dual setting, and let
\(\mathbf1\in\mathbb F_2^{Q_{\mathrm P}}\) denote the
all-ones vector.  The CSS condition gives \(R\subseteq R^\perp\),
so every element of \(R\) has even weight.

An orthonormal basis of \(R^\perp/R\) gives a complete set of
equal representatives.
The same-code constructions below impose
Eq.~\eqref{eq:transversal-hadamard-conditions} on the specified logical
generators. The gauge representatives may be different in the two
Pauli sectors.

\begin{lemma}[Existence of equal logical representatives;
    {\cite[Theorem~1 and Corollary~1]{TTF25}}]
\label{lem:transversal-equal-representatives}
For self-dual checks and \(k\ge1\), a choice of logical and gauge
representatives with \(z_j=x_j\) for every \(j\in[k+g]\) and
satisfying Eq.~\eqref{eq:transversal-dual-logical-representatives}
exists exactly when \(\mathbf1\notin R\).
In particular, they exist whenever \(n\) is odd.
\end{lemma}

\begin{proof}
The binary inner product induces a nondegenerate symmetric
bilinear form on \(R^\perp/R\), since its radical before
quotienting is \(R\).
For every \(v\in R^\perp\),
\(v^{\T}v=\mathbf1^{\T}v\).
Write \(\cdot\) for the induced form on \(R^\perp/R\).
It is alternating, meaning \(v\cdot v=0\) for every quotient vector
\(v\), precisely when \(\mathbf1\in(R^\perp)^\perp=R\).
In positive dimension an orthonormal basis requires vectors with
\(v\cdot v=1\).

Conversely, suppose \(\mathbf1\notin R\).
There is a quotient vector \(a\) with \(a\cdot a=1\).
Split off its span orthogonally and repeat whenever another such
vector exists in the orthogonal complement. The remaining subspace
is nondegenerate and alternating. Repeatedly split off the span of
a pair \(b,c\) with \(b\cdot c=1\) and \(b\cdot b=c\cdot c=0\).
For each such pair and a vector \(a\) orthogonal to the pair with
\(a\cdot a=1\), the three vectors
\[
    a+b,\qquad a+c,\qquad a+b+c
\]
are an orthonormal basis of its direct sum with that plane.
Applying this replacement to each remaining plane produces an
orthonormal basis of the whole quotient.  Lifting its basis
vectors to \(R^\perp\) gives the required \(x_j=z_j\).
Finally, when \(n\) is odd, \(\mathbf1\) has odd weight and
therefore cannot belong to the even-weight space \(R\).
\end{proof}

Assume henceforth for the same-code Hadamard and phase
constructions that the representatives in
Eq.~\eqref{eq:transversal-hadamard-conditions} have been chosen.
To specify the phase layer, choose a binary vector
\(t\in\mathbb F_2^{Q_{\mathrm P}}\) solving
\begin{equation}
    t^{\T}a=\frac{\operatorname{wt}(a)}2\pmod2
       \quad(a\in R),\qquad
    t^{\T}x_j=\frac{\operatorname{wt}(x_j)-1}2\pmod2
       \quad(1\le j\le k).
    \label{eq:transversal-phase-pattern}
\end{equation}
The numerators are even: elements of \(R\) have even weight,
and \(x_j^{\T}x_j=1\) implies that \(x_j\) has odd weight.
For each such \(t\), define the integer-valued signed weight
\begin{equation}
    w_t:\mathbb F_2^{Q_{\mathrm P}}\longrightarrow\mathbb Z,
    \qquad w_t(v):=\sum_{q\in Q_{\mathrm P}}(1-2t_q)v_q,
    \label{eq:transversal-signed-weight}
\end{equation}
where the entries in this sum are represented by integers zero
or one.
The self-duality and equal-representative conditions suffice for
the phase-pattern equations to have a solution.

\begin{lemma}[Existence of a transversal phase pattern;
    {\cite[Lemma~3 and proof of Theorem~1]{TTF25}}]
\label{lem:transversal-phase-pattern}
Under Eq.~\eqref{eq:transversal-hadamard-conditions}, the system
\eqref{eq:transversal-phase-pattern} has a solution.  It can be
found by Gaussian elimination, using a basis of \(R\) for its
first set of equations.  Every solution satisfies
\begin{equation}
    w_t(a)\equiv0\pmod4
       \quad(a\in R),\qquad
    w_t(x_j)\equiv1\pmod4
       \quad(1\le j\le k).
    \label{eq:transversal-phase-conditions}
\end{equation}
\end{lemma}

\begin{proof}
The map \(a\mapsto\operatorname{wt}(a)/2\pmod2\) is linear
on \(R\).  Indeed, for \(a,b\in R\),
\[
    \frac{\operatorname{wt}(a+b)}2
      =\frac{\operatorname{wt}(a)}2
       +\frac{\operatorname{wt}(b)}2
       -|\operatorname{supp}(a)\cap\operatorname{supp}(b)|,
\]
and the last term is even because \(a^{\T}b=0\).
Choose a basis of \(R\).  Together with \(x_1,\ldots,x_k\),
its vectors are linearly independent because the \(k\) specified
logical cosets are part of a basis of \(R^\perp/R\).
The binary matrix having these vectors as rows therefore has
full row rank.  The equations for this basis and the \(x_j\)
have a solution \(t\) for the prescribed right-hand sides,
and linearity extends the first set of equations to all of \(R\).
Finally,
\[
    w_t(v)=\operatorname{wt}(v)-2\sum_q t_qv_q
\]
converts these binary equations into the congruences in
Eq.~\eqref{eq:transversal-phase-conditions}.
\end{proof}

Fix the solution \(t\) as part of the circuit specification, independently
of the logical input and circuit faults.

\subsubsection[Transversal circuits]{Transversal circuits}
We use \(H\) for the single-qubit Hadamard and
\(S=\operatorname{diag}(1,i)\) for the single-qubit phase gate.
The following five circuits have one layer and no ancillas,
measurements, or classical corrections.
For the Pauli, same-code Hadamard, and phase gadgets, set
\(W_{\mathrm{in}}=W_{\mathrm{out}}=W\).
\begin{enumerate}
    \item \emph{Pauli gadget.}
    For any logical Pauli operator \(P_{\allowbreak{}\mathrm L}=P(a,b)\), with
    \(a,b\in\mathbb F_2^k\) and the phase convention of
    Eq.~\eqref{eq:qldpc-pauli-binary-representation}, choose
    \allowbreak{}\[
        U_P^{\mathrm P}:=P(x(a,0),z(b,0)).
    \]
    Apply its single-qubit Pauli factors in parallel.
    Every physical qubit has a gate location, with the single-qubit identity gate at every location whose
    Pauli factor is the identity.
    This realizes every logical Pauli operator on a general CSS code.
    Taking \(a=b=0\) gives the identity gadget.

    \item \emph{CNOT gadget.}
    Let \(Q_1,Q_2\) be disjoint copies of \(Q_{\mathrm P}\) with
    fixed bijections \(\eta_b:Q_{\mathrm P}\to Q_b\), \(b=1,2\).
    The code types on these supports are copies of the same
    \(\operatorname{ctype}_{\mathcal C}(c)\), including its
    encoding, decoder, and syndrome labeling.
    Apply
    \allowbreak{}\[
        U_{\mathrm{CNOT}}^{\mathrm P}
          :=\prod_{q\in Q_{\mathrm P}}
             \operatorname{CNOT}_{\eta_1(q)\to\eta_2(q)}.
    \]
    The copied logical supports are the disjoint sets
    \(Q_{\allowbreak{}\mathrm L,1}=\{(1,j):1\le j\le k\}\) and
    \(Q_{\allowbreak{}\mathrm L,2}=\{(2,j):1\le j\le k\}\), with the corresponding
    copies of the encoding and decoder.
    The gauge supports are copied in the same way as
    \(Q_{\mathrm G,1}\) and \(Q_{\mathrm G,2}\).
    Let \(W_b\) be the copy of \(W\) acting from
    \(\mathcal H_{Q_{\mathrm L,b}\sqcup Q_{\mathrm G,b}}\) to
    \(\mathcal H_{Q_b}\). The input and output code types are products
    of the copied code types on \(Q_1\sqcup Q_2\). Thus the boundary
    isometries in Lemma~\ref{lem:transversal-ideal-actions} are
    \(W_{\mathrm{in}}=W_{\mathrm{out}}=W_1\otimes W_2\), with the
    logical and gauge factors in their canonical order.

    The logical operation is
    \allowbreak{}\(U_{\mathrm{CNOT}}^{\mathrm L}:=\prod_{j=1}^k
       \operatorname{CNOT}_{(1,j)\to(2,j)}\).
    This construction applies to every CSS code.

    \item \emph{Hadamard gadget.}
    Under Eq.~\eqref{eq:transversal-hadamard-conditions}, apply
    \allowbreak{}\(U_H^{\mathrm P}:=\bigotimes_{q\in Q_{\mathrm P}}H_q\).
    The input and output use the same code and encoding, and the
    logical operation is \allowbreak{}\(U_H^{\mathrm L}:=H^{\otimes k}\).

    \item \emph{Phase gadget.}
    Under Eq.~\eqref{eq:transversal-hadamard-conditions}, fix a
    solution \(t\) of Eq.~\eqref{eq:transversal-phase-pattern}
    and apply
    \allowbreak{}\[
        U_S^{\mathrm P}:=\bigotimes_{q\in Q_{\mathrm P}}S_q^{\,1-2t_q}.
    \]
    Thus the gate at \(q\) is \(S_q\) when \(t_q=0\) and
    \(S_q^\dagger\) when \(t_q=1\).
    The input and output use the same code and encoding, and the
    logical operation is \allowbreak{}\(U_S^{\mathrm L}:=S^{\otimes k}\).

    \item \emph{Code-dual Hadamard gadget.}
    For a general CSS code, apply the same physical layer \allowbreak{}\(U_H^{\mathrm P}\),
    with input isometry \(W_{\mathrm{in}}=W\) for \(\mathcal C\)
    and output isometry \(W_{\mathrm{out}}=W^\vee\) for \(\mathcal C^\vee\).
    Its logical operation is \allowbreak{}\(U_H^{\mathrm L}\).
\end{enumerate}

\begin{lemma}[Ideal logical actions;
    Hadamard and phase actions: {\cite[Section~3 and Theorem~1]{TTF25}}]
\label{lem:transversal-ideal-actions}
For a unitary \(U\), write \(\operatorname{Ad}_U(M):=UMU^\dagger\).
Under the stated assumptions for each circuit, there is a gauge
unitary \(U_{\mathrm G}\) such that
\begin{equation}
    \operatorname{Ad}_{U_{\mathrm P}}\circ\operatorname{enc}_{\mathrm{in}}
       =\operatorname{enc}_{\mathrm{out}}
           \circ\operatorname{Ad}_{U_{\mathrm L}\otimes U_{\mathrm G}} .
    \label{eq:transversal-ideal-intertwining}
\end{equation}
Both sides map \(\mathcal L(\mathcal H_{Q_{\mathrm{LG},\mathrm{in}}})\) to
\(\mathcal L(\mathcal H_{Q_{\mathrm P,\mathrm{out}}})\).
For \(\theta\in\{\mathrm{in},\mathrm{out}\}\), the encoding is
\(\operatorname{enc}_\theta(Z)=W_\theta ZW_\theta^\dagger\), where
\(W_\theta:\mathcal H_{Q_{\mathrm{LG},\theta}}
\to\mathcal H_{Q_{\mathrm P,\theta}}\) is the boundary isometry.
The circuit descriptions above specify \(W_{\mathrm{in}}\) and
\(W_{\mathrm{out}}\) for each circuit.
\end{lemma}

\begin{proof}
For a Pauli layer, the encoded generator relations give
\(U_P^{\mathrm P}W=\zeta W(P_{\mathrm L}\otimes\mathbb I_{Q_{\mathrm G}})\)
for a Pauli phase \(\zeta\). The phase cancels in the conjugation map.

For CNOT, identify each copied block with its reference coordinates.
On the summands of \(W|u\rangle\otimes W|v\rangle\), the physical
layer maps \(|a+x(u)\rangle|b+x(v)\rangle\) to
\(|a+x(u)\rangle|a+b+x(u+v)\rangle\).
The map \((a,b)\mapsto(a,a+b)\) is a bijection of \(R_X\times R_X\).
Summing yields \((W\otimes W)|u,u+v\rangle\), which applies CNOT
on each corresponding pair of logical or gauge qubits.

For the code-dual Hadamard, use the check ranks \(r_X,r_Z\)
from Eq.~\eqref{eq:qldpc-check-ranks}. The physical layer gives
\begin{align}
    U_H^{\mathrm P}W|u\rangle
       &=2^{-(n-r_X)/2}
          \sum_{y\in\ker H_X}(-1)^{x(u)^{\T}y}|y\rangle\nonumber\\
       &=2^{-(k+g)/2}\sum_{v\in\mathbb F_2^{k+g}}
                      (-1)^{u^{\T}v}W^\vee|v\rangle
         =W^\vee H^{\otimes(k+g)}|u\rangle .
    \label{eq:transversal-hadamard-fourier}
\end{align}
The sum over \(R_X\) vanishes outside \(\ker H_X\).
For \(y\in\ker H_X\), write \(y=b+z(v)\) uniquely with \(b\in R_Z\);
then \(x(u)^{\T}y=u^{\T}v\). The normalization uses
\(n=r_X+r_Z+k+g\).

Under Eq.~\eqref{eq:transversal-hadamard-conditions},
\(U_H^{\mathrm P}\) preserves \(\mathcal C\) and swaps the two
specified Pauli generators of every logical qubit.
The product \((H^{\otimes k}\otimes\mathbb I_{Q_{\mathrm G}})
W^\dagger U_H^{\mathrm P}W\) therefore commutes with every logical
\(X_j\) and \(Z_j\). These operators generate the full logical
operator algebra, so the product has the form
\(\mathbb I_{Q_{\mathrm L}}\otimes U_{\mathrm G}\).

For the phase layer, the signed weight obeys
\(w_t(f+g)\equiv w_t(f)+w_t(g)\pmod4\) when \(f^{\T}g=0\),
since
\[
    w_t(f+g)=w_t(f)+w_t(g)-2\sum_q(1-2t_q)f_qg_q.
\]
Every \(a\in R\) is orthogonal to all representatives \(x_j\).
Each logical \(x_i=z_i\) is orthogonal to the other logical
representatives and to all gauge \(X\) representatives. Thus
\[
    w_t(a+x(u_{\mathrm L},u_{\mathrm G}))
      \equiv\operatorname{wt}(u_{\mathrm L})
            +w_t(x(0,u_{\mathrm G}))\pmod4
\]
by Eq.~\eqref{eq:transversal-phase-conditions}.
Since \(U_S^{\mathrm P}|v\rangle=i^{w_t(v)}|v\rangle\), the
logical factor is \(S^{\otimes k}\), and the gauge factor has
diagonal entries \(i^{w_t(x(0,u_{\mathrm G}))}\).
\end{proof}

\subsubsection[Code interfaces and bad fault supports]{Code interfaces and bad fault supports}
For a single-block circuit choose
\(0<c_{\mathrm{in}}<c_{\mathrm{out}}<1/2\), and set
\(\gamma:=c_{\mathrm{out}}-c_{\mathrm{in}}\).
For the CNOT circuit choose
\(0<2c_{\mathrm{in}}<c_{\mathrm{out}}<1/2\), and set
\(\gamma:=c_{\mathrm{out}}-2c_{\mathrm{in}}\).
Thus in every case \(0<\gamma<1/2\).

Each CNOT output must accommodate the propagated supports from both
input blocks, as well as faults at the CNOT locations.

For the Pauli, same-code Hadamard, and phase circuits, the interfaces
are
\[
    \operatorname{ctype}_{\mathrm{in}}
       :=\operatorname{ctype}_{\mathcal C}(c_{\mathrm{in}}),
    \qquad
    \operatorname{ctype}_{\mathrm{out}}
       :=\operatorname{ctype}_{\mathcal C}(c_{\mathrm{out}}).
\]
For CNOT they are the corresponding product code types on
\(Q_1\sqcup Q_2\).  More explicitly, for each parameter \(c\)
the product has decoding unitary \(U_{D,1}\otimes U_{D,2}\),
with logical, gauge, and syndrome factors put in the canonical order, and
bad-support family
\begin{equation}
    \mathcal B^{(2)}(c)
       :=\{\eta_1(B):B\in\mathcal B(c)\}
         \cup\{\eta_2(B):B\in\mathcal B(c)\}
         \subseteq2^{Q_1\sqcup Q_2}.
    \label{eq:transversal-product-bad-family}
\end{equation}
Its logical label set is \(Q_{\allowbreak{}\mathrm L,1}\sqcup Q_{\allowbreak{}\mathrm L,2}\), and its
logical, gauge, and syndrome Hilbert spaces are the tensor products of
the two copied spaces.  Hence for these four circuits only the density
parameter changes between the input and output code types.
For the code-dual Hadamard circuit the interfaces are instead
\[
    \operatorname{ctype}_{\mathrm{in}}
       :=\operatorname{ctype}_{\mathcal C}(c_{\mathrm{in}}),
    \qquad
    \operatorname{ctype}_{\mathrm{out}}
       :=\operatorname{ctype}_{\mathcal C^\vee}(c_{\mathrm{out}}).
\]
All these interfaces are valid code types by
Propositions~\ref{prop:qldpc-code-type-validity}
and~\ref{prop:validity-of-product-code-types}.

\begin{definition}[Transversal gate gadget data]
\label{def:transversal-gate-gadgets}
Choose one of the five circuits above, with its stated code,
encoding, and density assumptions.  Denote its physical and
logical unitaries by \allowbreak{}\(U_{\mathrm P}\) and \allowbreak{}\(U_{\mathrm L}\), respectively.
Let \allowbreak{}\(\mathfrak C_{\mathrm{tr}}\) be its dynamic circuit with root \(r\),
one leaf \(\mu\), time labels \(T(r)=0\), \(T(\mu)=1\),
and one edge.
Its root circuit has locations
\(L_r=\{\ell_q:q\in Q_{\mathrm P}\}\), all at time one,
with the gates and supports specified above.
The edge is labeled by the outcome tuple \((*)_{\ell\in L_r}\).
Thus a location has support \(\{q\}\) for a single-block
circuit and \(\{\eta_1(q),\eta_2(q)\}\) for CNOT.
Its qubit support is
\allowbreak{}\[
    Q_{\mathfrak C_{\mathrm{tr}}}=Q_{\mathrm P,\mathrm{in}}=Q_{\mathrm P,\mathrm{out}}
       =\begin{cases}
          Q_{\mathrm P},&\text{for a single-block circuit},\\
          Q_1\sqcup Q_2,&\text{for CNOT}.
        \end{cases}
\]
In particular \(\allowbreak{}Q_{\allowbreak{}\mathrm{A},\mathrm{in}}=\allowbreak{}Q_{\allowbreak{}\mathrm{A},\mathrm{out}}=\varnothing\).
The branch-location set and its coordinate bijection are
\allowbreak{}\[
    \operatorname{BL}_{\mathrm{tr}}:=\{(r,\ell_q):q\in Q_{\mathrm P}\},
    \qquad
    \lambda_{\mathrm{tr}}:Q_{\mathrm P}\longrightarrow\operatorname{BL}_{\mathrm{tr}},
    \quad \lambda_{\mathrm{tr}}(q):=(r,\ell_q).
\]
For a subset \(B\) of the reference support, \allowbreak{}\(\lambda_{\mathrm{tr}}(B)\)
denotes its image under this bijection.  Define
\allowbreak{}\begin{equation}
    \mathcal B_{\mathrm{tr}}
       :=\{\lambda_{\mathrm{tr}}(B):B\in\mathcal B(\gamma)\}
       \subseteq2^{\operatorname{BL}_{\mathrm{tr}}}.
    \label{eq:transversal-circuit-bad-family}
\end{equation}
The gadget data are
\allowbreak{}\begin{equation}
    \left(\mathfrak C_{\mathrm{tr}},
       \operatorname{ctype}_{\mathrm{in}},
       \operatorname{ctype}_{\mathrm{out}},\mathcal B_{\mathrm{tr}}\right).
    \label{eq:transversal-gadget-tuple}
\end{equation}
The logical input and output supports coincide: they are \(Q_{\allowbreak{}\mathrm L}\)
for a single block and \(Q_{\allowbreak{}\mathrm L,1}\sqcup Q_{\allowbreak{}\mathrm L,2}\) for CNOT.
Outside the tuple, specify the intended generalized gate with
outcome set \(\{*\}\), outcome map \(\omega(\mu)=*\), and map
\allowbreak{}\(\mathcal M_{\mathtt M,*}=\operatorname{Ad}_{{U_{\mathrm L}}}\) from
\(\mathcal L(\mathcal H_{\allowbreak{}Q_{\mathrm L,\mathrm{in}}})\) to
\(\mathcal L(\mathcal H_{\allowbreak{}Q_{\mathrm L,\mathrm{out}}})\).
\end{definition}

Each circuit satisfies leaf-depth regulation with depth one and
has \(n\) physical gate locations. All \(n\) locations of the CNOT
circuit are two-qubit gates.

\begin{proposition}[Branch-location equivalences for transversal gate gadgets]
\label{prop:transversal-gate-branch-location-equivalences}
Every gadget of Definition~\ref{def:transversal-gate-gadgets}
admits branch-location equivalences for \allowbreak{}\(\mathcal B_{\mathrm{tr}}\) in
Eq.~\eqref{eq:transversal-circuit-bad-family}, in the sense of
Definition~\ref{def:setup-branch-location-equivalences}.
\end{proposition}
\begin{proof}
The circuit has a unique leaf \(\mu\) and a single complete path
containing \allowbreak{}\(\operatorname{BL}_{\mathrm{tr}}\). Thus \allowbreak{}\(\mathcal B_{\mathrm{tr}}\) is
canonical with its sole path-supported family equal to itself.
Choose \(\mu^\circ=\mu\) as the reference leaf and
\allowbreak{}\(\varphi_\mu=\operatorname{id}_{\operatorname{BL}_{\mathrm{tr}}}\).
The reference map and the only transition map are identities, and
the family is preserved. These are all the conditions of
Definition~\ref{def:setup-branch-location-equivalences}.
\end{proof}

\begin{proposition}[Validity of transversal gate gadgets]
\label{prop:transversal-gadget-validity}
For every choice satisfying
Definition~\ref{def:transversal-gate-gadgets}, the tuple in
Eq.~\eqref{eq:transversal-gadget-tuple} is a fault-tolerant gadget in the sense of
Definition~\ref{def:fault-tolerant-gate-gadget}, with the stated
logical operation and code interfaces.
\end{proposition}

The proof combines the ideal logical actions of
Lemma~\ref{lem:transversal-ideal-actions} with the density-avoidance
criterion in Eq.~\eqref{eq:qldpc-density-avoidance} to control
propagated input errors and gate faults in a single transversal layer.
The support-propagation step adapts the argument of
Ref.~\cite[proof of Corollary~6.27]{HNP25}.

\begin{proof}

\emph{Support avoidance at the output.} Fix \(F\in\operatorname{Avoid}_{\operatorname{BL}_{\mathrm{tr}}}
(\mathcal B_{\mathrm{tr}})\) and write \allowbreak{}\(f:=\lambda_{\mathrm{tr}}^{-1}(F)\subseteq Q_{\mathrm P}\).
By Eq.~\eqref{eq:transversal-circuit-bad-family},
\(f\in\operatorname{Avoid}_{Q_{\mathrm P}}
     (\mathcal B(\gamma))\).
For a single block, let \(A\subseteq Q_{\mathrm P}\) avoid
\(\mathcal B(c_{\mathrm{in}})\) and set \(E:=A\cup f\).
For every connected set \(C\) in either Pauli-sector graph with
\(|C|\ge d\), Eq.~\eqref{eq:qldpc-density-avoidance} gives
\begin{equation}
    |E\cap C|
       \le|A\cap C|+|f\cap C|
       <(c_{\mathrm{in}}+\gamma)|C|
       =c_{\mathrm{out}}|C|.
    \label{eq:transversal-single-block-budget}
\end{equation}
Thus \(E\) avoids the output bad family, including for the
code-dual gadget by Eq.~\eqref{eq:transversal-dual-bad-family}.

For CNOT, let \(A\subseteq Q_1\sqcup Q_2\) avoid
\(\mathcal B^{(2)}(c_{\mathrm{in}})\), and pull its two parts
back to the reference coordinates:
\[
    A_b:=\eta_b^{-1}(A\cap Q_b),\quad b=1,2,\qquad
    E_0:=A_1\cup A_2\cup f,\qquad
    E:=\eta_1(E_0)\cup\eta_2(E_0).
\]
Both \(A_b\) avoid \(\mathcal B(c_{\mathrm{in}})\).

For every \(C\in\operatorname{Conn}(G_X)\cup\operatorname{Conn}(G_Z)\) with \(|C|\ge d\),
\begin{equation}
    |E_0\cap C|
       \le|A_1\cap C|+|A_2\cap C|+|f\cap C|
       <(2c_{\mathrm{in}}+\gamma)|C|
       =c_{\mathrm{out}}|C|.
    \label{eq:transversal-two-block-budget}
\end{equation}
Consequently \(E\) avoids the product output bad family.

\emph{Arbitrary linear deviations and Pauli-fault histories.} An input allowed by
Definition~\ref{def:fault-tolerant-gate-gadget} can be written
\[
    \sigma^{\mathrm{in}}
       =\mathcal N_A(\operatorname{enc}_{\mathrm{in}}(\Phi_{\allowbreak{}\mathrm L}\otimes\Psi_{\mathrm G}^{\mathrm{in}})),
\]
where
\(\mathcal N_A\) is a linear map on
\allowbreak{}\(\mathcal L(\mathcal H_{Q_{\mathfrak C_{\mathrm{tr}}}})\) supported on
one input avoiding set \(A\).
The auxiliary physical register is empty, so the gauge and
auxiliary factor \(\Psi_{\mathrm{GA}}^{\mathrm{in}}\) in the gadget definition
is simply \(\Psi_{\mathrm G}^{\mathrm{in}}\). For CNOT, this factor acts
on both copied gauge registers and may be correlated across the two blocks.
No positivity, trace-preservation, or factorization between blocks
is assumed for this map.

Fix a pair of \(F\)-supported Pauli-fault
histories \(\bar{\mathcal S},\bar{\mathcal T}\).
Since the circuit has one layer, its Pauli-fault path map is
\allowbreak{}\(\mathcal S\circ\operatorname{Ad}_{{U_{\mathrm P}}}\circ\mathcal T\),
where \(\mathcal S\) and \(\mathcal T\) are Pauli
superoperators supported on the union of the faulty gate supports.
Define the linear output deviation
\allowbreak{}\begin{equation}
    \mathcal N_{\mathrm{out}}
       :=\mathcal S\circ\operatorname{Ad}_{{U_{\mathrm P}}}
          \circ\mathcal T\circ\mathcal N_A
          \circ\operatorname{Ad}_{U_{\mathrm P}^\dagger}.
    \label{eq:transversal-output-deviation}
\end{equation}

Expand a linear map supported on a set of qubits in maps \(M\mapsto P_1MP_2\), with Pauli operators \(P_1,P_2\) on that set.
Conjugating by a single-block layer acts on the Pauli factors within
their original single-qubit supports. For CNOT, conjugation acts
within each disjoint pair, so an intersected pair can contribute
both qubits to the propagated support. The set \(E\) includes the
propagated input support and the supports of the pre- and post-gate
faults. Thus \(\mathcal N_{\mathrm{out}}\) is supported on \(E\)
in both cases.

By Lemma~\ref{lem:transversal-ideal-actions}, the physical path gives
\begin{equation}
    (\mathcal S\circ\operatorname{Ad}_{U_{\mathrm P}}\circ\mathcal T)
    (\sigma^{\mathrm{in}})
    =\mathcal N_{\mathrm{out}}\!\left[\operatorname{enc}_{\mathrm{out}}\bigl(
        \operatorname{Ad}_{U_{\mathrm L}}(\Phi_{\mathrm L})
        \otimes\operatorname{Ad}_{U_{\mathrm G}}(\Psi_{\mathrm G}^{\mathrm{in}})
     \bigr)\right].
    \label{eq:transversal-validity-factorization}
\end{equation}
Since \(E\) is output avoiding, this is the required deviation
relation
in Eq.~\eqref{eq:fault-tolerant-gate-gadget-simulation} with
\(\Psi_{\mathrm{GA}}^{\mathrm{out}}=
\operatorname{Ad}_{U_{\mathrm G}}(\Psi_{\mathrm G}^{\mathrm{in}})\).
\end{proof}

\subsubsection[Logical error probability bounds]{Logical error probability bounds}
Let \(w_{\mathrm{row}},w_{\mathrm{col}}\ge1\) bound the row
and column weights of both check matrices, and set
\begin{equation}
    \delta_{\mathrm{tr}}
       :=\max\{1,w_{\mathrm{col}}(w_{\mathrm{row}}-1)\},
    \quad
    r_{\mathrm{tr}}(p):=2e\delta_{\mathrm{tr}}p^\gamma,
    \quad
    p_{\mathrm{tr}}:=(4e\delta_{\mathrm{tr}})^{-1/\gamma}.
    \label{eq:transversal-noise-threshold}
\end{equation}
The graphs \(G_X\) and \(G_Z\) have maximum degree at most
\(\delta_{\mathrm{tr}}\). For \(0\le p\le p_{\mathrm{tr}}\),
the geometric-series ratio \(r_{\mathrm{tr}}(p)\) is at most \(1/2\).

\begin{proposition}[Conditional probability of a bad transversal gate gadget]
\label{prop:transversal-logical-error-probability}
Use the noise and conditioning assumptions of
Theorem~\ref{thm:lep-conditional-probability-of-bad-gadget}, with
parameter \(p\).  For any gadget of
Definition~\ref{def:transversal-gate-gadgets} and
\(0<p\le p_{\mathrm{tr}}\),
\allowbreak{}\begin{align}
    \sum_{B\in\mathcal B_{\mathrm{tr}}}p^{|B|}
       &\le\epsilon_{\mathrm{tr}}(p)
          :=2n\frac{r_{\mathrm{tr}}(p)^d}
                         {1-r_{\mathrm{tr}}(p)}
          \label{eq:transversal-error-enumerator}\\
       &\le4n\left[\frac12
                    \left(\frac{p}{p_{\mathrm{tr}}}\right)^\gamma
              \right]^d.
          \label{eq:transversal-distance-error-bound}
\end{align}
For an execution location \((u,\ell)\) assigned this gadget,
conditioned on any positive-probability preceding history
\(\mathsf{Hist}(a,f_a)\) allowed by that theorem, the probability
that \((u,\ell)\) is bad on \(p_\mu\) is at most
\(\min\{1,\epsilon_{\mathrm{tr}}(p)\}\).
On a valid input, this also bounds the probability of failure of
the stated logical-action and output-code-type guarantees.
For \(p=0\) the gadget is good with probability one and the
same conclusion holds with \(\epsilon_{\mathrm{tr}}(0)=0\).
\end{proposition}

\begin{proof}

The bijection \(\lambda_{\mathrm{tr}}\) preserves the size of
each support in \(\mathcal B(\gamma)\). By
Lemma~\ref{lem:qldpc-cluster-counting}, the two code adjacency
graphs together have at most \(2n(e\delta_{\mathrm{tr}})^{m-1}\)
connected \(m\)-vertex sets. Each set contains at most \(2^m\)
candidate supports of size \(\lceil\gamma m\rceil\), each contributing
\(p^{\lceil\gamma m\rceil}\le p^{\gamma m}\) to the sum. Hence
\[
 \sum_{B\in\mathcal B_{\mathrm{tr}}}p^{|B|}
    \le 2n\sum_{m=d}^\infty r_{\mathrm{tr}}(p)^m
    =\epsilon_{\mathrm{tr}}(p).
\]

Since
\(r_{\mathrm{tr}}(p)=\tfrac12(p/p_{\mathrm{tr}})^\gamma\le\tfrac12\),
the denominator is at least \(1/2\), which gives the second bound.
The branch-location equivalences yield the conditional execution
bound, and gadget validity gives the logical and output-code
guarantees on allowed inputs. \end{proof}

If \(\log n=o(d)\), the prefactor \(n\) can be absorbed into the
exponential bound. The corollary extends this argument to sums of
bounds.

\begin{corollary}[Positive thresholds and distance suppression]
\label{cor:primitive-positive-threshold}
Consider a family of gadgets with code distance \(d\) tending to
infinity. Let \(\epsilon(p,d)\ge0\) bound their conditional
bad-gadget probabilities uniformly over the histories covered by
Theorem~\ref{thm:lep-conditional-probability-of-bad-gadget}.
Fix a positive integer \(m\). For each \(a\in[m]\), take
positive functions \(V_a(d)\) and \(h_a(d)\) of distance
and constants \(C_a,\eta_a>0\) independent of \(d\) and \(p\).
Assume \(h_a(d)\ge\kappa d\) for a fixed \(\kappa>0\).
Suppose that, for all \(d\) in the family and all positive \(p\)
up to a common upper bound on \(p\) independent of \(d\), the denominators
are positive and
\begin{equation}
 \epsilon(p,d)\le\sum_{a=1}^{m}
    V_a(d)\frac{(C_a p^{\eta_a})^{h_a(d)}}{1-C_a p^{\eta_a}}.
 \label{eq:primitive-threshold-hypothesis}
\end{equation}
If \(\log(2\sum_a V_a(d))=o(d)\) as \(d\to\infty\) along the family,
there exist
\(0<p_{\mathrm{th}}<1\), \(\gamma_{\mathrm{th}}>0\), and a positive
integer \(d_0\),
independent of \(d\) and \(p\), such that
\begin{equation}
\epsilon(p,d)\le p^{\gamma_{\mathrm{th}}d}
\qquad(0<p\le p_{\mathrm{th}},\ d\ge d_0).
\label{eq:primitive-exponential-bound}
\end{equation}
The upper bound \(p_{\mathrm{th}}\) lies in the interval on
which Eq.~\eqref{eq:primitive-threshold-hypothesis} holds.
The constants \(p_{\mathrm{th}}\) and \(\gamma_{\mathrm{th}}\)
can be chosen from \(C_a,\eta_a,\kappa\) and that interval.
The distance \(d_0\) may also depend on the growth of \(V_a(d)\).
\end{corollary}
\begin{proof}
Let \(\eta_{\min}=\min_a\eta_a>0\). Choose a positive
\(p_{\mathrm{th}}<1\) so small that
\(C_a p^{\eta_a}\le p^{\eta_a/2}\le1/2\) for every \(a\)
and \(p\le p_{\mathrm{th}}\). Equation~\eqref{eq:primitive-threshold-hypothesis}
is then at most
\(2\sum_aV_a(d)\,p^{\kappa\eta_{\min}d/2}\).
The assumed growth condition on \(V_a(d)\) gives a \(d_0\) such that
\(2\sum_aV_a(d)\le p_{\mathrm{th}}^{-\kappa\eta_{\min}d/4}
\le p^{-\kappa\eta_{\min}d/4}\) for \(d\ge d_0\).
Take \(\gamma_{\mathrm{th}}=\kappa\eta_{\min}/4\).
\end{proof}

\allowbreak{}For bounded check weights and fixed positive density allowance
\(\gamma\), the explicit threshold \(p_{\mathrm{tr}}>0\) is
independent of \(n,d\). If \(\log n=o(d)\),
Corollary~\ref{cor:primitive-positive-threshold} gives constants
\(0<p_{\mathrm{th,tr}}\le p_{\mathrm{tr}}\) and
\(\gamma_{\mathrm{tr}}>0\) for which
\(\epsilon_{\mathrm{tr}}(p)\le p^{\gamma_{\mathrm{tr}}d}\)
for all sufficiently large \(d\), uniformly for
\(0<p\le p_{\mathrm{th,tr}}\). This applies to each of the five
transversal gates under its stated code and density assumptions,
including the two-block CNOT allowance.

\subsection{Transversal state-preparation gadgets}
\label{subsec:transversal-state-preparation}

A transversal state-preparation gadget prepares all logical qubits
in \(|0\rangle\) or \(|+\rangle\) from any physical input. We use the
repeated-extraction circuit of
Subsection~\ref{subsec:repeated-syndrome-extraction} with selected
input-boundary checks. This construction uses the CSS initialization
of Ref.~\cite[Lemma~6.30]{HNP25}.

\subsubsection[Code types and circuit]{Code types and circuit}
Fix an \([[n,k,d]]\) CSS qLDPC code \(\mathcal C\), \(k\ge1\),
with independent rows in each check matrix \(H_X,H_Z\)
and with specified logical generator matrices \(L_X,L_Z\). Fix the
physical, logical, and gauge qubit sets \(Q_{\mathrm P},Q_{\mathrm L},Q_{\mathrm G}\), the
encoding \(W\), the minimum-weight CSS decoder \(D\), the ordered
syndrome support \(Q_{\mathrm S}\), and the labeling \(\iota\).
These choices determine \(U_D\) in Eq.~\eqref{eq:qldpc-code-type-tuple}.
Use the CSS basis convention of Eq.~\eqref{eq:transversal-css-encoding}.
For \(b\in\{Z,X\}\), the targets are
\[
 \rho_{\mathrm L,Z}=|0^k\rangle\langle0^k|,\qquad
 \rho_{\mathrm L,X}=|+^k\rangle\langle+^k|.
\]
For \(0<c_{\mathrm{out}}<1/2\), take
\begin{equation}
 \begin{aligned}
 \operatorname{ctype}_{\mathrm{in}}
   &=\operatorname{ctype}_\varnothing
     :=(\varnothing,\varnothing,\varnothing,\varnothing,
                          \operatorname{id}_{\mathbb C},\varnothing),\\
 \operatorname{ctype}_{\mathrm{out}}
   &=(Q_{\mathrm P},Q_{\mathrm L},Q_{\mathrm G},Q_{\mathrm S},U_D,
                                      \mathcal B(c_{\mathrm{out}})).
 \end{aligned}
 \label{eq:prep-interface-code-types}
\end{equation}
The density parameter \(c_{\mathrm{out}}\) specifies the bad-support
family at the output boundary.

Use \(\mathcal C\) as the working code and set
\(Q_{\mathrm P,\mathrm{in}}=Q_{\mathrm L,\mathrm{in}}=Q_{\mathrm G,\mathrm{in}}=\varnothing\)
and \(Q_{\mathrm P,\mathrm{out}}=Q_{\mathrm P}\). Reset every data qubit
to \(|0\rangle\) for \(b=Z\), or to \(|+\rangle\) for \(b=X\).
For \(b=Z\), use the input-boundary selectors
\[
 \mathsf S_{Z,\mathrm{in}}=I,\qquad
 \mathsf S_{X,\mathrm{in}}=0,
\]
where \(0\) is the selector with no rows.
 Take \(\mathsf S_{X,\mathrm{out}}\) and
\(\mathsf S_{Z,\mathrm{out}}\) to have zero rows.
For each selected boundary check matrix, use the minimum-weight
decoder from Definition~\ref{def:minimum-weight-decoder}.
There is no data-qubit readout. Perform \(d_T\ge1\)
syndrome-extraction rounds as in
Subsubsection~\ref{subsubsec:extraction-gadget-circuits},
then apply the feedback in Eq.~\eqref{eq:extraction-three-part-feedback}.
With these input selectors,
Eq.~\eqref{eq:extraction-normalised-record-conditions} gives
\(\widetilde s_{X,\mathrm{con}}=0\) for the corrected common syndrome
of the \(Z\) checks. The readout vector is \(x=0\).
On \(\mathsf{Rec}^{\operatorname{id}}\), set
\(\varphi_X(s_{\mathrm{con}},0)=0\) and
\(\varphi_Z(s_{\mathrm{con}},0)=D_{H_X}(s_{Z,\mathrm{con}})\).
Evaluating at the corrected record gives
\(C^{\mathrm{ig}}(s,x)=Z(D_{H_X}(\widetilde s_{Z,\mathrm{con}}))\).
For \(b=X\), interchange \(X\) and \(Z\) in the selectors and feedback.

The logical instrument has one outcome, with
\(\omega^{\operatorname{id}}(s_{\mathrm{con}},0)=*\) on
\(\mathsf{Rec}^{\operatorname{id}}\), hence \(\omega(\mu)=*\) on every
leaf, and map \(\mathcal M_{\mathrm{prep},b,*}(z)=z\rho_{\mathrm L,b}\)
for \(z\in\mathbb C\). Its Kraus operator
\(K_{\mathtt M,*}:\mathbb C\to\mathcal H_{Q_{\mathrm L}}\) sends \(1\)
to \(|0^k\rangle\) for \(b=Z\), or to \(|+^k\rangle\) for \(b=X\).

For \(b=Z\), the projectors in
Eq.~\eqref{eq:extraction-ideal-deformed-round-projector} have nonzero
action on \(|0^n\rangle\) only when the \(Z\)-check syndrome is zero.
A nonzero ideal record is constant across rounds, with common
\(X\)-check syndrome \(s_{Z,\mathrm{con}}\).
Let \(r_X=\operatorname{rank}H_X\).
Repeated projections on the same syndrome reduce to a single projector.
The ideal-gadget feedback \(Z(D_{H_X}(s_{Z,\mathrm{con}}))\) returns
the projected data-qubit state to the codespace \(\mathcal C\).
In the expansion of the \(X\)-check projector on \(|0^n\rangle\),
the feedback cancels the signs of the terms indexed by
\(\operatorname{im}H_X^{\mathsf T}\). Using the encoding convention
in Eq.~\eqref{eq:transversal-css-encoding} gives
\[
 Z(D_{H_X}(s_{Z,\mathrm{con}}))\Pi_{(s_{Z,\mathrm{con}},0)}|0^n\rangle
           =2^{-r_X/2}W|0^{k+g}\rangle .
\]
For \(b=X\), the same calculation in the \(X\) basis gives
\(W|+^{k+g}\rangle\) with coefficient \(2^{-r_Z/2}\), where \(r_Z=\operatorname{rank}H_Z\).
In each case \(W\) encodes the target logical ket and the gauge
ket \(|0^g\rangle\) or \(|+^g\rangle\), respectively.
For a constant syndrome record with the selected syndrome zero,
\(B_{\mu,\boldsymbol\alpha}\) is the tensor product of the prepared
gauge ket, the data reset bra, and the ordered product of the round
ancilla operators, multiplied by the coefficient in the projection
identity. For other records, set \(B_{\mu,\boldsymbol\alpha}=0\).
The path operator
in Eq.~\eqref{eq:extraction-ideal-path-stage-product} satisfies
\[
 K^{\operatorname{id}}_{\mu,\boldsymbol\alpha}
   (W_{\mathrm{in}}\otimes
        \mathbb I_{Q_{\mathrm A,\mathrm{in}}})
   =(W\otimes\mathbb I_{Q_{\mathrm A}})
          (K_{\mathtt M,*}\otimes B_{\mu,\boldsymbol\alpha}).
\]
 Here
 \(W_{\mathrm{in}}=\operatorname{id}_{\mathbb C}\),
\(W_{\mathrm{out}}=W\),
\(Q_{\mathrm A,\mathrm{in}}=Q_{\mathfrak C}\), and
\(Q_{\mathrm A,\mathrm{out}}=Q_{\mathrm A}\).
This gives Eq.~\eqref{eq:extraction-ideal-path-encoding-condition}.
The map \(\sum_\mu\mathcal P^{\operatorname{id}}_{p_\mu}\) is trace
preserving, so
\[
 \sum_{\mu,\boldsymbol\alpha}
  \bigl(K^{\operatorname{id}}_{\mu,\boldsymbol\alpha}\bigr)^\dagger
  K^{\operatorname{id}}_{\mu,\boldsymbol\alpha}
 =\mathbb I_{Q_{\mathfrak C}}.
\]
Since \(K_{\mathtt M,*}^\dagger K_{\mathtt M,*}=1\) and
\(W^\dagger W=\mathbb I_{Q_{\mathrm{LG}}}\), this gives
\[
 \sum_{\mu,\boldsymbol\alpha}
 B_{\mu,\boldsymbol\alpha}^\dagger B_{\mu,\boldsymbol\alpha}
 =\mathbb I_{Q_{\mathrm A,\mathrm{in}}},
\]
as required by Eq.~\eqref{eq:extraction-ideal-outcome-normalization}.

Denote the circuit by \(\mathfrak C_{\mathrm{prep},b}\).
Its physical support is
\(Q_{\mathrm P}\sqcup Q_{\mathrm A,X}\sqcup Q_{\mathrm A,Z}\).
The auxiliary input and output supports are
\(Q_{\mathrm P}\sqcup Q_{\mathrm A}\) and \(Q_{\mathrm A}\), respectively.
The initialization layer, \(d_T\) extraction rounds, and one
feedback layer give depth \(d_TD_{\mathrm{round}}+2\).

\subsubsection[Boundary allowances and validity]{Boundary allowances and validity}
Set
\begin{equation}
 \mathcal B_{\tau,\mathrm{in}}^\partial:=\varnothing,\qquad
 \mathcal B_{\tau,\mathrm{out}}^\partial
   :=\{B^{\mathrm{out}}:B\in\mathcal B(c_{\mathrm{out}}/4)\}.
 \label{eq:prep-boundary-allowance-families}
\end{equation}
Here \(B^{\mathrm{out}}\subseteq Q_{d_T}^{\mathrm{eff}}\) is the copy
of \(B\) defined in Subsubsection~\ref{subsubsec:extraction-boundary-witnesses}.
The output allowance gives density parameter \(c_{\mathrm{out}}\)
for the effective output error supports.

Take \(d^{\mathrm{bulk}}=\min\{d,d_T\}\) in
Eq.~\eqref{eq:extraction-bulk-effective-distance}.
Set \(\mathcal B_{\mathrm{prep},b,\mu}=\mathcal B_{\mathfrak C,\mu}\)
and \(\mathcal B_{\mathrm{prep},b}=\mathcal B_{\mathfrak C}\) using
Eq.~\eqref{eq:extraction-physical-bad-support-family} with
\(\mathfrak C=\mathfrak C_{\mathrm{prep},b}\) and the boundary allowance
families in Eq.~\eqref{eq:prep-boundary-allowance-families}.
The resulting tuple in Eq.~\eqref{eq:extraction-certified-gadget-tuple} is
\begin{equation}
 G_{\mathrm{prep},b}(d_T;c_{\mathrm{out}})
 :=\bigl(\mathfrak C_{\mathrm{prep},b},
          \operatorname{ctype}_{\mathrm{in}},
          \operatorname{ctype}_{\mathrm{out}},
          \mathcal B_{\mathrm{prep},b}\bigr).
 \label{eq:prep-gadget-tuple}
\end{equation}

Consider the collection of restricted path operators in
Definition~\ref{def:extraction-good-path-operator} under the
hypotheses of Definition~\ref{def:extraction-endpoint-witnesses},
including Eq.~\eqref{eq:extraction-boundary-allowance-implication}
for each side with a nonzero member. The effective output error
supports then each avoid \(\mathcal B(c_{\mathrm{out}}/4)\).
Their union
\[
 A_{\mathrm{out}}:=
 \bigcup_{\substack{j\in\{\mathrm l,\mathrm r\}\\
                        \text{with a nonzero member}}}
 \ \bigcup_{\tau\in\{X,Z\}}
 \operatorname{supp}\bigl(e_{\tau,d_T}^{\mathrm{eff}}(g_\tau^{(j)})\bigr)
 \in\operatorname{Avoid}_{Q_{\mathrm P}}(\mathcal B(c_{\mathrm{out}}))
\]
satisfies the displayed avoidance condition by
Eq.~\eqref{eq:primitive-density-union}, since the two operator sides
and two Pauli sectors contribute at most four supports.

For a nonzero restricted path operator on side \(j\), the Pauli
error before the syndrome projectors in
Eq.~\eqref{eq:extraction-effective-endpoint-path} has vectors
\[
 v_\tau:=e_{\tau,0}^{\mathrm{eff}}(g_\tau^{(j)}),
 \qquad \tau\in\{X,Z\}.
\]
Consider \(b=Z\). The error vector for the input-boundary feedback is
\[
 \widehat e_{X,0}=D_{H_Z}(H_Zv_X)=v_X,\qquad
 \widehat e_{Z,0}=0.
\]
The equality uses the same fixed minimum-weight decoder in
Eqs.~\eqref{eq:extraction-circuit-only-boundary-lifts}
and~\eqref{eq:extraction-output-two-stage-estimates}.
The initial \(Z\) error fixes \(|0^n\rangle\) up to a Pauli phase.
Commuting \(X(\widehat e_{X,0})\) through the effective final Pauli
operator and the syndrome projectors shifts the syndrome to
\(\widetilde s_{\mathrm{con}}\), as in
Eq.~\eqref{eq:extraction-boundary-updated-records}, and cancels the
initial effective \(X\) error.
Here
\(\Pi_{x^{\mathrm{bulk}}}^{\mathrm{data}}
=R_{\mathrm{read}}^{\mathrm{bulk},(j)}=\mathbb I_{Q_{\mathrm P}}\),
\(\widehat e_{\tau,d_T}=0\), and
\(C^{\mathrm{ig}}(s,x)=Z(D_{H_X}(\widetilde s_{Z,\mathrm{con}}))\).
Commuting the feedback past the effective final Pauli operator
changes only a scalar phase. With no data readout,
\(T^{(j)}\) can be moved past the feedback and the
effective final Pauli operator up to phase. On the output codespace it
acts only on the gauge qubits by
Eq.~\eqref{eq:extraction-flattened-bulk-residual}, so include it
in the gauge and auxiliary factor.
The ideal preparation identity above
then gives the factorization
\eqref{eq:extraction-paired-boundary-normal-form} with
\(b_j=\omega(\mu)=*\) and output error vectors
\(e_{\tau,d_T}^{\mathrm{eff}}(g_\tau^{(j)})\) for \(\tau\in\{X,Z\}\).
The associated output Pauli operator is
\[
 E_{\mathrm{out}}^{\mathrm{eq},(j)}:=P\bigl(e_{X,d_T}^{\mathrm{eff}}(g_X^{(j)}),
        e_{Z,d_T}^{\mathrm{eff}}(g_Z^{(j)})\bigr).
\]
For \(b=X\), the initial \(X\) error fixes \(|+^n\rangle\) and
\(\widehat e_{Z,0}=v_Z\) cancels the initial effective \(Z\) error.
The factor acting on the output data qubits is therefore proportional
to \(E_{\mathrm{out}}^{\mathrm{eq},(j)}
T^{(j)}
W|+^{k+g}\rangle\).
The bulk residual \(T^{(j)}\) acts on the prepared gauge ket.

For every nonzero member of the collection of restricted path operators,
the supports of both output error vectors lie in
\(A_{\mathrm{out}}\), which avoids \(\mathcal B(c_{\mathrm{out}})\).
The displayed output Pauli operator depends only on the circuit
error vector on side \(j\), so it is the same for all nonzero
members on that side.
Thus \(F_{\mathrm{out}}=A_{\mathrm{out}}\) serves as the common
support for the collection and verifies the boundary allowance
condition. Theorem~\ref{thm:extraction-gadget-validity} establishes
fault tolerance, and
Proposition~\ref{prop:extraction-location-branch-equivalences}
gives the branch-location equivalences.
Since \(Q_{\mathrm P,\mathrm{in}}=\varnothing\), the input code-type
condition holds for every physical input.

\subsubsection[Logical error probability bounds]{Logical error probability bounds}

Evaluate \(q_{\mathrm{eff}}\) from Eq.~\eqref{eq:extraction-effective-noise}
using the response bounds in
Eq.~\eqref{eq:extraction-general-response-bounds}. Let
\(w_{\mathrm{row}},w_{\mathrm{col}}\ge1\) bound the check row and
column weights of \(H_X,H_Z\). Set
\begin{equation*}
 \begin{aligned}
 \delta_{\mathrm{prep}}&:=(2w_{\mathrm{row}}+1)
                                   \max\{w_{\mathrm{col}},2\},\\
 N_{\mathrm{prep}}&:=\sum_\tau|I_\tau^{\mathrm{ext}}|
       =d_T(2n+|J_X|+|J_Z|)+6n,\\
 r_{\mathrm{ext}}&:=2e\delta_{\mathrm{prep}}q_{\mathrm{eff}}^{1/4},\qquad
 \eta_{\mathrm{out}}:=2e\delta_{\mathrm{prep}}
                           (2e q_{\mathrm{eff}}^{1/4})^{c_{\mathrm{out}}/4}.
 \end{aligned}
\end{equation*}
The parameter \(\delta_{\mathrm{prep}}\) bounds the maximum degrees of
\(G_{\mathrm{adj}}[H_X^{\mathrm{ext}}]\) and
\(G_{\mathrm{adj}}[H_Z^{\mathrm{ext}}]\), as well as those of
\(G_X=G_{\mathrm{adj}}[H_Z]\) and \(G_Z=G_{\mathrm{adj}}[H_X]\).
The number \(N_{\mathrm{prep}}\) counts the vertices of the two
extended spacetime graphs.

Theorem~\ref{thm:extraction-separated-error-bound} and
Corollary~\ref{cor:extraction-endpoint-probability-bound} give
\begin{equation}
 \begin{aligned}
 \epsilon_{\mathrm{prep}}(p)
 &:=N_{\mathrm{prep}}
       \frac{r_{\mathrm{ext}}^{d^{\mathrm{bulk}}}}{1-r_{\mathrm{ext}}}
    +\frac{4n}{e(1-r_{\mathrm{ext}})}
       \frac{\eta_{\mathrm{out}}^d}{1-\eta_{\mathrm{out}}}.
 \end{aligned}
 \label{eq:prep-logical-error-bound}
 \csname ltx@label\endcsname{eq:prep-framework-error-bound}
\end{equation}
When \(r_{\mathrm{ext}}\) and \(\eta_{\mathrm{out}}\) are less than one,
an executed occurrence is bad with probability at most
\(\min\{1,\epsilon_{\mathrm{prep}}(p)\}\) conditional on any
positive-probability preceding history allowed by
Subsection~\ref{subsec:logical-error-setup}.
The input-boundary contribution is zero because
\(\mathcal B_{\tau,\mathrm{in}}^\partial=\varnothing\).

To bound the probability for small values of the physical fault
parameter \(p\), define \(p_{\mathrm{prep}}\) so that
\(r_{\mathrm{ext}},\eta_{\mathrm{out}}\) are at most \(1/2\)
whenever \(0\le p\le p_{\mathrm{prep}}\). Set
\begin{equation}
 p_{\mathrm{prep}}
 :=\left[
 \frac{(2e)^{-4}(4e\delta_{\mathrm{prep}})^{-16/c_{\mathrm{out}}}}
      {\rho_{\mathrm{prop}}}
 \right]^{\nu_{\mathrm{prop}}}.
 \label{eq:prep-noise-threshold}
\end{equation}
At \(p=p_{\mathrm{prep}}\) one has
\(2e q_{\mathrm{eff}}^{1/4}=(4e\delta_{\mathrm{prep}})^{-4/c_{\mathrm{out}}}\).
Thus \(\eta_{\mathrm{out}}=1/2\) and \(r_{\mathrm{ext}}\le1/2\).
By Eq.~\eqref{eq:extraction-effective-noise},
\(r_{\mathrm{ext}}\) is proportional to \(p^{1/(4\nu_{\mathrm{prop}})}\)
and \(\eta_{\mathrm{out}}\) to
\(p^{c_{\mathrm{out}}/(16\nu_{\mathrm{prop}})}\).
Both exponents are at least \(c_{\mathrm{out}}/(16\nu_{\mathrm{prop}})\).
Thus for \(0\le p\le p_{\mathrm{prep}}\), each of
\(r_{\mathrm{ext}}\) and \(\eta_{\mathrm{out}}\) is at most
\(\tfrac12(p/p_{\mathrm{prep}})^{c_{\mathrm{out}}/(16\nu_{\mathrm{prop}})}\).
In Eq.~\eqref{eq:prep-logical-error-bound}, the denominators
\(1-r_{\mathrm{ext}}\) and \(1-\eta_{\mathrm{out}}\) are each at least \(1/2\).
Using \(d\ge d^{\mathrm{bulk}}\) and
\(2N_{\mathrm{prep}}+16n/e\le4N_{\mathrm{prep}}\) gives
\begin{equation}
 \epsilon_{\mathrm{prep}}(p)
 \le 4N_{\mathrm{prep}}
 \left[\frac12(p/p_{\mathrm{prep}})^{
              c_{\mathrm{out}}/(16\nu_{\mathrm{prop}})}
 \right]^{d^{\mathrm{bulk}}}.
 \label{eq:prep-distance-time-probability-bound}
\end{equation}
For a code family with fixed \(c_{\mathrm{out}}\)
and uniform bounds on \(w_{\mathrm{row}},w_{\mathrm{col}},
\nu_{\mathrm{prop}},\rho_{\mathrm{prop}}\), the same positive
\(p_{\mathrm{prep}}\) can be used throughout the family, independently
of \(n\) and \(d_T\). With \(d_T=d\), one has \(d^{\mathrm{bulk}}=d\). For
\(0\le p\le p_{\mathrm{prep}}\), the bulk term of
Eq.~\eqref{eq:prep-logical-error-bound} is at most
\(2N_{\mathrm{prep}}2^{-d}\), and the output-boundary term is at most
\((16n/e)2^{-d}\). The independent check rows give
\(N_{\mathrm{prep}}\le (4d+6)n\). If \(\log n=o(d)\), the total bound
is at most \(\exp[-(\log 2)d/2]\) for all sufficiently large \(d\),
uniformly over \(0\le p\le p_{\mathrm{prep}}\).

\subsection[Transversal measurement gadgets]{Transversal measurement gadgets}
\label{subsec:transversal-measurements}

The gadget measures every data qubit of a CSS qLDPC code in the
same basis, \(Z\) or \(X\). A classical decoder assigns the logical
measurement outcome to each physical outcome. The logical output
support is empty, and all measured qubits belong to the auxiliary
physical output support. We call this a destructive logical measurement.

Fix an \([[n,k,d]]\) CSS qLDPC code \(\mathcal C\),
\(k\ge1\), with check matrices \(H_X,H_Z\) and specified
logical generator matrices \(L_X,L_Z\). Use  the encoding \(W\),
logical and gauge representatives \(x_j,z_j\), classical
minimum-weight decoders, and syndrome
labeling of Subsections~\ref{subsec:qldpc-code-types}
and~\allowbreak{}\ref{subsec:transversal-gates}.
\allowbreak{}For a bit string \(v\) of length \(m\), define
\[
    |v_Z\rangle:=|v\rangle,\qquad
    |v_X\rangle:=H^{\otimes m}|v\rangle .
\]
This notation applies to physical, logical, and joint logical
and gauge bit strings on their respective supports.

\subsubsection[Circuit and classical outcomes]{Circuit and classical outcomes}
For \(b\in\{Z,X\}\), the physical circuit
\(\mathfrak C_{\mathrm{meas},b}\) applies the projective
single-qubit measurement in basis \(b\) at every qubit of \allowbreak{}\(Q_{\mathrm P}\),
in one layer.  Its raw outcome is \allowbreak{}\(y\in\mathbb F_2^{Q_{\mathrm P}}\).
The ideal physical map for outcome \(y\) is
\[
    M\longmapsto\Pi_{b,y}M\Pi_{b,y},\qquad
    \Pi_{b,y}:=|y_b\rangle\langle y_b|.
\]
The physical output qubits all belong to \(Q_{\mathrm A,\mathrm{out}}\).
Its tree has one internal vertex and \(2^n\) leaves \(\mu_y\),
with depth one. Let
\allowbreak{}\(\lambda:Q_{\mathrm P}\longrightarrow\operatorname{BL}_{\mathrm{meas},b}\)
 be the bijection that maps \(q\) to the branch location
of its measurement at the root.
Every leaf has this same branch-location set.

For each outcome, compute a correction and a logical bit string:
\begin{align}
    e_Z(y)&:=D_{H_Z}(H_Zy),
    &[\omega_Z(y)]_j&:=z_j^{\T}(y+e_Z(y)),\\
    e_X(y)&:=D_{H_X}(H_Xy),
    &[\omega_X(y)]_j&:=x_j^{\T}(y+e_X(y)),
       \qquad 1\le j\le k.
    \label{eq:meas-classical-decoding}
\end{align}
All arithmetic in these equations is over \(\mathbb F_2\).
The corrected strings lie in \(\ker H_Z\) and \(\ker H_X\),
respectively.  Use the fixed decoders \(D_{H_Z}\) and \(D_{H_X}\) to evaluate
these functions.

\begin{definition}[Transversal measurement gadget data]
\label{def:transversal-measurement-gadget}
Choose \(0<c_{\mathrm{in}}<1/2\), and set
\(\gamma:=1/2-c_{\mathrm{in}}>0\).
The circuit support is \allowbreak{}\(Q_{\mathrm P}\). Its code interfaces are
\[
 \operatorname{ctype}_{\mathrm{in}}
       :=\operatorname{ctype}_{\mathcal C}(c_{\mathrm{in}}),
 \qquad
 \operatorname{ctype}_{\mathrm{out}}:=\operatorname{ctype}_\varnothing,
\]
where the zero-qubit code type is specified in
Eq.~\eqref{eq:prep-interface-code-types}.
Thus \allowbreak{}\(Q_{\mathrm P,\mathrm{in}}=Q_{\mathrm P}\), \(Q_{\allowbreak{}\mathrm L,\mathrm{in}}=Q_{\allowbreak{}\mathrm L}\),
\(Q_{\mathrm G,\mathrm{in}}=Q_{\mathrm G}\),
\(Q_{\allowbreak{}\mathrm P,\mathrm{out}}=Q_{\allowbreak{}\mathrm L,\mathrm{out}}=Q_{\mathrm G,\mathrm{out}}=\varnothing\),
\(\allowbreak{}Q_{\allowbreak{}\mathrm{A},\mathrm{in}}=\varnothing\), and \allowbreak{}\(Q_{\mathrm{A},\mathrm{out}}=Q_{\mathrm P}\).
The encoding isometries are \(W_{\mathrm{in}}=W\) and
\(W_{\mathrm{out}}=\operatorname{id}_{\mathbb C}\).
For every leaf define
\begin{equation}
    \mathcal B_{\mathrm{meas},b,\mu_y}
       =\mathcal B_{\mathrm{meas},b}
       :=\{\lambda(B):B\in\mathcal B(\gamma)\}.
    \label{eq:meas-bad-fault-family}
\end{equation}
The gadget tuple is
\[
    \left(\mathfrak C_{\mathrm{meas},b},
       \operatorname{ctype}_{\mathrm{in}},
       \operatorname{ctype}_{\mathrm{out}},
       \mathcal B_{\mathrm{meas},b}\right).
\]
Its logical outcome set is \(\mathbb F_2^k\), with
\(\omega(\mu_y):=\omega_b(y)\).
For \(u\in\mathbb F_2^k\), its logical instrument map is
\begin{equation}
    \mathcal M_{\mathrm{meas},b,u}:
       \mathcal L(\mathcal H_{Q_{\mathrm L}})\longrightarrow\mathbb C,
    \qquad
    \mathcal M_{\mathrm{meas},b,u}(\Phi_{\mathrm L})
       :=\langle u_b|\Phi_{\mathrm L}|u_b\rangle.
    \label{eq:meas-logical-instrument}
\end{equation}
\end{definition}

The logical-outcome map \(\omega\) is surjective. The physical
outcomes \(x(u,0)\) for \(b=Z\) and
\(z(u,0)\) for \(b=X\) have zero syndrome and decode to \(u\)%
.

\begin{proposition}[Branch-location equivalences for transversal measurement]
\label{prop:meas-branch-location-equivalences}
For either basis \(b\in\{Z,X\}\) and every allowed
\(c_{\mathrm{in}}\), the gadget of
Definition~\ref{def:transversal-measurement-gadget} admits
branch-location equivalences for the canonical families
\(\mathcal B_{\mathrm{meas},b,\mu_y}\) of
Eq.~\eqref{eq:meas-bad-fault-family}.
\end{proposition}
\begin{proof}
Every complete path contains the single root circuit, so all leaves
have exactly the same branch-location set
\(\operatorname{BL}_{\mathrm{meas},b}\). Choose any reference
leaf \(\mu_{y^\circ}\) and set
\(\varphi_{\mu_y}=\operatorname{id}_{\operatorname{BL}_{\mathrm{meas},b}}\)
for every \(y\). The reference and transition maps are identities
on all locations. Equation~\eqref{eq:meas-bad-fault-family} assigns
the same family to every leaf, so the maps preserve it. The family
is canonical because all its members lie on every complete path.
Thus Definition~\ref{def:setup-branch-location-equivalences} applies.
\end{proof}

\begin{lemma}[Logical outcomes of corrected CSS readout; coset readout: {\cite[proof of Lemma~7.4]{HNP25}}]
\label{lem:meas-corrected-readout}
Let \(P\) be a Pauli operator whose support avoids \(\mathcal B(1/2)\).
For \(b\in\{Z,X\}\), \allowbreak{}\(y\in\mathbb F_2^{Q_{\mathrm P}}\), and
 \(v=(v_{\mathrm L},v_{\mathrm G})\in\mathbb F_2^{k+g}\),
\begin{equation}
    \langle y_b|PW|v_b\rangle\ne0
       \quad\Longrightarrow\quad
       \omega_b(y)=v_{\mathrm L}.
    \label{eq:meas-amplitude-selection}
\end{equation}
For every logical operator \(\Phi_{\mathrm L}\) and gauge operator
\(\Psi_{\mathrm G}\), %
the ideal readout satisfies the following identity for each
\(u\in\mathbb F_2^k\)
\begin{equation}
 \sum_{y:\,\omega_b(y)=u}
    \operatorname{Tr}[\Pi_{b,y}\operatorname{enc}(\Phi_{\mathrm L}\otimes\Psi_{\mathrm G})]
    =\mathcal M_{\mathrm{meas},b,u}(\Phi_{\mathrm L})\operatorname{Tr}\Psi_{\mathrm G}.
    \label{eq:meas-ideal-outcome-probability}
\end{equation}
\end{lemma}

The proof uses the CSS encoding identities in
Eqs.~\eqref{eq:transversal-css-encoding}
and~\eqref{eq:transversal-hadamard-fourier}, together with the
minimum-weight decoding argument in the proof of
Proposition~\ref{prop:qldpc-code-type-validity}.

\begin{proof}
Write \(P\) as \(X(a)Z(e)\), up to phase. For \(b=Z\), a
nonzero amplitude implies \(y+a\in R_X+x(v)\) by
Eq.~\eqref{eq:transversal-css-encoding}. Consequently \(H_Zy=H_Za\).
The minimum-weight argument of
Proposition~\ref{prop:qldpc-code-type-validity} gives
\[
 a+D_{H_Z}(H_Za)\in\ker H_Z\cap\ker L_Z.
\]

Write \(y+a=w+x(v)\) with \(w\in R_X\). The corrected readout is
\[
    y+e_Z(y)=w+x(v_{\mathrm L},0)+x(0,v_{\mathrm G})+(a+e_Z(y)).
\]
For \(1\le j\le k\), \(z_j^{\T}w=0\) because \(w\) is a linear
combination of the transposed rows of \(H_X\) and \(H_Xz_j=0\). Also,
\(z_j^{\T}(a+e_Z(y))=0\) because the residual lies in \(\ker L_Z\)
and \(z_j^{\T}\) is the \(j\)-th row of \(L_Z\).
By Eq.~\eqref{eq:transversal-dual-logical-representatives},
\(z_j^{\T}x(0,v_{\mathrm G})=0\) and
\(z_j^{\T}x(v_{\mathrm L},0)=(v_{\mathrm L})_j\).
Hence \([\omega_Z(y)]_j=(v_{\mathrm L})_j\).
For \(b=X\), Eq.~\eqref{eq:transversal-hadamard-fourier} gives
\(y+e\in R_Z+z(v)\) on a nonzero amplitude. Then \(H_Xy=H_Xe\)
and \(e+D_{H_X}(H_Xe)\in\ker H_X\cap\ker L_X\). Pairing the
corrected string with \(x_j\) again gives
\((v_{\mathrm L})_j\) for \(1\le j\le k\).

For \(P=\mathbb I\), the selection rule makes
\(\sum_{y:\omega_b(y)=u}W^\dagger\Pi_{b,y}W\) supported on
\(\operatorname{span}\{|u_b\rangle\}\otimes\mathcal H_{Q_{\mathrm G}}\).
These effects sum to the identity and have orthogonal logical
supports, so the effect for \(u\) is
\(|u_b\rangle\langle u_b|\otimes\mathbb I_{Q_{\mathrm G}}\).
Taking the trace against \(\Phi_{\mathrm L}\otimes\Psi_{\mathrm G}\)
gives Eq.~\eqref{eq:meas-ideal-outcome-probability}.
\end{proof}

\begin{proposition}[Validity of transversal measurement]
\label{prop:meas-gadget-validity}
For either basis and every \(0<c_{\mathrm{in}}<1/2\), the
tuple of Definition~\ref{def:transversal-measurement-gadget}
is a fault-tolerant gadget for the destructive logical instrument
\eqref{eq:meas-logical-instrument}, in the sense of
Definition~\ref{def:fault-tolerant-gate-gadget}.
\end{proposition}

\begin{proof}
Fix a leaf \(\mu_y\), a fault support
\(F\in\operatorname{Avoid}_{\operatorname{BL}_{\mathrm{meas},b}}
(\mathcal B_{\mathrm{meas},b})\), and a pair of Pauli-fault histories
supported on \(F\). Put \(f:=\lambda^{-1}(F)\); it avoids
\(\mathcal B(\gamma)\). The path map is
\[
 \mathcal P^{\operatorname{Pauli}}(\sigma)
   =S_1\Pi_{b,y}T_1\,\sigma\,T_2\Pi_{b,y}S_2,
\]
where \(T_j\) and \(S_j\) are the Pauli operators before and
after measurement, respectively, on side \(j\in\{1,2\}\).
Both are Hermitian and supported on \(f\).
Let \(u:=\omega_b(y)\).

An input satisfying Eq.~\eqref{eq:fault-tolerant-gate-gadget-good-input} has the form
\(\sigma=\mathcal N_A(\operatorname{enc}(\Phi_{\mathrm L}\otimes\Psi_{\mathrm G}^{\mathrm{in}}))\), where
\(A\) avoids \(\mathcal B(c_{\mathrm{in}})\). The linear map
\allowbreak{}\(\mathcal N_A:\mathcal L(\mathcal H_{Q_{\mathrm P}})\to
\mathcal L(\mathcal H_{Q_{\mathrm P}})\) is supported on \(A\).
Since the auxiliary physical input is empty,
\(\Psi_{\mathrm{GA}}^{\mathrm{in}}\) is identified with
\(\Psi_{\mathrm G}^{\mathrm{in}}\).
Expand this linear map %
using the basis \(\{P_a\}\) of Hermitian Pauli operators
on \(A\):
\[
 \sigma=\sum_{a,c}n_{a,c}P_a\operatorname{enc}(\Phi_{\mathrm L}\otimes\Psi_{\mathrm G}^{\mathrm{in}})P_c,
 \qquad n_{a,c}\in\mathbb C.
\]
Each \(T_jP_a\) is a Pauli operator up to a phase, supported on \(f\cup A\).
Equation~\eqref{eq:primitive-density-union} with
\(\gamma+c_{\mathrm{in}}=1/2\) shows that this union avoids
\(\mathcal B(1/2)\). Lemma~\ref{lem:meas-corrected-readout}
therefore gives
a factorization \(\langle y_b|T_jP_aW=\langle u_b|\otimes h_{j,a}\),
where \(h_{j,a}:\mathcal H_{Q_{\mathrm G}}\to\mathbb C\) is the
functional obtained by evaluating the logical input at \(|u_b\rangle\).
Applying this identity on both sides of each expansion term yields
\[
 \mathcal P^{\operatorname{Pauli}}(\sigma)
   =\mathcal M_{\mathrm{meas},b,u}(\Phi_{\mathrm L})\,\Psi_{\mathrm{GA}}^{\mathrm{out}},
 \qquad
 \Psi_{\mathrm{GA}}^{\mathrm{out}}
   :=\left(\sum_{a,c}n_{a,c}h_{1,a}\Psi_{\mathrm G}^{\mathrm{in}}h_{2,c}^\dagger\right)
                 S_1|y_b\rangle\langle y_b|S_2.
\]
Here \allowbreak{}\(\Psi_{\mathrm{GA}}^{\mathrm{out}}\in\mathcal L(\mathcal H_{Q_{\mathrm P}})\)
is \allowbreak{}the auxiliary physical output operator on
\(Q_{\mathrm{GA},\mathrm{out}}=Q_{\mathrm P}\). Since the output code type
has no qubits and no bad supports, this exact equality implies
Eq.~\eqref{eq:fault-tolerant-gate-gadget-simulation}, using the
identity deviation. It holds for every admissible input and every
supported pair of histories, proving validity.
\end{proof}

\subsubsection[Logical error probability bounds]{Logical error probability bounds}
Use \(\delta_{\mathrm{tr}}\) from
Eq.~\eqref{eq:transversal-noise-threshold}, and define
\begin{equation}
    r_{\mathrm{meas}}(p):=2e\delta_{\mathrm{tr}}p^\gamma,\qquad
    p_{\mathrm{meas}}:=(4e\delta_{\mathrm{tr}})^{-1/\gamma}.
    \label{eq:meas-noise-threshold}
\end{equation}

\begin{proposition}[ Conditional probability of a bad measurement gadget]
\label{prop:meas-logical-error-probability}
Under the noise assumptions of
Theorem~\ref{thm:lep-conditional-probability-of-bad-gadget}, for
 \(0<p\le p_{\mathrm{meas}}\), either measurement basis, and any reference leaf \(\mu^\circ\),
\begin{align}
    \sum_{B\in\mathcal B_{\mathrm{meas},b,\mu^\circ}}p^{|B|}
       &\le\epsilon_{\mathrm{meas}}(p)
          :=2n\,\frac{r_{\mathrm{meas}}(p)^d}
                        {1-r_{\mathrm{meas}}(p)}
          \nonumber\\
       &\le4n
          \left[\frac12
             \left(\frac p{p_{\mathrm{meas}}}\right)^\gamma
          \right]^d .
    \label{eq:meas-logical-error-bound}
\end{align}
For an execution location \((u,\ell)\) assigned this gadget,
conditioned on any positive-probability preceding history
\(\mathsf{Hist}(a,f_a)\) allowed by that theorem, the probability
that \((u,\ell)\) is bad on \(p_\mu\) is at most
\(\min\{1,\epsilon_{\mathrm{meas}}(p)\}\).

On a valid input, this also bounds the probability of failure of
its logical-measurement guarantee.
For \(p=0\), the gadget is good with probability one and the
same conclusion holds with \(\epsilon_{\mathrm{meas}}(0)=0\).
\end{proposition}

\begin{proof}
The bijection \(\lambda\) preserves support sizes, so the
sum of \(p^{|B|}\) over \(\mathcal B_{\mathrm{meas},b,\mu^\circ}\)
equals the corresponding sum over \(\mathcal B(\gamma)\).
The connected-set counting argument in
Proposition~\ref{prop:transversal-logical-error-probability}
bounds it by
\[
    2n\sum_{m\ge d}(2e\delta_{\mathrm{tr}}p^\gamma)^m.
\]
The geometric-series ratio \(r_{\mathrm{meas}}(p)\) is at
most \(1/2\) when \(p\le p_{\mathrm{meas}}\),
proving Eq.~\eqref{eq:meas-logical-error-bound}.

 Proposition~\ref{prop:meas-branch-location-equivalences} supplies
the branch-location equivalences required by
Theorem~\ref{thm:lep-conditional-probability-of-bad-gadget}.
Proposition~\ref{prop:meas-gadget-validity} supplies its
deterministic measurement guarantee.

\end{proof}

\begin{remark}[Logical effect-stability constant]
\label{rem:meas-effect-stability}
The effects \(|v_b\rangle\langle v_b|\), \(v\in\mathbb F_2^k\),
of the logical instrument in Eq.~\eqref{eq:meas-logical-instrument}
are mutually orthogonal rank-one projectors. Their tensor products
have the same properties for a layer of transversal measurement
gadgets.
Remark~\ref{rem:projective-logical-outcome-distribution} therefore gives
\(c_{\mathrm{dual},u}=1\) in
Eq.~\eqref{eq:selected-gadget-effect-stability-constant}.
\end{remark}

\allowbreak{}For bounded check weights and fixed \(c_{\mathrm{in}}<1/2\),
the explicit threshold \(p_{\mathrm{meas}}>0\) is independent of
the block size. If \(\log n=o(d)\),
Corollary~\ref{cor:primitive-positive-threshold} gives constants
\(0<p_{\mathrm{th,meas}}\le p_{\mathrm{meas}}\) and
\(\gamma_{\mathrm{meas}}>0\) such that
\(\epsilon_{\mathrm{meas}}(p)\le p^{\gamma_{\mathrm{meas}}d}\)
for all sufficiently large \(d\) and
\(0<p\le p_{\mathrm{th,meas}}\). For each fixed \(p\) in this interval the bound decreases
exponentially in \(d\), with one quantum layer.

\subsection{Code surgery}
\label{subsec:code-surgery}

\begingroup
\tcbset{use color stack,lines before break=4}
Code surgery implements a nondestructive logical Pauli measurement. We specialize the
repeated-extraction construction of
Subsection~\ref{subsec:repeated-syndrome-extraction} to homological
measurement, following Ref.~\cite[Appendices~C and~D]{Zhang2025Injection}.
After introducing the deformation and its ideal action, we specify
the code types, circuit and decoder, verify the boundary allowances,
and bound the logical error probability. We describe logical
\(Z\) %
measurements. Exchanging \(X\) and \(Z\) gives the logical
\(X\) measurements.

\subsubsection{Homological measurement}

Fix an \([[n,k,d_{\mathrm{in}}]]\) CSS qLDPC code
\(\mathcal C_{\mathrm{in}}\) on the input data-qubit set
\(Q_{\mathrm P,\mathrm{in}}\). For \(\tau\in\{X,Z\}\), write
\(H_{\tau,\mathrm{in}}\) for its check matrix,
\(J_{\tau,\mathrm{in}}\) for its set of check rows, and
\(L_{\tau,\mathrm{in}}\) for its specified logical generator matrix.
Set \(m_{\tau,\mathrm{in}}=|J_{\tau,\mathrm{in}}|\) and denote its
Pauli-sector distance by \(d_{\tau,\mathrm{in}}\).
Use the matrix conventions of Definition~\ref{def:qldpc-css-code}
and assume that the check rows are independent.

Use the specified logical set \(Q_{\mathrm L,\mathrm{in}}\), ordered
as \(1,\ldots,k\), and gauge set \(Q_{\mathrm G,\mathrm{in}}\).
Let \(W_{\mathrm{in}}:\mathcal H_{Q_{\mathrm{LG},\mathrm{in}}}
\to\mathcal H_{Q_{\mathrm P,\mathrm{in}}}\) be the encoding isometry.
Each row of a logical generator matrix represents a logical Pauli
operator in this encoding. For \(j\in[k]\),
\[
 X\bigl((L_{X,\mathrm{in}})_{j,\bullet}^{\T}\bigr)W_{\mathrm{in}}=W_{\mathrm{in}}X_j,\qquad
 Z\bigl((L_{Z,\mathrm{in}})_{j,\bullet}^{\T}\bigr)W_{\mathrm{in}}=W_{\mathrm{in}}Z_j.
\]

Choose a full-row-rank matrix \(\alpha\in\mathbb F_2^{q\times k}\),
where \(1\le q\le k\), and set \allowbreak{}\(L=\alpha L_{Z,\mathrm{in}}\).
The rows of \(L\) represent the logical \(Z\) operators to be measured.
Choose a full-row-rank matrix \(\alpha_\perp\in\mathbb F_2^{(k-q)\times k}\)
satisfying \(\alpha_\perp\alpha^{\T}=0\), and choose
\(\delta\in\mathbb F_2^{(k-q)\times k}\) satisfying
\(\alpha_\perp\delta^{\T}=I_{k-q}\).

\emph{Deformed checks.} Let \(Q_{\mathrm{add}}\) be the set of added data qubits, disjoint from
\(Q_{\mathrm P,\mathrm{in}}\), and put \(r_G=|Q_{\mathrm{add}}|\).
The deformed code is the working code on the data support
\(Q_{\mathrm P}:=Q_{\mathrm P,\mathrm{in}}\sqcup Q_{\mathrm{add}}\).
For column vectors \(u,v\) on the original and added supports,
respectively, write \(\binom{u}{v}\) for their concatenation in
that order.
Let \(n_G\) be the number of columns of \(H_G\) and \(r_M\) the number
of rows of \(H_M\) in the following matrices
\[
 H_G\in\mathbb F_2^{r_G\times n_G},\quad
 H_M\in\mathbb F_2^{r_M\times r_G},\quad
 S\in\mathbb F_2^{n_G\times n},\quad
 T\in\mathbb F_2^{m_{X,\mathrm{in}}\times r_G},\quad
 R\in\mathbb F_2^{n\times n_G},\quad
 \beta\in\mathbb F_2^{(k-q)\times r_G}
\]
that obey
\allowbreak{}\begin{align}
 H_{X,\mathrm{in}}S^{\T}&=TH_G,& H_MH_G&=0,\label{eq:surgery-mw-compatibility-checks}\\
 LRS&=L,& H_G(LR)^{\T}&=0,\\
 \alpha_\perp L_{X,\mathrm{in}}S^{\T}&=\beta H_G.
 \label{eq:surgery-mw-compatibility}
\end{align}
The deformed check matrices on \(n+r_G\) qubits are
\begin{equation}
 H_X=
 \begin{pmatrix}H_{X,\mathrm{in}}&T\\0&H_M\end{pmatrix},\qquad
 H_Z=
 \begin{pmatrix}H_{Z,\mathrm{in}}&0\\S&H_G^{\T}\end{pmatrix}.
 \label{eq:surgery-mw-deformed-checks}
\end{equation}
Assume that \(H_X,H_Z\) have independent rows. Write \(J_X,J_Z\)
for their row sets in the displayed block order.

We protect the \(k-q\) unmeasured logical qubits with the logical generator matrices
\allowbreak{}\begin{equation}
 L_X=(\alpha_\perp L_{X,\mathrm{in}}\ \ \beta),\qquad
 L_Z=(\delta L_{Z,\mathrm{in}}\ \ 0).
 \label{eq:surgery-mw-deformed-logicals}
\end{equation}

\emph{Protected logical qubits and distances.} The rows of
\(L_X\) and \(L_Z\) specify the \(k-q\) protected
logical qubits of the deformed code
with checks \(H_X,H_Z\), as in
Definition~\ref{def:qldpc-css-code}. If gauge qubits remain,
choose a gauge completion as in that definition.
Its Pauli-sector distances \(d_X,d_Z\) and code
distance \(d\) are defined by the specified logical generators.
The distance \(d\) enters the bulk fault bound in
Subsubsection~\ref{subsubsec:extraction-bulk-witnesses}.

\begin{definition}[{The \((d_R,S)\) condition;
\cite[Definition~1]{Zhang2025Injection}}]
\label{def:surgery-mw-bounded-pair}

For an integer \(d_R\ge1\), the pair \((H_G,H_M)\) is
\emph{\((d_R,S)\)-bounded} if, for every
\(v\in\mathbb F_2^{r_G}\) with
\(H_Mv=0\) and \(|v|<d_R\), there is
\(u_*\in\mathbb F_2^{n_G}\) such that
\begin{equation}
 v=H_Gu_*,\qquad |S^{\T}u_*|\le |v|.
 \label{eq:surgery-mw-bounded-pair}
\end{equation}
Here \(|\cdot|\) denotes Hamming weight.
\end{definition}

\begin{proposition}[{Protected distance of the deformed code;
retained-logical distance bounds in \cite[Lemma~3]{Zhang2025Injection}}]
\label{prop:surgery-mw-deformed-distance}

Suppose Eqs.~\eqref{eq:surgery-mw-compatibility-checks}--\eqref{eq:surgery-mw-compatibility} hold and
\((H_G,H_M)\) is \((d_R,S)\)-bounded. The check matrices in
Eq.~\eqref{eq:surgery-mw-deformed-checks} define a CSS stabilizer code,
and the pairs in Eq.~\eqref{eq:surgery-mw-deformed-logicals} specify
its protected logical subsystem.

Its protected distances satisfy
\begin{equation}
 d_X\ge d_{X,\mathrm{in}},\qquad
 d_Z\ge\min\{d_{Z,\mathrm{in}},d_R\},\qquad
 d\ge\min\{d_{\mathrm{in}},d_R\}.
 \label{eq:surgery-mw-ordinary-distance}
\end{equation}

\end{proposition}

The proof combines the compatibility identities in
Eqs.~\eqref{eq:surgery-mw-compatibility-checks}--\eqref{eq:surgery-mw-compatibility} with the bounded-pair condition
in Definition~\ref{def:surgery-mw-bounded-pair}. We adapt the
error-replacement argument of
Ref.~\cite[Appendix~D]{Zhang2025Injection} to the specified protected
logical subsystem.

\begin{proof}

Multiplication of the two block matrices gives
\(H_XH_Z^{\T}=0\).
The compatibility identities also give
\allowbreak{}\[
 H_ZL_X^{\T}
 =H_XL_Z^{\T}=0,
 \qquad
 L_XL_Z^{\T}=I_{k-q}.
\]
Thus the matrices satisfy Eq.~\eqref{eq:css-protected-logical-matrices}.

 Let \(\binom{u}{v}\) represent an undetectable \(X\) error acting
nontrivially on the protected subsystem.
Then \(H_{Z,\mathrm{in}}u=0\) and
\(\delta L_{Z,\mathrm{in}}u\ne0\). In particular \(u\) is an
undetectable nontrivial \(X\) error of the original code, so
\(|u|+|v|\ge d_{X,\mathrm{in}}\).

 For an undetectable \(Z\) error \(\binom{u}{v}\) acting nontrivially
on the protected subsystem, we have
\allowbreak{}\[
 H_{X,\mathrm{in}}u=Tv,\qquad H_Mv=0,
 \qquad \alpha_\perp L_{X,\mathrm{in}}u+\beta v\ne0.
\]
If \(|v|\ge d_R\), its total weight is at least \(d_R\).
Otherwise, choose \(u_*\) as in
Eq.~\eqref{eq:surgery-mw-bounded-pair} and put \(u'=u+S^{\T}u_*\).
The compatibility identities imply
\allowbreak{}\[
 H_{X,\mathrm{in}}u'=0,\qquad
 \alpha_\perp L_{X,\mathrm{in}}u'
   =\alpha_\perp L_{X,\mathrm{in}}u+\beta v\ne0.
\]
Thus \(u'\) is a nontrivial original-code \(Z\) error, and
\[
 d_{Z,\mathrm{in}}\le |u'|\le |u|+|S^{\T}u_*|\le |u|+|v|.
\]
 These two cases establish the protected \(Z\)-distance bound.
Taking the minimum of the two protected Pauli-sector distances gives
the stated bound on \(d\).
\end{proof}

\emph{Ideal logical action.} On the original logical qubit set \(Q_{\mathrm L,\mathrm{in}}\), write
\(X_{\mathrm L}(u)=\prod_{j=1}^k X_j^{u_j}\) and
\(Z_{\mathrm L}(u)=\prod_{j=1}^k Z_j^{u_j}\) for \(u\in\mathbb F_2^k\). The \(j\)-th measured logical Pauli
operator is \(Z_{\mathrm L}(\alpha_{j,\bullet}^{\T})\). The intended
nondestructive instrument has outcomes \(b\in\mathbb F_2^q\) and
maps
\begin{equation}
 \mathcal M_{\alpha,b}:\mathcal L(\allowbreak{}\mathcal H_{Q_{\mathrm L,\mathrm{in}}})
       \longrightarrow\mathcal L(\allowbreak{}\mathcal H_{Q_{\mathrm L,\mathrm{in}}}),\qquad
 \mathcal M_{\alpha,b}(\Phi)=\Pi_{\alpha,b}\Phi\Pi_{\alpha,b},
 \quad
 \Pi_{\alpha,b}=\prod_{j=1}^q
       \allowbreak{}\frac{I+(-1)^{b_j}Z_{\mathrm L}(\alpha_{j,\bullet}^{\T})}2.
 \label{eq:surgery-mw-logical-instrument}
\end{equation}
For each logical outcome \(b\), the range of \(\Pi_{\alpha,b}\)
contains the \(k-q\) unmeasured logical qubits.
The operator on \(Q_{\mathrm G,\mathrm{in}}\) may depend on the physical record.

 Choose any positive integer \(d_T\). The surgery circuit before feedback
prepares the \(r_G\) additional data qubits in \(|+\rangle\),
measures the deformed checks for \(d_T\) rounds, and measures
those additional qubits in the \(X\) basis.
Each extraction round uses the Tanner-graph edge coloring of
Subsubsection~\ref{subsubsec:extraction-gadget-circuits}.

The final layer applies Pauli gates to the retained data qubits,
with the gates chosen from the physical measurement record. A
classical function maps that record to the logical outcome.

Use the Pauli-sector convention of
Eq.~\eqref{eq:extraction-outcome-record-components}. For each round
\(t\in[d_T]\), \(s_{\tau,t}\) records the checks of type
\(\operatorname{dual}(\tau)\).

\begin{equation}
 s_{Z,t}\in\mathbb F_2^{J_X},\qquad
 s_{X,t}\in\mathbb F_2^{J_Z},\qquad
 s_t:=(s_{Z,t},s_{X,t}),\qquad s:=(s_1,\ldots,s_{d_T}).
 \label{eq:surgery-mw-deformed-record-data}
\end{equation}

Entry \(j\) of \(s_{X,t}\) is the bit associated with the check
\(Z((H_Z)_{j,\bullet}^{\T})\): bit zero denotes outcome \(+1\), and
bit one denotes outcome \(-1\). Its first \(m_{Z,\mathrm{in}}\) entries record
the original \(H_{Z,\mathrm{in}}\) checks and its final \(n_G\) entries the new
checks. The entries of \(s_{Z,t}\) similarly record the checks
\(X((H_X)_{i,\bullet}^{\T})\). Only \(X\)-basis data qubits are measured, so \(x=x_X\).
Write \(x_{\mathrm{add}}:=x_X|_{Q_{\mathrm{add}}}\in\mathbb F_2^{r_G}\)
for the added-qubit readout, with the same bit convention.

 Let \(\gamma_1=(I_{m_{Z,\mathrm{in}}}\ \ 0)\) and
\(\gamma_2=(0\ \ I_{n_G})\) select the two groups of deformed
\(Z\) checks, and let \(\eta=(I_n\ \ 0)\) select  the original data qubits.
Then
\begin{equation}
 \gamma_1H_Z=H_{Z,\mathrm{in}}\eta,\qquad
 LR\gamma_2H_Z=L\eta.
 \label{eq:surgery-mw-record-identities}
\end{equation}

 In a fault-free run, the measured logical bits are \(b=LR\gamma_2s_{X,t}\) in every
round. The second identity proves this by multiplying the
corresponding commuting check operators.

For each round record \(s_t\), the joint projector of the deformed
checks on the \(n+r_G\) data qubits is
\begin{equation}
 \Pi_{s_t}
 :=\prod_{i\in J_X}
      \frac{I+(-1)^{(s_{Z,t})_i}X((H_X)_{i,\bullet}^{\T})}2
    \prod_{j\in J_Z}
      \frac{I+(-1)^{(s_{X,t})_j}Z((H_Z)_{j,\bullet}^{\T})}2.
 \label{eq:surgery-mw-round-projector}
\end{equation}
The factors commute by CSS orthogonality. Let \(|x_{\mathrm{add}}\rangle_X:=H^{\otimes r_G}|x_{\mathrm{add}}\rangle\).
The branch operator on the retained data qubits is
\begin{equation}
 K_{s,x}:=
  (I_{Q_{\mathrm P,\mathrm{in}}}\otimes{}_X\langle x_{\mathrm{add}}|)
     \Pi_{s_{d_T}}\cdots\Pi_{s_1}
  (I_{Q_{\mathrm P,\mathrm{in}}}\otimes|+^{r_G}\rangle)
 \in\mathcal L(\mathcal H_{Q_{\mathrm P,\mathrm{in}}}).
 \label{eq:surgery-mw-data-branch-operator}
\end{equation}
It describes  the original data qubits immediately after the  added-qubit
readout, before Pauli feedback.
For an input density operator \(\rho\) on the original block,
\(K_{s,x}\rho K_{s,x}^{\dagger}\) is the unnormalized branch
output, whose trace is the probability of record \((s,x)\).

We call an ideal record \((s,x)\) \emph{possible on the original
codespace} if \(K_{s,x}W_{\mathrm{in}}\ne0\), equivalently if it has positive
probability for at least one encoded input state.  Different syndrome values give orthogonal projectors. A possible
ideal record therefore
satisfies \(s_t=s_{\mathrm{con}}\) in every round, with
\(s_{\mathrm{con}}:=s_1\) as in
Eq.~\eqref{eq:extraction-ideal-constant-syndrome}.

\begin{proposition}[{Ideal surgery instrument; homological construction
in \cite[Appendix~C]{Zhang2025Injection}}]
\label{prop:surgery-mw-ideal-instrument}

Under the compatibility conditions in
Eqs.~\eqref{eq:surgery-mw-compatibility-checks}--\eqref{eq:surgery-mw-compatibility}, the fault-free surgery circuit before feedback admits a choice of Pauli feedback that realizes
\(\{\mathcal M_{\alpha,b}:b\in\mathbb F_2^q\}\) on the original
code block.  For every record \((s,x)\) possible on the original
codespace, with \(K_{s,x}\) defined in
Eq.~\eqref{eq:surgery-mw-data-branch-operator}, there exist a vector
\(z_{s,x}\in\mathbb F_2^n\) specifying the feedback Pauli operator
\(Z(z_{s,x})\) and an operator \(G_{s,x}\) on \(\mathcal H_{Q_{\mathrm G,\mathrm{in}}}\) such that
\begin{equation}
 Z(z_{s,x})K_{s,x}W_{\mathrm{in}}
       =W_{\mathrm{in}}(\Pi_{\alpha,b}\otimes G_{s,x}),\qquad
 b=LR\gamma_2s_{X,\mathrm{con}}.
 \label{eq:surgery-mw-ideal-branch}
\end{equation}

For every \(b\in\mathbb F_2^q\), the branch operators satisfy
\[
 \sum_{\substack{(s,x):\ K_{s,x}W_{\mathrm{in}}\ne0\\
                  LR\gamma_2 s_{X,\mathrm{con}}=b}}
 G_{s,x}^\dagger G_{s,x}=\mathbb I_{Q_{\mathrm G,\mathrm{in}}}.
\]
\end{proposition}

The proof follows the logical operators through the measurements of
the deformed checks and the measurements on \(Q_{\mathrm{add}}\),
as in Ref.~\cite[Theoretical tools and Appendix~D]{Zhang2025Injection}.
\begin{proof}

Write the  additional-qubit preparation as \(|+^{r_G}\rangle\).
Every deformed \(X\) check initially has eigenvalue \(+1\): its
 original-qubit factor is an original \(X\) stabilizer and its
 additional-qubit factor is a product of \(X\)'s. This remains true
through all commuting deformed-check measurements. After the added-qubit readout, the original \(X\)-check syndrome is
\(Tx_{\mathrm{add}}\), and \(H_Mx_{\mathrm{add}}=0\).
The original \(Z\) checks retain eigenvalue \(+1\).
For any \(y\in\mathbb F_2^{r_G}\) with
\(H_G^{\T}y=0\), the  added-qubit operator
\(X(y)\) commutes with all deformed checks and initially has
eigenvalue \(+1\). Its final readout therefore obeys
\(y^{\T}x_{\mathrm{add}}=0\). Since this holds for every \(y\in\ker H_G^{\T}\),
\(x_{\mathrm{add}}\in\operatorname{im}H_G\).

 For a possible record, \(Tx_{\mathrm{add}}\) is a consistent original
\(X\)-check syndrome.

Each row of \allowbreak{}\(L_X\) commutes with the
deformed checks. Its ancillary factor acts trivially on the initial
\(|+\rangle\)'s and contributes the sign \((-1)^{(\beta x_{\mathrm{add}})_j}\)
when the qubits in \(Q_{\mathrm{add}}\) are measured. Consequently,
for \allowbreak{}\(A_j=X((\alpha_\perp L_{X,\mathrm{in}})_{j,\bullet}^{\T})\),
\[
 A_jK_{s,x}W_{\mathrm{in}}
     =(-1)^{(\beta x_{\mathrm{add}})_j}
        K_{s,x}W_{\mathrm{in}} X_{\allowbreak{}\mathrm L}((\alpha_\perp)_{j,\bullet}^{\T}).
\]
All original logical \(Z\)'s commute with the deformed checks and
act only on the original block, so they pass through \(K_{s,x}\)
without a sign. Moreover, multiplying the checks as in
Eq.~\eqref{eq:surgery-mw-record-identities} shows that
\(K_{s,x}W_{\mathrm{in}}=K_{s,x}W_{\mathrm{in}}(\Pi_{\alpha,b}\otimes\mathbb I_{Q_{\mathrm G,\mathrm{in}}})\).

Fix a linear map \(w:\operatorname{im}H_G\to\mathbb F_2^{n_G}\)
with \(H_Gw(y)=y\) for each \(y\in\operatorname{im}H_G\). Set
\begin{equation}
 z(y):=S^{\T}w(y) .
 \label{eq:surgery-mw-linear-frame}
\end{equation}
The compatibility identities give
\(H_{X,\mathrm{in}}z(x_{\mathrm{add}})=Tx_{\mathrm{add}}\) and
\(\alpha_\perp L_{X,\mathrm{in}}z(x_{\mathrm{add}})=\beta x_{\mathrm{add}}\).
Thus \(Z(z(x_{\mathrm{add}}))\) restores the original codespace and removes the
signs in the displayed intertwining relation.

The corrected branch commutes with the measured logical \(Z\)
operators, so both its input and output are supported on the
\(b\)-eigenspace of the original logical register. On that eigenspace,
the logical operators induced by the unmeasured generator pairs
form the full Pauli algebra on \(k-q\) qubits. The corrected branch
commutes with that algebra by the intertwining identities above.
It therefore acts as the identity on those logical qubits and as
an operator \(G_{s,x}\) on the gauge register.
The full instrument is trace preserving. Restricting the sum of
the adjoint products of its branch operators to the \(b\)-eigenspace
keeps the terms with \(K_{s,x}W_{\mathrm{in}}\ne0\) and
\(LR\gamma_2 s_{X,\mathrm{con}}=b\). Since \(\alpha\) has full row rank,
\(\Pi_{\alpha,b}\ne0\), so the restricted identity gives
\[
 \sum_{\substack{(s,x):\ K_{s,x}W_{\mathrm{in}}\ne0\\
                  LR\gamma_2 s_{X,\mathrm{con}}=b}}
 G_{s,x}^\dagger G_{s,x}=\mathbb I_{Q_{\mathrm G,\mathrm{in}}}.
\]
\end{proof}

\subsubsection{Code types and circuit}

Fix the minimum-weight CSS decoder \(D_{\mathrm{in}}\), ordered
syndrome support \(Q_{\mathrm S,\mathrm{in}}\), and syndrome labeling
\(\iota_{\mathrm{in}}\). These determine \(U_{D,\mathrm{in}}\) by the
construction in Eq.~\eqref{eq:qldpc-code-type-tuple}. Write
\(\mathcal B_{\mathrm{in}}(a)\) for the input code's bad-support
family at density \(0<a\le1/2\). For \(0<c<1/2\), set
\begin{equation}
 \operatorname{ctype}_{\mathrm{in}}
   :=(Q_{\mathrm P,\mathrm{in}},Q_{\mathrm L,\mathrm{in}},
      Q_{\mathrm G,\mathrm{in}},Q_{\mathrm S,\mathrm{in}},
      U_{D,\mathrm{in}},\mathcal B_{\mathrm{in}}(c)).
 \label{eq:surgery-mw-interface-code-types}
\end{equation}
Take \(\operatorname{ctype}_{\mathrm{out}}=\operatorname{ctype}_{\mathrm{in}}\),
using the same CSS code data and \(W_{\mathrm{out}}=W_{\mathrm{in}}\).
 Require \((H_G,H_M)\) to be
\((d_R,S)\)-bounded and impose uniform row and column weight bounds
on the original and deformed checks.

Use the working code on \(Q_{\mathrm P}\) in the repeated-extraction
framework, with the two identical boundary supports
\(Q_{\mathrm P,\mathrm{in}}=Q_{\mathrm P,\mathrm{out}}\). The qubits in \(Q_{\mathrm{add}}\) are initialized in
\(|+\rangle\) and measured in the \(X\) basis. Between these stages,
each of the \(d_T\) rounds measures all rows of
\(H_X,H_Z\). Apply the Pauli feedback immediately
after the added-qubit readout.
For the boundary selectors in
Eq.~\eqref{eq:extraction-boundary-row-selectors}, take
\[
 \mathsf S_{X,\mathrm{in}}=I,\qquad
 \mathsf S_{Z,\mathrm{in}}=(I_{m_{Z,\mathrm{in}}}\ \ 0),\qquad
 \mathsf S_{X,\mathrm{out}}=(0\ \ I_{r_M}),\qquad
 \mathsf S_{Z,\mathrm{out}}=0,
\]
where \(\mathsf S_{X,\mathrm{out}}\) selects the \(H_M\) rows of \(H_X\).
The row and column orders in Eq.~\eqref{eq:surgery-mw-deformed-checks}
give the input and output check blocks of the framework with
identity permutations. In particular, the retained \(X\)-check
syndrome inferred from the common record and added-qubit readout
is the top \(m_{X,\mathrm{in}}\) entries of \(s_{Z,\mathrm{con}}\) plus
\(Tx_{\mathrm{add}}\).

 \emph{Two-stage boundary decoding.} Apply the bulk decoder of
Eq.~\eqref{eq:extraction-output-bulk-estimate}. Write \(s_{\tau,\mathrm{con}}^{\mathrm{bulk}}\) for the common
syndrome in Pauli sector \(\tau\) after bulk decoding, as in
Lemma~\ref{lem:extraction-effective-endpoint-path}. Set
\(x_{\mathrm{add}}^{\mathrm{bulk}}:=x_X^{\mathrm{bulk}}|_{Q_{\mathrm{add}}}\).

Use the fixed minimum-weight decoders \(D_H\) from
Definition~\ref{def:minimum-weight-decoder}. The first stage decodes
the added-qubit \(Z\) errors at both boundaries using \(H_M\). The
second stage decodes the input errors on the original block. In the
\(Z\) sector, it first removes the syndrome contribution of the
input estimate on the added qubits.

For the input \(Z\) sector, write a syndrome of \(H_X\) as
\(\binom{u}{v}\), with \(u\in\mathbb F_2^{m_{X,\mathrm{in}}}\)
and \(v\in\mathbb F_2^{r_M}\) indexing the original and added
check rows, respectively. Define
\[
 D^{\mathrm{bd}}_{Z,\mathrm{in}}\!\binom{u}{v}
   :=\binom{a}{b},\qquad
 b:=D_{H_M}(v),\qquad a:=D_{H_{X,\mathrm{in}}}(u+Tb).
\]
The remaining decoders act on their respective selected syndromes
\(\sigma\) as
\[
 D^{\mathrm{bd}}_{X,\mathrm{in}}(\sigma)
   :=\binom{D_{H_{Z,\mathrm{in}}}(\sigma)}{0},\qquad
 D^{\mathrm{bd}}_{Z,\mathrm{out}}(\sigma)
   :=\binom{0}{D_{H_M}(\sigma)},\qquad
 D^{\mathrm{bd}}_{X,\mathrm{out}}(0):=0.
\]
In Eq.~\eqref{eq:extraction-output-two-stage-estimates}, these
choices give
\begin{equation}
 \begin{aligned}
 \widehat e_{Z,0}
   &=\binom{\widehat p_Z}{\widehat b_{Z,0}}
     =D^{\mathrm{bd}}_{Z,\mathrm{in}}(s_{Z,\mathrm{con}}^{\mathrm{bulk}}),\\
 \widehat e_{Z,d_T}
   &=\binom{0}{\widehat b_{Z,d_T}}
     =D^{\mathrm{bd}}_{Z,\mathrm{out}}\!
         \left(\mathsf S_{X,\mathrm{out}}s_{Z,\mathrm{con}}^{\mathrm{bulk}}
               +H_Mx_{\mathrm{add}}^{\mathrm{bulk}}\right),\\
 \widehat e_{X,0}
   &=\binom{\widehat p_X}{0}
     =D^{\mathrm{bd}}_{X,\mathrm{in}}\!\left(\gamma_1s_{X,\mathrm{con}}^{\mathrm{bulk}}\right),
 \qquad \widehat e_{X,d_T}=0.
 \end{aligned}
 \label{eq:surgery-mw-boundary-decoder}
\end{equation}
The original check matrices have full row rank, and \(H_M\)
inherits full row rank from the block \((0\ \ H_M)\) of \(H_X\).
Thus every syndrome passed to these decoders is consistent. For
the input \(Z\) sector, \(H_Mb=v\) and \(H_{X,\mathrm{in}}a=u+Tb\)
give \(H_X\binom{a}{b}=\binom{u}{v}\). For the other pairs, the
selected matrices are \((H_{Z,\mathrm{in}}\ \ 0)\),
\((0\ \ H_M)\), and the matrix with no rows, respectively. The
displayed decoders solve their syndrome equations directly. Every
minimum-weight decoding step returns zero on zero syndrome, so
all four boundary decoders satisfy
Eq.~\eqref{eq:extraction-boundary-decoder-requirements}. The
validity proof uses the minimum weight of the added-qubit
estimates for their \(H_M\) syndromes and the minimum weight of
the original-block estimates for their respective syndromes.

\emph{Feedback and logical outcome.} Use
Eq.~\eqref{eq:extraction-boundary-updated-records} to compute the
corrected pair \((\widetilde s_{\mathrm{con}},\widetilde x)\), and put
\(\widetilde x_{\mathrm{add}}:=\widetilde x_X|_{Q_{\mathrm{add}}}\).
The input boundary equations give \(\widetilde s_{Z,\mathrm{con}}=0\)
and \(\gamma_1\widetilde s_{X,\mathrm{con}}=0\). The readout update gives
\[
 \widetilde x_{\mathrm{add}}=x_{\mathrm{add}}^{\mathrm{bulk}}+\widehat b_{Z,0}+\widehat b_{Z,d_T}.
\]

On \(\mathsf{Rec}^{\operatorname{id}}\), \(s_{Z,\mathrm{con}}=0\).
The inferred output syndromes of the original \(X\) and \(Z\)
checks are \(Tx_{\mathrm{add}}\) and \(0\), respectively.
Take \(\varphi_X(s_{\mathrm{con}},x)=0\) and set
\(\varphi_Z(s_{\mathrm{con}},x)=z(x_{\mathrm{add}})\) for
\(x_{\mathrm{add}}\in\operatorname{im}H_G\), and
\(D_{H_{X,\mathrm{in}}}(Tx_{\mathrm{add}})\) otherwise.
Both choices solve the output syndrome equation. Evaluate these
functions on \((\widetilde s_{\mathrm{con}},\widetilde x)\) for
the ideal-gadget factor in
Eq.~\eqref{eq:extraction-three-part-feedback}.
The \(Z\)-check record is \(s_{X,\mathrm{con}}\), so take
\(\omega^{\operatorname{id}}(s_{\mathrm{con}},x):=LR\gamma_2s_{X,\mathrm{con}}\). The reported outcome is then
\begin{equation}
 \omega(\mu)=LR\gamma_2\widetilde s_{X,\mathrm{con}}.
 \label{eq:surgery-mw-decoded-logical-outcome}
\end{equation}
The intended instrument is \(\{\mathcal M_{\alpha,b}\}_b\) of
Eq.~\eqref{eq:surgery-mw-logical-instrument}, with Kraus operators
\(K_{\mathtt M,b}=\Pi_{\alpha,b}\).
On an ideal record possible on the original codespace, all bulk
and boundary estimates are zero. The ideal-action identity in
Proposition~\ref{prop:surgery-mw-ideal-instrument} therefore verifies
Eq.~\eqref{eq:extraction-ideal-path-encoding-condition}.

The gauge and auxiliary factor contains \(G_{s,x}\), the added-qubit
reset bras and readout kets, and the check-ancilla operators.
Trace preservation and \(W_{\mathrm{in}}^\dagger W_{\mathrm{in}}=I\), followed by restriction
to each nonzero outcome projector \(\Pi_{\alpha,b}\), give
\[
 \sum_{\mu:\,\omega(\mu)=b}\ \sum_{\boldsymbol\alpha}
 B_{\mu,\boldsymbol\alpha}^\dagger B_{\mu,\boldsymbol\alpha}
       =\mathbb I_{Q_{\mathrm G,\mathrm{in}}\sqcup Q_{\mathrm{add}}\sqcup Q_{\mathrm A}}.
\]
This is Eq.~\eqref{eq:extraction-ideal-outcome-normalization}.
Since every \(\Pi_{\alpha,b}\) is nonzero, this normalization ensures
that each \(b\) occurs on some ideal leaf and that \(\omega\)
is surjective.

Denote the circuit by \(\mathfrak C_{\mathrm{surg}}(d_T)\).
Its physical support is
\(Q_{\mathrm P}\sqcup Q_{\mathrm A,X}\sqcup Q_{\mathrm A,Z}\),
and both auxiliary interfaces have support
\(Q_{\mathrm{add}}\sqcup Q_{\mathrm A}\).
The circuit has depth \(d_TD_{\mathrm{round}}+3\) for
\(Q_{\mathrm{add}}\ne\varnothing\), counting one layer each for
initialization, readout, and feedback. For \(Q_{\mathrm{add}}=\varnothing\)
only the feedback layer remains outside the extraction rounds.
Evaluate \(D_{\mathrm{round}}\) for the deformed checks.

Fig.~\ref{fig:revised-code-surgery}(a) shows the original data
block, the deformed working code with added data qubits, and the retained
output block. In Fig.~\ref{fig:revised-code-surgery}(b), the two-stage decoder uses the
syndrome and readout records to determine the logical measurement
outcome and the single layer of Pauli feedback on the retained block.

\begin{figure}[tbp]
  \centering
  \includegraphics[width=\linewidth,height=0.67\textheight,keepaspectratio]{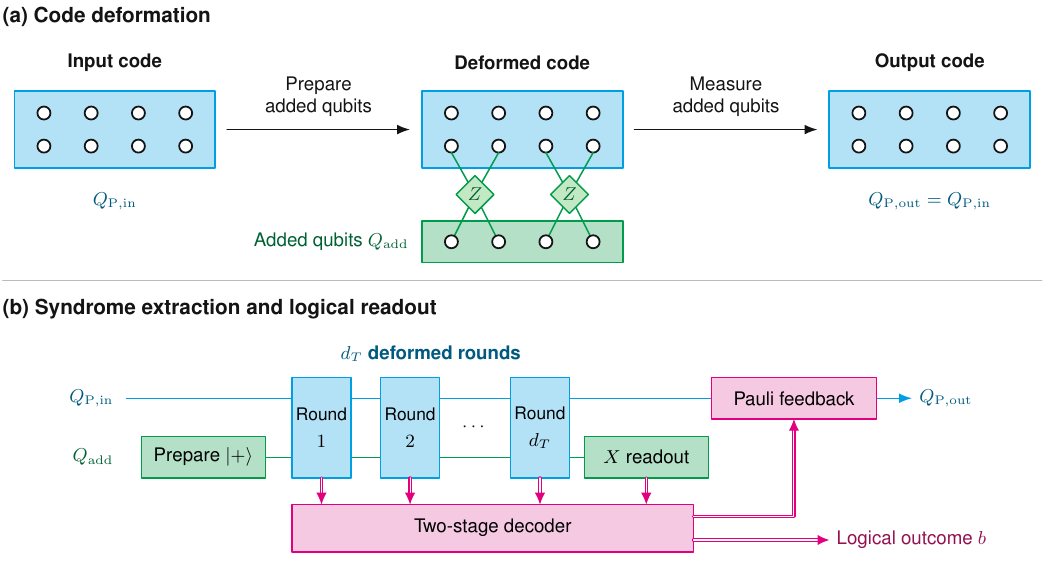}
  \caption{%
Code surgery for nondestructive logical $Z$ measurements.
(a) The deformed code combines the original data block $Q_{\mathrm P,\mathrm{in}}$
with the added qubits $Q_{\mathrm{add}}$. The diamonds illustrate $Z$ checks acting on both sets.
After the added qubits are measured, the original data block is retained as the output $Q_{\mathrm P,\mathrm{out}}$.
(b) The circuit prepares the added qubits in $|+\rangle$, performs $d_T$ rounds of
syndrome extraction on the deformed code, and measures the added qubits in the $X$ basis.
The two-stage decoder uses the syndrome and readout records to determine the logical outcome
$b=\omega(\mu)$ and the Pauli feedback on the retained block.
}\label{fig:revised-code-surgery}
\end{figure}

\subsubsection{Boundary allowances and validity}

Use \(G_{\mathrm{adj}}[H_\tau^{\mathrm{ext}}]\) with
\(H_\tau^{\mathrm{ext}}\) constructed from the deformed check matrices
as in Eq.~\eqref{eq:extraction-completed-check-matrix}. Use the bulk witness construction of
Eq.~\eqref{eq:extraction-bulk-witness-family} with
\begin{equation}
 d^{\mathrm{bulk}}=\min\{d_{\mathrm{in}},d_R,d_T\}.
 \label{eq:surgery-mw-protected-bulk-distance}
\end{equation}

By Eq.~\eqref{eq:surgery-mw-ordinary-distance},
\(d\ge\min\{d_{\mathrm{in}},d_R\}\), so this choice satisfies
Eq.~\eqref{eq:extraction-bulk-effective-distance}. By
Lemma~\ref{lem:extraction-boundary-completion-density}, each
flattened component has weight less than \(d^{\mathrm{bulk}}\),
hence less than \(d_R\). This bound allows the added-qubit part
of each zero-syndrome component in the \(Z\) sector to be lifted
using Eq.~\eqref{eq:surgery-mw-bounded-pair}.

For the two boundaries take
\[
 \beta_{\mathrm{in}}=\tfrac14(1/2-c),
 \qquad \beta_{\mathrm{out}}=\tfrac14 c.
\]
At each boundary write the effective vector as \((a,b)\) on
\(Q_{\mathrm P}\).
In the \(X\) sector its action on the original block is
specified by \(a\). Use as the \(X\)-sector allowance family
\(\mathcal B_{\mathrm{in}}(\beta_\theta)\) on the original-qubit coordinates
of the effective boundary copy.

In the \(Z\) sector the added-qubit estimate removes the
\(H_M\) syndrome of \(b\). At both boundaries, use the graph
\(G_{\mathrm{adj}}[H_{\partial}]\) on
\(Q_{\mathrm P}\sqcup Q_{\mathrm P,\mathrm{in}}'\), where
\(Q_{\mathrm P,\mathrm{in}}'\) is a disjoint copy of the original
block. The coordinates in \(Q_{\mathrm P,\mathrm{in}}\) and
\(Q_{\mathrm{add}}\) carry \(a\) and \(b\), respectively, and the
copy carries the resulting original-code representative.
The check matrix is
\begin{equation}
 H_{\partial}=
 \begin{pmatrix}
    0&H_M&0\\
    H_{X,\mathrm{in}}&T&H_{X,\mathrm{in}}
 \end{pmatrix}.
 \label{eq:surgery-mw-witness-vertices}
\end{equation}
Let \(h:=\min\{d_{\mathrm{in}},d_R\}\) and
\(G_\partial:=G_{\mathrm{adj}}[H_\partial]\). For
\(B\subseteq Q_{\mathrm P,\mathrm{in}}\), let \(B'\subseteq Q_{\mathrm P,\mathrm{in}}'\)
be its copy. Define
\begin{equation}
 \begin{aligned}
 \mathscr L
 &:=\bigcup_{\substack{U\in\operatorname{Conn}(G_\partial)\\|U|\ge h}}
       \{T\subseteq U\cap Q_{\mathrm P}:
                                    |T|=\lceil |U|/4\rceil\},\\
 \mathscr A_\theta
 &:=\bigcup_{B\in\mathcal B_{\mathrm{in}}(\beta_\theta)}
       \ \bigcup_{R\in\operatorname{CO}_{G_\partial}(B')}
       \{T\subseteq R\cap Q_{\mathrm P}:
                                    |T|=\lceil |R|/4\rceil\}.
 \end{aligned}
 \label{eq:surgery-mw-transfer-support-families}
\end{equation}
The family \(\mathscr L\) excludes large transfer components at both
boundaries. The family
\(\mathscr A_\theta\) tests whether the resulting original-code
representative contains a bad support at density \(\beta_\theta\).
In the boundary coordinates of the spacetime graph the families are
\begin{equation}
 \mathcal B_{X,\theta}^{\partial}
   =\{B^\theta:B\in\mathcal B_{\mathrm{in}}(\beta_\theta)\},
 \qquad
 \mathcal B_{Z,\theta}^{\partial}
   =\{B^\theta:B\in\mathscr L\cup\mathscr A_\theta\}.
 \label{eq:surgery-mw-boundary-allowance-families}
\end{equation}
Here \(B^\theta\) is the copy of \(B\) in
\(Q_{t_\theta}^{\mathrm{eff}}\) defined in
Subsubsection~\ref{subsubsec:extraction-boundary-witnesses}.
At each boundary the test is the support-avoidance condition
\eqref{eq:extraction-boundary-allowance-implication}.

Use the general bulk and boundary families in
Eqs.~\eqref{eq:extraction-bulk-witness-family}
and~\eqref{eq:extraction-graph-boundary-witness-family}, with
bulk distance \(d^{\mathrm{bulk}}\) and the boundary
allowance families above. The path and canonical
bad families are those of Eq.~\eqref{eq:extraction-physical-bad-support-family}:
\begin{equation}
 \mathcal B_{\mathrm{surg},\mu}=\mathcal B_{\mathfrak C,\mu},
 \qquad \mathcal B_{\mathrm{surg}}=\mathcal B_{\mathfrak C}.
 \label{eq:surgery-mw-circuit-bad-supports}
\end{equation}
The gadget data are
\begin{equation}
 G_{\mathrm{surg}}(d_T;c)
 :=(\mathfrak C_{\mathrm{surg}}(d_T),\operatorname{ctype}_{\mathrm{in}},
      \operatorname{ctype}_{\mathrm{out}},\mathcal B_{\mathrm{surg}}).
 \label{eq:surgery-mw-gadget-tuple}
\end{equation}

The transfer proof combines the lifting bound in
Eq.~\eqref{eq:surgery-mw-bounded-pair} with the minimum-weight
comparisons in Eqs.~\eqref{eq:primitive-half-density}
and~\eqref{eq:primitive-restricted-minimum-weight}.
These bounds control the estimates on the added qubits and the
corrections from \(D_{H_{X,\mathrm{in}}}\) on the original block.

\begin{lemma}[Transfer of effective boundary errors]
\label{lem:surgery-mw-boundary-transfer}

At a boundary \(\theta\), suppose the circuit-only effective errors
avoid the families in Eq.~\eqref{eq:surgery-mw-boundary-allowance-families}.
For the \(Z\)-sector vector \(\binom{a}{b}\), let \(\widehat b\)
be any minimum-weight vector with
\(H_M\widehat b=H_Mb\), and put
\(v=b+\widehat b\).
Let \(a_X^\theta\) be the original part of the \(X\)-sector
effective vector on that boundary. Define
\begin{equation}
 r_X^\theta:=a_X^\theta,\qquad
 r_Z^\theta:=D_{H_{X,\mathrm{in}}}(H_{X,\mathrm{in}}a+Tv).
 \label{eq:surgery-mw-effective-residual-errors}
\end{equation}
For every such choice of \(\widehat b\),
\(v\in\operatorname{im}H_G\), both representative supports
avoid \(\mathcal B_{\mathrm{in}}(\beta_\theta)\), and \(Z(a+z(v)+r_Z^\theta)\)
acts on the encoded image of each logical outcome projector
\(\Pi_{\alpha,b_{\mathrm L}}\otimes\mathbb I_{Q_{\mathrm G,\mathrm{in}}}\) as
the logical identity tensored with a gauge unitary. Here the
logical identity acts on the \(b_{\mathrm L}\)-eigenspace.
\end{lemma}
\begin{proof}

In the \(X\) sector, Eq.~\eqref{eq:surgery-mw-boundary-allowance-families}
gives \(\operatorname{supp}(r_X^\theta)\in
\operatorname{Avoid}_{Q_{\mathrm P,\mathrm{in}}}(\mathcal B_{\mathrm{in}}(\beta_\theta))\). For \(Z\), each component of \(\operatorname{supp}(v)\) in
\(G_{\mathrm{adj}}[H_M]\) has zero \(H_M\) syndrome and contains
at least half its vertices in \(\operatorname{supp}(b)\) by
Eq.~\eqref{eq:primitive-half-density}. Its edges are in the
boundary graph, so avoiding \(\mathscr L\) makes it
smaller than \(h\). Lift each such component by
Eq.~\eqref{eq:surgery-mw-bounded-pair} and sum the lifts. This
gives \(v\in\operatorname{im}H_G\). Hence the vector
\(a+z(v)\) has syndrome \(H_{X,\mathrm{in}}a+Tv\).

Each support component \(U\) of \(\left(\begin{smallmatrix}a\\v\\r_Z^\theta\end{smallmatrix}\right)\) in
the boundary graph has zero \(H_\partial\) syndrome. Let
\(a_U,v_U,r_U\) be its restrictions. The \(v_U\) block is a
union of whole \(H_M\) components. By summing the vectors from Eq.~\eqref{eq:surgery-mw-bounded-pair}
for those components, choose \(u_U\) with
\(H_Gu_U=v_U\) and \(|S^{\T}u_U|\le |v_U|\).
Then \(a_U+S^{\T}u_U\) has the same \(H_{X,\mathrm{in}}\) syndrome as \(r_U\)
and weight at most \(|a_U|+|v_U|\).
Equations~\eqref{eq:primitive-restricted-minimum-weight}
and~\eqref{eq:primitive-half-density} imply
\[
 |U|\le 2(|a_U|+|v_U|)
       \le4|\operatorname{supp}\binom{a}{b}\cap U|.
\]
The support intersection uses the first two graph blocks.
Thus \(|U|<h\) by avoidance of \(\mathscr L\).
If \(\operatorname{supp}r_Z^\theta\) contained
\(B\in\mathcal B_{\mathrm{in}}(\beta_\theta)\), its support on \(Q_{\mathrm P,\mathrm{in}}'\)
would contain the copy of \(B\). The union of the components
meeting that copy would be a cluster cover \(R\).
The same density bound summed over those disjoint components
would give a member of \(\mathscr A_\theta\) contained in the
effective support. It follows that \(r_Z^\theta\) avoids
\(\mathcal B_{\mathrm{in}}(\beta_\theta)\).

The vector \(r_U+a_U+S^{\T}u_U\) has zero original syndrome and
weight at most \(|U|<d_{\mathrm{in}}\). By the specified-logical distance it
acts trivially on the logical qubits. The difference between
\(w(v)\) and \(\sum_U u_U\) lies in \(\ker H_G\). By
Eqs.~\eqref{eq:surgery-mw-compatibility-checks} and~\eqref{eq:surgery-mw-compatibility}, its image under \(S^{\T}\)
has zero original syndrome and commutes with every unmeasured
logical \(X\) operator. Its logical \(Z\) action is therefore a
product of measured logical \(Z\) operators. On outcome
\(b_{\mathrm L}\), this product contributes its eigenvalue, leaving
only the gauge action of \(Z(a+z(v)+r_Z^\theta)\) on that branch.
\end{proof}

\emph{Validity for the collection of restricted path operators.} Fix the collection in Definition~\ref{def:extraction-good-path-operator}
under the avoidance assumptions of
Definition~\ref{def:extraction-endpoint-witnesses}. Let
\[
 J:=\left\{j\in\{\mathrm l,\mathrm r\}:
   \begin{array}{l}
   \exists\,\boldsymbol\alpha,\,
      E_{\mathrm{in}}^{(j)}\in\operatorname{Pauli}(F_{\mathrm{in}})
      \text{ such that}\\[2pt]
   K^{\operatorname{Pauli},(j)}_{\mu,\boldsymbol\alpha}
     \bigl(E_{\mathrm{in}}^{(j)}W_{\mathrm{in}}
        \otimes\mathbb I_{Q_{\mathrm{add}}\sqcup Q_{\mathrm A}}\bigr)\ne0
   \end{array}
  \right\}.
\]
For each \(j\in J\), work with an operator satisfying this condition
and suppress \(j\) on its binary vectors. Write \(p_\tau\) for the incoming vector on \(Q_{\mathrm P,\mathrm{in}}\)
and \(\binom{a_\tau^\theta}{b_\tau^\theta}\) for
\(e_{\tau,t_\theta}^{\mathrm{eff}}(g_\tau^{(j)})\) in original and
added coordinates.  Apply
Lemma~\ref{lem:extraction-effective-endpoint-path} with the boundary
decoders specified above.
Equation~\eqref{eq:extraction-effective-boundary-syndromes}
gives the syndromes in Eq.~\eqref{eq:surgery-mw-boundary-decoder}.

The first boundary decoding stage gives minimum-weight
\(H_M\) estimates at both boundaries. The selected syndrome equations
give \(H_M\widehat b_{Z,t_\theta}=H_M b_Z^\theta\), since the
\(H_M\) rows act only on the added qubits. Applying the transfer
lemma gives \(v_\theta:=b_Z^\theta+\widehat b_{Z,t_\theta}\in\operatorname{im}H_G\).
The original input estimates have syndromes
\[
 H_{\operatorname{dual}(\tau),\mathrm{in}}\widehat p_\tau
 =H_{\operatorname{dual}(\tau),\mathrm{in}}
                       (p_\tau+r_\tau^{\mathrm{in}}).
\]
For \(X\) this uses the original \(Z\)-check rows. For \(Z\)
it follows from
\(H_{X,\mathrm{in}}(p_Z+a_Z^{\mathrm{in}})+Tv_{\mathrm{in}}\)
and the definition of \(r_Z^{\mathrm{in}}\).
By Lemma~\ref{lem:surgery-mw-boundary-transfer}, the representative
support \(\operatorname{supp}(r_\tau^{\mathrm{in}})\) avoids
\(\mathcal B_{\mathrm{in}}(\beta_{\mathrm{in}})\)  for the chosen added-qubit estimate. Since \(c+\beta_{\mathrm{in}}<1/2\),
Eq.~\eqref{eq:primitive-density-union} makes
\(F_{\mathrm{in}}\cup\operatorname{supp}(r_\tau^{\mathrm{in}})\)
avoid \(\mathcal B_{\mathrm{in}}(1/2)\). Both \(\widehat p_X\) and \(\widehat p_Z\)
are minimum-weight corrections for their stated syndromes, so the
argument of Proposition~\ref{prop:qldpc-code-type-validity} gives
\begin{equation}
 \widehat p_\tau+p_\tau+r_\tau^{\mathrm{in}}
                              \in\ker H_{\operatorname{dual}(\tau),\mathrm{in}}\cap\ker L_{\operatorname{dual}(\tau),\mathrm{in}}.
 \label{eq:surgery-mw-input-corrected}
\end{equation}

Write \(t_\tau^{(j)}=\binom{u_\tau}{v_\tau}\)
in original and added coordinates, using
Eq.~\eqref{eq:extraction-flattened-bulk-residual}. The residual commutes with
the deformed checks. Its added-qubit \(Z\) vector \(v_Z\) shifts
the final \(X\)-basis readout by \(v_Z\). For each extended component
\(C\) in the \(Z\) sector, the added part of \(\phi_Z(\mathbf1_C)\)
has zero \(H_M\) syndrome and weight less than \(d_R\).
The \((d_R,S)\) condition lifts each such part, so \(v_Z\in\operatorname{im}H_G\) after summing
the components.

To identify the ideal branch, commute the incoming and initial
effective Pauli operators through the check projectors in
Eq.~\eqref{eq:extraction-effective-endpoint-path}. The bulk residual
commutes with those projectors. On the added qubits, only \(Z\)
errors shift the \(X\)-basis readout. Commuting the effective endpoint
Pauli operators and the bulk residual through that readout gives the
true records of the branch. Express their differences from the
corrected pair using Eq.~\eqref{eq:extraction-boundary-updated-records}.
In particular, the true \(Z\)-check record and \(X\)-basis readout are
\begin{align}
 s_{X,\mathrm{con}}^{\mathrm{true}}
  &=\widetilde s_{X,\mathrm{con}}
     +H_Z\binom{p_X+a_X^{\mathrm{in}}+\widehat p_X}
                           {b_X^{\mathrm{in}}},
      \nonumber\\
 x_{\mathrm{add}}^{\mathrm{true}}&=\widetilde x_{\mathrm{add}}+v_{\mathrm{in}}+v_{\mathrm{out}}+v_Z.
 \label{eq:surgery-mw-path-operator-commutation}
\end{align}
The true records specify a branch with nonzero action on the
original codespace. The commutation changes only the Pauli factors,
readout kets and record labels, so a zero ideal data branch would give
a zero restricted path operator. Therefore
\(x_{\mathrm{add}}^{\mathrm{true}}\in\operatorname{im}H_G\) by the ideal-branch
argument, and \(v_\theta\in\operatorname{im}H_G\) together with \(v_Z\in\operatorname{im}H_G\)
gives \(\widetilde x_{\mathrm{add}}\in\operatorname{im}H_G\) as well.
The reported outcome agrees with the ideal one:
\[
 b_j=LR\gamma_2s_{X,\mathrm{con}}^{\mathrm{true}}=\omega(\mu).
\]
Indeed, Eq.~\eqref{eq:surgery-mw-record-identities} reduces the shift
of the logical bits to \(L(p_X+a_X^{\mathrm{in}}+\widehat p_X)\),
which vanishes by \(r_X^{\mathrm{in}}=a_X^{\mathrm{in}}\),
\(L=\alpha L_{Z,\mathrm{in}}\), and Eq.~\eqref{eq:surgery-mw-input-corrected}.

After factoring out the corrected ideal branch, the output Pauli
operator on the retained block has \(X\) and \(Z\) vectors
\begin{align}
 &p_X+\widehat p_X+a_X^{\mathrm{in}}+a_X^{\mathrm{out}}+u_X,
       \nonumber\\
 &p_Z+\widehat p_Z+a_Z^{\mathrm{in}}+a_Z^{\mathrm{out}}
                        +z(v_{\mathrm{in}})+z(v_{\mathrm{out}})+u_Z+z(v_Z).
 \label{eq:surgery-mw-path-operator-residual}
\end{align}
By linearity of \(z\) and Eq.~\eqref{eq:surgery-mw-path-operator-commutation},
\(z(v_{\mathrm{in}})+z(v_{\mathrm{out}})+z(v_Z)=z(\widetilde x_{\mathrm{add}})+z(x_{\mathrm{add}}^{\mathrm{true}})\).
This is the difference between the two \(Z\)-feedback vectors.

For the residual \(X\) part, \(H_Z\binom{u_X}{v_X}=0\)
gives \(H_{Z,\mathrm{in}}u_X=0\) and, by the record identities, \(Lu_X=0\).
The deformed logical test gives \(\delta L_{Z,\mathrm{in}}u_X=0\). The rows of
\(\alpha\) and \(\delta\) span the original logical coordinates by
\(\alpha_\perp\alpha^{\T}=0\) and \(\alpha_\perp\delta^{\T}=I_{k-q}\), so \(L_{Z,\mathrm{in}}u_X=0\).
Thus the retained \(X\) residual acts only on the original gauge qubits.

For the \(Z\) part, the checks give \(H_{X,\mathrm{in}}u_Z=Tv_Z\), \(H_Mv_Z=0\), and
the test using \(L_X\) gives \(\alpha_\perp L_{X,\mathrm{in}}u_Z=\beta v_Z\).
Using \(z(v_Z)\) from the linear frame and Eqs.~\eqref{eq:surgery-mw-compatibility-checks} and~\eqref{eq:surgery-mw-compatibility},
we obtain \(H_{X,\mathrm{in}}(u_Z+z(v_Z))=0\) and \(\alpha_\perp L_{X,\mathrm{in}}(u_Z+z(v_Z))=0\).
Its logical action is therefore a product of measured \(Z\)
operators. On the reported branch this contributes a phase and
leaves a gauge operator. Include both residual gauge actions in
the gauge and auxiliary factor.

In the \(X\) sector, the vector left after removing
\(r_X^{\mathrm{out}}=a_X^{\mathrm{out}}\) is the sum of the
corrected input vector and \(u_X\). In the \(Z\) sector,
removing \(r_Z^{\mathrm{out}}\) leaves the corrected input
vector, the two transfer differences from
Lemma~\ref{lem:surgery-mw-boundary-transfer}, and the retained bulk
vector \(u_Z+z(v_Z)\). On the \(b_j\)-eigenspace all these terms
act as the logical identity with a gauge action, including any phase
from the measured logical \(Z\) operators. Absorb these actions
into \(B_{\mu,\boldsymbol\alpha,P}^{(j)}\) to obtain
\begin{equation}
 \begin{aligned}
 &K^{\operatorname{Pauli},(j)}_{\mu,\boldsymbol\alpha}
       \bigl(P(p_X,p_Z)W_{\mathrm{in}}\otimes\mathbb I_{Q_{\mathrm{add}}\sqcup Q_{\mathrm A}}\bigr)\\
 &\quad=\bigl(P(r_X^{\mathrm{out}},r_Z^{\mathrm{out}})W_{\mathrm{in}}
                  \otimes\mathbb I_{Q_{\mathrm{add}}\sqcup Q_{\mathrm A}}\bigr)
           \bigl(\Pi_{\alpha,\omega(\mu)}\otimes B_{\mu,\boldsymbol\alpha,P}^{(j)}\bigr).
 \end{aligned}
 \label{eq:surgery-mw-good-history-normal-form}
\end{equation}

The factor \(B_{\mu,\boldsymbol\alpha,P}^{(j)}\) acts on the
joint gauge and auxiliary register. It includes the residual
gauge action and the scalar phase, reset bras, recorded readout
kets, and check-ancilla operators. This is the factorization in
Eq.~\eqref{eq:extraction-paired-boundary-normal-form}, with
\(b_j=\omega(\mu)\). At the fixed leaf \(\mu\), the added-qubit
output estimate depends only on its syndrome, hence only on the
effective output error on that side whenever the member is nonzero.
Thus \(r_{\tau,j}^{\mathrm{out}}\), the representative
\(r_\tau^{\mathrm{out}}\) on side \(j\), is independent of the
incoming Pauli operator and the Kraus indices. In Definition~\ref{def:extraction-good-path-operator}, take
\[
 E_{\mathrm{out}}^{\mathrm{eq},(j)}
    :=P(r_{X,j}^{\mathrm{out}},r_{Z,j}^{\mathrm{out}})
\]
for each \(j\in J\). This is the output error in the factorization
above, so the equivalence uses the identity. For \(j\notin J\), take
\(E_{\mathrm{out}}^{\mathrm{eq},(j)}=\mathbb I_{Q_{\mathrm P,\mathrm{in}}}\).
Use the common support
\begin{equation}
 F_{\mathrm{out}}
   =\bigcup_{j\in J}
        \ \bigcup_{\tau\in\{X,Z\}}
             \operatorname{supp}(r_{\tau,j}^{\mathrm{out}}).
 \label{eq:surgery-mw-output-avoiding-support}
\end{equation}
By the transfer lemma, each of the at most four supports avoids
\(\mathcal B_{\mathrm{in}}(\beta_{\mathrm{out}})\). Their union avoids
\(\mathcal B_{\mathrm{in}}(c)\) by
Eq.~\eqref{eq:primitive-density-union} and
\(4\beta_{\mathrm{out}}=c\). This verifies
Definition~\ref{def:extraction-good-path-operator} for the entire collection
and hence the boundary allowance condition.

Theorem~\ref{thm:extraction-gadget-validity} applies directly to the
circuit, boundary decoders, bulk distance, and allowance families
specified above. It gives a fault-tolerant gate gadget for the
nondestructive logical measurement \(\{\mathcal M_{\alpha,b}\}_b\). The
fixed schedule gives branch-location equivalences by
Proposition~\ref{prop:extraction-location-branch-equivalences}.

\subsubsection{Logical error probability bounds}

Use the response bounds of
Eq.~\eqref{eq:extraction-general-response-bounds}, evaluated for
the surgery circuit. Take \(q_{\mathrm{eff}}\) from
Eq.~\eqref{eq:extraction-effective-noise} with these response bounds.
Let \(\Delta\ge1\) bound the maximum degrees of
\(G_{\mathrm{adj}}[H_X^{\mathrm{ext}}]\),
\(G_{\mathrm{adj}}[H_Z^{\mathrm{ext}}]\),
\(G_{\mathrm{adj}}[H_\partial]\), and the boundary-code graphs
\(G_{\mathrm{adj}}[H_{\tau,\mathrm{in}}]\) for \(\tau\in\{X,Z\}\).
Row and column weight bounds for the check matrices give
a uniform such bound. Let \(N_{\mathrm{ext}}\) count the vertices
of the two extended spacetime graphs and
\(N_\partial=2n+r_G\) count the vertices of
\(G_{\mathrm{adj}}[H_\partial]\). Define
\[
 y=2e q_{\mathrm{eff}}^{1/4},
 \qquad r_{\mathrm{ext}}=\Delta y,\qquad
 y_\partial=2e y^{1/4},\qquad r_\partial=\Delta y_\partial,
 \qquad \eta_\theta=2e\Delta y_\partial^{\beta_\theta}.
\]
Assume \(r_{\mathrm{ext}}<1\), \(r_\partial<1\), and
\(\eta_{\mathrm{in}},\eta_{\mathrm{out}}<1\). These inequalities
also give \(0\le y\le y_\partial<1\). In the direct boundary estimate
\eqref{eq:extraction-direct-endpoint-bound}, the \(X\)-sector
sum of \(y^{|B|}\) is at most
\(2n\eta_\theta^{d_{\mathrm{in}}}/(1-\eta_\theta)\) by the CSS support count in
the proof of Corollary~\ref{cor:extraction-endpoint-probability-bound}
and \(y\le y_\partial\).

\emph{Counting the transferred boundary supports.} For the \(Z\) sector, the connected-set count on the boundary
graph gives
\[
 \sum_{B\in\mathscr L} y^{|B|}
      \le N_\partial\frac{r_\partial^{h}}{1-r_\partial}.
\]
For \(B\in\mathcal B_{\mathrm{in}}(\beta_\theta)\) of size \(b\), its copy
in \(Q_{\mathrm P,\mathrm{in}}'\) has at most \(e^{b-1}(e\Delta)^{m-b}\)
cluster covers of size \(m\) in \(G_{\mathrm{adj}}[H_\partial]\).
Each cover gives at most \(2^m\) supports \(T\) in
\(\mathscr A_\theta\), with contributions
\(y^{|T|}\le y^{m/4}\).
Summing over \(m\ge b\) gives
\(y_\partial^b/[e(1-r_\partial)]\). Summing this over the CSS
allowance supports gives
\(2n\eta_\theta^{d_{\mathrm{in}}}/[e(1-r_\partial)(1-\eta_\theta)]\).
These are the same connected-set and cluster-cover estimates
as in Theorem~\ref{thm:extraction-separated-error-bound},
now applied to effective boundary coordinates.

The bulk count in Theorem~\ref{thm:extraction-separated-error-bound}
starts at \(d^{\mathrm{bulk}}\) for these witnesses.
Under the hypotheses of Theorem~\ref{thm:extraction-separated-error-bound},
for each positive-probability history ending at the root of the
corresponding layer copy, the conditional probability of a bad executed
occurrence is at most \(\min\{1,\epsilon_{\mathrm{surg}}(p)\}\), where
\begin{equation}
 \begin{aligned}
 \epsilon_{\mathrm{surg}}(p)
 &:= N_{\mathrm{ext}}
       \frac{r_{\mathrm{ext}}^{d^{\mathrm{bulk}}}}
            {1-r_{\mathrm{ext}}}\\
 &\quad+\frac{1}{e(1-r_{\mathrm{ext}})}
      \sum_{\theta\in\{\mathrm{in},\mathrm{out}\}}
      \left[
       N_\partial\frac{r_\partial^h}{1-r_\partial}
       +2n\left(1+\frac{1}{e(1-r_\partial)}\right)
                  \frac{\eta_\theta^{d_{\mathrm{in}}}}{1-\eta_\theta}
      \right].
 \end{aligned}
 \label{eq:surgery-mw-logical-error-bound}
\end{equation}
For inputs satisfying the code-type allowance, avoiding the bad
family guarantees the reported logical outcome and the output
code-type allowance.

\emph{Uniform physical-noise threshold.} To bound the geometric series for small \(p\), set
\(\beta_{\min}=\min\{\beta_{\mathrm{in}},\beta_{\mathrm{out}}\}\).
Choose \(p_{\mathrm{surg}}>0\) so that at \(p=p_{\mathrm{surg}}\)
one has \(y_\partial=(4e\Delta)^{-1/\beta_{\min}}\).
Equivalently,
\[
 p_{\mathrm{surg}}
 =\left[
 \frac{(2e)^{-20}(4e\Delta)^{-16/\beta_{\min}}}{\rho_{\mathrm{prop}}}
 \right]^{\nu_{\mathrm{prop}}}.
\]
For \(0\le p\le p_{\mathrm{surg}}\),
\(r_{\mathrm{ext}},r_\partial,\eta_{\mathrm{in}},\eta_{\mathrm{out}}\)
are all at most \(1/2\). Writing
\[
 t(p):=\tfrac12(p/p_{\mathrm{surg}})^{
                         \beta_{\min}/(16\nu_{\mathrm{prop}})},
\]
each of \(r_{\mathrm{ext}},r_\partial,\eta_{\mathrm{in}},
\eta_{\mathrm{out}}\) is at most \(t(p)\). The denominators
in Eq.~\eqref{eq:surgery-mw-logical-error-bound} are at least
\(1/2\). Since \(d^{\mathrm{bulk}}\le h,d_{\mathrm{in}}\),
\begin{equation}
 \epsilon_{\mathrm{surg}}(p)
 \le 12(N_{\mathrm{ext}}+N_\partial)
       \left[\tfrac12(p/p_{\mathrm{surg}})^{
                    \beta_{\min}/(16\nu_{\mathrm{prop}})}\right]
                       ^{d^{\mathrm{bulk}}}.
 \label{eq:surgery-mw-distance-time-bound}
\end{equation}

For fixed \(c\)
and common bounds \(\Delta,\rho_{\mathrm{prop}},\nu_{\mathrm{prop}}\),
the same \(p_{\mathrm{surg}}\) applies throughout the code family.
In Eq.~\eqref{eq:surgery-mw-logical-error-bound}, the bulk term
is at most \(2N_{\mathrm{ext}}2^{-d^{\mathrm{bulk}}}\).
The boundary terms are \(O(N_\partial 2^{-h}+n2^{-d_{\mathrm{in}}})\).
Since \(d^{\mathrm{bulk}}\le h,d_{\mathrm{in}}\), the full
bound is \(O(N_{\mathrm{ext}}+N_\partial)\,
2^{-d^{\mathrm{bulk}}}\).
Row independence bounds the number of measured checks of each type
by \(n+r_G\),
so \(N_{\mathrm{ext}}=O(d_T(n+r_G))\).
With \(d_T=d_{\mathrm{in}}\), \(d_R=\Omega(d_{\mathrm{in}})\),
and \(\log(n+r_G)=o(d_{\mathrm{in}})\), the conditional failure bound decays
exponentially in \(d_{\mathrm{in}}\).

\endgroup

\subsection{Magic state injection on surface codes}
\label{subsec:surface-code-magic-state-injection}

Surface-code injection prepares a one-qubit state on a corner qubit,
then encodes that state using the triangular initialization of
Ref.~\cite{Li_2015} and repeated syndrome extraction. We call the
corner qubit the seed qubit. The primary physical bad-support family
controls the output code type. The supplementary
bad-support family controls whether the encoded logical state is
the target, as in Definition~\ref{def:noisy-state-preparation-gadget}.

\begingroup
\tcbset{use color stack,lines before break=4}

\subsubsection[Code types and circuit]{Code types and circuit}
Fix integers \(d\ge2\) and \(d_T\ge1\), where \(d_T\) is the
number of complete syndrome-extraction rounds.
Use the square planar patch with  data-qubit set
\begin{equation}
 Q_d=\{(i,j)\in\mathbb Z^2:0\le i,j\le2d-2,\ i+j\equiv0\pmod2\}.
 \label{eq:surface-injection-patch-coordinates}
\end{equation}
An \(X\) check is centered at each point with \(i\) odd and \(j\)
even, and a \(Z\) check at each point with \(i\) even and \(j\)
odd, within the same square. Each check acts on its nearest-neighbor
 data qubits, omitting neighbors outside the square. This is the
\([[2d^2-2d+1,1,d]]\) planar surface code \(\mathcal C_d\)
with \(Q_{\mathrm G}=\varnothing\).
Let \(H_X,H_Z\) be its binary check matrices, with rows labeled
by the corresponding check centers and columns by \(Q_d\).
Write \allowbreak{}\(J_X\) and \allowbreak{}\(J_Z\) for their respective row-label sets.

Use the Pauli convention of Eq.~\eqref{eq:qldpc-pauli-binary-representation}
and the column-vector syndrome equations of the repeated-extraction
framework.
The output code uses the family \(\mathcal B(c)\) of
Eq.~\eqref{eq:qldpc-bad-supports} for \(\mathcal C_d\).
Fix the output logical label \(\ell\), encoding \(W\), minimum-weight
CSS decoder \(D\), ordered syndrome support \(Q_{\mathrm S}\), and
labeling \(\iota\). Identify the seed's two-dimensional Hilbert
space with \(\mathcal H_{\{\ell\}}\), and take
\(0<c_{\mathrm{out}}<1/2\). The boundary code types are
\begin{equation}
 \begin{aligned}
 \operatorname{ctype}_{\mathrm{in}}&:=\operatorname{ctype}_\varnothing,\\
 \operatorname{ctype}_{\mathrm{out}}
   &:=(Q_d,\{\ell\},\varnothing,Q_{\mathrm S},U_D,\mathcal B(c_{\mathrm{out}})).
 \end{aligned}
 \label{eq:surface-injection-interface-code-types}
\end{equation}
Here \(U_D\) is the corresponding reversible decoder.
In the repeated-extraction framework, take
\(Q_{\mathrm P,\mathrm{in}}=\varnothing\),
\(Q_{\mathrm P}=Q_{\mathrm P,\mathrm{out}}=Q_d\), and
\(W_{\mathrm{out}}=W\). The entire physical input is auxiliary.
Let \(\overline X\) apply \(X\) to the qubits on \(i=0\), and let
\(\overline Z\) apply \(Z\) to the qubits on \(j=0\). These logical
Pauli representatives intersect at the seed qubit \(a=(0,0)\).
Choose the fixed encoding so that \(\overline XW=WX\) and
\(\overline ZW=WZ\).
Fix the diagonal assignment in the two-triangle pattern by
\allowbreak{}\begin{equation}
 Q_{\mathrm{init},+}=\{(i,j)\in Q_d:j\ge i\}\setminus\{a\},\qquad
 Q_{\mathrm{init},0}=\{(i,j)\in Q_d:i>j\}.
 \label{eq:surface-injection-triangles}
\end{equation}
Thus the left boundary except \(a\) is prepared in \(|+\rangle\),
and the top boundary except \(a\) in \(|0\rangle\).

 Fix a one-qubit target \allowbreak{}\(\rho_{\mathrm L}\in\mathsf D(\mathbb C^2)\),
which may be a magic state. Reset
\(a\) to \allowbreak{}\(\rho_{\mathrm L}\), every qubit of \allowbreak{}\(Q_{\mathrm{init},+}\) to \(|+\rangle\), and
every qubit of \allowbreak{}\(Q_{\mathrm{init},0}\) to \(|0\rangle\). The ideal preparation
isometry from the corner qubit to the block is
\allowbreak{}\begin{equation}
 W_{\mathrm{init}}:\mathbb C^2\longrightarrow\mathcal H_{Q_d},\qquad
 W_{\mathrm{init}}|\psi\rangle=|\psi\rangle_a
             \otimes|+\rangle_{Q_{\mathrm{init},+}}^{\otimes|Q_{\mathrm{init},+}|}
             \otimes|0\rangle_{Q_{\mathrm{init},0}}^{\otimes|Q_{\mathrm{init},0}|}.
 \label{eq:surface-injection-initial-isometry}
\end{equation}
All resets of the data qubits take place in one layer of single-qubit locations.
Then perform \(d_T\) complete extraction rounds, followed by one
Pauli feedback layer on the data qubits. Use the fixed extraction schedules
of Subsubsection~\ref{subsubsec:extraction-gadget-circuits}.
There is no data-qubit readout.
Let \(D_{\mathrm{round}}\) denote the quantum depth of one complete
check-extraction round in the fixed schedules.

Fig.~\ref{fig:revised-surface-injection}(a) shows the corner seed and
the two-triangle initialization pattern. Panel~(b) shows how repeated
syndrome extraction and decoding determine the final Pauli feedback.

The following identity specifies the ideal preparation on every
syndrome branch.
\begin{proposition}[{Ideal encoding;
initialization pattern from Ref.~\cite{Li_2015}}]
\label{prop:surface-injection-ideal-encoding}
 Let \(s_{\mathrm{con}}=(s_{Z,\mathrm{con}},s_{X,\mathrm{con}})\)
be a consistent full syndrome, with \(s_{\tau,\mathrm{con}}\)
recording checks of type \(\operatorname{dual}(\tau)\). Let
\(\Pi_{s_{\mathrm{con}}}\) be its joint check projector on
\(\mathcal H_{Q_d}\) as in
Eq.~\eqref{eq:extraction-ideal-deformed-round-projector}. Let
\(W:\mathbb C^2\to\mathcal H_{Q_d}\) be an encoding isometry
satisfying \(\overline XW=WX\) and \(\overline ZW=WZ\).
For each \(s_{\mathrm{con}}\), choose a Pauli operator
\(C_{s_{\mathrm{con}}}\) with that syndrome, commuting with both
\(\overline X\) and \(\overline Z\). For that choice there is a scalar
\(\lambda_{s_{\mathrm{con}}}\), independent of the seed state, such that

\allowbreak{}\begin{equation}
 C_{s_{\mathrm{con}}}\Pi_{s_{\mathrm{con}}}W_{\mathrm{init}}
       =\lambda_{s_{\mathrm{con}}}W,\qquad
 C_{s_{\mathrm{con}}}\Pi_{s_{\mathrm{con}}}W_{\mathrm{init}}\rho
 W_{\mathrm{init}}^\dagger\Pi_{s_{\mathrm{con}}}C_{s_{\mathrm{con}}}^\dagger
       =|\lambda_{s_{\mathrm{con}}}|^2W\rho W^\dagger
 \label{eq:surface-injection-ideal-branch}
\end{equation}
for every one-qubit operator \(\rho\). Moreover,
\(\sum_{s_{\mathrm{con}}}|\lambda_{s_{\mathrm{con}}}|^2=1\).
\end{proposition}

The proof tracks the logical operators of the initialization
isometry in Eq.~\eqref{eq:surface-injection-initial-isometry} through
syndrome projection and Pauli feedback. Their intertwining relations
determine the encoded action on each syndrome branch.
\begin{proof}
The boundary initialization gives
\allowbreak{}\(\overline XW_{\mathrm{init}}=W_{\mathrm{init}}X\) and \allowbreak{}\(\overline ZW_{\mathrm{init}}=W_{\mathrm{init}}Z\).
Both physical logical operators commute with \(\Pi_{s_{\mathrm{con}}}\).
Start with  any Pauli operator of syndrome \(s_{\mathrm{con}}\). Multiplication by
\(\overline X\) or \(\overline Z\), as needed, removes its
anticommutation with the two logical operators without changing its
syndrome. This gives \(C_{s_{\mathrm{con}}}\).
The image of \allowbreak{}\(C_{s_{\mathrm{con}}}\Pi_{s_{\mathrm{con}}}W_{\mathrm{init}}\) lies in the zero-syndrome codespace, so
\allowbreak{}\(C_{s_{\mathrm{con}}}\Pi_{s_{\mathrm{con}}}W_{\mathrm{init}}
=WA_{s_{\mathrm{con}}}\) for a two-dimensional matrix \(A_{s_{\mathrm{con}}}\).
The preceding commutation identities give
\(XA_{s_{\mathrm{con}}}=A_{s_{\mathrm{con}}}X\) and
\(ZA_{s_{\mathrm{con}}}=A_{s_{\mathrm{con}}}Z\). A matrix commuting with both Pauli generators is a
scalar multiple of the identity. This proves the first identity,
and multiplication by \(\rho\) and the adjoint proves the second.
Finally,
\allowbreak{}\(\sum_{s_{\mathrm{con}}}W_{\mathrm{init}}^\dagger\Pi_{s_{\mathrm{con}}}W_{\mathrm{init}}=W_{\mathrm{init}}^\dagger W_{\mathrm{init}}=I\) implies the normalization.
Repeated ideal measurements leave each first-round syndrome sector
unchanged, so the same conclusion holds  after all \(d_T\) rounds.
\end{proof}

\subsubsection[Decoding and feedback]{Decoding and feedback}

Use \(\mathcal C_d\) as the working code. The rows of \(H_X,H_Z\)
are independent because there are \(|Q_d|-1\) checks and the code
encodes one qubit. For the working logical generators, take
\(L_X\) and \(L_Z\) to have one row each, given by the support
vectors of \(\overline X\) and \(\overline Z\), respectively. In the input partition of Eq.~\eqref{eq:extraction-boundary-column-partitions},
\(Q_{\mathrm P,\mathrm{in},X}=Q_{\mathrm{init},+}\),
\(Q_{\mathrm P,\mathrm{in},Z}=Q_{\mathrm{init},0}\), and
\(Q_{\mathrm P,\mathrm{in},\mathrm o}=\{a\}\).
Use the boundary selectors of
Eq.~\eqref{eq:extraction-boundary-row-selectors}.
The selector \(\mathsf S_{X,\mathrm{in}}\) keeps the \(X\)-check rows
supported entirely on \(Q_{\mathrm{init},+}\), and
\(\mathsf S_{Z,\mathrm{in}}\) keeps the \(Z\)-check rows supported
entirely on \(Q_{\mathrm{init},0}\). These are the second input row
groups of Eq.~\eqref{eq:extraction-input-check-blocks}, after the
empty input-code row groups. At the output, the first row group
contains all checks. No data qubits are measured, so
\[
 \mathsf S_{X,\mathrm{out}}=\mathsf S_{Z,\mathrm{out}}=0 .
\]

Use the bulk decoder of Eq.~\eqref{eq:extraction-output-bulk-estimate}
and the minimum-weight decoders of the selected boundary matrices in
Eq.~\eqref{eq:extraction-output-two-stage-estimates}.
Thus \(D^{\mathrm{bd}}_{\tau,\mathrm{in}}=D_{\mathsf S_{\operatorname{dual}(\tau),\mathrm{in}}H_{\operatorname{dual}(\tau)}}\)
and \(D^{\mathrm{bd}}_{\tau,\mathrm{out}}(0)=0\). Each selected
matrix has full row rank, including the case of zero rows.
These decoders reproduce the selected syndrome and return zero
at zero syndrome, as required by
Eq.~\eqref{eq:extraction-boundary-decoder-requirements}. The
input-boundary estimate in Pauli sector \(\tau\) is supported on
\(Q_{\mathrm{init},\tau}\), where
\[
 Q_{\mathrm{init},Z}=Q_{\mathrm{init},+}\cup\{a\},\qquad
 Q_{\mathrm{init},X}=Q_{\mathrm{init},0}\cup\{a\}
\]
in the respective Pauli sectors. The selected rows have support there,
so the minimum-weight decoder sets all other coordinates to zero.
The output estimate is zero. Let \(\widetilde s_{\mathrm{con}}\)
be the common corrected syndrome of
Eq.~\eqref{eq:extraction-output-normalized-records}. In
Eq.~\eqref{eq:extraction-three-part-feedback}, take
\(C^{\mathrm{ig}}(s,0)=C_{\widetilde s_{\mathrm{con}}}\)
from Proposition~\ref{prop:surface-injection-ideal-encoding}.
The logical outcome is \(\omega(\mu)=*\).
This specifies \(\mathfrak C_{\mathrm{inj}}(d,d_T)\), including its
fixed quantum schedule and all decoder choices. It uses
\(O(d^2)\) data and check-ancilla qubits and has quantum depth
\(d_T D_{\mathrm{round}}+2\). Its auxiliary output consists of
the check ancillas.

On a nonzero ideal branch, the syndrome is constant across rounds
and is zero on the selected input rows. Hence both decoder
stages return zero estimates, and the feedback is \(C_{s_{\mathrm{con}}}\)
for the common syndrome \(s_{\mathrm{con}}\). Equation~\eqref{eq:surface-injection-ideal-branch}
therefore gives the encoded output for every seed state.
For a mixed seed, the physical reset
\(X\mapsto\operatorname{Tr}(X)\rho_{\mathrm L}\) has Kraus
operators obtained from a spectral decomposition of \(\rho_{\mathrm L}\).
The same data operator acts on each prepared seed ket. Summing
the reset terms and using \(\sum_{s_{\mathrm{con}}}|\lambda_{s_{\mathrm{con}}}|^2=1\) gives the
logical map \(z\mapsto z\rho_{\mathrm L}\), \(z\in\mathbb C\).

\subsubsection[Boundary allowance families]{Boundary allowance families}

Take \(d^{\mathrm{bulk}}=\min\{d,d_T\}\) in
Eq.~\eqref{eq:extraction-bulk-effective-distance}.
Use the extended graph \(G_\tau^{\mathrm{ext}}=G_{\mathrm{adj}}[H_\tau^{\mathrm{ext}}]\)
and the effective boundary errors of
Eq.~\eqref{eq:extraction-circuit-only-boundary-lifts}.
The primary families are
\begin{equation}
 \mathcal B_{\tau,\mathrm{in}}^\partial=\varnothing,\qquad
 \mathcal B_{\tau,\mathrm{out}}^\partial
     =\{B^{\mathrm{out}}:B\in\mathcal B(c_{\mathrm{out}}/4)\}.
 \label{eq:surface-injection-boundary-allowance-families}
\end{equation}
Write \(r_{\tau,j}=e_{\tau,d_T}^{\mathrm{eff}}(g_\tau^{(j)})\)
on side \(j\). The primary output test in
Eq.~\eqref{eq:extraction-boundary-allowance-implication} is applied
to the copy of \(\operatorname{supp}(r_{\tau,j})\) at the output
boundary.
Let \(G_\tau^{\mathrm{code}}=G_{\mathrm{adj}}[H_{\operatorname{dual}(\tau)}]\)
be the check adjacency graph on \(Q_d\). Its copy on the initial
effective coordinates is a subgraph of \(G_\tau^{\mathrm{ext}}\).
For the supplementary index \(1\), take
\begin{equation}
 \begin{aligned}
 \mathcal B_{\tau,\mathrm{in},1}^\partial
  &:=\bigcup_{\substack{U\in\operatorname{Conn}(G_\tau^{\mathrm{code}})\\
                          a\in U}}
       \bigl\{B^{\mathrm{in}}:B\subseteq U\cap Q_{\mathrm{init},\tau},
                          \ |B|=\lceil |U|/6\rceil\bigr\},\\
 \mathcal B_{\tau,\mathrm{out},1}^\partial&:=\varnothing .
 \end{aligned}
 \label{eq:surface-injection-indexed-boundary-families}
\end{equation}
The supplementary input-boundary family constrains the support
of \(e_{\tau,0}^{\mathrm{eff}}(g_\tau^{(j)})\), and the primary
output-boundary family constrains the support of \(r_{\tau,j}\).

Generate the primary coordinate witnesses by
Eqs.~\eqref{eq:extraction-bulk-witness-family}
and~\eqref{eq:extraction-graph-boundary-witness-family} using
Eq.~\eqref{eq:surface-injection-boundary-allowance-families}.
Generate the supplementary witnesses using
Eq.~\eqref{eq:extraction-graph-boundary-witness-family} on its own
boundary families. Use the inclusion-minimal
circuit covers of the resulting witnesses in
Eq.~\eqref{eq:extraction-physical-bad-support-family}.
Write \(\mathcal B_{\mathrm{inj},\mu}\) and
\(\mathcal B_{\mathrm{inj},1,\mu}\) for the path families, and
\(\mathcal B_{\mathrm{inj}}\) and \(\mathcal B_{\mathrm{inj},1}\)
for their respective unions over leaves. The gadget and the
supplementary data are
\begin{equation}
 \begin{gathered}
 G_{\mathrm{inj}}(d,d_T;c_{\mathrm{out}})
 =\bigl(\mathfrak C_{\mathrm{inj}}(d,d_T),
         \operatorname{ctype}_{\mathrm{in}},
         \operatorname{ctype}_{\mathrm{out}},\mathcal B_{\mathrm{inj}}\bigr),\\
 I=\{1\},\qquad
 (\mathcal B_{\mathrm{inj},1},\mathcal B^{\mathrm L}_{\mathrm{inj},1}),
 \qquad \mathcal B^{\mathrm L}_{\mathrm{inj},1}=\{\{\ell\}\}.
 \end{gathered}
 \label{eq:surface-injection-gadget-tuple}%
\csname ltx@label\endcsname{eq:primitive-cardinality-family}
\end{equation}
\begin{proposition}[Common branch-location equivalences]
\label{prop:surface-injection-branch-location-equivalences}
The same reference leaf and branch-location bijections transport
the primary and supplementary families in
Eq.~\eqref{eq:surface-injection-gadget-tuple}.
\end{proposition}
\begin{proof}
The schedule is fixed and the response sets are preserved
by Proposition~\ref{prop:extraction-response-branch-independence}.
The witness families are fixed across leaves, so the bijections
transport the minimal covers for both families, as in
Proposition~\ref{prop:extraction-location-branch-equivalences}.
\end{proof}

\begin{figure}[tbp]
  \centering
  \includegraphics[width=\linewidth,height=0.67\textheight,keepaspectratio]{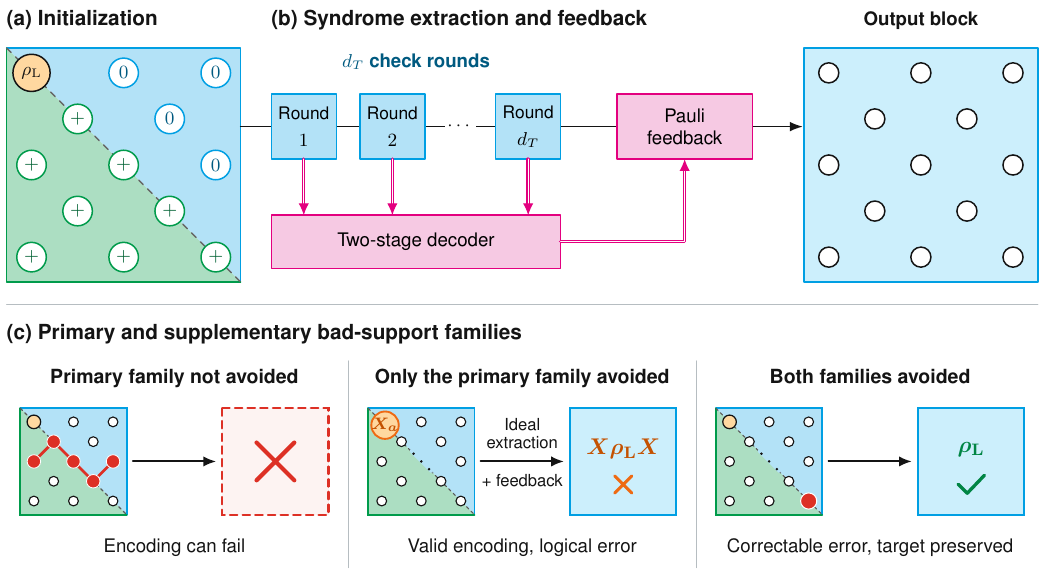}
  \caption{%
Surface-code magic-state injection.
(a) On the $d=3$ patch shown, one reset layer prepares the corner seed $a=(0,0)$
in $\rho_{\mathrm L}$ and the qubits in the green and blue regions in $|+\rangle$ and $|0\rangle$,
respectively.
(b) The two-stage decoder uses $d_T$ rounds of syndrome extraction to determine
the final Pauli feedback.
(c) The three sketches illustrate the guarantees of Theorem~\ref{thm:surface-injection-gadget-validity}
on larger patches.
If the fault support contains a member of the primary family, encoding can fail (left).
Avoiding the primary family guarantees a valid encoding up to a correctable error.
A seed fault $X_a$ followed by ideal extraction and feedback can still change the encoded
logical state from $\rho_{\mathrm L}$ to $X\rho_{\mathrm L}X$ (center).
Avoiding both families guarantees the target logical state even in the presence of a
correctable error (right).
}\label{fig:revised-surface-injection}
\end{figure}

\subsubsection[Validity of the primary and supplementary allowances]{Validity of the primary and supplementary allowances}

\begin{theorem}[Validity of surface-code injection (injection geometry as in {\cite{Li_2015}} and {\cite[Lemma~32]{Zhang2026Accelerating}})]
\label{thm:surface-injection-gadget-validity}
The tuple and supplementary data of
Eq.~\eqref{eq:surface-injection-gadget-tuple}
define a noisy state-preparation gadget for \(\rho_{\mathrm L}\).
With the union of the two physical families as its bad-support family,
the tuple defines a fault-tolerant preparation gadget for that target.
\end{theorem}

Fig.~\ref{fig:revised-surface-injection}(c) illustrates the two
guarantees. Avoiding the primary bad-support family protects the output
encoding. Avoiding both the primary and supplementary families also
guarantees the target logical state.

We combine the effective-endpoint path identity of
Lemma~\ref{lem:extraction-effective-endpoint-path} with the ideal
encoding identity of Proposition~\ref{prop:surface-injection-ideal-encoding}.
The output-boundary allowances in
Eq.~\eqref{eq:surface-injection-boundary-allowance-families}, together
with the support-union rule in Eq.~\eqref{eq:primitive-density-union},
give the primary encoding guarantee. The supplementary guarantee
also uses the corner-geometry argument below.

\begin{proof}
Fix a leaf \(\mu\) and Pauli-fault histories
\((\bar{\mathcal S},\bar{\mathcal T})\) on \(p_\mu\). The physical
input support is entirely auxiliary and the input code is empty,
so the restricted operator in
Eq.~\eqref{eq:extraction-input-restricted-nonvanishing} is
\(K^{\operatorname{Pauli},(j)}_{\mu,\boldsymbol\alpha}\).
Set
\[
 J:=\left\{j\in\{\mathrm l,\mathrm r\}:
        \exists\,\boldsymbol\alpha\text{ with }
        K^{\operatorname{Pauli},(j)}_{\mu,\boldsymbol\alpha}\ne0
     \right\}.
\]
For each \(j\in J\), assume \(\operatorname{supp}(g_\tau^{(j)})\)
avoids \(\mathscr F_\tau^{\mathrm{bulk}}\) in both Pauli sectors. Apply
Lemma~\ref{lem:extraction-effective-endpoint-path} to each nonzero
Kraus term on side \(j\). The working code has one logical qubit
and no gauge qubits, so the residual \(T^{(j)}\) of
Eq.~\eqref{eq:extraction-flattened-bulk-residual} is a stabilizer
up to phase. It acts by a scalar on the common syndrome subspace.
The effective boundary errors depend only on the fault histories
and record. We can therefore carry out the calculation with
\(W_{\mathrm{init}}\) before substituting the seed ket supplied
by a particular reset Kraus operator.
Fix \(j\in J\). Write \(b_\tau\) for the restriction of
\(e_{\tau,0}^{\mathrm{eff}}(g_\tau^{(j)})\) to
\(Q_{\mathrm{init},\tau}\), extended by zero to \(Q_d\). The
omitted initial Pauli factors fix their reset states up to phase.
By Eq.~\eqref{eq:extraction-effective-boundary-syndromes},
the input decoder syndrome is
\(s_{\tau,\mathrm{in}}=
\mathsf S_{\operatorname{dual}(\tau),\mathrm{in}}
H_{\operatorname{dual}(\tau)}b_\tau\).
Hence after commuting the boundary feedback into the initial
endpoint, its remaining vector is
\begin{equation}
 f_\tau=b_\tau+D^{\mathrm{bd}}_{\tau,\mathrm{in}}
                      (s_{\tau,\mathrm{in}}).
 \label{eq:surface-injection-boundary-residual}%
\csname ltx@label\endcsname{eq:surface-injection-free-initial-boundary}
\end{equation}
Here the decoder returns a vector on \(Q_d\). The update to the
projector uses the common corrected syndrome \(\widetilde s_{\mathrm{con}}\)
from Eq.~\eqref{eq:extraction-output-normalized-records}.
With \(F_0=P(f_X,f_Z)\) and \(R_j=P(r_{X,j},r_{Z,j})\), the
data operator \(A_{\mu,j}:\mathbb C^2\to\mathcal H_{Q_d}\)
acting on the seed ket is, up to phase,
\[
 A_{\mu,j}=R_j C_{\widetilde s_{\mathrm{con}}}\Pi_{\widetilde s_{\mathrm{con}}}F_0W_{\mathrm{init}}.
\]
Commuting \(F_0\) to the left of the projector gives the true
syndrome \(s_{\mathrm{con}}^{\mathrm{true}}\), with components
\(s_{\tau,\mathrm{con}}^{\mathrm{true}}
=\widetilde s_{\tau,\mathrm{con}}+H_{\operatorname{dual}(\tau)}f_\tau\).
Equation~\eqref{eq:surface-injection-ideal-branch} then gives
\begin{equation}
 A_{\mu,j}=\lambda_j R_j W L_j
 \label{eq:surface-injection-fixed-record-operator}
\end{equation}
for a scalar \(\lambda_j\) and a one-qubit logical Pauli operator \(L_j\).
Indeed, \(C_{\widetilde s_{\mathrm{con}}} F_0 C_{s_{\mathrm{con}}^{\mathrm{true}}}^\dagger\) has zero syndrome,
so it restricts to a logical Pauli operator. Both feedback operators
\(C_{\widetilde s_{\mathrm{con}}}\) and \(C_{s_{\mathrm{con}}^{\mathrm{true}}}\) commute with
\(\overline X\) and \(\overline Z\). Thus the \(X\) and \(Z\)
bits of \(L_j\) are the parities of \(f_X\) along
\(\operatorname{supp}(\overline Z)\) and \(f_Z\) along
\(\operatorname{supp}(\overline X)\), respectively.

\emph{Primary output.} The output-boundary avoidance condition in
Eq.~\eqref{eq:extraction-boundary-allowance-implication} gives
\begin{equation}
 \operatorname{supp}(r_{\tau,j})\in
     \operatorname{Avoid}(\mathcal B(c_{\mathrm{out}}/4)).
 \label{eq:surface-injection-output-avoiding}
\end{equation}
Set \(F_{\mathrm{out}}=\bigcup_{j\in J}\bigcup_{\tau\in\{X,Z\}}
\operatorname{supp}(r_{\tau,j})\). Since it is a union of at most four
supports satisfying Eq.~\eqref{eq:surface-injection-output-avoiding},
Eq.~\eqref{eq:primitive-density-union} gives
\(F_{\mathrm{out}}\in\operatorname{Avoid}_{Q_d}(\mathcal B(c_{\mathrm{out}}))\).
The same support serves every Kraus term for the fixed record
and histories.

\emph{Supplementary target.} To control \(L_j\), we adapt
the corner-geometry argument of
Ref.~\cite[Lemma~32]{Zhang2026Accelerating} to the effective initial
boundary supplied by Lemma~\ref{lem:extraction-effective-endpoint-path}.
Suppose the bit of \(L_j\) in Pauli sector \(\tau\)
is one. Then some connected component \(C\) of
\(\operatorname{supp}(f_\tau)\) in \(G_\tau^{\mathrm{code}}\)
has odd intersection with the support of \(\overline X\) for
\(\tau=Z\), or of \(\overline Z\) for \(\tau=X\). Each selected check row meets at most one such
component, so \(f_\tau|_C\) has zero selected syndrome.
The minimum-weight comparison of
Eq.~\eqref{eq:primitive-half-density} gives
\(|\operatorname{supp}(b_\tau)\cap C|\ge |C|/2\).

Write \(s_C=|C|\) and choose a vertex of \(C\) on the
corresponding logical boundary, using the odd intersection above.
Let \(f(i,j)=j-i\) for \(\tau=Z\) and \(f(i,j)=i-j\) for
\(\tau=X\). On that boundary \(f(i,j)=i+j\). If \(s_C<d\), then \(f_\tau|_C\) must have a
nonzero full syndrome. Otherwise its weight and odd logical
commutation would contradict distance \(d\).
A check with a nonzero syndrome bit meets \(C\) and is unselected.
Its support therefore contains a qubit outside the corresponding
initialization set \(Q_{\mathrm{init},+}\) or \(Q_{\mathrm{init},0}\).
That qubit has \(f\le0\), so a vertex of \(C\) in the same check
has \(f\le2\). Each edge in \(G_\tau^{\mathrm{code}}\) changes
\(f\) by at most two, and a path within \(C\) to the chosen
boundary vertex has at most \(s_C-1\) edges. Thus that vertex
has \(i+j\le2s_C\).
For \(s_C\ge d\), the same inequality follows from \(i+j\le2d-2\)
on that boundary.

There is a path in \(G_\tau^{\mathrm{code}}\) from the chosen
boundary vertex \((i,j)\) to \(a\) using at most \(i+j\) edges.
Each advance of two coordinate units uses two edges through the
intervening data qubit.
Its union \(U\) with \(C\) is connected, contains \(a\), and
satisfies
\begin{equation}
 |U|\le3s_C,\qquad |\operatorname{supp}(b_\tau)\cap U|
                   \ge s_C/2\ge |U|/6 .
 \label{eq:surface-injection-seed-cover-density}%
\csname ltx@label\endcsname{eq:surface-injection-dual-logical-coordinates}
\end{equation}
\begin{figure}[!hbp]
  \centering
  \includegraphics[width=\linewidth,height=0.67\textheight,keepaspectratio]
    {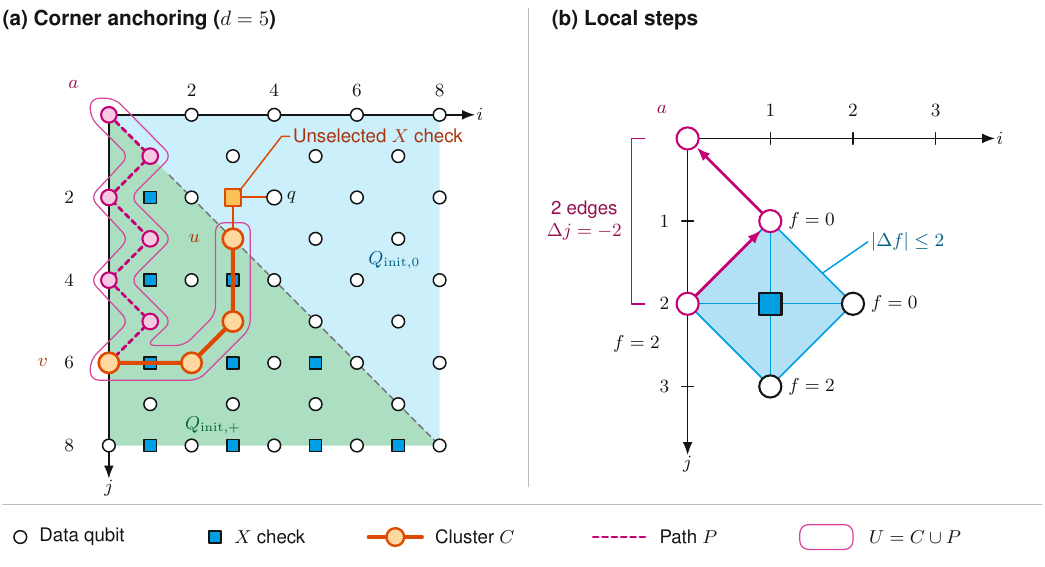}
  \caption{\label{fig:corner-witness}
Corner-anchored witness geometry for magic-state injection with $\tau=Z$, $f(i,j)=j-i$, and $d=5$.
(a) The green and blue regions indicate $Q_{\mathrm{init},+}$ and $Q_{\mathrm{init},0}$,
respectively. The diagonal data qubits other than the seed $a=(0,0)$ belong to $Q_{\mathrm{init},+}$.
The orange component $C$ has size $s_C=4$ and zero selected syndrome.
It meets the logical boundary $i=0$ at $v=(0,6)$.
The unselected $X$ check at $(3,2)$ touches both $u=(3,3)\in C$ and $q=(4,2)\notin Q_{\mathrm{init},+}$.
The dashed magenta path $P$ joins $v$ to $a$ in six edges.
The outlined set $U=C\cup P$ has $10$ vertices, within the bound $3s_C=12$.
(b) Data qubits sharing an $X$ check differ in $f$ by at most two.
The check at $(1,2)$ illustrates this bound with $f\in\{0,2\}$.
In (a), $f(q)\le0$ implies $f(u)\le2$. Following at most $s_C-1$ edges from $u$ to $v$ gives
$j_v=f(v)\le f(u)+2(s_C-1)\le 2s_C$.
Each pair of edges along $P$ decreases $j$ by two, so the path has length $j_v$.
}
\end{figure}

Thus the effective initial error contains a member of the
supplementary family in
Eq.~\eqref{eq:surface-injection-indexed-boundary-families}.
Avoiding the supplementary boundary family in Pauli sector \(\tau\)
forces the corresponding bit of \(L_j\) to be zero. Avoidance in
both Pauli sectors gives \(L_j\) proportional to the identity.

Fig.~\ref{fig:corner-witness} gives a concrete example of the construction of the corner-anchored set $U$ in Eq.~\eqref{eq:surface-injection-seed-cover-density}.

\emph{Pauli-fault path map.} For a fault support avoiding the primary
path family \(\mathcal B_{\mathrm{inj},\mu}\),
Proposition~\ref{prop:extraction-location-witness-avoidance} gives
bulk and primary boundary witness avoidance. The cluster-cover
argument of Subsubsection~\ref{subsubsec:extraction-boundary-witnesses}
then gives the primary boundary tests on every side \(j\in J\).
If the support also avoids \(\mathcal B_{\mathrm{inj},1,\mu}\),
the same argument gives the supplementary tests, using the
bulk-witness avoidance supplied by the primary family.
For \(J=\{\mathrm l,\mathrm r\}\), choose \(R_j,L_j\) as in
Eq.~\eqref{eq:surface-injection-fixed-record-operator}. These
operators are fixed across reset and check-ancilla Kraus terms.
Taking the two sides in
Eq.~\eqref{eq:extraction-pauli-path-kraus-expansion} gives the
logical map
\begin{equation}
 \mathcal N^{\mathrm L}(X)=L_{\mathrm l}X L_{\mathrm r}^\dagger,
 \qquad X\in\mathcal L(\mathcal H_{\{\ell\}}).
 \label{eq:surface-injection-logical-noise-map}
\end{equation}
For an arbitrary physical input \(\sigma\), the path map is
\begin{equation}
 \mathcal P^{\operatorname{Pauli}}_{p_\mu\mid\bar{\mathcal S},\bar{\mathcal T}}
          (\sigma)
   =R_{\mathrm l}\operatorname{enc}_{\mathrm{out}}
           \bigl(\mathcal N^{\mathrm L}(\rho_{\mathrm L})\bigr)
           R_{\mathrm r}^{\dagger}\otimes\mathcal K_\mu(\sigma).
 \label{eq:surface-injection-protected-output-factorization}%
\csname ltx@label\endcsname{eq:prep-output-deviation-construction}
 \csname ltx@label\endcsname{eq:primitive-preparation-identity}
\end{equation}
The map \(\mathcal K_\mu:\mathcal L(\mathcal H_{Q_{\mathfrak C}})
\to\mathcal L(\mathcal H_{Q_{\mathrm A,\mathrm{out}}})\)
collects the reset bras, check-ancilla operators, and scalar factors
of the two histories. Summing the seed reset terms produces
\(\rho_{\mathrm L}\) in the logical factor, so the map
\(\mathcal N^{\mathrm L}\) is fixed independently of the physical
input. If \(J\ne\{\mathrm l,\mathrm r\}\), every term of the
path map has a zero operator on at least one side. Take the
identity logical map and \(\mathcal K_\mu=0\) in that case.

For a nonzero path map, the output deviation acts by
\(M\mapsto R_{\mathrm l}MR_{\mathrm r}^\dagger\) on the data
qubits and by the identity on the auxiliaries. It is supported
on \(F_{\mathrm{out}}\), giving the protected output in
Eq.~\eqref{eq:noisy-state-preparation-protected-output}.
If both path families are avoided, each \(L_j\) is proportional
to the identity, so \(\mathcal N^{\mathrm L}\) has empty support
as required by Eq.~\eqref{eq:noisy-state-preparation-logical-map-constraints}.
Its scalar can be included in \(\mathcal K_\mu\).
In particular, with the union of the primary and supplementary
physical families, the gadget also meets the general
fault-tolerant preparation condition for the target.
\end{proof}

\subsubsection[Logical error probability bounds]{Logical error probability bounds}

Let \(n=|Q_d|\), choose \(\Delta_{\mathrm{inj}}\ge1\) to bound
the maximum degrees of \(G_\tau^{\mathrm{ext}}\) and
\(G_\tau^{\mathrm{code}}\) for \(\tau\in\{X,Z\}\), and put
\(N_{\mathrm{inj}}=\sum_\tau |I_\tau^{\mathrm{ext}}|\). Fix a
reference leaf \(\mu^\circ\) as in
Proposition~\ref{prop:surface-injection-branch-location-equivalences}.
Use \(q_{\mathrm{eff}}\) from Eq.~\eqref{eq:extraction-effective-noise},
evaluated with the response bounds for the injection circuit.
Put
\[
 y=2e q_{\mathrm{eff}}^{1/4},\qquad r_{\mathrm{ext}}=\Delta_{\mathrm{inj}}y,\qquad
 \eta=2e\Delta_{\mathrm{inj}}y^{c_{\mathrm{out}}/4},\qquad
 r_{\mathrm{seed}}=2e\Delta_{\mathrm{inj}}y^{1/6}.
\]
If \(r_{\mathrm{ext}},\eta<1\), the sum \(\sum_{S\in\mathcal B_{\mathrm{inj},\mu^\circ}}p^{|S|}\)
is bounded by
\begin{equation}
 \epsilon_{\mathrm{enc}}(p)
 =N_{\mathrm{inj}}
       \frac{r_{\mathrm{ext}}^{d^{\mathrm{bulk}}}}{1-r_{\mathrm{ext}}}
   +\frac{4n}{e(1-r_{\mathrm{ext}})}\frac{\eta^d}{1-\eta}.
 \label{eq:inj-framework-encoding-bound}%
\csname ltx@label\endcsname{eq:extraction-cluster-cover-error-function}
\end{equation}
The first term counts bulk witnesses using
Eq.~\eqref{eq:extraction-bulk-probability-bound}. The second
counts output-boundary witnesses using
Corollary~\ref{cor:extraction-endpoint-probability-bound}.

For the supplementary support sum, the same minimal-cover
and boundary counts as in
Eq.~\eqref{eq:extraction-direct-endpoint-bound} give
\[
 \sum_{S\in\mathcal B_{\mathrm{inj},1,\mu^\circ}}p^{|S|}
 \le\frac{1}{e(1-r_{\mathrm{ext}})}
        \sum_{\tau}\sum_{B\in\mathcal B_{\tau,\mathrm{in},1}^\partial}
                    y^{|B|}
 \le\frac{2r_{\mathrm{seed}}}
          {e(1-r_{\mathrm{ext}})(1-r_{\mathrm{seed}})}
\]
when \(r_{\mathrm{ext}},r_{\mathrm{seed}}<1\).
Indeed, an \(m\)-vertex connected set containing \(a\)
has at most \(2^m\) subsets of size \(\lceil m/6\rceil\).
There are at most \((e\Delta_{\mathrm{inj}})^{m-1}\) such
connected sets by Lemma~\ref{lem:qldpc-cluster-counting},
and \(y^{\lceil m/6\rceil}\le y^{m/6}\) in this range.
Sum over both Pauli sectors and \(m\ge1\).

Choose \(0<p_*\le1\) by requiring that
\(y=(4e\Delta_{\mathrm{inj}})^{-4/c_{\mathrm{out}}}\) at \(p=p_*\).
Equivalently,
\[
 p_*=\left[
       \frac{(2e)^{-4}(4e\Delta_{\mathrm{inj}})^{-16/c_{\mathrm{out}}}}
            {\rho_{\mathrm{prop}}}
      \right]^{\nu_{\mathrm{prop}}}.
\]
For \(0\le p\le p_*\), \(r_{\mathrm{ext}},\eta,r_{\mathrm{seed}}\)
are at most \(1/2\),
since \(c_{\mathrm{out}}/4<1/6\). The supplementary sum at
\(p_*\) is then at most \(4/e\). Each physical support is
nonempty, so for this same range of \(p\) we obtain the linear
bound
\begin{equation}
 \sum_{S\in\mathcal B_{\mathrm{inj},1,\mu^\circ}}p^{|S|}
     \le\frac{p}{p_*}
           \sum_{S\in\mathcal B_{\mathrm{inj},1,\mu^\circ}}p_*^{|S|}
     \le \epsilon_{\mathrm{seed}}(p):=\frac{4p}{e p_*}.
 \label{eq:surface-injection-seed-linear-bound}
 \csname ltx@label\endcsname{eq:inj-framework-target-bound}
 \csname ltx@label\endcsname{eq:surface-injection-target-bound}
\end{equation}
Both \(p_*\) and the constant in this bound are independent
of \(d,d_T\) at fixed \(c_{\mathrm{out}}\) and uniform degree
and response bounds.

\begin{proposition}[Conditional encoding and target-certificate bounds]
\label{prop:surface-injection-error-probabilities}
For \(0\le p\le p_*\), use the conditioning of
Theorem~\ref{thm:lep-conditional-probability-of-bad-gadget}
for an executed occurrence of \(G=G_{\mathrm{inj}}(d,d_T;c_{\mathrm{out}})\).
The conditional probability of primary badness is at most
\(\min\{1,\epsilon_G\}\). The conditional probability of
indexed badness for index \(1\) is at most
\(\min\{1,\epsilon_{G,1}\}\), where
\begin{equation}
 \epsilon_G=\min\{\epsilon_{\mathrm{enc}}(p),
                     (p/p_*)\epsilon_{\mathrm{enc}}(p_*)\},
 \qquad
 \epsilon_{G,1}=\epsilon_G+\epsilon_{\mathrm{seed}}(p).
 \label{eq:surface-injection-conditional-probability-bounds}
\end{equation}
For \(d_T=d\) at fixed \(c_{\mathrm{out}}>0\) and uniform
bounds on \(\Delta_{\mathrm{inj}},\rho_{\mathrm{prop}},\nu_{\mathrm{prop}}\), \(\epsilon_G\) decreases exponentially in
\(d\), and \(\epsilon_{G,1}=O(p)\) uniformly in \(d\).
\end{proposition}
\begin{proof}
Equation~\eqref{eq:inj-framework-encoding-bound} and the
nonempty-support comparison used in
Eq.~\eqref{eq:surface-injection-seed-linear-bound} both bound the
primary reference-path sum. We apply Theorem~\ref{thm:lep-conditional-probability-of-bad-gadget} with the smaller of the two bounds. For the indexed bound, the reference-path union sum in
Corollary~\ref{cor:lep-conditional-probability-of-indexed-bad-gadget}
is at most the sum of the two separate bounds.

In Eq.~\eqref{eq:inj-framework-encoding-bound},
\(r_{\mathrm{ext}}\) is proportional to \(p^{1/(4\nu_{\mathrm{prop}})}\)
and \(\eta\) to \(p^{c_{\mathrm{out}}/(16\nu_{\mathrm{prop}})}\).
With \(d_T=d\), one has \(N_{\mathrm{inj}}=O(d^3)\) and
\(d^{\mathrm{bulk}}=d\). Bounding both denominators below by \(1/2\)
gives
\[
 \epsilon_{\mathrm{enc}}(p)\le
 \left(2N_{\mathrm{inj}}+\frac{16n}{e}\right)
 \left[\tfrac12(p/p_*)^{c_{\mathrm{out}}/
                         (16\nu_{\mathrm{prop}})}\right]^d .
\]
For \(0\le p\le p_*\), the bulk and output-boundary
terms are at most \(2N_{\mathrm{inj}}2^{-d}\) and
\((16n/e)2^{-d}\), respectively.
This gives exponential suppression of the full primary
bound uniformly below \(p_*\).
In particular \(\epsilon_{\mathrm{enc}}(p_*)\) is bounded uniformly
in \(d\), so the second term in the minimum, together with
Eq.~\eqref{eq:surface-injection-seed-linear-bound}, gives the
uniform \(O(p)\) indexed bound.
\end{proof}

\begin{remark}[Injection of a CCZ state across three blocks]
\label{rem:surface-injection-ccz}
Take three disjoint copies of the surface-code block and prepare
\(|\mathrm{CCZ}\rangle=\mathrm{CCZ}|+\rangle^{\otimes3}\) jointly on
their three seed qubits, one qubit of the state per block. Initialize
the other data qubits of each block according to the triangular
pattern and then run its extraction and feedback circuit. This procedure injects a CCZ state across the three blocks.
\end{remark}

\endgroup

\section[Conclusions]{\texorpdfstring{{Conclusions}}{Conclusions}}
\label{sec:discussion-and-conclusions}

{Following the many-worlds formulation, we represent adaptive
quantum circuits by branching trees that preserve the locality and timing
of elementary operations along each measurement history. On these trees,
we formulate an adversarial local stochastic noise model that allows the
fault support encountered during execution to depend on earlier outcomes.
Under this noise model, we develop tools
for analyzing individual gadgets and their composition in fault-tolerant
simulations of adaptive circuits.
These results allow us to assess fault tolerance when feedback changes
the pattern of interactions across many qubits.

Our analysis focuses on finite trees. A direct extension to unbounded
repeat-until-success circuits would require a formulation on infinite trees.
The constraints on the conditional distribution of future faults
and on the adversary's access to them suffice for our logical error estimates.
How far these constraints can be weakened remains open.
Our bounds on logical error probabilities assume
branch-location equivalences, which are sufficiently general to cover the
gadgets of interest here. Generalizing the analysis to future gadgets may require relaxing
this assumption.
For simplicity, we assume that a gadget has the same output code type on
every branch.
Allowing the code type to vary with the outcome would require
matching each continuation to the resulting output interface.
Our error bounds for circuit composition assume that logical-level feedback
depends only on logical measurement outcomes and that gadgets in each layer
run synchronously. Extending them to logical-level feedback based directly
on physical measurement outcomes and to asynchronous gadgets would require
further generalization.}

\section*{Acknowledgments}
This work was supported by the National Natural Science Foundation of China (Grant No.~12225507).

\section*{AI Use Disclosure}
The theoretical framework---including the assumptions, definitions, and
theorem statements---was conceived and formulated by the authors.
The detailed proofs of the theorems were largely generated by AI agents
powered by large language models, primarily OpenAI's GPT models.
The authors carefully verified each proof and revised its presentation to improve
clarity and readability.
AI tools also assisted with manuscript editing and figure preparation.
The authors take full responsibility for the accuracy and integrity of the final manuscript.

\bibliography{references}

\end{document}